\documentclass[aps,prl,reprint,amsmath,amssymb,nofootinbib,longbibliography]{revtex4-2}
\usepackage{amsthm}
\usepackage[T1]{fontenc}
\usepackage{pxfonts}
\usepackage{tgpagella}
\usepackage{mathrsfs}
\DeclareFontFamily{U}{rsfs}{\skewchar\font127}
\DeclareFontShape{U}{rsfs}{m}{n}{<-6.5>rsfs5 <6.5-8>rsfs7 <8->rsfs10}{}
\usepackage{microtype}
\usepackage{bm}
\usepackage{url}
\usepackage{xcolor}
\definecolor{ink}{HTML}{1E354C}
\definecolor{crossref}{HTML}{315779}
\definecolor{citation}{HTML}{116762}
\usepackage[colorlinks=true,linkcolor=crossref,citecolor=citation,
            urlcolor=citation,bookmarksopen=true]{hyperref}
\hypersetup{pdftitle={Locality and the Multiparticle Spectrum in Celestial CFT},pdfauthor={Igor Mol}}
\newcommand{\dd}{\mathrm{d}}
\newcommand{\R}{\mathbb R}
\newcommand{\C}{\mathbb C}
\newcommand{\E}{\mathbb E}
\newcommand{\PP}{\mathbb P}
\newcommand{\supp}{\operatorname{supp}}
\newcommand{\sinc}{\operatorname{sinc}}
\newcommand{\tr}{\operatorname{tr}}

\newcommand{\cH}{\mathcal H}
\newcommand{\cI}{\mathcal I}
\newcommand{\Scri}{\mathscr{I}}
\newcommand{\charge}{\mathcal{Q}}
\newcommand{\CS}{\mathcal{CS}}
\newcommand{\ket}[1]{\lvert#1\rangle}
\newcommand{\bra}[1]{\langle#1\rvert}
\newcommand{\vac}{\ket{\Omega}}
\newcommand{\bravac}{\bra{\Omega}}
\newcommand{\col}{\mathrm{c}}
\newcommand{\arx}[1]{\href{https://arxiv.org/abs/#1}{arXiv:#1}}
\newcommand{\papertitle}{Locality and the Multiparticle Spectrum in Celestial CFT}
\newcommand{\Sec}[1]{Sec.~\ref{#1}}
\newcommand{\Eq}[1]{Eq.~(\ref{#1})}
\newtheorem{theorem}{Theorem}
\newtheorem{proposition}{Proposition}
\newtheorem{lemma}{Lemma}
\newtheorem{corollary}{Corollary}
\theoremstyle{definition}
\newtheorem{definition}{Definition}
\makeatletter
\def\frontmatter@title@format{\fontsize{14}{17}\selectfont\bfseries\color{ink}\centering\parskip\z@skip}
\let\apsnormalsize\normalsize
\renewcommand{\normalsize}{\apsnormalsize\fontsize{9}{10.6}\selectfont
  \addtolength{\abovedisplayskip}{-2.5pt}%
  \addtolength{\belowdisplayskip}{-2.5pt}}
\normalsize
\renewcommand{\section}{%
  \@startsection{section}{1}{\z@}%
    {-8pt plus 2pt minus 2pt}{4pt plus 1pt minus 1pt}%
    {\normalfont\normalsize\bfseries\color{black}\centering}}
\renewcommand{\subsection}{%
  \@startsection{subsection}{2}{\z@}%
    {-6pt plus 2pt minus 1pt}{3pt plus 1pt minus 1pt}%
    {\normalfont\normalsize\itshape\color{black}\centering}}
\def\@hangfroms@section#1#2{#1#2}
\def\@hangfrom@section#1#2#3{\@hangfrom{#1#2}#3}
\makeatother
\newcounter{app}
\renewcommand{\theapp}{\Alph{app}}
\newcommand{\proofpart}[2]{%
  \par\refstepcounter{app}\label{#1}%
  \setcounter{equation}{0}%
  \setcounter{subsection}{0}%
  \renewcommand{\thesubsection}{\theapp.\arabic{subsection}}%
  \renewcommand{\theHsubsection}{app.\theapp.\arabic{subsection}}%
  \section*{Appendix \theapp: #2}}
\hypersetup{bookmarksnumbered=true}
\makeatletter
\def\frontmatter@abstractwidth{432pt}
\def\frontmatter@abstractfont{%
  \normalfont\normalsize
  \parskip4pt\relax\parindent1.25em\relax\adjust@abstractwidth}
\makeatother
\begin{document}
\title{\papertitle}
\author{Igor Mol}
\thanks{\href{mailto:igormol@ime.unicamp.br}{igormol@ime.unicamp.br}\newline
Instituto de Ciências Exatas\newline
Universidade Federal de Juiz de Fora\newline
Rua José Lourenço Kelmer, s/n -- Campus Universitário\newline
São Pedro, 36036-900 Juiz de Fora, MG, Brazil\vspace{0.4\baselineskip}}
\affiliation{Institute of Exact Sciences, Federal University of Juiz de Fora (UFJF), Juiz de Fora, Minas Gerais, Brazil}
\begin{abstract}
Can the celestial operator product expansion (OPE) account for the multiparticle spectrum if its intermediate primaries are local along the generators of future null infinity? By locality we mean that, when a primary and its adjoint are smeared over disjoint celestial regions, the vacuum expectation of their commutator vanishes \emph{for every relative shift in retarded time}. We show that if the four-momentum spectrum lies in the closed future cone, no such smeared principal-series primary can transfer timelike four-momentum to the vacuum. An OPE built solely from them misses the \emph{entire} two-particle sector of a free massless scalar field. A \emph{single} matrix element suffices to rule out completeness. At fixed invariant mass, incident directions and external dimensions we construct real analytic $s$-wave packets for which every residue of the corrected scalar OPE kernel vanishes, yet the reduced overlap with the incident pair is positive.

We show how graviton deflection at tree level can fix the full supertranslation charge \emph{exactly}. Consider bounded BMS-covariant scattering maps on the usual two-graviton Bose space at fixed invariant mass $M>0$. Let this charge and the beam axis be jointly measurable on both sides. If five suitably smeared physical helicity amplitudes agree with Einstein gravity to first order in Newton's constant $G$, then, for sufficiently small $G>0$, the full supertranslation charge is almost surely $M/(4\pi)$ per unit solid angle in the centre-of-momentum frame. Let the positive-energy radiative field obey the Weyl relations and transform by retarded-time shifts. At this mass assume that a detected graviton adds its energy, concentrated on its ray, to the supertranslation charge of the rest of the system, including memory. Suppose the probability of detecting the graviton \emph{still} has a density per unit solid angle when we fix this residual charge. We show that no normalisable packet in this sector contains \emph{even one} radiative graviton of positive frequency.
\end{abstract}
\maketitle

\section{Introduction}\label{sec:intro}

Consider a celestial operator obtained by Mellin transforming the creation operator of an outgoing massless particle. Its position on the celestial sphere tells us along which generator of future null infinity the particle emerges. Suppose now that we wish to create a second particle.

\emph{What becomes of locality when we pass from the one-particle to the multiparticle Hilbert space?}

Consider two creation operators acting successively on the vacuum. To create the second particle we must know how one of these operators acts on a state in which a particle is already present. Suppose now that we expand their product in celestial primaries by means of the operator product expansion (OPE)~\cite{GHP,CP}. We must then be able to prepare the same two-particle state by superposing the states which the intermediate primaries create from the vacuum.

Can these primaries be local along the null generators of future null infinity? We shall see that the difficulty arises already for two free massless scalars. We need only require that the OPE reproduce the amplitude for creating a single, suitably chosen two-particle wave packet. Even this requirement is incompatible with a locality condition imposed solely on the vacuum two-point functions of the intermediate principal-series primaries.

\subsection{What does the celestial position of a two-particle primary denote?}\label{intro:position}

Consider an outgoing massless particle in four-dimensional Minkowski spacetime. In Bondi coordinates, future null infinity has the form $\Scri^+\cong\R_u\times S^2$, where $u$ is retarded time. At fixed stereographic coordinates $(z,\bar z)$, varying $u$ traces a null generator of $\Scri^+$. The space of these generators is the celestial sphere $\CS\cong S^2\cong\mathbb{CP}^1$.

We use the metric $\eta_{\mu\nu}=\operatorname{diag}(1,-1,-1,-1)$. The particle has four-momentum $p^\mu=E q^\mu(z,\bar z)$, where $E=p^0>0$, \mbox{$q^\mu=(1,\vec{n})$}~and
\begin{equation}\label{direction}
 \vec{n}(z,\bar z)=
 \frac{(z+\bar z,-\mathrm{i}(z-\bar z),1-z\bar z)}{1+z\bar z}.
\end{equation}
The celestial Mellin transform integrates over $E$ at fixed $(z,\bar z)$. Each Mellin mode thus superposes energies along a single null ray in momentum space. We still know which generator of $\Scri^+$ the particle reaches.

What locality property does the corresponding creation operator possess? Smear the operator and its adjoint over disjoint families of generators. A time translation moves points along each generator, leaving the two families disjoint. For a free massless scalar the vacuum two-point function is unchanged when we interchange the smeared operators, whatever their relative time. We shall call this property \emph{vacuum locality}. We impose no condition on matrix elements of their commutator between excited states.

Consider now two massless scalars of momenta $p_i^\mu=E_i(1,\vec n_i)$. Although each particle is massless, the total four-momentum $P^\mu=p_1^\mu+p_2^\mu$ is timelike whenever their directions differ. Indeed, the invariant mass $M$ of the pair satisfies
\begin{equation}\label{mass}
 M^2=P^\mu P_\mu=2E_1E_2(1-\vec n_1\cdot\vec n_2).
\end{equation}
How much of the two-particle Hilbert space would we retain if we restricted ourselves to $M=0$? The corresponding spectral projection multiplies the wave function by the indicator of $z_1=z_2$. It vanishes on every normalisable state since this diagonal in $\CS\times\CS$ has measure zero for $\prod_{i=1}^2[\dd^3p_i/(2E_i)]$.

The diagonal can still support terms such as $\delta^{(2)}(z_1-z_2)$. Choose, however, two disjoint caps on the celestial sphere and smear each insertion against a smooth function supported inside its cap. The product of the test functions vanishes in a neighbourhood of the diagonal, as do all its derivatives. Every distribution supported on the diagonal gives zero on this test. The same holds for any distributional limit of sums of such terms. The two caps may be arbitrarily close together.

Let us pass to the centre-of-momentum frame. The two particles now travel in opposite directions with equal energy $M/2$. We may rotate the beams at fixed total four-momentum. Superposing the rotated states with equal amplitude and phase over all directions projects the pair onto the $s$ wave. No preferred axis remains. What, then, does the celestial point assigned to this wave denote?

We may still boost the pair. At fixed invariant mass the $s$-wave function depends only on the worldvelocity $v^\mu=P^\mu/M$ of its centre of momentum, which ranges over the unit future hyperboloid
\begin{equation}\label{hyperboloid}
 H^3=\{v^\mu:v^\mu v_\mu=1,\ v^0>0\}.
\end{equation}
Kulp and Pasterski (KP)~\cite{KP} decompose the two-particle continuum into irreducible Poincar\'e representations labelled by $M$ and the total angular momentum $j$ in the centre-of-momentum frame. Our $s$ wave has $j=0$. To decompose this representation under the Lorentz group we expand functions of the worldvelocity in conformal harmonics on $H^3$~\cite{PS,LZ,IN}. The celestial point labels one of these harmonics. For the $s$ wave the celestial spin is $J=0$ and the harmonic of dimension $\Delta$ is
\begin{equation}\label{harmonic}
 K_\Delta(v;z,\bar z)=[v^\mu q_\mu(z,\bar z)]^{-\Delta}.
\end{equation}
In the centre-of-momentum frame $v^\mu=(1,\vec0)$, so $K_\Delta=1$ everywhere on the celestial sphere. Neither direction of flight can be inferred from $(z,\bar z)$.

So far we have only changed basis in the two-particle Hilbert space. KP represent each generalised basis state by a single celestial primary acting on the vacuum~\cite[Eqs.~(3.17) and (3.49)--(3.50)]{KP}. Can these primaries inherit the vacuum locality of the two creation operators?

Suppose that the four-momentum spectrum lies in the closed future cone. Consider primaries of dimension $\Delta=s+\mathrm i\lambda$, with $s$ real and fixed. We require that, upon smearing in $\lambda$ and over the sphere with arbitrary smooth tests of compact support, the states created from the vacuum depend continuously on the tests. Already before imposing locality we find that only the principal line $s=1$ permits the transfer of nonzero four-momentum to the vacuum (Proposition~\ref{prop:principal}).

Let us now impose vacuum locality. The two orderings of the vacuum two-point function contain frequencies of opposite signs in the relative time. If the orderings agree at all times, the states prepared in disjoint caps must remain orthogonal upon restriction to any interval of strictly positive energies. By considering observers in relative motion we can likewise restrict all four components of the momentum.

In \Sec{sec:locality} and Appendix~\ref{rayproof} we use vacuum locality and Lorentz covariance to write the four-momentum distribution at positive energies as a weighted average of conditional distributions over the celestial sphere. At almost every point the conditional distribution must be invariant under the null rotations fixing it. We shall prove that, apart from zero four-momentum, only momenta along the associated null ray are possible (Theorem~\ref{thm:support}). It suffices to impose vacuum locality for all smearings in \emph{one prescribed pair} of nonempty disjoint open caps.

Return now to our two free scalars. Let $A_1,A_2$ be their creation operators smeared with nonzero smooth tests of compact support in the Mellin parameters and in disjoint caps. For \emph{every} interval $I=[M_-,M_+]$ of invariant masses with $0<M_-<M_+$, the orthogonal projection $\Pi_I$ onto this interval gives
\begin{equation}\label{introprojection}
 \ket{\psi}=\Pi_I A_1A_2\vac\ne0 .
\end{equation}
The amplitude for creating this packet is
\begin{equation}\label{introproduct}
 \bra{\psi}A_1A_2\vac=\langle\psi\vert\psi\rangle>0 .
\end{equation}
Yet for every vacuum-local principal-series primary satisfying our covariance and regularity assumptions, suitably smeared in the conformal dimension, celestial position and, where appropriate, invariant mass, Theorem~\ref{thm:support} gives
\begin{equation}\label{introprimary}
 \bra{\psi}\mathcal O[\varphi]\vac=0 .
\end{equation}
No superposition of these insertions can reproduce \Eq{introproduct}, even if we require convergence only in this one matrix element. The obstruction persists if we further restrict the packet to a sufficiently large finite interval of total energies (Proposition~\ref{prop:pair}).

Thus, although each of the two original creation operators satisfies vacuum locality, the intermediate primaries in their OPE cannot all do so. KP's decomposition of the two-particle Hilbert space remains intact, since it makes no assumption about commutators. Nor does any violation of bulk microcausality follow.

\subsection{How much of the continuous spectrum do we need?}\label{intro:spectrum}

Let us set the commutator condition aside. Consider a massless particle whose three-momentum is confined to a narrow cone. The directions inside the cone determine a small cap on the celestial sphere. Since the Mellin transform integrates over energies at fixed direction, only celestial points inside this cap occur in the expansion of the wave packet.

Can we do likewise for a pair of massless particles?

Consider the $s$ wave at fixed invariant mass $M>0$. Let $\psi(v)$ be the wavefunction of the pair in momentum space, where $v^\mu=P^\mu/M$ is the worldvelocity of its centre of momentum. To expand this packet in the conformal harmonics of \Eq{harmonic}, we compute
\begin{equation}\label{introcoefficient}
 F_\lambda(z,\bar z)=\int_{H^3}\dd V\,
 \psi(v)K_{1+\mathrm i\lambda}(v;z,\bar z),
\end{equation}
where $\dd V$ is the invariant volume element on the unit future hyperboloid. We shall call $F_\lambda(z,\bar z)$ the \emph{celestial coefficient} of the packet at the point $(z,\bar z)$ and conformal dimension $\Delta=1+\mathrm i\lambda$.\footnote{We initially take $\psi$ smooth and of compact support. The transform extends by Plancherel's theorem to square-integrable packets. Its value at a prescribed conformal dimension requires additional regularity, as discussed in \Sec{sec:celestialsupport}.}

The coefficients $F_\lambda$ and $F_{-\lambda}$ are related by the shadow transform. We therefore retain $\lambda>0$ as independent data. Since the shadow transform mixes different celestial points, the choice of independent data matters when discussing angular support.

Suppose now that we confine the total three-momentum of the pair to an arbitrarily narrow cone. Can we confine its independent celestial coefficients to the corresponding cap?

For a single worldvelocity the harmonic in \Eq{harmonic} vanishes nowhere on the celestial sphere. Could we nevertheless superpose different worldvelocities so as to cancel the coefficient throughout an open cap?

Write $v^\mu=(\cosh r,\sinh r\,\vec k)$, where $r$ is the rapidity of the centre of momentum. The total energy is $H=M\cosh r$. A finite positive moment of the energy distribution therefore gives exponential control of the packet at large rapidities. This permits us to continue its celestial coefficients analytically in the conformal dimension and, in particular, to recover the missing sign of $\lambda$ within the cap itself.

We shall prove that a coefficient and its shadow at a nonzero real $\lambda$ cannot both vanish throughout the same open cap unless they vanish everywhere. Consequently, for a nonzero packet with any finite positive energy moment, the independent coefficients have support on the entire celestial sphere at all but at most countably many principal-series dimensions (Theorem~\ref{thm:celestial}).

We shall also answer the question about the cone without assuming that any energy moment is finite. Exclude an open cap from the independent celestial decomposition. Then every open cone inside the excluded cap contributes an infinite amount to the mean energy of the pair (Proposition~\ref{prop:directional}). Thus, if we confine the total three-momentum to a narrow cone, we cannot confine the independent coefficients to the corresponding cap.

Could this divergence be due to an arbitrarily small tail at very high energies? It could, if we allow an unrestricted range of conformal dimensions. Restrict $\lambda$ instead to a fixed bounded interval $I\subset(0,\infty)$ of positive length and confine the coefficients to a cap of angular radius $\epsilon$. Even the median energy satisfies
\begin{equation}\label{intromedian}
 E_{\mathrm{median}}\ge c_I\frac M\epsilon,\qquad c_I>0 .
\end{equation}
Thus, as the cap shrinks, we must prepare pairs of increasingly high energy. Boosting a packet whose independent coefficients are confined to a hemisphere shows that the dependence on $\epsilon$ is optimal. Full celestial support, on the other hand, still allows arbitrarily small angular tails. We establish these results in \Sec{sec:celestialsupport} and Secs.~SI and SVIII of the Supplemental Material~\cite{SM}.

Suppose we retain the entire celestial sphere. Can we at least restrict the conformal dimensions of the exchanged operators to a discrete set, as we are accustomed to doing in an ordinary CFT?

KP propose to deform the principal-series contour in $\Delta$ and identify the dimensions of the exchanged two-particle operators with the positions of the poles of the OPE kernel. We shall correct both the pole locations and the normalisation of the beta-function residues in their scalar example~\cite[Eqs.~(3.54)--(3.56)]{KP}.

For two massless scalars of dimensions $\Delta_i=1+\mathrm i\lambda_i$ put $\delta=\lambda_1-\lambda_2$. The scalar shadow has dimension $2-\Delta$, giving poles at
\begin{equation}\label{intropoles}
 \Delta=2+2k\pm\mathrm i\delta,\qquad k=0,1,\ldots,
\end{equation}
in agreement with the scalar block of Guevara~\cite{Guevara}. The first poles thus lie to the right of the principal-series contour. For $\delta\ne0$ the residue in $\Delta$ of the beta function printed by KP also requires a factor of two. We distinguish this correction from the normalisation of the complete OPE kernel in Sec.~SII~A of the Supplemental Material. At $\delta=0$ the scalar Plancherel density together with the explicit factor $1/(\Delta-1)$ cancels the first pole of the printed beta function.

Do the corrected residues suffice to recover the amplitude?

In \Sec{sec:residues} we construct a different family of two-particle packets for this purpose. At fixed invariant mass, incident directions and external conformal dimensions, these packets are real analytic and have finite energy moments of every order. Their celestial transforms vanish at every point of the sphere at all the dimensions in \Eq{intropoles}. As far as the residues are concerned, they are indistinguishable from the zero packet. Yet their reduced overlap with the incident pair is strictly positive. The entire answer remains on the displaced contour, however far we move it.

For smooth packets of compact momentum support we encounter a different difficulty. Whenever the overlap is nonzero the ordinary sum of residues diverges, even if we add the two residues at each level before summing. Suitable finite linear combinations nevertheless recover the overlap. How far can we relax compact support? Amongst the smooth probes of Sec.~SII~A of the Supplemental Material, require that the packet remain square integrable after multiplication by $\mathrm e^{c(H/M)^\alpha}$ for some $c>0$. At coincident external dimensions the least power $\alpha$ for which the residues determine the overlap is unity. At unequal dimensions it falls to $1/2$ if we retain the two residues separately, but remains unity if we add them (Theorem~\ref{iv:threshold}).

We may also retain every conformal dimension and attempt to replace the angular integral by descendants at the incident points. For two prescribed directions we shall construct a \emph{single} packet for which every integrated residue and all the descendants at both points give zero, whilst the reduced overlap is strictly positive for every pair of real incident Mellin parameters. Yet if we allow the beam axis to range over an arbitrarily small open cap and vary the difference of these parameters, the lowest residue alone determines the packet at fixed invariant mass.

\subsection{What can we learn about an operator by applying it to the vacuum?}\label{intro:vacuum}

Suppose we retain the entire continuous multiparticle spectrum. Would knowing the state created by a product of celestial operators suffice to determine its contribution to a higher-point function?

Let the incoming and outgoing representations have a common scattering vacuum. We identify the incoming and outgoing one-particle states corresponding to the same packet. Let $A_1$ create an incoming massless scalar and $B_3$ annihilate an outgoing scalar in a disjoint angular region.

Consider the two products $B_3A_1$ and $A_1B_3$. Can we distinguish them by applying them to the vacuum?

Clearly $A_1B_3\vac=0$, since $B_3$ annihilates the vacuum. What about the opposite ordering? Conservation of four-momentum forbids a single particle from being deflected in the scattering vacuum. Hence $B_3A_1\vac=0$ as well. For the same reasons their adjoints also annihilate the vacuum. Thus
\begin{equation}\label{introcommutator}
 \begin{aligned}
 B_3A_1\vac&=A_1B_3\vac=0,\\
 A_1^\dagger B_3^\dagger\vac&=B_3^\dagger A_1^\dagger\vac=0 .
 \end{aligned}
\end{equation}

Introduce now a second particle. The two particles can exchange momentum and emerge in different directions. Choose the two incoming and two outgoing packets in four disjoint angular regions. Writing $A_2$ and $B_4$ for the remaining creation and annihilation operators, compare
\begin{equation}\label{introorderings}
 \begin{aligned}
 &\bravac B_4(B_3A_1)A_2\vac,\\
 &\bravac B_4(A_1B_3)A_2\vac .
 \end{aligned}
\end{equation}
The first matrix element is the amplitude for the two particles to deflect into the prescribed angular regions. The second vanishes, since $B_3A_2\vac=0$. Consequently~\cite{CDJ},
\begin{equation}\label{intromixed}
 \bravac B_4B_3A_1A_2\vac
 =\bravac B_4[B_3,A_1]A_2\vac .
\end{equation}

Whenever deflection occurs with nonzero amplitude, we can therefore distinguish the two products between one-particle states, although neither their action nor that of their adjoints on the vacuum distinguishes them. No enlargement of the celestial spectrum can recover this distinction from their vacuum vectors.

Knowing the incoming and outgoing two-particle states would, of course, suffice. Their scalar product is the amplitude. It is the action of the \emph{mixed} product on the second particle which we cannot infer from its action on the vacuum.

In \Sec{sec:second} we establish \Eq{intromixed} as an identity between forms. For identical scalars we shall show that the matrix elements of the mixed commutator determine the entire two-particle scattering operator even if we require the angular supports of packets 1 and 3 to be disjoint, provided we leave packets 2 and 4 unrestricted (Proposition~\ref{prop:reconstruct}).

\subsection{What is required of crossing?}\label{intro:crossing}

Suppose we know every scattering amplitude. We have combined the two incoming particles, labelled 1 and 2, and the two outgoing particles, labelled 3 and 4. Can we describe the same amplitude by combining particles $(1,3)$ and $(2,4)$ instead?

KP envisage imposing the usual Euclidean crossing equations on celestial correlators~\cite[p.~44]{KP}. In radial quantisation we obtain a conformal block expansion by inserting a complete set of states between two pairs of operators. Which states could we insert in the present problem?

Keep the incoming and outgoing signs fixed. The pair $(1,2)$ carries the total incident four-momentum, whereas $(1,3)$ carries the momentum transferred in the collision. Since the particles are massless,
\begin{equation}\label{intropairings}
 \begin{aligned}
 (p_1+p_2)^2&= 2p_1\cdot p_2\ge0,\\
 (p_1-p_3)^2&=-2p_1\cdot p_3\le0.
 \end{aligned}
\end{equation}
Whenever particle 3 emerges in a direction different from that of particle 1, no physical state can carry the latter four-momentum.

The crossing equations alone prescribe neither the intermediate states nor the topology in which to perform the expansion. Let us dispense altogether with the requirement that the intermediate states carry physical four-momenta.

Let us now allow forward scattering. Even in the absence of interactions the incoming and outgoing wave packets may overlap. Subtract the identity from the two-particle scattering operator to remove this contribution. Can we assign a vector in some Hilbert space to each of the new pairs and recover the remaining amplitude by taking their scalar product?

For four individual packets the bound which would follow from Cauchy--Schwarz holds already by boundedness of the scattering operator. The difficulty arises upon superposition.

Let $S_{22}\ne I$ be the two-particle scattering operator. We assume that it commutes with spacetime translations and is a contraction, as it must be when obtained by compressing a unitary scattering operator to the two-particle channel. Other channels may remain open.

We shall prove that, with at most $n$ product wave packets in each new pair, we can make the magnitude of the rearranged pairing grow at least as $n^{1/3}$, whilst keeping both pairs normalised (Theorem~\ref{thm:realign}). The two assignments cannot both be linear and continuous in the Hilbert norms of the pairs. The exponent arises because the total four-momentum of two nonparallel massless particles has four independent components, whereas the momentum of either particle has only three.

Must the scattering amplitude itself be singular? Write $T=I-S_{22}$ and suppose its kernel has the form
\begin{equation}\label{introconservingkernel}
 \delta^{(4)}(p_1+p_2-p_3-p_4)\,\mathcal M ,
\end{equation}
with $\mathcal M$ locally bounded and no further distributional terms. On every compact hard momentum region away from collinear incidence the pairing of the normalised pairs then grows at most as $n^{1/3}$. If we keep the number of product packets in either pair fixed, we may superpose arbitrarily many in the other without losing boundedness (Proposition~\ref{prop:unequal}).

There is also a basis-independent answer. In the singular-value decomposition of each pair, replace square summability of the coefficients by summability of their $3/2$ powers. This is the largest common power for which the resulting norms bound the pairing on every such region (Proposition~\ref{prop:schatten}).

All four energies may stay bounded away from zero whilst the transferred three-momentum $\vec q=\vec p_1-\vec p_3$ becomes arbitrarily small. Since
\begin{equation}\label{introtransfer}
 \bigl||\vec p_1|-|\vec p_1-\vec q|\bigr|\le|\vec q|,
\end{equation}
the range of transferred energies shrinks to zero with $|\vec q|$. Their density can consequently grow as $1/|\vec q|$.

Precisely one derivative in the transferred three-momentum, shared between the two wavefunctions, restores continuity on all such regions (Theorem~\ref{thm:sharp}). Excluding \emph{exactly} forward scattering does not reduce this requirement. If the transfer is bounded away from zero, the original Hilbert norms suffice.

Return now to the four disjoint caps of \Eq{intromixed}. For fixed caps with disjoint closures and fixed energy bounds away from zero and infinity the rearrangement is bounded there for a locally bounded reduced amplitude. Yet the vacuum vectors still fail to distinguish $B_3A_1$ from $A_1B_3$.

Which matrix elements determine the celestial OPE? In which sense does its expansion converge? Both questions arise if we are to impose crossing. Our results leave open the possibility of a distributional expansion on an appropriate space of tests.

\subsection{Adding a second graviton}\label{intro:gravity}

In gravity we can ask quite directly what changes when we add the second particle. Suppose we have specified the gravitational field accompanying a single graviton. Can we add a second graviton without changing the supertranslation charge in a region of the celestial sphere containing neither momentum direction?

Let $\charge[f]$ be the full charge associated with the supertranslation $u\mapsto u+f(z,\bar z)$, where $f$ is a smooth real function on $\CS$. A massless particle of energy $E$ travelling along $\vec n$ contributes $Ef(\vec n)$ to this charge. Conservation of supertranslation charge~\cite{StromingerIR} permits a transition only between components of the incoming and outgoing states carrying the same full charge.

Consider two gravitons of energy $M/2$ travelling in opposite directions $\pm\vec m$ in their centre-of-momentum frame. Their contribution is
\begin{equation}\label{introbeams}
 \charge_{\mathrm{part}}[f]
 =\frac M2\bigl[f(\vec m)+f(-\vec m)\bigr].
\end{equation}

Can the two gravitons deflect? Take the incident beams along the third axis and let $\theta$ be the scattering angle. Whatever the value of $\theta$, the total four-momentum remains $(M,\vec0)$. Choose now $f(\vec n)=n_3^2$. We obtain
\begin{equation}\label{introangle}
 \charge_{\mathrm{part}}^{\mathrm{in}}[f]=M,\qquad
 \charge_{\mathrm{part}}^{\mathrm{out}}[f]=M\cos^2\theta .
\end{equation}
If the particles accounted for the full charge, conservation would require $\theta=0$ or $\pi$. We may interchange the two gravitons, but we cannot change the beam axis.

Gravitational memory, the permanent change in the asymptotic shear, can compensate for the change in the particle contributions~\cite{PSamp}. Suppose that the gravitons emerge along the first axis. The gravitational contribution to this charge must then increase by $M$. Conservation alone does not tell us how much the gravitational field contributed before the collision.

\emph{Can the gravitational field required for deflection be assigned to each graviton separately?}

Suppose that preparing a graviton together with its gravitational field preserves scalar products and commutes with translations and Lorentz transformations. Thus $p^\mu=E(1,\vec n)$ labels the total four-momentum of the prepared graviton, field included.

Under the regularity hypothesis of \Sec{deflection:one}, which allows the contribution from square-integrable memory, we shall show that the full supertranslation charge is confined to the graviton's direction of motion. A supertranslation by $tf$ consequently acts on its wavefunction according to
\begin{equation}\label{intro:phase}
 \psi_\lambda(p)\longmapsto
 \mathrm e^{\mathrm itEf(\vec n)}\psi_\lambda(p),
 \qquad \lambda=\pm2 .
\end{equation}

Does applying a supertranslation separately to each graviton before preparing the pair give the same state as applying it to the prepared pair?

We shall call the preparation \emph{independent} if it does. The pair then acquires the product of the two phases in \Eq{intro:phase}, giving
\begin{equation}\label{intro:sum}
 \charge[f]=E_1f(\vec n_1)+E_2f(\vec n_2).
\end{equation}
We have recovered \Eq{introbeams}, this time for the full supertranslation charge, gravitational field included. By \Eq{introangle}, two gravitons prepared independently on either side of the collision cannot deflect.

How many supertranslation charges need we conserve to arrive at this conclusion? In the centre-of-momentum frame,
\begin{equation}\label{intro:quadrupole}
 K_{ij}=\charge[n_i n_j]=M m_i m_j .
\end{equation}
The eigenspace of $K$ with eigenvalue $M$ determines the beam axis. Its trace is the total energy and its traceless part gives the five quadrupole charges. In any frame the four-momentum and these five charges determine both graviton momenta up to interchange whenever their directions differ (Theorem~\ref{thm:independent}).

We need not assume the complete product law. Choose incoming and outgoing packets with disjoint angular supports and a smooth $f$ equal to unity near both incident beams and zero near both outgoing beams.

The shift by $t(f-1)$ misses both incident beams, whilst the shift by $tf$ misses both outgoing beams. By \Eq{intro:phase}, each shift leaves the corresponding one-graviton wavefunctions unchanged. Does it also leave the two-graviton state vector unchanged, including its phase?

If both answers are affirmative for every $t$, a measurement of $\charge[f]$ gives the distribution of the total energy in the incoming packet and zero with certainty in the outgoing packet. For a bounded scattering map conserving this charge, the transition amplitude must therefore vanish if the incident packet has no zero-energy component (Theorem~\ref{thm:deflect}).

Thus a nonzero deflection amplitude requires, on at least one side of the collision, a supertranslation supported away from both beams which leaves either graviton separately unchanged and yet acts nontrivially on the pair. As in \Sec{intro:vacuum}, we must determine how a creation operator acts when another particle is already present.

The shift may still meet the beams of the other preparation.

Consider now a patch of sky traversed by neither the incoming nor the outgoing gravitons. For a shift supported in this patch the gravitational contributions must agree across the transition. Could both vanish?

A component carrying charge $q$ acquires the phase $\mathrm e^{\mathrm itq}$ under the shift by $tf$. In \Sec{sec:charge} we shall derive from Lorentz covariance that, for a normalised packet, the contributions from nonzero charges cancel in the overlap with its supertranslated image as $|t|\to\infty$. The limiting overlap gives the probability of measuring zero charge for $f$.

\emph{Could the full supertranslation charge depend on the pair only through its total four-momentum?}

We shall call such a charge \emph{collective}. In the centre-of-momentum frame the total four-momentum distinguishes no spatial direction. Since a constant shift of retarded time is a time translation, $\charge[1]=M$. Rotational invariance therefore gives
\begin{equation}\label{introcharge}
 \charge[f]=\frac M{4\pi}\int_{\CS}\dd\Omega\,f .
\end{equation}
Here we have specified the total four-momentum of the pair. A normalisable packet may superpose different total momenta even at fixed invariant mass. The collective charge associated with a given shift in the original frame can then vary from one momentum to another.

Equation~\eqref{introcharge} gives the familiar supermomentum of a massive particle at rest~\cite{BH}. Donnay and Herfray~\cite{DH} have proposed assigning to a dressed configuration the hard supermomentum associated with its total four-momentum. Ordinary four-momentum conservation would then suffice to conserve the full supermomentum.

Might we have arrived at \Eq{introcharge} simply by superposing all orientations of the beams?

Consider two gravitons of equal helicity in an $s$ wave. Averaging \Eq{introbeams} over the beam axis gives \Eq{introcharge} for the \emph{mean} charge. For the quadrupole $f(\vec n)=(3n_3^2-1)/2$, however, the variance of the particle contribution is $M^2/5$, whereas at the prescribed rest momentum the collective charge has zero variance.

We can distinguish these possibilities by measuring the angular momentum of the pair after a supertranslation. If the particles account for the full charge, the quadrupole shift introduces relative phases between the different orientations of the beams which we superposed to prepare the $s$ wave. Higher partial waves then appear. The collective charge leaves the pair in the $s$ wave.

In \Sec{sec:spin} we shall show how to determine the probability that a normalisable timelike packet carries a collective charge by measuring spin after applying a fixed quadrupole supertranslation of increasing strength (Theorem~\ref{thm:spincollective}).

\emph{Can we infer the assignment of Donnay and Herfray from Einstein's prediction for the deflection of two gravitons?}

Consider a closed two-graviton sector invariant under the Bondi--Metzner--Sachs (BMS) group, with the usual Bose-symmetric two-graviton Hilbert space and Poincar\'e action. We allow no additional state labels at fixed momenta and helicities. In particular, gravitational memory cannot distinguish states with otherwise identical labels.

At a prescribed invariant mass $M>0$, let the bounded scattering maps $S_G$ respect the incoming and outgoing BMS actions. We require the physical helicity amplitudes for elastic scattering through angles $0<\theta<\pi$ to agree with Einstein gravity to first order in Newton's constant $G$.

More precisely, in fixed helicity frames the kernel of
\begin{equation}\label{intro:einstein}
 A_G=\frac{S_G-I}{\mathrm iG}
\end{equation}
must converge distributionally on this angular domain to the coefficient of $G$ in the Einstein tree amplitude as $G\to0^+$. A tree calculation at fixed infrared regulator does not establish this limit once the regulator is removed.

First suppose that the full supertranslation charge and the unoriented beam axis can be measured simultaneously on both sides of the collision.

At a given axis the four helicity configurations allow at most four distinct charge profiles. Rotations about the axis cannot continuously permute a finite set of profiles. Each profile must therefore be invariant under these rotations. A charge common to two distinct axes would consequently be invariant under all rotations.

Thus a nonuniform charge would determine the beam axis. Conservation would exclude at least one linear combination of helicity states from contributing to deflection. In helicity frames transported by rotations, the excluded subspace is independent of the beam direction. The restriction therefore survives angular smearing.

Yet the Einstein helicity matrix has full rank at generic scattering angles~\cite{Blas} and remains invertible upon smearing with a suitable angular weight.

In \Sec{einstein:axis} we shall prove that agreement with suitably smeared Einstein helicity amplitudes forces \Eq{introcharge} on the entire sector (Theorem~\ref{thm:axis}). The incoming and outgoing BMS actions may differ and may depend on $G$. Five fixed complex-linear measurements suffice. For unitary scattering maps tending to the identity in operator norm, four are necessary and sufficient in general.

What if a supertranslation can change the relative momentum of the gravitons and thereby mix different beam axes?

Fix both BMS actions as $G$ varies, still allowing them to differ. Agreement with Einstein gravity at nonzero deflection angles then forces the collective charge on every state of odd angular momentum, but need not determine the charge even in the $s$ wave (Theorem~\ref{thm:distinct}).

Every angular test of compact support in $0<\theta<\pi$ omits a neighbourhood of the forward and exchange directions. How much more must we know about arbitrarily small deflections?

It suffices that, along a single sequence $G_n\downarrow0$, the amplitudes obtained by smearing $A_{G_n}$ with each smooth angular test vanishing with all its derivatives at coincident axes remain bounded (Theorem~\ref{thm:forward}). We need not prescribe the limiting amplitudes on such tests.

We may, for instance, suppress small deflections by any fixed positive integral power of $\sin^2\theta$ and require agreement with Einstein gravity on all smooth tests after this suppression. Yet if we use $\exp(-1/\sin^2\theta)$ instead, even agreement with all angular derivatives can leave two complete towers of even spins carrying nonuniform charge (Appendix~\ref{rigidity:forward}).

Although we require agreement with Einstein gravity only to first order in $G$, the restriction on the supertranslation charge is exact. Under the hypotheses of Theorem~\ref{thm:axis} or Theorem~\ref{thm:forward}, at the prescribed $M>0$ and for all sufficiently small $G>0$, the incoming and outgoing pairs both satisfy \Eq{introcharge} with probability one.

Return to the two gravitons approaching one another along the third axis and emerging along the first. For our original choice $f(\vec n)=n_3^2$,
\begin{equation}\label{intro:third}
 \charge[n_3^2]=\frac M{4\pi}\int_{\CS}\dd\Omega\,n_3^2
 =\frac M3 .
\end{equation}
As we concentrate the packets about the prescribed beam directions, the particle contributions tend to $M$ and zero, respectively. If the beams describe observed gravitons, the gravitational field would therefore have to contribute $-2M/3$ before the collision and $M/3$ afterwards in this limit. The former is a signed contribution to the charge and implies no negative flux of gravitational energy.

Conservation alone gave us the difference between the gravitational contributions. Agreement with Einstein's deflection amplitude tells us how much the field would have to contribute on each side.

Return now to our patch of sky. For every smooth nonzero $f\ge0$ supported there, both particle contributions vanish. Equation~\eqref{introcharge}, however, gives a strictly positive charge even before the collision.

If the charge of a single graviton is confined to its ray, preparing the second graviton must already have changed the charge in this patch. The subsequent scattering conserves it.

\emph{Can a physical gravitational field supply the required charge?}

For two gravitons travelling along $\pm\vec m$, the gravitational field must supply the difference
\begin{equation}\label{intro:remainder}
 \charge-\charge_{\mathrm{part}}
 =\frac M{4\pi}\,\dd\Omega
 -\frac M2\bigl(\delta_{\vec m}+\delta_{-\vec m}\bigr),
\end{equation}
where $\delta_{\vec m}[f]=f(\vec m)$. This difference leaves the four-momentum unchanged and can be expressed as the double divergence of a square-integrable gravitational memory tensor~\cite[Sec.~SV]{SM}.

Does a solution of this angular equation describe a state which we can prepare?

Suppose that we observe a graviton of frequency $\omega>0$ travelling along $\vec n$. Denoting by $r$ the supertranslation charge of all remaining degrees of freedom, including the other gravitons and the gravitational memory, we have
\begin{equation}\label{intro:observed}
 \charge=r+\omega\delta_{\vec n}.
\end{equation}

In \Sec{away:radiative} we derive this decomposition in the full Hilbert space assuming that the Hamiltonian is bounded below and that, in every finite frequency interval bounded away from zero, the physical radiative field obeys the canonical Weyl relations, each mode acquiring the phase prescribed by the shift of retarded time along its generator. We leave the low-frequency representation unrestricted.

Could entanglement with the gravitational field arrange precisely the cancellation required by \Eq{intro:remainder}?

A collective charge associated with a timelike four-mo\-men\-tum is smooth on the celestial sphere. Fix $r$. If two distinct directions $\vec n$ and $\vec n'$ of the observed graviton both gave smooth full charges, their difference
\begin{equation}\label{intro:pointdifference}
 \omega\delta_{\vec n}-\omega'\delta_{\vec n'}
\end{equation}
would also be smooth. This is impossible.

At most one direction permits the required cancellation. Suppose that we observe $n\geq1$ gravitons in the frequency interval. Specify the momenta of $n-1$ of them and the supertranslation charge carried by all degrees of freedom other than these $n$ gravitons. These data determine $r$ in \Eq{intro:observed}.

For a normalisable packet the direction of the remaining graviton still has a probability density with respect to solid angle. Conditioning on invariant mass gives these conclusions at almost every mass. At a separately prescribed mass we require the measurements to obey \Eq{intro:observed}, to agree on nested frequency intervals and to satisfy the phase-space density hypothesis of \Sec{away:radiative}.

The exceptional direction consequently has probability zero. Thus the probability of observing a graviton of strictly positive frequency and finding a collective charge in a normalisable timelike packet is zero (Theorem~\ref{thm:radiative}).

The supertranslation charge required by the Einstein limit under the hypotheses of Theorem~\ref{thm:axis} or Theorem~\ref{thm:forward} is therefore incompatible with the interpretation of the pair as two observed radiative gravitons.

Suppose now that gravitational memory distinguishes states of the same momenta and helicities. The argument requiring the collective charge need no longer apply. Could a noncollective charge permit deflection?

In a closed bosonic BMS-invariant sector at the prescribed mass, retaining the radiative and phase-space hypotheses of \Sec{away:radiative}, we shall prove that if even one integer spin occurs with finite multiplicity, two observed gravitons must themselves account for the full supertranslation charge almost surely (Theorem~\ref{thm:multiplicity}).

We have recovered \Eq{intro:sum} without assuming independent preparation. The four-momentum and quadrupole of the charge once again determine both observed momenta up to interchange.

Suppose that two gravitons are observed with certainty on either side of the collision, their beam axes confined to disjoint sets. Under these radiative hypotheses, for the deflection amplitude to be nonzero, at least one of the two sectors must consequently contain infinitely many independent copies of every integer spin.

Even with these additional states, the probability distributions of the full supertranslation charge must overlap for the deflection amplitude to be nonzero. Indeed, if a measurement of the full charge could distinguish the incoming from the outgoing preparation with certainty, conservation would forbid the transition (\Sec{away:overlap}).

In \Sec{away:spin} we return to normalisable packets in the full radiative representation, without fixing the invariant mass. We shall show that, if finitely many observed gravitons exhaust the total energy, a contribution from square-integrable gravitational memory alone cannot supply the required overlap. Whether a physical gravitational field can do so through a more singular contribution to the supertranslation charge remains open.

\section{Locality along the null generators of \texorpdfstring{$\Scri^+$}{future null infinity}}\label{sec:locality}
Consider two free massless scalars travelling in different directions. Each of their creation operators satisfies vacuum locality along the null generators of $\Scri^+$. Can the intermediate primaries in their celestial OPE inherit this property?

Recall that in the centre-of-momentum frame the scalar harmonic of \Eq{harmonic} is unity everywhere on the celestial sphere. Neither direction of flight can be inferred from the celestial position of the intermediate primary.

Since the vacuum carries no four-momentum, an operator which prepares the pair must transfer timelike four-momentum to the vacuum. Let us therefore determine which four-momenta a celestial primary satisfying vacuum locality can transfer to the vacuum.

\subsection{Vacuum locality}\label{sec:vaclocal}

Let $\vac$ be an invariant vacuum in a strongly continuous unitary representation of the Poincar\'e group or its double cover. Denote the generators of spacetime translations by $P^\mu$ and their joint spectral measure by $E_P$. For a normalised state $\ket{\psi}$, the probability that a measurement of the four-momentum gives a value in a Borel set $B$ is
\begin{equation}\label{momentumprob}
 \PP_\psi(P\in B)=\bra{\psi}E_P(B)\ket{\psi}=\|E_P(B)\ket{\psi}\|^2 .
\end{equation}
We call the support of this measure the \emph{spectral support} of the state. We assume the spectrum condition
\begin{equation}\label{spectrum}
 \supp E_P\subseteq\overline V_+
 =\{p^\mu:p^\mu p_\mu\ge0,\ p^0\ge0\}.
\end{equation}
An observer with future-directed unit timelike worldvector $t^\mu$ measures the energy $H=t_\mu P^\mu$, or simply $P^0$ in the observer's frame.

Consider a family of celestial primaries of fixed spin $J$ and dimensions $\Delta=s+\mathrm i\lambda$, with $s\in\R$ fixed and $\lambda\in\R$. Let $g\in\mathrm{SL}(2,\C)$ have rows $(a,b)$ and $(c,d)$, and put $z'=g\cdot z=(az+b)/(cz+d)$. In a local spin frame we use the convention of KP~\cite[Eq.~(3.24)]{KP} for the vacuum vectors,
\begin{equation}\label{primarylaw}
\begin{aligned}
 U(g)\mathcal O_{\Delta,J}(z,\bar z)\vac
 &=\mathcal J_{\Delta,J}(g,z)\mathcal O_{\Delta,J}(z',\bar z')\vac,\\
 \mathcal J_{\Delta,J}(g,z)
 &=|D|^{-2\Delta}\left(\frac{D}{|D|}\right)^{-2J},
 \quad D=cz+d .
\end{aligned}
\end{equation}
Here $2J$ is integral. We understand the first equality distributionally and require no transformation law on excited states.

A primary of sharp conformal dimension and celestial position need not create a normalisable state. For $\varphi\in C_c^\infty(\R\times\C;\C)$ put
\begin{equation}\label{smearing}
\mathcal O[\varphi]
=\int_{\R}\dd\lambda
\int_{\C}\dd^2z\,
\varphi(\lambda,z,\bar z)
\mathcal O_{s+\mathrm i\lambda,J}(z,\bar z),
\end{equation}
where $\dd^2z=\dd\operatorname{Re}z\,\dd\operatorname{Im}z$. We assume that $\mathcal O[\varphi]\vac$ exists and depends continuously and linearly on $\varphi$.

How much freedom have we in choosing the real part of the conformal dimension?

\begin{proposition}[The principal series]\label{prop:principal}
Under the preceding hypotheses, if $s\ne1$, then
\begin{equation}\label{offprincipal}
(1-E_P(\{0\}))\mathcal O[\varphi]\vac=0
\end{equation}
for every test $\varphi$.
\end{proposition}

Indeed the quadratic Lorentz Casimir has eigenvalue
\begin{equation}\label{primarycasimir}
\begin{aligned}
c(\lambda)&=\Delta(\Delta-2)+J^2\\
&=(s-1)^2-\lambda^2+J^2-1
+2\mathrm i(s-1)\lambda .
\end{aligned}
\end{equation}
For $s\ne1$ this eigenvalue is nonreal except at $\lambda=0$. Symmetry of the Casimir then confines the vacuum distribution in $\lambda$ to this exceptional value and requires every smeared vacuum vector to have Casimir eigenvalue $c(0)$. Yet the subspace orthogonal to the zero-momentum sector contains no normalisable eigenvector of the Lorentz Casimir. We give the proof, including the continuous-spin case, in the Supplemental Material~\cite[Sec.~SI~G]{SM}.

In particular, even on the principal series, angular smearing alone at sharp conformal dimension cannot define a continuous vacuum map into the Hilbert space with a nonzero positive-energy component.

The choice of tests matters. A free massless scalar packet with energies confined to a compact interval away from zero admits Mellin inversion on other vertical contours if we allow suitable analytic smearings in the conformal dimension. Proposition~\ref{prop:principal} requires continuity on the full test space of \Eq{smearing}.

We have so far made no assumption of locality.

Henceforth put $\Delta=1+\mathrm i\lambda$ and assume that $\mathcal O[\varphi]^\dagger\vac$ also exists and depends continuously on $\varphi$.

The \emph{celestial support} $\supp_{\CS}\varphi$ is the projection of $\supp\varphi$ onto the celestial sphere. Although the primary carries no retarded-time coordinate, conjugating it by $\mathrm e^{\mathrm i\tau H}$ translates it in time. In the observer's Bondi frame this shifts $u$ by $\tau$ along each generator. Two disjoint families of generators remain disjoint however far we translate one insertion relative to the other.

\begin{definition}\label{def:locality}
A celestial primary $\mathcal O$ satisfies \emph{vacuum locality along the null generators of $\Scri^+$} if
\begin{equation}
 \bravac\bigl[\mathcal O[\chi]^\dagger,\mathrm{e}^{\mathrm{i}\tau H}\mathcal O[\varphi]\mathrm{e}^{-\mathrm{i}\tau H}\bigr]\vac=0
 \label{local}
\end{equation}
for every pair of tests with disjoint celestial supports and every $\tau\in\R$.
\end{definition}

The two orderings are scalar products of smeared states. We impose no condition on matrix elements of the commutator between excited states. A Euclidean celestial OPE alone does not imply \Eq{local}.

Why allow arbitrary relative time translations? Even for a massive scalar we can choose an orthogonal basis of Lorentz harmonics in which packets supported in disjoint celestial caps are orthogonal at equal time~\cite[Sec.~SI~E]{SM}. By varying the relative time we can determine whether this orthogonality survives a measurement of the energy.

\subsection{Momentum support}

The Mellin transform of a massless particle superposes energies along a single null ray. Suppose now that we know nothing about the particle content of $\mathcal O[\varphi]\vac$. What restriction does vacuum locality place on its four-momentum?

\begin{theorem}[Momentum support]\label{thm:support}
Suppose that the spectrum condition holds and that the Lorentz principal-series primary $\mathcal O$ satisfies the regularity assumptions of \Sec{sec:vaclocal} and vacuum locality (Definition~\ref{def:locality}). For every test $\varphi$, each nonzero four-momentum in the spectral support of $\mathcal O[\varphi]\vac$ has the form
\begin{equation}\label{nullray}
 p^\mu=E q^\mu(z,\bar z),\qquad E>0,
\end{equation}
with $(z,\bar z)\in\supp_{\CS}\varphi$. In particular,
\begin{equation}
 E_{P^\mu P_\mu>0}\mathcal O[\varphi]\vac=0 .
 \label{ray}
\end{equation}
It suffices to impose \Eq{local} for all relative time translations and all tests supported respectively in any one prescribed pair of nonempty disjoint open caps.
\end{theorem}

Thus every nonzero four-momentum of a state prepared by smearing the primary inside a cap must be null and point into that cap. We made no assumption that the primary creates a one-particle state.

\begin{proof}
Fix two such caps and take $\chi,\varphi$ supported respectively inside them. Translate $\mathcal O[\varphi]$ by $\tau$, keeping $\mathcal O[\chi]^\dagger$ fixed. Invariance of the vacuum under time translations gives
\begin{equation}\label{orders}
\begin{aligned}
&\bravac\mathcal O[\chi]^\dagger
\mathrm e^{\mathrm i\tau H}\mathcal O[\varphi]\vac\\
&\qquad=
\bravac\mathcal O[\varphi]
\mathrm e^{-\mathrm i\tau H}\mathcal O[\chi]^\dagger\vac .
\end{aligned}
\end{equation}
To see which frequencies occur in the two orderings, insert the spectral resolution
\begin{equation}\label{energyresolution}
 \mathrm{e}^{\pm \mathrm{i}\tau H}=\int_{[0,\infty)}\dd E_H(E)\,\mathrm{e}^{\pm \mathrm{i}\tau E}.
\end{equation}
Writing the phase as $\mathrm e^{\mathrm i\tau\omega}$, an intermediate state of energy $E$ contributes at $\omega=E\geq0$ on the left and at $\omega=-E\leq0$ on the right.

Each side is the Fourier transform of a finite complex measure. Equality for all $\tau$ implies equality of the measures. Only zero belongs to both half-lines. Hence, for every interval $I\subset(0,\infty)$,
\begin{equation}\label{energyorthogonal}
 \bravac\mathcal O[\chi]^\dagger E_H(I)\mathcal O[\varphi]\vac=0 .
\end{equation}
The projected states are orthogonal however narrow the interval of positive energies.

Can we also restrict their three-momenta? An observer moving relative to us measures a different linear combination of the four components of the momentum.

By the spectrum condition only the origin can contribute at zero energy. Remove this contribution by putting
\begin{equation}\label{zeroremoved}
 \ket{\Psi_\varphi}=T\varphi=(1-E_P(\{0\}))\mathcal O[\varphi]\vac .
\end{equation}
Sufficiently small common boosts keep the compact supports of both tests inside their respective caps. Applying \Eq{energyorthogonal} to the transformed tests and using Lorentz covariance, we may replace $H$ by $b_\mu P^\mu$ for $b^\mu$ in an open cone of future-directed timelike worldvectors, allowing also a positive rescaling of the energy.

Weighting the energy by a decaying exponential requires no finite energy moments and gives
\begin{equation}\label{laplace}
\begin{aligned}
 &\bra{\Psi_\chi}\mathrm{e}^{-b_\mu P^\mu}\ket{\Psi_\varphi}\\
 &\quad=\int_{\overline V_+}\bra{\Psi_\chi}\dd E_P(p)\ket{\Psi_\varphi}\,
 \mathrm{e}^{-b_\mu p^\mu}=0 .
\end{aligned}
\end{equation}
The Laplace transform of a finite complex measure supported in $\overline V_+$ is determined by its values on any such open cone (Appendix~\ref{rayproof}). Thus, for every Borel set $B$,
\begin{equation}\label{diag}
 \bra{\Psi_\chi}E_P(B)\ket{\Psi_\varphi}=0 .
\end{equation}
A M\"obius transformation can carry any two distinct celestial points, together with sufficiently small neighbourhoods, into the respective caps. Since $B$ is arbitrary, Lorentz covariance transports \Eq{diag} to these neighbourhoods. A partition of unity gives the same identity for all tests with disjoint celestial supports.

\subsection{The momentum associated with a celestial point}

Equation~\eqref{diag} tells us that contributions from disjoint celestial regions do not interfere in a measurement of four-momentum. Their momentum distributions could nevertheless coincide. Two particles of different species and equal mass, prepared with identical momentum wave functions, would also remain orthogonal after restriction to any momentum region.

We have yet to establish that the celestial position of the insertion determines the direction of the momentum.

Fix the smearing in $\lambda$ and prepare normalised packets in progressively smaller caps about $z$. Which four-momenta can we find as the cap shrinks to that point?

We must first determine how the norm depends on the angular smearing. Taking $B=\overline V_+$ in \Eq{diag} confines the distributional kernel of $\langle\Psi_\chi\ket{\Psi_\varphi}$ to $z=z'$. This alone does not tell us whether the squared norm of an angular test $f$ involves $|f|^2$ or, for instance, $|\nabla f|^2$. Both give vanishing cross terms for disjoint supports.

Invariance under $z\mapsto z+c$ makes the coefficients of the angular delta distribution and its derivatives independent of the common angular coordinate. Under a dilation $z\mapsto az$, $a>0$, the test becomes
\begin{equation}\label{testdilation}
 a^{-1+\mathrm{i}\lambda}\varphi(\lambda,z/a,\bar z/a).
\end{equation}
In the scalar product the two factors of $a^{-1}$ cancel the area factor $a^2$. Each derivative brings a further $a^{-1}$. A term with $k$ derivatives therefore acquires the factor $a^{-k+\mathrm i(\lambda'-\lambda)}$.

Invariance under all dilations excludes $k>0$. For $k=0$ the remaining phase requires $\lambda=\lambda'$ and excludes derivatives of the delta distribution in $\lambda'-\lambda$.

Positivity leaves a positive measure $\sigma$ in the principal-series parameter (Appendix~\ref{rayproof}). Suppressing $\bar z$ in the tests, we obtain
\begin{equation}\label{angularnorm}
 \langle\Psi_\chi\vert\Psi_\varphi\rangle
 =\int_{\C}\dd^2z\int_{\R}\dd\sigma(\lambda)\,
 \overline{\chi(\lambda,z)}\varphi(\lambda,z).
\end{equation}
If $\sigma=0$, only zero four-momentum occurs and we are done. Otherwise take $\varphi(\lambda,z)=h(\lambda)f(z)$, with $h\in C_c^\infty(\R)$ of unit norm in $L^2(\dd\sigma)$. Equation~\eqref{angularnorm} extends $T$ by continuity to the corresponding $L^2$ space (Appendix~\ref{rayproof}). Then $\|\Psi_{hf}\|^2=\int_{\C}\dd^2z\,|f(z)|^2$.

How much of this norm remains when we restrict the four-momentum to $B$?

Since contributions from disjoint angular regions remain orthogonal after the projection, Appendix~\ref{rayproof} shows that
\begin{equation}\label{conditional}
 \|E_P(B)\ket{\Psi_{hf}}\|^2
 =\int_{\C}\dd^2z\,|f(z)|^2\mu_{h,z}(B),
\end{equation}
where $\mu_{h,z}$ is a probability measure in four-momentum. For normalised $f$ we thus average the conditional probabilities $\mu_{h,z}(B)$ over the angular profile of the preparation.

This decomposition, called \emph{disintegration} in measure theory, determines the conditional measures only for almost every $z$. Appendix~\ref{rayproof} constructs a Lorentz-covariant representative for which averages of continuous momentum observables vanishing at infinity vary continuously with $z$. We can therefore recover these averages at a specified point by shrinking the cap about it.

Consider now the Lorentz transformations which leave both the celestial point and the Mellin profile unchanged. The conditional momentum distribution must be invariant under them.

Choose $z=0$, where $q^\mu=(1,\vec e_3)$. The null rotations fixing this worldvector act by
\begin{equation}\label{nullmobius}
 z\longmapsto\frac{z}{1+cz},\qquad c\in\C .
\end{equation}
They fix the origin and have unit derivative there. The multiplier in \Eq{primarylaw} is unity at the origin for every $\lambda,J$, leaving the profile $h$ unchanged.

What would a null rotation do to our scalar pair?

Put $p^\pm=p^0\pm p^3$ and $\vec p_\perp=(p^1,p^2)$. In momentum space the same transformations give
\begin{equation}\label{nullmom}
 p^-\mapsto p^-,\qquad
 \vec p_\perp\mapsto\vec p_\perp+\vec a\,p^-,
 \quad\vec a\in\R^2 .
\end{equation}
For a pair initially at rest, $p^\mu=(M,\vec0)$, we obtain
\begin{equation}\label{nullrest}
\vec p_\perp^{\,\prime}=M\vec a,
\qquad
p^{\prime0}=M\left(1+\frac{|\vec a|^2}{2}\right).
\end{equation}
Whilst the celestial point remains fixed, the pair can acquire arbitrarily large transverse momentum.

On $p^->0$ the ratios $\vec p_\perp/p^-$ undergo arbitrary translations. Their distribution would give a finite translation-invariant measure on the plane. Every bounded disc has infinitely many disjoint translates and must have zero measure. Countably many such discs cover the plane.

The spectrum condition gives $p^-\geq0$, so we are left with $p^-=0$. But then
\begin{equation}\label{nullcone}
 0\le p^\mu p_\mu=p^+p^--|\vec p_\perp|^2=-|\vec p_\perp|^2 .
\end{equation}
Thus $\vec p_\perp=0$ and $p^0=p^3$. Apart from the origin, only the ray $p^\mu=E(1,\vec e_3)$, $E>0$, remains.

Rotating back gives the corresponding ray at every celestial point, for every profile $h$. The general form of \Eq{conditional} in Appendix~\ref{rayproof} confines the momentum measure to the rays through $\supp_{\CS}\varphi$ and the origin. Their union is closed since the celestial support is compact. Restoring the zero-momentum component proves Theorem~\ref{thm:support}.
\end{proof}

Suppose now that a primary satisfying our covariance and regularity assumptions transfers timelike four-momentum to the vacuum with nonzero probability. Prescribe \emph{any two nonempty disjoint open caps}, however small and however widely separated. By Theorem~\ref{thm:support} we can find smearings in the respective caps and a relative time translation for which interchanging the primary and its adjoint changes the vacuum two-point function.

The violation of vacuum locality cannot be confined to a neighbourhood of coincident celestial points.

\emph{Energy support.}---A boost along a null ray rescales its energy. At $z=0$ the boost inducing $z\mapsto\mathrm e^t z$ sends $E$ to $\mathrm e^{-t}E$ and multiplies the Mellin profile by $\mathrm e^{\mathrm i t\lambda}$.

In the Supplemental Material~\cite[Sec.~SI~H]{SM} we use this covariance to prove that $\dd\sigma(\lambda)=\rho(\lambda)\dd\lambda$. We also show that a Fourier frequency $\xi$ in the distribution of logarithmic energy couples Mellin parameters differing by $\xi$. Thus, if the Mellin support of $\varphi$ lies in an interval of length $L$, the characteristic function of $\log(H/E_*)$ in the normalised state $\ket{\Psi_\varphi}/\|\Psi_\varphi\|$ vanishes outside $[-L,L]$. Here $E_*>0$ is an arbitrary reference energy and $\Psi_\varphi\ne0$.

The logarithmic energy distribution therefore has a real analytic density. Every open interval of positive energies has nonzero probability. Yet, writing $\mu_H$ for the energy distribution of this state,
\begin{equation}\label{logmoments}
\int_{(0,\infty)}\dd\mu_H(E)\,E^\alpha
=\infty,\qquad
\alpha\in\R\setminus\{0\}.
\end{equation}
Indeed a finite moment would extend the characteristic function holomorphically into a strip on one side of the real axis. By Schwarz reflection, its vanishing on an open boundary interval would force it to vanish identically, contrary to normalisation.

Thus, whenever the positive-energy component is nonzero, compact smearing in the principal-series parameter gives a normalisable state of infinite mean energy.

\emph{How many conformal dimensions can we omit?}---The divergence of the energy moments does not require compact support in the principal-series parameter.

We may now allow arbitrary normalisable preparations in the completion of \Eq{celisometry}, including profiles of unbounded support in the principal-series parameter. Only the vacuum preparation map $T$ has been extended in this way.

Write $\dd\sigma(\lambda)=\rho(\lambda)\dd\lambda$. Suppose that $T\varphi\ne0$ and that
\begin{equation}\label{ray:omitted}
 \int_{\C}\dd^2z\,\rho(\lambda)|\varphi(\lambda,z)|^2=0
\end{equation}
on a set of $\lambda$'s of positive Lebesgue measure.

In the normalised state $T\varphi/\|T\varphi\|$ let $T_\pm(R)$ denote the probabilities of finding, respectively, $H>E_*\mathrm e^R$ and $0<H<E_*\mathrm e^{-R}$. We show in the Supplemental Material~\cite[Sec.~SI~H]{SM} that
\begin{equation}\label{ray:tail}
 \int_1^\infty\dd R\,\frac1{R^2}\log\frac1{T_\pm(R)}<\infty .
\end{equation}
In particular, for every $\alpha>0$,
\begin{equation}\label{ray:slow}
 \lim_{R\to\infty}\mathrm e^{\alpha R}T_\pm(R)=\infty .
\end{equation}
Thus the probability of finding the energy above $\Lambda$ decreases more slowly than every inverse power of $\Lambda$. The corresponding assertion holds at arbitrarily small positive energies.

Even allowing an unbounded range of conformal dimensions, omitting a set of principal-series parameters of positive measure forces every nonzero real moment of the energy to diverge.

\subsection{The two-particle contribution to the celestial OPE}

Let us return to our two free massless scalars. Smear their creation operators with nonzero tests supported in disjoint celestial caps and put $A_i=\mathcal O_i[\varphi_i]$.

In the product $A_1A_2\vac$, the operator $A_1$ acts on a state in which a particle is already present. Each intermediate primary in the celestial OPE acts directly on the vacuum.

Theorem~\ref{thm:support} restricts the four-momentum transferred in the latter operation. It places no corresponding restriction on the action of $A_1$ on $A_2\vac$.

Can a superposition of the intermediate states nevertheless reproduce our pair?

For two particles present in the same final state we add their four-momenta. In forming a superposition we add the \emph{amplitudes} for reaching a given final state. Consider, for instance, a massless one-particle packet of bounded energy whose momentum density is invariant under $\vec p\mapsto-\vec p$. Its expectation value of the four-momentum is timelike,
\begin{equation}\label{expectation}
\langle P^\mu\rangle=(\langle H\rangle,\vec0),
\qquad
\langle P^\mu P_\mu\rangle=0 .
\end{equation}
A measurement of its invariant mass still gives zero with certainty.

\begin{proposition}[Superpositions of single insertions]\label{prop:overlap}\leavevmode\\*
Let $E_{P^\mu P_\mu>0}\ket{\psi}=\ket{\psi}$. Every finite superposition of states created from the vacuum by primaries satisfying Theorem~\ref{thm:support} is orthogonal to $\ket{\psi}$. This remains true for limits of finite sums, even if we require only the overlap to converge.
\end{proposition}

\begin{proof}
Since $E_{P^\mu P_\mu>0}\ket{\psi}=\ket{\psi}$, \Eq{ray} gives
\begin{equation}\label{kporthogonal}
 \bra{\psi}\mathcal O_a[\varphi_a]\vac
 =\bra{\psi}E_{P^\mu P_\mu>0}\mathcal O_a[\varphi_a]\vac=0
\end{equation}
for each insertion. Hence the overlap vanishes also in the limit.
\end{proof}

In fact, if $\mathcal L$ denotes the closed linear span of these states, orthogonality gives
\begin{equation}\label{bestnorm}
\inf_{v\in\mathcal L}\|\psi-v\|=\|\psi\|.
\end{equation}
The best approximation in norm is the zero vector.

For two free identical massless scalars write $A_i=a^\dagger(u_i)$. We obtain the one-particle wave function $u_i$ by superposing the Mellin modes at fixed direction with weights $\varphi_i(\lambda,z,\bar z)$. A time translation multiplies $u_i$ by $\mathrm e^{\mathrm i\tau E}$. Thus the two packets remain orthogonal after an arbitrary relative time translation, giving vacuum locality for the individual creation operators~\cite[Sec.~SI~F]{SM}.

For $\ket{\Phi}=A_1A_2\vac$ the canonical commutation relations give
\begin{equation}\label{freepair}
 \|\Phi\|^2=\|u_1\|^2\|u_2\|^2+
 |\langle u_1\vert u_2\rangle|^2=\|u_1\|^2\|u_2\|^2>0 .
\end{equation}
Since the particles travel in distinct directions, their total four-momentum is timelike with probability one. We could already take $\ket{\psi}=\ket{\Phi}$ in Proposition~\ref{prop:overlap}.

Does the obstruction persist if we exclude arbitrarily small and arbitrarily large invariant masses?

\begin{proposition}[Creation of a two-particle state]\label{prop:pair}
Let $\Pi_I$ project orthogonally onto the two-scalar subspace of invariant masses in $I=[M_-,M_+]$, with $0<M_-<M_+$. For the free packets above,
\begin{equation}\label{pairpacket}
\begin{aligned}
\ket{\psi}&=\Pi_I A_1A_2\vac\ne0,\\
\bra{\psi}A_1A_2\vac
&=\langle\psi\vert\psi\rangle>0
\end{aligned}
\end{equation}
for every such interval $I$. We may further restrict the packet to $H\leq\Lambda$ for sufficiently large finite $\Lambda$.

More generally, if the product creates a normalisable state with a nonzero component in the usual Hilbert space of two massless scalars, the conclusion holds for at least one such interval.
\end{proposition}

\begin{proof}
At fixed direction the energy dependence of each Mellin mode in $u_i$ is $E^{-1}(E/E_*)^{\mathrm i\lambda}$. Thus $E u_i$ is a Fourier integral in $\log(E/E_*)$. Compact support in $\lambda$ makes this integral entire. Wherever the Mellin profile is nonzero, Fourier inversion ensures that the integral does not vanish identically. Its real zeros are therefore isolated.

Thus for almost every pair of directions carrying angular probability the joint energy density is positive almost everywhere in $E_1,E_2>0$. The disjoint caps exclude interference between the two assignments of the particles to the caps.

At any two distinct directions, \Eq{mass} gives
\begin{equation}\label{pairangle}
M=2\sqrt{E_1E_2}\sin\frac{\theta_{12}}2 ,
\end{equation}
where $\theta_{12}$ is the angle between the momenta. Every open interval of positive invariant masses is attained on an open set of energies.

In the general case only collinear momenta give $M=0$, and these form a set of measure zero. A countable family of finite intervals bounded away from zero covers $M>0$. The two-scalar component must have nonzero norm in at least one of them.

In either case leave $\ket{\psi}=\Pi_I\ket{\Phi}$ unnormalised. Then
\begin{equation}\label{pairoverlap}
 \bra{\psi}A_1A_2\vac
 =\bra{\Phi}\Pi_I\ket{\Phi}
 =\|\Pi_I\ket{\Phi}\|^2>0 .
\end{equation}
Finally the energy projections commute with $\Pi_I$ and tend strongly to the identity as the cut-off tends to infinity.
\end{proof}

For the free packets let $c_*$ be the essential supremum of $\sin(\theta_{12}/2)$ with respect to the angular distribution of the pair. The precise energy threshold is
\begin{equation}\label{pairthreshold}
\mathbf1_{[0,\Lambda]}(H)\Pi_I\ket{\Phi}\ne0
\quad\Longleftrightarrow\quad
\Lambda c_*>M_- .
\end{equation}
Indeed $M\leq c_*(E_1+E_2)$, with equality requiring $E_1=E_2$, a set of measure zero. Conversely, strict inequality leaves a set of directions of positive probability for which an open set of nearly equal energies satisfies both restrictions.

In the further projected packet $\mathbf1_{[0,\Lambda]}(H)\Pi_I\ket{\Phi}$, both particle energies are bounded above and away from zero. We derive their sharp bounds in the Supplemental Material~\cite[Sec.~SI~F]{SM}. We have imposed no finite energy moment on the original Mellin smearings.

We can now test the celestial OPE of KP in a single matrix element.

Let $M,j$ denote the invariant mass and total angular momentum of the pair in its centre-of-momentum frame. The subsequent Lorentz decomposition introduces the conformal dimension $\Delta=1+\mathrm i\lambda$ and celestial spin $J$. Writing $R=(M,j;\Delta,J)$, we use the measure
\begin{equation}\label{kpformal}
\begin{aligned}
\int\dd R
={}&\sum_{j\in\mathcal J}\sum_{J=-j}^{j}
\int_0^\infty\dd M\,\frac{M^3}{8}\\
&\times\int_{\R}\dd\lambda\,
\frac{\lambda^2+J^2}{4\pi^3}.
\end{aligned}
\end{equation}
Two-body phase space and the Lorentz Plancherel formula fix the respective densities~\cite[Eqs.~(3.49) and (3.50)]{KP}~\cite[Sec.~SI~E]{SM}. For distinguishable scalars $\mathcal J=\{0,1,\ldots\}$. For identical scalars only even $j$ occur since exchange reverses the relative momentum.

Denote by $\mathcal O^{M,j}_{\Delta,J}(w,\bar w)\vac$ the generalised two-scalar basis state in the channel $M,j$, where $w$ labels the Lorentz harmonic~\cite[Eq.~(3.17)]{KP}. Smearing the first two entries of the three-point function in KP's expansion~\cite[Eq.~(3.45)]{KP} gives
\begin{equation}\label{kpkernel}
 C_{12}(R,w,\bar w)
 =\langle A_1 A_2\mathcal O^{M,j}_{2-\Delta,-J}(w,\bar w)\rangle .
\end{equation}
The brackets denote the pairing with the shadow of the intermediate primary which extracts the coefficient of the corresponding Lorentz harmonic~\cite[Appendix~B.2]{KP}. An ordinary vacuum expectation value of three creation operators would vanish.

The formal expression for the matrix element required by \Eq{pairoverlap} is
\begin{equation}\label{kpblock}
 \begin{aligned}
 \langle\psi\vert\psi\rangle
 &=\int\dd R\int_{\C}\dd^2w\, C_{12}(R,w,\bar w)\\
 &\qquad{}\times\bra{\psi}\mathcal O^{M,j}_{\Delta,J}(w,\bar w)\vac .
 \end{aligned}
\end{equation}
Since $\bra{\psi}\Pi_I=\bra{\psi}$, only intermediate two-scalar states with $M\in I$ contribute.

A state of sharp invariant mass in this continuum is not normalisable. We must therefore smear in $M$ as well as in $\lambda$ and over the sphere.

There is a further precaution. The Plancherel density vanishes quadratically at $\lambda=0$ whenever $J=0$, for \emph{every} admissible angular momentum $j$. In our unrescaled analytic normalisation, a smooth compactly supported test $g(\lambda,w)$ integrated against $\dd\lambda\,\dd^2w$ gives a normalisable packet in the fixed-mass fibre if and only if $g(0,w)=0$ for every $w$. Otherwise the squared norm diverges linearly with the rapidity cutoff, with a coefficient independent of $j$~\cite[Sec.~SI~E]{SM}.

Accordingly, put $r_0(\lambda)=\lambda$ and $r_J(\lambda)=1$ for $J\ne0$. For $h\in C_c^\infty(0,\infty)$ define
\begin{equation}\label{kppacket}
\begin{aligned}
\mathcal O_h^{j,J}[\varphi]
={}&\int_0^\infty\dd M\,h(M)
\int_{\R}\dd\lambda\,r_J(\lambda)
\int_{\C}\dd^2w\\
&\times\varphi(\lambda,w,\bar w)
\mathcal O^{M,j}_{\Delta,J}(w,\bar w).
\end{aligned}
\end{equation}
The Plancherel estimate now gives continuous vacuum vectors for all the tests of \Eq{smearing}. Since $M$ is Lorentz invariant, smearing in $M$ preserves the primary transformation law. Multiplication by $r_J(\lambda)$ commutes with the Lorentz action on the tests and preserves their celestial support.

The measure in \Eq{kpformal} remains unchanged. Tests supported away from $\lambda=0$ already suffice for Hilbert-space approximation.

Vacuum locality of the family $\mathcal O_h^{j,J}[\varphi]$, at fixed $h,j,J$, is a further assumption.

How strongly can preparations in disjoint celestial regions interfere? Fix an admissible $j,J$ and a nonzero mass profile $h$. In every bounded open energy interval meeting $(\inf\supp h,\infty)$, the supremum of the absolute normalised overlap of the projected preparations is unity, however small and widely separated the two caps. We may even prescribe independently the open intervals of Mellin parameters available in each cap~\cite[Sec.~SI~E]{SM}.

The overlap is normalised after the energy restriction. We make no assertion concerning the fraction of either preparation retained by this restriction.

\begin{definition}[Convergence in a matrix element]\label{def:matrixelement}
Consider a prescription for evaluating the smeared OPE by a sequence of finite sums
\begin{equation}\label{kpsum}
 \ket{\Phi_N}=\sum_{a=1}^{K_N}\mathcal O^{j_a,J_a}_{h_a}[\varphi_a]\vac ,
\end{equation}
where all the labels and tests may depend on $N$. The prescription \emph{reproduces the matrix element} between $\bra{\psi}$ and $\vac$ if
\begin{equation}\label{kpweak}
 \lim_{N\to\infty}\langle\psi\vert\Phi_N\rangle
 =\bra{\psi}A_1A_2\vac .
\end{equation}
\end{definition}

We require neither convergence in norm nor convergence in every matrix element. A formal identity among celestial correlators alone need not imply \Eq{kpweak}.

\begin{corollary}[Vacuum locality and the two-particle spectrum]\label{cor:locality}
Assume the spectrum condition and Lorentz covariance. Suppose that the intermediate primaries of \Eq{kppacket} and their adjoints create vacuum vectors depending continuously on the tests. If KP's expansion reproduces the matrix element of Proposition~\ref{prop:pair} in the sense of Definition~\ref{def:matrixelement}, at least one of these primaries must violate vacuum locality.
\end{corollary}

\begin{proof}
Otherwise Proposition~\ref{prop:overlap} gives $\langle\psi\vert\Phi_N\rangle=0$ for every $N$, contradicting Eqs.~\eqref{pairoverlap} and~\eqref{kpweak}.
\end{proof}

KP's decomposition of the two-particle Hilbert space remains intact, since it makes no assumption about commutators. Locality for fields at timelike infinity~\cite{Have}, larger Carrollian representations~\cite{Zheng} or transforms using complex momenta~\cite{Chen} requires separate examination. Nor does any violation of bulk microcausality follow.

Already in the free theory the two individual creation operators satisfy vacuum locality. Their product prepares a state orthogonal to every superposition of vacuum-local single insertions.

\emph{A single matrix element suffices to rule out completeness under this locality requirement.}

\section{Celestial support of a two-particle wave packet}\label{sec:celestialsupport}
Let us dispense with the commutator condition altogether. Even if a two-particle primary fails to satisfy vacuum locality, can we still infer from its position on the celestial sphere the direction in which the pair emerges?

Consider a massless particle whose three-momentum is confined to a narrow cone. The directions inside the cone determine a small cap $D$ on the celestial sphere. Since the Mellin transform integrates over energies at fixed direction, only celestial points inside $D$ occur in the expansion of the wave packet.

Can we do likewise for a pair of massless particles? Confine the total three-momentum of the pair to the same cone. When we expand the two-particle wave packet in a basis of independent conformal primary wavefunctions, can we again restrict the celestial points to $D$?

\subsection{Independent celestial coefficients}\label{sec:independent}
Two massless particles of energies $E_1,E_2$ travelling in distinct directions $\vec n_1,\vec n_2$ have a positive invariant mass,
\begin{equation}\label{pair:invariant}
 M^2=2E_1E_2(1-\vec n_1\cdot\vec n_2).
\end{equation}
Consider the relative $s$ wave of two massless scalars at fixed $M>0$. The centre of momentum of the pair moves as a massive scalar particle. Its worldvelocity is
\begin{equation}\label{pair:velocity}
 v^\mu=P^\mu/M=(\cosh r,\sinh r\,\vec k),
\end{equation}
where $P^\mu$ is the total four-momentum, $r$ the rapidity and $\vec k$ the direction of the total three-momentum. The total energy is $H=M\cosh r$.

Let $\psi(v)$ be the wavefunction in this mass fibre. Its celestial coefficient at the point $\vec n\in\CS$ and conformal dimension $\Delta=1+\mathrm i\lambda$ is~\cite{PS}
\begin{equation}\label{transform}
 F_\lambda(\vec n)=\int_{H^3}\dd V\,
 \frac{\psi(v)}{(v^\mu q_\mu)^{1+\mathrm{i}\lambda}},
\end{equation}
where $q^\mu=(1,\vec n)$ and $\dd V=\sinh^2r\,\dd r\,\dd\Omega_{\vec k}$. We initially take $\psi$ smooth and of compact support.

What is the relation between $\vec k$ and $\vec n$? We have
\begin{equation}\label{pair:angle}
 v^\mu q_\mu=\mathrm e^{-r}+\sinh r\,(1-\vec k\cdot\vec n).
\end{equation}
In the centre-of-momentum frame the harmonic is unity everywhere on the celestial sphere. Neither direction of flight can be inferred from $\vec n$.

Boost the pair. The modulus of the harmonic is now $\mathrm e^r$ in the direction of motion and $\mathrm e^{-r}$ in the opposite direction. At large rapidity it is sharply concentrated about $\vec k$, within an angle of order $M/H$, yet it vanishes nowhere. Could we superpose different worldvelocities so as to cancel the coefficient throughout an open cap?

The coefficients $F_\lambda$ and $F_{-\lambda}$ are related by the shadow transform~\cite{PS}. We therefore retain $\lambda>0$ as independent data. Plancherel's theorem extends the transform to $L^2(H^3,\dd V)$, with
\begin{equation}\label{pair:plancherel}
 \|\psi\|^2=\int_0^\infty\dd\lambda\,\frac{\lambda^2}{8\pi^3}
 \int_{\CS}\dd\Omega_{\vec n}\,|F_\lambda(\vec n)|^2 .
\end{equation}
The inverse transform uses the complex conjugate of the harmonic in \Eq{transform}. We may prescribe arbitrary square-integrable coefficients on this half-line. Those on the other half-line are then fixed.

The distinction matters. If we smear primary wavefunctions of both dimensions $1\pm\mathrm i\lambda$ over the same cap, eliminating the negative spectral parameters by the shadow transform can spread the independent coefficients over the entire sphere.

\subsection{Celestial support at fixed conformal dimension}\label{sec:fixedlambda}
Plancherel's theorem alone does not tell us the value of a celestial coefficient at a prescribed conformal dimension. We could change $F_\lambda$ at a single $\lambda$ without changing the state.

Suppose now that we require the packet to have finite mean energy. In fact, let us require only that some positive moment of its energy distribution be finite.

\begin{theorem}[Celestial support]\label{thm:celestial}
Let $\psi\in L^2(H^3,\dd V)$ be a nonzero scalar packet of fixed invariant mass $M>0$ satisfying
\begin{equation}\label{energymoment}
 \int_{H^3}\dd V\,H^\alpha|\psi(v)|^2<\infty
 \quad\text{for some }\alpha>0 .
\end{equation}
Its independent celestial coefficients admit a continuous $L^2(\CS)$-valued representative in $\lambda$ for which
\begin{equation}\label{angularfull}
 \int_D\dd\Omega_{\vec n}\,|F_\lambda(\vec n)|^2>0
\end{equation}
for every nonempty open cap $D$ and every $\lambda>0$ outside an at most countable set $Z_\psi$. Moreover, for each fixed nonempty open cap $D$, the set
\begin{equation}\label{pair:exceptions}
 Z_D=\left\{\lambda>0:\int_D\dd\Omega_{\vec n}\,|F_\lambda(\vec n)|^2=0\right\}
\end{equation}
has no finite accumulation point.
\end{theorem}
Thus, however narrowly we confine the direction of the total three-momentum, almost every principal-series dimension contributes in every open cap. Full support still allows arbitrarily small angular tails.

The qualification concerning exceptional dimensions is necessary. Even a smooth packet of compact momentum support can have a vanishing coefficient at any prescribed finite collection of dimensions. Conversely, if we fix the angular radius of the cap, only finitely many dimensions in a bounded spectral interval can be exceptional, even if we allow the centre of the cap to vary~\cite[Sec.~SI~A]{SM}.

\begin{proof}
Suppose that $F_\lambda$ vanishes in a cap $U$ at a sequence of distinct positive spectral parameters with a finite accumulation point. The shadow transform samples the coefficient over the whole sphere. Can we recover $F_{-\lambda}$ without leaving the cap?

At large rapidity $H\sim M\mathrm e^r/2$. A finite positive energy moment therefore gives exponential control in rapidity. On the other hand, continuing $\lambda$ away from the real axis introduces a factor of modulus at most $\mathrm e^{|\operatorname{Im}\lambda|r}$, since $\mathrm e^{-r}\le v^\mu q_\mu\le\mathrm e^r$.

To account for the exponential growth of the hyperbolic volume element, perform the angular estimate first. Using
\begin{equation}\label{capintegral}
 \int_{S^2}\dd\Omega_{\vec n}\,\frac{1}{v^\mu q_\mu}
 =\frac{4\pi r}{\sinh r},
\end{equation}
Schur's test gives
\begin{equation}\label{pair:schur}
 \|F_\lambda\|_2\le 4\pi\int_0^\infty\dd r\,
 r\mathrm e^{|\operatorname{Im}\lambda|r}\sinh r\,\|\psi_r\|_2 ,
\end{equation}
where $\psi_r(\vec k)=\psi(r,\vec k)$ and the norms are angular norms.

The remaining factor $\sinh r$ is precisely the one required by the radial Hilbert-space norm. Putting $s=\alpha/2$, Cauchy--Schwarz gives
\begin{equation}\label{stripbound}
 \|F_\lambda\|_2^2\le
 \frac{16\pi^2}{M^{2s}}\|H^s\psi\|^2
 \int_0^\infty\dd r\,
 \frac{r^2\mathrm e^{2|\operatorname{Im}\lambda|r}}{(\cosh r)^{2s}} .
\end{equation}
Each differentiation of the kernel in $\lambda$ brings at most a further power of $r$. Thus $F_\lambda$ is holomorphic with values in $L^2(\CS)$ for $|\operatorname{Im}\lambda|<s$. Approximation by compactly supported smooth packets in the norm $\|H^s\psi\|$ identifies its real values with the Plancherel transform almost everywhere~\cite[Sec.~SI~A]{SM}.

Restriction to $U$ preserves holomorphy. By the identity theorem the restriction vanishes throughout the strip. In particular, both $F_\lambda$ and $F_{-\lambda}$ vanish in $U$ for every real $\lambda>0$.

Applying Lemma~\ref{lem:shadowpair} below for almost every $\lambda>0$ and using Plancherel would then give $\psi=0$, a contradiction. Taking a countable basis of caps on the sphere, the union of their exceptional sets is at most countable.
\end{proof}

\subsection{Can a coefficient and its shadow vanish in the same cap?}
Analytic continuation in the conformal dimension has allowed us to recover the missing sign of $\lambda$ within the cap itself. The remaining argument concerns the shadow transform at a single conformal dimension.

\begin{lemma}[Uniqueness from a shadow pair]\label{lem:shadowpair}
Let $\lambda\in\R\setminus\{0\}$. If two scalar shadow partners in $L^2(\CS)$ of dimensions $1\pm\mathrm i\lambda$ vanish almost everywhere on the same nonempty open cap, both vanish almost everywhere on the sphere.
\end{lemma}
\begin{proof}
Choose a point inside the cap and send it to infinity by stereographic projection. Since both coefficients now vanish outside a sufficiently large disc, their plane representatives
\begin{equation}\label{capplane}
 \mathcal F_{\pm\lambda}(z,\bar z)
 =(1+|z|^2)^{-1\mp\mathrm i\lambda}F_{\pm\lambda}(z,\bar z)
\end{equation}
have compact support. Their Fourier transforms in the two real components of $z$ are therefore entire.

In Fourier space the shadow transform reduces to multiplication by a phase~\cite[Sec.~SI~A]{SM},
\begin{equation}\label{capshadow}
 \widehat{\mathcal F}_{-\lambda}(\xi)
 =c_\lambda|\xi|^{-2\mathrm i\lambda}
 \widehat{\mathcal F}_\lambda(\xi),\qquad |c_\lambda|=1 .
\end{equation}
By continuity this relation holds at every $\xi\ne0$. If either Fourier transform is nonzero, choose a ray $\xi=te$, $t>0$, on which it does not vanish identically. The two entire functions of $t$ have equal modulus on the ray and hence the same order of vanishing at zero. Their ratio must therefore have a finite nonzero limit as $t\downarrow0$. Yet the phase $c_\lambda\mathrm e^{-2\mathrm i\lambda\log t}$ winds infinitely often. Both Fourier transforms must vanish.
\end{proof}
The exclusion of $\lambda=0$ is necessary. At this dimension the normalised scalar shadow is the identity.

\subsection{Where does the pair emerge?}\label{sec:emerge}
Let us now reverse the question. Prescribe nonzero square-integrable independent celestial coefficients supported entirely in the northern hemisphere and use the inverse transform to prepare the state. The resulting packet is normalisable. By Theorem~\ref{thm:celestial} every positive energy moment diverges.

\emph{In which direction are the pairs of arbitrarily high energy~travelling?}

One might expect the divergence to arise entirely from pairs whose total three-momentum points northwards, since these are the celestial points we have retained. We shall show that every open cone in the southern hemisphere contributes an infinite amount to the mean energy.

We need not even exclude the entire hemisphere or exclude it at every conformal dimension.

\begin{proposition}[Directional energy moments]\label{prop:directional}
Let $\psi$ be a normalised scalar packet of fixed invariant mass $M>0$. Suppose that for almost every $\vec n$ in a nonempty open cap $U$, the independent coefficient $F_\lambda(\vec n)$ vanishes for $\lambda>0$ in a set of positive Lebesgue measure, possibly depending on $\vec n$.

Then, for every nonempty open set of physical directions $V\subset U$,
\begin{equation}\label{infinitemoments}
 \boxed{\displaystyle\int_{\vec k\in V}\dd V\,H^\alpha|\psi(v)|^2=\infty
 \quad(\alpha>0).}
\end{equation}
\end{proposition}
\begin{proof}
Suppose that the integral is finite for some $V$ and some $\alpha>0$. Choose a cap $D$ whose closure lies inside $V$.

The spectral parameter enters the celestial transform through the phase $\mathrm e^{-\mathrm i\lambda x}$, where $x=\log(v^\mu q_\mu)$. What physical momenta contribute at large negative $x$? By \Eq{pair:angle}, for $R>0$,
\begin{equation}\label{pair:negative}
 x<-R\ \Longrightarrow\ r>R,\quad
 1-\vec k\cdot\vec n<\frac{\mathrm e^{-R}}{\sinh r}.
\end{equation}
Thus the rapidity must be large and the direction of motion must approach $\vec n$. For $\vec n\in D$ and sufficiently large $R$, only momenta with $\vec k\in V$ can contribute.

Fourier transform in $\lambda$, including both signs as determined by the packet. Put
\begin{equation}\label{pair:W}
 W(x,\vec n)=\frac{1}{\sqrt{2\pi}}\int_\R\dd\lambda\,
 \mathrm e^{\mathrm i\lambda x}\lambda F_\lambda(\vec n).
\end{equation}
The Fourier transform is understood in $L^2$. The factor $\lambda$ accounts for the Plancherel weight. Since the shadow transform is unitary, \Eq{pair:plancherel} gives
\begin{equation}\label{pair:signednorm}
 \int_\R\dd x\int_{\CS}\dd\Omega_{\vec n}\,|W(x,\vec n)|^2
 =16\pi^3\|\psi\|^2 .
\end{equation}
Fourier inversion of the kernel gives a delta distribution at $x=\log(v^\mu q_\mu)$. Multiplication by $\lambda$ differentiates this distribution without enlarging its support.

By \Eq{pair:negative} and Plancherel, for sufficiently large $R$,
\begin{equation}\label{pair:bound}
 \int_D\dd\Omega_{\vec n}\int_{-\infty}^{-R}\dd x\,|W|^2
 \le16\pi^3\int_{\substack{r>R\\\vec k\in V}}\dd V\,|\psi|^2 .
\end{equation}
Indeed, the part of the packet outside the region of integration on the right makes no contribution on the left. The argument extends from compact smooth packets to $L^2$ by approximation~\cite[Sec.~SVIII~A]{SM}.

Multiply by $\alpha\mathrm e^{\alpha R}$ and integrate in $R$. Finiteness of the energy moment in $V$ gives
\begin{equation}\label{pair:weighted}
 \int_D\dd\Omega_{\vec n}\int_{-\infty}^0\dd x\,
 \mathrm e^{-\alpha x}|W(x,\vec n)|^2<\infty .
\end{equation}
For almost every $\vec n\in D$, the Fourier transform of $W(\cdot,\vec n)$ is therefore the boundary value of a function holomorphic in $-\alpha/2<\operatorname{Im}\lambda<0$. For $x>0$ the imaginary part of $\lambda$ supplies exponential damping. For $x<0$ the necessary control comes from \Eq{pair:weighted}.

Unlike in \Sec{sec:fixedlambda}, we have assumed energy regularity only in $V$. The real spectral parameters now lie on the boundary of the strip.

Plancherel gives a uniform bound on the horizontal $L^2$ norms. The holomorphic function thus belongs to the Hardy class $H^2$ of the strip, with boundary value $\lambda F_\lambda(\vec n)$. By the Luzin--Privalov boundary uniqueness theorem~\cite{LuPr}, vanishing on a set of positive measure forces the function to vanish identically.

Applying this argument separately at almost every $\vec n\in D$, we find that both $F_\lambda$ and $F_{-\lambda}$ vanish in $D$ for almost every $\lambda>0$. Lemma~\ref{lem:shadowpair} and Plancherel give the contradiction $\psi=0$.
\end{proof}

We can now answer the question with which we began.

\begin{corollary}[Simultaneous angular confinement]\label{cor:energycost}
No nonzero normalisable scalar packet of fixed invariant mass $M>0$ can have its total three-momentum confined to a circular cone of half-angle less than $\pi$ and its independent celestial coefficients confined to the corresponding cap.
\end{corollary}
\begin{proof}
Choose an open cap in the complement of the cone. Every physical energy moment there is zero, contrary to Proposition~\ref{prop:directional}.
\end{proof}
\emph{No assumption on the energy distribution of the packet is required.}

What would an energy detector covering the excluded cap $U$ register? Let $E_U$ be the sum of the energies of the individual particles emerging in $U$. If the total three-momentum points into a smaller cone whose closure lies inside $U$, the energy carried outside $U$ is at most of order $M^2/H$ at large $H$. Consequently, under the hypotheses of Proposition~\ref{prop:directional},
\begin{equation}\label{pair:detector}
 \langle E_U^\alpha\rangle_\psi=\infty\qquad(\alpha>0).
\end{equation}
We give the elementary kinematical estimate in the Supplemental Material~\cite[Sec.~SVIII~A]{SM}.

In fact, for each $V$ in Proposition~\ref{prop:directional},
\begin{equation}\label{pair:tail}
 \lim_{\Lambda\to\infty}\left(\frac{\Lambda}{M}\right)^\alpha
 \PP_\psi(H>\Lambda,\,\vec k\in V)=\infty
 \quad(\alpha>0).
\end{equation}
The probability of finding the pair above energy $\Lambda$ in $V$ decreases more slowly than every inverse power of $\Lambda$. We establish a sharp integral criterion on this probability in the Supplemental Material~\cite[Sec.~SVIII~B]{SM}, using a quasianalyticity theorem of Beurling~\cite{Beurling}. If we exclude $U$ at almost every $\lambda>0$, a corresponding estimate holds along almost every physical direction in $U$~\cite[Sec.~SVIII~C]{SM}.

Return to the preparation using only the northern celestial hemisphere. Could the pair emerge exclusively in the south?

This too is impossible. Writing $P^3$ for the component of the total momentum along the north pole, we show in the Supplemental Material~\cite[Sec.~SVIII~D]{SM} that
\begin{equation}\label{pair:north}
 \left\langle\mathrm e^{a(P^3/M)_+}\right\rangle_\psi=\infty
 \qquad(a>0),
\end{equation}
where $p_+=\max(p,0)$. Thus the momentum component along the north pole must be unbounded above. Nevertheless, there exist such packets for which every positive moment of $(P^3)_+$ is finite. This leaves open the behaviour of the total energy near the equator, where the transverse momentum can be arbitrarily large whilst $P^3$ remains bounded.

\subsection{The energy cost of celestial localisation}\label{sec:energycost}
Could the divergence of the mean be due to an arbitrarily small probability of finding the pair at very high energy?

It could. In \Eq{pair:tail} we held the packet fixed and increased the energy threshold $\Lambda$. Let us now fix $\Lambda>M$ and vary the packet. However small the cap to which we confine the independent coefficients, we can make the probability of measuring an energy below $\Lambda$ arbitrarily close to unity, provided we allow an unrestricted range of conformal dimensions.

Choose a normalised smooth packet $\chi$ of compact support in $H<\Lambda$ and a point $\vec n_0$ inside the cap. Consider
\begin{equation}\label{pair:phase}
 \psi_T(v)=\chi(v)\mathrm e^{\mathrm iT\log(v\cdot q(\vec n_0))}.
\end{equation}
The phase leaves the energy distribution unchanged. For celestial points outside the cap, the hyperbolic gradient of the phase in the transform of $\psi_T$ has norm bounded below on the support of $\chi$ by $c(T+\lambda)$, with $c>0$ independent of $\lambda>0$ and $T>0$. Repeated integration by parts therefore makes the Plancherel norm outside the cap tend to zero as $T\to\infty$~\cite[Sec.~SVIII~E]{SM}.

Discard the coefficients outside the cap and denote the resulting normalised packet by $\phi_T$. Since $\|\phi_T-\psi_T\|\to0$ and $\psi_T$ has energy below $\Lambda$,
\begin{equation}\label{pair:low}
 \PP_{\phi_T}(H\ge\Lambda)\le\|\phi_T-\psi_T\|^2\to0 .
\end{equation}
We have achieved exact celestial confinement. Every positive energy moment of $\phi_T$ diverges, although the probability of measuring an energy below $\Lambda$ approaches unity.

Suppose instead that we restrict $\lambda$ to a fixed bounded interval $I\subset(0,\infty)$ of positive length. Already this restriction forces every positive energy moment to diverge in every open physical cone, by Proposition~\ref{prop:directional} applied to the omitted spectral parameters.

How much of the packet can remain at low energies as we shrink the celestial cap?

Let $\psi$ be normalised, with independent coefficients confined to this interval and a cap of angular radius $\epsilon$. Put $A_I=\int_I\dd\lambda\,\lambda^2$. Restricting the inverse transform to $H\le\Lambda$ and bounding its squared operator norm by the integral of the squared modulus of its kernel gives~\cite[Sec.~SI~D]{SM}
\begin{equation}\label{pair:capprob}
 \PP_\psi(H\le\Lambda)\le\frac{A_I\epsilon^2}{4\pi}
 \left(\frac{\Lambda}{M}\right)^2 .
\end{equation}
At any fixed energy threshold the probability of finding the pair below it tends to zero as the cap shrinks. Even the median energy diverges,
\begin{equation}\label{medianenergy}
 \boxed{E_{\mathrm{median}}\ge\sqrt{\frac{2\pi}{A_I}}\,\frac{M}{\epsilon}.}
\end{equation}
We could have anticipated the scale $M/\epsilon$ from the angular width of a single boosted harmonic in \Sec{sec:independent}. Equation~\eqref{medianenergy} establishes that superposing different worldvelocities cannot evade this energy cost within a fixed spectral interval.

The dependence on $\epsilon$ is optimal. Start with a normalised packet whose independent coefficients are confined to a hemisphere and the prescribed spectral interval. A boost of rapidity $\log\cot(\epsilon/2)$ towards the pole of the hemisphere maps it onto the cap without changing the conformal dimensions. For $0<\epsilon\le\pi/2$ it multiplies the energy of any component by at most a factor $\cot(\epsilon/2)\le2/\epsilon$.

A small leakage of the independent coefficients outside the prescribed region can restore finiteness of the energy moments. The divergence of the median as $\epsilon\to0$, however, survives provided a fixed fraction greater than one half of the Plancherel norm squared remains inside the shrinking cap and the prescribed spectral interval~\cite[Sec.~SVIII~E]{SM}.

Could we nevertheless prepare a packet of finite mean energy by smearing massive primary wavefunctions over a single cap? We can, using both signs of $\lambda$ and an unbounded range of conformal dimensions. In the Supplemental Material~\cite[Sec.~SI~B]{SM} we construct such a packet with finite energy moments of every order. On eliminating the negative spectral parameters, the shadow transform spreads the independent coefficients outside the cap.

The direction of motion of a massless particle tells us where we may confine its celestial coefficients. The direction of the total three-momentum of a pair does not.

\emph{Indeed, if we exclude an open patch of sky from the independent celestial decomposition of the pair, we must allow pairs of arbitrarily high energy travelling into that very patch.}

We have reached this conclusion without imposing any condition on commutators.

\section{What the residues miss}\label{sec:residues}
Let us continue to impose no locality condition and allow the intermediate primaries to range over the entire celestial sphere. At fixed invariant mass, can we at least restrict their conformal dimensions to the poles of the OPE kernel?

Kulp and Pasterski (KP) propose to deform the principal-series contour in $\Delta$ and identify the poles crossed in the deformation with exchanged two-particle operators. If we can discard the displaced contour, we recover a discrete expansion, more familiar from ordinary CFT. We might subsequently replace the angular integral by a sum over descendants at one of the incident points. KP envisage a suitable choice of test functions for these operations~\cite[pp.~39--40]{KP}.

Which physical states may we admit as probes of such an OPE?

Does the sum of the residues reproduce the amplitude for creating a prescribed two-particle packet? If the sum diverges, can we nevertheless recover the amplitude from the knowledge of every residue? How much information do we retain if we know the primary and all its descendants at a single celestial point?

We shall investigate these questions for two free massless scalars.

\subsection{The overlap with the incident pair}
Consider the product of two Mellin-transformed massless scalar creation operators acting on the vacuum. If their OPE is complete, we must obtain the same overlap with any two-particle packet whether we use the product itself or its expansion in celestial primaries. Equality of Hilbert-space vectors gives equality in the relative $s$ wave for almost every invariant mass $M>0$. To work at a prescribed mass we shall use smooth representatives. For a distributional OPE we test the equality after smearing also in mass~\cite[Secs.~SII~C and~D]{SM}.

As in \Sec{sec:celestialsupport}, the wavefunction in this channel depends only on the worldvelocity of the pair. Choose a frame with incident momentum directions $z=0,\infty$, antipodal to the corresponding radial directions at $\Scri^-$. Since $4E_0E_\infty=M^2$, we may write
\begin{equation}\label{iv:energies}
 E_0=\frac{M}{2y},\qquad E_\infty=\frac{My}{2}.
\end{equation}
Varying the energy ratio simply boosts the pair along the beam axis. In upper half-space coordinates $(y,Z)$ on $H^3$,
\begin{equation}
 v^\mu=\frac1{2y}(1+y^2+|Z|^2,2\Re Z,2\Im Z,1-y^2-|Z|^2),
\end{equation}
these boosts describe the geodesic $Z=0$. The distance $d$ from it measures the total momentum transverse to the beams,
\begin{equation}
 \sinh d=\frac{|Z|}{y}=\frac{|\vec P_\perp|}{M}.
\end{equation}

Let $\psi(y,Z)$ be the momentum-space wavefunction against which we test the OPE in this fixed-mass channel. Since $\dd E_0\,\dd E_\infty=M\,\dd M\,\dd y/(2y)$, the incident Mellin weights $E_j^{\mathrm i\lambda_j}$ give, up to factors independent of $y$, the reduced overlap
\begin{equation}\label{geo}
 \boxed{T_\delta[\psi]=\int_0^\infty\frac{\dd y}{y}\,y^{-\mathrm i\delta}\overline{\psi(y,0)}} ,
 \qquad \delta=\lambda_0-\lambda_\infty .
\end{equation}
Thus the difference of the incident Mellin parameters is conjugate to the rapidity $\log y$ along the geodesic, oriented towards the negative third axis. At a prescribed $\delta$ the amplitude measures one Fourier component of the wavefunction at zero total transverse momentum. Varying $\delta$, we recover its restriction to the entire geodesic.

An $L^2(H^3)$ class does not determine the values of a wavefunction on a geodesic. We use smooth packets decaying, together with all their covariant derivatives, faster than every exponential in the distance $r$ from rest. We denote this space by $\mathscr E(H^3)$. Every positive moment of the energy $H=M\cosh r$ is then finite.

\subsection{The scalar block and its poles}
How does the principal series reproduce \Eq{geo}? In the stereographic plane the scalar harmonic is
\begin{equation}
 G_\Delta(y,Z;z)=\left(\frac{y}{y^2+|Z-z|^2}\right)^\Delta .
\end{equation}
On the principal series $\Delta=1+\mathrm i\lambda$, its complex conjugate has dimension $\overline\Delta=2-\Delta$. The scalar resolution of the identity~\cite{PS,Guevara} therefore pairs the packet with $G_\Delta$ and the incident pair with its shadow $G_{2-\Delta}$. We obtain
\begin{equation}\label{paircontour}
 T_\delta[\psi]=-\frac{1}{4\pi^2}
 \int_{1-\mathrm i\infty}^{1+\mathrm i\infty}
 \frac{\dd\Delta}{2\pi\mathrm i}\,
 \langle\psi,\cI_\delta(\Delta)\rangle ,
\end{equation}
where
\begin{equation}\label{pairblock}
 \cI_\delta(\Delta)=(\Delta-1)^2B_-
 \int_{\C}\dd^2z\,|z|^{\Delta-2-\mathrm i\delta}G_\Delta .
\end{equation}
The beta function comes from integrating the shadow along the incident geodesic. Putting $y=|z|\sqrt t$ and $x=\Delta/2$ gives
\begin{equation}\label{shadowgeo}
 \begin{aligned}
 &\int_0^\infty\frac{\dd y}{y}\,y^{-\mathrm i\delta}G_{2-\Delta}(y,0;z)
 =\tfrac12|z|^{\Delta-2-\mathrm i\delta}B_-,\\
 &B_-=B\left(1-x+\frac{\mathrm i\delta}{2},1-x-\frac{\mathrm i\delta}{2}\right).
 \end{aligned}
\end{equation}
For $z\ne0$ the integral in \Eq{shadowgeo} converges absolutely and is holomorphic for $\operatorname{Re}\Delta<2$. For $\delta\ne0$ it cannot have the poles at $1\pm\mathrm i\delta$ in KP's Eq.~(3.56), on the very contour we wish to deform. Instead, we find
\begin{equation}\label{blockpoles}
 \boxed{\Delta_{\pm,k}=2+2k\pm\mathrm i\delta},\qquad k=0,1,\ldots,
\end{equation}
in agreement with Guevara's scalar block~\cite[Eq.~(B.2)]{Guevara}. The first poles lie one unit to the right of the principal series.\footnote{For $\delta\ne0$ the beta-function residues in KP's Eq.~(3.56) also require a factor of two, since the singular argument at the first pole has derivative $-1/2$ with respect to $\Delta$. The factor $1/2$ in \Eq{shadowgeo} comes independently from the change of integration variable. We discuss the normalisation of the complete kernel in Sec.~SII~A of the Supplemental Material~\cite{SM}.}

When the external conformal dimensions coincide, the two sequences merge. The zero of $1/\Gamma(2-\Delta)$ reduces the double pole of the numerator of $B_-$ to a simple pole.

Which of these poles contribute to a physical amplitude? After pairing with the packet, the celestial integral in \Eq{pairblock} is holomorphic for $\operatorname{Re}\Delta>0$. It can remove poles of $B_-$ but introduces no others in this half-plane~\cite[Sec.~SII~A]{SM}.

\subsection{A packet invisible to every residue}
Do the corrected residues suffice to recover the overlap?

Having projected onto the relative $s$ wave, let us require in addition that the wavefunction be independent of the direction of the total three-momentum. For a real packet $b(r)$ radial about rest, the spherical transform reduces to a sine transform,
\begin{equation}
 A(\lambda)=\frac{4\pi}{\lambda}\int_0^\infty\dd r\,\sinh r\,b(r)\sin(\lambda r).
\end{equation}
In the stereographic plane,
\begin{equation}
 \int_{H^3}\dd V\,b(r)G_\Delta(v;z)=(1+|z|^2)^{-\Delta}A(\lambda).
\end{equation}
The angular integral in \Eq{pairblock} now gives a second beta function. Euler's reflection formula yields
\begin{equation}\label{beforechoice}
 T_\delta[b]=\frac{1}{4\pi}\int_{\R}\dd\lambda\,
 \frac{\lambda\sinh(\pi\lambda)A(\lambda)}
 {\cosh(\pi\lambda)+\cosh(\pi\delta)} .
\end{equation}
Can the transform of a physical packet cancel every pole of this kernel?

\begin{theorem}\label{thm:invisible}
At fixed invariant mass, incident directions and external conformal dimensions, an infinite-dimensional space of two-particle packets has vanishing celestial transform everywhere on the sphere at every dimension in \Eq{blockpoles}. It contains real analytic packets with all positive energy moments finite and strictly positive overlap with the incident pair.
\end{theorem}
\begin{proof}
Choose
\begin{equation}\label{choice}
 A_{\delta,a}(\lambda)=\mathrm e^{-a\lambda^2}
 (\cosh\pi\lambda+\cosh\pi\delta),\qquad a>0.
\end{equation}
Sine inversion gives a real analytic packet $b_{\delta,a}$, regular at rest and decaying as a Gaussian in rapidity~\cite[Sec.~SII~B]{SM}. All positive energy moments are finite.

At the dimensions in \Eq{blockpoles} we have
\begin{equation}
 \lambda=\pm\delta-\mathrm i(2k+1),\qquad
 \cosh\pi\lambda=-\cosh\pi\delta .
\end{equation}
Thus the transform vanishes at every celestial point. The integrand in \Eq{beforechoice} is now entire, yet
\begin{equation}\label{miss}
 \begin{aligned}
 T_\delta[b_{\delta,a}]
 &=\frac{1}{4\pi}\int_{\R}\dd\lambda\,
 \lambda\sinh(\pi\lambda)\mathrm e^{-a\lambda^2}
 \\
 &=\frac{1}{8a}\sqrt{\frac{\pi}{a}}\,
 \mathrm e^{\pi^2/(4a)}>0 .
 \end{aligned}
\end{equation}
Distinct $a$ give linearly independent Gaussians and hence linearly independent packets.
\end{proof}

The cancellation already occurs before integration over $\CS$. Even retaining every angular derivative of the exchanged primaries at the dimensions in \Eq{blockpoles} would leave these packets indistinguishable from the zero packet.

Where, then, is the nonzero overlap?

On $\lambda=\lambda_{\rm R}-\mathrm iR$ the Gaussian has modulus $\mathrm e^{aR^2-a\lambda_{\rm R}^2}$. For every fixed $R>0$ the end integrals vanish as $|\lambda_{\rm R}|\to\infty$. Since we cross no poles of the paired integrand, \emph{the entire answer remains on the displaced contour, however far we move it.}

We have adjusted the packet to the incident Mellin parameters. Nevertheless, since $\cosh(\pi\delta)$ is a sum of two products of functions of $\lambda_0$ and $\lambda_\infty$ separately, linearity of sine inversion expresses our smeared test as a sum of three products of independent tests. An identity valid on every product must hold on their sum~\cite[Sec.~SII~C]{SM}.

We shall subsequently dispense with this adjustment altogether.

\subsection{Packets of compact momentum support}
One might suspect that the difficulty arises from the tails of the packet. What happens if we give its momentum wavefunction compact support?

The residues then determine the overlap. Nevertheless, whenever the overlap is nonzero, their ordinary sum diverges.

To understand how both statements can hold, let us examine what the residues measure. Resolve the total momentum into its light-cone components along the beams,
\begin{equation}\label{iv:pq}
 p=\frac{P^0+P^3}M=\frac1y,\qquad
 q=\frac{P^0-P^3}M=\frac{y^2+|Z|^2}y .
\end{equation}
Then
\begin{equation}
 X=\cosh(2d)=2pq-1=1+\frac{2|\vec P_\perp|^2}{M^2}.
\end{equation}
Suppose first that the external dimensions coincide. The angular integral in \Eq{pairblock} gives a hypergeometric function which reduces at successive poles to a Legendre polynomial~\cite[Sec.~SII~D]{SM},
\begin{equation}
 \operatorname*{Res}_{\Delta=2+2k}\cI_0(\Delta)
 =-4\pi(2k+1)P_k(X).
\end{equation}
Writing $Z=|Z|\mathrm e^{\mathrm i\phi}$, we have $\dd V=\dd p\,\dd q\,\dd\phi/2$. Integrating over the longitudinal motion and azimuth at fixed $X$ leaves the density
\begin{equation}\label{iv:density}
 b_\delta(X)=\frac14\int_0^\infty\frac{\dd p}{p}\,p^{\mathrm i\delta}
 \int_0^{2\pi}\dd\phi\,\overline{\psi\Big(p,\frac{X+1}{2p},\phi\Big)} .
\end{equation}
In particular,
\begin{equation}
 b_\delta(1)=\frac\pi2 T_\delta[\psi].
\end{equation}
At coincidence the residues are therefore
\begin{equation}
 r_k=-4\pi(2k+1)\int_1^\infty\dd X\,b_0(X)P_k(X).
\end{equation}
The residues measure polynomial moments in the squared transverse momentum. The overlap requires the value of the density at zero transverse momentum.

For compact support all the polynomial moments determine the density. But on the incident geodesic $P_k(1)=1$, whilst at any fixed positive distance from it $P_k(\cosh 2d)$ grows exponentially with $k$. In attempting to recover the amplitude on the geodesic we give exponentially increasing weight to momenta away from it.

Could integration against the packet cancel this growth? At unequal dimensions, could the two residues at each level cancel one another?

\begin{theorem}\label{thm:compactres}
Fix $M>0$, the incident directions and arbitrary real incident Mellin parameters. Let $\psi\in C_c^\infty(H^3)$, $b_\delta\ne0$ and $R=\sup\supp b_\delta$. At unequal dimensions write $r_k^\pm$ for the residues of $\langle\psi,\cI_\delta(\Delta)\rangle$ in \Eq{paircontour} at $\Delta_{\pm,k}$, and $R_k=r_k^++r_k^-$. At coincidence let $R_k=r_k$ denote the single residue. Then at unequal dimensions
\begin{equation}\label{iv:rate}
 \boxed{\limsup_{k\to\infty}|r_k^\pm|^{1/k}
 =\limsup_{k\to\infty}|R_k|^{1/k}
 =R+\sqrt{R^2-1}>1} .
\end{equation}
The same result holds for the single residue at coincidence. In particular, the ordinary residue expansion diverges whenever the overlap is nonzero.
\end{theorem}
\begin{proof}
At unequal dimensions the Legendre polynomials are replaced by Jacobi polynomials. Put $\nu=\mathrm i\delta$ and $s_k^\pm=2k+1\pm\nu$. We obtain
\begin{equation}\label{iv:jacobi}
 \begin{aligned}
 r_k^+&=-2\pi s_k^+\int_{H^3}\dd V\,\overline\psi\,p^\nu P_k^{(0,\nu)}(X),\\
 r_k^-&=-2\pi s_k^-\int_{H^3}\dd V\,\overline\psi\,q^{-\nu} P_k^{(0,-\nu)}(X).
 \end{aligned}
\end{equation}
Using the generating function of the Jacobi polynomials, we construct in the Supplemental Material~\cite[Sec.~SII~D]{SM} an invertible integral transformation of $b_\delta$ into an even smooth function $\mathcal G_\delta(t)$, with upper support endpoint $d_*=\tfrac12\operatorname{arcosh}R$, such that
\begin{equation}\label{iv:transform}
 \begin{aligned}
 r_k^\pm&=2\pi\int_{\R}\dd t\,\mathrm e^{s_k^\pm t}\mathcal G_\delta'(t),\\
 R_k&=4\pi\int_{\R}\dd t\,\mathrm e^{(2k+1)t}\cos(\delta t)\mathcal G_\delta'(t).
 \end{aligned}
\end{equation}
Even if $\cos(\delta d_*)=0$, the isolated zeros of the cosine cannot shorten the support of the continuous function $\mathcal G_\delta'$.

Putting $u=\mathrm e^{2t}$ leaves ordinary moments of compactly supported, possibly complex, densities with common upper support endpoint $\mathrm e^{2d_*}$. A smaller upper limit of the $k$th roots of their absolute moments would permit analytic continuation of the Cauchy transform through a neighbourhood of this endpoint, where its jump must reproduce the density. This gives \Eq{iv:rate}.
\end{proof}

\subsection{How rapidly must the packet decrease in energy?}
For compact momentum support, suitable finite linear combinations of the residues nevertheless recover the overlap. Even their sums $R_k$ suffice.

Indeed, inversion of the transformation in \Eq{iv:transform} gives
\begin{equation}\label{iv:trace}
 T_\delta[\psi]=-\frac1\pi\int_0^\infty\dd t\,
 \frac{\cos(\delta t)}{\sinh t}\,\mathcal G_\delta'(t).
\end{equation}
The divergence established in Theorem~\ref{thm:compactres} survives smearing. Take smooth Mellin tests of compact support, incident directions in separated caps and smooth packets of compact momentum support in a positive mass band. Smear the residues at each level and the overlap with the same external factors. By Eqs.~(\ref{iv:transform}) and~(\ref{iv:trace}), a nonzero smeared overlap requires the smeared odd function $\cos(\delta t)\mathcal G_\delta'(t)$ to remain nonzero. The same moment argument gives exponential growth along a subsequence~\cite[Sec.~SII~D]{SM}.

Thus the ordinary sum fails to converge even in the sense of distributions.

To recover the overlap, observe that
\begin{equation}
 2\sinh t\sinh((2k+1)t)=\cosh((2k+2)t)-\cosh(2kt).
\end{equation}
The right-hand side is a polynomial of degree $k+1$ in $u=\sinh^2t$, with zero constant term. Thus the first $N$ sums determine the integral in \Eq{iv:trace} with any polynomial of degree at most $N$ and zero constant term inserted in the integrand. Choose
\begin{equation}
 Q_N(u)=1-(1-u/\sqrt N)^N .
\end{equation}
On any fixed compact interval of $u\ge0$ these polynomials eventually lie between zero and unity and tend to unity for $u>0$. Dominated convergence recovers the overlap. The coefficients with which we add the residues change at every truncation.

How far can we relax compact support? Theorem~\ref{thm:invisible} shows that finiteness of every positive energy moment is insufficient.

\begin{theorem}\label{iv:threshold}
At fixed invariant mass, incident directions and incident Mellin parameters, consider the class of packets $\psi\in\mathscr E(H^3)$ satisfying
\begin{equation}\label{iv:weight}
 \|\mathrm e^{c(H/M)^\alpha}\psi\|_2<\infty
 \quad\text{for some }c>0,\qquad\alpha>0.
\end{equation}
At coincident external dimensions the residues determine the overlap throughout this class if and only if $\alpha\ge1$. At unequal dimensions the sharp conditions are
\begin{equation}
 \boxed{\begin{aligned}
 \alpha&\ge\tfrac12 &&\text{for both families retained separately},\\
 \alpha&\ge1 &&\text{for their sums or either family alone}.
 \end{aligned}}
\end{equation}
Below each threshold there exist real analytic packets satisfying \Eq{iv:weight} for every $c>0$, with all the indicated data zero and strictly positive overlap.\footnote{For real radial packets $r_k^-=\overline{r_k^+}$, so that either family already determines the other. The one-family threshold refers to the full class of probes in the theorem.}
\end{theorem}

Why should the required decay change discontinuously when the external dimensions coincide?

The integral transformation used in Theorem~\ref{thm:compactres} extends to $\mathscr E(H^3)$, for which $\mathcal G_\delta$ and its derivatives decrease faster than every exponential. With the two residues separately we know the transform
\begin{equation}
 U(s)=-\int_{\R}\dd t\,\mathrm e^{st}\mathcal G_\delta'(t)
\end{equation}
on two distinct sequences $s=2k+1\pm\mathrm i\delta$. At coincidence these sequences merge. Since the pole remains simple we acquire no derivative of $U$ in place of the second value.

Adding the two residues at unequal dimensions likewise leaves a single sequence of values, now of the transform of $2\cos(\delta t)\mathcal G_\delta'(t)$.

Thus for $1/2\le\alpha<1$ and unequal external dimensions, knowledge of both residue sequences determines the amplitude. Yet there are packets in this same class for which the two residues cancel at every level whilst the amplitude remains strictly positive.

In the Supplemental Material~\cite[Sec.~SII~E]{SM} we prove Theorem~\ref{iv:threshold} and obtain a necessary and sufficient condition for more general energy weights, including logarithmic corrections. The argument is related to the weighted completeness problem for complex exponentials studied by Deng~\cite{Deng}. Reconstruction survives even the loss of an arbitrary finite number of residues.

How accurately must we know those that remain?

Cut off the invisible packet $b_{0,a}$ of Theorem~\ref{thm:invisible} smoothly at successively larger momenta. The resulting compact packets $\psi_j$ satisfy
\begin{equation}
 \begin{aligned}
 r_k(\psi_j)&\longrightarrow0\quad\text{for every fixed }k,\\
 T_0[\psi_j]&\longrightarrow T_0[b_{0,a}]>0.
 \end{aligned}
\end{equation}
Even amongst smooth packets of compact momentum support, we can make any prescribed finite collection of residues arbitrarily small whilst keeping the overlap bounded away from zero.

\subsection{Descendants at the incident points}
So far we have retained the integral over the entire celestial sphere. Can we replace it, too, by a discrete expansion in the primary and its global conformal descendants at one of the incident points?

For compact momentum support the angular transform is real analytic. Its derivatives at one point determine it throughout the sphere. Does real analyticity of the momentum wavefunction suffice?

In the local coordinate $\zeta=1/z$ at infinity the primary kernel is
\begin{equation}
 \left[\frac{y}{|1-\zeta Z|^2+y^2|\zeta|^2}\right]^\Delta .
\end{equation}
Every derivative in $\zeta,\bar\zeta$ at zero is $y^\Delta$ times a polynomial in $y,Z,\bar Z$. Thus the descendants measure polynomial moments of the packet in the directions transverse to the incident geodesic. \Eq{geo} requires its \emph{value} on the geodesic.

Take $\psi=\mathrm e^{-a\log^2 y}\rho(Z)$, $a>0$, with $\widehat\rho$ smooth, radial, nonnegative and supported in a compact annulus away from zero. Normalise $\rho(0)=1$. Since every derivative of $\widehat\rho$ vanishes at zero,
\begin{equation}
 \int_{\C}\dd^2Z\,Z^m\bar Z^n\rho(Z)=0,\qquad m,n\geq0.
\end{equation}
Yet
\begin{equation}
 T_\delta[\psi]=\sqrt{\frac{\pi}{a}}\,\mathrm e^{-\delta^2/(4a)}>0 .
\end{equation}
Here it is $\widehat\rho$ which has compact support. The momentum wavefunction is real analytic but extends to arbitrarily large transverse momenta. All descendants at infinity pair to zero, even if we vary $\Delta$ or differentiate in it~\cite[Sec.~SII~F]{SM}.

Could the descendants at the other incident point supply the missing information?

\begin{theorem}\label{iv:universal}
For two prescribed distinct incident directions there exists a single two-particle packet, real analytic on the open timelike region $M>0$, normalisable in the mass continuum and with every positive energy moment finite, such that
\begin{enumerate}
 \item[(i)] At every fixed $M>0$ every integrated residue vanishes for every pair of real incident Mellin parameters.
 \item[(ii)] At every fixed $M>0$ the celestial transform and all its angular derivatives vanish at both incident points for every complex conformal dimension, even after arbitrary differentiation in that dimension.
 \item[(iii)] In the antipodal frame of \Eq{iv:energies}, the reduced overlap with the incident pair is strictly positive for every pair of real incident Mellin parameters.
\end{enumerate}
\end{theorem}
\begin{proof}
Choose the incident directions $0,\infty$ as before. In the light-cone components of \Eq{iv:pq} the incident geodesic is the boundary $pq=1$ of the allowed region.

At fixed $p$ the first kernel in \Eq{iv:jacobi} is a polynomial in $q$. At fixed $q$ the second is a polynomial in $p$. We seek a packet whose polynomial moments in either component vanish at every fixed value of the other, whilst its value on $pq=1$ remains nonzero.

Writing the preceding radial function as $\rho(Z)=P(|Z|^2)$, we have
\begin{equation}\label{iv:moments}
 P(0)=1,\qquad \int_0^\infty\dd x\,x^nP(x)=0,\quad n=0,1,\ldots .
\end{equation}
Since $\widehat\rho$ has compact support, the restriction of $\rho$ to a diameter is an even entire function of the radial coordinate. Hence $P$ is entire in its square.

Choose $g(u)=\mathrm e^{-au^2}$ and put
\begin{equation}\label{iv:packet}
 \boxed{\begin{aligned}
 D(p,q)&=\int_{1/p}^q\dd t\,P(p-1/t)P(q-t)g(\log t),\\
 \psi(p,q)&=\partial_q D(p,q).
 \end{aligned}}
\end{equation}
Reversing the order of integration in the moments of $D$ leaves integrals of $(x+t)^nP(x)$ or $(x+1/t)^nP(x)$ over the positive half-line. Both vanish by \Eq{iv:moments}.

Since $D$ vanishes on $pq=1$, integration by parts in one identity and differentiation of the other give
\begin{equation}\label{iv:slices}
 \int_{1/p}^\infty\dd q\,q^n\psi=0,\qquad
 \int_{1/q}^\infty\dd p\,p^n\psi=0 .
\end{equation}
This proves (i).

For the descendants at infinity, azimuthal integration leaves only powers of $|Z|^2=(pq-1)/p^2$, polynomial in $q$ at fixed $p$. Dimension derivatives introduce powers of $\log y=-\log p$. The first cancellation in \Eq{iv:slices} therefore persists. Exchanging the incident points interchanges $p$ and $q$, proving (ii).

What value does the packet take on the incident geodesic?

There the integration interval in \Eq{iv:packet} shrinks to a point. Differentiating its upper limit gives
\begin{equation}
 \psi(1/y,y)=g(\log y),\qquad T_\delta[\psi]=\widehat g(\delta)>0 .
\end{equation}
Finally, with reference energy $\omega_*$ in the Mellin transform, choose the mass profile
\begin{equation}
 \Psi(M,v)=M^{-2}\mathrm e^{-a\log^2(M/(2\omega_*))}\psi(v).
\end{equation}
The invariant measure is proportional to $M^3\dd M\,\dd V$. The state is normalisable, with every positive energy moment finite, and its reduced Mellin overlap is
\begin{equation}
 \frac12\sqrt{\frac\pi a}\,\mathrm e^{-(\lambda_0+\lambda_\infty)^2/(4a)}
 \widehat g(\lambda_0-\lambda_\infty)>0 .
\end{equation}
The cancellations hold at every $M>0$.
\end{proof}

We verify the regularity and decay of the packet in the Supplemental Material~\cite[Sec.~SII~G]{SM}. There we also give choices of $P$ and $g$ for which, at fixed mass, the same construction satisfies \Eq{iv:weight} for every $c>0$ at any prescribed $0<\alpha<1/2$.

In Theorem~\ref{thm:invisible} we fixed the incident conformal dimensions and obtained vanishing of the celestial transform \emph{everywhere on the sphere} at the exchanged dimensions. In Theorem~\ref{iv:universal} we may vary both incident conformal dimensions independently. The same packet annihilates every integrated residue and every descendant at \emph{both incident points}.

\subsection{A point and an open patch of sky}
How important is it that we have prescribed the incident directions? Can the same packet remain invisible to the residues if we allow the beams to turn through an arbitrarily small angle?

Already the lowest residue gives an answer.

\begin{proposition}\label{iv:cap}
At fixed $M>0$, let $\psi\in\mathscr E(H^3)$. Suppose that the residue at $\Delta=2+\mathrm i\delta$ vanishes for incident momentum directions $\vec n,-\vec n$, with $\vec n$ ranging throughout a nonempty open cap, and for a set of nonzero real $\delta$ possessing a finite accumulation point. Then $\psi=0$.
\end{proposition}
\begin{proof}
The Jacobi polynomial of degree zero is unity. Rotating the beam axis in \Eq{iv:jacobi} gives
\begin{equation}
 r_0^+(\delta;\vec n)=-2\pi(1+\mathrm i\delta)
 \int_{H^3}\dd V\,\overline\psi(v)(v^0+\vec v\cdot\vec n)^{\mathrm i\delta}.
\end{equation}
Apart from the prefactor, this is the celestial transform of $\overline\psi$ at the point $-\vec n$ and dimension $-\mathrm i\delta$.

The decay of the packet makes the transform entire in the conformal dimension. By the identity theorem it vanishes at every dimension throughout the antipodal cap. In particular, both shadow partners of dimensions $1\pm\mathrm i\lambda$ vanish there.

Lemma~\ref{lem:shadowpair} of \Sec{sec:celestialsupport} gives their vanishing on the entire sphere for almost every $\lambda\ne0$, hence by continuity for every such $\lambda$. Plancherel inversion gives $\psi=0$.
\end{proof}

The distinction between a point and an open cap is essential. Keep the outgoing packet of Theorem~\ref{iv:universal} fixed and differentiate the residues with respect to the orientation of the incident axis. Each differentiation of \Eq{iv:jacobi} introduces components of the worldvelocity. Since $|\vec v_\perp|^2=pq-1$, azimuthal integration leaves the same vanishing polynomial moments in \Eq{iv:slices}~\cite[Sec.~SII~H]{SM}.

The difficulty arises already for two free massless scalars.\footnote{Discrete expansions of massless radiative data~\cite{FPR} or of a massless Wightman function~\cite{CMS} concern different completeness questions. Here we have investigated the replacement of the continuous two-particle decomposition by the residues of its scalar OPE kernel.}
At a prescribed beam axis every residue and every derivative of the residues with respect to the orientation of that axis may vanish for all incident conformal dimensions, although the reduced overlap with the incident pair is strictly positive.

\emph{Allow the beam axis to range over an arbitrarily small open patch of sky, and the lowest residue alone, known as a function of direction and of the difference of the incident Mellin parameters, determines the packet at fixed invariant mass.}

\section{The second particle}\label{sec:second}
Suppose the celestial decomposition is complete and we retain every conformal dimension, every celestial point and all remaining representation labels and multiplicities. We can then recover the state $\mathcal A\vac$. Have we learnt how $\mathcal A$ acts upon adding a second particle?

An annihilation operator kills the vacuum. Its adjoint creates a particle. Would knowing the vacuum vectors of both suffice?

\subsection{Asymptotic products and the scattering vacuum}

KP associate a celestial primary with the state it creates from the scattering vacuum~\cite[Eq.~(3.8)]{KP}. Does this state determine the operator~\cite{Crawley}?

\begin{definition}[Asymptotic products]\label{def:asym}
For stable massless scalars with a common scattering vacuum and the same one-particle identification in both scattering representations, write
\begin{equation}
 A_i=a^\dagger_{\rm in}(f_i),\qquad B_j=a_{\rm out}(f_j).
\end{equation}
The $f_i$ are smooth packets of compact momentum support away from zero, which we call hard packets. A product involving both incoming and outgoing operators is \emph{mixed}.
\end{definition}

Since the Mellin transform superposes energies along a fixed null ray, we may work with momentum packets whilst retaining the distinction between disjoint celestial regions. Their Mellin transforms are entire in the conformal dimension and need not belong to the compactly supported test space of \Eq{smearing}~\cite[Sec.~SI~G]{SM}. As before, incoming directions are antipodal to the corresponding radial directions at $\Scri^-$.

Consider the scattering amplitude
\begin{equation}\label{pairamplitude}
\begin{aligned}
 \mathcal A_{34;12}&:=\bravac B_4 B_3 A_1 A_2\vac\\
 &=\langle B_3^\dagger B_4^\dagger\Omega\mid A_1 A_2\Omega\rangle .
\end{aligned}
\end{equation}
An incoming two-particle state need not belong to the domain of every outgoing annihilator. The scalar product on the right requires only the existence of the two scattering states. We understand such matrix elements in this sense whenever necessary. Adjoints of mixed products denote formal adjoints.

\begin{definition}[Vacuum state--operator correspondence]\label{def:faithful}
On a space of operators defined on $\vac$, the assignment $\mathcal A\mapsto\mathcal A\vac$ is \emph{faithful} if
\begin{equation}
 \mathcal A\vac=\mathcal B\vac
 \quad\Longrightarrow\quad \mathcal A=\mathcal B .
\end{equation}
\end{definition}

The complete celestial decompositions of the two states in \Eq{pairamplitude} determine their scalar product. Can we recover the same amplitude by first decomposing the state created by $B_3A_1$?

\subsection{Adding the second particle}

Choose four mutually disjoint angular regions. Let the particles approach along directions in the first two and emerge along directions in the remaining two.

Compare $B_3A_1$ and $A_1B_3$. Clearly $A_1B_3\vac=0$. The opposite ordering also gives zero, since a single particle cannot be deflected in the scattering vacuum. For the same reasons the adjoints of both products annihilate the vacuum.

Introduce now the second particle and compare
\begin{equation}\label{mixedorderings}
\begin{aligned}
 &\bravac B_4(B_3A_1)A_2\vac,\\
 &\bravac B_4(A_1B_3)A_2\vac .
\end{aligned}
\end{equation}

\begin{theorem}\label{thm:second}
Assume translation covariance of the asymptotic operators and the spectrum condition. Choose the packets in Definition~\ref{def:asym} with mutually disjoint closed angular supports. For $C=[B_3,A_1]$ we have
\begin{align}
 C\vac=C^\dagger\vac&=0,\label{vacuumcommutator}\\
 \bravac B_4 C A_2\vac&=\mathcal A_{34;12}.\label{mixed}
\end{align}
The second equality holds also as a form.
\end{theorem}
\begin{proof}
For $i=1,2$ every four-momentum transferred by $B_3A_i$ is spacelike,
\begin{equation}
 (p_i-p_3)^2=-2E_i E_3(1-\vec n_i\cdot\vec n_3)<0.
\end{equation}
Neither this transfer nor its opposite can be the four-momentum of a state created from the vacuum. Hence $B_3A_i\vac=A_i^\dagger B_3^\dagger\vac=0$.

Put $u=A_2\vac$ and $v=B_4^\dagger\vac$. In the commutator form
\begin{equation}\label{mixedform}
 C[v,u]=\langle B_3^\dagger v\mid A_1u\rangle
       -\langle A_1^\dagger v\mid B_3u\rangle
\end{equation}
the first term is the deflection amplitude. The second vanishes.
\end{proof}

With a second particle the transfer $p_1-p_3$ can equal $p_4-p_2$, the difference of two physical momenta. Whenever deflection occurs with nonzero amplitude, interchanging the two operators in \Eq{mixedorderings} costs the entire amplitude~\cite{CDJ}.

Suppose we have determined the complete celestial decomposition of $C\vac$. Every coefficient vanishes. Which of these coefficients could tell us how the second particle scatters?

In fact we can determine how much information escapes the vacuum assignment.

Allow the packets to overlap and subtract the one-particle contraction,
\begin{equation}\label{centredcommutator}
 D_{31}=[B_3,A_1]-\langle f_3\mid f_1\rangle I.
\end{equation}
Both $D_{31}$ and $D_{31}^\dagger$ annihilate the vacuum.

Let $S_{22}$ denote the elastic scattering operator and put $T=I-S_{22}$. The scattering operator after subtraction of the free contribution is thus $-T$. For identical bosons extend $T$ by zero on the antisymmetric sector.

\begin{proposition}[Reconstruction of elastic scattering]\label{prop:reconstruct}
For identical scalar bosons the one-particle matrix elements of the $D_{31}$ determine $T$ uniquely. It suffices to know the matrix elements of $[B_3,A_1]$ for $f_1,f_3$ of disjoint angular supports, with the remaining packets arbitrary.
\end{proposition}
\begin{proof}
With the usual Fock normalisation, subtracting both disconnected contractions gives
\begin{equation}\label{centredform}
\begin{aligned}
 D_{31}[v,u]
 ={}&\mathcal A_{34;12}\\
 &-\langle f_3\mid f_1\rangle\langle f_4\mid f_2\rangle\\
 &-\langle f_3\mid f_2\rangle\langle f_4\mid f_1\rangle\\
 ={}&-2\bra{f_3\otimes f_4}T\ket{f_1\otimes f_2}.
\end{aligned}
\end{equation}
The first assertion follows by density.

For the second choose $f_3,f_4$ of disjoint closed angular supports. By a smooth partition of unity write $f_1=g_3+g_4$, with $g_j$ supported away from $f_j$. We know the contribution of $g_3$. For that of $g_4$ interchange the outgoing particles on the right of \Eq{centredform} and use Bose symmetry. Such outgoing products span a dense subspace.
\end{proof}

\emph{The entire elastic scattering operator after subtraction of the free contribution can thus be recovered from matrix elements of mixed commutators which, together with their adjoints, annihilate the vacuum.}

On a common invariant domain we can multiply $C\vac=0$ on the left. We cannot infer that $CA_2\vac=0$. In an algebra acting on such a domain, multiplication descends to vacuum equivalence classes precisely when the operators annihilating the vacuum form a two-sided ideal~\cite[Sec.~SIII~B]{SM}.

Even without a common product domain, \Eq{mixed} exhibits the difficulty with substituting the expansion of $B_3A_1\vac$ for the mixed product inside a four-point function.

\subsection{What is required of crossing?}

KP envisage imposing the Euclidean crossing equations on celestial correlators~\cite[p.~44]{KP}.

\begin{definition}[Celestial crossing]\label{def:celcross}
The OPE decompositions of the same four-point function in different channels must agree on their common domain, with the corresponding permutations of external labels and pairings of intermediate representations~\cite[Eq.~(2.14)]{Gadde}. Schematically,
\begin{equation}\label{celpairings}
 \mathcal G_{12|34}=\mathcal G_{13|24}=\mathcal G_{14|23}.
\end{equation}
For distributions we require equality on a common space of tests.
\end{definition}

Changing the association of a product need not involve interchanging two asymptotic operators. We have just seen that interchanging them can cost an entire scattering amplitude.

In radial quantisation we obtain a conformal block expansion by inserting a complete set of states between two pairs of operators. Can we do likewise with the scattering states?

Keep the incoming and outgoing signs fixed. If translation covariance assigns the intermediate state the total signed four-momentum of the pair, the three channels require respectively
\begin{equation}
 p_1+p_2,\qquad p_1-p_3,\qquad p_1-p_4.
\end{equation}
The first is the total incident four-momentum. The other two are momentum transfers.

In the $(13)$ channel a causal transfer requires $p_3=cp_1$. For $M^2=(p_1+p_2)^2>0$, momentum conservation gives
\begin{equation}\label{causaltransfer}
 0=p_4^2=[p_2+(1-c)p_1]^2=(1-c)M^2 .
\end{equation}
Thus $p_3=p_1$. Already a resolution of this channel by physical states with real four-momenta excludes deflection. The $(14)$ channel would require $p_4=p_1$. A single labelled kernel admitting both resolutions has no timelike support. For a full kernel symmetric in the outgoing particles either support condition implies the other~\cite[Sec.~SIII~C]{SM}.

Equation~\eqref{causaltransfer} also answers a question left by Proposition~\ref{prop:reconstruct}. How much information do we lose if we insist that \emph{all four} angular supports be mutually disjoint?

Two bounded scalar Bose scattering operators commuting with common spacetime translations and agreeing in every such experiment can differ only by multiplication by an essentially bounded function of the unordered momentum pair. Indeed their difference is supported on the diagonal of the unordered pair space, apart from the collinear locus of measure zero~\cite[Sec.~SIII~C]{SM}. Conversely, no such multiplication operator contributes to deflection.

Even this ambiguity disappears if both subtracted kernels consist solely of the four-momentum conservation delta function times a locally bounded reduced amplitude. The forward point has zero solid angle on the outgoing sphere.

KP do not require real causal intermediate momenta. A decomposition of the physical two-particle Hilbert space therefore leaves open which representations to insert in the mixed channels and how to pair them. Analytic continuation and representations admitting spacelike exchange remain possibilities~\cite{Chang}.

\subsection{Rearranging the four external particles}

Suppose we supply the entire scattering operator and relinquish the requirement of causal intermediate momenta. Can we assign a vector in some Hilbert space to each new pair and recover the scattering amplitude by taking their scalar product?

Allow forward scattering and subtract the free contribution~\cite{Cross}. In the original pairing, boundedness gives
\begin{equation}\label{pairbound}
 |\bra{\Psi_{\rm out}}T\ket{\Psi_{\rm in}}|
 \le\|T\|\,\|\Psi_{\rm out}\|\,\|\Psi_{\rm in}\|.
\end{equation}
Write $\mathcal H_1=L^2(\mathcal N_+,\dd\mu)$ for the one-particle Hilbert space on the future massless shell, with $\dd\mu(p)=\dd^3p/(2|\vec p|)$. Combine now particles $(1,3)$ and $(2,4)$. Each pair contains an incoming ket and an outgoing bra. For
\begin{equation}
 X=\ket{f_1}\bra{f_3},\qquad Y=\ket{f_2}\bra{f_4}
\end{equation}
we have
\begin{equation}\label{matrixunit}
\begin{aligned}
 \mathfrak B_T(X,Y)&:=\tr[T(X\otimes Y)]\\
 &=\bra{f_3\otimes f_4}T\ket{f_1\otimes f_2}.
\end{aligned}
\end{equation}
The matrix element~\eqref{centredform} is $-2\mathfrak B_T(X,Y)$.

If we are to treat the new pairs as Hilbert-space wavefunctions, we must allow superpositions. For orthonormal families on both legs,
\begin{equation}
\begin{aligned}
 X&=\sum_{a=1}^{n}c_a\ket{f_{1,a}}\bra{f_{3,a}},\\
 \|X\|_{\rm HS}^2&=\tr(X^\dagger X)=\sum_{a=1}^{n}|c_a|^2.
\end{aligned}
\end{equation}
Indeed $\mathcal H_1\widehat\otimes\overline{\mathcal H_1}$ is the Hilbert space of Hilbert--Schmidt operators on $\mathcal H_1$. The rank of $X$ is the least number of product terms required to represent it.

\begin{definition}[Bounded rearrangement]\label{def:realign}
The rearrangement $(12),(34)\mapsto(13),(24)$ is bounded if a single constant $C_0$ gives
\begin{equation}\label{realign}
 |\mathfrak B_T(X,Y)|
 \le C_0\|X\|_{\rm HS}\|Y\|_{\rm HS}
\end{equation}
for all smooth finite-rank one-particle operators $X,Y$ of hard momentum support.
\end{definition}

Why require this estimate? Suppose the new pairs determined intermediate Hilbert-space vectors through bounded linear maps $L,R$, with
\begin{equation}\label{pairmaps}
 \mathfrak B_T(X,Y)=\langle L\overline X\mid RY\rangle .
\end{equation}
Equation~\eqref{realign} would follow from Cauchy--Schwarz. This is an additional requirement on a proposed realisation of crossing.

For four individual packets the estimate follows already from boundedness of $T$. The difficulty arises upon superposition.

Consider the unitary scattering operator $S_{22}=\mathrm e^{\mathrm i\alpha}I\ne I$. Take rank-$n$ orthogonal projections $P_n,Q_n$ supported on disjoint momentum patches. For identical bosons,
\begin{equation}\label{phasepair}
 \mathfrak B_T\left(\frac{P_n}{\sqrt n},\frac{Q_n}{\sqrt n}\right)
 =\frac n2(1-\mathrm e^{\mathrm i\alpha}).
\end{equation}
Both new wavefunctions have unit norm. Neither particle deflects.

There is no conflict with unitarity. Each normalised wavefunction depends on one incoming and one outgoing momentum. These are not the incident and outgoing states of \Eq{pairbound}.

Is the difficulty peculiar to a phase multiplying the identity?

\begin{theorem}[Quantitative obstruction to bounded rearrangement]\label{thm:realign}
Let $S_{22}\ne I$ be a contraction on a massless scalar pair commuting with common spacetime translations. On two fixed separated hard momentum patches we can choose, for every sufficiently large $n$, smooth positive operators $X,Y$ of ranks at most $n$ satisfying
\begin{equation}\label{realignratio}
 \boxed{\frac{|\mathfrak B_T(X,Y)|}
 {\|X\|_{\rm HS}\|Y\|_{\rm HS}}\ge c n^{1/3},\qquad c>0.}
\end{equation}
Each operator is supported on the square of its respective patch.
\end{theorem}

We now use two patches, each occurring on an incoming and an outgoing leg. The incident particles remain separated whilst the momentum transfer may become arbitrarily small.

\begin{proof}
For identical bosons extend $S_{22}$ by the identity on the antisymmetric sector, equivalently extending $T$ by zero. Put $B=\operatorname{Re}T=(T+T^\dagger)/2$. Contractivity gives
\begin{equation}
 2B-T^\dagger T=I-S_{22}^\dagger S_{22}\ge0.
\end{equation}
Since separated smooth product packets span a dense subspace, some normalised $g=\psi\otimes\eta$ satisfies $b=\langle g,Bg\rangle>0$.

Unlike the calculation of \Sec{sec:residues}, we now allow the invariant mass to vary. The total four-momentum of two nonparallel massless particles has four independent components. Its probability density in $g$ is bounded~\cite[Sec.~SIII~D]{SM}. Hence the spectral measure $E_P$ of the total four-momentum satisfies
\begin{equation}
 \|E_P(\Delta)g\|^2\le C_g|\Delta|
\end{equation}
for every Borel set $\Delta$ of volume $|\Delta|$.

Subdivide either one-particle patch into $O(h^{-3})$ momentum cells of width $h$, in fixed momentum units. Using smooth partitions of unity of bounded overlap, write
\begin{equation}
 \psi=h^{3/2}\sum_i\psi_i,\qquad
 \eta=h^{3/2}\sum_j\eta_j,
\end{equation}
where the individual packets have uniformly bounded norms and are supported in the respective cells.

For $w_{ij}=\psi_i\otimes\eta_j$ the total four-momentum lies in a region $\Delta_{ij}$ of volume $O(h^4)$. Since $B$ commutes with the total momentum projections,
\begin{equation}
\begin{aligned}
 |\langle w_{ij},Bg\rangle|^2
 &\le\langle w_{ij},Bw_{ij}\rangle
 \|B\|\,\|E_P(\Delta_{ij})g\|^2\\
 &\le Ch^4\langle w_{ij},Bw_{ij}\rangle .
\end{aligned}
\end{equation}
Put
\begin{equation}\label{cellwitness}
 X_h=\sum_i\ket{\psi_i}\bra{\psi_i},\qquad
 Y_h=\sum_j\ket{\eta_j}\bra{\eta_j}.
\end{equation}
Since $g=h^3\sum_{ij}w_{ij}$ contains $O(h^{-6})$ terms, Cauchy--Schwarz gives
\begin{equation}\label{realignlower}
\begin{aligned}
 b^2&\le C\sum_{ij}|\langle w_{ij},Bg\rangle|^2\\
 &\le C'h^4\operatorname{Re}\mathfrak B_T(X_h,Y_h).
\end{aligned}
\end{equation}
Bounded overlap keeps both operator norms bounded. The product of their Hilbert--Schmidt norms is therefore $O(h^{-3})$. Taking $h$ a sufficiently large fixed multiple of $n^{-1/3}$ proves \Eq{realignratio}.
\end{proof}

The exponent arises because the total four-momentum has four independent components, whereas the momentum of either particle has only three.

We have used neither elastic unitarity nor any particular form of the interaction. The two assignments in \Eq{pairmaps} cannot both be linear and continuous in the Hilbert norms of the pairs, even after passage to a unitarily normalised celestial basis.

\subsection{Small momentum transfer}

Must the scattering amplitude itself be singular?

Suppose the kernel of $T$ consists solely of
\begin{equation}\label{regularamp}
 \delta^{(4)}(p_1+p_2-p_3-p_4)\,\mathcal M,
\end{equation}
with $\mathcal M$ locally essentially bounded on the hard timelike conservation surface.

Throughout this and the following subsection restrict each momentum to a compact box $K_i$ away from zero energy, with uniformly separated incident directions. Write $K=K_1\times\cdots\times K_4$. Absorb the one-particle measure densities into the momentum kernels. Denoting the resulting kernel of $X$ with respect to Lebesgue measure by $K_X$, put
\begin{equation}
 \|X\|_s=\|K_X\|_{H^s(\R^6)}.
\end{equation}
Thus $\|X\|_0=\|X\|_{\rm HS}$. Increasing $s$ controls how rapidly the wavefunction may vary with momentum.

\begin{theorem}[Sharp regularity threshold]\label{thm:sharp}
Under the hypotheses of Theorem~\ref{thm:realign} and \Eq{regularamp}, let $s,t\ge0$. The estimate
\begin{equation}\label{sobolevpair}
 |\mathfrak B_T(X,Y)|\le C_K\|X\|_s\|Y\|_t
\end{equation}
holds on every such $K$ if and only if
\begin{equation}\label{thresholdpair}
 \boxed{s+t\ge1.}
\end{equation}
Where the transferred three-momentum is bounded away from zero the Hilbert--Schmidt norms suffice.
\end{theorem}
\begin{proof}
Both momenta in each term of \Eq{cellwitness} belong to the same cell. The kernel of $X_h$ is $O(h^{-3})$ on a region of six-dimensional volume $O(h^3)$. Rescaling fixed smooth cutoffs, each derivative costs at most one further power of $h^{-1}$. By interpolation,
\begin{equation}
 \|X_h\|_s\le C_sh^{-3/2-s},\qquad
 \|Y_h\|_t\le C_th^{-3/2-t}.
\end{equation}
Equation~\eqref{realignlower} would require $h^{-4}\lesssim h^{-3-s-t}$, proving necessity.

Conversely, write $\vec p_1=\vec p$, $\vec p_2=\vec k$ and $\vec q=\vec p_1-\vec p_3=\vec p_4-\vec p_2$. Energy conservation equates the two transfers,
\begin{equation}
 |\vec p|-|\vec p-\vec q|=|\vec k+\vec q|-|\vec k|.
\end{equation}
At fixed $\vec q\ne0$ put $r=|\vec k|$, $r'=|\vec k+\vec q|$. Taking $\vec q$ as polar axis gives
\begin{equation}
 \dd^3k=\frac{rr'}{|\vec q|}\,\dd r\,\dd r'\,\dd\phi .
\end{equation}
The delta function fixes $r'-r$. On either leg the density of transferred energies is consequently bounded by a constant times $1/|\vec q|$.

Put $F_{\vec q}(\vec p)=K_X(\vec p,\vec p-\vec q)$ and $G_{\vec q}(\vec k)=K_Y(\vec k,\vec k+\vec q)$. Cauchy--Schwarz on the conservation surface gives
\begin{equation}\label{weighted}
 |\mathfrak B_T(X,Y)|
 \le C_K\int\frac{\dd^3q}{|\vec q|}\,
 \|F_{\vec q}\|_2\|G_{\vec q}\|_2 .
\end{equation}
For $s+t=1$ we write $|\vec q|^{-1}=|\vec q|^{-s}|\vec q|^{-t}$ and apply Cauchy--Schwarz and the fractional Hardy inequality in $\vec q$~\cite[Secs.~SIII~E--F]{SM}. Higher orders follow by inclusion. Away from zero transfer Cauchy--Schwarz alone suffices.
\end{proof}

Where did we lose a derivative? Since
\begin{equation}
 \big||\vec p|-|\vec p-\vec q|\big|\le|\vec q|,
\end{equation}
the range of transferred energies shrinks to zero with $|\vec q|$. Its density can consequently grow as $1/|\vec q|$, even for a smooth reduced amplitude.

All four particles may remain hard. It is the momentum transfer that becomes small.

The proof requires only one derivative in the transferred three-momentum, shared between the two wavefunctions. Either may supply the entire derivative.

Could we restore continuity by modifying the amplitude at exactly forward scattering?

Exclude forward scattering altogether. For any fixed $L>1$ require each of the two kernels in \Eq{weighted} to vanish outside the annulus $\rho<|\vec q|<L\rho$. On suitable fixed separated patches the best constant in \Eq{sobolevpair} for these smooth finite-rank tests satisfies
\begin{equation}\label{annularpair}
 \boxed{C_{s,t}(\rho,L)\asymp\rho^{s+t-1}}
\end{equation}
as $\rho\downarrow0$, with constants which may depend on $s,t,L$~\cite[Sec.~SIII~I]{SM}.

At fixed total four-momentum the allowed outgoing directions occupy a narrow ring of solid angle of order $\rho^2$. The angular kernel of $B=\operatorname{Re}T$ need not be pointwise positive. Positivity of the operator nevertheless ensures that, for a suitable incident packet, the contribution integrated over these rings and divided by $\rho^2$ has a strictly positive limit~\cite[Sec.~SIII~I]{SM}. No pointwise value of the amplitude at forward scattering is required.

In particular, the best Hilbert--Schmidt constant grows as $1/\rho$, however close to unity we choose $L$.

\emph{No distribution supported at exactly forward scattering can restore continuity below the threshold of Theorem~\ref{thm:sharp}.}

\subsection{Correlations between the external particles}

Instead of controlling how rapidly the wavefunctions vary with momentum, can we control the correlations between the two constituents of each new pair?

In the singular-value decomposition
\begin{equation}
 X=\sum_a\sigma_a\ket{u_a}\bra{v_a},\qquad
 \|X\|_{\rm HS}^2=\sum_a\sigma_a^2,
\end{equation}
the two families are orthonormal. The $\sigma_a$ give the weights of the orthogonal product components.

Retain at most $n$ components in either pair and normalise both Hilbert--Schmidt norms to unity. By \Eq{weighted} the contribution from $|\vec q|\ge\rho$ is bounded by $C_K/\rho$.

At fixed incident momenta the measure of the conservation surface inside $|\vec q|<\rho$ is $O_K(\rho^2)$, since the gradient of the energy constraint at zero transfer is $\widehat p-\widehat k\ne0$, where hats denote unit vectors. The same estimate holds at fixed outgoing momenta. Cauchy--Schwarz and $\sum_a\sigma_a\le\sqrt n$ on either leg give~\cite[Sec.~SIII~E]{SM}
\begin{equation}
 |\mathfrak B_T(X,Y)|\le C_K(n\rho^2+\rho^{-1}).
\end{equation}
Taking $\rho$ proportional to $n^{-1/3}$ gives the matching upper bound $C'_Kn^{1/3}$. The exponent in Theorem~\ref{thm:realign} is therefore optimal for regular reduced amplitudes.

\noindent\begin{minipage}{\linewidth}
\setlength{\parindent}{1em}
\indent Must both pairs contain increasingly many product components?

\begin{proposition}[Unequal ranks]\label{prop:unequal}
Under the hypotheses of Theorem~\ref{thm:sharp}, let $\mathcal C_{r,s}(K)$ be the supremum of $|\mathfrak B_T(X,Y)|$ for Hilbert--Schmidt normalised tests of ranks at most $r,s$, respectively. For $1\le r\le s$,
\begin{equation}\label{unequalbound}
 \boxed{\mathcal C_{r,s}(K)
 \le C_K\min\{r^{1/2},r^{5/18}s^{1/18}\}.}
\end{equation}
On suitable fixed separated patches the reverse inequality holds with a positive constant, even for positive tests.
\end{proposition}
\end{minipage}\par\smallskip

The geometry responsible for the unequal powers can be seen in the construction of Theorem~\ref{thm:realign}. Confine the first momentum to a cap of angular radius $A$ about $\vec e$ and use cells of width $h\le A$, in fixed momentum units. When both momenta on this leg occupy the same cell,
\begin{equation}
 \omega=|\vec p|-|\vec p-\vec q|
 =\vec e\cdot\vec q+O(Ah).
\end{equation}
By energy conservation the light-cone component $b_{\vec e}(\vec k)=|\vec k|-\vec e\cdot\vec k$ of the second momentum therefore changes by only $O(Ah)$, although its energy and transverse momentum may each change by $O(h)$.

Resolving $b_{\vec e}$ more finely than the transverse components, we may use cells of widths $h,h,Ah$ on the second leg. The numbers of cells on the two legs are now of orders
\begin{equation}
 r\asymp A^2h^{-3},\qquad
 s\asymp A^{-1}h^{-3}.
\end{equation}
Each product cell occupies a four-momentum region of volume $O(Ah^4)$. Repeating the argument of Theorem~\ref{thm:realign} and selecting a suitable angular cap gives a normalised pairing of magnitude at least
\begin{equation}
 c\frac{\sqrt A}{h}\asymp r^{5/18}s^{1/18}.
\end{equation}
The narrowest choice $A=h$ corresponds to $s\asymp r^4$, where the lower bound reaches order $\sqrt r$. We prove the matching upper estimates in the Supplemental Material~\cite[Sec.~SIII~J]{SM}.

In particular, if the rank of either pair remains bounded, no increase in the rank of the other can make the rearranged pairing arbitrarily large.

We may instead retain arbitrarily many components and ask how rapidly their weights must decrease. For $1\le p<\infty$ introduce the Schatten norm
\begin{equation}
 \|X\|_{\mathcal S_p}=\left(\sum_a\sigma_a^p\right)^{1/p}.
\end{equation}
The Hilbert--Schmidt norm corresponds to $p=2$.

\begin{proposition}[Summability of the product components]\label{prop:schatten}
Under the hypotheses of Theorem~\ref{thm:sharp}, the estimate
\begin{equation}
 |\mathfrak B_T(X,Y)|
 \le C_K\|X\|_{\mathcal S_p}\|Y\|_{\mathcal S_p}
\end{equation}
holds on every admissible product of momentum boxes if and only if
\begin{equation}
 \boxed{1\le p\le\frac32.}
\end{equation}
\end{proposition}
\begin{proof}
The operators in Theorem~\ref{thm:realign} have bounded operator norms and ranks $O(h^{-3})$. Equation~\eqref{realignlower} would require $h^{-4}\lesssim h^{-6/p}$, giving $p\le3/2$.

For sufficiency arrange the singular values in decreasing order and group the terms with indices $2^i\le a<2^{i+1}$ into $X_i$, and similarly for $Y_j$. Each block retains the respective one-particle momentum supports. Put $a_i=2^{2i/3}\sigma_{2^i}(X)$, and similarly $b_j$ for $Y$.

Since $\|X_i\|_{\rm HS}\le2^{i/2}\sigma_{2^i}(X)$, Proposition~\ref{prop:unequal} gives
\begin{equation}\label{schattenblock}
 |\mathfrak B_T(X_i,Y_j)|
 \le C_K2^{-|i-j|/9}a_i b_j.
\end{equation}
Summability of $2^{-|k|/9}$ and Cauchy--Schwarz bound the sum by $C'_K\|a\|_{\ell^2}\|b\|_{\ell^2}$. Now $\|a\|_{\ell^2}\le\|a\|_{\ell^{3/2}}\lesssim\|X\|_{\mathcal S_{3/2}}$, and similarly for $Y$. Smaller exponents follow by inclusion.
\end{proof}

The singular values are unchanged by independent unitary changes of basis on the two legs. The summability criterion therefore passes directly to a unitarily normalised celestial basis, with the momentum restrictions transported along with the wavefunctions.

A unitary two-particle model with only an $s$-wave phase shift attains the thresholds and deflects particles~\cite[Sec.~SIII~G]{SM}. No assumption of a local field theory enters this example. We treat singular reduced amplitudes separately in Sec.~SIII~K of the Supplemental Material~\cite{SM}.

Return now to the four disjoint caps of Theorem~\ref{thm:second}. With fixed compact energy supports away from zero and a locally bounded reduced amplitude, the original Hilbert norms suffice. Yet the two mixed orderings and their adjoints agree on the vacuum even when their one-particle matrix elements differ by the entire deflection amplitude. Conversely, the phase in \Eq{phasepair} obstructs bounded rearrangement without deflecting either particle.

To reconstruct a celestial OPE we must specify which matrix elements determine its coefficients and in which sense the expansion converges. Answering either question leaves the other open.

\section{What a supertranslation measures}\label{sec:charge}
Suppose that we have prepared a graviton together with its gravitational field. We now wish to prepare a second graviton. Can we do so without changing the supertranslation charge in a region of the celestial sphere traversed by neither particle?

A supertranslation shifts retarded time along the generators of $\Scri^+$ according to $u\mapsto u+tf(z,\bar z)$, where $f$ is a smooth real function on $\CS$. We also write $f(\vec n)$ for its value at $(z,\bar z)$.

Consider two gravitons of energies $E_1,E_2$ travelling in distinct directions $\vec n_1,\vec n_2$. Choose $f$ supported in a cap containing neither direction. Both particle contributions $E_i f(\vec n_i)$ vanish. Gravitational memory, the permanent change in the asymptotic shear, can still contribute to the charge~\cite{PSamp,ACL,CL}.

We wish to compare the full supertranslation charge in this cap when we prepare the first graviton alone and when we prepare the pair. For wave packets we choose the cap to miss the angular supports of both particles.

Let us first ask a simpler question. Given a state and a supertranslation $f$, with what probability will a measurement of the corresponding charge give zero?

\subsection{Can a supertranslation charge have a definite nonzero value?}\label{sec:chargelaw}
Throughout this section $\charge[f]$ denotes the full supertranslation charge, including any contribution from the gravitational field. We shall occasionally consider examples in which the particles account for the entire charge.

Let $U(tf)$ implement the shift. A component of the state carrying charge $q$ acquires the phase $\mathrm e^{\mathrm itq}$. Thus, by varying the strength $t$ of the supertranslation and computing the overlap of the transformed packet with the original one, we obtain the Fourier transform of the probability distribution of the charge.

More precisely, take a strongly continuous unitary representation of the standard Bondi--Metzner--Sachs (BMS) group on a separable Hilbert space, with the usual $C^\infty$ topology on the supertranslations. Assume a covariant joint spectral measure for their charges. Each outcome is a charge profile $\charge$, a real distribution on the sphere. For translations,
\begin{equation}\label{translationweights}
 \charge[1]=P^0\ge0,\qquad \charge[n_i]=P^i,
\end{equation}
where $n_i$ are the Cartesian components of $\vec n$. We assume neither finiteness of statistical moments nor positivity of $\charge[f]$ for general $f\ge0$.

Suppose that we wish to determine the probability that a measurement of the charge gives a value in an interval $B$. The spectral projection $E_f(B)$ of the generator of $t\mapsto U(tf)$ retains precisely the part of the packet carrying charges in this interval. More generally, $B$ may be any Borel subset of $\R$. In a normalised state $\ket w$ this probability is
\[
 \mu_{w,f}(B)=\PP_w\{\charge[f]\in B\}
 =\bra w E_f(B)\ket w .
\]
In particular, $E_f(\{0\})$ projects onto the states of zero charge for this choice of $f$. By the spectral theorem,
\begin{equation}\label{chargeoverlap}
 \bra{w}U(tf)\ket{w}
 =\int_{\R}\dd\mu_{w,f}(q)\,\mathrm e^{\mathrm itq}.
\end{equation}
Could a normalisable state carry a definite nonzero charge for even one choice of $f$?

\begin{theorem}[Distribution of a supertranslation charge]\label{thm:chargelaw}
For every smooth real $f$ and every normalised state $\ket w$ there exists a nonnegative integrable function $\rho_{w,f}$ such that, for every Borel set $B\subset\R$ which does not contain zero,
\begin{equation}\label{chargelaw}
 \PP_w\{\charge[f]\in B\}=\int_B\dd q\,\rho_{w,f}(q).
\end{equation}
The remaining probability is
\[
 \begin{aligned}
 p_{w,f}&=\PP_w\{\charge[f]=0\}
 =\|E_f(\{0\})\ket w\|^2\\
 &=1-\int_{\R}\dd q\,\rho_{w,f}(q).
 \end{aligned}
\]
\end{theorem}

Does this mean that the supertranslation charge must vanish?

Consider an ordinary time translation. Its charge is the energy, since $\charge[1]=P^0$. In a normalisable packet of strictly positive energy the probability of measuring any prescribed value of the energy is zero. Yet a measurement will certainly give a positive result.

The same distinction applies to a general supertranslation. Every prescribed nonzero value of the charge has probability zero. The probability of obtaining \emph{some} nonzero value, however, is $1-p_{w,f}$, which may well be unity.

Thus a normalisable eigenstate of the charge, if one exists, must have eigenvalue zero. The theorem establishes considerably more. Away from zero the probability distribution admits an integrable density.

\begin{proof}
Let $N\subset\R$ be a Borel set of Lebesgue measure zero. Consider a one-parameter family of Lorentz transformations $g_s=\mathrm e^{sX}$ and denote by $Xf$ the variation of $g_sf$ at $s=0$.

If the charge varies at a nonzero rate under a Lorentz transformation, we can locally use the charge itself as the transformation parameter. What restriction does this impose on the probability of finding the charge in a set of Lebesgue measure zero?

We shall first prove that
\begin{equation}\label{nullderivative}
 E_f(N)\le E_{Xf}(\{0\}).
\end{equation}
An inequality between orthogonal projections denotes inclusion of their ranges. In other words, if a measurement of $\charge[f]$ is certain to give a value in $N$, a measurement of $\charge[Xf]$ must give zero with certainty.

For a given charge profile put
\begin{equation}\label{profilecurve}
 b(s)=\charge[g_sf],\qquad b'(s)=\charge[g_sXf].
\end{equation}
We may differentiate since $g_sf$ depends smoothly on $s$ in $C^\infty(\CS)$.

Wherever $b'(s)\ne0$, we can use $b$ itself as a local coordinate. Such points are covered by countably many intervals on which the inverse is Lipschitz. Hence the set of $s$ for which $b(s)\in N$ and $b'(s)\ne0$ has measure zero.

For each fixed charge profile we have excluded this event for almost every $s$. We must now show that at $s=0$ the event has probability zero in the original state.

Let $V(g)$ implement the Lorentz transformations, so that $V(g)U(f)V(g)^{-1}=U(gf)$, and put
\begin{equation}\label{nullprojection}
 \Pi=E_f(N)\bigl[I-E_{Xf}(\{0\})\bigr].
\end{equation}
The two projections commute. By covariance, $V(g_s)\Pi V(g_s)^{-1}$ projects onto precisely the event considered above. Integrating first in $s$ and then over the charge profiles with their probability law in $\ket{w}$, we obtain by Tonelli's theorem
\begin{equation}\label{nullaverage}
 \int_{-1}^{1}\dd s\,
 \bra{w}V(g_s)\Pi V(g_s)^{-1}\ket{w}=0 .
\end{equation}
The integrand is continuous and nonnegative. It therefore vanishes at $s=0$. Since $\ket{w}$ was arbitrary, $\Pi=0$, proving \Eq{nullderivative}.

Now $\{0\}$ itself has Lebesgue measure zero. Applying the same argument to $Xf$ gives
\begin{equation}\label{secondvariation}
 E_f(N)\le E_{Xf}(\{0\})\le E_{X^2 f}(\{0\}).
\end{equation}
What happens if we vary the test successively under boosts and rotations?

Our convention is $(gf)(\vec n')=f(\vec n)/\omega$ when $gq(\vec n)=\omega q(\vec n')$, with $q^\mu(\vec n)=(1,\vec n)$. The infinitesimal boost along the $i$th axis therefore acts by
\begin{equation}\label{testboost}
 K_i f=-D^An_iD_A f-n_i f ,
\end{equation}
where $D_A$ is the covariant derivative of the round metric. Writing $J_i$ for the infinitesimal rotations, we obtain
\begin{equation}\label{testcasimir}
 \begin{aligned}
 \sum_i K_i^2 f&=\Delta_{S^2}f+3f,\\
 \sum_i J_i^2 f&=\Delta_{S^2}f .
 \end{aligned}
\end{equation}
By \Eq{secondvariation}, on the range of $E_f(N)$ all six charges $\charge[K_i^2 f]$ and $\charge[J_i^2 f]$ vanish with probability one. But
\begin{equation}\label{chargecasimir}
 3\charge[f]=\sum_i\bigl(\charge[K_i^2 f]-\charge[J_i^2 f]\bigr).
\end{equation}
Hence $E_f(N)\le E_f(\{0\})$. If $0\notin N$, the two projections are orthogonal and $E_f(N)=0$.
\end{proof}

We can now answer a slightly different question. Could a finite supertranslation give a whole packet the same phase?

A phase $\mathrm e^{\mathrm i\alpha}$ determines the charge only up to the countably many values $(\alpha+2\pi k)/t$, $k\in\mathbb Z$. By Theorem~\ref{thm:chargelaw} the only one of these values which can have positive probability is zero. Thus, for any $t\ne0$,
\begin{equation}\label{phasezero}
 U(tf)\ket{w}=\mathrm e^{\mathrm i\alpha}\ket{w}
 \quad\Longrightarrow\quad E_f(\{0\})\ket{w}=\ket{w}.
\end{equation}
In particular the phase must be unity.

What happens to the components carrying nonzero charge when we perform a large supertranslation?

Since supertranslations commute, $U(tf)$ commutes with every spectral projection $E_h(B)$. Thus for every smooth real $h$ and every Borel set $B$,
\[
 \PP_{U(tf)w}\{\charge[h]\in B\}
 =\PP_w\{\charge[h]\in B\}.
\]
The supertranslation changes none of the probabilities of measuring the charge. It changes the relative phases of the different components of the packet. Indeed, by Eqs.~\eqref{chargeoverlap} and~\eqref{chargelaw},
\[
 \bra w U(tf)\ket w
 =p_{w,f}+\int_{\R}\dd q\,\rho_{w,f}(q)\,\mathrm e^{\mathrm itq}.
\]
The component of zero charge acquires no phase. The contributions from the continuous distribution of charges cancel in the overlap as $|t|\to\infty$, by the Riemann--Lebesgue lemma. Hence
\begin{equation}\label{largecharge}
 \boxed{\displaystyle
 \lim_{|t|\to\infty}\bra{w}U(tf)\ket{w}
 =\PP_w\{\charge[f]=0\}.}
\end{equation}
For an ordinary time translation the overlap therefore tends to zero in every packet of strictly positive energy. The energy distribution remains exactly what it was.

To obtain this cancellation we needed an integrable density away from zero. Excluding nonzero eigenvalues alone would not suffice.

A vanishing charge for one choice of $f$ does not imply that the charge vanishes throughout the cap. The latter assertion requires $\charge[h]=0$ for every smooth $h$ supported there.

Prabhu, Satishchandran and Wald~\cite[Sec.~6.3]{PSW} exclude nonvacuum eigenstates of a supertranslation charge for tests of full support under Hadamard and decay assumptions. Theorem~\ref{thm:chargelaw} uses only the transformation law of the charges and Lorentz covariance. It allows the test to be confined to an arbitrarily small cap, but leaves open the possibility of a zero eigenvalue.

\subsection{The collective charge}\label{sec:collective}
Can a measurement of the full supertranslation charge tell us along which axis the two gravitons travel?

Consider two gravitons of equal energy travelling in opposite directions in their centre-of-momentum frame. Their total four-momentum tells us nothing about the orientation of the beams. Their contributions to the supertranslation charge in \Eq{introbeams}, however, determine this orientation once we know them for all $f$.

Suppose now that the gravitational field accompanying the pair contributes to the charge in such a way that the full charge depends only on the total four-momentum $P^\mu$. We shall call such a charge \emph{collective}.

What form can it take?

In the centre-of-momentum frame no spatial direction is distinguished by $P^\mu=(M,\vec0)$, where $M=\sqrt{P^\mu P_\mu}$. Lorentz covariance therefore requires the collective charge profile $\charge_0$ to be invariant under rotations. Since $\charge_0[1]=M$, averaging the test over rotations gives
\begin{equation}\label{restcollective}
 \charge_0[f]=\frac M{4\pi}\int_{\CS}\dd\Omega\,f .
\end{equation}
Rotational invariance of the state alone would not suffice. It would imply only that the probability distribution of the charge profiles is invariant under rotations.

At this fixed momentum a collective charge gives the state a definite phase under every supertranslation. How is this compatible with Theorem~\ref{thm:chargelaw}?

Let $B_P$ boost $(M,\vec0)$ to $P^\mu$ without rotation and put $f_P=B_P^{-1}f$. The charge in the original frame is $\charge[f]=\charge_0[f_P]$.

Writing $B_P^{-1}q(\vec n)=d\,q(\vec n')$, we have
\begin{equation}\label{chargeboost}
 d=\frac{P^\mu q_\mu(\vec n)}M,\qquad
 f_P(\vec n')=\frac{f(\vec n)}d,\qquad
 \dd\Omega'=d^{-2}\dd\Omega .
\end{equation}
Hence~\cite{BH,CampL,Camp}
\begin{equation}\label{collect}
 \begin{aligned}
 L_P[f]&=\frac M{4\pi}\int\dd\Omega\,f_P\\
 &=\frac{M^4}{4\pi}\int_{\CS}\dd\Omega_{\vec n}\,
 \frac{f(\vec n)}{[P^\mu q_\mu(\vec n)]^3}.
 \end{aligned}
\end{equation}
Thus a collective charge satisfies $\charge[f]=L_P[f]$ for every $f$, independently of the beam direction and helicities~\cite{Mol}. Let $E_{\col}$ project onto $\charge=L_P$. As far as a measurement of the supertranslation charge is concerned, the pair would be indistinguishable from a single massive particle of the same four-momentum carrying the charge in \Eq{collect}.

Return now to our cap traversed by neither graviton. For every nonzero $f\ge0$ supported there, both particle contributions vanish, whereas $L_P[f]>0$. If the charge is collective, the gravitational field must account for the entire charge measured in this cap. Whether the pair must carry a collective charge is a question to which we shall return in \Sec{sec:einstein}.

A normalisable packet, however, superposes different total momenta even if we fix the invariant mass. For a collective charge the supertranslation acts on its momentum wavefunction by
\begin{equation}\label{collectivephase}
 w(P)\longmapsto\mathrm e^{\mathrm itL_P[f]}w(P).
\end{equation}
The phase can vary from one momentum to another whilst leaving the internal state of the pair unchanged.

In fact, for $f\ne0$, $L_P[f]$ cannot be constant on any set of positive mass-shell measure. It is real analytic in $P$ on the shell. Moreover, boosting the pair to arbitrarily high energy in the direction $\vec k$ gives
\begin{equation}\label{chargeboostlimit}
 \lim_{r\to\infty}\frac{L_P[f]}{P^0}=f(\vec k),
 \qquad P^\mu=M(\cosh r,\sinh r\,\vec k).
\end{equation}
Indeed, the kernel in \Eq{collect}, divided by $P^0$, has integral unity and concentrates about $\vec k$. A constant $L_P[f]$ would therefore require $f=0$.

We can now see why the use of boosts in the proof of Theorem~\ref{thm:chargelaw} is essential. We may fix the invariant mass and apply the theorem to a normalisable packet on the mass shell. The theorem need not hold for the conditional probability law of $\charge[f]$ at a prescribed four-momentum, since a boost changes that momentum.

\subsection{Can a supertranslation confined to a cap leave a packet unchanged?}
Suppose first that $f\ne0$ is real analytic. We can then exclude even the zero eigenvalue on the strictly positive-energy sector.

Suppose that $\ket{w}$ belongs to this sector and $p_{w,f}>0$. Since the energy and supertranslation charge projections commute, the normalised vector
\begin{equation}\label{zeropacket}
 \ket{w_0}=\frac{E_f(\{0\})\ket{w}}{\sqrt{p_{w,f}}}
\end{equation}
still has strictly positive energy. In this state $\charge[f]=0$ with probability one. Repeated application of \Eq{nullderivative} gives
\begin{equation}\label{chargewords}
 \charge[X_1\cdots X_k f]=0
\end{equation}
with probability one for every finite word in the six infinitesimal Lorentz transformations. There are only countably many such words.

Thus all derivatives of $g\mapsto\charge[gf]$ vanish at the identity for almost every profile. This function is real analytic since $f$ is analytic on the compact sphere and $\charge$ is a distribution of finite order. Consequently $\charge[gf]=0$ for every $g$ in the connected Lorentz group.

Averaging over rotations with normalised Haar measure $\dd R$ gives
\begin{equation}\label{chargeavg}
 0=\int\dd R\,\charge[Rgf]
 =\frac{P^0}{4\pi}\int\dd\Omega\,gf .
\end{equation}
For $P^0>0$ the spherical mean of every Lorentz transform of $f$ would vanish. Taking $g$ to be an inverse boost and using Eqs.~\eqref{collect} and~\eqref{chargeboostlimit} gives $f=0$, a contradiction.

Hence, by \Eq{largecharge}, for every strictly positive-energy packet and every nonzero real analytic $f$,
\begin{equation}\label{analyticcharge}
 \lim_{|t|\to\infty}\bra{w}U(tf)\ket{w}=0 .
\end{equation}
No restriction on spin was required.

There is an obvious difficulty in applying this result to our original question. A nonzero real analytic function cannot be supported in a proper cap.

Can we dispense with analyticity?

Suppose that the charge comes entirely from the particles. We can prepare two packets whose momentum directions avoid the support of $f$. The supertranslation then leaves their product unchanged. Confining the directions of the particles in this way, however, requires a superposition of infinitely many partial waves.

Let us return to the full supertranslation charge, allowing an arbitrary contribution from the gravitational field consistent with our hypotheses. Can a packet containing only finitely many angular momenta in the centre-of-momentum frame have zero charge with certainty for a shift confined to a cap?

\begin{theorem}\label{thm:noeig}
Let $\ket{w}$ be a nonzero normalisable timelike packet containing only finitely many rest spins $j$ at almost every momentum. The finite set may depend on $P$. For every nonzero smooth real $f$ and every $t\ne0$,
\begin{equation}\label{noeig}
 \boxed{\bigl|\bra{w}U(tf)\ket{w}\bigr|<\langle w\vert w\rangle .}
\end{equation}
\end{theorem}

For each fixed $q\ne0$, Theorem~\ref{thm:chargelaw} gives $\PP_w\{\charge[f]=q\}=0$. Yet for a normalised packet satisfying the hypotheses of Theorem~\ref{thm:noeig},
\[
 \boxed{\PP_w\{\charge[f]\ne0\}>0}\qquad(f\ne0).
\]
Indeed, if the charge vanished with certainty, $U(tf)$ would leave the packet unchanged for every $t$.

However small the cap in which we support the supertranslation, there is a nonzero probability of measuring a nonzero charge. Whether that probability must be unity is a different question.

\begin{proof}
Saturation would require a common phase. By \Eq{phasezero} the charge $\charge[f]$ would vanish with probability one.

At almost every momentum transport the packet and the charge projections to the centre-of-momentum frame~\cite[Sec.~SIV~B]{SM}. Write $\ket{w_P}$ for the corresponding component of the packet and $V(R)$ for the rest rotations. By covariance the charge $\charge_0[Rf_P]$ vanishes with probability one in $V(R)\ket{w_P}$.

Can we infer that it vanishes in the original state $\ket{w_P}$?

Consider the spectral projection onto profiles for which $|\charge_0[Rf_P]|$ stays above a fixed positive threshold throughout a ball of rotations. This projection annihilates $V(R)\ket{w_P}$ in that ball. Since only finitely many spins occur, the rotated vector is analytic in $R$. The projection must therefore annihilate it everywhere, in particular at the identity.

Taking a countable basis of rotation neighbourhoods and positive rational thresholds leaves, with probability one, only profiles satisfying
\begin{equation}\label{allrotationscharge}
 \charge_0[Rf_P]=0\qquad\text{for every }R .
\end{equation}
Averaging over rotations now gives $L_P[f]=0$.

On each mass shell the zero set of $L_P[f]$ has invariant measure zero, by real analyticity and \Eq{chargeboostlimit}. Hence $w_P=0$ almost everywhere, contradicting the hypothesis that $\ket{w}\ne0$.
\end{proof}

The finite-spin hypothesis can be relaxed. Denote by $w_{P,j}$ the projection of $w_P$ onto spin $j$. It suffices that, on a measurable set of momenta carrying positive packet norm, we have for every $j$
\begin{equation}\label{spintail}
 \|w_{P,j}\|\le C_P\exp\left[-\frac{b_P j}{\log(\mathrm e+j)}\right],
 \quad C_P<\infty,\quad b_P>0 .
\end{equation}
The uniqueness theorem of Ganguly and Thangavelu~\cite{GT} then replaces analyticity of the rotation orbit in the proof. Replacing the logarithm by its power $1+\eta$, for any $\eta>0$, already admits counterexamples~\cite[Sec.~SIV~C]{SM}.

Does Theorem~\ref{thm:noeig} mean that the charge in every cap is nonzero with probability one?

Consider two gravitons of equal helicity in an $s$ wave and suppose that only the particles contribute to the charge. In the centre-of-momentum frame their common axis is uniformly distributed. Choose $f$ positive inside a round cap smaller than a hemisphere and zero outside it. If the cap occupies a fraction $d$ of the sphere, the probability that neither graviton traverses it is $1-2d$.

Thus the charge vanishes with probability $1-2d$, although its mean is precisely the collective value in \Eq{restcollective}. For a collective charge the probability of obtaining zero would itself vanish.

The probability $1-2d$ was computed at fixed rest momentum. Both possibilities persist under sufficiently small boosts. We may therefore prepare a normalisable $s$-wave packet with sufficiently small centre-of-momentum velocities for which
\begin{equation}\label{partialzero}
 0<\PP_w\{\charge[f]=0\}<1 .
\end{equation}
Theorem~\ref{thm:noeig} excludes certainty of obtaining zero. It does not exclude a positive probability of obtaining zero.

In this example the response to the supertranslation comes entirely from those orientations for which a particle traverses the cap. It gives no evidence for gravitational memory. A finite sum of partial waves cannot vanish on an open set of beam directions without vanishing identically. We cannot therefore confine both particles to the complement of the cap whilst retaining only finitely many spins.

Theorem~\ref{thm:noeig} alone cannot tell us whether preparing the second graviton has changed the gravitational contribution to the charge there.

There is a further distinction. Even a purely collective charge changes a normalisable packet through the momentum-dependent phase in \Eq{collectivephase}. Yet it preserves every rest spin. A charge which distinguishes different orientations of the beams can change their relative phases and thereby mix partial waves of different angular momenta.

How is the spin of the pair distributed after a supertranslation?

\section{Spin after a supertranslation}\label{sec:spin}

\subsection{How many partial waves must we retain?}\label{spin:scale}

Suppose that the pair carries a collective charge. By \Eq{analyticcharge}, for every nonzero real analytic $f$, a normalisable packet becomes orthogonal to its image under the supertranslation $tf$ as $|t|\to\infty$. Yet, by \Eq{collectivephase}, the probability of measuring any given angular momentum in the centre-of-momentum frame remains unchanged. The loss of overlap can be accounted for entirely by the variation of the phase with the total four-momentum.

What if the charge distinguishes different orientations of the beams? Can we determine, by measuring the angular momentum of the pair after a supertranslation, the probability that the charge is collective?

Consider again two gravitons of equal helicity in an $s$ wave. At fixed four-momentum $P^\mu=(M,\vec0)$ each has energy $M/2$. For beams along $\pm\vec m$ suppose that the charge comes entirely from the particles~\cite{DH},
\begin{equation}\label{pair}
 \charge_{\mathrm{part}}[f](\vec m)
 =\frac M2\bigl[f(\vec m)+f(-\vec m)\bigr].
\end{equation}
In the $s$ wave the mean of $\charge_{\mathrm{part}}[f]$ equals $L_{(M,\vec0)}[f]$ for every $f$. For the quadrupole $f(\vec n)=P_2(n_3)=(3n_3^2-1)/2$, however, the variance is $M^2/5$ in \Eq{pair} and zero for a collective charge.

Write $m_3=\cos\theta$ and normalise the angular wavefunction with respect to $\dd\Omega_{\vec m}$. Under the supertranslation
\[
 \psi(\vec m)=\frac{1}{\sqrt{4\pi}}
 \quad\longmapsto\quad
 \psi_t(\vec m)=\frac{\exp[\mathrm itMP_2(\cos\theta)]}{\sqrt{4\pi}} .
\]
Every orientation of the beams remains equally probable. Neither graviton has been deflected and neither has changed its helicity. How, then, can the pair cease to be in an $s$ wave?

In projecting onto a partial wave we add coherently the amplitudes for the different orientations of the beams, each weighted by the complex conjugate of the corresponding spherical harmonic. The supertranslation changes their relative phases. The phase varies at the rate
\begin{equation}\label{spin:slope}
 \frac{\dd}{\dd\theta}\bigl[tMP_2(\cos\theta)\bigr]
 =-3tM\cos\theta\sin\theta.
\end{equation}
Away from the stationary orientations a change in $\theta$ of order $1/(M|t|)$ suffices to change the phase by an amount of order unity. Since a partial wave of angular momentum $j$ resolves angles of order $1/j$, we expect to need angular momenta of order $M|t|$.

A supertranslation can indeed mix infinitely many Poincar\'e spins~\cite{BH,CL}. How many must we retain to account for a prescribed fraction of the probability?

\subsection{The distribution of spin}\label{spin:law}

Let us return to an arbitrary normalised timelike packet $\ket w$, under the hypotheses of \Sec{sec:charge}. We impose no restriction on its initial angular momentum. Fix a Poincar\'e subgroup and let $j$ denote the total angular momentum in the centre-of-momentum frame. For the two-particle states of \Sec{intro:position} this is the Poincar\'e spin labelling the irreducible representations in their decomposition.

At each four-momentum $P^\mu$ bring the charge and the supertranslation weight to the centre-of-momentum frame. As in \Sec{sec:collective}, write $\charge_0$ for the charge in this frame and $f_P=B_P^{-1}f$.

How rapidly does the charge change when we rotate the weight?

Let $R_{\vec n}(\alpha)$ denote a rotation through $\alpha$ about the unit vector $\vec n$, and let $X_i f_P$ be the variation of $f_P$ under an infinitesimal rotation about the $i$th Cartesian axis. We have
\begin{equation}\label{spin:variation}
 \left.\frac{\dd}{\dd\alpha}
 \charge_0[R_{\vec n}(\alpha)f_P]\right|_{\alpha=0}
 =\sum_i n_i\charge_0[X_i f_P].
\end{equation}
The greatest absolute rate of change, as we vary the rotation axis, is therefore
\begin{equation}\label{spin:response}
 B_f=\left(\sum_{i=1}^3|\charge_0[X_i f_P]|^2\right)^{1/2}.
\end{equation}
For a collective charge $B_f=0$ for every $f$.

What has $B_f$ to do with angular momentum? Rotating the pair after the supertranslation gives, at a given final charge profile, an additional phase relative to rotating it first,
\[
 t\charge_0[R_{\vec n}(\alpha)f_P-f_P]
 =t\alpha\sum_i n_i\charge_0[X_i f_P]+O(|t|\alpha^2).
\]
Thus, for $B_f>0$ and large $|t|$, a rotation through $1/(|t|B_f)$ about a suitably chosen axis suffices to change the phase by an amount of order unity. Since a rotation through an angle of order $1/j$ can appreciably change a state of spin $j$, we are led to expect angular momenta of order $|t|B_f$.

\begin{samepage}
\begin{theorem}[Spin after a supertranslation]\label{thm:spin}
Let $f$ be any smooth real function on the celestial sphere. For the spin $j$ measured in $\ket{w_t}=U(tf)\ket w$,
\begin{equation}\label{spin}
 \boxed{\displaystyle
 \frac{j+1/2}{|t|}
 \xrightarrow[|t|\to\infty]{\text{in distribution}} B_f .}
\end{equation}
There exists a nonnegative integrable function $\rho^B_{w,f}$ such that, for every Borel set $I\subset(0,\infty)$,
\begin{equation}\label{spin:density}
 \begin{aligned}
 \PP_w\{B_f\in I\}&=\int_I\dd b\,\rho^B_{w,f}(b),\\
 \PP_w\{B_f=0\}&=\|Z_f\ket w\|^2 ,
 \end{aligned}
\end{equation}
where $Z_f$ projects onto $B_f=0$.
\end{theorem}
\end{samepage}

On the left-hand side of \Eq{spin} we measure spin in the transformed packet. On the right-hand side we sample the momentum and the full charge jointly in the original packet and evaluate \Eq{spin:response}. We need no simultaneous measurement of spin and supertranslation charge.

\begin{proof}
To determine the probabilities of the different angular momenta irrespective of their magnetic quantum numbers, average the rest rotation $V(R)$ over its axis, keeping the angle $\alpha$ fixed. The average commutes with every rotation. Taking the trace in each irreducible spin representation gives
\begin{equation}\label{spin:character}
 \int_{S^2}\frac{\dd\Omega_{\vec n}}{4\pi}\,
 V(R_{\vec n}(\alpha))
 =\sum_j\frac{\sinc((j+1/2)\alpha)}{\sinc(\alpha/2)}\,\Pi_j .
\end{equation}
Here $\Pi_j$ projects onto spin $j$, $\sinc x=\sin x/x$ and $\sinc 0=1$. The quotient is understood by continuity.

Let us evaluate this average in $\ket{w_t}$. In the rest representation constructed in Appendix~\ref{lowproof}, covariance gives for almost every momentum
\begin{equation}\label{conjugation}
 U(-tf_P)V(R)U(tf_P)
 =U\bigl(t(Rf_P-f_P)\bigr)V(R).
\end{equation}
Choose $\alpha=r/t$, keeping $r$ fixed. As $|t|\to\infty$ the rotation of the original packet tends strongly to the identity. The difference between the two supertranslations, however, has a finite limit,
\begin{equation}\label{spin:smallangle}
 t(Rf_P-f_P)\longrightarrow r\sum_i n_iX_i f_P
 \quad\text{in }C^\infty(S^2).
\end{equation}
Averaging the limiting phase over $\vec n$ gives $\sinc(rB_f)$. Hence, by strong continuity and bounded convergence,
\begin{equation}\label{spin:sinc}
 \lim_{|t|\to\infty}\E_{w_t}
 \sinc\left(\frac{r(j+1/2)}{|t|}\right)
 =\E_w\sinc(rB_f).
\end{equation}
An isotropic vector of length $b$ in $\R^3$ has characteristic function $\sinc(rb)$ at radius $r$. Thus \Eq{spin:sinc} gives convergence of the characteristic functions of vectors with the indicated lengths and uniformly distributed directions. L\'evy's continuity theorem followed by passage to the lengths proves \Eq{spin}.

Why can the limiting distribution have a singular contribution only at zero? Theorem~\ref{thm:chargelaw} concerns a single charge, whereas $B_f$ is the Euclidean norm of three charges. Knowledge of their separate probability distributions would not suffice.

The Lorentz Casimir identity in \Eq{testcasimir} imposes a further restriction. For each fixed charge profile $\charge$, consider the function $g\mapsto B_f(g\charge)^2$ on the Lorentz group. Wherever this function is positive, its derivatives of orders one through four cannot all vanish. We give the calculation in Sec.~SIV~D of the Supplemental Material~\cite{SM}.

Consequently, its critical points at positive values lie in a countable union of smooth hypersurfaces. Elsewhere at positive values we can use $B_f$ itself as a local coordinate. Integrating over Lorentz transformations and using covariance, as in the proof of Theorem~\ref{thm:chargelaw}, gives zero probability to every set of positive values of Lebesgue measure zero. This proves \Eq{spin:density}.
\end{proof}

The choice of Poincar\'e subgroup can affect the spin probabilities at finite $t$. Conjugating the subgroup by a fixed supertranslation $U(h)$ amounts in the proof to replacing $\ket w$ by $U(-h)\ket w$. Since this leaves the joint probability distribution of the charges unchanged, the limiting distribution is the same.

By \Eq{spin:density} every $b_\ast>0$ is a continuity point of the limiting distribution. Thus, for every such $b_\ast$,
\begin{equation}\label{spin:positive}
 \begin{aligned}
 \lim_{|t|\to\infty}\PP_{w_t}\{j\leq b_\ast|t|\}
 &=\|Z_f\ket w\|^2\\
 &\quad+\int_0^{b_\ast}\dd b\,\rho^B_{w,f}(b).
 \end{aligned}
\end{equation}

Let us return to the quadrupole and the $s$ wave at fixed rest momentum. The beam axis is uniformly distributed, so $x=|m_3|$ is uniform on $[0,1]$. By \Eq{spin:slope},
\begin{equation}\label{spin:quadrupole}
 \frac{B_f}{M}=3x\sqrt{1-x^2}.
\end{equation}
This exceeds $a$ on an interval of width $\sqrt{1-2a/3}$. The rotation argument above applies directly in the rest representation and gives, for $0\leq a\leq3/2$,
\begin{equation}\label{example}
 \boxed{\displaystyle
 \lim_{|t|\to\infty}\PP\{j\leq aM|t|\}
 =1-\sqrt{1-\frac{2a}{3}} .}
\end{equation}
The smallest spin cut-off discarding at most a fraction $\epsilon$ of the probability is therefore asymptotic to
\begin{equation}\label{spin:quantile}
 J_\epsilon(t)\sim\frac32(1-\epsilon^2)M|t|,
 \qquad 0<\epsilon<1.
\end{equation}

Every fixed partial-wave truncation retains a probability tending to zero. How rapidly does this probability decrease if we allow the cut-off to grow?

For $J_t\to\infty$ with $J_t/(M|t|)\to0$, we find
\begin{equation}\label{spin:sharp}
 \PP\{j\leq J_t\}\sim\frac{J_t}{3M|t|}.
\end{equation}
This estimate requires a separate calculation of the partial-wave probabilities~\cite[Sec.~SIV~D]{SM}. Weak convergence in \Eq{example} alone would not justify taking $a$ to zero with $t$.

\subsection{Can a measurement of spin identify the collective charge?}\label{spin:identify}

By \Eq{largecharge}, the overlap with the supertranslated packet determines, in the limit of a large shift, the probability that $\charge[f]=0$. The probability concentrated at zero in \Eq{spin:density} concerns a different question. Does the charge remain stationary when we rotate $f_P$?

A collective charge does so for every $f$. Can we recognise a collective charge by choosing a single $f$?

A pair carrying a collective charge need not have spin zero. Its spin distribution, unchanged by the supertranslation, may extend to arbitrarily large $j$. We therefore let the spin cut-off $J_t$ tend to infinity so as to retain the entire collective component in the limit. We let it grow more slowly than $|t|$ to exclude angular momenta which grow in proportion to $|t|$.

\begin{samepage}
\begin{theorem}[Probability of a collective charge]
\leavevmode\label{thm:spincollective}Choose one fixed real analytic weight $f$ with a nonzero spherical harmonic component of some degree $l\geq2$. Let $\ket w$ be any normalised timelike packet. For every spin cut-off satisfying
\begin{equation}\label{spin:cutoff}
 J_t\longrightarrow\infty,\qquad
 \frac{J_t}{|t|}\longrightarrow0,
\end{equation}
we have
\begin{equation}\label{cut}
 \boxed{\displaystyle
 \lim_{|t|\to\infty}\|\Pi_{j\leq J_t}U(tf)\ket w\|^2
 =\|E_{\col}\ket w\|^2 .}
\end{equation}
Here $E_{\col}$ projects onto the charge profiles satisfying $\charge[h]=L_P[h]$ for every smooth real $h$.
\end{theorem}
\end{samepage}

There appears to be an immediate counterexample. Choose $f$ to be a spherical harmonic of degree three. Since $f(-\vec m)=-f(\vec m)$, the two terms in \Eq{pair} cancel for every orientation of the beams. The supertranslation leaves the $s$ wave unchanged, although the charge is noncollective.

Where have we used the fact that $\ket w$ is a normalisable packet?

\begin{proof}
In this example we chose an odd test in the centre-of-momentum frame at a prescribed four-momentum. A normalisable packet superposes different four-momenta even if we fix the invariant mass. Applying the same supertranslation to the whole packet requires us to bring the same $f$ to each of these centre-of-momentum frames. The resulting $f_P$ need no longer be odd.

In fact, for almost every momentum on the mass shell, $f_P$ has a nonzero projection onto \emph{each} spherical harmonic subspace of degree $l\geq2$. The boost recurrence in Appendix~\ref{lowproof} establishes this assertion.

A noncollective rest charge has a nonzero harmonic of some degree above one, since its monopole is fixed by $M$ and its dipole vanishes. At such a momentum the function
\begin{equation}\label{spin:orbit}
 R\longmapsto\charge_0[Rf_P]
\end{equation}
is therefore nonconstant. It is real analytic even for a distributional charge. Its angular derivatives vanish simultaneously only on a set of rotations of Haar measure zero. Rotation covariance and averaging over the rotation group then give (Appendix~\ref{lowproof})
\begin{equation}\label{spin:zero}
 Z_f=E_{\col}.
\end{equation}

There remains a difficulty. A spin growing as $\sqrt{|t|}$, for instance, would contribute at zero to the limiting distribution in \Eq{spin}, yet a cut-off growing as $|t|^{1/4}$ would discard it.

For any fixed $b_\ast>0$, the interval retained in \Eq{cut} eventually lies below $b_\ast|t|$. Hence
\begin{equation}\label{spin:upper}
 \limsup_{|t|\to\infty}
 \|\Pi_{j\leq J_t}\ket{w_t}\|^2
 \leq\PP_w\{B_f\leq b_\ast\}.
\end{equation}
Taking $b_\ast\downarrow0$ gives the upper bound $\|E_{\col}\ket w\|^2$.

On the collective subspace the supertranslation supplies the same phase to every internal state at a given momentum. Moreover, $E_{\col}$ commutes with the rest rotations. Thus
\begin{equation}\label{spin:lower}
 \begin{aligned}
 \|\Pi_{j\leq J_t}\ket{w_t}\|^2
 &\geq\|\Pi_{j\leq J_t}E_{\col}\ket{w_t}\|^2\\
 &=\|\Pi_{j\leq J_t}E_{\col}\ket w\|^2.
 \end{aligned}
\end{equation}
As $J_t\to\infty$ we recover the entire norm of the collective component. This gives the opposite inequality.
\end{proof}

Consider two normalised timelike packets, one carrying a collective charge with certainty and the other having no collective component. Apply the same quadrupole supertranslation to both, keeping $f$ fixed in the original frame. By \Eq{analyticcharge} the overlap of each packet with its own image tends to zero. Yet the probability of finding $j\leq J_t$, with $J_t$ as in \Eq{spin:cutoff}, tends to unity for the first packet and to zero for the second.

Thus, with a single choice of $f$, measurements of spin on repeated preparations determine in the limit the probability that the full charge, gravitational field included, satisfies $\charge[h]=L_P[h]$ for \emph{every} smooth real~$h$.

How essential is analyticity?

For a smooth $f$ supported in a small cap, the directional charge of \Eq{pair} already provides a counterexample to \Eq{spin:zero}. We may choose a normalisable packet for which both beams avoid the cap throughout its momentum support. The supertranslation then leaves the packet unchanged.

Nevertheless, an arbitrarily small perturbation of the test suffices.

\begin{corollary}\label{cor:spin}
Let $f_0$ be any smooth real function and $g$ any real analytic function with a nonzero harmonic of degree $l\geq2$. For all but at most countably many $\lambda\in\R$, \Eq{cut} holds with
\begin{equation}\label{spin:perturbation}
 f=f_0+\lambda g
\end{equation}
for every normalised timelike packet and every cut-off satisfying \Eq{spin:cutoff}.
\end{corollary}

\begin{proof}
If all three angular derivatives of the charge vanish for two distinct values of $\lambda$, they vanish for $g$. Since $Z_g=E_{\col}$, the joint spectral measure gives
\begin{equation}\label{spin:orthogonal}
 (Z_{f_0+\lambda g}-E_{\col})
 (Z_{f_0+\lambda' g}-E_{\col})=0
 \quad(\lambda\ne\lambda').
\end{equation}
Only countably many of these mutually orthogonal projections can be nonzero on a separable Hilbert space. The last part of the proof of Theorem~\ref{thm:spincollective} now applies.
\end{proof}

The exceptional set can be infinite~\cite[Sec.~SIV~D]{SM}. Corollary~\ref{cor:spin} concerns a fixed perturbation. We may also let $\lambda$ tend to zero. For instance, putting $T=|t|/t_0$ for a fixed $t_0>0$, we may take $\lambda=T^{-1/3}$ and $J_t=T^{1/3}$ for every smooth $f_0$~\cite[Sec.~SIV~D]{SM}.

Suppose again that $f_0$ is confined to a cap. Outside it $f_0+\lambda g=\lambda g$. Since $g$ is real analytic and nonzero, it cannot vanish throughout any open set. Thus the supertranslation in Corollary~\ref{cor:spin} extends beyond the cap however small we choose $\lambda\ne0$.

For an arbitrary smooth $f$ we can still determine the probability of $B_f=0$ by measuring spin. If, in addition to \Eq{spin:cutoff}, we require $J_t\geq c|t|^\delta$ for some $c>0$ and $0<\delta<1$, then
\begin{equation}\label{spin:smoothcut}
 \lim_{|t|\to\infty}
 \|\Pi_{j\leq J_t}U(tf)\ket w\|^2
 =\|Z_f\ket w\|^2.
\end{equation}
Indeed, repeated application of the rotation argument of \Eq{nullderivative} shows that on this subspace the angular derivatives of the charge vanish to every order with probability one. Taylor expansion for rotations through $r/J_t$ then shows that the cut retains asymptotically the entire norm of this component. On its orthogonal complement \Eq{spin} implies that the retained norm tends to zero.

For a smooth test the spin on this subspace need not remain bounded, and a more slowly growing cut-off can fail to recover its entire weight. We give the proof and a counterexample in the Supplemental Material~\cite[Sec.~SIV~D]{SM}.

Return now to the fixed analytic weight of Theorem~\ref{thm:spincollective}. If the packet has no collective component, every partial-wave truncation whose largest angular momentum grows sublinearly with $|t|$ retains a probability tending to zero.

If we retain all spins $j\leq J_t$, with $J_t$ satisfying \Eq{spin:cutoff}, the limiting probability of finding the pair among these partial waves is precisely the probability that the full charge coincides with the hard supermomentum associated with the total four-momentum. We have made no assumption about the number of gravitational memory states at given momenta and helicities.

Can we infer which charge the pair must carry from the amplitude for the two gravitons to deflect?

\section{Deflection of two gravitons}\label{sec:deflection}

Can two gravitons deflect if we prepare each with its own gravitational field?

Consider an exclusive transition between two incoming and two outgoing gravitons. If the gravitational memory is unchanged and no other flux contributes, conservation of the distribution of energy over the celestial sphere already forbids the two gravitons to change their directions of motion, apart from an interchange~\cite{PSamp,ACL,CL}. Memory can compensate for the change in the particle contributions to the supertranslation charge.

How much of the required gravitational field can we assign to one graviton before specifying the other?

\subsection{The supertranslation charge of a graviton}\label{deflection:one}

Suppose that we wish to retain the usual description of a graviton as a massless particle of helicity $\lambda=\pm2$. We require that preparing the graviton together with its gravitational field preserve scalar products between one-particle wave packets. Translating, rotating or boosting a packet before preparation must give the same state as doing so afterwards.

In particular, $p^\mu=E q^\mu(\vec n)$ labels the \emph{total} four-momentum of the prepared graviton, field included.

Could the gravitational field contribute to the supertranslation charge in a region of the celestial sphere traversed by no particle?

As in \Sec{sec:charge}, let $\charge$ denote the full supertranslation charge. At almost every momentum $p^\mu$, assume that
\begin{equation}\label{deflection:regular}
 \charge\in H^{-5/2}(S^2)
 \qquad\text{with probability one}.
\end{equation}
This restriction on the angular singularities of the charge allows both the particle contribution $E\delta_{\vec n}$ and the double divergence of a square-integrable memory tensor~\cite{PSamp,KM}. Here $\delta_{\vec n}[f]=f(\vec n)$.

Under these hypotheses, for either helicity~\cite{SM,Mol},
\begin{equation}\label{deflection:ray}
 \boxed{\charge=E\delta_{\vec n}\qquad\text{with probability one}.}
\end{equation}

Why should Lorentz covariance determine the charge so completely?

For an unpolarised graviton the probability distribution of the charge at given momentum is invariant under the little group of $p^\mu$. As we saw in \Sec{sec:spin}, invariance of a probability distribution need not imply invariance of each of its realisations.

Consider, however, the null rotations fixing $p^\mu$. Choose a stereographic coordinate in which the direction of the graviton is at infinity. Null rotations act by translations on the plane representative of a supertranslation,
\begin{equation}\label{deflection:plane}
 \varphi(z,\bar z)=(1+|z|^2)f\bigl(\vec n(z,\bar z)\bigr).
\end{equation}
We can therefore carry a test supported away from the graviton into arbitrarily many disjoint regions approaching its direction. The charges measured with all these transformed tests have identical probability distributions.

The regularity hypothesis \eqref{deflection:regular} enters here. For each original test we can choose a sequence of such families of transformed tests, independently of the charge profile, for which the mean of the squared responses tends to zero almost surely. Truncating the squares at unity before taking expectations, we conclude that the response to the original test vanishes almost surely. We need no assumption about the variance of the charge~\cite[Sec.~SV~A]{SM}.

A countable dense family of tests suffices to conclude that the charge is supported at the direction of the graviton. At the regularity \eqref{deflection:regular} only a delta function and its first angular derivatives are possible there. The four translation charges
\begin{equation}\label{deflection:translations}
 \charge[1]=E,\qquad \charge[n_i]=En_i
\end{equation}
fix the coefficient of the delta function and exclude its derivatives. Since the unpolarised distribution is the average of the two helicity distributions, \Eq{deflection:ray} holds for each helicity separately.

We can in fact weaken \Eq{deflection:regular}. Let $\charge_{\leq L}$ denote the expansion of the charge in spherical harmonics truncated at degree $L$. It suffices that, almost surely,
\begin{equation}\label{deflection:log}
 \|\charge_{\leq L}\|_{H^{-5/2}}^2=o(\log L),
 \qquad L\longrightarrow\infty .
\end{equation}
The distinction between $o(\log L)$ and $O(\log L)$ is essential. At logarithmic growth \Eq{deflection:ray} can fail~\cite[Sec.~SV~A]{SM}.

Equation~\eqref{deflection:ray} determines the supertranslation charge of the prepared graviton. It does not require the gravitational field itself to vanish.

In the momentum representation a supertranslation consequently acts on a prepared one-graviton packet by
\begin{equation}\label{deflection:phase}
 \psi_\lambda(p)\longmapsto
 \mathrm e^{\mathrm itE f(\vec n)}\psi_\lambda(p).
\end{equation}

We have assumed covariance of the preparation under the Poincar\'e group alone. Its covariance under supertranslations follows from the preceding argument.

\subsection{Can independently prepared gravitons deflect?}\label{deflection:independent}

Suppose now that we prepare two gravitons. Does applying a supertranslation separately to each graviton before preparing the pair give the same state as applying it to the prepared pair?

We shall call the preparation \emph{independent} if it does. Performing a separate Mellin integral over the energy of each graviton does not imply this hypothesis.

For an independent preparation the pair acquires the product of the two phases in \Eq{deflection:phase}. More precisely, suppressing the helicity indices, we require that every prepared two-graviton wavefunction transform according to
\begin{equation}\label{deflection:product}
 \begin{aligned}
 \Psi(p_1,p_2)\longmapsto {}&
 \exp\!\left\{\mathrm it
 [E_1f(\vec n_1)+E_2f(\vec n_2)]\right\}\\
 &{}\times\Psi(p_1,p_2).
 \end{aligned}
\end{equation}
Hence its full supertranslation charge at given momenta is
\begin{equation}\label{deflection:sum}
 \charge[f]=E_1f(\vec n_1)+E_2f(\vec n_2).
\end{equation}

Consider first the centre-of-momentum frame. For two gravitons of energy $M/2$ travelling along $\pm\vec m$, we recover \Eq{pair},
\begin{equation}\label{deflection:pair}
 \charge[f]=\frac M2\bigl[f(\vec m)+f(-\vec m)\bigr].
\end{equation}
In \Sec{sec:spin} we used this expression for the particle contribution. We have now obtained it for the full charge, gravitational field included.

How much can we learn about the momenta of the two gravitons by measuring this charge?

Take $f_{ik}(\vec n)=n_i n_k$. The six independent entries of the symmetric matrix
\begin{equation}\label{deflection:axis}
 K_{ik}=\charge[f_{ik}]=M m_i m_k
\end{equation}
are determined by the energy and the quadrupole of the charge. Its eigenspace for the eigenvalue $M$ is the line through $\pm\vec m$, the unoriented beam axis.

We need not even go to the centre-of-momentum frame. Write $P^\mu=p_1^\mu+p_2^\mu$ and $\vec v=\vec P/P^0$. By \Eq{deflection:sum},
\begin{equation}\label{deflection:chord}
 K-P^0\vec v\,\vec v^{\,T}
 =
 \frac{E_1E_2}{P^0}
 (\vec n_1-\vec n_2)(\vec n_1-\vec n_2)^T .
\end{equation}
For distinct directions of motion this matrix determines the direction of the chord joining $\vec n_1$ and $\vec n_2$ on the unit sphere. Since
\begin{equation}\label{deflection:velocity}
 \vec v=\frac{E_1\vec n_1+E_2\vec n_2}{E_1+E_2},
\end{equation}
the chord passes through $\vec v$. Its intersections with the sphere give the two directions, and \Eq{deflection:velocity} determines the ratio of the energies.

Thus the four-momentum and the quadrupole of the full supertranslation charge determine both graviton momenta up to interchange. For distinct directions of motion the reconstruction is continuous as a map into the space of unordered pairs of momenta.

\begin{theorem}[Independent preparation]\label{thm:independent}
Suppose that the incoming and outgoing preparations satisfy \Eq{deflection:phase} and are independent. A bounded scattering map conserving the four-momentum and the five quadrupole charges cannot connect packets supported on disjoint sets of unordered pairs of momenta with distinct directions of motion.
\end{theorem}

\begin{proof}
Let $D$ be a Borel set of values of the four-momentum and quadrupole, and denote the corresponding incoming and outgoing spectral projections by $E^{\rm in}(D)$ and $E^{\rm out}(D)$. Conservation gives
\begin{equation}\label{deflection:spectral}
 E^{\rm out}(D)S=S E^{\rm in}(D).
\end{equation}
By Eqs.~\eqref{deflection:chord} and~\eqref{deflection:velocity} the measured values determine the unordered pair of momenta. We can therefore choose $D$ to retain the entire incident packet and annihilate the outgoing packet. The transition amplitude vanishes.
\end{proof}

Other scattering channels may be open. We have made no assumption of unitarity of the scattering map between the two preparations.

For any finite number of independently prepared massless particles obeying \Eq{deflection:phase}, knowledge of the entire charge profile recovers the positive measure
\begin{equation}\label{deflection:many}
 \charge=\sum_a E_a\delta_{\vec n_a}.
\end{equation}
It determines all the momenta up to permutation whenever the directions are distinct. Coincident directions have zero product mass-shell measure. Additional internal states at given momenta cannot restore momentum redistribution under these hypotheses~\cite[Sec.~SV~C]{SM}.

\subsection{Adding a graviton in the presence of another}\label{deflection:adding}

Perhaps the gravitational field accompanying two gravitons cannot be obtained by preparing each independently.

Can we nevertheless require that a supertranslation supported away from a graviton commute with its creation operator when another graviton is already present?

Consider the incoming and outgoing packets
\begin{equation}\label{deflection:ordered}
 \begin{aligned}
 \ket{w_{\rm in}}&=A_1A_2\vac,\\
 \ket{w_{\rm out}}&=C_3C_4\vac .
 \end{aligned}
\end{equation}
Here $A_2$ prepares the first incoming graviton and $A_1$ adds the second. Similarly, $C_3$ adds a graviton to the one prepared by $C_4$. Taken separately, each of the four preparations obeys \Eq{deflection:phase}.

As before, we label the incoming gravitons by their momentum directions, antipodal to the corresponding radial directions at $\Scri^-$. Let the closed angular supports of the incoming packets be disjoint from those of the outgoing packets. Choose a smooth real $f$ equal to unity in a neighbourhood of both incoming beams and zero in a neighbourhood of both outgoing beams.

An ordinary time translation cannot distinguish the two configurations if their total energies agree. We have chosen a supertranslation which coincides with a time translation along the incident beams and leaves retarded time unchanged along the outgoing beams.

What does it do to the gravitational field?

Since $f-1$ vanishes near both incident beams and $f$ vanishes near both outgoing beams, the one-graviton result gives
\begin{equation}\label{deflection:first}
 \begin{aligned}
 U_{\rm in}(t(f-1))A_2\vac&=A_2\vac,\\
 U_{\rm out}(tf)C_4\vac&=C_4\vac .
 \end{aligned}
\end{equation}

Suppose that we can commute these transformations past the creation of the second graviton on the state already prepared. More precisely, suppose all the following products are defined and that for every real $t$,
\begin{equation}\label{deflection:commute}
 \begin{aligned}
 \relax[U_{\rm in}(t(f-1)),A_1]A_2\vac&=0,\\
 [U_{\rm out}(tf),C_3]C_4\vac&=0.
 \end{aligned}
\end{equation}

These are conditions on the action of the creation operators on \emph{one-graviton states}. Vacuum locality, as defined in \Sec{sec:locality}, does not imply them.

\begin{theorem}[Deflection and the preparation of the second graviton]\label{thm:deflect}
Under Eqs.~\eqref{deflection:first} and~\eqref{deflection:commute}, let $S$ be a bounded scattering map conserving the charge associated with $f$. If the incoming packet has no zero-energy component, then
\begin{equation}\label{deflection:vanish}
 \boxed{\bra{w_{\rm out}}S\ket{w_{\rm in}}=0.}
\end{equation}
\end{theorem}

\begin{proof}
A constant shift of retarded time is a time translation. Hence, writing $H$ for the incoming Hamiltonian,
\begin{equation}\label{deflection:time}
 U_{\rm in}(tf)=\mathrm e^{\mathrm itH}U_{\rm in}(t(f-1)).
\end{equation}
By Eqs.~\eqref{deflection:first} and~\eqref{deflection:commute},
\begin{equation}\label{deflection:contrast}
 \begin{aligned}
 U_{\rm in}(tf)\ket{w_{\rm in}}&=\mathrm e^{\mathrm itH}\ket{w_{\rm in}},\\
 U_{\rm out}(tf)\ket{w_{\rm out}}&=\ket{w_{\rm out}} .
 \end{aligned}
\end{equation}

Thus a measurement of the same supertranslation charge gives the distribution of the total energy in the incoming packet and gives zero with certainty in the outgoing packet.

Conservation requires
\begin{equation}\label{deflection:conserve}
 \begin{aligned}
 \bra{w_{\rm out}}S\ket{w_{\rm in}}
 &=\bra{w_{\rm out}}U_{\rm out}(tf)^\dagger S U_{\rm in}(tf)\ket{w_{\rm in}}\\
 &=\bra{w_{\rm out}}S\mathrm e^{\mathrm itH}\ket{w_{\rm in}} .
 \end{aligned}
\end{equation}
Averaging over $-T\leq t\leq T$ and letting $T\to\infty$, we obtain
\begin{equation}\label{spectator}
 \bra{w_{\rm out}}S\ket{w_{\rm in}}
 =\bra{w_{\rm out}}S E_H(\{0\})\ket{w_{\rm in}},
\end{equation}
where $E_H(\{0\})$ projects onto states of exactly zero energy. By hypothesis this projection annihilates the incoming packet.
\end{proof}

The energies in the packet may approach zero arbitrarily closely. We need no lower bound on the energy and no supertranslation-invariant vacuum.

Under the hypotheses of Theorem~\ref{thm:chargelaw} it suffices that each commutation relation in \Eq{deflection:commute} hold at one nonzero value of $t$. Indeed, by \Eq{phasezero}, invariance under a single nonzero shift implies that the corresponding charge vanishes with probability one. The packet is therefore invariant under every multiple of that shift.

We can strengthen \Eq{spectator} even when we allow a zero-energy component. Suppose that on each side the one-graviton transformation law holds and that every smooth shift supported away from the newly added graviton commutes with its creation operator on the state already prepared. The full charge profile of either preparation is then supported, with probability one, on the union of its two angular supports.

Since the incoming and outgoing angular supports are disjoint, the only charge profile which could occur in both preparations is the identically zero distribution. Denoting the projections onto this profile by $E_{\boldsymbol 0}^{\rm in}$ and $E_{\boldsymbol 0}^{\rm out}$, conservation of all supertranslation charges gives~\cite[Sec.~SV~B]{SM}
\begin{equation}\label{deflection:neutral}
 \bra{w_{\rm out}}S\ket{w_{\rm in}}
 =\bra{w_{\rm out}}E_{\boldsymbol 0}^{\rm out}S E_{\boldsymbol 0}^{\rm in}\ket{w_{\rm in}} .
\end{equation}
Vanishing of the entire charge profile implies zero energy. The converse need not hold under our hypotheses.

How much independence have we abandoned?

The two commutations in \Eq{deflection:commute} suffice for Theorem~\ref{thm:deflect}. They do not establish the product transformation law. Suppose, however, that the commutation property holds for either order of preparation of two angularly separated packets, including packets obtained by applying the one-graviton phases \eqref{deflection:phase}. Suppose also that we can interchange their creation operators on the vacuum for all these packets.

We can then decompose an arbitrary supertranslation into two smooth shifts, each vanishing near one of the two angular supports. Commute the first shift past the creation of one graviton and apply it to the other. Interchange the order of preparation and repeat the argument with the second shift. We recover precisely the product of the one-graviton phases on these separated products. Extension by density to the entire two-graviton Hilbert space requires continuity of the preparation in the two-particle norm~\cite[Sec.~SV~B]{SM}.

Let us return to \Eq{deflection:commute}. If the two gravitons deflect with nonzero amplitude, at least one of these commutation relations must fail, assuming \Eq{deflection:first}, charge conservation and the absence of a zero-energy component.

Thus, on at least one side of the collision, there must be a supertranslation supported away from both gravitons which leaves either of them separately unchanged and yet acts nontrivially on the pair.

\emph{What charge must the pair carry if its deflection amplitude is to agree with Einstein gravity?}

\section{The Einstein limit}\label{sec:einstein}

Consider again the two gravitons approaching one another along the third axis and emerging along the first. For $f(\vec n)=n_3^2$, the particle contribution to the supertranslation charge decreases from $M$ to zero. Conservation requires the gravitational contribution to increase by $M$.

How much did the gravitational field contribute before the collision?

Donnay and Herfray~\cite{DH} have proposed assigning to a dressed configuration the hard supermomentum associated with its total four-momentum $P^\mu$. In the terminology of \Sec{sec:collective}, the full charge would be collective. In the centre-of-momentum frame,
\begin{equation}\label{einstein:rest}
 \charge[f]=L_P[f]=\frac{M}{4\pi}\int_{\CS}\dd\Omega\,f .
\end{equation}
Ordinary four-momentum conservation would then suffice to conserve the full supertranslation charge.

\emph{Can we infer this assignment from Einstein's deflection amplitude?}

Take a closed BMS-invariant two-graviton sector with the usual Bose two-particle Poincar\'e representation and no additional state labels at fixed momenta and helicities. In particular, we allow no independent gravitational memory label distinguishing two states of the same momenta and helicities. We shall compare scattering amplitudes at the same centre-of-momentum energy $M>0$ whilst varying Newton's~constant~$G$.

On the future mass shell $P^\mu P_\mu=M^2$, require that the bounded scattering maps $S_G$ respect the incoming and outgoing BMS actions,
\begin{equation}\label{einstein:bms}
 U_G^{\rm out}(h)S_G=S_G U_G^{\rm in}(h)
\end{equation}
for every BMS transformation $h$. We assume that the representations and scattering maps are specified at this mass for the entire family. The construction of the rest operator, needed since the rest momentum has zero mass-shell measure, is given in Sec.~SVI~A of the Supplemental Material~\cite{SM}.

Prepare the incident gravitons in angular wave packets and examine the amplitude for finding them in two outgoing packets. Denote the incoming and outgoing beam directions by $\vec m$ and $\vec m'$. Since we may interchange the gravitons, the axes coincide when $\vec m'=\pm\vec m$.

We shall say that the \emph{Einstein limit holds between distinct axes} if, in fixed helicity frames, the kernel of
\begin{equation}\label{limit}
 A_G=\frac{S_G-I}{\mathrm iG},\qquad G\longrightarrow0^+,
\end{equation}
converges distributionally to the coefficient of $G$ in the Einstein tree amplitude on the open set $\vec m'\ne\pm\vec m$.

We require this limit for the physical matrix elements. A tree calculation at fixed infrared regulator cannot establish it once the regulator is removed.

\subsection{Can the supertranslation charge determine the beam axis?}\label{einstein:axis}

A supertranslation preserves the total four-momentum of the pair. It could nevertheless change the relative momentum of the gravitons and thereby mix different orientations of the beams.

\begin{theorem}[Deflection and the collective charge]\label{thm:axis}
Suppose that the full supertranslation charge and the unoriented beam axis can be measured simultaneously on both sides of the collision. The Einstein limit between distinct axes then implies that, for all sufficiently small $G>0$,
\begin{equation}\label{einstein:collective}
 \boxed{\charge^{\rm in}=\charge^{\rm out}=L_P
 \quad\text{with probability one}.}
\end{equation}
The incoming and outgoing BMS actions may differ and depend on $G$. Five suitably chosen complex helicity amplitudes smeared with a single angular weight suffice.
\end{theorem}

\begin{proof}
At a given axis the four helicity configurations allow at most four distinct charge profiles. Rotations about the axis cannot permute a finite set of profiles continuously. Each profile must therefore be invariant under these rotations.

A charge common to two distinct axes would be invariant under all rotations and hence equal to the distribution in \Eq{einstein:rest}.

Thus a nonuniform charge determines the beam axis. Conservation prevents any component carrying such a charge from contributing to deflection.

Let $E_{\col,G}^{\rm in}$ and $E_{\col,G}^{\rm out}$ project onto the states carrying collective charge. Between distinct axes the identity kernel vanishes. Conservation of supertranslation charge therefore gives, as an equality of distributional kernels (Appendix~\ref{lowproof}),
\begin{equation}\label{factor}
 A_G(\vec m',\vec m)=E_{\col,G}^{\rm out}(\vec m')A_G(\vec m',\vec m)E_{\col,G}^{\rm in}(\vec m).
\end{equation}
Even an arbitrarily small departure from uniformity would exclude at least one linear combination of helicity states from contributing to deflection.

Rotations about the axis have weights $0,0,4,-4$ on the configurations $++,--,+-,-+$, respectively. A half-turn reversing the axis interchanges the last two. In helicity frames transported by rotations, either collective projection therefore has the form
\begin{equation}\label{einstein:proj}
 E_{\col,G}=\Pi_G\oplus\varepsilon_G I_2,
 \qquad \varepsilon_G\in\{0,1\},
\end{equation}
where $\Pi_G$ is an orthogonal projection on the two equal-helicity configurations. In these frames the matrices representing the collective projections are independent of the beam direction. We may therefore take them outside the angular smearing integral.

Up to helicity phases and a common factor proportional to $1/(\mathsf s\mathsf t\mathsf u)$, the Einstein Born matrix is~\cite{Blas}
\begin{equation}\label{born}
 \begin{pmatrix}
 \mathsf s^4&0&0&0\\
 0&\mathsf s^4&0&0\\
 0&0&\mathsf u^4&\mathsf t^4\\
 0&0&\mathsf t^4&\mathsf u^4
 \end{pmatrix},
\end{equation}
where $\mathsf s=M^2$ and, for scattering angle $\theta$,
\begin{equation}\label{einstein:angles}
 \mathsf t=-\mathsf s\sin^2(\theta/2),\qquad
 \mathsf u=-\mathsf s\cos^2(\theta/2).
\end{equation}
At a right angle the mixed-helicity block has rank one. Nevertheless, smearing with a nonzero, nonnegative smooth weight sufficiently concentrated about our incident and outgoing axes gives an invertible equal-helicity block and a nonzero $+-\to +-$ amplitude.

Denote the similarly smeared equal-helicity block of $A_G$ by $B_G$. Equations~\eqref{factor} and~\eqref{einstein:proj} give
\begin{equation}\label{einstein:smear}
 B_G=\Pi_G^{\rm out}B_G\Pi_G^{\rm in}.
\end{equation}
Convergence of its four entries to the Einstein values makes $B_G$ invertible for sufficiently small $G$. Both projections must be the identity. Convergence of the single mixed-helicity amplitude forces $\varepsilon_G^{\rm in}=\varepsilon_G^{\rm out}=1$. Rotation covariance gives the result at every axis.
\end{proof}

Although agreement with Einstein gravity is required only to first order in $G$, the restriction on the charge is exact.

Five fixed complex-linear angular measurements are optimal if we require only convergence to the Einstein values and allow the incoming and outgoing BMS actions to vary independently with $G$. Four suffice for exact agreement. They also suffice for convergence if the scattering map tends to the identity on the two spin-zero states~\cite[Sec.~SVI~B]{SM}.

For unitary maps on the two-graviton sector tending to the identity in operator norm, four measurements are optimal for convergence to the Einstein values. Three are necessary and sufficient if $\|S_G-I\|=o(\sqrt{GM^2})$, or even if $\|S_G-I\|\leq C\sqrt{GM^2}$ with $C>0$ known before the measurements are chosen. The minimum is also three if, in addition to norm convergence, we require boundedness of $\langle u|A_G|v\rangle$ for each pair of smooth packets supported on separated sets of axes. We prove these assertions in Sec.~SVI~B of the Supplemental Material~\cite{SM}, where we also examine the effect of transitions to other channels.

\subsection{What can we learn from deflection through a nonzero angle?}\label{einstein:distinct}

Suppose now that measuring the supertranslation charge can disturb the beam axis. Can we nevertheless identify the charge from the angular momentum dependence of the scattering amplitude?

Throughout the remainder of this section the incoming and outgoing BMS actions may differ but are independent of $G$.

For equal helicities, interchanging the gravitons reverses the beam direction. Bose symmetry leaves only even partial waves, one for each of the configurations $++$ and $--$.

For opposite helicities, let $\vec m$ point along the positive-helicity graviton. The two assignments at an unoriented axis are values of a single spin-weight-four wavefunction at $\vec m$ and $-\vec m$. Its spin-weighted spherical harmonics supply one copy of every spin $j\ge4$.

Thus the rotation multiplicities are
\begin{equation}\label{mult}
 m_j=2\,\mathbf1_{\{j\ \mathrm{even}\}}+\mathbf1_{\{j\ge4\}}.
\end{equation}

\begin{samepage}
\begin{theorem}[The charge at odd and even angular momenta]\label{thm:distinct}
Suppose that the Einstein limit holds between distinct axes. On either side of the collision every odd-spin state carries the collective charge, as does at least one copy of every even spin $j\ge4$.\par\nopagebreak[4]
The nonuniform charge sectors comprise at most two complete towers of even spins beginning at $j=0$. These bounds are sharp, even for unitary scattering maps tending to the identity in operator norm.
\end{theorem}
\end{samepage}

\begin{proof}
Decompose the representation of rotations and supertranslations into irreducible components. The multiplicities in \Eq{mult} allow only two possibilities for a component carrying nonuniform charge (Appendix~\ref{rigidity}). Its spins are either
\begin{equation}\label{einstein:even}
 j=0,2,4,\ldots
\end{equation}
or
\begin{equation}\label{einstein:tail}
 j=k,k+1,k+2,\ldots,\qquad k\ge4.
\end{equation}
Rotation covariance alone permits a different scattering matrix at every spin. Supertranslations, however, relate the different spins belonging to the same irreducible component. By Schur's lemma the scattering map acts by the same matrix on its equivalent copies at every spin at which it occurs.

A tower of the second kind would exhaust the available states at every sufficiently large odd spin. The corresponding partial waves of $S_G$ would therefore be
\begin{equation}\label{einstein:odd}
 S_{G,j}=b_Gu_j,\qquad |u_j|=1,
\end{equation}
where the fixed phases $u_j$ allow for different identifications of the incoming and outgoing representations. If there is no equivalent component on the other side, these partial waves vanish.

Compare this prediction with the Einstein amplitude. Its large angular momentum behaviour comes from the forward pole. For equal helicities, putting $x=(1-\cos\theta)/2$ and subtracting the value of the Legendre polynomial at the forward direction gives
\begin{equation}\label{legendreintegral}
 \int_0^1\dd x\,\frac{P_j(1-2x)-1}{x}
 =-2H_j,\qquad H_j=\sum_{a=1}^j\frac1a.
\end{equation}
For opposite helicities the corresponding finite part is $-2H_j+O(j^{-2})$, apart from an overall normalisation (Appendix~\ref{rigidity}).

There is a difficulty. Partial-wave projections sample coincident axes, where we have assumed no convergence.

To isolate the odd spins, first convert the mixed-helicity kernel to a scalar kernel by applying the spin-raising operator four times on the incoming side and its adjoint on the outgoing side. Then take the odd part under reversal of one direction. Both operations preserve the region of distinct axes.

On spin $j\ge4$ the conversion to scalar harmonics multiplies the mixed-helicity partial wave by
\begin{equation}\label{einstein:rho}
 \rho_j=\frac{(j+4)!}{(j-4)!}.
\end{equation}
The identity kernel and its derivatives have support on coincident axes, even after taking the odd part. Thus, by \Eq{einstein:odd}, the resulting kernels between distinct axes belong to the finite-dimensional space spanned by the low odd harmonics and a single distribution with high odd coefficients $\rho_j u_j$.

This space is closed under distributional convergence. We need not assume that the individual partial waves converge.

Could the logarithm in the Einstein partial waves arise entirely from distributions supported at coincident axes?

We call these distributions \emph{angular contact terms}. After conversion to scalar harmonics, rotation-invariant contact terms give polynomials in $j(j+1)$ on each parity (Appendix~\ref{rigidity}). Undoing the conversion in the mixed-helicity channel, we would therefore have, at every sufficiently large odd spin,
\begin{equation}\label{einstein:compare}
 c\,u_j=a\bigl[-2H_j+O(j^{-2})\bigr]
 +\frac{p(j(j+1))}{\rho_j},
\end{equation}
for constants $a\ne0$, $c$ and a polynomial $p$.

The left-hand side is bounded. No rational function of $j$ can cancel the logarithmic growth on the right-hand side.

Only the towers in \Eq{einstein:even} remain. Each requires a spin-zero state, and there are only two. Every even spin $j\ge4$ occurs three times. At least one copy must therefore carry collective charge.

Can both nonuniform towers survive?

In Sec.~SVI~D of the Supplemental Material~\cite{SM} we retain just one collective copy at each even $j\ge4$, alternating between the three helicity channels over increasingly long intervals of angular momentum. Keep every odd spin collective and assign both copies of spins zero and two to the nonuniform sectors. The remaining noncollective copies then form two complete even-spin towers. To each we assign the directional charge
\begin{equation}\label{einstein:auxaxis}
 \frac M2\bigl[f(\vec a)+f(-\vec a)\bigr],
\end{equation}
where the axis $\vec a$ determined by the charge need not coincide with the measured beam axis.

The collective partial waves suffice to approximate the Einstein amplitude on every closed angular interval contained in $0<\theta<\pi$. The scattering maps can be chosen unitary, with $\|S_G-I\|\to0$.
\end{proof}

Thus knowledge of the deflection amplitude to first order in $G$ between distinct axes need not determine whether either spin-zero state carries collective charge.

\subsection{How much information is required near the forward direction?}\label{einstein:forward}

Consider an angular weight which suppresses small deflections by the factor
\begin{equation}\label{einstein:weight}
 w(\theta)=\exp\left(-\frac1{\sin^2\theta}\right),
 \qquad 0<\theta<\pi,
\end{equation}
extended by zero at both endpoints.

However small the deflection, this weight is nonzero. Yet it vanishes, together with all its derivatives, at the forward and exchange directions.

Would agreement after multiplication by this weight suffice? We shall see in Appendix~\ref{rigidity:forward} that both nonuniform towers can still survive. Consider instead all smooth tests vanishing to infinite order at coincident axes.

\begin{theorem}[The collective charge without simultaneous measurability]\label{thm:forward}
Under the hypotheses of Theorem~\ref{thm:distinct}, suppose that there exists a sequence $G_n\downarrow0$ such that
\begin{equation}\label{einstein:flat}
 \sup_n|\langle A_{G_n},\varphi\rangle|<\infty
\end{equation}
for every smooth angular test $\varphi$ of the helicity amplitudes vanishing with all its derivatives at $\vec m'=\pm\vec m$. Then the full supertranslation charge on both sides of the collision is $L_P$ with probability one.
\end{theorem}

In particular, convergence on all smooth tests to any distribution extending the Einstein Born kernel suffices.

\begin{proof}
Suppose that a nonuniform even-spin tower survives. Group together all equivalent copies of the corresponding irreducible component. At every sufficiently large even spin the scattering map acts by the same matrix between the incoming and outgoing copies. Its adjoint acts by the adjoint matrix in the reverse direction.

Can we infer the corresponding property of the Einstein amplitude?

Equation~\eqref{einstein:flat} does not ensure convergence of the individual partial waves. Angular contact terms may diverge.

On the tests in \Eq{einstein:flat} we may replace $A_{G_n}$ by $S_{G_n}/(\mathrm iG_n)$, which respects the two BMS actions. In Sec.~SVI~E of the Supplemental Material~\cite{SM} we show that, after subtracting rotation-invariant angular contact terms of uniformly bounded order, a subsequence converges distributionally on all smooth tests.

The subtraction may destroy the symmetry. However, these contact terms belong to a finite-dimensional space, whilst the linear relations obeyed by the scattering maps and their adjoints are closed under convergence at each fixed spin. Hence some distributional extension of the Einstein kernel must satisfy these relations.

Denote its partial-wave matrices by $B_j$. In orthonormal bases adapted to the irreducible component under consideration, the same rectangular matrix occurs as a direct summand of every sufficiently large even $B_j$. Consequently, these Born partial waves must share a singular value. If the component occurs on only one side, the common singular value is zero.

Yet for every fixed $s\ge0$, Appendix~\ref{rigidity} gives
\begin{equation}\label{einstein:obstruction}
 \det(B_j^\dagger B_j-s^2I)\ne0
\end{equation}
at every sufficiently large even spin.

Indeed, after clearing the spin normalisations, the determinant is a polynomial of degree six in $H_j$ with rational functions of $j$ as coefficients. Its leading coefficient is nonzero. No choice of invariant contact terms can cancel the logarithmic dependence contributed by the forward pole.

Neither nonuniform tower can therefore occur.
\end{proof}

The independence of the BMS actions from $G$ is consequential. Even with a common action and convergence on all smooth tests, a nonuniform tower can survive if its lowest spin tends to infinity as $G\to0^+$~\cite[Sec.~SVI~F]{SM}. Every fixed finite collection of spins then eventually carries collective charge, whilst the entire Hilbert space need never do so.

Return to the two gravitons deflected through a right angle. Under the hypotheses of Theorem~\ref{thm:forward}, or those of Theorem~\ref{thm:axis} for sufficiently small $G>0$, the full charge is
\begin{equation}\label{einstein:third}
 \charge[n_3^2]=\frac M{4\pi}\int_{\CS}\dd\Omega\,n_3^2=\frac M3.
\end{equation}
This value is independent of the angular widths of the packets.

As we concentrate the incident beams along the third axis and the outgoing beams along the first, the particle contributions tend to $M$ and zero, respectively. If the momentum labels describe observed gravitons, the gravitational contributions required by the memory balance law~\cite{PSamp} would therefore tend to $-2M/3$ before the collision and $M/3$ afterwards. The former is a signed contribution to the charge and implies no negative flux of gravitational energy.

Conservation alone gave us the difference between these two contributions. Agreement with Einstein's deflection amplitude tells us how much the field would have to contribute on each side.

\section{Supertranslation charge away from the beams}\label{sec:away}

Does $\charge=L_P$ mean that the soft contribution vanishes?

Donnay and Herfray~\cite{DH} define the soft part of the total supermomentum by subtracting $L_P$, the hard supermomentum associated with $P=p_1+p_2$. By Theorem~\ref{thm:forward}, or by Theorem~\ref{thm:axis} for sufficiently small $G>0$, this difference vanishes almost surely.

In the gravitational memory balance law~\cite{PSamp} we subtract instead the sum of the individual particle contributions. For a null momentum $p^\mu=E(1,\vec n)$ we write $L_p=E\delta_{\vec n}$, where $\delta_{\vec n}[f]=f(\vec n)$. For nonparallel null momenta~\cite{BH,DH},
\begin{equation}\label{away:nonadditive}
 \charge_{\mathrm{part}}=L_{p_1}+L_{p_2}\ne L_{p_1+p_2}.
\end{equation}

\emph{Can two physical gravitons, together with their gravitational field, carry the supertranslation charge required by the Einstein limit?}

\subsection{Can gravitational memory supply the difference?}\label{away:memory}

Consider two gravitons of energy $M/2$ travelling along $\pm\vec m$ in their centre-of-momentum frame. To obtain the collective charge the gravitational field must supply
\begin{equation}\label{gravremainder}
 \boxed{\charge-\charge_{\mathrm{part}}
 =\frac{M}{4\pi}\,\dd\Omega
 -\frac M2\bigl(\delta_{\vec m}+\delta_{-\vec m}\bigr).}
\end{equation}
The difference vanishes on $1,n_1,n_2,n_3$, the four translation weights. The four-momentum is unchanged.

Return to the gravitons approaching one another along the third axis and emerging along the first. Choose a small cap about the second axis, traversed by neither pair. For packets we choose the cap to miss all four angular supports. Every smooth nonzero $f\ge0$ supported there gives
\begin{equation}\label{away:cap}
 \begin{aligned}
 \charge_{\mathrm{part}}^{\mathrm{in}}[f]
 &=\charge_{\mathrm{part}}^{\mathrm{out}}[f]=0,\\
 \charge^{\mathrm{in}}[f]&=\charge^{\mathrm{out}}[f]
 =\frac M{4\pi}\int_{\CS}\dd\Omega\,f>0 .
 \end{aligned}
\end{equation}
Here we compare the two preparations at given total four-momentum in their centre-of-momentum frame. For a packet superposing different four-momenta, a fixed test in the original frame gives the collective value $L_P[f]$ at each $P$.

If the charge of a single graviton is confined to its ray, as in \Sec{deflection:one}, preparing the second must already change the charge along generators of $\Scri^+$ traversed by neither particle. The subsequent scattering conserves it.

Could the two delta functions in \Eq{gravremainder} arise from a square-integrable memory tensor?

Absorb the coefficient of the memory term in the charge into the symmetric trace-free tensor $T_{AB}$. Let $D_A$ denote the covariant derivative on the unit sphere. In Sec.~SV of the Supplemental Material~\cite{SM} we construct a bounded tensor whose distributional double divergence gives \Eq{gravremainder}.

Indeed, putting $y=\vec m\cdot\vec n$ and denoting by $F(y)$ the average of a smooth test $f$ over rotations about the beam axis, our solution gives
\begin{equation}\label{away:boundary}
 \begin{aligned}
 &\int_{\CS}\dd\Omega\,T^{AB}D_AD_B f\\
 &\quad=-\frac M4\int_{-1}^1\dd y\,(1-y^2)F''(y)\\
 &\quad=\frac M2\int_{-1}^1\dd y\,F(y)-\frac M2[F(1)+F(-1)] .
 \end{aligned}
\end{equation}
The point charges are the boundary terms in the second integration by parts.

This solution has the least $L^2$ norm. Moreover, if memory alone compensates for the change in the particle contributions upon deflection through an angle $\theta$, we obtain for $\Delta T_{AB}=T^{\mathrm{out}}_{AB}-T^{\mathrm{in}}_{AB}$ the sharp estimate~\cite[Sec.~SV]{SM}
\begin{equation}\label{away:minimum}
 \|\Delta T\|_2^2\ge
 -\frac{M^2}{2\pi}\bigl[\xi\log\xi+(1-\xi)\log(1-\xi)\bigr],
\end{equation}
where $\xi=\sin^2(\theta/2)$ and $0\log0=0$. The minimum vanishes for coincident axes and reaches $M^2\log2/(2\pi)$ for perpendicular beams. The estimate concerns sharp beam directions and gives no lower bound on the energy radiated.

We have solved the angular memory equation. Can we prepare a normalisable state in which this memory accompanies the two gravitons?

\subsection{Can the charge of two physical gravitons be collective?}\label{away:radiative}

Choose a frequency interval $B=(a,b)$, with $0<a<b<\infty$. We wish to observe the gravitons in this interval whilst leaving unrestricted the representation of the modes of arbitrarily low frequency.

Retain the hypotheses of \Sec{sec:charge}. Let $W(h)$ denote the Weyl operators, the unitary exponentials of the smeared physical radiative field. For smooth modes of compact support away from zero frequency assume the canonical Weyl relations and
\begin{equation}\label{away:covariance}
 \begin{aligned}
 U(f)W(h)U(f)^\dagger&=W(u_fh),\\
 (u_f h)(\omega,\vec n,\lambda)&=
 \mathrm e^{\mathrm i\omega f(\vec n)}h(\omega,\vec n,\lambda).
 \end{aligned}
\end{equation}
The phase is that acquired by a mode of frequency $\omega$ and helicity $\lambda$ under the shift of retarded time along its generator.

Ordinary time translations and the lower bound on the Hamiltonian already give the Fock representation with multiplicity on $B$~\cite[Appendix~B]{MolEnergy} (see also Sec.~SVII~I of the Supplemental Material~\cite{SM}),
\begin{equation}\label{away:fock}
 \cH\simeq\mathscr F(\mathfrak h_B)\otimes\mathscr K_B .
\end{equation}
Here $\mathfrak h_B$ is the one-graviton space restricted to $B$. The Weyl operators of the interval act on the first factor. The second accommodates all remaining degrees of freedom, including gravitational memory. We make no assumption that the state is a product of states of the two factors.

Alternatively, we may assume \Eq{away:fock} directly, with compatible representations on overlapping intervals and the covariance~\eqref{away:covariance}.

Let $\Gamma(u_f)$ apply $u_f$ to every graviton in $B$. Since $(\Gamma(u_f)^\dagger\otimes I)U(f)$ commutes with every Weyl operator of the interval, irreducibility of the Fock representation gives
\begin{equation}\label{away:factor}
 U(f)=\Gamma(u_f)\otimes V_B(f).
\end{equation}
Thus, if we observe $n$ gravitons of momenta $k_i=\omega_i(1,\vec n_i)$ in $B$, the full charge has the form
\begin{equation}\label{away:sum}
 \charge=r_B+\sum_{i=1}^n\omega_i\delta_{\vec n_i},
\end{equation}
where $r_B$ is the charge of the remaining degrees of freedom. We allow $r_B$ to be an arbitrary distribution on the sphere.

Could entanglement with the gravitational field arrange precisely the cancellation required by \Eq{gravremainder}?

For a normalisable state, given the number $n\ge1$ and the residual charge $r_B$, the observed momenta have a probability density with respect to
\begin{equation}\label{away:measure}
 \prod_{i=1}^n\dd\kappa(k_i),\qquad
 \dd\kappa(k)=\frac{\omega\,\dd\omega\,\dd\Omega}{2(2\pi)^3}.
\end{equation}
Indeed, the joint law is absolutely continuous with respect to the product of this measure and a scalar measure having the same null sets as the residual charge spectral measure. This follows first for product vectors in \Eq{away:fock} and then by density for arbitrary vectors. The joint probability density need not factorise.

The Weyl operators need not preserve invariant mass. It is the joint probability law which we restrict to the mass shell.

At prescribed invariant mass $M>0$, we require for $n\ge1$ the corresponding conditional density with respect to the phase-space measure induced by
\begin{equation}\label{away:mass}
 P=p_{r_B}+\sum_{i=1}^n k_i,\qquad P^2=M^2,\quad P^0>0 ,
\end{equation}
where $p_{r_B}$ is the four-momentum given by the translation tests of $r_B$. Conditioning the joint law on invariant mass gives this property at almost every mass. At a separately prescribed mass we require this density, the charge addition law~\eqref{away:sum} and agreement of the measurements on nested frequency intervals~\cite[Sec.~SVII~B]{SM}.

\begin{theorem}[Radiative gravitons and the collective charge]\label{thm:radiative}
Under the preceding hypotheses, the probability of observing a graviton of strictly positive frequency and finding $\charge\in H^{-1}(S^2)$ is zero. In particular, a timelike preparation containing at least one such graviton with probability one has zero probability of carrying the collective charge.
\end{theorem}

\begin{proof}
Every timelike collective charge is smooth by \Eq{collect}. A point charge, however, does not belong to $H^{-1}$. Indeed, truncating its spherical harmonic expansion at degree $L$ gives
\begin{equation}\label{away:delta}
 \|\delta_{\vec n,\le L}\|_{-1}^2
 =\sum_{l=0}^L\frac{2l+1}{4\pi[1+l(l+1)]}
 =\frac{\log L}{2\pi}+O(1).
\end{equation}

Fix $r_B$ and all but the first graviton momentum. If two distinct directions of the first graviton gave full charges in $H^{-1}$, subtraction would give
\begin{equation}\label{away:two}
 \omega\delta_{\vec n}-\omega'\delta_{\vec n'}\in H^{-1}(S^2).
\end{equation}
Multiplying by a smooth cut-off equal to unity near $\vec n$ and vanishing near $\vec n'$ contradicts \Eq{away:delta}. At most one direction is admissible. It has zero probability, also at fixed mass, since we may eliminate $\omega_1$ using
\begin{equation}\label{away:derivative}
 \frac{\partial P^2}{\partial\omega_1}=2P\cdot q(\vec n_1)>0 ,
\end{equation}
leaving a density in the direction. Here $q(\vec n)=(1,\vec n)$.

In the full Hilbert space we have proved the spectral projection identity
\begin{equation}\label{away:vacuum}
 \boxed{E(H^{-1})=\ket{\Omega_B}\bra{\Omega_B}\otimes E_{r_B}(H^{-1}),}
\end{equation}
where $E$ and $E_{r_B}$ are the full and residual charge spectral measures and $\Omega_B$ is the vacuum of the interval. Taking an increasing sequence of intervals exhausting the positive frequency axis completes the proof.
\end{proof}

The theorem concerns normalisable states. It does not exclude improper charge eigenstates~\cite{PSamp}. Nor need the absence of radiative gravitons imply zero total energy.

We have used neither the generalised BMS group nor positivity of the charges associated with arbitrary nonnegative weights~\cite{MolEnergy}. The hypothesis concerning the physical field is essential. We could assign $L_P$ to every timelike configuration in ordinary graviton Fock space whilst retaining its four-momentum and particle counters. Creating a graviton of momentum $k=\omega(1,\vec n)$ would then change the charge by $L_{P+k}-L_P$, which in general differs from $\omega\delta_{\vec n}$. Equation~\eqref{away:covariance} would fail.

Under the hypotheses of Theorem~\ref{thm:axis} or Theorem~\ref{thm:forward}, the Einstein limit requires the collective charge. Theorem~\ref{thm:radiative} excludes it for a pair of observed radiative gravitons.

Could a noncollective charge nevertheless permit deflection?

\subsection{Which rotations preserve the charge?}\label{away:stabiliser}

A uniform charge in the centre-of-momentum frame is invariant under every rotation. Two equal point charges at antipodal directions are invariant under rotations about the beam axis. A generic distribution has no rotational symmetry.

Recall that a rotationally invariant state need not give rotationally invariant charge profiles. A measurement of the directional charge of the two gravitons in an $s$ wave determines an axis.

The subgroup of the proper orthochronous Lorentz group $SO^+(3,1)$ preserving a measured profile $\charge$ is its \emph{stabiliser}. Denote its Lie algebra by $\mathfrak h_{\charge}$.

Can the gravitational field restore a continuous symmetry broken by an observed graviton?

We claim that, almost surely,
\begin{equation}\label{away:lie}
 \boxed{\mathfrak h_{\charge}=\mathfrak h_{r_B}
 \cap\bigcap_{i=1}^n\mathfrak h_{k_i},}
\end{equation}
where $\mathfrak h_{k_i}$ is the Lie algebra of the little group of $k_i$.

Indeed, fix $r_B$. Its infinitesimal Lorentz variations $Xr_B$ span a space of dimension at most six. Those supported at finitely many points form a vector subspace. Taking the union of the supports of its basis elements gives a finite set containing the support of every finitely supported variation.

If $X\charge=0$, then
\begin{equation}\label{away:variation}
 Xr_B=-\sum_{i=1}^n X(\omega_i\delta_{\vec n_i}) .
\end{equation}
An infinitesimal Lorentz transformation acts by a differential operator on the sphere. The right-hand side is therefore supported at the observed directions.

Almost surely these directions are distinct and avoid the finite set just constructed. Both sides must vanish, and each point contribution must be invariant separately. Lorentz covariance of the directional charge gives $Xk_i=0$, proving \Eq{away:lie}.

For timelike four-momentum the stabiliser of the charge is a subgroup of the rest rotations. If a graviton is observed, every continuous rotation preserving the charge must be about its direction of motion in the rest frame. Thus the charge determines the unoriented beam axis whenever its stabiliser has positive dimension. Every further graviton must travel along this same axis.

Why must the stabiliser contain a continuous rotation?

The usual Bose two-graviton representation contains at most three copies of any spin by \Eq{mult}. A finite stabiliser would require spin multiplicities growing linearly with $j$ (Appendix~\ref{rigidity}). Thus, in this representation, the full charge determines the observed beam axis. Conservation forbids deflection without our having assumed independent preparation of the gravitons.

\subsection{How many additional states are required?}\label{away:spin}

Gravitational memory may distinguish states of the same momenta and helicities~\cite{Prabhu}. Would a finite number of additional states at each angular momentum suffice?

\begin{theorem}[Spin multiplicities and the charge of two gravitons]\label{thm:multiplicity}
Consider a closed bosonic BMS-invariant sector at mass $M>0$ satisfying the radiative and conditional phase-space hypotheses of \Sec{away:radiative}. Let $m_j(M)$ denote the multiplicity of the massive Poincar\'e representation of spin $j$ at this mass.

If $m_j(M)$ is finite for at least one integer $j\ge0$, then, almost surely, whenever two radiative gravitons are observed, their contributions exhaust the full supertranslation charge,
\begin{equation}\label{away:pair}
 \boxed{\charge=\omega_1\delta_{\vec n_1}+\omega_2\delta_{\vec n_2}.}
\end{equation}
No third radiative graviton of strictly positive frequency can be present.
\end{theorem}

\begin{proof}
Choose an interval containing both gravitons. Fix the residual charge $r_B$ and the momenta of the other gravitons observed in the interval. Denote their combined contribution by
\begin{equation}\label{away:residual}
 s=r_B+\sum_{i=3}^n\omega_i\delta_{\vec n_i}.
\end{equation}
Suppose that $s\ne0$.

The two null momenta have six independent parameters. The constraint $(p_s+k_1+k_2)^2=M^2$, where $p_s^\mu=s[q^\mu]$, removes one, leaving the total four-velocity free to vary.

We establish two properties of this five-dimensional phase space in Secs.~SVII~C and~D of the Supplemental Material~\cite{SM}.
\begin{enumerate}
 \item Almost every pair gives a full charge with trivial Lorentz stabiliser, including discrete symmetries.
 \item For any prescribed charge profile $\charge_0$, the pairs giving a Lorentz transform of $\charge_0$ form a set of measure zero.
\end{enumerate}
In both cases the exceptional configurations are contained in a countable union of smooth images of dimension at most four. The proofs allow arbitrary distributional $s\ne0$.

Transport the charge profiles to the centre-of-momentum frame. Profiles related by rotations form a single orbit. If the stabiliser is trivial, each rotation gives a different profile and the orbit may be identified with $SO(3)$.

By the imprimitivity theorem~\cite{Mackey}, the corresponding rotation representation is the regular representation of $SO(3)$, possibly with multiplicity. Each spin $j$ occurs at least $2j+1$ times~\cite[Proposition~7.3]{BH}.

If $s\ne0$ occurred with positive probability, the first property alone would therefore contradict the absence of spin one in \Eq{mult}.

By the second property, if a nonzero residual charge accompanied the two gravitons with positive probability, no individual orbit would account for a positive fraction of this probability. We could partition the contributing orbits into arbitrarily many disjoint sets of positive probability. Each such set supplies a nonzero invariant subspace containing every integer spin. Disjoint sets supply orthogonal subspaces.

Consequently,
\begin{equation}\label{away:infinite}
 m_j(M)=\infty\qquad\text{for every integer }j\ge0,
\end{equation}
contrary to the hypothesis.

Thus $s=0$ almost surely. If three gravitons were present, applying \Eq{away:pair} to two different pairs would require two momenta to coincide, an event of probability zero. We may again exhaust the positive frequencies by a countable increasing family of intervals.
\end{proof}

The vanishing of $s$ does not imply the absence of a gravitational field. It constrains its net contribution to the supertranslation charge.

In \Sec{deflection:independent} we obtained \Eq{away:pair} by requiring independent preparation. We have now derived it from the transformation law of the physical radiative field and the finiteness of a single spin multiplicity.

The four-momentum and quadrupole of the charge therefore determine both observed momenta up to interchange (Eqs.~\eqref{deflection:axis}--\eqref{deflection:velocity}). A bounded scattering map conserving these charges cannot connect preparations in which two gravitons are observed with certainty in disjoint sets of unordered momenta.

The identification of the momenta with physical measurements is essential. A unitary equivalence of Poincar\'e representations alone permits a change of basis mixing different beam axes~\cite[Sec.~SVII~E]{SM}.

What if we admit arbitrary spin multiplicities but restrict the angular singularities of the charge?

For normalisable packets in the full radiative representation, suppose that finitely many observed gravitons exhaust the total energy and that $\charge\in H^{-2}(S^2)$ almost surely. This allows the double divergence of square-integrable memory. The full charge again determines the observed momenta up to interchange~\cite[Sec.~SVII~F]{SM}.

Measurements on shrinking angular caps identify a countable set of candidate point contributions, some of which may belong to the residual distribution. Amongst the finite subsets of these candidates, almost surely only the observed particle contributions have energies adding up to the measured total energy.

The Sobolev exponent is sharp. In Sec.~SVII~G of the Supplemental Material~\cite{SM} we construct a single representation admitting deflection in which $\charge$ belongs almost surely to $H^{-2-\epsilon}(S^2)$ for every $\epsilon>0$. Its residual charge is more singular than the double divergence of square-integrable memory. Whether such a charge admits a physical gravitational realisation remains open.

\subsection{How large can the deflection amplitude be?}\label{away:overlap}

Consider normalised timelike incoming and outgoing packets $\ket{w_{\mathrm{in}}}$ and $\ket{w_{\mathrm{out}}}$ with probability laws $\mu_{\mathrm{in}}$ and $\mu_{\mathrm{out}}$ for their full supertranslation charges. If a set of profiles has probability one in the incident packet and zero in the outgoing packet, conservation forbids the transition. What if these probabilities are merely close to one and zero?

Partition the charge profiles into finitely many measurable sets $D_a$. By conservation, the charge spectral projections satisfy
\begin{equation}\label{away:conservation}
 E_{\mathrm{out}}(D_a)S=S E_{\mathrm{in}}(D_a).
\end{equation}
Only components belonging to the same set can contribute. For a bounded scattering map $S$ the Cauchy--Schwarz inequality gives
\begin{equation}\label{away:partition}
 |\bra{w_{\mathrm{out}}}S\ket{w_{\mathrm{in}}}|
 \le\|S\|\sum_a\sqrt{\mu_{\mathrm{in}}(D_a)\mu_{\mathrm{out}}(D_a)} .
\end{equation}
Put $\nu=\mu_{\mathrm{in}}+\mu_{\mathrm{out}}$ and denote the two probability densities with respect to $\nu$ by $\rho_{\mathrm{in}}$ and $\rho_{\mathrm{out}}$. Taking the infimum over finite partitions gives
\begin{equation}\label{away:overlapbound}
 \boxed{\begin{aligned}
 &|\bra{w_{\mathrm{out}}}S\ket{w_{\mathrm{in}}}|\\
 &\quad\le\|S\|\int\dd\nu(\charge)\,
 \sqrt{\rho_{\mathrm{in}}(\charge)\rho_{\mathrm{out}}(\charge)} .
 \end{aligned}}
\end{equation}
Indeed, since $\rho_{\mathrm{out}}=1-\rho_{\mathrm{in}}$, it suffices to partition the range of $\rho_{\mathrm{in}}$ into intervals of decreasing width. The bound is optimal under charge conservation alone for a prescribed upper bound on $\|S\|$~\cite[Sec.~SVII~H]{SM}.

How much can we learn from a measurement of spin alone? Distinguish just two possibilities, according as the charge is collective or otherwise. Denote the probabilities of a collective charge by $p_{\mathrm{in}}$ and $p_{\mathrm{out}}$. For a contraction $S$, \Eq{away:partition} gives
\begin{equation}\label{away:binary}
 \begin{aligned}
 &|\bra{w_{\mathrm{out}}}S\ket{w_{\mathrm{in}}}|\\
 &\quad\le\sqrt{p_{\mathrm{in}}p_{\mathrm{out}}}
 +\sqrt{(1-p_{\mathrm{in}})(1-p_{\mathrm{out}})} .
 \end{aligned}
\end{equation}
By Theorem~\ref{thm:spincollective} we can determine both probabilities by applying the same nonzero quadrupole supertranslation to repeated preparations of the two packets. Keeping the quadrupole weight $f$ fixed in the original frame, measure the probability of finding $j\le J_t$ after the shift $tf$. As $|t|\to\infty$, let $J_t\to\infty$ with $J_t/|t|\to0$. This probability tends to the probability that the original packet carries a collective charge. For a pair carrying only the particle charge, a shift confined to a cap could leave the state unchanged simply because both gravitons avoid the cap.

Return finally to the gravitons deflected through a right angle. If each preparation contains at least one radiative graviton with certainty, Theorem~\ref{thm:radiative} gives $p_{\mathrm{in}}=p_{\mathrm{out}}=0$. Equation~\eqref{away:binary} then places no further restriction on the amplitude.

Suppose now that two gravitons are observed with certainty on either side and that the hypotheses of Theorem~\ref{thm:multiplicity} hold for both preparations. The full charge determines the observed beam axis. For packets confined to disjoint sets of axes the right-hand side of \Eq{away:overlapbound} vanishes.

Thus, for two observed gravitons to deflect, the incoming and outgoing distributions of the full supertranslation charge must overlap even when the beam axes are distinct. Under the radiative hypotheses of this section, accommodating the required departure from the particle charge entails infinitely many copies of every integer spin in at least one of the two sectors.

With these additional states the arguments of \Sec{sec:einstein} no longer determine which charge the Einstein limit requires. Theorem~\ref{thm:radiative} nevertheless excludes the collective charge, irrespective of the spin multiplicities.

\section{Conclusions and outlook}\label{sec:conclusion}

We began by asking \emph{what becomes of locality when we pass from the one-particle to the multiparticle Hilbert space?}

Consider a celestial operator obtained by Mellin transforming the creation operator of an outgoing massless particle. The Mellin transform superposes energies whilst keeping the direction of motion fixed. We therefore know along which generator of future null infinity $\Scri^+$ the particle emerges. Suppose that we act twice on the vacuum, creating two particles travelling in different directions. If we expand the product of their creation operators in celestial primaries, what becomes of the geometrical interpretation of the celestial position of an operator?

Already for two free massless scalars we encounter a difficulty. Each creation operator satisfies what we have called \emph{vacuum locality}. Smear the operator and its adjoint over disjoint families of generators of $\Scri^+$. The vacuum expectation value of their commutator vanishes however far we translate either operator in time.

Let $A_1,A_2$ be the two creation operators smeared with nonzero smooth tests of compact support in the Mellin parameters and in disjoint caps. At each direction where the Mellin profile is nonzero the wave function is a nonzero analytic function of the logarithm of the energy. Its zeros are isolated. For \emph{every} interval $I=[M_-,M_+]$ of invariant masses with $0<M_-<M_+$ the orthogonal projection $\Pi_I$ onto this interval gives
\begin{equation}\label{conclusionprojection}
 \ket{\psi}=\Pi_I A_1A_2\vac\ne0 .
\end{equation}
The amplitude for creating this packet is
\begin{equation}\label{conclusionproduct}
 \bra{\psi}A_1A_2\vac=\langle\psi\vert\psi\rangle>0 .
\end{equation}
How much energy do we need? Let $c_*$ be the essential supremum of the sine of half the angle between the momenta in the angular distribution of the pair. We can further restrict the packet to total energies $H\le\Lambda$ precisely when $\Lambda c_*>M_-$ [\Eq{pairthreshold}]. Both particle energies are then bounded above and away from zero~\cite[Sec.~SI~F]{SM}.

Could the intermediate primaries in the celestial operator product expansion (OPE) satisfy vacuum locality?

Suppose that the four-momentum spectrum lies in the closed future cone. The two orderings of the vacuum two-point function then contain frequencies of opposite signs in the relative time. If they agree at all times, states prepared in disjoint caps remain orthogonal upon restriction to any interval of strictly positive energies. By considering observers in relative motion we may likewise restrict all four components of the momentum.

Let $\varphi$ be a smooth test function of compact support in the principal-series parameter $\lambda$ and the celestial position. We require that the primary and its adjoint create states from the vacuum depending continuously on these tests. In fact, for dimensions $s+\mathrm i\lambda$ with $s$ real and fixed, continuity of the primary on this test space and Lorentz covariance already exclude nonzero four-momentum unless $s=1$ (Proposition~\ref{prop:principal}).

For the two-particle continuum we smear also in invariant mass. For every admissible angular momentum $j$, the unrescaled harmonic of celestial spin $J=0$ requires a further precaution. The test integrated against $\dd\lambda\,\dd^2w$ must vanish at $\lambda=0$. We ensure this by the factor of $\lambda$ in \Eq{kppacket}, without changing the Plancherel measure or losing any states in the closure.

Vacuum locality and Lorentz covariance allow us to assign a conditional distribution of four-momentum at positive energies to almost every celestial point. It is invariant under the null rotations fixing that point (Appendix~\ref{rayproof}). We have shown that, apart from zero four-momentum, such a distribution can be supported only on the associated null ray (Theorem~\ref{thm:support}). If a primary satisfying our covariance and regularity assumptions transfers timelike four-momentum to the vacuum, the violation of vacuum locality can therefore be detected in \emph{any} prescribed pair of nonempty disjoint open caps. For every vacuum-local principal-series primary satisfying these hypotheses,
\begin{equation}\label{conclusionprimary}
 \bra{\psi}\mathcal O[\varphi]\vac=0 .
\end{equation}
No superposition of these insertions can reproduce \Eq{conclusionproduct}, even if we require convergence in this one matrix element alone.

Thus, if the expansion proposed by Kulp and Pasterski (KP)~\cite{KP} reproduces this amplitude in the sense of Definition~\ref{def:matrixelement}, its intermediate principal-series primaries cannot all satisfy vacuum locality after the smearings of \Eq{kppacket}. We have used neither an interaction nor a nontrivial scattering amplitude. No violation of bulk microcausality follows.

What can we say about the energy of a state created by a vacuum-local primary? Remove any component of zero four-momentum and normalise the remaining state, if nonzero. Compact support in $\lambda$ gives nonzero probability to every open interval of positive energies. Indeed the energy moment of every nonzero real order diverges [\Eq{logmoments}]. The restriction on the total energy in our two-scalar example was imposed on the final packet alone.

What, then, does the celestial point labelling a two-particle primary denote?

KP decompose the two-particle Hilbert space into irreducible Poincar\'e representations and subsequently decompose each of these into Lorentz representations. Our results leave this construction intact. Let us now work in a fibre of this direct integral at fixed invariant mass $M>0$. For a scalar $s$ wave the celestial point labels a harmonic on the hyperboloid of worldvelocities of the centre of momentum. In the centre-of-momentum frame this harmonic is unity everywhere on the celestial sphere. Neither direction of flight can be inferred from the celestial point.

We call the transform of the packet against the harmonic of dimension $\Delta=1+\mathrm i\lambda$ labelled by $(z,\bar z)$ the \emph{celestial coefficient} $F_\lambda(z,\bar z)$ of the packet [\Eq{introcoefficient}].

We may nevertheless confine the total three-momentum of the pair to an arbitrarily narrow cone. Could we superpose different worldvelocities so as to confine the independent celestial coefficients to the corresponding cap?

For a nonzero scalar packet at fixed $M>0$, finiteness of a single positive moment of the energy distribution suffices to give the independent coefficients $F_\lambda$, $\lambda>0$, support on the entire sphere at all but at most countably many dimensions (Theorem~\ref{thm:celestial}). The restriction to positive $\lambda$ matters since the shadow transform relating the two signs of $\lambda$ mixes different celestial points.

Full support allows arbitrarily small angular tails. What if we exclude an open cap $U$ altogether? Every open cone inside $U$ then contributes an infinite amount to the mean energy of the pair. Thus we cannot confine the total three-momentum and the independent celestial coefficients to a circular cone of half-angle less than $\pi$ and its corresponding cap, even if we dispense with all assumptions on the energy distribution (Corollary~\ref{cor:energycost}).

In fact, it suffices that at almost every point of $U$ the independent coefficient vanish for $\lambda>0$ in a set of positive Lebesgue measure. The set may vary from point to point (Proposition~\ref{prop:directional}). Every positive moment of the energy registered by a detector covering $U$ then diverges [\Eq{pair:detector}].

Could this divergence be due to an arbitrarily small probability of finding the pair at very high energy? It could. With no restriction on the range of conformal dimensions, we can confine the independent celestial coefficients to an arbitrarily small cap and still make the probability of measuring $H<\Lambda$ arbitrarily close to unity for any fixed $\Lambda>M$ [\Eq{pair:low}].

Suppose, however, that we confine the independent coefficients to a cap of angular radius $\epsilon$ and restrict $\lambda$ to a fixed bounded interval $I\subset(0,\infty)$ of positive length. Even the median energy satisfies
\begin{equation}\label{conclusionmedian}
 E_{\mathrm{median}}\ge c_I\frac M\epsilon,\qquad c_I>0 .
\end{equation}
The dependence on $\epsilon$ is optimal. Indeed, for $0<\epsilon\le\pi/2$ a boost of rapidity $\log\cot(\epsilon/2)$ maps a hemisphere onto the prescribed cap without changing the conformal dimensions. It increases the energy of any component of the packet by at most a factor $\cot(\epsilon/2)$. Starting with any fixed normalised packet whose independent coefficients are supported in the hemisphere and in the prescribed spectral interval, we thus obtain packets whose median energies grow at most as $M/\epsilon$~\cite[Sec.~SI~D]{SM}.

Let us retain the entire celestial sphere. How much of the continuous spectrum of conformal dimensions do we need?

KP propose to deform the principal-series contour and identify the dimensions of the exchanged two-particle operators with the positions of the poles of the OPE kernel. For two massless scalars of dimensions $\Delta_i=1+\mathrm i\lambda_i$, put $\delta=\lambda_1-\lambda_2$. The beta function printed in their Eq.~(3.55) has its first poles at $1\pm\mathrm i\delta$, on the principal-series contour itself. At $\delta=0$ the zero of the scalar Plancherel density, together with the explicit factor $1/(\Delta-1)$ in their expression, cancels the first pole~\cite[Sec.~SII~A]{SM}. Using the scalar shadow of dimension $2-\Delta$, we find the poles of the beta function at
\begin{equation}\label{conclusionpoles}
 \Delta=2+2k\pm\mathrm i\delta,\qquad k=0,1,\ldots,
\end{equation}
in agreement with the scalar block of Guevara~\cite{Guevara}. The first poles thus lie one unit to the right of the principal series.

Correcting their positions leaves a further difficulty. At fixed invariant mass, incident directions and external dimensions we have constructed real analytic two-particle packets with all positive energy moments finite whose celestial transforms vanish at every point of the sphere at all the dimensions in \Eq{conclusionpoles}. As far as the residues are concerned, these packets are indistinguishable from the zero packet. Yet their reduced overlap with the incident pair is strictly positive. The entire answer remains on the displaced contour, however far we move it.

The answer depends on the class of packets admitted as probes of the OPE.

At equal external dimensions the residues measure polynomial moments of a density obtained by integrating the wavefunction at fixed distance from the incident geodesic. The overlap is proportional to the value of this density at zero distance. For smooth packets of compact momentum support the moments determine this value. In fact, within the space $\mathscr E(H^3)$ of smooth probes specified in Sec.~SII~A of the Supplemental Material~\cite{SM}, it suffices that
\begin{equation}\label{conclusionexponential}
 \|\mathrm e^{cH/M}\psi\|<\infty\qquad\text{for some }c>0 ,
\end{equation}
where $H$ is the total energy. The power of the energy in this condition is sharp. For every $0<\alpha<1$ there are real analytic packets for which $\|\mathrm e^{c(H/M)^\alpha}\psi\|$ is finite for every $c>0$, yet every residue vanishes and the overlap is strictly positive~\cite[Sec.~SII~E]{SM}. At unequal external dimensions the sharp power falls to $1/2$ if we retain the two families of residues separately. Adding the residues at each level, or keeping only one family, restores the threshold of unity (Theorem~\ref{iv:threshold}).

Even when the residues determine the overlap, their ordinary sum need not converge. For compact smooth probes it diverges whenever the overlap is nonzero. At unequal dimensions even adding the two residues at each level does not prevent divergence (Theorem~\ref{thm:compactres}). For these probes we can still recover the overlap by finite linear combinations of the residues whose coefficients depend on the truncation order. This reconstruction is discontinuous with respect to coordinatewise convergence of the residues, even for smooth packets of compact momentum support.

A different loss of information occurs if we retain every conformal dimension and replace the angular integral by the primary and its descendants at a single incident point. For packets of compact momentum support the angular transform is real analytic and its derivatives at one point determine it throughout the sphere. For two prescribed directions the single real analytic packet of Theorem~\ref{iv:universal} annihilates every such derivative at \emph{both} incident points, even after differentiation in the conformal dimension. Every integrated residue vanishes, yet the reduced overlap is strictly positive for all real incident Mellin parameters. Allow the beam axis to range over an arbitrarily small open cap, however, and the lowest residue, known as a function of direction and of the difference of the incident Mellin parameters, determines the packet at fixed mass (Proposition~\ref{iv:cap}).

Suppose now that we retain the entire continuous multiparticle spectrum. Would associating a celestial operator with the state it creates from the vacuum, as in Eq.~(3.8) of Ref.~\cite{KP}, suffice to determine its contribution to a four-point function?

Consider an interacting theory admitting stable massless scalars as asymptotic particles. We assume a common scattering vacuum and identify the incoming and outgoing one-particle states corresponding to the same packet. Let $A_1$ create an incoming particle and $B_3$ annihilate an outgoing particle in a disjoint angular region. Both $B_3A_1$ and $A_1B_3$ annihilate the vacuum. In the first ordering conservation of four-momentum forbids the deflection of a single particle. In the second, $B_3$ acts directly on the vacuum. The same holds for the adjoints. Hence for $C=[B_3,A_1]$ and its formal adjoint we have
\begin{equation}\label{conclusioncommutator}
 C\vac=C^\dagger\vac=0 .
\end{equation}
Every coefficient in the celestial decomposition of either vacuum vector vanishes.

Introduce now a second particle. Choose the two incoming and two outgoing wave packets with mutually disjoint closed angular supports. We take the packets to be hard, i.e., smooth and of compact momentum support away from zero. Writing $A_2$ and $B_4$ for the remaining creation and annihilation operators, we obtain~\cite{CDJ}
\begin{equation}\label{conclusionmixed}
 \bravac B_4B_3A_1A_2\vac
 =\bravac B_4[B_3,A_1]A_2\vac .
\end{equation}
Here and below the mixed products may be understood as forms between asymptotic states.

Between the one-particle states $A_2\vac$ and $B_4^\dagger\vac$, the product $B_3A_1$ gives the entire deflection amplitude. The opposite ordering $A_1B_3$ gives zero, since $B_3A_2\vac=0$. Whenever the amplitude is nonzero, these matrix elements distinguish the two products. No enlargement of the celestial spectrum can recover the distinction from their vacuum vectors.

The complete incoming and outgoing two-particle states determine the amplitude by their scalar product. The vacuum vectors of the mixed products do not. For identical scalars, however, the matrix elements of the mixed commutator between one-particle states determine the entire two-particle scattering operator. We may even insist that packets 1 and 3 have disjoint angular supports if we leave packets 2 and 4 unrestricted (Proposition~\ref{prop:reconstruct}).

There is a further difficulty with crossing. Keeping the incoming and outgoing signs fixed, let us combine particles $(1,3)$ and $(2,4)$ instead of $(1,2)$ and $(3,4)$. The first of the new pairs carries the momentum transferred in the collision. Whenever particle 3 emerges in a direction different from that of particle 1, this momentum is spacelike. No physical intermediate state can carry it.

Suppose we dispense altogether with the requirement that the intermediate states carry physical four-momenta. Let us now allow forward scattering and subtract the contribution which would remain in the absence of interactions. Can we recover the remaining amplitude by assigning a vector in some Hilbert space to each new pair and taking their scalar product?

For four individual packets the bound which would follow from Cauchy--Schwarz holds already by boundedness of the scattering operator. The difficulty arises upon superposition. Consider the two correlated wavefunctions
\begin{equation}\label{conclusionpairs}
 X=\sum_{a=1}^n\ket{f_{1,a}}\bra{f_{3,a}},\qquad
 Y=\sum_{b=1}^n\ket{f_{2,b}}\bra{f_{4,b}},
\end{equation}
normalised in their respective Hilbert--Schmidt norms. Here the $f_{i,a}$ are one-particle packets. For the two-particle scattering operator $S_{22}$ put
\begin{equation}\label{conclusionpairing}
 T=I-S_{22},\qquad
 \mathfrak B_T(X,Y)=\tr[T(X\otimes Y)] .
\end{equation}
For identical bosons we extend $T$ by zero on the antisymmetric subspace. For a single product in each pair, the amplitude after subtraction is $-2\mathfrak B_T(X,Y)$ with our Fock normalisation~\cite[Sec.~SIII~D]{SM}. For the sums in \Eq{conclusionpairs} this expression denotes its bilinear extension. The two correlated wavefunctions need not describe a single incoming state and a single outgoing state.

If $S_{22}\ne I$ is a contraction commuting with spacetime translations, we can choose two fixed separated momentum patches, one for each new pair, on which the magnitude of the rearranged pairing can be made to grow at least as $n^{1/3}$ (Theorem~\ref{thm:realign}). The exponent arises because the total four-momentum of two nonparallel massless particles has four independent components, whereas the momentum of either particle has only three. The two assignments cannot both be linear and continuous in the Hilbert norms of the pairs.

Even a smooth amplitude multiplying the four-momentum conservation delta function exhibits this difficulty. If the remaining kernel consists solely of this delta function times a locally bounded reduced amplitude, the growth on every compact hard momentum region of positive invariant mass is at most of order $n^{1/3}$. Both ranks must grow for the pairing to become unbounded (Proposition~\ref{prop:unequal}). Alternatively, in the singular-value decomposition of each wavefunction we may require summability of the $3/2$ powers of the coefficients. This is the largest common Schatten exponent for which the pairing is bounded on every such region (Proposition~\ref{prop:schatten}).

All four particle energies may remain bounded away from zero whilst the transferred three-momentum $\vec q=\vec p_1-\vec p_3$ becomes arbitrarily small. Since the range of transferred energies shrinks to zero with $|\vec q|$, their density can grow as $1/|\vec q|$. Precisely one derivative in the transferred three-momentum, shared between the two wavefunctions, is required for an estimate valid on every such compact region (Theorem~\ref{thm:sharp}).

The obstruction persists if we exclude exact forward scattering but allow arbitrarily small nonzero transfers. No term supported at zero transfer can therefore remove it.

Return now to the four disjoint angular regions of \Eq{conclusionmixed}. For fixed caps with disjoint closures and energies in a fixed compact interval in $(0,\infty)$, the momentum transfer is bounded away from zero. The original Hilbert norms then suffice for a locally bounded reduced amplitude. Yet the vacuum vectors still fail to distinguish $B_3A_1$ from $A_1B_3$.

These results leave open the possibility of imposing the Euclidean crossing equations envisaged by KP on a suitable space of distributions. Which matrix elements determine the celestial OPE? On what space of tests does its expansion converge?

In gravity we can investigate what changes upon preparing a second particle without making any assumption about the celestial OPE.

A supertranslation shifts the retarded time along the generators of $\Scri^+$ by a smooth function $f$ on the celestial sphere $\CS$. Its conserved charge $\charge[f]$ receives a contribution from the energy carried by the particles and may also receive a contribution from gravitational memory, the permanent change in the asymptotic shear~\cite{StromingerIR,PSamp}.

Let $U(tf)$ implement the shift by $tf$. The shift leaves the probability distribution of the charge unchanged. In a normalised packet $\ket w$ this distribution has an integrable density away from zero (Theorem~\ref{thm:chargelaw}). The corresponding phases cancel in the overlap as $|t|\to\infty$, whilst the component of zero charge acquires no phase. Consequently
\begin{equation}\label{conclusioncharge}
 \lim_{|t|\to\infty}\bra{w}U(tf)\ket{w}
 =\PP_w\{\charge[f]=0\}.
\end{equation}
For a nonzero real analytic $f$ this probability vanishes at strictly positive energy. A shift confined to a cap can leave part of the packet unchanged. If the packet is timelike and contains only finitely many rest spins at almost every momentum, no nonzero shift can give the whole packet a common phase (Theorem~\ref{thm:noeig}).

We must distinguish a packet from its component at fixed total four-momentum. Consider two gravitons of energy $M/2$ travelling in opposite directions $\pm\vec m$ in their centre-of-momentum frame. The particle contribution is
\begin{equation}\label{conclusionbeams}
 \charge_{\mathrm{part}}[f]=\frac M2[f(\vec m)+f(-\vec m)] .
\end{equation}
Take the incident beams along the third axis and let $\theta$ be the scattering angle. Whatever the value of $\theta$, the total four-momentum remains $(M,\vec0)$. Choose now $f(\vec n)=n_3^2$, where $n_3$ is the third component of the unit vector $\vec n$. We obtain
\begin{equation}\label{conclusionangle}
 \charge_{\mathrm{part}}^{\mathrm{in}}[f]=M,\qquad
 \charge_{\mathrm{part}}^{\mathrm{out}}[f]=M\cos^2\theta .
\end{equation}
If the particles accounted for the full charge, conservation would require $\theta=0$ or $\pi$. We may interchange the two gravitons, but we cannot change the beam axis.

In the angular balance law gravitational memory can compensate for the change in the particle contributions. Conservation tells us how much the gravitational contributions must differ between the incoming and outgoing states. Can we assign the required field to each graviton before specifying the other?

Suppose that preparing a graviton with its field preserves scalar products and commutes with translations and Lorentz transformations. If at almost every momentum the full charge belongs to $H^{-5/2}(S^2)$ with probability one, it is concentrated on the graviton's direction of motion (\Sec{deflection:one}). The regularity hypothesis allows the contribution from square-integrable memory. If the pair acquires the product of the one-graviton phases, \Eq{conclusionbeams} gives its full charge. If the directions differ, the four-momentum and the quadrupole then determine both graviton momenta up to interchange in any frame (Theorem~\ref{thm:independent}).

We need not assume this product law. For disjoint incoming and outgoing angular supports choose $f$ equal to one near both incident beams and zero near both outgoing beams. Suppose that, for every real $t$, the shifts by $t(f-1)$ and $tf$ leave the incoming and outgoing state vectors respectively unchanged, including their phases. A measurement of $\charge[f]$ then gives the distribution of the total energy in the incident packet and zero with certainty in the outgoing packet. If the incident packet has no zero-energy component, every bounded scattering map conserving this charge gives zero amplitude for the transition (Theorem~\ref{thm:deflect}).

Thus a nonzero amplitude requires a response to a shift missing both beams of at least one preparation. The shift may still meet the beams of the other preparation. Can the deflection amplitude itself tell us what value the full charge must have on either side of the collision?

Donnay and Herfray~\cite{DH} have proposed assigning to a dressed configuration the hard supermomentum associated with its total four-momentum. In the centre-of-momentum frame of our pair this gives
\begin{equation}\label{conclusioncollective}
 \charge[f]=\frac{M}{4\pi}\int_{\CS}\dd\Omega\,f .
\end{equation}
We call this charge \emph{collective} since it depends on the pair only through its total four-momentum. Ordinary four-momentum conservation then suffices to conserve the full supermomentum.

One might have arrived at \Eq{conclusioncollective} by averaging \Eq{conclusionbeams} over the beam axis in an $s$ wave of two gravitons of equal helicity. This would give the correct \emph{mean} charge. For the quadrupole $f(\vec n)=(3n_3^2-1)/2$, however, the variance of the particle contribution is $M^2/5$, whereas at the prescribed rest momentum \Eq{conclusioncollective} gives zero variance. The distinction can be detected by measuring the angular momentum of the pair after a nonzero supertranslation generated by this quadrupole. The directional charge introduces relative phases between the different orientations of the beams and higher partial waves appear. The collective charge leaves the pair in the $s$ wave.

For a normalisable timelike packet, choose one fixed real analytic weight $f$ with a nonzero harmonic of degree $l\ge2$. After the shift $tf$ retain all angular momenta $j\le J_t$ in the centre-of-momentum frame. If $J_t\to\infty$ and $J_t/|t|\to0$, the probability retained tends to the probability that the full charge is collective (Theorem~\ref{thm:spincollective}). This measurement requires no assumption about the multiplicity of states at given momenta and helicities.

Under what circumstances is the assignment of Donnay and Herfray necessary?

Consider a closed two-graviton sector invariant under the Bondi--Metzner--Sachs (BMS) group, with the usual Bose two-particle Poincar\'e representation and no additional state labels at fixed momenta and helicities. At a prescribed invariant mass $M>0$, suppose that the bounded scattering maps $S_G$ respect the incoming and outgoing BMS actions and agree with Einstein gravity to first order in Newton's constant $G$.

In fixed helicity frames we require distributional convergence of the physical kernel of $A_G=(S_G-I)/(\mathrm iG)$ between distinct axes to the coefficient of $G$ in the Einstein tree amplitude as $G\to0^+$. A tree calculation at fixed infrared regulator does not establish this limit once the regulator is removed.

First suppose that the full supertranslation charge and the unoriented beam axis can be measured simultaneously on both sides of the collision. At a given axis the four helicity configurations allow only finitely many charge values. Rotations about the axis must preserve each of them. A charge common to two distinct axes would therefore be invariant under all rotations.

Thus a nonuniform charge determines the beam axis. Conservation would prevent the component of the state carrying this charge from contributing to deflection. Yet the Einstein amplitude has full rank in the four helicity channels at generic scattering angles~\cite{Blas}. Even an arbitrarily small departure from uniformity would exclude at least one linear combination of helicity states from contributing to deflection. In helicity frames transported by rotations the excluded subspace is independent of the beam direction at each $G$, so the restriction survives angular smearing.

Agreement with Einstein gravity for five suitably smeared helicity amplitudes therefore forces \Eq{conclusioncollective} on both sides of the collision for all sufficiently small $G>0$ (Theorem~\ref{thm:axis}). The incoming and outgoing BMS actions may differ and may depend on $G$. For scattering maps unitary on this sector and tending to the identity in operator norm, four fixed complex-linear measurements are optimal. Three suffice if $\|S_G-I\|=o(\sqrt{GM^2})$~\cite[Sec.~SVI~B]{SM}.

Suppose instead that the supertranslation can mix different beam axes. Fix the incoming and outgoing BMS actions independently of $G$. Why should odd and even angular momenta behave differently? For equal helicities Bose symmetry leaves only even spins. Opposite helicities supply a single copy of each spin $j\ge4$. A nonuniform charge sector containing odd spins would therefore exhaust every sufficiently large odd partial wave. The resulting restriction on the angular dependence of the amplitude is incompatible with Einstein deflection (Theorem~\ref{thm:distinct}).

Thus every odd spin is collective. At most two complete towers of even spins can carry nonuniform charge. Both can survive, even with unitary scattering maps tending to the identity in norm~\cite[Sec.~SVI~D]{SM}.

How much more must we know about small deflections to recover \Eq{conclusioncollective} on the entire sector? By Theorem~\ref{thm:forward} it suffices that, along one sequence $G_n\downarrow0$, $A_{G_n}$ remain bounded on each smooth angular test vanishing with all its derivatives at \mbox{coincident axes}. A surviving tower would force some rotation-invariant extension of the Einstein Born kernel to have a common singular value at all sufficiently large even spins. The logarithmic dependence of the partial waves on angular momentum excludes this possibility, even allowing for angular contact terms (Appendix~\ref{rigidity}).

Equivalently, we may require agreement on all smooth tests along that sequence after suppressing forward and exchange scattering by some positive integral power of $\sin^2\theta$. Suppression to infinite order by the weight in \Eq{einstein:weight} can conceal both nonuniform towers. In terms of wave packets, boundedness of the matrix elements of $A_{G_n}$ for all smooth incoming and outgoing packets supported in two externally tangent closed angular discs suffices. Any positive separation between the discs would leave us with the hypothesis of Theorem~\ref{thm:distinct} alone (Appendix~\ref{rigidity:forward}).

Under Theorem~\ref{thm:forward}, or Theorem~\ref{thm:axis} for sufficiently small $G>0$, the charge in \Eq{conclusioncollective} is exact. At fixed rest four-momentum $(M,\vec0)$ it gives $M/3$ for $f(\vec n)=n_3^2$, independently of how sharply the beams are directed. If the momentum labels describe observed gravitons, the gravitational contributions would have to tend to $-2M/3$ and $M/3$, respectively, as we concentrate the incident beams about the third axis and the outgoing beams about the first.

In the terminology of Donnay and Herfray the soft part of the total supermomentum vanishes, since the full charge coincides with the hard supermomentum associated with the total four-momentum. In the gravitational memory balance law~\cite{PSamp}, however, we subtract the sum of the individual particle contributions. The difference is
\begin{equation}\label{conclusionmemory}
 \charge-\charge_{\mathrm{part}}
 =\frac{M}{4\pi}\,\dd\Omega-\frac M2(\delta_{\vec m}+\delta_{-\vec m}) .
\end{equation}
It vanishes on the four translation weights $1,n_1,n_2,n_3$. It is a signed distribution and can be expressed as the double divergence of a square-integrable memory tensor~\cite[Sec.~SV]{SM}.

Let us return to the preparation of the second particle. Choose a patch of sky, as small as we please, traversed by neither the incoming nor the outgoing gravitons. For every smooth nonzero $f\ge0$ supported in this patch, both particle contributions vanish. Equation~\eqref{conclusioncollective}, however, gives a strictly positive charge.

Suppose that a single graviton carries its full supertranslation charge along its direction of motion. Under the hypotheses of Theorem~\ref{thm:forward}, or those of Theorem~\ref{thm:axis} for sufficiently small $G>0$, preparing the second graviton must already change the charge along generators of $\Scri^+$ traversed by neither particle. The subsequent scattering conserves it.

Can we prepare such an incoming state?

Suppose that the Hamiltonian is bounded below and that in every finite frequency interval bounded away from zero the physical radiative field obeys the canonical Weyl relations. Suppose also that under a supertranslation each mode of frequency $\omega$ and direction $\vec n$ acquires the phase $\mathrm e^{\mathrm i\omega f(\vec n)}$. At a separately prescribed invariant mass we require the charge addition law~\eqref{away:sum}, agreement of measurements on nested frequency intervals and the conditional density of \Sec{away:radiative}.

Suppose that we observe $n\ge1$ gravitons in such an interval. Specify the momenta of $n-1$ of them and the supertranslation charge of all degrees of freedom other than these $n$ gravitons. This fixes the charge $r$ in \Eq{intro:observed}. The remaining graviton still has a probability density in its direction of motion. At most one direction allows $r$ to cancel its point contribution, and this direction has probability zero. Thus a normalisable timelike state carrying the collective charge with certainty contains no radiative graviton of strictly positive frequency (Theorem~\ref{thm:radiative}).

If gravitational memory distinguishes states of the same momenta and helicities~\cite{Prabhu}, the arguments of \Sec{sec:einstein} need no longer force the collective charge. How many additional states would we need? Under these radiative hypotheses, if even one integer spin has finite multiplicity in a closed bosonic BMS-invariant sector at the given mass, the two observed gravitons exhaust the full charge almost surely. Their four-momentum and quadrupole determine both momenta up to interchange (Theorem~\ref{thm:multiplicity}). Suppose that we observe two gravitons with certainty on each side, with beam axes confined to disjoint sets. A nonzero deflection amplitude then requires infinitely many copies of every integer spin on at least one side.

Even with unrestricted spin multiplicities, the full charge determines the momenta of finitely many observed gravitons if they exhaust the energy and $\charge\in H^{-2}(S^2)$ almost surely. This statement concerns normalisable packets in the full radiative representation, without conditioning on invariant mass. It includes the contribution from square-integrable memory. For more singular charges we have constructed a representation admitting deflection~\cite[Secs.~SVII~F and~G]{SM}. Whether a physical gravitational field can realise such a charge remains open.

For two observed gravitons to deflect, the distributions of the full supertranslation charge must overlap for distinct beam axes. Otherwise a measurement of the charge would distinguish the two preparations with certainty, and conservation would forbid the transition. Under the radiative hypotheses of \Sec{sec:away}, the collective charge cannot provide this overlap.

\section*{Acknowledgments}
OpenAI's ChatGPT was used in developing and checking the arguments, consulting the literature and drafting this manuscript.
\section*{Data availability}
No research data were generated or analysed in this theoretical work.

\clearpage
\section*{End Matter}
\renewcommand{\theequation}{\theapp\arabic{equation}}
\renewcommand{\theHequation}{EM.\theapp.\arabic{equation}}

\proofpart{rayproof}{From locality at null infinity to null momentum}
In the usual Mellin basis of massless particles the celestial coordinate specifies the direction of propagation. A massive conformal primary also carries a celestial coordinate. What physical interpretation must we give this coordinate if we impose vacuum locality without specifying the particle content of the state?

In Sec.~II~C we approached this question by preparing normalised packets in progressively smaller caps about a celestial point. We shall construct the conditional four-momentum distributions of \Eq{conditional}.

There is a difficulty in applying the null rotations of \Eq{nullmobius}. The origin of a stereographic chart has area zero. An almost-everywhere construction alone would not justify applying the null rotations there.

\subsection{Covariance and the four-momentum measure}
Recall that $T\varphi=\ket{\Psi_\varphi}$ is the state obtained by smearing the primary and removing its zero-momentum component, as in \Eq{zeroremoved}.

Let $\Lambda_g$ denote the Lorentz transformation associated with $g$. Since $\dd^2z'=|D|^{-4}\dd^2z$, changing variables in \Eq{smearing} gives $U(g)T=TV(g)$, with
\begin{equation}\label{testlaw}
\begin{aligned}
 (V(g)\varphi)(\lambda,z')&=|D|^2(W_g(z)\varphi(z))(\lambda),\\
 (W_g(z)h)(\lambda)&=|D|^{-2\mathrm{i}\lambda}
 \left(\frac{D}{|D|}\right)^{-2J}h(\lambda).
\end{aligned}
\end{equation}
Here $\varphi(z)$ denotes the profile in $\lambda$ and $D=cz+d$ as in \Eq{primarylaw}. The projection removed in \Eq{zeroremoved} commutes with Lorentz transformations. We work in regular spin frames, subdividing tests by a partition of unity when a change of chart is necessary.

For tests supported respectively in the two prescribed caps put
\begin{equation}\label{ray:nu}
 \nu(B)=\bra{\Psi_\chi}E_P(B)\ket{\Psi_\varphi}.
\end{equation}
Cauchy--Schwarz on disjoint spectral projections bounds the total variation of this complex measure by $\|\Psi_\chi\|\|\Psi_\varphi\|$.

We employed the exponential weight in \Eq{laplace} because even the mean energy of either preparation may be infinite. Replace $b$ by $\zeta\in\C^4$ with $\operatorname{Re}\zeta\in V_+$. On compact subsets of this tube,
\begin{equation}\label{ray:tube}
 (\operatorname{Re}\zeta)_\mu p^\mu\ge c|p|_{\rm E},
 \qquad p\in\overline V_+ ,
\end{equation}
for some $c>0$, where $|\cdot|_{\rm E}$ is the Euclidean norm. The exponential thus permits differentiation to all orders under the integral.

By \Eq{laplace} the transform vanishes on an open real subcone. Take a real open box in this subcone. Applying the identity theorem successively in the four coordinates gives vanishing on a complex neighbourhood, hence throughout the connected tube.

At $\zeta=b+\mathrm{i}x$ this says that the Fourier transform of $\mathrm{e}^{-b_\mu p^\mu}\nu$ vanishes. The weight is strictly positive, so $\nu=0$. The covariance and partition of unity argument of \Sec{sec:locality} extends \Eq{diag} to arbitrary disjoint celestial supports.

\subsection{The scalar product}
Orthogonality of preparations in disjoint celestial regions would also hold for a scalar product involving angular derivatives. Are such derivatives compatible with Lorentz covariance?

Continuity of $T$ on tests gives a distributional kernel for $\langle T\chi\vert T\varphi\rangle$ by the Schwartz kernel theorem. By \Eq{diag} it is supported on $z=z'$.

Write $N_c$ for the Lorentz group element acting by $z\mapsto z+c$. By \Eq{testlaw} it simply translates both tests. The coefficients in the expansion of the kernel in normal derivatives of the angular delta distribution are therefore independent of the common angular coordinate. Locally in $\lambda,\lambda'$ we have a finite sum
\begin{equation}\label{diagonalkernel}
 \sum_\alpha c_\alpha(\lambda,\lambda')\partial^\alpha\delta^{(2)}(z-z').
\end{equation}
The variables of $\overline\chi$ and $\varphi$ are $(\lambda,z)$ and $(\lambda',z')$, respectively. Uniqueness of the expansion and differentiation of its invariance under \Eq{testdilation} at $a=1$ give
\begin{equation}\label{dilation}
 \big[-|\alpha|+\mathrm{i}(\lambda'-\lambda)\big]c_\alpha=0 .
\end{equation}
For $|\alpha|>0$ the multiplier has a smooth reciprocal. At order zero, multiplication by $\lambda'-\lambda$ annihilates the delta distribution but lowers the order of each of its nonzero normal derivatives. Thus $c_0=u(\lambda)\delta(\lambda'-\lambda)$.

Taking $\varphi=hf$ with $\|f\|_{L^2(\dd^2z)}=1$ gives $\langle u,|h|^2\rangle=\|T(hf)\|^2\ge0$. For any nonnegative test $\eta$, take a real smooth cutoff of compact support $\rho$ equal to one near its support. The squares of $\rho\sqrt{\eta+\epsilon}$ tend to $\eta$ in the test topology as $\epsilon\downarrow0$. Hence $u$ is a positive distribution and so a positive Radon measure $\sigma$.

This proves \Eq{angularnorm} without assuming a density in $\lambda$.

Denote the Hilbert space of Mellin profiles by $\mathcal K=L^2(\R,\dd\sigma)$. Unless $T=0$, in which case the assertion of Theorem~\ref{thm:support} is immediate, quotienting the tests by $\ker T$ and completing gives an isometry
\begin{equation}\label{celisometry}
 T:L^2(\C,\dd^2z;\mathcal K)\longrightarrow\cH .
\end{equation}
The space $\mathcal K$ is separable. The factor $|D|^2$ in \Eq{testlaw} compensates for the area Jacobian in the squared norm, and $W_g(z)$ is unitary.

\subsection{Restricting the four-momentum}
Preparations in disjoint celestial regions remain orthogonal however we restrict their four-momentum. Their momentum distributions could nevertheless coincide.

How can we determine the momentum distribution associated with each celestial position?

Suppose that we prepare a state by smearing the primary and subsequently retain only the outcomes of a momentum measurement in $B$. We have no reason to expect that the resulting state can itself be prepared by smearing the same primary. Thus $E_P(B)$ need not preserve the range of $T$.

For a continuous function $F$ vanishing at infinity on $\R^4$, put
\begin{equation}\label{compression}
 A_F=T^\dagger F(P)T,\qquad \|A_F\|\le\|F\|_\infty .
\end{equation}
The expectation of $A_F$ in a normalised smearing profile is the average of $F(p)$ in the corresponding momentum measurement. The map $F\mapsto A_F$ is positive. Its extension to indicators need not take values in projections.

Let $P_D$ restrict the angular smearing to a Borel region $D$ by multiplication by its indicator. Approximate vectors supported in $D$ and its complement by restricting them to disjoint compact subsets, using regularity of their squared norm measures. Smooth tests supported in disjoint open neighbourhoods approximate the restricted vectors. Equation~\eqref{diag} and boundedness now give
\begin{equation}\label{ray:mask}
 (1-P_D)A_FP_D=P_DA_F(1-P_D)=0.
\end{equation}
Thus $A_F$ commutes with every angular multiplication operator. Contributions from different celestial positions do not interfere in the measurement. Different Mellin profiles at the same position may still interfere.

In a countable orthonormal basis of $\mathcal K$ each scalar matrix entry of $A_F$ is itself multiplication by a function. Indeed, on a bounded disc its action on the indicator of the disc determines its action on every bounded function supported there. Exhausting the plane by discs gives the multiplier. Testing finite rational complex linear combinations of basis vectors on arbitrary bounded sets gives a measurable field with
\begin{equation}\label{fibremult}
 (A_F\varphi)(z)=A_F(z)\varphi(z),\qquad
 \|A_F(z)\|\le\|F\|_\infty
\end{equation}
almost everywhere.

The exceptional set could depend on $F$. We shall need to vary the momentum observable with the celestial position.

In the space $C_0(\R^4)$ of these observables take a countable dense self-adjoint algebra over the complex rationals. Outside a single set of zero area the bound, rational linearity, adjoint relations and positivity on squares hold simultaneously. Uniform approximation, applied also to square roots of nonnegative functions, gives a positive contraction $F\mapsto A_F(z)$ on all of $C_0(\R^4)$.

By the Riesz representation theorem and polarisation there is a positive operator-valued measure $M_z$, with $M_z(\R^4)\le1$, such that
\begin{equation}\label{riesz}
 \begin{aligned}
 \bra h A_F(z)\ket h&=\int_{\R^4}\dd\mu_{h,z}(p)\,F(p),\\
 \mu_{h,z}(B)&=\bra h M_z(B)\ket h .
 \end{aligned}
\end{equation}
Countable additivity holds in matrix elements. Approximation of indicators of open sets from below by continuous functions, followed by the monotone class theorem, gives measurability in $z$ for every Borel set $B$.

For a general packet we consequently have
\begin{equation}\label{disintegrate}
 \|E_P(B)T\varphi\|^2
 =\int_{\C}\dd^2z\,\bra{\varphi(z)}M_z(B)\ket{\varphi(z)} .
\end{equation}
Indeed the two measures agree against every $F\in C_0(\R^4)$, first for simple $\mathcal K$-valued functions and then by density.

\subsection{Covariance at a specified celestial point}
We could change $M_z$ at any specified point without affecting a single probability in \Eq{disintegrate}.

To compare the distributions at different celestial positions, transport them to a common direction. The Lorentz transformation $N_{-z}$ carries $z$ to the origin of the chart whilst leaving the Mellin profile unchanged.

From $U(g)T=TV(g)$ and Lorentz covariance of $P^\mu$ we have $V(g)^{-1}A_FV(g)=A_{F\circ\Lambda_g}$. For $g=N_c$ this gives
\begin{equation}\label{transport}
 A_F(z+c)=A_{F\circ\Lambda_{N_c}}(z)
\end{equation}
almost everywhere. For each fixed $c$, density and \Eq{fibremult} give a common set of full measure for \emph{all} $F$.

Put $B_F(z)=A_{F\circ\Lambda_{N_{-z}}}(z)$. The translated test depends continuously on $z$ in the uniform norm, first for compactly supported $F$ and then by uniform approximation. Approximating it by simple maps into the countable dense algebra gives weak measurability of $B_F$.

Equation~\eqref{transport} gives
\begin{equation}\label{commonpoint}
 B_F(z+c)=B_F(z)
\end{equation}
for almost every $z$ at each $c$. Fubini and the change of variables $w=z+c$ give equality of the matrix elements at almost every pair $(z,w)$. Each matrix element is therefore constant almost everywhere.

Taking countable dense sets of Mellin profiles and momentum observables, and then using continuity, gives a single transported map $A^0$. Undoing the transport,
\begin{equation}\label{continuousfield}
 A_F(z)=A^0_{F\circ\Lambda_{N_z}}
\end{equation}
defines a representative at \emph{every} $z$, continuous in operator norm for each $F$.

The measures are Lorentz transports of a single measure. For any Lorentz-invariant Borel set $B$, $M_z(B)$ is therefore independent of $z$. Applying \Eq{disintegrate} to the whole momentum space, the closed future cone and the origin gives, respectively,
\begin{equation}\label{fibremass}
 M_z(\R^4)=M_z(\overline V_+)=1,\qquad M_z(\{0\})=0 .
\end{equation}
In particular, $\mu_{h,z}$ is a probability measure for every normalised Mellin profile $h$.

We can now recover the distribution at a specified point using only normalisable preparations. Take normalised angular tests $f_\epsilon$ supported in caps shrinking to $z_0$. Then
\begin{equation}\label{ray:caplimit}
\begin{aligned}
 &\lim_{\epsilon\downarrow0}
 \bra{\Psi_{hf_\epsilon}}F(P)\ket{\Psi_{hf_\epsilon}}\\
 &\qquad=\int_{\R^4}\dd\mu_{h,z_0}(p)\,F(p).
\end{aligned}
\end{equation}
No state of sharp celestial position has been assumed to exist.

For a general Lorentz transformation, \Eq{testlaw} gives almost everywhere
\begin{equation}\label{pointcov}
 W_g(z)^\dagger A_F(g\cdot z)W_g(z)=A_{F\circ\Lambda_g}(z).
\end{equation}
In regular frames $W_g(z)$ is strongly continuous by dominated convergence in $\dd\sigma$. Both sides thus have continuous matrix elements and agree everywhere in their common chart.

Consider now the null rotations which \emph{leave the origin fixed}. For $z\mapsto z/(1+cz)$ we have $W_g(0)=1$. Uniqueness in \Eq{riesz} gives invariance of $\mu_{h,0}$ for every $h$.

In the convention of \Eq{direction} represent $p$ by
\begin{equation}\label{spinormomentum}
 \mathsf p=\begin{pmatrix}p^-&p^1+\mathrm{i}p^2\\
 p^1-\mathrm{i}p^2&p^+\end{pmatrix},
 \qquad g=\begin{pmatrix}1&0\\c&1\end{pmatrix}.
\end{equation}
The first row of $g\mathsf p g^\dagger$ gives \Eq{nullmom} with $\vec a=(\operatorname{Re}c,-\operatorname{Im}c)$.

On $p^->0$ the ratios $\vec p_\perp/p^-$ undergo arbitrary translations. Their distribution would give a finite translation-invariant measure on the plane and must therefore vanish.

The spectrum condition leaves $p^-=0$, whence $0\leq p^\mu p_\mu=-|\vec p_\perp|^2$. Only the ray $p^\mu=E(1,\vec e_3)$, $E>0$, remains.

By covariance the corresponding assertion holds at every celestial point. Equation~\eqref{disintegrate} proves the momentum support assertion of Theorem~\ref{thm:support}.

The restriction to continuous observables in \Eq{ray:caplimit} matters. For every finite-width angular packet the probability of finding the momentum exactly along the central ray is zero. In the limiting conditional distribution it is unity.

\emph{Which Poincar\'e representation have we obtained?}---Null four-momentum alone would still allow continuous spin. Can the primary generate such a representation?

\begin{proposition}\label{prop:rayhelicity}
Under the hypotheses of Theorem~\ref{thm:support}, the closed linear span of the spacetime translates of all the states $T\varphi$ carries a multiple of the ordinary massless helicity representation of celestial spin $J$, in the convention of \Eq{primarylaw}, for the connected Poincar\'e group or its double cover.
\end{proposition}
\begin{proof}
At the celestial origin put $x=\log(E/E_*)$, with $E_*>0$, and denote by $N$ the measure $M_0$ in this coordinate. The boost inducing $z\mapsto\mathrm e^t z$ sends $x$ to $x-t$, so
\begin{equation}\label{ray:logcov}
 \begin{aligned}
 (W_t h)(\lambda)&=\mathrm e^{\mathrm it\lambda}h(\lambda),\\
 W_t^\dagger N(B)W_t&=N(B+t).
 \end{aligned}
\end{equation}
By the covariant measure theorem of Cassinelli, De~Vito and Toigo~\cite[Theorem~4.1]{CDTcov} there is an isometry $A:\mathcal K\to L^2(\R,\dd x;\mathcal D)$, for a separable multiplicity space $\mathcal D$, with
\begin{equation}\label{ray:dilation}
 N(B)=A^\dagger\mathbf1_B A,\qquad
 (AW_t h)(x)=(Ah)(x+t).
\end{equation}
We take the dilation minimal. Indeed, the projection onto the closed span of $\mathbf1_B Ah$ commutes with both multiplication by indicators and translations in $x$. It is therefore a constant projection on $\mathcal D$, which we may restrict to its range.

At a general celestial position put $\omega=E/(1+|z|^2)$ and $x=\log(\omega/E_*)$. Equations~\eqref{disintegrate} and \eqref{continuousfield} identify $T\varphi$ with
\begin{equation}\label{ray:wave}
 \Phi_\varphi(z,x)=(A\varphi(z))(x)
\end{equation}
in $L^2(\dd^2z\,\dd x;\mathcal D)$.

Indeed the scalar products of all $E_P(B)T\varphi$ agree with those of $\mathbf1_B(p)\Phi_\varphi$. The closed linear span of the former is the translation-generated subspace by Fourier uniqueness. The latter have dense linear span by minimality, taking rectangles in $z,x$.

Since $\omega'=|D|^2\omega$ and $\dd^3p/(2E)=2\omega^2\dd x\,\dd^2z$, the wavefunction $u=\Phi/(\sqrt2\,\omega)$ relative to the invariant momentum measure transforms by Eqs.~\eqref{testlaw} and \eqref{ray:dilation} as
\begin{equation}\label{ray:phase}
 u'(\Lambda_g p)=\left(\frac{D}{|D|}\right)^{-2J}u(p).
\end{equation}
Covariance of the momentum projections extends the Lorentz transformation law to this entire subspace.

The null rotations in the little group act trivially. The rotation $z\mapsto\mathrm e^{\mathrm i\theta}z$ acts at the reference momentum by $\mathrm e^{\mathrm iJ\theta}$, with the same character on every copy.
\end{proof}

The multiplicity is unrestricted. We have made no assumption concerning particle number in an underlying Fock space.

\emph{How much locality is necessary?}---Could a violation of vacuum locality confined to low frequencies account for a massive intermediate state?

\begin{proposition}\label{prop:raythreshold}
Let $\mathcal O$ be a Lorentz principal-series primary satisfying the covariance and continuity assumptions of \Sec{sec:vaclocal}. Suppose that the spectrum condition holds. Let $U$ be any nonempty open celestial cap and $0\leq E_0<\infty$. Suppose that
\begin{equation}\label{ray:high}
 \bra{\Psi_\chi}E_H(I)\ket{\Psi_\varphi}=0
\end{equation}
for every bounded interval $I\subset(E_0,\infty)$ and all tests with disjoint celestial supports contained in $U$.

Then the conclusions of Theorem~\ref{thm:support} and Proposition~\ref{prop:rayhelicity} hold.
\end{proposition}

The idea is to boost both preparations into $U$ whilst reducing the threshold in the rescaled energy measurement. In the limit we can measure every null component of the four-momentum. We give the proof in the Supplemental Material~\cite[Sec.~SI~I]{SM}.

Consequently, if the primary transfers timelike four-mo\-men\-tum to the vacuum with nonzero probability, \emph{in every open cap and above every finite energy threshold} there are two disjointly supported preparations which interfere in a measurement of the energy.

\makeatletter
\def\p@subsection{}
\makeatother
\proofpart{lowproof}{The angular dependence of the supertranslation charge}

How can a single choice of supertranslation suffice to determine, by measuring spin, the probability that the full charge is uniformly distributed in the centre-of-momentum frame?

Consider again the apparent counterexample following \Eq{cut}. If two gravitons of equal energy travel in opposite directions and the charge comes entirely from the particles, their contributions cancel for every odd $f$. However large the supertranslation, the angular momentum distribution remains unchanged.

We have chosen $f$ to be odd in the centre-of-momentum frame of a pair with prescribed four-momentum. A normalisable packet superposes different four-momenta even when the invariant mass is fixed. We must bring the \emph{same} supertranslation to each of these centre-of-momentum frames.

\subsection{The charge in the centre-of-momentum frame}\label{ang:rest}

On the future mass shell $P^\mu P_\mu=M^2>0$, the point $P^\mu=(M,\vec0)$ has measure zero. We could change the conditional charge projections there without affecting the probability of any measurement in a normalisable packet.

Instead, we bring the projections at almost every momentum to a common centre-of-momentum frame. We need this construction also for Theorem~\ref{thm:noeig} and \Eq{spin}.

Let $B_P$ boost $(M,\vec0)$ to $P$ without rotation. Any Lorentz transformation $h$ taking the same rest momentum to $P$ differs from $B_P$ by a rest rotation $k_h=B_P^{-1}h$.

In the timelike Poincar\'e decomposition let $E_{M,P}$ denote the conditional joint spectral measure of the charges. For a Borel set $C$ of rest-frame charge profiles put
\begin{equation}\label{ang:transport}
 A_M(h;C)=V(k_h)^{-1}E_{M,P}(hC)V(k_h),
\end{equation}
where $(h\charge_0)[f]=\charge_0[h^{-1}f]$ and $V$ implements rest rotations.

The Wigner rotation of $g$ at $P$ is $k_{gh}k_h^{-1}$. Thus, for each fixed $g$, covariance gives
\begin{equation}\label{ang:covariance}
 A_M(gh;C)=A_M(h;C)
\end{equation}
for almost every $(M,h)$.

The exceptional set may depend on $g$. Apply Fubini's theorem in $(M,g,h)$ to matrix elements on a countable determining family and change variables from $(g,h)$ to $(gh,h)$. For almost every $M$ the transported projections coincide at almost every pair of group elements.

We thus obtain a common rest-frame spectral measure $E_M^0$. Since $k_{hR}=k_hR$, evaluating \Eq{ang:transport} at $h$ and $hR$ gives
\begin{equation}\label{ang:rotation}
 E_M^0(RC)=V(R)E_M^0(C)V(R)^{-1}.
\end{equation}
The same construction applies at a prescribed mass when the representation is specified on that shell (Sec.~SIV~B of the Supplemental Material~\cite{SM}). We use the double cover for half-integral spins.

\subsection{Why one supertranslation suffices}\label{ang:one}

Varying the momentum ensures that the test in \Eq{cut} sees every harmonic degree above one. Varying the rotation in the centre-of-momentum frame then rules out a stationary response for almost every orientation of a nonuniform charge.

Let $f$ be smooth and real, with a nonzero harmonic component of some degree $k\geq2$. Recall that $f_P=B_P^{-1}f$.

What becomes of an odd spherical harmonic under a boost?

For $x=n_3$ the infinitesimal boost in \Eq{testboost} gives
\begin{equation}\label{boostrecurrence}
 \begin{aligned}
 K_3P_k(x)
 &=-(1-x^2)P_k'(x)-xP_k(x)\\
 &=\frac{(k-1)(k+1)}{2k+1}P_{k+1}(x)\\
 &\quad-\frac{k(k+2)}{2k+1}P_{k-1}(x).
 \end{aligned}
\end{equation}
For instance,
\begin{equation}\label{ang:odd}
 K_3P_3=\frac87P_4-\frac{15}{7}P_2 .
\end{equation}
Both harmonics are even. An infinitesimal boost already introduces components for which the contributions of the antipodal beams add. The inverse boost reverses the sign of the first-order variation.

The coefficient of $P_{k+1}$ vanishes at $k=1$, as it must. A Lorentz transformation takes an ordinary translation into another ordinary translation.

For $k\geq2$ both coefficients are nonzero. The closed Lorentz span of $f$ in $C^\infty(S^2)$ contains, by rotation projection, the entire harmonic space of degree $k$. Differentiating along an axial boost and projecting again supplies the neighbouring harmonic spaces. Iteration gives every degree above one.

Consequently, no component $(f_P)_l$ with $l\geq2$ can vanish identically in $P$, since rotations preserve harmonic degree and every Lorentz transformation is a product of a boost and a rotation.

Moreover, by the change of variables in \Eq{chargeboost}, each harmonic coefficient of $f_P$ is the integral of $f$ against a kernel real analytic in the boost parameters. Thus the zero set of each component norm squared has measure zero. There are only countably many degrees. Hence, at almost every momentum,
\begin{equation}\label{ang:all}
 \boxed{(f_P)_l\ne0\quad\text{for every }l\geq2.}
\end{equation}

\emph{Can the contributions of different harmonics cancel when we rotate the weight?}

Fix such a momentum and a rest-frame charge profile $\charge_0$. Put
\begin{equation}\label{ang:F}
 F(R)=\charge_0[Rf_P].
\end{equation}
Since $\charge_0[1]=M$, its average over rotations is $L_P[f]$. Write $\charge_{0,l}$ and $(f_P)_l$ for the vectors of harmonic coefficients in a real orthonormal basis of degree $l$.

The dipole of $\charge_0$ vanishes in the centre-of-momentum frame. Orthogonality of rotation matrices therefore gives, with normalised Haar measure,
\begin{equation}\label{ang:variance}
 \boxed{\begin{aligned}
 &\int\dd R\,|F(R)-L_P[f]|^2\\
 &\qquad=\sum_{l\geq2}
 \frac{\|\charge_{0,l}\|^2\|(f_P)_l\|^2}{2l+1}.
 \end{aligned}}
\end{equation}
The series converges since the harmonic coefficients of a distribution grow at most polynomially and those of a smooth function decrease faster than every inverse power of~$l$.

Every term is nonnegative. By \Eq{ang:all} the variance vanishes precisely when the charge is uniform.

Suppose now that $f$ is real analytic, as in Theorem~\ref{thm:spincollective}. For a nonuniform charge $F$ is nonconstant and real analytic, even for distributional $\charge_0$, since the latter has finite order. Its angular derivatives vanish simultaneously only on a set of Haar measure zero.

Recall from \Eq{spin:response} that $B_f$ is the greatest absolute rate of change of $F$ under an infinitesimal rotation at the identity. Thus $Z_f$ projects onto the profiles for which $F$ is stationary there. The charge $F(I)$ itself need not vanish.

Could our packet concentrate on precisely these exceptional orientations?

Let $Q_P$ project onto the nonuniform profiles for which $B_f=0$, and let $\ket{w_P}$ denote the component of the packet at momentum $P$. By covariance,
\begin{equation}\label{ang:average}
 \int\dd R\,\|Q_PV(R)\ket{w_P}\|^2=0.
\end{equation}
Indeed, resolving the joint spectral measure and integrating first over rotations gives the measure of the stationary orientations of each nonuniform profile.

The integrand is continuous and nonnegative. It therefore vanishes also at the identity. Integration over $P$ gives
\begin{equation}\label{ang:zero}
 \boxed{Z_f=E_{\col}.}
\end{equation}

We have made no assumption of rotational invariance of the packet.

A pair carrying a collective charge need not have spin zero. At each momentum the supertranslation supplies a common phase, leaving the entire spin distribution of this component unchanged. On the remaining component $B_f>0$ with probability one.

The two bounds in Eqs.~\eqref{spin:upper} and~\eqref{spin:lower} therefore give, for $J_t\to\infty$ with $J_t/|t|\to0$,
\begin{equation}\label{ang:cut}
 \boxed{\lim_{|t|\to\infty}
 \|\Pi_{j\leq J_t}U(tf)\ket w\|^2=\|E_{\col}\ket w\|^2 .}
\end{equation}

\emph{What if the weight is only smooth?}

For a smooth $f$ outside the translation subspace, \Eq{ang:variance} still implies that, at almost every momentum, $F$ is nonconstant for every nonuniform charge. A smooth function, however, may be stationary on a set of positive measure without being constant there.

Does an infinitesimal rotation change the measured charge to first order? If we choose a rotation at random, with what probability do we recover exactly the original charge?

The first question led us to $Z_f$. For the second, let $A_f$ project onto the profiles satisfying
\begin{equation}\label{ang:level}
 \int\dd R\,\mathbf1_{\{F(R)=F(I)\}}>0 .
\end{equation}
A smooth function is stationary at almost every point of each of its level sets of positive measure. There are at most countably many such levels. Rotation covariance and averaging therefore give
\begin{equation}\label{ang:chain}
 \boxed{E_{\col}\leq A_f\leq Z_f.}
\end{equation}

Which probability do we measure by retaining the low partial waves?

Write $p_J(t)=\|\Pi_{j\leq J}U(tf)\ket w\|^2$. For every smooth real $f$ and every normalisable timelike packet the limit at fixed $J$ exists, and
\begin{equation}\label{ang:iterated}
 \boxed{\lim_{J\to\infty}\lim_{|t|\to\infty}p_J(t)
 =\|A_f\ket w\|^2 .}
\end{equation}
In projecting onto a partial wave we add coherently the amplitudes for different orientations. Two orientations acquire a relative phase
\begin{equation}\label{ang:relative}
 \exp\!\left\{\mathrm it[F(R)-F(R')]\right\}.
\end{equation}
After integration over the packet, the interference contribution from $F(R)\ne F(R')$ tends to zero. In Sec.~SIV~D of the Supplemental Material~\cite{SM} we use Lorentz covariance and the Casimir identity in \Eq{testcasimir} to establish absolute continuity of the distribution of these charge differences away from zero. The absence of point masses at nonzero values alone would not suffice.

If instead $J_t\to\infty$ with $J_t/|t|\to0$, monotonicity in $J$ gives the lower bound below, whilst \Eq{spin} gives the upper bound,
\begin{equation}\label{ang:bounds}
 \begin{aligned}
 \|A_f\ket w\|^2
 &\leq\liminf_{|t|\to\infty}p_{J_t}(t)\\
 &\leq\limsup_{|t|\to\infty}p_{J_t}(t)
 \leq\|Z_f\ket w\|^2 .
 \end{aligned}
\end{equation}
Both bounds can be attained. For the lower bound choose increasing $T_n$ with $n/T_n\to0$ such that $p_n(t)$ remains within $1/n$ of its limit whenever $|t|\geq T_n$. Put $J_t=n$ for $T_n\leq|t|<T_{n+1}$. For the upper bound let $J_t$ grow as any positive power of $|t|$ less than one, as in \Eq{spin:smoothcut}.

Thus every diverging sublinear cut-off recovers the entire stationary component for every packet if and only if
\begin{equation}\label{ang:iff}
 \boxed{A_f=Z_f.}
\end{equation}

For the analytic weights of Theorem~\ref{thm:spincollective} all three projections in \Eq{ang:chain} coincide.

Suppose now that $Z_f-A_f\ne0$ and take a normalised packet in its range. By \Eq{ang:iterated} the probability of finding $j\leq J$ tends to zero for every fixed $J$. Yet, by \Eq{spin}, $(j+1/2)/|t|$ tends to zero in probability.

The rate at which we increase the spin cut-off can therefore affect the probability which we measure.

\subsection{When the supertranslation charge determines the beam axis}\label{ang:axis}

Suppose, as in Theorem~\ref{thm:axis}, that the full supertranslation charge and the beam axis can be measured simultaneously on both sides of the collision.

Since $\vec m$ and $-\vec m$ describe the same axis, the space of beam axes is $\mathbb{RP}^2$. A prescribed axis has measure zero. Applying the construction of \Sec{ang:rest} to
\begin{equation}\label{ang:orbit}
 SO(3)\longrightarrow\mathbb{RP}^2,
 \qquad R\longmapsto R[\vec m_0],
\end{equation}
gives a covariant conditional charge system at a reference axis $[\vec m_0]$.

In the absence of additional state labels the four helicity configurations allow at most four charge profiles at this axis on either side of the collision. Rotations about the axis cannot continuously permute a finite set. Each profile must therefore be invariant under these rotations.

A charge common to two distinct axes would be invariant under rotations about both. These generate the full rotation group, so the charge would be uniform.

To recover the beam axis from a nonuniform charge, take all the nonuniform profiles $q$ at the reference axis, incoming and outgoing, and assign
\begin{equation}\label{ang:recover}
 Rq\longmapsto R[\vec m_0].
\end{equation}
The assignment is unambiguous even where two rotation orbits intersect. It is continuous on each compact orbit and hence measurable on their finite union.

Conservation of supertranslation charge therefore prevents $S_G$ from connecting nonuniform components supported on disjoint sets of axes. It also prevents transitions between the uniform and nonuniform components.

Testing on incoming and outgoing packets supported in disjoint angular patches, the identity in \Eq{limit} makes no contribution. Hence, as an equality of distributional kernels for $\vec m'\ne\pm\vec m$,
\begin{equation}\label{ang:factor}
 \boxed{\begin{aligned}
 A_G(\vec m',\vec m)
 &=E_{\col,G}^{\rm out}(\vec m')\,
 A_G(\vec m',\vec m)\,
 E_{\col,G}^{\rm in}(\vec m).
 \end{aligned}}
\end{equation}
However small the departure from uniformity, if the full supertranslation charge distinguishes the orientation of the beams, its conservation forbids that component of the pair from deflecting.

\proofpart{rigidity}{The Einstein partial waves}

In Appendix~\ref{ang:axis} we assumed that the supertranslation charge and the beam axis could be measured simultaneously. Suppose now that measuring the charge can disturb the orientation of the beams.

Can we nevertheless determine the charge from the angular momentum dependence of the deflection amplitude?

We retain the hypotheses of \Sec{einstein:distinct}. In particular, the incoming and outgoing BMS actions may differ but are independent of $G$.

\subsection{Which spins can carry a nonuniform charge?}\label{rigidity:spins}

Consider a measurement of the angular distribution of supertranslation charge in the centre-of-momentum frame. Rotating the preparation gives a family of profiles comprising a rotation orbit. The rotations leaving a profile unchanged constitute its stabiliser.

For instance, the charge in \Eq{einstein:auxaxis} determines an unoriented axis $\vec a$, which need not coincide with the beam axis. Its stabiliser comprises rotations about $\vec a$ and rotations reversing it.

The spaces of charge profiles and rotation orbits are standard Borel (Sec.~SVII~D of the Supplemental Material~\cite{SM}). Decompose the joint charge projections and rotations over these orbits. On each orbit the rotation representation is induced from a representation of the stabiliser, by the imprimitivity theorem~\cite{Mackey,BH,Prabhu}.

Disjoint sets of orbits contributing to spin $j$ give orthogonal subspaces in its finite-dimensional multiplicity space. Thus, up to sets of measure zero, each spin occurs on only finitely many orbits. There are only countably many spins.

For a finite stabiliser $H$ and an irreducible representation $\sigma$ of $H$, the multiplicity of spin $j$ in the induced representation is
\begin{equation}\label{rigidity:finite}
 \frac{1}{|H|}\sum_{h\in H}\overline{\chi_\sigma(h)}\chi_j(h)
 =\frac{(2j+1)\dim\sigma}{|H|}+O(1).
\end{equation}
Indeed, the rotation character $\chi_j(h)$ stays bounded at each nonidentity element.

This would require arbitrarily many independent copies of spin $j$. Yet the two-graviton helicities supply at most three, irrespective of the number $2j+1$ of magnetic substates.

Almost every nonuniform charge profile in this sector must therefore have an infinite proper stabiliser. Its identity component is one-dimensional, so the stabiliser is an axial $SO(2)$ or its normaliser in $SO(3)$.

A nonzero axial weight of magnitude $k$ contributes once at each $j\ge k$. The normaliser combines the two signs of the weight into one irreducible representation. Weight zero gives every spin for $SO(2)$ and just one parity for the normaliser, since axis reversal acts on the weight-zero vector by $(-1)^j$.

The absence of spins 1 and 3 leaves precisely the two towers in Eqs.~\eqref{einstein:even} and~\eqref{einstein:tail}.

Rotation covariance alone permits a different scattering matrix at every spin. Supertranslations, however, relate the different spins belonging to the same irreducible component.

Using a common realisation of each such representation on the two sides of the collision, Schur's lemma gives a single, possibly rectangular, scattering matrix between its equivalent copies. The same matrix occurs at every spin in the tower.

In particular, a tower of the form~\eqref{einstein:tail} exhausts the unique odd-spin channel at every sufficiently large odd $j$. Passing to the physical helicity bases contributes just the fixed phases in \Eq{einstein:odd}.

\subsection{The finite parts}\label{rigidity:parts}

To calculate the Einstein partial waves we must extend the Born kernel to coincident axes. We shall make one such choice and subsequently examine the freedom in it.

We use the partial-wave multipliers of the angular operator, leaving the factor $2j+1$ in the kernel expansion.

For equal helicities, subtracting the forward value of the Legendre polynomial gives $-2H_j$ in \Eq{legendreintegral}. Indeed, by the Legendre recurrence the increment from $j-1$ to $j$ is $-2/j$, and the integral vanishes at $j=0$. Exchange gives the same contribution on even spins.

For opposite helicities the positive-helicity graviton orients the axis. We therefore need only the kernel $(1-x)^3/x$, with $x=(1-\cos\theta)/2$, apart from the overall normalisation.

The rotation matrix element $d^j_{44}$ supplies the factor $(1-x)^4P_{j-4}^{(0,8)}(1-2x)$~\cite{Blas,Wang}. Putting $n=j-4$ and $H_0=0$, the finite part is
\begin{equation}\label{finite}
 \begin{aligned}
 I_j&=\int_0^1\dd x\,\frac{(1-x)^7P_n^{(0,8)}(1-2x)-1}{x}\\
 &=-H_n-H_{n+8}+(-1)^n B(n+1,8).
 \end{aligned}
\end{equation}
To verify it, write $(1-x)^7/x=(1-x)^8[1/x+1/(1-x)]$. In the first integral replace $1/x$ by $x^{\epsilon-1}$ and subtract $1/\epsilon$. Rodrigues' formula gives
\begin{equation}\label{rodrigues}
 (1-x)^8P_n^{(0,8)}(1-2x)=\frac{1}{n!}
 \frac{\dd^n}{\dd x^n}\big[x^n(1-x)^{n+8}\big].
\end{equation}
Integration by parts, initially for $\operatorname{Re}\epsilon>n$, gives $(1-\epsilon)_n B(\epsilon,n+9)/n!$ before subtraction. Its constant term at zero is $-H_n-H_{n+8}$. In the second integral all $n$ derivatives fall on $(1-x)^{-1}$ and give the signed beta term in \Eq{finite}.

Writing $\lambda_j=j(j+1)$ and using \Eq{einstein:rho}, we obtain
\begin{equation}\label{rigidity:rational}
 \begin{aligned}
 I_j+2H_j
 &=\sum_{a=1}^4\frac{2a-1}{\lambda_j-a(a-1)}
   +\frac{(-1)^j7!}{\rho_j}\\
 &=\frac{16}{\lambda_j}+\frac{120}{\lambda_j^2}
   +O(\lambda_j^{-3}).
 \end{aligned}
\end{equation}
All three helicity channels thus exhibit the logarithmic dependence on angular momentum arising from $H_j\sim\log j$. The correction in \Eq{rigidity:rational} is rational in $j$ on each parity, a property we shall need when the channels can mix.

With the real normalisations of \Eq{born} the resulting diagonal partial waves are Hermitian and grow at most logarithmically, so they define an invariant distribution.

\subsection{Angular contact terms}\label{rigidity:contacts}

Could we remove this logarithmic dependence by changing the amplitude only at coincident axes?

Any two rotation-invariant distributional extensions differ by an angular contact term $C$ supported on the graphs $\vec m'=\pm\vec m$.

For scalar wavefunctions a Dirac delta distribution on the diagonal gives a constant partial-wave multiplier. Applying the angular Laplacian introduces a factor $-j(j+1)$.

To treat the mixed-helicity channel likewise, lift the equal-helicity channels to the sphere by even projection and put $D=\operatorname{diag}(1,1,\eth^4)$, where $\eth$ raises the spin weight~\cite{Boyle}.

The conversion is covariant under rotations and differentiation cannot enlarge support. Thus the entries of $D^\dagger C D$ are invariant scalar distributions with the same support restriction. On spin $j\ge4$ the raising factors are
\begin{equation}\label{spinrescaling}
 \begin{aligned}
 d_j&=\operatorname{diag}(1,1,\sqrt{\rho_j}),\\
 \rho_j&=\prod_{b=0}^{3}[\lambda_j-b(b+1)] .
 \end{aligned}
\end{equation}
Push each scalar entry forward by $u=\vec m'\cdot\vec m$. The result is supported at $u=\pm1$, hence is a finite sum of derivatives of Dirac delta distributions there.

By the addition theorem the multiplier is its pairing with $P_j(u)$ divided by $4\pi$, for angular measure $\dd\Omega$. Now
\begin{equation}\label{rigidity:endpoints}
 \begin{aligned}
 P_j^{(a)}(1)&=\frac1{2^a a!}
 \prod_{b=0}^{a-1}[\lambda_j-b(b+1)],\\
 P_j^{(a)}(-1)&=(-1)^{j+a}P_j^{(a)}(1).
 \end{aligned}
\end{equation}
The converted contact terms therefore give polynomials in $\lambda_j$ on each parity.

For Theorem~\ref{thm:distinct} take the odd projection \emph{after} conversion to scalar harmonics in the mixed channel. Both operations preserve the union of the two graphs.

If a nonuniform tower contains every sufficiently large odd spin, \Eq{einstein:odd} gives the corresponding multipliers $b_Gu_j$ of $S_G$, with $|u_j|=1$. The distribution with high odd multipliers $\rho_j u_j$ exists since these grow at most polynomially.

Between distinct axes its restriction and the low odd harmonics span a finite-dimensional, hence closed, space containing the converted odd kernels of $A_G$. Their distributional limit therefore has a representative with high odd multipliers $c\rho_j u_j$.

Its difference from the converted odd Born finite part is an angular contact term. Dividing by $\rho_j$ gives \Eq{einstein:compare}. The left-hand side is bounded, whereas no rational function of $j$ can cancel the logarithmic growth of $H_j$.

No limit of $b_G/(\mathrm iG)$ has been taken.

Every odd-spin state must therefore carry collective supertranslation charge. Each remaining nonuniform tower requires a spin-zero state, and there are only two. At least one of the three copies of every even spin $j\geq4$ must consequently carry collective charge.

\subsection{Can the even partial waves share a singular value?}\label{rigidity:singular}

At even $j\geq4$ there are three helicity channels. The linear combinations belonging to a nonuniform tower may vary with $j$, but independent changes of the incoming and outgoing orthonormal bases preserve the singular values of the scattering matrix.

Suppose that such a tower survives under the additional hypothesis~\eqref{einstein:flat}. In Sec.~SVI~E of the Supplemental Material~\cite{SM} we show that some rotation-invariant extension of the Einstein kernel must obey the partial-wave relations imposed by the tower, both for the scattering map and for its adjoint.

Consequently, in orthonormal bases adapted to the tower, the same rectangular matrix occurs as a direct summand of every sufficiently large even partial wave $B_j$. These partial waves must share a singular value. If the component occurs on only one side of the collision, the common singular value is zero.

We shall exclude this possibility for \emph{every} rotation-invariant extension.

Write $T_j=d_jB_jd_j$. By Eqs.~\eqref{legendreintegral} and~\eqref{rigidity:rational},
\begin{equation}\label{rigidity:log}
 T_j=H_j L_j+R_j,\qquad L_j=d_j E d_j,
\end{equation}
where $E$ is a constant invertible diagonal matrix and $L_j,R_j$ have rational entries in $j$. Indeed, each diagonal Born entry contains $-2H_j$ with a nonzero multiplier. The converted contact terms, including those mixing helicities, are polynomial in $\lambda_j$.

For fixed $s\ge0$,
\begin{equation}\label{det}
 \begin{aligned}
 \det[d_j(B_j^\dagger B_j-s^2 I)d_j]
 &=\det[T_j^\dagger d_j^{-2}T_j-s^2d_j^2]\\
 &=\sum_{a=0}^6 c_a(j)H_j^a,
 \end{aligned}
\end{equation}
where $c_a\in\C(j)$ and $c_6=|\det L_j|^2/\det(d_j^2)\ne0$.

Only finite matrices have been multiplied. Clear denominators, take the highest power of $j$ and then the highest surviving power of $H_j$ at that order. Since $H_j\sim\log j$, the corresponding term dominates eventually.

This proves \Eq{einstein:obstruction}, including $s=0$.

For fixed $z\in\C$, the same argument applied to $\det(T_j-zd_j^2)$ gives a cubic with leading coefficient $\det L_j\ne0$. Thus no eigenvalue can recur along an unbounded sequence of even spins either. We use this observation in Sec.~SVI~F of the Supplemental Material~\cite{SM}.

\subsection{How closely must we approach the forward direction?}\label{rigidity:forward}

Agreement with Einstein gravity between distinct axes excludes every nonuniform tower containing odd spins. Yet two complete even-spin towers may survive.

How much information about scattering through arbitrarily small angles suffices to exclude them?

Recall that \Eq{einstein:flat} requires the matrix elements of $A_{G_n}=(S_{G_n}-I)/(\mathrm iG_n)$, smeared against every smooth angular test vanishing with all its derivatives at coincident axes, to remain bounded along one common sequence $G_n\downarrow0$.

Under the hypotheses of Theorem~\ref{thm:distinct}, this condition is equivalent, along that sequence, to distributional convergence on all smooth angular tests of
\begin{equation}\label{rigidity:power}
 (\sin^2\theta)^k A_{G_n}\longrightarrow(\sin^2\theta)^k B
\end{equation}
for \emph{some} integer $k\geq1$, where $B$ denotes the Born kernel between distinct axes and the weighted kernel is locally integrable.

Indeed, every smooth test vanishing with all its derivatives at coincident axes remains smooth upon division by any fixed power of $\sin^2\theta$. Conversely, the uniform boundedness principle gives a common estimate involving only finitely many derivatives of the tests in \Eq{einstein:flat}. A sufficiently high power then permits us to remove an angular cut-off uniformly in $n$ (Sec.~SVI~E of the Supplemental Material~\cite{SM}).

Thus we may suppress forward scattering to arbitrarily high finite order.

What happens if we suppress it to infinite order?

The weight in \Eq{einstein:weight},
\begin{equation}\label{rigidity:weight}
 w(\theta)=\exp\!\left(-\frac1{\sin^2\theta}\right),
\end{equation}
is positive at every angle between distinct axes. Nevertheless, even convergence of $wA_G$ to $wB$ \emph{with all angular derivatives} need not imply collective charge.

Why does this not contradict Theorem~\ref{thm:forward}? The function $\sqrt w$ also vanishes to infinite order at both endpoints, yet it cannot be written as $w\varphi$ with $\varphi$ smooth.

In Sec.~SVI~D of the Supplemental Material~\cite{SM} we construct a fixed common BMS action and unitary scattering maps tending to the identity in operator norm for which both nonuniform even-spin towers survive. The construction accommodates any prescribed countable collection of smooth weights vanishing to infinite order at coincident axes. Every fixed partial wave of $S_G$ may even equal the identity for all sufficiently small $G$.

There is a simple formulation of \eqref{einstein:flat} in terms of wave packets. Consider two externally tangent closed discs in the space of beam axes. Prepare smooth incident packets supported in one disc and examine the amplitude for finding the outgoing pair in the other.

It suffices that the matrix elements of $A_{G_n}$ remain bounded for every such pair of packets and all helicities along one common sequence. The supports must be allowed to reach the point of contact. Separate the discs by however small a positive angle and both nonuniform towers may survive (Sec.~SVI~E of the Supplemental Material~\cite{SM}).

Thus, under the hypotheses of Theorem~\ref{thm:forward}, the forward singularity of the Einstein amplitude allows us to determine the full supertranslation charge on either side of the collision,
\begin{equation}\label{rigidity:collective}
 \boxed{\displaystyle
 \charge[f]=\frac M{4\pi}\int_{\CS}\dd\Omega\,f
 \quad\text{with probability one}.}
\end{equation}
The two gravitons may have arbitrary allowed angular momentum. Their full supertranslation charge cannot distinguish the orientation of the beams.


\begin{thebibliography}{99}
\addtolength{\baselineskip}{-0.35pt}
\rightskip=0pt plus 2em\relax
\bibitem{GHP} A.~Guevara, Y.~Hu and S.~Pasterski, Multiparticle contributions to the celestial OPE, \arx{2402.18798}.
\bibitem{CP} M.~Calkins and M.~Pate, Multi-particle celestial operator product expansions from the boundary, \arx{2601.04329}.
\bibitem{KP} J.~Kulp and S.~Pasterski, Multiparticle states for the flat hologram, \href{https://doi.org/10.1007/JHEP08(2025)091}{J. High Energy Phys. \textbf{08} (2025) 091}.
\bibitem{PS} S.~Pasterski and S.-H.~Shao, A conformal basis for flat space amplitudes, Phys. Rev. D \textbf{96}, 065022 (2017).
\bibitem{LZ} Y.~T.~A.~Law and M.~Zlotnikov, Massive spinning bosons on the celestial sphere, J. High Energy Phys. \textbf{06} (2020) 079.
\bibitem{IN} L.~Iacobacci and K.~Nguyen, Celestial decomposition of Wigner's particles, \href{https://doi.org/10.1103/snfw-gbbc}{Phys. Rev. D \textbf{111}, 125010 (2025)}, \arx{2411.19219}.
\bibitem{Have} E.~Have, K.~Nguyen, S.~Prohazka and J.~Salzer, Massive Carrollian fields at timelike infinity, \arx{2402.05190}.
\bibitem{Zheng} Y.-f.~Zheng, Carrollian dictionary for massive particles at null infinity, \arx{2608.11945}.
\bibitem{Chen} B.~Chen, Z.~Hu, R.~Liu and W.-J.~Ma, Massive particles in Carrollian holography, \arx{2611.28780}.
\bibitem{SM} See Supplemental Material at [URL will be inserted by publisher] for the principal-series and energy support arguments, directional energy estimates, the packet and contour calculations, crossed products, charge and spin estimates, the scope of the two converses, and the proofs and examples concerning radiative gravitons, including Refs.~\cite{PSW,GT,Helgason,DLMF,Wigner,Kaneta,Schaub,CDTcov,SPconc,LPconc,FKcone,FLShardy,ABV,McCarthyCrampin,LusinNovikov,Hairer}.
\bibitem{Guevara} A.~Guevara, Celestial OPE blocks, \arx{2108.12706}.
\bibitem{Deng} G.-T.~Deng, Incompleteness and minimality of complex exponential system, \href{https://doi.org/10.1007/s11425-007-0093-5}{Sci. China Ser. A \textbf{50}, 1467--1476 (2007)}.
\bibitem{FPR} L.~Freidel, D.~Pranzetti and A.-M.~Raclariu, A discrete basis for celestial holography, \arx{2212.12469}.
\bibitem{CMS} J.~Cotler, N.~Miller and A.~Strominger, An integer basis for celestial amplitudes, \arx{2302.04905}.
\bibitem{CDJ} J.~Cotler, P.~Dhivakar and K.~Jensen, Carrollian holographic duals are nonlocal, \href{https://doi.org/10.1103/f26s-4p77}{Phys. Rev. Lett. \textbf{137}, 091601 (2026)}, \arx{2512.05072}.
\bibitem{StromingerIR} A.~Strominger, Lectures on the infrared structure of gravity and gauge theory, \arx{1703.05448}.
\bibitem{PSamp} K.~Prabhu and G.~Satishchandran, Infrared finite scattering theory: Amplitudes and soft theorems, \arx{2402.18637}.
\bibitem{BH} X.~Bekaert and Y.~Herfray, BMS representations for generic supermomentum, \arx{2505.05368}.
\bibitem{DH} L.~Donnay and Y.~Herfray, Infrared physics of QED and gravity from representation theory, \arx{2603.06297}.
\bibitem{Gadde} A.~Gadde, In search of conformal theories, \arx{1702.07362}, Sec.~2.
\bibitem{Crawley} E.~Crawley, N.~Miller, S.~A.~Narayanan and A.~Strominger, State-operator correspondence in celestial conformal field theory, J. High Energy Phys. \textbf{09} (2021) 132.
\bibitem{Cross} R.~Correa da Silva, L.~Giorgetti and G.~Lechner, Crossing symmetry and the crossing map, \arx{2402.15763}.
\bibitem{Chang} C.-M.~Chang, R.~Liu and W.-J.~Ma, Split representation in celestial holography, \arx{2311.08736}.
\bibitem{ACL} A.~Ashtekar, M.~Campiglia and A.~Laddha, Null infinity, the BMS group and infrared issues, \arx{1808.07093}.
\bibitem{CL} A.~Chatterjee and D.~A.~Lowe, BMS symmetry, soft particles and memory, \arx{1712.03211}.
\bibitem{CampL} M.~Campiglia and A.~Laddha, Asymptotic symmetries of gravity and soft theorems for massive particles, \arx{1509.01406}.
\bibitem{Camp} M.~Campiglia, Null to time-like infinity Green's functions for asymptotic symmetries in Minkowski spacetime, \arx{1509.01408}.
\bibitem{Mol} I.~Mol, On a Supertranslation Obstruction in Celestial CFT, companion manuscript.
\bibitem{KM} D.~Kapec and P.~Mitra, Shadows and soft exchange in celestial CFT, Phys. Rev. D \textbf{105}, 026009 (2022).
\bibitem{Blas} D.~Blas, J.~Mart\'in Camalich and J.~A.~Oller, Unitarization of infinite-range forces: Graviton-graviton scattering, J. High Energy Phys. \textbf{08} (2022) 266.
\bibitem{MolEnergy} I.~Mol, Positive Energy, Gravitational Memory and the Generalised BMS Group, companion manuscript.
\bibitem{Prabhu} K.~Prabhu and G.~Satishchandran, Infrared finite scattering theory: Scattering states and representations of the BMS group, \arx{2402.00102}.
\bibitem{Mackey} G.~W.~Mackey, Imprimitivity for representations of locally compact groups I, Proc. Natl. Acad. Sci. U.S.A. \textbf{35}, 537 (1949).
\bibitem{Wang} B.-L.~Wang, F.~Gao, L.-J.~Wang and Y.~Sun, An effective and efficient algorithm for the Wigner rotation matrix at high angular momenta, Phys. Rev. C \textbf{106}, 054320 (2022).
\bibitem{Boyle} M.~Boyle, How should spin-weighted spherical functions be defined?, \arx{1604.08140}.
\bibitem{PSW} K.~Prabhu, G.~Satishchandran and R.~M.~Wald, Infrared finite scattering theory in quantum field theory and quantum gravity, \arx{2203.14334}.
\bibitem{GT} P.~Ganguly and S.~Thangavelu, Theorems of Chernoff and Ingham for certain eigenfunction expansions, \arx{2011.09940}.
\bibitem{LuPr} N.~Lusin and J.~Priwaloff, Sur l'unicit\'e et la multiplicit\'e des fonctions analytiques, \href{https://doi.org/10.24033/asens.763}{Ann. Sci. \'Ecole Norm. Sup. (3) \textbf{42}, 143--191 (1925)}.
\bibitem{Beurling} A.~Beurling, \href{https://www.math.purdue.edu/~eremenko/dvi/beurling.pdf}{\emph{On Quasianalyticity and General Distributions}}, Lecture~2, notes by P.~L.~Duren, AMS Summer Institute, Stanford (1961), pp.~5--6, Theorem~III.
\bibitem{Helgason}\interlinepenalty=10000\relax S.~Helgason, \emph{Groups and Geometric Analysis} (Academic Press, Orlando, 1984), Introduction, The Hyperbolic Plane.
\bibitem{DLMF} NIST \href{https://dlmf.nist.gov/}{Digital Library of Mathematical Functions}, Secs.~5.11, 14.3 and 15.6.
\bibitem{Wigner} E.~Wigner, On unitary representations of the inhomogeneous Lorentz group, \href{https://doi.org/10.2307/1968551}{Ann. Math. (2) \textbf{40}, 149--204 (1939)}.
\bibitem{Kaneta} H.~Kaneta, Decomposition of representations of $\mathrm{SL}(2,\C)$ induced by the continuous series of $E(2)$, \href{https://doi.org/10.1017/S0027763000018821}{Nagoya Math. J. \textbf{78}, 95--111 (1980)}.
\bibitem{Schaub} V.~Schaub, A walk through $\mathrm{Spin}(1,d+1)$, \arx{2405.01659}.
\bibitem{CDTcov} G.~Cassinelli, E.~De~Vito and A.~Toigo, Positive operator valued measures covariant with respect to an Abelian group, \href{https://doi.org/10.1063/1.1631081}{J. Math. Phys. \textbf{45}, 418--433 (2004)}, \arx{quant-ph/0212147}.
\bibitem{SPconc} D.~Slepian and H.~O.~Pollak, Prolate spheroidal wave functions, Fourier analysis and uncertainty I, \href{https://doi.org/10.1002/j.1538-7305.1961.tb03976.x}{Bell Syst. Tech. J. \textbf{40}, 43--63 (1961)}.
\bibitem{LPconc} H.~J.~Landau and H.~O.~Pollak, Prolate spheroidal wave functions, Fourier analysis and uncertainty II, \href{https://doi.org/10.1002/j.1538-7305.1961.tb03977.x}{Bell Syst. Tech. J. \textbf{40}, 65--84 (1961)}.
\bibitem{FKcone} D.~Foschi and S.~Klainerman, Bilinear space-time estimates for homogeneous wave equations, \href{https://doi.org/10.1016/S0012-9593(00)00109-9}{Ann. Sci. \'Ecole Norm. Sup. (4) \textbf{33}, 211--274 (2000)}.
\bibitem{FLShardy} R.~L.~Frank, E.~H.~Lieb and R.~Seiringer, Hardy--Lieb--Thirring inequalities for fractional Schr\"odinger operators, \arx{math/0610593}.
\bibitem{ABV} A.~Addazi, M.~Bianchi and G.~Veneziano, Glimpses of black hole formation/evaporation in highly inelastic, ultra-planckian string collisions, \arx{1611.03643}.
\bibitem{McCarthyCrampin} P.~J.~McCarthy and M.~Crampin, Representations of the Bondi--Metzner--Sachs group III. Poincar\'e spin multiplicities and irreducibility, \href{https://doi.org/10.1098/rspa.1973.0127}{Proc. R. Soc. Lond. A \textbf{335}, 301--311 (1973)}.
\bibitem{LusinNovikov} F.~Calderoni, \href{https://sites.math.rutgers.edu/~fc327/cbers.pdf}{A course on countable Borel equivalence relations}, lecture notes.
\bibitem{Hairer} M.~Hairer, An introduction to stochastic PDEs, \arx{0907.4178}.
\end{thebibliography}
\end{document}


\title{Supplemental Material for\texorpdfstring{\\}{ }\papertitle}
\author{Igor Mol}
\email{igormol@ime.unicamp.br}
\affiliation{Institute of Exact Sciences, Federal University of Juiz de Fora (UFJF), Juiz de Fora, Minas Gerais, Brazil}
\maketitle

\section{Packets of fixed invariant mass}\label{packets}

In a Bondi frame, future null infinity is $\Scri^+\cong\R_u\times S^2$. Varying the retarded time $u$ at fixed stereographic coordinates $(z,\bar z)$ traces out a null generator $\gamma_{z,\bar z}$ of $\Scri^+$. The space of these generators is the celestial sphere $\CS\cong S^2\cong\mathbb{CP}^1$, with local holomorphic coordinate $z$ and its complex conjugate $\bar z$. The same point $(z,\bar z)$ labels the momentum direction of an outgoing massless particle. With $\eta_{\mu\nu}=\operatorname{diag}(1,-1,-1,-1)$ we write
\begin{equation}\label{direction}
 p^\mu=E q^\mu(z,\bar z),\qquad q^\mu=(1,\vec{n}),\qquad
 \vec{n}(z,\bar z)=\frac{(z+\bar z,-\mathrm{i}(z-\bar z),1-z\bar z)}{1+z\bar z}.
\end{equation}
Varying $E>0$ at fixed $(z,\bar z)$ now traces out a null ray in momentum space. When describing rotations we identify $(z,\bar z)$ with $\vec{n}\in S^2$. We write $\vec{n}_i$ for the direction of particle $i$, and $n_i$ for the $i$th Cartesian component of $\vec{n}$. For incoming particles we also label the direction of the physical momentum. The corresponding radial direction at past null infinity $\Scri^-$ is $-\vec{n}$.

Let $P^\mu$ generate spacetime translations and let $t^\mu$ be the observer's future-directed unit timelike worldvector. The Hamiltonian $H=t_\mu P^\mu$ equals $P^0$ in the observer's frame. We follow Kulp and Pasterski (KP)~\cite{KP} in decomposing the two-particle spectrum. To see what becomes of locality when a second particle is present, we shall compare two successive creation operators with a single primary acting on the vacuum.

Let $\vac$ be the Poincar\'e-invariant scattering vacuum. At fixed spin $J$ we smear the principal-series primary of dimension $\Delta=1+\mathrm{i}\lambda$ in $\lambda\in\R$ and over the celestial sphere. In a local spin frame, for smooth, compactly supported test functions $\varphi,\chi\in C_c^\infty(\R\times\C;\C)$, we write
\begin{equation}\label{smearing}
 \mathcal O[\varphi]=\int_{\R}\dd\lambda\int_{\C}\dd^2z\,
 \varphi(\lambda,z,\bar z)\,\mathcal O_{1+\mathrm{i}\lambda,J}(z,\bar z).
\end{equation}
Here $\dd^2z=\dd\operatorname{Re}z\,\dd\operatorname{Im}z$. The adjoint $\mathcal O[\varphi]^\dagger$ smears the adjoint field with $\overline{\varphi}$. We require that the primary and its adjoint create states from the vacuum depending continuously on the tests. In \Sec{supp:principal} we examine why the real part of the dimension is fixed to unity under the hypotheses of Proposition~1 of the main text.

The \emph{celestial support} of $\varphi$ is the projection of its support onto $\CS$. A time translation shifts $u$ along each generator without changing $(z,\bar z)$. For tests $\varphi$ and $\chi$ with disjoint celestial supports, vacuum locality along the null generators of $\Scri^+$ requires
\begin{equation}
 \bravac\bigl[\mathcal O[\chi]^\dagger,\mathrm{e}^{\mathrm{i}\tau H}\mathcal O[\varphi]\mathrm{e}^{-\mathrm{i}\tau H}\bigr]\vac=0,\qquad \tau\in\R .
 \label{local}
\end{equation}
Here we translate $\mathcal O[\varphi]$ by $\tau$ and keep $\mathcal O[\chi]^\dagger$ fixed. The two orderings are scalar products of the states obtained by acting on $\vac$ with the smeared operators or their adjoints. Only the vacuum expectation of the commutator is required to vanish. For Theorem~1 of the main text it suffices to test \Eq{local} in one prescribed pair of nonempty disjoint open caps. We examine the energy distribution of the resulting states in \Sec{supp:logenergy}.

\subsection{Celestial support of a two-particle wave packet}\label{support}

For a pair with total momentum $P^\mu$ and fixed invariant mass $M=\sqrt{P^\mu P_\mu}>0$, the worldvelocity $v^\mu=P^\mu/M$ ranges over the unit future hyperboloid $H^3$. Write $v^\mu=(\cosh r,\sinh r\,\vec{k})$, with $\vec{k}\in S^2$. The celestial point $(z,\bar z)$ now labels a harmonic $K_\Delta(v;z,\bar z)=[v^\mu q_\mu(z,\bar z)]^{-\Delta}$ on $H^3$. For a scalar packet $\psi$ the celestial transform has the normalisation
\begin{align}
 F_\lambda(z,\bar z)&=\int_{H^3}\dd V\,\psi(v)\,K_{1+\mathrm{i}\lambda}(v;z,\bar z),
 &\dd V&=\sinh^2r\,\dd r\,\dd\Omega_{\vec{k}} ,\label{transform}\\
 \|\psi\|^2&=\int\dd\mu\,|F_\lambda(z,\bar z)|^2 ,
 &\dd\mu&=\frac{\lambda^2}{8\pi^3}\,\dd\lambda\,\dd\Omega_{\vec{n}},\qquad\lambda>0 .\label{plancherel}
\end{align}
Here $\dd\Omega_{\vec n}=4\,\dd^2z/(1+|z|^2)^2$ and $\int_{\CS}\dd\Omega=4\pi$. We work in the scalar space at a given $M>0$. In the two-particle Hilbert space one integrates these spaces over $M$ with the measure derived in \Sec{pairmeasure}. A packet normalised in one mass fibre does not give a normalisable state of sharp mass in the continuum.

The Helgason--Fourier Plancherel theorem identifies $L^2(H^3,\dd V)$ unitarily with $L^2((0,\infty)\times\CS,\dd\mu)$~\cite[Sec.~3.1]{PS}. The plane representative $(1+|z|^2)^{-1-\mathrm i\lambda}F_\lambda$ has one quarter of the squared angular norm with respect to $\dd^2z$. Restricting the full-line resolution in \Eq{resolution} to positive $\lambda$ doubles the density. On this half-line the shadow term in the orthogonality relation, supported at $\lambda+\lambda'=0$, makes no contribution. Thus we can prescribe arbitrary square-integrable data there. The coefficients at $-\lambda$ are then fixed.

\emph{Which representative at a given dimension?}---Plancherel alone does not assign a value to $F_\lambda$ at a prescribed $\lambda$. Let $H=M\cosh r$ and suppose $H^s\psi\in L^2$ for some $s>0$. We shall obtain a representative holomorphic in $|\operatorname{Im}\lambda|<s$ with values in $L^2(\CS,\dd\Omega)$.

At fixed $r$ put $a=\cosh r-\sinh r\,\vec k\cdot\vec n$ and define
\begin{equation}\label{angularoperator}
 (T_{\lambda,r}u)(\vec n)=\int_{S^2}\dd\Omega_{\vec k}\,
 a^{-1-\mathrm i\lambda}u(\vec k).
\end{equation}
Since $|\log a|\le r$, the absolute value of the $N$th derivative of the kernel is at most $r^N\mathrm e^{|\operatorname{Im}\lambda|r}/a$. Integrating in either angular variable gives the same bound. Indeed, with $x=\vec k\cdot\vec n$,
\begin{equation}\label{sphereintegral}
 \int_{\CS}\dd\Omega_{\vec n}\,\frac{1}{a}
 =2\pi\int_{-1}^1\dd x\,\frac{1}{\cosh r-x\sinh r}
 =\frac{4\pi r}{\sinh r}.
\end{equation}
Schur's test gives $\|\partial_\lambda^N T_{\lambda,r}\|_{2\to2}\le 4\pi r^{N+1}\mathrm e^{|\operatorname{Im}\lambda|r}/\sinh r$. Write $\psi_r(\vec k)=\psi(r,\vec k)$. On $|\operatorname{Im}\lambda|\le s'<s$, Cauchy--Schwarz in $r$ yields
\begin{equation}\label{bochnerbound}
 \int_0^\infty\dd r\,\sinh^2r\,\|(\partial_\lambda^N T_{\lambda,r})\psi_r\|_2
 \le\frac{4\pi}{M^s}\|H^s\psi\|
 \left(\int_0^\infty\dd r\,\frac{r^{2N+2}\mathrm e^{2s'r}}{(\cosh r)^{2s}}\right)^{1/2}.
\end{equation}
Thus $F_\lambda=\int_0^\infty\dd r\,\sinh^2r\,T_{\lambda,r}\psi_r$ converges in angular $L^2$ as a Bochner integral. The same integrable majorants justify differentiation in norm to every order.

Choose $\psi_n\in C_c^\infty(H^3)$ with $\|H^s(\psi_n-\psi)\|\to0$, first cutting off large rapidities and then smoothing on compact sets. By \Eq{bochnerbound} the transforms converge uniformly in angular norm on each smaller strip. Since $H\ge M$, the packets also converge in ordinary $L^2$. Plancherel identifies the two limits almost everywhere on the positive real axis. The same argument applies on the negative half-line by unitarity of the shadow transform. The identity theorem applied to scalar products with arbitrary angular tests gives uniqueness of the holomorphic representative.

\emph{The shadow at a fixed dimension.}---In a stereographic chart let $\mathcal F_{\pm\lambda}=(1+|z|^2)^{-1\mp\mathrm i\lambda}F_{\pm\lambda}$. With the Fourier convention of \Sec{geodesic}, the shadow relation reads
\begin{equation}
 \widehat{\mathcal F}_{-\lambda}(\xi)=
 \frac{2^{2\mathrm{i}\lambda}\Gamma(1+\mathrm{i}\lambda)}{\Gamma(1-\mathrm{i}\lambda)}
 |\xi|^{-2\mathrm{i}\lambda}\widehat{\mathcal F}_\lambda(\xi). \label{shadow}
\end{equation}
The multiplier has unit modulus for real $\lambda$ and $\xi\ne0$. Its value at $\xi=0$ is immaterial in $L^2$. At $\lambda=0$ the normalised shadow is the identity.

\begin{lemma}[Uniqueness from a shadow pair]\label{shadowunique}
Let $\lambda\in\R\setminus\{0\}$. If two scalar shadow partners in $L^2(\CS)$ of dimensions $1\pm\mathrm i\lambda$ vanish almost everywhere on the same nonempty open set, both vanish almost everywhere on $\CS$.
\end{lemma}
\begin{proof}
Place the point at infinity inside the open set. Rotational covariance preserves the shadow relation in the new chart. Both plane representatives now have compact support and belong to $L^1\cap L^2$. Their Fourier transforms are entire on $\C^2$. By continuity \Eq{shadow} holds everywhere on the punctured real plane.

If the first transform $\widehat{\mathcal F}_\lambda$ is nonzero, choose a real unit vector $e$ for which $A(t)=\widehat{\mathcal F}_\lambda(te)$ is not identically zero. Put $B(t)=\widehat{\mathcal F}_{-\lambda}(te)$. Near zero write $A(t)=t^m a(t)$ and $B(t)=t^n b(t)$, with $a,b$ holomorphic and $a(0)b(0)\ne0$. Equality of moduli for $t>0$ forces $m=n$. Thus $B(t)/A(t)$ tends to $b(0)/a(0)$, whereas the phase in \Eq{shadow} has no limit as $t\downarrow0$. Hence both transforms vanish.
\end{proof}

\emph{Exceptional dimensions.}---For a nonempty open cap $D$ let $P_D$ multiply by its indicator. The bounded projection $P_D$ preserves holomorphy. If $Z_D=\{\lambda>0:P_DF_\lambda=0\}$ had a finite accumulation point, even at zero, the identity theorem would give $P_DF_\lambda=0$ throughout the strip. Both signs would then vanish in $D$ for every real $\lambda>0$. Lemma~\ref{shadowunique} applies for almost every such $\lambda$, giving $\psi=0$ by \Eq{plancherel}.

For a nonzero packet each $Z_D$ is therefore finite on bounded intervals. Taking the union over a countable basis of caps gives an at most countable set $Z_\psi$ with
\begin{equation}\label{full}
 \operatorname{ess\,supp}_{\CS}F_\lambda=\CS
 \quad(\lambda>0,\ \lambda\notin Z_\psi),\qquad
 \operatorname{ess\,supp}F=(0,\infty)\times\CS .
\end{equation}
The argument gives countability of the union, but does not establish discreteness. The first assertion concerns the holomorphic representative. The second concerns the Plancherel class. Full support allows zeros and arbitrarily small angular tails.

Can we prescribe exceptional dimensions? Choose $0\ne\chi\in C_c^\infty(H^3)$ and finitely many $\lambda_a>0$. Since $-\Delta_{H^3}K_{1+\mathrm i\lambda}=(1+\lambda^2)K_{1+\mathrm i\lambda}$, integration by parts gives
\begin{equation}\label{exceptional}
 \psi=\prod_a[-\Delta_{H^3}-(1+\lambda_a^2)]\chi,\qquad
 F^\psi_\lambda=\prod_a(\lambda^2-\lambda_a^2)F^\chi_\lambda .
\end{equation}
The polynomial has only finitely many real zeros, so $\psi\ne0$ by Plancherel. Differentiation does not enlarge the support of $\chi$. Thus we can impose these zeros even with bounded energy and momenta in an arbitrarily narrow cone.

\begin{corollary}[Finite angular resolution]\label{capresolution}
Fix $0<\epsilon<\pi$. For $0\ne\psi\in\Dom H^s$ with $s>0$, only finitely many $\lambda$ in any bounded positive spectral interval admit a cap of radius $\epsilon$ throughout which $F_\lambda$ vanishes, even if the centre varies with $\lambda$.
\end{corollary}
\begin{proof}
Cover the sphere by finitely many open caps of radius $\epsilon/2$. Given any cap of radius $\epsilon$, choose a smaller cap of the cover containing its centre. The triangle inequality places this smaller cap inside the given one. Only the finitely many sets $Z_D$ of the cover need therefore be considered, each finite on bounded intervals.
\end{proof}
On any compact interval $K\subset(0,\infty)$ avoiding these exceptions,
\begin{equation}\label{capminimum}
 \min_{\lambda\in K,\,\vec n\in S^2}
 \int_{D_\epsilon(\vec n)}\dd\Omega\,|F_\lambda|^2>0 .
\end{equation}
Indeed $|F_\lambda|^2$ is continuous in $\lambda$ in $L^1$, and moving the centre gives convergence of the indicators almost everywhere since the cap boundary has zero area. The minimum depends on the packet.

\emph{Physical time translations.}---Take a nonempty open rectangle $I\times D$ with $D$ a cap of radius less than $\pi$. Although no nonzero packet with smooth independent celestial coefficients supported in this rectangle has a finite positive energy moment, the physical time translates of all these packets span a dense subspace of the scalar channel at that invariant mass. Indeed, a vector orthogonal to all these translates is still orthogonal to the original packets after any bounded energy truncation, by uniqueness of Fourier measures. The transform of every truncation vanishes on the rectangle, so \Eq{full} makes every truncation zero. An open interval of times suffices, since the matrix elements extend holomorphically to the upper half-plane and continuously to its boundary, where one can reflect across a zero interval. Now repeat the construction in two disjoint caps. If the primary preparing the packets satisfied \Eq{local}, positivity of energy would make the two dense subspaces orthogonal, which is impossible.

\subsection{Polarisations and the choice of independent data}

For a spinning particle a zero of one polarisation can have a purely kinematical origin. The extension of \Eq{full} at fixed spin $j$ in the centre-of-momentum frame concerns the joint support of all celestial polarisations $J=-j,\ldots,j$. Let $B_P$ be the rotationless boost from $(M,\vec{0})$ to $P^\mu$ and let $R_{\vec{n}}$ take the north pole to $\vec{n}$ in a local frame. The momentum direction $\vec{n}_v$ in the rest frame is determined by
\begin{equation}\label{restdirection}
 (B_P^{-1})^\mu{}_\rho q^\rho(\vec{n})
   = [v^\alpha q_\alpha(\vec{n})]\,q^\mu(\vec{n}_v).
\end{equation}
At rest the kernel is a column of the spin-$j$ rotation matrix. In the spin frame transported by $B_P$, a choice of magnetic-index convention gives the boosted column, up to a frame phase and a constant normalisation, as~\cite{LZ,IN}
\begin{equation}\label{spinkernel}
 K_{mJ}(v,\vec{n};\lambda)=[v^\mu q_\mu(\vec{n})]^{-1-\mathrm{i}\lambda}D^j_{mJ}(R_{\vec{n}_v}),
 \qquad |D^j_{mJ}(R_{\vec{n}_v})|\le1 .
\end{equation}
Here $m$ is a magnetic index. In a fixed chart retain the frame phase. It has unit modulus and, like the rotation matrix, is independent of $\lambda$. Thus \Eq{bochnerbound} applies entry by entry, with only finitely many $m,J$.

The shadow intertwiner pairs $(\lambda,J)$ with $(-\lambda,-J)$. Each representation contains the given rest spin once, so the intertwiner identifies the rest kernels up to a nonzero scalar at generic real $\lambda$. Lorentz covariance transports the identity to every worldvelocity. In plane Fourier variables homogeneity fixes the radial power in \Eq{shadow}, while rotations supply a phase of winding $\pm2J$, constant along each ray. If all polarisations vanish in a cap at a sequence of distinct parameters with a finite accumulation point, continuation gives vanishing there for both signs. The proof of Lemma~\ref{shadowunique} applies to each pair and spin Plancherel (\Sec{pairmeasure}) gives zero norm. Thus \Eq{full} holds for joint angular support. For a partial wave of bounded energy this applies at almost every $M>0$ where the mass fibre is nonzero.

For scalars, smooth compactly supported sources in one cap using both signs of $\lambda$ span a dense subspace even without time translations. An orthogonal vector would have both shadow partners zero in the cap for almost every $\lambda$ and hence vanish by Lemma~\ref{shadowunique}. Yet a compact spectral band remains bounded after shadow reduction. By \Eq{full} every nonzero packet so obtained has all positive energy moments infinite.

For an example with every positive energy moment finite, we must allow an unbounded range of $\lambda$. We choose the spectral weight to cancel every polynomial term in the large-rapidity expansion of the average over the sphere. Choose a smooth nonnegative test supported in the cap and positive somewhere. Smear the primary wavefunctions over both signs of $\lambda$ with the weight
\begin{equation}\label{weight}
 W(\lambda)=\lambda^2 \mathrm{e}^{-\lambda^2}\frac{\sinh(\pi\lambda)}{\pi\lambda}
\end{equation}
including the Plancherel density. Its Fourier transform $K(x)$ has Gaussian decay, and $\int\dd x\,\mathrm{e}^{kx}K(x)=0$ for integers $k\ge0$ by the zeros at imaginary integers, including zero. The value at rest is nonzero since $K(0)>0$. With $x=\log(v^\mu q_\mu)$ the integral over $\CS$ becomes, up to constants,
\begin{equation}\label{radialintegral}
 \frac{1}{\sinh r}\int_{-r}^r\dd x\,K(x)
 h_{\vec{k}}\!\left(\frac{\cosh r-\mathrm{e}^x}{\sinh r}\right) ,
\end{equation}
where $h_{\vec{k}}(s)$ is the average of the test over the circle $\vec{k}\cdot\vec{n}=s$. Its derivatives in $s$ are bounded uniformly in $\vec k$ up to the endpoints, as follows by expanding the smooth test in spherical harmonics. Circle averaging multiplies each harmonic of degree $l$ by $P_l(s)$, whose derivatives of any fixed order grow at most polynomially in $l$ on $[-1,1]$. Expand the average at $s=1$. Every polynomial term integrates over the full line to zero, leaving Gaussian tails on truncation. For $r\ge1$ the distance of the argument from one is $(\mathrm{e}^x-\mathrm{e}^{-r})/\sinh r$ on the integration interval. The order-$N$ remainder is thus bounded after integration by $C_N \mathrm{e}^{-Nr}\int\dd x\,(1+\mathrm{e}^x)^N|K(x)|$, uniformly in $\vec{k}$, before the outside factor. This proves the asserted energy regularity.

\subsection{Multipliers preserving some positive energy moment}

Suppose a bounded multiplier $m(\lambda,\vec{n})$ on independent data takes every compact smooth scalar packet on $H^3$ to one with some positive energy moment, possibly depending on the packet. We show that $m$ is independent of $\vec{n}$ almost everywhere. The radial input will expose the multiplier itself and the dipoles will test its compatibility with the shadow relation. Take radial and dipole inputs with transforms $h_0(\lambda)$ and $h_1(\lambda)n_i$, where $n_i$ are the Cartesian components of $\vec{n}$. Choose the radial profiles so that neither factor vanishes identically. The four outputs $G=mh_0$, $G_i=mh_1n_i$ extend weakly to a common strip, since only finitely many inputs are used. On that strip $h_0G_i=h_1n_iG$ by continuation.

Normalise the spherical shadow $S_\lambda$ to act as one on constants. Its eigenvalue on degree $l$ is
\begin{equation}\label{shadowphase}
 r_l=\prod_{k=1}^l\frac{k-\mathrm{i}\lambda}{k+\mathrm{i}\lambda}.
\end{equation}
Indeed the first nonzero degree-$l$ term near rest in \Eq{transform} is proportional to $(1+\mathrm{i}\lambda)_l r^l$. The ratio of the corresponding terms at opposite signs gives $r_l$. Evaluating the continued identity at $-\lambda$ and using the radial and dipole ratios gives $S_\lambda(n_iG)=r_1 n_i S_\lambda G$ off isolated zeros. Multiply by $n_i$ and sum over $i$. The two resulting rotationally invariant multipliers on degree $l\ge1$ are
\begin{equation}\label{multipliers}
 \frac{(l+1)r_{l+1}+l r_{l-1}}{2l+1},\qquad r_1r_l .
\end{equation}
The first expression follows by multiplying the zonal kernel by the cosine and using the Legendre recurrence. Only the first has the additional pole of $r_{l+1}$. For each $l\ge1$ these rational functions can therefore agree at only finitely many real $\lambda$. Each positive harmonic of $G$, and hence of $m$, vanishes almost everywhere.

\subsection{An energy bound for a shrinking cap}

Let a normalised scalar packet have independent coefficients supported in $I\times D$ with invariant mass $M\ge M_0>0$. How much of it can have energy below $\Lambda\ge M_0$? At each mass apply the inverse celestial transform and retain only energies $H\le\Lambda$. The squared operator norm is bounded by the squared Hilbert--Schmidt norm of the restricted kernel. The integral $\int\dd\Omega_{\vec{k}}\,(v^\mu q_\mu)^{-2}=4\pi$ leaves only $\int_0^R\dd r\,\sinh^2r$, where $R=\operatorname{arcosh}(\Lambda/M_0)$ bounds the allowed rapidities. This gives
\begin{equation}\label{energybound}
 \PP(H\le\Lambda)\le\frac{|D|}{2\pi^2}
 \left(\int_I\dd\lambda\,\lambda^2\right)\frac{\sinh(2R)-2R}{4}.
\end{equation}
Let $D$ have angular radius $\epsilon$ and fix a bounded interval $I\subset(0,\infty)$ with $A_I=\int_I\dd\lambda\,\lambda^2>0$. Since $|D|=2\pi(1-\cos\epsilon)\le\pi\epsilon^2$ and $(\sinh(2R)-2R)/4\le\cosh^2 R/2$, any energy quantile $E_p$ with $\PP(H\le E_p)\ge p>0$ satisfies
\begin{equation}\label{quantile}
 p\le\frac{A_I\epsilon^2}{4\pi}\left(\frac{E_p}{M_0}\right)^2,
 \qquad E_p\ge\sqrt{\frac{4\pi p}{A_I}}\,\frac{M_0}{\epsilon}.
\end{equation}
At fixed mass take $M_0=M$ and $p=1/2$ to obtain the median bound of Secs.~I~B and III~E of the main text. Here $I$ denotes the band in $\lambda$. This estimate requires confinement to a shrinking cap in a fixed spectral band. For divergence of every positive moment it suffices to exclude a single open cap for $\lambda>0$ in a set of positive Lebesgue measure, by \Eq{full}. For the stronger conclusion in each open cone, see \Sec{dir:local}. We treat confinement with an unrestricted range of dimensions and the effect of small angular or spectral tails in \Sec{dir:cost}.

Is the dependence on $\epsilon$ optimal? Fix $M>0$ and choose a normalised packet $\psi$ whose independent coefficients are supported in $I$ and a hemisphere. Such packets exist by \Eq{plancherel}. A boost $B_\eta$ towards the pole of the hemisphere takes the polar angle $\theta$ of a null ray to $\theta'$ with
\begin{equation}\label{capboost}
 \tan(\theta'/2)=\mathrm e^{-\eta}\tan(\theta/2),\qquad
 \mathrm e^\eta=\cot(\epsilon/2),\qquad 0<\epsilon\le\pi/2 .
\end{equation}
Thus the hemisphere maps onto the cap of radius $\epsilon$. Indeed $B_\eta q(\vec n)=a(\vec n)q(\vec n')$ with $a(\vec n)>0$, so changing variables in \Eq{transform} multiplies the coefficient at $\vec n$ by $a(\vec n)^{1+\mathrm i\lambda}$ at $\vec n'$ and leaves $\lambda$ unchanged. This covariance extends by Plancherel to the chosen packet. For every future timelike momentum $P$ we have $(B_\eta P)^0\le\mathrm e^\eta P^0$. Taking $E_p$ to be the lower $p$-quantile, $0<p<1$, therefore gives
\begin{equation}\label{quantileupper}
 E_p(U(B_\eta)\psi)\le\cot(\epsilon/2)E_p(\psi)
 \le\frac{2E_p(\psi)}{\epsilon}.
\end{equation}
The original quantile is finite even when the mean energy is infinite. Together with \Eq{quantile}, this proves optimality of the power of $\epsilon$ for every fixed $p$, in particular for the median.

Let $C_\psi(\tau)=\bra{\psi}\mathrm{e}^{\mathrm{i}\tau H}\ket{\psi}$ be the time autocorrelation of a normalised packet whose independent coefficients are confined to a proper cap. For $0<\beta<2$, positivity and Tonelli's theorem yield
\begin{equation}\label{momentidentity}
 \int_0^\infty\dd\tau\,\frac{C_\psi(0)-\operatorname{Re}C_\psi(\tau)}{\tau^{1+\beta}}=
 \left(\int_0^\infty\dd x\,\frac{1-\cos x}{x^{1+\beta}}\right)\langle H^\beta\rangle_\psi .
\end{equation}
Here $\langle H^\beta\rangle_\psi$ is the moment of the energy distribution in $\ket{\psi}$, which may be infinite. Any positive H\"older exponent at zero would make the left side finite for some smaller positive $\beta$, contrary to \Eq{full}.

\subsection{The measure in the two-scalar expansion}\label{pairmeasure}

For two massless scalars put $\mathcal O_i=\mathcal O_{1+\mathrm i\lambda_i,0}(z_i,\bar z_i)$ and $\Delta=1+\mathrm i\lambda$. Before smearing, the two-scalar contribution to the OPE of KP~\cite[Eq.~(3.45)]{KP} reads, in our normalisation,
\begin{equation}\label{kpformal}
 \mathcal O_1\mathcal O_2
 =\int\dd R\int_{\C}\dd^2w\,
 \langle\mathcal O_1\mathcal O_2\mathcal O^{M,j}_{2-\Delta,-J}(w,\bar w)\rangle\,
 \mathcal O^{M,j}_{\Delta,J}(w,\bar w).
\end{equation}
The bracket pairs the two scalars with the dual of the intermediate state, represented by the shadow $(2-\Delta,-J)$~\cite[Appendix~B.2]{KP}. Interpreting it as the vacuum expectation of three creation operators would give zero. Smearing the first two entries gives the coefficient $C_{12}$ of the main text. With $R=(M,j;\Delta,J)$ we write
\begin{equation}\label{kpfullmeasure}
 \int\dd R=\sum_{j\in\mathcal J}\sum_{J=-j}^{j}\int_0^\infty\dd M\,\widetilde\mu(M,j)
 \int_{\R}\dd\lambda\,\mu_{M,j}(\lambda,J).
\end{equation}
For distinguishable scalars $\mathcal J=\{0,1,\ldots\}$. For identical scalars only even $j$ occur.

To determine $\dd R$ we follow the two successive decompositions of KP~\cite[Eqs.~(3.16), (3.49) and (3.50)]{KP}. We first separate the motion of the pair from its relative motion. Insert $\int\dd^4P\,\delta^{(4)}(P-p_1-p_2)=1$ in the product of the two massless measures. For fixed timelike $P^\mu$ we can evaluate the remaining integral in the centre-of-momentum frame. The spatial delta function sets $\vec{p}_2=-\vec{p}_1$. With $\vec{p}_1=p\vec{m}$, the radial integral is then $\tfrac14\int_0^\infty\dd p\,\delta(M-2p)=1/8$. Writing $P^\mu=Mv^\mu$ gives
\begin{equation}\label{phasespace}
 \frac{\dd^3p_1}{2E_1}\frac{\dd^3p_2}{2E_2}
 =\frac18\,\dd^4P\,\dd\Omega_{\vec{m}}
 =\frac{M^3}{8}\,\dd M\,\dd V\,\dd\Omega_{\vec{m}}.
\end{equation}
We expand the dependence on $\vec{m}$ in orthonormal spherical harmonics. For identical scalars we keep the norm inherited from the tensor product. We integrate over the whole sphere, retaining only even $j$ since $Y_{jm}(-\vec{m})=(-1)^jY_{jm}(\vec{m})$.

At fixed $M,j$ it remains to expand a spin-$j$ wave function of $v^\mu$ in Lorentz harmonics. We first take $\psi$ smooth and compactly supported and extend the transform by Plancherel. We use the unit columns of the rotation matrix in \Eq{spinkernel} and the plane measure $\dd^2w$. At rest the plane representatives are $u_m(w)=(1+|w|^2)^{-\Delta}D^j_{mJ}(R_{\vec{n}})$, with $\vec{n}=\vec{n}(w,\bar w)$. Since $\operatorname{Re}\Delta=1$, orthogonality of rotation matrices gives
\begin{equation}\label{restnorm}
 \int_{\C}\dd^2w\,\overline{u_m(w)}u_{m'}(w)
 =\frac14\int_{S^2}\dd\Omega_{\vec{n}}\,\overline{D^j_{mJ}(R_{\vec{n}})}D^j_{m'J}(R_{\vec{n}})
 =\frac{\pi}{2j+1}\,\delta_{mm'} .
\end{equation}

Does the factor $2j+1$ survive in the density? To apply the group Plancherel formula, lift the wave function to $G={\rm SL}(2,\C)$ by $f(B_v k)=D^j(k)^{-1}\psi(v)$, where $B_v$ takes $(1,\vec{0})$ to $v^\mu$ and $k\in K={\rm SU}(2)$. Take $\dd g=\dd V\,\dd k$ with $\int_K\dd k=1$. The principal series $U_{\lambda,J}$ contains each spin $j\ge |J|$ once~\cite[Appendix~B.1]{KP}. Choose an orthonormal basis $\ket{e_m}$ for that copy of spin $j$ in which rotations act by $D^j$. In the group Fourier transform $\widehat f_a=\int_G\dd g\,f_a(g)U_{\lambda,J}(g)$, Schur orthogonality gives
\begin{equation}\label{channelspin}
 \int_K\dd k\,\overline{D^j_{ma}(k)}\,U_{\lambda,J}(k)
 =\frac{\ket{e_m}\bra{e_a}}{2j+1}.
\end{equation}
Thus $\widehat f_a$ annihilates every vector orthogonal to $\ket{e_a}$, and $\widehat f_a\ket{e_a}$ is independent of $a$. Summing the squared Hilbert--Schmidt norms gives
\begin{equation}\label{spinnorm}
 \sum_{a=-j}^j\|\widehat f_a\|_{\rm HS}^2
 =\frac1{2j+1}\left\|\int_{H^3}\dd V\, U_{\lambda,J}(B_v)
 \sum_{m=-j}^{j}\psi_m(v)\ket{e_m}\right\|^2 .
\end{equation}
The functions $u_m$ at rest span this spin subspace. By \Eq{restnorm} the change to an orthonormal basis multiplies them by $\sqrt{(2j+1)/\pi}$ up to a unitary change of spin frame. Squaring cancels the multiplicity factor in \Eq{spinnorm}, leaving $1/\pi$ for every $j,J$.

The group Plancherel density is proportional to $\lambda^2+J^2$~\cite[Eq.~(B.9)]{KP}. The scalar resolution fixes the common constant~\cite[Eqs.~(3.2) and (3.3)]{PS}. Passing from \Eq{plancherel} to the plane multiplies the density by four. Using the full real line halves it, since the shadow relates $(\lambda,J)$ to $(-\lambda,-J)$. Thus in our normalisation the two densities of KP are
\begin{equation}\label{pairdensities}
 \widetilde\mu(M,j)=\frac{M^3}{8},\qquad
 \mu_{M,j}(\lambda,J)=\frac{\lambda^2+J^2}{4\pi^3}.
\end{equation}
At fixed $M$ and $j=0$ we recover the plane measure in \Eq{resolution}. The numerical factors depend on how we normalise the intermediate states. For instance, if we multiply both the primary and its shadow by $a(M,j)>0$, dividing $\widetilde\mu(M,j)$ by $a(M,j)^2$ leaves the expansion unchanged.

\emph{Which smearings give states?}---In \Eq{kpformal} each intermediate primary acts directly on $\vac$~\cite[Eq.~(3.17)]{KP}. At fixed $j,J$ smear the corresponding generalised ket with $h(M)g(\lambda,w)$ against $\dd M\,\dd\lambda\,\dd^2w$, where $h\in C_c^\infty(0,\infty)$ and $g\in C_c^\infty(\R\times\C)$. To use Plancherel we must divide the test by the product of the densities in \Eq{pairdensities}. The adjoint of the isometric transform has norm one. Thus the resulting packet satisfies
\begin{equation}\label{kpsynthesis}
 \|\Psi_{h,g}\|^2\le
 32\pi^3\int_0^\infty\dd M\,\frac{|h(M)|^2}{M^3}
 \int_{\R}\dd\lambda\int_{\C}\dd^2w\,\frac{|g(\lambda,w)|^2}{\lambda^2+J^2}
\end{equation}
whenever the right-hand side is finite. Equality need not hold for arbitrary data on the full line since the two signs of $\lambda$ are related by the shadow transform.

For $J=0$ the reciprocal density is singular at $\lambda=0$ for \emph{every} $j$. Put $g=r_J\varphi$, with $r_0(\lambda)=\lambda$ and $r_J(\lambda)=1$ for $J\ne0$. The quotient $|r_J|^2/(\lambda^2+J^2)$ is then bounded and the vacuum vectors depend continuously on the tests. This restriction costs us no states in the closure. Smooth data supported away from $\lambda=0$ are dense in the Plancherel space and can be approximated there by finite sums of products in $M$ and $(\lambda,w)$. For example, $\ket{\Psi_{h,r_J\varphi}}\bravac$ realises the vacuum vector and its adjoint annihilates $\vac$. For a general realisation one must check separately that the adjoint acts on $\vac$ and gives vectors continuous in the tests.

\emph{Is the zero of the test necessary?}---A divergent upper bound cannot decide this. Consider $J=0$ at fixed $M$ and any admissible $j$, using the unrescaled analytic harmonics and the unit rotation columns of \Eq{spinkernel}. In the plane normalisation of \Eq{kernel} the wave function obtained without a weight in $\lambda$ is
\begin{equation}\label{kpscalarpacket}
 \Psi_{g,m}^{(j)}(v)=\int_{\R}\dd\lambda\int_{\C}\dd^2w\,g(\lambda,w)
 G_{1+\mathrm i\lambda}(v;w)D^j_{m0}(R_{\vec n_v}).
\end{equation}
To examine its large-rapidity behaviour, pass to the sphere and put
\begin{equation}\label{kp:b}
 b(\lambda,\vec n)=\tfrac14(1+|w|^2)^{1-\mathrm i\lambda}g(\lambda,w),
 \qquad \widehat b(x,\vec n)=\int_{\R}\dd\lambda\,\mathrm e^{-\mathrm i\lambda x}b(\lambda,\vec n).
\end{equation}
With $v^\mu=(\cosh r,\sinh r\,\vec k)$ take $x=\log(v^\mu q_\mu(\vec n))$ and let $\alpha$ be the azimuth about $\vec k$. Then $\dd\Omega_{\vec n}=\mathrm e^x\dd x\,\dd\alpha/\sinh r$ and
\begin{equation}\label{kp:azimuth}
 \sinh r\,\Psi_{g,m}^{(j)}(v)=\int_{-r}^{r}\dd x\int_0^{2\pi}\dd\alpha\,
 \widehat b(x,\vec n)D^j_{m0}(R_{\vec n_v}).
\end{equation}
By \Eq{restdirection},
\begin{equation}\label{kp:restangles}
 \vec k\cdot\vec n=\frac{\cosh r-\mathrm e^x}{\sinh r},
 \qquad \vec k\cdot\vec n_v=\frac{\mathrm e^{-x}-\cosh r}{\sinh r}.
\end{equation}
Thus at fixed $x$, whilst $\vec n\to\vec k$, the rest-frame direction tends to $-\vec k$.

For $J=0$ the rotation column is a smooth function of the direction, independent of the transverse frame. On $|x|\leq r/2$ both angular deviations are $O(\mathrm e^{-r/4})$. The angular derivatives of $\widehat b$ decrease rapidly in $x$ uniformly in $\vec n$. On the complement use the unit norm of the column and the rapid decrease of $\widehat b$.

Fourier inversion consequently gives, uniformly in $\vec k$, for every $N$,
\begin{equation}\label{kp:columnlimit}
 \sinh r\,\Psi_{g,m}^{(j)}(v)
 =4\pi^2 b(0,\vec k)D^j_{m0}(R_{-\vec k})+O_{j,g,N}(r^{-N}).
\end{equation}
Summing the squared moduli over $m$ removes the rotation column. Hence
\begin{equation}\label{kpscalardivergence}
 \int_{r<R}\dd V\,\|\Psi_g^{(j)}(v)\|^2
 =16\pi^4 R\int_{S^2}\dd\Omega_{\vec k}\,|b(0,\vec k)|^2+O_{j,g}(1)
 =4\pi^4 R\int_{\C}\dd^2w\,|g(0,w)|^2+O_{j,g}(1).
\end{equation}
If $g(0,\cdot)=0$, write $g=\lambda\varphi$ and apply the Plancherel estimate. This proves necessity and sufficiency. Smearing with a nonzero mass profile cannot remove a divergence since squared norms at different masses add.

Necessity concerns the analytic normalisation used here. An arbitrary measurable rephasing of the generalised kets can change which smooth tests give normalisable vectors.

\emph{Interference between two-particle preparations.}---Fix an admissible $j,J$ and a nonzero $h\in C_c^\infty(0,\infty)$. Put $M_*=\inf\supp h$ and $\ket{\Psi_\varphi}=\mathcal O_h^{j,J}[\varphi]\vac$, with the factors $r_J$ of Eq.~(65) of the main text.

Choose independently two nonempty open celestial caps and two nonempty open intervals of Mellin parameters. Restrict each test to the corresponding product of an interval and a cap.

For every bounded open energy interval $I$ meeting $(M_*,\infty)$, the closed subspaces generated by the two families of projected preparations coincide and are nonzero. In particular,
\begin{equation}\label{kp:overlapsup}
 \sup_{\chi,\varphi}
 \frac{|\bra{\Psi_\chi}E_H(I)\ket{\Psi_\varphi}|}
 {\|E_H(I)\Psi_\chi\|\,\|E_H(I)\Psi_\varphi\|}=1 ,
\end{equation}
where the projected packets are nonzero.

Indeed $Mv^0\in I$ and $M\geq M_*>0$ bound the worldvelocities. In regular analytic spin frames the harmonics, including $r_J(\lambda)$, depend real analytically on the celestial position and Mellin parameter, with locally uniform bounds on their analytic continuation over the allowed worldvelocities.

The pairing of any vector with the projected generalised preparation is therefore real analytic in these parameters. Vanishing on either prescribed open set implies vanishing everywhere. Thus the orthogonal complements coincide.

The common subspace is nonzero since some masses with $h(M)\ne0$ lie below an energy in $I$, and the rotation column has unit norm. Taking $\lambda\ne0$ gives a nonzero projected generalised preparation. Approximating the same unit vector from both families proves \Eq{kp:overlapsup}.

\emph{Must we change the preparations whenever we change the energy at which we look for interference?}

We can in fact choose a single pair of smooth complex tests in the prescribed regions for which
\begin{equation}\label{kp:nowherezero}
 \bra{\Psi_\chi}E_H(\dd E)\ket{\Psi_\varphi}=b_{\chi,\varphi}(E)\,\dd E,
 \qquad b_{\chi,\varphi}(E)\ne0\quad(E>M_*).
\end{equation}
Write $K_\varphi(v)$ for the rotation-column harmonic in the plane normalisation smeared with $r_J\varphi$. Relative to the measure $(M^3/8)\,\dd M\,\dd V$ of \Eq{phasespace} the wave function is
\begin{equation}\label{kp:masspacket}
 \Psi_\varphi(M,v)=\frac{8h(M)}{M^3}K_\varphi(v).
\end{equation}
Changing variables from $M$ to $E=Mv^0$ gives
\begin{equation}\label{kp:crossdensity}
 b_{\chi,\varphi}(E)=\frac8{E^3}\int_{H^3}\dd V\,(v^0)^2
 \left|h\left(\frac E{v^0}\right)\right|^2
 \langle K_\chi(v),K_\varphi(v)\rangle .
\end{equation}
Locally in $E$ the worldvelocity support is compact. The density is smooth in $E$ and depends continuously and sesquilinearly on the tests.

Fix compact parameter boxes with nonempty interiors inside the prescribed regions. The analytic continuation argument applies on each energy shell $E>M_*$. Thus we may cover $(M_*,\infty)$ by countably many compact intervals on each of which some fixed pair $u,v$ supported in these boxes has $b_{u,v}(E)\ne0$.

On such an interval perturb $\varphi$ by $tv$. The values of $t\in\C$ for which $b_{u,\varphi+tv}$ vanishes somewhere form the smooth curve
\begin{equation}\label{kp:excludedcurve}
 t=-\frac{b_{u,\varphi}(E)}{b_{u,v}(E)}
\end{equation}
of zero plane area. Choose $t$ arbitrarily small outside this curve. Perturbing $\chi$ by $su$ in the same manner, avoiding the corresponding curve of excluded values of $\bar s$, gives nonvanishing throughout the interval.

This property is open and dense in the product of the Fr\'echet spaces of smooth tests supported in the two boxes. Baire's theorem gives one pair for which it holds on every interval of the cover.

Equation~\eqref{kp:overlapsup} asserts a supremum. Equation~\eqref{kp:nowherezero} allows cancellations upon integration over an energy interval, since the interference density is complex.

\emph{Would locality at equal times suffice?}---Consider a single massive scalar of mass $M>0$ on $\C\vac\oplus L^2(H^3,\dd V)$, with four-momentum $Mv^\mu$ on the one-particle space. On the independent half-line put
\begin{equation}
 (T\varphi)(v)=\int_0^\infty\dd\lambda\,\frac{\lambda^2}{2\pi^3}
 \int_{\C}\dd^2w\,\varphi(\lambda,w)G_{1+\mathrm i\lambda}(v;w),
 \qquad \mathcal O[\varphi]=\ket{T\varphi}\bravac .
\end{equation}
Indeed $G_\Delta(gv;w')=|cw+d|^{2\Delta}G_\Delta(v;w)$ for $w'=(aw+b)/(cw+d)$, giving the scalar primary transformation law. The adjoint annihilates $\vac$. By \Eq{plancherel} in the plane normalisation,
\begin{equation}
 \bravac[\mathcal O[\chi]^\dagger,\mathcal O[\varphi]]\vac
 =\langle T\chi\vert T\varphi\rangle
 =\int_0^\infty\dd\lambda\,\frac{\lambda^2}{2\pi^3}\int_{\C}\dd^2w\,
 \overline{\chi(\lambda,w)}\varphi(\lambda,w).
\end{equation}
This vanishes for disjoint celestial supports. Yet every nonzero state created in this way has timelike four-momentum. The time translations in \Eq{local} are essential.

\subsection{Free massless scalar packets}\label{freepackets}

Let us verify \Eq{local} for the free scalar creation operators of the main text. We first have to relate the Mellin variable of KP to the energy measured by our observer. With the normalisation of \Eq{direction}, the scale multiplying the unnormalised null vector of KP is $\omega=E/(1+|z|^2)$. Thus
\begin{equation}\label{freephase}
 \frac{\dd^3p}{2E}=\frac12 E\,\dd E\,\dd\Omega
 =2\omega\,\dd\omega\,\dd^2z,\qquad
 \dd\Omega=\frac{4\,\dd^2z}{(1+|z|^2)^2}.
\end{equation}
Here $\omega$ denotes a momentum scale, distinct from the Fourier frequency conjugate to $\tau$ in the main text. Introducing a reference energy $\omega_*>0$, we have at fixed angle
\begin{equation}\label{freemellin}
 \dd\omega\,(\omega/\omega_*)^{\Delta-1}
 =(1+|z|^2)^{-\Delta}\dd E\,(E/\omega_*)^{\Delta-1}.
\end{equation}
In particular the change of scale affects the angular factor in the primary.

We use the Mellin kernel of KP~\cite[Eqs.~(3.20)--(3.24) and (3.27)]{KP}. Relative to the measure in \Eq{freephase}, the power of $\omega$ in the one-particle wave function is $\Delta-2$. For $\Delta=1+\mathrm{i}\lambda$ we therefore put
\begin{equation}\label{freewave}
 u_\varphi(\omega,z)=\frac{1}{\sqrt{4\pi}\,\omega}
 \int_{\R}\dd\lambda\,\varphi(\lambda,z)(\omega/\omega_*)^{\mathrm{i}\lambda}.
\end{equation}
The factor of two in \Eq{freephase} enters the normalisation. Indeed, setting $x=\log(\omega/\omega_*)$ and using Plancherel's theorem gives
\begin{equation}\label{freeplancherel}
 \|u_\varphi\|^2
 =\frac{1}{2\pi}\int_{\C}\dd^2z\int_{\R}\dd x\,
 \left|\int_{\R}\dd\lambda\,\varphi(\lambda,z)\mathrm{e}^{\mathrm{i}\lambda x}\right|^2
 =\int_{\C}\dd^2z\int_{\R}\dd\lambda\,|\varphi(\lambda,z)|^2 .
\end{equation}
Thus every nonzero test prepares a nonzero normalisable state. No positive energy moment is needed.

For $z'=(az+b)/(cz+d)$ and $D=cz+d$ we have $\omega'=|D|^2\omega$. Substituting the scalar test transformation of Appendix~A of the main text into \Eq{freewave} gives
\begin{equation}
 (V(g)\varphi)(\lambda,z')=|D|^{2-2\mathrm{i}\lambda}\varphi(\lambda,z),
 \qquad u_{V(g)\varphi}(\omega',z')=u_\varphi(\omega,z).
\end{equation}
This verifies primary covariance. A time translation, on the other hand, multiplies the wave function by $\mathrm{e}^{\mathrm{i}\tau E}$, with $E=(1+|z|^2)\omega$.

On the finite-particle domain put $\mathcal O[\varphi]=a^\dagger(u_\varphi)$. Its adjoint annihilates the vacuum. The canonical commutation relations give
\begin{equation}\label{freecomm}
 \bravac\bigl[a(u_\chi),\mathrm{e}^{\mathrm{i}\tau H}a^\dagger(u_\varphi)
 \mathrm{e}^{-\mathrm{i}\tau H}\bigr]\vac
 =\langle u_\chi\vert\mathrm{e}^{\mathrm{i}\tau E}u_\varphi\rangle .
\end{equation}
The integral over $\lambda$ in \Eq{freewave} leaves $z$ fixed. The phase $\mathrm e^{\mathrm i\tau E}$ leaves the angular support unchanged. For disjoint celestial supports the integrand in this scalar product vanishes for every $\tau$. Yet the product of the two creation operators prepares a state of squared norm $\|u_\chi\|^2\|u_\varphi\|^2$. For nonzero tests this is strictly positive, and $2E_1E_2(1-\vec n_1\cdot\vec n_2)>0$ almost surely in the normalised state.

Let $A_1=a^\dagger(u_\varphi)$, $A_2=a^\dagger(u_\chi)$ and $\ket{\Phi}=A_1A_2\vac$. Which invariant masses can we select? At each $z$ for which $\varphi(\cdot,z)$ is nonzero, the Fourier integral in \Eq{freewave} is a nonzero entire function of $\log(\omega/\omega_*)$. Its real zeros are isolated. Thus at almost every direction sampled by the packet the conditional energy density is positive for almost every $E>0$. The same holds for $\chi$. Since the angular supports are disjoint, the two assignments of the identical particles to the caps do not interfere. Labelling the particles by their caps, we have the product of the two one-particle probability laws.

Put $c=\sin(\theta_{12}/2)$, where $\theta_{12}$ is the angle between the momenta. For $c>0$ and fixed $E_1>0$, the mass $M=2c\sqrt{E_1E_2}$ ranges over $(0,\infty)$ as $E_2$ does. Hence for \emph{every} interval $I=[M_-,M_+]$ with $0<M_-<M_+$ the two-scalar mass projection $\Pi_I$ gives
\begin{equation}\label{freeoverlap}
 \ket{\psi}=\Pi_I\ket{\Phi}\ne0,\qquad
 \bra{\psi}A_1A_2\vac=\|\psi\|^2>0 .
\end{equation}
For a general nonzero two-scalar component the countable covering argument of the main text guarantees only some such interval.

\emph{How much energy is required?}---Let $c_*$ be the essential supremum of $c$ in the product angular distribution, i.e.\ the least upper bound apart from sets of probability zero. For $\Lambda>0$ we claim that
\begin{equation}\label{freecutoff}
 \mathbf 1_{[0,\Lambda]}(H)\Pi_I\ket{\Phi}\ne0
 \quad\Longleftrightarrow\quad \Lambda c_*>M_- .
\end{equation}
Indeed $M\le c(E_1+E_2)$, with equality only at $E_1=E_2$, a set of probability zero. Conversely, if $\Lambda c_*>M_-$, there is positive probability of finding $c>M_-/\Lambda$. For each such $c$ choose $M$ strictly between $M_-$ and $\min(M_+,\Lambda c)$. Equal energies $M/(2c)$ then satisfy both restrictions strictly. An open neighbourhood of this pair of energies still does so and has positive conditional probability.

On the projected packet $E_i(\Lambda-E_i)\ge E_1E_2\ge M_-^2/(4c_*^2)$. Thus
\begin{equation}\label{freehard}
 \frac{\Lambda-\sqrt{\Lambda^2-M_-^2/c_*^2}}2
 \le E_i\le
 \frac{\Lambda+\sqrt{\Lambda^2-M_-^2/c_*^2}}2,\qquad i=1,2 .
\end{equation}
Both bounds are sharp. Take $c$ arbitrarily close to $c_*$ on sets of positive probability, $M$ just above $M_-$ and $H$ just below $\Lambda$. Since $\Lambda c_*>M_-$, the two roots of $E(H-E)=M^2/(4c^2)$ remain distinct. Either assignment of the roots to the two particles, together with a sufficiently small open neighbourhood in the energy plane, has positive conditional probability. Thus the bounds are the essential endpoints for each energy, although neither endpoint carries positive probability. Setting $c_*=1$ gives the optimal bounds independent of the angular distribution, since opposite caps can have $c_*=1$.

Only the final packet in \Eq{freeoverlap} need be projected. The two projections commute, so the same scalar product identity holds. In particular the projected packet has finite energy moments of all positive orders. No such assumption has been made on the individual Mellin smearings.

Suppose that the smeared intermediate primaries satisfy the hypotheses of Theorem~1 of the main text. The four-momentum distribution of each state they create from the vacuum assigns zero weight to timelike momenta. Its overlap with $\ket{\psi}$ therefore vanishes, with or without the energy restriction. No limit of finite sums of these insertions can reproduce \Eq{freeoverlap}, even if we require convergence in this one matrix element alone.

\subsection{Why the principal line?}\label{supp:principal}

We prove Proposition~1 of the main text. In \Eq{smearing} replace $1+\mathrm i\lambda$ by $\Delta=s+\mathrm i\lambda$, with $s$ real. Write $R\varphi=\mathcal O[\varphi]\vac$. Besides the Poincar\'e representation and the spectrum condition, we need only the linearity and continuity of $R$ on $C_c^\infty(\R\times\C)$ and the primary law on the vacuum. Neither locality nor the existence of the adjoint states enters the proof.

\emph{What can be created off the principal line?}---In the notation of \Sec{freepackets}, $U(g)R=RV_s(g)$ with
\begin{equation}\label{supp:shiftlaw}
 (V_s(g)\varphi)(\lambda,z')=
 |D|^{4-2\Delta}\left(\frac{D}{|D|}\right)^{-2J}\varphi(\lambda,z).
\end{equation}
Near the identity the transformed tests depend smoothly on $g$ with support in a common compact set. Thus $R\varphi$ is a smooth Lorentz vector. The quadratic Lorentz Casimir $C$, symmetric on smooth vectors, acts by~\cite[Eq.~(2.10) of the preprint]{IN}
\begin{equation}\label{supp:casimir}
 CR\varphi=R(c\varphi),\qquad
 c(\lambda)=\Delta(\Delta-2)+J^2,\qquad
 \operatorname{Im}c(\lambda)=2(s-1)\lambda .
\end{equation}
Indeed the test weights $(2-\Delta,-J)$ give the same Casimir as $(\Delta,J)$.

Suppose $s\ne1$. We cannot apply \Eq{supp:casimir} to a ket of sharp $\lambda$. Instead put $v(t)=R(\mathrm e^{\mathrm i t c}\varphi)$. Differentiation on tests gives $v'=\mathrm i Cv$, so $\|v(t)\|$ is constant. If $\operatorname{Im}c>0$ on $\supp\varphi$, the test and all its derivatives tend uniformly to zero as $t\to+\infty$. For $\operatorname{Im}c<0$ take $t\to-\infty$. Hence $R$ is supported at $\lambda=0$.

Could derivatives of the delta distribution contribute? On each compact set $R$ has finite order. Taking $N$ larger than this order gives
\begin{equation}
 (C-c(0))^N R\varphi=R\bigl((c-c(0))^N\varphi\bigr)=0 .
\end{equation}
Indeed the test on the right vanishes to order $N$ at $\lambda=0$. Choose $N$ a power of two. Since $c(0)$ is real, taking the scalar product with $R\varphi$ gives $\|(C-c(0))^{N/2}R\varphi\|^2=0$. Iteration gives $R((c-c(0))\varphi)=0$. Now $c-c(0)=\lambda[2\mathrm i(s-1)-\lambda]$ has a simple zero and no other real zero. Consequently $R(\lambda\varphi)=0$, and $R\varphi$ depends only on $\varphi(0,\cdot)$.

\emph{Can a state of sharp dimension carry four-momentum?}---At any fixed $\Delta$, including on the principal line, a continuous vacuum map on angular tests gives smooth eigenvectors of $C$ whenever the image is nonzero, by the same differentiation. We show that no such eigenvector survives projection by $1-E_P(\{0\})$. This projection commutes with the Lorentz group.

It suffices to work in the separable Poincar\'e subspace generated by a putative projected eigenvector. In the Wigner decomposition~\cite{Wigner,Mackey}, restriction to $G=\mathrm{SL}(2,\C)$ gives the representation induced from the little group of each momentum orbit. For positive mass the little group is compact, so the induced space embeds in $L^2(G)$ with spin multiplicity, by normalising Haar measure on $\mathrm{SU}(2)$. For zero mass and finite helicity the Fourier transform in $\log(\omega/\omega_*)$ gives the principal series with Lebesgue measure in its real parameter $\nu$~\cite{IN}. For continuous spin, at every nonzero spin scale and for either action of the central element $-1$, absolute continuity with respect to Lorentz Plancherel measure follows from a result of Hirai and Tatsuuma~\cite[Appendix, Proposition~A]{Kaneta}.

The Lorentz Plancherel density at spin $k$ is proportional to $k^2+\nu^2$~\cite[Eq.~(B.9)]{KP}. Thus all three cases give measures absolutely continuous in $\nu$. For fixed $k$ and a proposed eigenvalue $\gamma$ the equation
\begin{equation}
 k^2-1-\nu^2=\gamma
\end{equation}
has at most two real solutions. To see why this excludes $Cu=\gamma u$ even in a direct integral, smear $u$ with $U(h)=\int_G\dd g\,h(g)U(g)$, $h\in C_c^\infty(G)$. Centrality gives $CU(h)u=\gamma U(h)u$. Moving the derivatives to $h$ expresses $CU(h)$ as a bounded integrated operator, so the equality holds fibrewise with $C$ acting by $k^2-1-\nu^2$. Hence $U(h)u=0$ for every $h$. An approximate identity gives $u=0$.

\emph{A second proof for a local primary.}---If \Eq{local} holds, one can exclude nonzero momentum at sharp dimension without classifying the particles. Write $Af$ for the vacuum state smeared in angle with $f$ and projected off $P=0$. For $s\ne1$ one may use $\varphi(\lambda,z)=\eta(\lambda)f(z)$ with $\eta(0)=1$ after the reduction above. Put
\begin{equation}
 K_t(f,h)=\langle Af\vert\mathrm e^{-tP^+}Ah\rangle,\qquad
 P^+=P^0+P^3,\qquad t>0 .
\end{equation}
For disjoint angular supports the two orderings in \Eq{local} have opposite frequency supports. Their common measure vanishes away from zero. By covariance this gives $K_t(f,h)=0$ first with $P^+$ replaced by $P^0+vP^3$, $|v|<1$, a positive multiple of a boosted Hamiltonian, and then by bounded convergence as $v\uparrow1$.

The null rotations $z\mapsto z+b$ preserve $P^+$. Thus the distribution kernel depends only on the difference of the two angular coordinates and has support at zero in that difference. It is a finite sum of constant-coefficient derivatives of the angular delta distribution. Under $z\mapsto az$, $a>0$, one has $p^+\mapsto p^+/a$ and $f_a(z)=a^{\Delta-2}f(z/a)$. Grouping the derivatives by order $j$ gives
\begin{equation}
 K_{t/a}(f,f)=K_t(f_a,f_a)
 =a^{2s-2}\sum_{j=0}^m b_j(t,f)a^{-j}.
\end{equation}
The left-hand side lies between zero and $\|Af\|^2$ for every $a>0$. Boundedness at both ends leaves only the constant power. Taking $a\to\infty$ gives $K_t(f,f)=\|Af\|^2$. Hence the four-momentum distribution of $Af$ is supported on $p^+=0$. Applying the same argument after a small rotation of the test confines the momentum to a second null hyperplane. Their intersection in the closed future cone is the origin, so $Af=0$.

\emph{Why remove zero four-momentum?}---Adjoin to the vacuum the completion of smooth functions on $S^2$ modulo constants in the Dirichlet norm $\|[f]\|^2=\int_\C\dd^2z\,|\nabla f|^2$~\cite{Schaub}. Let translations act trivially and the Lorentz group act by M\"obius pullback, which preserves this norm. The rotation average of every class is zero, so the Poincar\'e-invariant vacuum is unique up to a scalar. For $s=2$, $J=0$, the operator $\mathcal O[\varphi]=\ket{[\varphi(0,\cdot)]}\bravac$ obeys \Eq{supp:shiftlaw} on the vacuum. Its adjoint annihilates the vacuum and the Dirichlet scalar product vanishes for disjoint supports. Thus \Eq{local} holds although $R\ne0$.

\emph{What if we move the Mellin contour?}---To prepare the \emph{same} free scalar packet on every vertical line take $F\in C_c^\infty(\R\times\C)$ in $x=\log(\omega/\omega_*)$ and angle, and put
\begin{equation}
 \varphi_s(\lambda,z)=\frac{1}{2\pi}\int_\R\dd x\,\mathrm e^{(1-s-\mathrm i\lambda)x}F(x,z).
\end{equation}
In \Eq{freewave} replace $\mathrm i\lambda$ by $s-1+\mathrm i\lambda$ in the exponent and $\varphi$ by $\varphi_s$. Fourier inversion gives $u(\omega,z)=F(x,z)/(\sqrt{4\pi}\,\omega)$ for every $s$. Under \Eq{supp:shiftlaw}, $F'(x',z')=|D|^2 F(x'-2\log|D|,z)$, so $u'(\omega',z')=u(\omega,z)$. The creation operators again satisfy \Eq{local} by \Eq{freecomm}. By \Eq{freephase} the map is continuous in the test topology of $F$. Its Mellin tests are entire in $\lambda$ and, unless zero, cannot have compact support there. The construction changes the test space.

\subsection{How closely can we specify the energy?}\label{supp:logenergy}

Theorem~1 of the main text fixes the direction of the momentum at a given celestial point. What freedom have we to specify its magnitude by smearing in $\lambda$?

Consider first the ray through $q(0,0)$. The measure $M_0$ of Appendix~A gives zero weight to the origin. Denote by $N$ the corresponding positive operator-valued measure in $x=\log(E/E_*)$, with $E_*>0$. A boost inducing $z\mapsto\mathrm e^t z$ takes $x$ to $x-t$ on this ray. On $\mathcal K=L^2(\R,\dd\sigma)$ the same boost acts by $(W_t h)(\lambda)=\mathrm e^{\mathrm i t\lambda}h(\lambda)$. Hence
\begin{equation}\label{supp:logcov}
 W_t^\dagger N(B)W_t=N(B+t),\qquad
 W_t^\dagger C_\xi W_t=\mathrm e^{-\mathrm i t\xi}C_\xi,\qquad
 C_\xi=\int_\R N(\dd x)\,\mathrm e^{\mathrm i\xi x}.
\end{equation}
We take the integral in matrix elements. By positivity and normalisation, $C_\xi$ is a contraction, weakly continuous in $\xi$, with $C_0=1$. If $R(B)$ multiplies by $\mathbf 1_B(\lambda)$, uniqueness of the Fourier transform of finite measures in $W_t C_\xi=\mathrm e^{\mathrm i t\xi} C_\xi W_t$ gives
\begin{equation}\label{supp:mellinshift}
 C_\xi R(B)=R(B+\xi)C_\xi .
\end{equation}

Recall the isometry $A:\mathcal K\to L^2(\R,\dd x;\mathcal D)$ of Appendix~A, with $N(B)=A^\dagger\mathbf1_B A$ and $(AW_t h)(x)=(Ah)(x+t)$. Taking the unitary Fourier transform with kernel $\mathrm e^{-\mathrm i\lambda x}/\sqrt{2\pi}$ gives $\widehat{A R(B)h}=\mathbf1_B\widehat{Ah}$. Thus a Lebesgue-null set has zero spectral projection also in $\mathcal K$. Applying the transformed isometry to indicators of bounded intervals and exhausting the line gives a measurable multiplier $a$ with
\begin{equation}\label{supp:logfactor}
 \dd\sigma(\lambda)=\rho(\lambda)\,\dd\lambda,\qquad
 \widehat{Ah}(\lambda)=a(\lambda)h(\lambda),\qquad
 \|a(\lambda)\|_{\mathcal D}^2=\rho(\lambda)
\end{equation}
almost everywhere, a special case of the characterisation of covariant measures by Cassinelli, De~Vito and Toigo~\cite[Theorem~4.2]{CDTcov}.

Transport from $0$ to $z$ by $N_z$ multiplies the energy by $1+|z|^2$. Thus at a general celestial position $x=\log(\omega/E_*)$, with $\omega=E/(1+|z|^2)$ as in \Eq{freephase}. For $\|T\varphi\|=1$ put
\begin{equation}\label{supp:logwave}
 y=\log(E/E_*),\qquad b(z)=\log(1+|z|^2),\qquad
 \psi(y)(z)=(A\varphi(z))(y-b(z)).
\end{equation}
Here $\psi(y)$ takes values in $L^2(\C,\dd^2z;\mathcal D)$. Its Fourier transform is
\begin{equation}\label{supp:logmellin}
 \widehat\psi(\lambda)(z)=\mathrm e^{-\mathrm i\lambda b(z)}a(\lambda)\varphi(\lambda,z).
\end{equation}
With $r_h(x)=\|(Ah)(x)\|_{\mathcal D}^2$, the joint probability of direction and logarithmic energy and the marginal density of $y$ are respectively
\begin{equation}\label{supp:jointlog}
 \dd^2z\,\dd y\,r_{\varphi(z)}(y-b(z)),\qquad r(y)=\|\psi(y)\|^2 .
\end{equation}

\emph{A bounded interval of Mellin parameters.}---Let $I$ be a closed interval of length $L>0$ and $h=R(I)h$. By \Eq{supp:mellinshift}, $\bra h C_\xi\ket h$ vanishes for $|\xi|>L$, and by continuity also at $|\xi|=L$. Fourier inversion gives
\begin{equation}\label{supp:logdensity}
 r_h(x)=\frac{1}{2\pi}\int_{-L}^L\dd\xi\,\mathrm e^{-\mathrm i\xi x}\bra h C_\xi\ket h .
\end{equation}
The density extends to an entire function. For $h\ne0$ its integral is $\|h\|^2>0$, so its real zeros are isolated.

Suppose $\varphi(z)=R(I)\varphi(z)$ almost everywhere. Every angular region of positive probability contributes to every open energy interval. The four-momentum distribution therefore has support precisely the closure of the rays $E q(z,\bar z)$, $E>0$, through the support of $\|\varphi(z)\|^2\dd^2z$. The origin belongs to the support but has probability zero. The characteristic function of $y$ still vanishes for $|\xi|\ge L$, since translation by $b(z)$ only introduces a phase. Thus $r(y)$ is also real analytic.

\emph{How many conformal dimensions can we omit?}---Allow arbitrary normalised preparations in the completion $L^2(\C,\dd^2z;\mathcal K)$ of Appendix~A. Suppose that $\int_\C\dd^2z\,\rho(\lambda)|\varphi(\lambda,z)|^2$ vanishes on a set of $\lambda$'s of positive Lebesgue measure. By \Eq{supp:logmellin}, $\widehat\psi$ vanishes on the same set.

Choose a unit vector $e$ such that $w(y)=\langle e,\psi(y)\rangle$ is nonzero. Applying the one-sided estimate of \Eq{dir:scalar} to $w(y)$ and $w(-y)$ and using $|w(y)|^2\le r(y)$ gives
\begin{equation}\label{supp:logtail}
 T_\pm(R)=\PP(\pm y>R),\qquad
 \int_1^\infty\dd R\,\frac{1}{R^2}\log\frac1{T_\pm(R)}<\infty .
\end{equation}
Indeed normalising $w$ contributes only a constant to the logarithm. Since $T_\pm$ are nonincreasing,
\begin{equation}\label{supp:logslow}
 \frac1{2R}\log\frac1{T_\pm(R)}
 \leq\int_R^{2R}\dd r\,\frac1{r^2}\log\frac1{T_\pm(r)}
 \longrightarrow0 .
\end{equation}
Hence $\mathrm e^{\alpha R}T_\pm(R)\to\infty$ for every $\alpha>0$. Thus $T\varphi$ lies outside $\Dom(H^{\alpha/2})$ for every real $\alpha\ne0$, with the powers taken on the positive-energy subspace.

More generally, let $\Omega$ be finite, nonnegative and nondecreasing on $[0,\infty)$. Divergence of
\begin{equation}\label{supp:logweight}
 \int_1^\infty\dd r\,\frac{\Omega(r)}{r^2}
\end{equation}
forces the integral of $\mathrm e^{\Omega(|y|)}\|\psi(y)\|^2$ to diverge on either half-line. Otherwise the corresponding tail would be bounded by $C\mathrm e^{-\Omega(R)}$, contrary to \Eq{supp:logtail}.

Conversely, when \Eq{supp:logweight} is finite, the construction of \Eq{dir:decay} gives a nonzero smooth Mellin profile of compact support with sufficiently rapid Fourier decrease. Translation places its support in any prescribed open interval without changing the modulus of its Fourier transform. Taking the free scalar and compensating for the angular shift as in \Eq{supp:logsharp} with $x_c=0$ gives a finite weighted integral in any prescribed open celestial cap.

\emph{Concentration in a finite energy interval.}---Let $S\subset\R$ be measurable, with $0<|S|<\infty$. If $a(\lambda)h(\lambda)$ vanishes almost everywhere outside $S$, it is integrable by Cauchy--Schwarz. Thus $Ah$ has a continuous representative. Inverting \Eq{supp:logfactor} and applying the same inequality gives
\begin{equation}\label{supp:logpeak}
 r_h(x)\le\frac{|S|}{2\pi}\|h\|^2,\qquad r(y)\le\frac{|S|}{2\pi},
\end{equation}
where for the marginal we impose the same restriction on $\varphi(z)$ for almost every $z$.

How much of the probability can we retain between two fixed energies $0<E_1<E_2$? For $S$ an interval this is the concentration problem of Slepian, Pollak and Landau~\cite{SPconc,LPconc}. Put $W=\log(E_2/E_1)$. On $L^2(S,\dd\lambda)$ let $\kappa(S,W)$ be the largest eigenvalue of the integral operator with kernel
\begin{equation}\label{supp:logkernel}
 K_W(\lambda,\lambda')=\frac{\sin[(\lambda-\lambda')W/2]}{\pi(\lambda-\lambda')},
 \qquad K_W(\lambda,\lambda)=\frac{W}{2\pi}.
\end{equation}
Indeed, restricting the unitary inverse Fourier transform from $S$ to $[-W/2,W/2]$ gives a Hilbert--Schmidt operator $B$ with $B^\dagger B=K_W$. Translating the interval only multiplies the input by a phase. Applying the bound to each component of $\psi$ gives
\begin{equation}\label{supp:logwindow}
 \PP(E_1\le H\le E_2)\le\kappa(S,W)<1,\qquad
 \kappa(S,W)\le\tr K_W=\frac{|S|W}{2\pi}.
\end{equation}
Equality to unity would require a nonzero function supported in a bounded interval of logarithmic energy whose entire Fourier transform vanishes almost everywhere outside $S$.

Both \Eq{supp:logpeak} and the first bound in \Eq{supp:logwindow} are sharp in the completed free-scalar space. Set $\omega_*=E_*$ in \Eq{freewave} and choose
\begin{equation}\label{supp:logsharp}
 \varphi(\lambda,z)=f(z)\,\mathrm e^{-\mathrm i\lambda[x_c-b(z)]}h(\lambda),\qquad
 x_c=\log(\sqrt{E_1E_2}/E_*) .
\end{equation}
Take $f$ smooth of compact support and unit norm in $\dd^2z$, and $h$ of unit norm in $L^2(S,\dd\lambda)$, extended by zero. By \Eq{freeplancherel} the density is the squared modulus of the unitary inverse Fourier transform of $h$ at $y-x_c$. Take $h=|S|^{-1/2}$ on $S$ for the peak at $x_c$, or a normalised eigenfunction for $\kappa(S,W)$ for the interval. We may confine $f$ to an arbitrarily small cap throughout.

For smooth tests of compact support in $S$ the same suprema follow whenever these tests are dense in $L^2(S)$, since convergence in $L^2(S)$ implies convergence in $L^1(S)$. A set of positive measure with empty interior supports no nonzero smooth test.

\subsection{Locality above an energy threshold}\label{supp:highfreq}

Let $U,E_0$ be as in the high-frequency criterion of Appendix~A. Put $Q_w=H-\vec n(w)\cdot\vec P\geq0$ and choose the boost of rapidity $t$ for which
\begin{equation}\label{supp:highboost}
 2\mathrm e^{-t}H_t=Q_w+\mathrm e^{-2t}\big(H+\vec n(w)\cdot\vec P\big).
\end{equation}
The boost carries compact sets avoiding $w$ into arbitrarily small neighbourhoods of the opposite point. A subsequent rotation carries these into $U$ without changing the measured energy.

For disjointly supported tests avoiding $w$, the threshold in the rescaled measurement is $2\mathrm e^{-t}E_0$. Taking $F\in C_c((0,\infty))$, bounded convergence gives
\begin{equation}\label{supp:highnull}
 \bra{T\chi}F(Q_w)\ket{T\varphi}=0 .
\end{equation}
The interference measure of $Q_w$ thus vanishes on $(0,\infty)$. By the spectrum condition its remaining contribution can come only from the ray through $q(w,\bar w)$, since zero four-momentum has been removed.

At most countably many such rays carry positive mass for the total variation of the finite complex measure $\nu(B)=\bra{T\chi}E_P(B)\ket{T\varphi}$. Choosing $w$ outside these rays and both celestial supports gives $\langle T\chi\vert T\varphi\rangle=0$.

Appendix~A.2 now applies. In the resulting angular $L^2$ norm we may cut a test off near any specified point at arbitrarily small cost. Equation~\eqref{supp:highnull} therefore holds for every $w$, all disjointly supported tests and every bounded Borel $F$ vanishing at zero.

Consider $P^+=H+P^3$. By the argument of Appendix~A.3 its compressed spectral projections act separately at each celestial position. Since $N_c$ preserves $P^+$ and translates the tests, the corresponding field is constant almost everywhere,
\begin{equation}\label{supp:highplus}
 T^\dagger\mathbf1_{\{P^+>s\}}T=1\otimes L_s,\qquad
 L_s\xrightarrow[s\to\infty]{\rm strong}0 .
\end{equation}
The transformation $g_w$ with rows $(0,-1)$ and $(1,-w)$ gives $(\Lambda_{g_w}p)^+=(1+|w|^2)q(w,\bar w)\cdot p$. For $g=\operatorname{diag}(d^{-1},d)$, $d>0$, covariance gives $W_g^\dagger L_sW_g=L_{s/d^2}$. The remaining spin phase in $W_{g_w}(z)$ is scalar. Hence, for $\delta>0$,
\begin{equation}\label{supp:highfield}
 \big(T^\dagger\mathbf1_{\{Q_w>\delta\}}T\big)(z)
 =L_{\delta(1+|w|^2)/|z-w|^2}
\end{equation}
almost everywhere. The right-hand side tends strongly to zero as $w\to z$.

Choose a smooth bounded real function $f$ vanishing on $[0,E_0]$, with $f'>0$ above $E_0$ and both $f'$ and $Ef'(E)$ bounded. Put
\begin{equation}\label{supp:highobservables}
 C=T^\dagger Hf'(H)T,\qquad B_i=T^\dagger P^if'(H)T .
\end{equation}
Let $P_U$ restrict the angular smearing to $U$. By hypothesis $P_UCP_U$ acts separately at each angular position in $U$. So does $P_UB_iP_U$. Indeed, sufficiently small boosts keep compact supports inside $U$. Differentiate the vanishing interference for $f(H\cosh t+P^i\sinh t)$ at $t=0$. Writing $E_t=E\cosh t+p^i\sinh t$, the spectrum condition gives
\begin{equation}\label{supp:highderivative}
 |\partial_t E_t|\leq E_t,\qquad
 |\partial_t f(E_t)|\leq\sup_{s\geq0}|sf'(s)| ,
\end{equation}
justifying differentiation under the spectral integral. Write $C(z),B_i(z)$ for the fields of the two compressions.

For each $w$,
\begin{equation}\label{supp:highorder}
 \begin{aligned}
 0\leq C-\vec n(w)\cdot\vec B
 &=T^\dagger Q_wf'(H)T\\
 &\leq\delta\|f'\|_\infty\,1+
 2\|Ef'(E)\|_\infty T^\dagger\mathbf1_{\{Q_w>\delta\}}T .
 \end{aligned}
\end{equation}
Compress to $U$ and take $w$ in a countable dense set and $\delta$ positive rational. Outside a common angular null set, let $w\to z$ using \Eq{supp:highfield}, then $\delta\downarrow0$. Thus $C(z)=\vec n(z)\cdot\vec B(z)$ almost everywhere in $U$.

On the positive-energy space put $v_i=P^i/H$. Since $\sum_i v_i^2\leq1$, every test supported in $U$ satisfies
\begin{equation}\label{supp:highalignment}
 \begin{aligned}
 &\sum_i\left\|\sqrt{Hf'(H)}
 \big(v_iT\varphi-T(n_i\varphi)\big)\right\|^2\\
 &\qquad\leq2\int_U\dd^2z\,
 \bra{\varphi(z)}[C(z)-\vec n(z)\cdot\vec B(z)]\ket{\varphi(z)}=0 .
 \end{aligned}
\end{equation}
Writing $R=\mathbf1_{\{H>E_0\}}$, we obtain $v_iRT\varphi=RT(n_i\varphi)$. Iteration and polynomial approximation on the closed velocity ball give the corresponding identity for continuous functions of the velocity.

Above $E_0$ the momentum is therefore null and directed into the celestial support of the test.

Finally take any nonzero momentum $p\in\overline V_+$ forbidden by Theorem~1 of the main text. For each point of the celestial support choose the repelling direction of the boost away from that point and, if $p$ is null, away from its direction. A sufficiently large finite boost increases the energy of $p$ above $E_0$. A rotation carries the chosen celestial point into $U$.

These properties persist in neighbourhoods of the momentum and the celestial point. Lorentz covariance preserves both timelike character and distinctness of null rays. A finite covering of the celestial support and a partition of unity exclude a neighbourhood of $p$ from the momentum distribution.\hfill$\square$

The argument does not determine whether measurements above $E_0>0$ in one prescribed pair of positively separated caps suffice.

\section{The scalar block and its residues}\label{blocks}

A primary appearing in an expansion valid for a specified class of correlators need not satisfy \Eq{local}. Let us therefore set the commutator condition aside. What conditions on the external states would permit us to replace the principal-series integral itself by a sum of residues? For this question we choose new probes in the scalar $s$ wave at fixed $M>0$. We return to normalisable packets in the mass continuum in \Sec{smear}.

KP discuss this replacement in Eqs.~(3.54)--(3.56) and explicitly envisage a choice of test functions \cite[pp.~39--40]{KP}. It is important here to test the whole integrand. For instance, multiplication of a ket by $(\Delta-b)/(\Delta-2+b)$, $b>1$, is a change of phase on $\operatorname{Re}\Delta=1$. Compensating for it in the expansion coefficient can introduce a pole in that coefficient without changing any matrix element of the resolution of the identity.

\subsection{The geodesic and the meromorphic scalar block}\label{geodesic}

Project the two scalars onto their relative $s$ wave. The spherical harmonic of the relative direction is then a constant, which we absorb in the external normalisation. At a given $M$ we are left with a test function of the pair's worldvelocity alone. Place the two momentum directions at $z=0$ and $z=\infty$, corresponding to $\vec{e}_3$ and $-\vec{e}_3$, respectively. In upper half-space coordinates $y>0$, $Z\in\C$ on $H^3$ we have
\begin{equation}\label{halfspace}
 v^\mu=\frac{1}{2y}(1+y^2+|Z|^2,\,2\operatorname{Re}Z,\,2\operatorname{Im}Z,\,1-y^2-|Z|^2),
 \qquad \dd V=\frac{\dd y\,\dd^2Z}{y^3}.
\end{equation}
The transverse momentum vanishes. At fixed $M$ the worldvelocity of the pair runs along the geodesic $Z=0$, with $E_0=M/(2y)$, $E_\infty=My/2$. The ratio of the two energies tells us where we are on the geodesic. We use the energy $E$ in each of the two regular angular charts, one centred at $0$ and the other at $\infty$. The angular factors in \Eq{freemellin} are independent of $y$. Since $\dd E_0\,\dd E_\infty=M\,\dd M\,\dd y/(2y)$, the powers $E_i^{\mathrm{i}\lambda_i}$ in the Mellin transform leave, after removing factors independent of $y$,
\begin{equation}
 T_\delta[\psi]=\int_0^\infty\frac{\dd y}{y}\,y^{-\mathrm{i}\delta}
 \overline{\psi(y,0)},\qquad
 \delta=\lambda_0-\lambda_\infty\in\R . \label{geo}
\end{equation}
Restriction to a geodesic has no meaning on a general $L^2$ equivalence class. We use compact smooth probes and, where indicated, smooth functions satisfying
\begin{equation}
 \sup_{v\in H^3}\mathrm{e}^{Nr}|\nabla^k\psi(v)|<\infty
 \qquad (N,k=0,1,\ldots). \label{probe}
\end{equation}
Here $r$ is distance from rest and $\nabla$ is the hyperbolic covariant derivative. Denote the space in \Eq{probe} by $\mathscr E(H^3)$ and the displayed seminorms by $p_{N,k}$. Smooth radial cutoffs approximate its elements in every seminorm. Indeed, the derivatives of translated cutoffs in $r$ are uniformly bounded outside the unit ball and the bound with $N+1$ controls the tail. Along the geodesic $r=|\log y|$, so that, uniformly in real $\delta$,
\begin{equation}
 |T_\delta[\psi]|\le p_{N,0}(\psi)\int_{\R}\dd t\,\mathrm e^{-N|t|}
 =\frac{2}{N}p_{N,0}(\psi),\qquad N>0 .
\end{equation}
Control of energy moments alone would not justify restriction to the geodesic.

A direct contraction gives $v^\mu q_\mu(z,\bar z)=(y^2+|Z-z|^2)/(y(1+|z|^2))$. Thus the representative of the spherical kernel in \Eq{transform} on the stereographic plane is
\begin{equation}
 G_\Delta(y,Z;z)=(1+|z|^2)^{-\Delta}K_\Delta(v;z,\bar z)
 =\left(\frac{y}{y^2+|Z-z|^2}\right)^\Delta .\label{kernel}
\end{equation}
To verify \Eq{shadow}, Fourier transform $G_\Delta$ in the two real components of $z$ with phase $\mathrm{e}^{-\mathrm{i}\xi\cdot z}$. We obtain
\begin{equation}\label{kerneltransform}
 \widehat G_\Delta=
 \frac{2\pi y\,\mathrm{e}^{-\mathrm{i}\xi\cdot Z}}{\Gamma(\Delta)}
 (|\xi|/2)^{\Delta-1}\mathrm K_{\Delta-1}(y|\xi|),\qquad \xi\ne0 .
\end{equation}
Indeed, representing the denominator by a gamma integral makes the $z$ integral Gaussian. The remaining integral has exponential $\exp[-\rho y^2-|\xi|^2/(4\rho)]$. This gives the modified Bessel function $\mathrm K_{\Delta-1}$, initially for $\operatorname{Re}\Delta>1$ and then distributionally away from zero frequency. Substitution of $1\pm\mathrm i\lambda$ and the equality $\mathrm K_{-\mathrm i\lambda}=\mathrm K_{\mathrm i\lambda}$ give \Eq{shadow} directly, without division by a Bessel function. For compact smooth packets we integrate this identity in $v$ against the packet, testing in Fourier space away from zero. Both sides are $L^2$ functions for real $\lambda$, so a discrepancy supported at zero is impossible. The multiplier is unitary, hence Plancherel extends the identity to general packets for almost every real $\lambda$.

In these conventions the resolution of the identity, with respect to $\dd V$, is \cite[Sec.~3.1]{PS}
\begin{equation}
 \delta_{H^3}(v,v')=\int_{\R}\dd\lambda\,\frac{\lambda^2}{4\pi^3}
 \int_{\C}\dd^2z\,G_{1+\mathrm{i}\lambda}(v;z)G_{1-\mathrm{i}\lambda}(v';z).
 \label{resolution}
\end{equation}
Indeed $\dd\Omega_{\vec n}=4\,\dd^2z/(1+|z|^2)^2$ and we have halved the Plancherel density in \Eq{plancherel} to use the full real line.

Before restricting $v'$ to the geodesic we must pass from Hilbert-space inversion to pointwise inversion. Write
\begin{equation}
 F_\psi(\Delta,z)=\int_{H^3}\dd V\,\overline{\psi(v)}G_\Delta(v;z).
 \label{planepair}
\end{equation}
On $\Delta=1+\mathrm i\lambda$ the hyperbolic Laplacian has eigenvalue $-(1+\lambda^2)$ on $G_\Delta$. Integrating by parts first on compact probes and then using the cutoff approximation gives
\begin{equation}
 |F_\psi(1+\mathrm i\lambda,z)|\le
 \frac{\int_{H^3}\dd V\,\mathrm e^r|(-\nabla^2)^L\psi(v)|}
 {(1+\lambda^2)^L(1+|z|^2)} .
 \label{planeestimate}
\end{equation}
Here $|K_{1+\mathrm i\lambda}|\le\mathrm e^r$ and the numerator is controlled by finitely many seminorms with $N>3$, since $\dd V=\sinh^2r\,\dd r\,\dd\Omega_{\vec k}$. On compact sets of $v'$ the second kernel in \Eq{resolution} is bounded by $C/(1+|z|^2)$. For $L\ge2$ inversion thus converges locally uniformly to a continuous function of $v'$. It agrees with $\overline{\psi(v')}$ almost everywhere by Plancherel inversion, hence everywhere. We may now restrict it to the geodesic. Moreover,
\begin{equation}
 \int_0^\infty\frac{\dd y}{y}\,|G_{1-\mathrm i\lambda}(y,0;z)|
 =\int_0^\infty\frac{\dd y}{y^2+|z|^2}=\frac{\pi}{2|z|}\qquad(z\ne0).
\end{equation}
This is integrable against $(1+|z|^2)^{-1}\dd^2z$. Together with \Eq{planeestimate} this justifies interchanging the three integrations.

The kernel on the geodesic has dimension $\overline\Delta=2-\Delta$ on the principal series~\cite[Appendix B]{Guevara}. Put $x=\Delta/2$ and $y=|z|\sqrt t$. For $z\ne0$ the absolute integrand behaves as $y^{1-\operatorname{Re}\Delta}\dd y$ at zero and $y^{\operatorname{Re}\Delta-3}\dd y$ at infinity. These bounds remain locally uniformly integrable in $\operatorname{Re}\Delta<2$ after multiplication by any power of $1+|\log y|$. Euler's integral gives
\begin{align}
 \int_0^\infty\frac{\dd y}{y}\,y^{-\mathrm{i}\delta}G_{2-\Delta}(y,0;z)
 &=\frac{|z|^{\Delta-2-\mathrm{i}\delta}}{2}
 \int_0^\infty\dd t\,\frac{t^{-x-\mathrm{i}\delta/2}}{(1+t)^{2-2x}} \label{betasubstitution}\\
 &=\tfrac12|z|^{\Delta-2-\mathrm{i}\delta}
 \underbrace{B(1-x+\mathrm{i}\delta/2,1-x-\mathrm{i}\delta/2)}_{\displaystyle B_-}.
 \label{dual}
\end{align}
Writing $\dd^2z=\dd\operatorname{Re}z\,\dd\operatorname{Im}z$, the full-line resolution is therefore
\begin{align}
 \cI_\delta(\Delta)&=(\Delta-1)^2 B_-\!
 \int_{\C}\dd^2z\,|z|^{\Delta-2-\mathrm{i}\delta}G_\Delta , \label{block}\\
 T_\delta[\psi]&=-\frac{1}{4\pi^2}
 \int_{1-\mathrm{i}\infty}^{1+\mathrm{i}\infty}\frac{\dd\Delta}{2\pi \mathrm{i}}
 \langle\psi,\cI_\delta(\Delta)\rangle .\label{resolve}
\end{align}
The substitution $\dd y/y=\dd t/(2t)$ accounts for the factor $1/2$ in \Eq{dual}. The sign in \Eq{resolve} follows from $(\Delta-1)^2=-\lambda^2$.

\begin{lemma}[Meromorphic continuation of the scalar block]\label{meroblock}
For $\psi\in\mathscr E(H^3)$ and real $\delta$, the angular integral in \Eq{block} paired with $\psi$ is holomorphic in $\operatorname{Re}\Delta>0$. The only possible poles of $\langle\psi,\cI_\delta(\Delta)\rangle$ there are at $\Delta_{\pm,k}=2+2k\pm\mathrm i\delta$, $k=0,1,\ldots$. Each residue is a continuous antilinear functional of $\psi$.
\end{lemma}
\begin{proof}
Put $\sigma=\operatorname{Re}\Delta>0$. Since $|\log(v^\mu q_\mu)|\le r$, the absolute angular integral is bounded by
\begin{equation}
 \int_{\C}\dd^2z\,|z|^{\sigma-2}|F_\psi(\Delta,z)|
 \le \int_{H^3}\dd V\,|\psi(v)|\mathrm e^{\sigma r}
 \,2\pi\int_0^\infty\dd\rho\,\frac{\rho^{\sigma-1}}{(1+\rho^2)^\sigma}.
\end{equation}
The last factor is $\pi B(\sigma/2,\sigma/2)$. On compact subsets of the half-plane the same integrals converge uniformly with any fixed powers of $r$, $|\log\rho|$ and $\log(1+\rho^2)$ introduced by differentiation. This proves holomorphy and continuity in the probe. The common strip of absolute convergence with \Eq{dual} is $0<\sigma<2$. Continuing from this strip, only $B_-$ can introduce poles. Their locations follow from the gamma quotient below. Integrating on a small circle about each pole gives continuity of the residue.
\end{proof}

The pairing in \Eq{dual} agrees with Guevara's Eq.~(B.2)~\cite{Guevara}. KP define the shadow dimension as $2-\Delta$ in Appendix~B.2, but use $1-\Delta$ in Eqs.~(3.54)--(3.56)~\cite{KP}. For $\delta\ne0$ their first poles would lie on the principal line, away from the Plancherel zero. As a check, at $\delta=0$, $\Delta=1$ and $|z|=1$, \Eq{dual} reduces to $\int_0^\infty\dd y/(1+y^2)=\tfrac12 B(1/2,1/2)=\pi/2$.

To compute the residues in $\Delta$ write the meromorphic continuation of the beta factor as
\begin{equation}\label{betagamma}
 B_-=\frac{\Gamma(a_+)\Gamma(a_-)}{\Gamma(2-\Delta)},\qquad
 a_\pm=\frac{2-\Delta\pm\mathrm{i}\delta}{2}.
\end{equation}
For real $\delta\ne0$ the poles are simple and occur at $\Delta_{\pm,k}=2+2k\pm\mathrm{i}\delta$, $k=0,1,\ldots$. Indeed, there $a_\pm=-k$ while $a_\mp=-k\mp\mathrm{i}\delta$ and $2-\Delta=-2k\mp\mathrm{i}\delta$ are nonreal. Since $a_\pm+k=-(\Delta-\Delta_{\pm,k})/2$ and $\Gamma(-k+\epsilon)=(-1)^k/(k!\,\epsilon)+O(1)$, we obtain
\begin{equation}\label{betaresidue}
 \operatorname*{Res}_{\Delta=\Delta_{\pm,k}}B_-
 =\frac{2(-1)^{k+1}}{k!}
 \frac{\Gamma(-k\mp\mathrm{i}\delta)}{\Gamma(-2k\mp\mathrm{i}\delta)} .
\end{equation}
Replacing $2-\Delta$ throughout \Eq{betagamma} by $1-\Delta$ translates the poles one unit to the left and leaves the residues unchanged. Thus even for the beta function printed in KP's Eq.~(3.55), the residue in their Eq.~(3.56) lacks a factor of two. The factor $1/2$ from $\dd y/y=\dd t/(2t)$ in \Eq{betasubstitution} cancels this factor of two in the geodesic integral. The normalisation of a full OPE coefficient also depends on the other factors in the kernel.

When $\delta=0$ the two sequences coincide. At $\Delta=2+2k+\epsilon$ the double pole of $\Gamma(-k-\epsilon/2)^2$ is reduced to a simple pole by the zero of $1/\Gamma(-2k-\epsilon)$. Hence
\begin{equation}\label{coincidentresidue}
 \left.\operatorname*{Res}_{\Delta=2+2k} B_-\right|_{\delta=0}
 =-4\frac{(2k)!}{(k!)^2}.
\end{equation}

The coincident residue is also the limit of the sum of the two residues in \Eq{betaresidue} as $\delta\to0$.

KP's scalar density in Eq.~(B.9) is $\rho_0(\Delta)=-(\Delta-1)^2/(8\pi^3)$. Our full-line density in \Eq{resolution} is $2\rho_0$ with respect to $\dd\lambda\,\dd^2z$. In KP's Eq.~(3.55) the explicit factor $1/(\Delta-1)$ leaves $\rho_0/(\Delta-1)=-(\Delta-1)/(8\pi^3)$ before the remaining three-point factors. In our resolution the harmonics are the unrescaled $G_\Delta,G_{2-\Delta}$, and the factor multiplying the beta function and the plane integral with respect to $\dd\lambda$ is $2\rho_0/2=\rho_0$. Neither prefactor shifts a pole at nonreal $\Delta_{\pm,k}$. At $\delta=0$ the printed beta function has a simple pole at $\Delta=1$ with residue $-4$. The zero of $\rho_0/(\Delta-1)$ cancels it. Our factor-of-two correction concerns the residue of the beta function in KP's Eq.~(3.56) alone.

\subsection{A packet invisible to every residue}\label{radialzeros}
\begin{theorem}[Vanishing at every celestial point]\label{invisiblesupp}
Fix $M>0$, the incident directions $0,\infty$ and the real incident Mellin parameters. An infinite-dimensional subspace of $\mathscr E(H^3)$ has vanishing celestial transform on all of $\CS$ at every $\Delta_{\pm,k}$. It contains real analytic radial packets with every positive energy moment finite and strictly positive $T_\delta$.
\end{theorem}
\begin{proof}
Choose the final packet $b$ real and radial about $(y,Z)=(1,0)$, allowing it to depend on the difference of the incoming Mellin parameters. Its spherical transform $A_\delta(\lambda)=\int\dd V\,b(v)K_\Delta(v;z,\bar z)$ is independent of $(z,\bar z)$. Hence pairing with $G_\Delta$ gives $(1+|z|^2)^{-\Delta}A_\delta(\lambda)$. The plane integral in \Eq{block} now contributes $\pi B(x-\mathrm{i}\delta/2,x+\mathrm{i}\delta/2)A_\delta(\lambda)$. In the product of the two beta functions, reflection pairs the gamma functions with arguments $x\pm \mathrm{i}\delta/2$ and $1-x\mp \mathrm{i}\delta/2$. Since $2\sin(\pi(x+\mathrm{i}\delta/2))\sin(\pi(x-\mathrm{i}\delta/2))=\cosh(\pi\delta)+\cosh(\pi\lambda)$ on the line, we obtain
\begin{equation}
 \langle b,\cI_\delta\rangle
 =-\frac{2\pi^2\lambda\sinh(\pi\lambda)}{\cosh(\pi\lambda)+\cosh(\pi\delta)}A_\delta(\lambda).
 \label{beforechoice}
\end{equation}
It is this denominator that suggests the choice
\begin{align}
 A_\delta(\lambda)&=\mathrm{e}^{-a\lambda^2}(\cosh\pi\lambda+\cosh\pi\delta),\quad a>0 ,
 \label{choice}\\
 b(r)&=\frac{\int_0^\infty\dd\lambda\,\lambda\sin(\lambda r)A_\delta(\lambda)}
                  {2\pi^2\sinh r} . \label{radialpacket}
\end{align}
Averaging $K_\Delta$ over the sphere gives $\sin(\lambda r)/(\lambda\sinh r)$. Thus $A_\delta=(4\pi/\lambda)\int_0^\infty\dd r\,\sinh r\,b(r)\sin(\lambda r)$ and \Eq{radialpacket} is sine inversion. To check the packet at rest and at infinity, evaluate the ordinary Fourier integral
\begin{align}
 C_{\delta,a}(r)&=\int_{\R}\dd\lambda\,A_\delta(\lambda)\mathrm e^{\mathrm i\lambda r}
 =\sqrt{\frac{\pi}{a}}\,\mathrm e^{-r^2/(4a)}
 \left[\mathrm e^{\pi^2/(4a)}\cos\frac{\pi r}{2a}+\cosh(\pi\delta)\right],\\
 b_{\delta,a}(r)&=-\frac{C_{\delta,a}'(r)}{4\pi^2\sinh r}.
 \label{explicitradial}
\end{align}
The quotient extends to an even analytic function at zero, hence is analytic in $r^2$ there. At large $r$ its derivatives are bounded by polynomials times a Gaussian. Covariant differentiation of a radial function away from rest involves $\coth r$ and its derivatives, bounded for $r\ge1$. Thus $b_{\delta,a}\in\mathscr E(H^3)$ and $H=M\cosh r$ gives all positive energy moments.

The decay permits continuation of the spherical transform to every complex $\lambda$. At $\lambda=\pm\delta-\mathrm i(2k+1)$ we have $\cosh\pi\lambda=-\cosh\pi\delta$. Hence the transform vanishes identically on the sphere, together with every angular derivative. In the plane $F_b(\Delta,z)=(1+|z|^2)^{-\Delta}A_\delta(\lambda)$, and Lemma~\ref{meroblock} excludes any compensating angular singularity. At coincidence the transform has double zeros, whereas \Eq{coincidentresidue} gives simple poles. We make no corresponding assertion about arbitrary dimension derivatives. The cancellation gives
\begin{equation}
 \langle b,\cI_\delta\rangle=-2\pi^2\lambda\sinh(\pi\lambda)\mathrm{e}^{-a\lambda^2} .\label{entire}
\end{equation}
This function is entire. Differentiating the Gaussian integral with a linear source, however, gives
\begin{equation}
 \int_{1-\mathrm{i}\infty}^{1+\mathrm{i}\infty}\frac{\dd\Delta}{2\pi \mathrm{i}}
 \langle b,\cI_\delta\rangle
 =-\frac{\pi^2}{2a}\sqrt{\frac{\pi}{a}}\,\mathrm{e}^{\pi^2/(4a)} .\label{miss}
\end{equation}
By \Eq{resolve} this gives $T_\delta[b_{\delta,a}]=\sqrt{\pi/a}\,\mathrm e^{\pi^2/(4a)}/(8a)>0$. Distinct $a>0$ give linearly independent Gaussians, as one sees by dividing any finite relation by its slowest decaying term and taking $|\lambda|\to\infty$ successively. The common factor in \Eq{choice} is strictly positive on the real line. Inversion therefore gives linearly independent packets.
\end{proof}

On the ends $\lambda=\pm L-\mathrm i u$, $0\le u\le R$, the modulus in \Eq{entire} is bounded by $C_R(1+L)\mathrm e^{-aL^2+aR^2+\pi L}$. Every finite shift to the right in $\Delta$ consequently leaves \Eq{miss} unchanged. Both the radial transform and the principal-series integrand are even in real $\lambda$. The nonzero overlap is already obtained on the independent positive half-line with twice the density.

\begin{corollary}[Insufficiency of the residues]\label{reskernel}
The residue map
\begin{equation}
 \mathcal R_\delta\psi=
 \left(\operatorname*{Res}_{\Delta=\Delta_{\pm,k}}
 \langle\psi,\cI_\delta(\Delta)\rangle\right)_{\pm,k}
\end{equation}
with coincident poles counted once has a closed infinite-dimensional kernel in $\mathscr E(H^3)$, and $\ker\mathcal R_\delta\not\subseteq\ker T_\delta$. No function of these data alone recovers $T_\delta$ on this space.
\end{corollary}
\begin{proof}
Each component is continuous by Lemma~\ref{meroblock}. The packets of Theorem~\ref{invisiblesupp} and the zero packet have the same residue data and different overlaps.
\end{proof}

\subsection{Momentum-space normalisation and external smearing}\label{smear}

We can check the normalisation without the contour representation. Along the geodesic $r=|\log y|$. Insert \Eq{radialpacket} in \Eq{geo} and use $2\cos(\delta r)\sin(\lambda r)=\sin((\lambda+\delta)r)+\sin((\lambda-\delta)r)$. The bound $|\sin(\lambda r)|\le|\lambda|r$ justifies the interchange. The identity
\begin{equation}\label{sineintegral}
 \int_0^\infty\dd r\,\frac{\sin(br)}{\sinh r}=(\pi/2)\tanh(\pi b/2)
\end{equation}
gives
\begin{equation}\label{directoverlap}
 T_\delta[b]=\frac{1}{2\pi}\int_0^\infty\dd\lambda\,
 \lambda\sinh(\pi\lambda)\mathrm{e}^{-a\lambda^2}>0 .
\end{equation}
Thus (\ref{miss}) is exactly $-4\pi^2 T_\delta[b]$ in the displayed conventions.

The radial packet of \Sec{radialzeros} depends on $\delta$. Indeed, no fixed nonzero radial probe in $\mathscr E(H^3)$ could have zero residues for all $\delta$ in an open interval. By \Eq{beforechoice} its entire spherical transform would vanish at $\lambda=\delta-\mathrm i$ for every nonzero $\delta$ there. The identity theorem and sine inversion would give the zero probe.

To smear the directions, put $q_j=(1,\vec n_j)$, $h=\sqrt{q_1\cdot q_2/2}$ and take the directions in disjoint closed caps, so $h$ is bounded away from zero. The energies are $M\mathrm e^{\mp t}/(2h)$ and
\begin{equation}
 v(t)=\frac{\mathrm e^{-t}q_1+\mathrm e^t q_2}{2h},
 \qquad \cosh r(t)=\frac{\cosh t}{h},\qquad
 \dd E_1\,\dd E_2=\frac{M}{2h^2}\,\dd M\,\dd t .
\end{equation}
Thus $r(t)\ge |t|$, and \Eq{explicitradial} gives continuity of the geodesic pairing in the directions and weights by dominated convergence. The omitted factors from \Eq{freemellin} and the mass scale are smooth on regular angular charts and on a compact mass band in $M>0$. Their weight dependence is through phases.

For $q=(1,\vec n)$ away from the two endpoints put $u_j=q_j\cdot q/(2h)$. Substituting $\mathrm e^t=\sqrt{u_1/u_2}\sqrt w$ gives the spherical version of \Eq{dual},
\begin{equation}
 \int_{\R}\dd t\,\mathrm e^{-\mathrm i\delta t}
 [v(t)\cdot q]^{\Delta-2}
 =\tfrac12 B_-(u_1u_2)^{(\Delta-2)/2}(u_1/u_2)^{-\mathrm i\delta/2}.
\end{equation}
Near each endpoint $u_j$ vanishes quadratically in the angle. Thus the absolute angular integrand after radial pairing, apart from factors independent of $\vec n$, behaves as the angular distance to the power $\operatorname{Re}\Delta-2$. The angular integral is locally uniformly convergent for $\operatorname{Re}\Delta>0$, uniformly for the separated caps and real $\delta$.

The poles move with $\delta$. To avoid interchanging a residue with integration over its moving position we cancel the poles first. Reflection gives, with $\Delta=1+\mathrm i\lambda$,
\begin{equation}
 (\cosh\pi\lambda+\cosh\pi\delta)B_-=
 \frac{2\pi^2}{\Gamma(x+\mathrm i\delta/2)\Gamma(x-\mathrm i\delta/2)\Gamma(2-\Delta)} .
 \label{smearcancel}
\end{equation}
This is entire in $\Delta$. On compact sets of $\Delta$, Stirling's estimate bounds the right-hand side by $C(1+|\delta|)^N\mathrm e^{\pi|\delta|/2}$. Both compact Mellin tests and Gaussians absorb this growth. Hence the cancelled pairing remains holomorphic in $\operatorname{Re}\Delta>0$ after smearing. On each strip $1\le\operatorname{Re}\Delta\le1+R$ the same estimate for reciprocal gamma functions gives at most polynomial growth times $\mathrm e^{\pi|\operatorname{Im}\Delta|+\pi|\delta|/2}$. The factor $\mathrm e^{-a\lambda^2}$ then controls both ends of every finite contour shift.

At the antipodal pair the overlap is nonzero. After fixing the overall phase, continuity gives a positive real part on a neighbourhood of any chosen central weights and mass. Nonnegative smooth tests supported sufficiently close to these data give a nonzero pairing. Normalised narrow Gaussians in the weights give the same conclusion by concentration, since \Eq{explicitradial} bounds the growth of the geodesic integral by $C(1+\cosh\pi\delta)$.

Finally write $b_{\delta,a}=b^{(0)}_a+\cosh(\pi\delta)b^{(1)}_a$ by linearity of \Eq{radialpacket}. For the two incident labels of \Eq{geo},
\begin{equation}\label{coshidentity}
 2\cosh(\pi\delta)=\mathrm{e}^{\pi\lambda_0}\mathrm{e}^{-\pi\lambda_\infty}
                  +\mathrm{e}^{-\pi\lambda_0}\mathrm{e}^{\pi\lambda_\infty}.
\end{equation}
The correlated test is therefore a sum of three product tests. A multilinear identity valid on every such product extends to their sum. The cancellations concern the sum, with no requirement that a single fixed outgoing packet annihilate a continuum of incident weights.

The exponential factors preserve the compact Mellin tests in \Eq{smearing}. For incident packets with every positive energy moment finite we may instead use Gaussians. With $c>0$, $s$ real and $u=\log(\omega/\omega_*)$, the integral in \Eq{freewave} becomes
\begin{equation}
 \int_{\R}\dd\lambda\,\mathrm e^{-c\lambda^2+s\lambda+\mathrm i\lambda u}
 =\sqrt{\frac{\pi}{c}}\,\mathrm e^{(s+\mathrm i u)^2/(4c)} .
\end{equation}
Its modulus decays as a Gaussian in $u$ even after the shifts of $s$ in \Eq{coshidentity}. Compact Mellin support alone would not give this estimate. Multiplying the outgoing wavefunction by a smooth compact mass profile preserves all energy bounds. Real analyticity in Theorem~\ref{invisiblesupp} concerns the worldvelocity at fixed mass.

\subsection{Growth of the residues and reconstruction on compact probes}\label{compact}

How much of the outgoing packet does a residue measure? Let $d$ be the distance of $(y,Z)$ from the incident geodesic. Minimising $(y^2+y'^2+|Z|^2)/(2yy')$ over $y'>0$ gives
\begin{equation}
 W=\cosh^2 d=1+|Z|^2/y^2,\qquad X=2W-1=\cosh(2d).
\end{equation}
Put $\nu=\mathrm i\delta$. In polar coordinates $Z=|Z|\mathrm e^{\mathrm i\phi}$ the volume element is $\dd V=\dd y\,\dd X\,\dd\phi/(4y)$. For $\psi\in\mathscr E(H^3)$ define
\begin{equation}\label{endpointdensity}
 b_\delta(X)=\frac14\int_0^\infty\frac{\dd y}{y}\,y^{-\nu}
 \int_0^{2\pi}\dd\phi\,\overline{\psi(y,y\sqrt{W-1}\,\mathrm e^{\mathrm i\phi})},
 \qquad b_\delta(1)=\frac\pi2 T_\delta[\psi].
\end{equation}
This average may be complex. It is smooth up to $X=1$ since the angular average is smooth and even in $\sqrt{W-1}$. In the variable $\log W$ it and all its derivatives decrease faster than any exponential. Indeed
$\cosh r=\sqrt W\cosh(\log y+\tfrac12\log W)$.
For $W\ge2$, differentiation in $\log W$ costs at most powers of $\mathrm e^r$ in the seminorms of \Eq{probe}. On $1\le W\le2$ differentiate first in $\sqrt{W-1}$ and use Taylor's formula under the integral. In both cases the bounds left after differentiation are integrable in $\log y$.

Put $a=(\Delta-\nu)/2$, $c=(\Delta+\nu)/2$. The plane integral in \Eq{block} is
\begin{equation}\label{hypergeometric}
 \int_{\C}\dd^2z\,|z|^{2a-2}
 \left(\frac y{y^2+|Z-z|^2}\right)^\Delta
 =\pi y^{-\nu}B(a,c)\,{}_2F_1(1-a,c;1;1-W).
\end{equation}
Indeed, combine $|z|^{2(1-a)}$ and $(y^2+|Z-z|^2)^{a+c}$ in the denominator with Feynman weight $t^{-a}(1-t)^{a+c-1}$. Translation by $(1-t)Z$ and radial integration leave the factor $[(1-t)(y^2+t|Z|^2)]^{-c}$. Euler's integral gives \Eq{hypergeometric} for $0<\operatorname{Re}\Delta<2$. Lemma~\ref{meroblock} justifies continuation after pairing with $\psi$.

Write $n_k=2k+1$, $s_k^\pm=n_k\pm\nu$. For $\delta\ne0$ let $r_k^\pm$ denote the residues of $\langle\psi,\cI_\delta(\Delta)\rangle$ at $\Delta=1+s_k^\pm$. At these poles the product of $(\Delta-1)^2 B(a,c)$ and \Eq{betaresidue} reduces by the gamma recurrence to $-2s_k^\pm$. At $\Delta=1+s_k^+$ we have $1-a=-k$ and the series terminates. At $\Delta=1+s_k^-$ Euler's transformation supplies $W^{-\nu}$ and replaces the upper parameters by $a,1-c$ with $1-c=-k$. In terms of Jacobi polynomials~\cite[Eq.~(18.5.7)]{DLMF},
\begin{equation}\label{iv:jac}
 \begin{aligned}
 r_k^+&=-2\pi s_k^+\int_1^\infty\dd X\,b_\delta(X)P_k^{(0,\nu)}(X),\\
 r_k^-&=-2\pi s_k^-\int_1^\infty\dd X\,b_\delta(X)W^{-\nu}P_k^{(0,-\nu)}(X).
 \end{aligned}
\end{equation}
Let $R_k=r_k^++r_k^-$ for $\delta\ne0$. At coincidence, \Eq{coincidentresidue} gives the single residue
\begin{equation}\label{legmoments}
 R_k=-4\pi n_k\int_1^\infty\dd X\,b_0(X)P_k(X)\qquad(\delta=0).
\end{equation}
This is the limit of the sum. No derivative in the conformal dimension occurs.

\emph{A common integral for the two residues.}---To test whether the two terms of \Eq{iv:jac} cancel we express both as moments of the same function. For $X>1$ put
\begin{equation}
 D=(1-2Xz+z^2)^{1/2},\qquad D(0)=1,\qquad A=(1+z+D)/2 .
\end{equation}
The generating function of $P_k^{(0,\nu)}(X)$ is $A^{-\nu}/D$ near $z=0$~\cite[Eq.~(18.12.1)]{DLMF}. The identity extends from $|X|\le1$ coefficient by coefficient since each coefficient is a polynomial in $X$. Cut the plane along $[\mathrm e^{-2d},\mathrm e^{2d}]$. On this sheet $D\sim-z$ and $A\to W$ at infinity. Since $A(1+z-D)/2=zW$ and $A(0)=1$, $A$ has no zeros. Its winding number round the cut is zero by the limit at infinity, so the logarithm fixed at zero is single-valued.

Deform the coefficient contour to the two lips of the cut. The large circle gives zero even for $k=0$ and the endpoint singularities are integrable. On the upper lip put $z=\mathrm e^{-2t}$. Then
\begin{equation}
 D=-2\mathrm i\sqrt z\sqrt{W-\cosh^2t},\qquad
 A=\sqrt{zW}\,\mathrm e^{-\mathrm i\theta},\qquad
 \theta=\arccos\frac{\cosh t}{\sqrt W}.
\end{equation}
On the lower lip the signs of the imaginary parts reverse. The jump gives
\begin{equation}\label{iv:mehler}
 P_k^{(0,\nu)}(X)=\frac{W^{-\nu/2}}\pi
 \int_{-d}^d\dd t\,\frac{\mathrm e^{s_k^+t}\cosh(\delta\theta)}{\sqrt{W-\cosh^2t}}.
\end{equation}
Replacing $\nu$ by $-\nu$ and multiplying by $W^{-\nu}$ leaves the prefactor unchanged. Thus both residues probe
\begin{equation}\label{iv:G}
 \mathcal G_\delta(t)=\frac1\pi\int_{\cosh(2t)}^\infty\dd X\,
 b_\delta(X)W^{-\nu/2}\,\frac{\cosh(\delta\theta)}{\sqrt{W-\cosh^2t}}.
\end{equation}
The substitution $\sinh t=\sqrt{W-1}\sin u$ bounds the integral of $1/\sqrt{W-\cosh^2t}$ over $[-d,d]$ by $\pi$. Since $|t|\le d\le r$, the changes of order are absolutely convergent.

\emph{Recovering the geodesic trace.}---We must check that averaging in \Eq{iv:G} preserves the value of $b_\delta$ at $X=1$. For $t\ge0$ set
\begin{equation}
 x=\log\cosh^2t,\qquad g(x)=\mathcal G_\delta(t),\qquad
 B_0(x)=\mathrm e^{(1-\nu)x/2}b_\delta(2\mathrm e^x-1).
\end{equation}
Changing variables to $W=\mathrm e^{x+u}$ gives
\begin{equation}\label{iv:K}
 g(x)=\frac2\pi\int_0^\infty\dd u\,K(u)B_0(x+u),\qquad
 K(u)=\frac{\cosh(\delta\arccos\mathrm e^{-u/2})}{\sqrt{1-\mathrm e^{-u}}}.
\end{equation}
The singularity at $u=0$ is integrable. Differentiation on $B_0$ shows that $\mathcal G_\delta$ is smooth and even, and that all its derivatives decrease faster than any exponential.

We seek a second kernel whose convolution with $K$ is constant. Put
\begin{equation}
 J(u)=\frac{\cos(\delta\operatorname{arcosh}\mathrm e^{u/2})}{\sqrt{\mathrm e^u-1}}.
\end{equation}
For $\rho>0$ the one-sided Laplace transforms are
\begin{align}
 \widetilde K(\rho)&=2\int_0^{\pi/2}\dd\theta\,\cos^{2\rho-1}\theta\cosh(\delta\theta)
 =\frac{\pi\Gamma(2\rho)}{2^{2\rho-1}|\Gamma(\rho+\tfrac12+\tfrac{\nu}{2})|^2},\\
 \widetilde J(\rho)&=2\int_0^\infty\dd t\,\frac{\cos(\delta t)}{\cosh^{2\rho+1}t}
 =\frac{2^{2\rho}|\Gamma(\rho+\tfrac12+\tfrac{\nu}{2})|^2}{\Gamma(2\rho+1)} .
\end{align}
The first integral is Euler's cosine integral~\cite[Eq.~(5.12.5)]{DLMF}. For the second extend to the line and substitute $\mathrm e^{2t}$. The product is $\pi/\rho$, whence $J*K=\pi$ on the positive half-line by uniqueness of the Laplace transform. Both kernels are $O(u^{-1/2})$ at zero and bounded at infinity. The decay of $B_0$ and its derivatives therefore permits the interchange of integrations and differentiation in
\begin{equation}\label{iv:inv}
 \int_0^\infty\dd u\,J(u)g(x+u)=2\int_x^\infty\dd v\,B_0(v).
\end{equation}
In particular, differentiating at $x=0$, putting $u=\log\cosh^2t$ and using \Eq{endpointdensity} gives
\begin{equation}\label{iv:trace}
 T_\delta[\psi]=-\frac1\pi\int_0^\infty\dd t\,
 \frac{\cos(\delta t)}{\sinh t}\,\mathcal G_\delta'(t).
\end{equation}
Evenness removes the apparent singularity at the origin. Equations~(\ref{iv:G}) and~(\ref{iv:inv}) also show that $b_\delta$ vanishes for $X>\cosh(2d_*)$ precisely when $\mathcal G_\delta$ vanishes for $t>d_*$, for any $d_*\ge0$.

Define the entire function
\begin{equation}\label{iv:U}
 U(s)=-\int_{\R}\dd t\,\mathrm e^{st}\mathcal G_\delta'(t)
 =s\int_{\R}\dd t\,\mathrm e^{st}\mathcal G_\delta(t).
\end{equation}
Equations~(\ref{iv:jac}) and~(\ref{iv:mehler}) give $r_k^\pm=-2\pi U(s_k^\pm)$ for $\delta\ne0$. Including coincidence we have
\begin{equation}\label{iv:R}
 R_k=-2\pi\big[U(n_k+\nu)+U(n_k-\nu)\big]
 =4\pi\int_{\R}\dd t\,\mathrm e^{n_kt}\cos(\delta t)\mathcal G_\delta'(t).
\end{equation}

\begin{theorem}[Exact growth of the residues]\label{compactsupp}
Fix $M>0$, distinct incident directions and real incident Mellin parameters. Suppose $b_\delta$ is nonzero and compactly supported. Put $R=\sup\supp b_\delta$ and $d_*=\tfrac12\operatorname{arcosh} R$. For $\delta\ne0$,
\begin{equation}\label{growth}
 \limsup_{k\to\infty}|r_k^+|^{1/k}
 =\limsup_{k\to\infty}|r_k^-|^{1/k}
 =\limsup_{k\to\infty}|R_k|^{1/k}
 =\mathrm e^{2d_*}=R+\sqrt{R^2-1}>1 .
\end{equation}
At coincidence the assertion for $R_k$ remains true. The hypotheses hold for every compact smooth packet with $T_\delta[\psi]\ne0$.
\end{theorem}
\begin{proof}
Continuity gives $R>1$. The right endpoint of the support of $\mathcal G_\delta$ equals $d_*$ by \Eq{iv:inv}. Differentiation cannot reduce it since a constant tail would be zero. For the two individual sequences and their sum push forward respectively
\begin{equation}
 -\mathrm e^t\mathcal G_\delta'(t)\mathrm e^{\pm\nu t}\dd t,\qquad
 -2\mathrm e^t\mathcal G_\delta'(t)\cos(\delta t)\dd t
\end{equation}
under $x=\mathrm e^{2t}$. The residues divided by $-2\pi$ are the moments of these complex measures. Each upper endpoint is $\mathrm e^{2d_*}$. Even if $\cos(\delta d_*)=0$, its isolated zeros cannot annihilate a nonzero continuous density on a whole interval.

For a nonzero finite complex measure $\mu$ on a compact positive interval let $L=\sup\supp\mu$. Its moments $m_k$ satisfy $\limsup|m_k|^{1/k}\le L$. A strictly smaller value would extend $\sum_{k\ge0}m_k z^{-k-1}$ holomorphically to $|z|>L-\epsilon$ for some $\epsilon>0$. Above and below the real axis in this region the series agrees with the Cauchy transform $\int\dd\mu(x)/(z-x)$ by continuation from $|z|>L$. Its lower minus upper boundary value is $2\pi\mathrm i\mu$ as a distribution, by the Poisson approximate identity. Holomorphic extension across $L$ would force $\mu$ to vanish in a neighbourhood of $L$, a contradiction.
\end{proof}
It is the support of the average in \Eq{endpointdensity} that determines the rate. Cancellations may reduce $d_*$ below the greatest distance reached by the packet. Even after pairing the two residues at each level the ordinary series cannot converge weakly in $\mathcal D'(H^3)$.

\emph{Smearing the incident data.}---Could integration over the external labels restore convergence? Take smooth compact tests in the two Mellin parameters and in two disjoint closed angular caps as in \Sec{smear}. We may work at fixed $M>0$ or smear in a compact mass band in $M>0$. Take the outgoing probes smooth with common compact support in $H^3$.

For each pair of directions choose a Lorentz frame taking $q_1/h,q_2/h$ to $(1,\pm\vec e_3)$. Their scalar product is two. Their half sum and half difference form an orthonormal timelike and spacelike pair, which we can complete to a frame smoothly on each of finitely many patches. In this frame $v(t)$ of \Sec{smear} has coordinates $(y,Z)=(\mathrm e^t,0)$. The angular integral in the spherical resolution is unchanged. Indeed, the product of the two kernels is homogeneous of degree $-2$ in the integration null vector, so rescaling its time component to one cancels the solid-angle Jacobian. The equality holds in the common strip $0<\operatorname{Re}\Delta<2$ and hence by continuation at the level of residues. Since $h$ is bounded away from zero, the transformed probes still have uniformly compact support.

Denote the external labels by $\xi$ and include in $w(\xi)$ the tests, the partition of unity, the Jacobian of \Sec{smear} and the common external factors omitted in \Eq{geo}. These factors are independent of $k$. Since the poles move with $\delta$, we take residues at fixed labels \emph{before} smearing. Equations~(\ref{endpointdensity}) and~(\ref{iv:K}) bound the derivatives of the transformed profiles uniformly on the compact parameter sets. Hence
\begin{equation}
 F(t)=\int\dd\xi\,w(\xi)\cos(\delta(\xi)t)\mathcal G_{\delta(\xi),\xi}'(t)
\end{equation}
is smooth, odd and compactly supported. By Eqs.~(\ref{iv:trace}) and~(\ref{iv:R}) the smeared overlap and paired residues are
\begin{equation}
 T_w=-\frac1\pi\int_0^\infty\dd t\,\frac{F(t)}{\sinh t},\qquad
 R_{k,w}=4\pi\int_{\R}\dd t\,\mathrm e^{n_kt}F(t).
\end{equation}
If $T_w\ne0$, then $F\ne0$ and the same moment argument gives
$\limsup_k |R_{k,w}|^{1/k}=\exp(2\sup\supp F)>1$.
Such product tests exist. At equal incident weights choose a nonnegative compact smooth probe positive at a point of the geodesic. Its overlap is positive. After fixing the common phase we can localise each test near these data by continuity.

\begin{proposition}[Reconstruction on compact probes]\label{legrecover}
A single sequence of finite linear combinations of the $R_k$ recovers $T_\delta[\psi]$ whenever $b_\delta$ is compactly supported. The coefficients require neither a support bound nor knowledge of $\delta$.
\end{proposition}
\begin{proof}
Put $u=\sinh^2t$. The functions
\begin{equation}
 L_k(u)=2\sinh t\,\sinh((2k+1)t)=\cosh((2k+2)t)-\cosh(2kt)
\end{equation}
are polynomials in $\cosh(2t)=1+2u$ of degree $k+1$ and vanish at $u=0$. Hence $L_0,\ldots,L_{N-1}$ span $u,\ldots,u^N$. Write
\begin{equation}
 Q_N(u)=1-(1-u/\sqrt N)^N=\sum_{k=0}^{N-1}a_{Nk}L_k(u).
\end{equation}
By oddness of $\mathcal G_\delta'$ in \Eq{iv:R},
\begin{equation}
 -\frac1{4\pi^2}\sum_{k=0}^{N-1}a_{Nk}R_k
 =-\frac1\pi\int_0^\infty\dd t\,Q_N(\sinh^2t)
 \frac{\cos(\delta t)}{\sinh t}\mathcal G_\delta'(t).
\end{equation}
On every fixed compact interval in $u\ge0$ the polynomials eventually lie in $[0,1]$ and tend to one for $u>0$. The integrand of \Eq{iv:trace} is bounded at zero and compactly supported. Dominated convergence gives
\begin{equation}\label{legreconstruction}
 T_\delta[\psi]=-\frac1{4\pi^2}\lim_{N\to\infty}\sum_{k=0}^{N-1}a_{Nk}R_k .
\end{equation}
The same argument applies to the smeared overlap with $F$ in place of $\cos(\delta t)\mathcal G_\delta'(t)$.
\end{proof}

\subsection{How rapidly must the packet decrease in energy?}\label{reconstruct}

At fixed invariant mass $M>0$, the energy $H=M\cosh r$ bounds $M\cosh d=M\sqrt W$ from above. We can therefore control the transverse moments of the packet by restricting its high-energy tail. Keep the incident directions $0,\infty$ and the real difference of the incident Mellin parameters $\delta$ fixed. Let $\Omega$ be finite, continuous, nonnegative and nondecreasing on $[1,\infty)$, with $u\mapsto\Omega(\mathrm e^u)$ convex for all sufficiently large $u$. Consider the class
\begin{equation}
 \psi\in\mathscr E(H^3),\qquad
 \|\mathrm e^{c\Omega(H/M)}\psi\|_2<\infty
 \quad\text{for some }c>0 .
 \label{iv:weight}
\end{equation}

\begin{theorem}[Reconstruction from the integrated residues]\label{exprecover}
Take $m=1$ for the single sequence at coincidence, for either sequence alone at unequal dimensions or for the sums $R_k$. Take $m=2$ if $\delta\ne0$ and both sequences are retained separately. The chosen data determine $T_\delta$ throughout the class~(\ref{iv:weight}) if and only if
\begin{equation}
 I_m(\Omega)=\int_1^\infty\frac{\dd x}{x^{1+1/m}}\,\Omega(x)=\infty .
 \label{iv:crit}
\end{equation}
One may discard any set of entries for which $\sum_{\text{discarded}}(1+k)^{-1}<\infty$. If the integral diverges the remaining data determine $b_\delta$ itself. If it converges there is a real analytic packet satisfying~(\ref{iv:weight}) for every $c>0$, with all the chosen data zero and $T_\delta>0$.
\end{theorem}

For $\Omega(x)=x^\alpha$ the least admissible power is $1/m$. For $\Omega(x)=x^{1/m}/\log^p(\mathrm e+x)$, modified if necessary on a bounded interval, reconstruction holds precisely for $p\le1$. Thus at unequal dimensions the improvement in the power from $1$ to $1/2$ is lost if the two residues are added at each level.

\begin{proof}
\emph{Sufficiency.} Suppose $I_m=\infty$. By subtraction it suffices to consider vanishing data. For individual data put $V=U$, and take $L=\{\nu\}$, $\{-\nu\}$ or $\{\nu,-\nu\}$ as appropriate. For sums, including coincidence, put $V(s)=U(s+\nu)+U(s-\nu)$ and $L=\{0\}$. Thus $m=|L|$. The sample points are $s_j=2k+1+\alpha$ with $\alpha\in L$. By Eqs.~(\ref{iv:U}) and~(\ref{iv:R}) the retained data vanish precisely when $V(s_j)=0$ at the retained points.

Since $\sqrt W\le H/M$, H\"older's inequality gives
\begin{equation}
 \int_1^\infty\dd X\, |b_\delta(X)|\mathrm e^{c\Omega(\sqrt W)/2}
 \le \|\mathrm e^{c\Omega(H/M)}\psi\|_2^{1/2}
       \left(\int\dd V\,|\psi|^{2/3}\right)^{3/4}<\infty .
\end{equation}
Extend $\Omega$ constantly below one. For $u\ge0$ set $\Phi(u)=\tfrac c2\Omega(\mathrm e^u/2)$, replacing it by a nondecreasing convex function agreeing on a tail, for instance by a constant extension from the tail. Its slope is unbounded, since linear growth would give $I_m<\infty$. For $\sigma=\operatorname{Re}s\ge0$, Eqs.~(\ref{iv:G}) and~(\ref{iv:U}) and $\mathrm e^{|t|}/2\le\sqrt W$ give
\begin{equation}
 |V(s)|\le C(1+|s|)\mathrm e^{\Phi^*(\sigma)},\qquad
 \Phi^*(\sigma)=\sup_{u\ge0}\{\sigma u-\Phi(u)\}.
 \label{iv:bound}
\end{equation}

Let $\mathcal B$ be the right half-plane Blaschke product with zeros at the discarded points, or $1$ if there are none. The summability condition is precisely convergence of $\sum\operatorname{Re}s_j/(1+|s_j|^2)$ over those points. Indeed the factors $(1-s/s_j)/(1+s/\overline{s_j})$ converge in product locally across the imaginary axis, and $|\mathcal B|\le1$ on the right. To divide out the prescribed zeros put
\begin{equation}
 D_m(s)=\prod_{\alpha\in L}\cos\frac{\pi(s-\alpha)}2,\qquad
 h(w)=\int_{\mathrm i\R}\frac{\dd s}{2\pi\mathrm i}\,
 \frac{\mathrm e^{-sw}\mathcal B(s)V(s)}{(1+s)^4D_m(s)} .
 \label{iv:strip}
\end{equation}
On $\operatorname{Re}s=2N$ each cosine has modulus $\cosh(\pi\operatorname{Im}(s-\alpha)/2)$. Hence $h$ is bounded and holomorphic on $|\operatorname{Im}w|<m\pi/2$, continuous up to both edges. Every pole on the right is removable, since either $V$ or $\mathcal B$ vanishes there. Shift to $2N$, $N\ge0$. Horizontal integrals vanish by \Eq{iv:bound} and the same exponential bound at large $|\operatorname{Im}s|$. For $w=u+\mathrm i v$ on the closed strip,
\begin{equation}
 |h(w)|\le C\mathrm e^{\Phi^*(2N)-2Nu}.
\end{equation}
Round a supporting slope at large $u$ down to $2N$. The rounding error is at most two. Monotonicity of $\Phi^*$ gives $\log|h(w)|\le C+2u-\Phi(u)$.

For a nonzero bounded analytic function the negative part of the boundary logarithm is integrable against harmonic measure. This follows by mapping a nonzero interior value to the disc centre and applying Jensen's formula and Fatou's lemma. Under $\mathrm e^{w/m}$ the strip maps to the right half-plane, so the boundary weight at $+\infty$ is comparable to $\mathrm e^{-u/m}\dd u$. But $\int^\infty\dd u\,\mathrm e^{-u/m}\Phi(u)=\infty$ by \Eq{iv:crit}, whilst the error $C+2u$ is integrable with this weight. Thus $h=0$. Fourier uniqueness gives $V=0$, then $\mathcal G_\delta'=0$ (for sums, $\cos(\delta t)\mathcal G_\delta'=0$ and $\mathcal G_\delta'$ is continuous). Decay and \Eq{iv:inv} give $b_\delta=0$.

\emph{Necessity for $m=1$.} Suppose $I_1<\infty$. We construct counterexamples in the class~(\ref{iv:weight}) for \emph{every} $c>0$. A single power-law example would leave the logarithmic endpoints undecided. Set $a=\pi/2$, $\Lambda(z)=\mathrm e^z/(1+\mathrm e^z)$ and
\begin{equation}
 f(z)=\exp\!\left[-\sum_{n\ge1} c_n\{\Lambda(z-n)+\Lambda(-z-n)\}\right],\quad
 c_n=4\ell_n\big[(n+1)^2+\Omega(\mathrm e^{n+1})\big].
 \label{iv:fast}
\end{equation}
Choose $\ell_n\uparrow\infty$ so slowly that $\sum c_n\mathrm e^{-n}<\infty$. This is possible by integration over successive exponential intervals, then taking $\ell_n=j$ on blocks on which the tails without $\ell_n$ are at most $2^{-j}$. The even function $f$ is holomorphic for $|\operatorname{Im}z|<\pi$. On $|\operatorname{Im}z|\le a$, $\operatorname{Re} \Lambda\ge0$ and it is at least $1/2$ for $\operatorname{Re}z\ge0$. The term $n=\lfloor|\operatorname{Re}z|\rfloor$ alone bounds $f$ by $\exp(-c_n/2)$ at large real part. Derivatives of the exponent cost $O_j(\mathrm e^{|\operatorname{Re}z|})$ by summability. Moreover $\mathrm i f'(\mathrm i a)>0$ since $\operatorname{Im}\Lambda'(-n+\mathrm i a)=\rho(1-\rho^2)/(1+\rho^2)^2$ for $\rho=\mathrm e^{-n}$.

For an even $\phi$ holomorphic in a neighbourhood of the closed strip, real on the real axis and with the same rapid decay there as $f$ together with its derivatives, put
\begin{equation}
 b_\phi(r)=-\frac{\phi'(r+\mathrm i a)+\phi'(r-\mathrm i a)}{4\pi\sinh r}.
 \label{iv:radial}
\end{equation}
Oddness of the numerator removes the singularity at rest. The resulting even analytic function of $r$ is analytic in $r^2$ at zero. The decay just proved and $\cosh r\le\mathrm e^r$ give~(\ref{iv:weight}) for every $c>0$. With $\widehat\phi(\lambda)=\int_\R\dd r\,\mathrm e^{-\mathrm i\lambda r}\phi(r)$, shifting the Fourier integrals to the real line gives the spherical transform
\begin{equation}
 A(\lambda)=4\pi\int_0^\infty\dd r\,\sinh r\,b_\phi(r)\frac{\sin(\lambda r)}\lambda
 =\cosh(a\lambda)\widehat\phi(\lambda).
\end{equation} All boundary restrictions are Schwartz. Hence $A(-\mathrm i n_k)=0$ and
\begin{equation}
 T_0[b_\phi]=\frac1{2\pi}\int_0^\infty\dd\lambda\,
 \lambda\sinh(a\lambda)\widehat\phi(\lambda)=\frac{\mathrm i}2\phi'(\mathrm i a).
\end{equation}
Here we used Eqs.~(\ref{radialpacket}) and~(\ref{sineintegral}) and Fourier inversion on the edges of the strip.

Taking $\phi=f$ settles coincidence. Indeed $A(-\mathrm i n_k)=0$ makes every Legendre moment vanish by Eqs.~(\ref{beforechoice}) and~(\ref{legmoments}). Thus the integral against every polynomial in $X$ vanishes. For one separate family take $\psi=y^{-\nu}b_f$ for $+$ or $\psi=(yW)^{-\nu}b_f$ for $-$. These phases preserve~(\ref{iv:weight}) since their derivatives grow at most exponentially in $r$ at each order. After complex conjugation they cancel respectively $y^{-\nu}$ and $y^{-\nu}W^{-\nu}$ in Eqs.~(\ref{endpointdensity}) and~(\ref{iv:jac}). This leaves just the Jacobi polynomial in each integral. On the geodesic $W=1$. Thus the chosen sequence vanishes and $T_\delta=T_0[b_f]>0$.

\emph{Sums at unequal dimensions.} Use instead the real radial packet
\begin{equation}
 \psi(r)=-\frac{\sum_{\pm}\cos(\delta(r\pm2\mathrm i a)) f'(r\pm\mathrm i a)}{4\pi\sinh r}.
\end{equation}
Then $\cos(\delta r)\psi=b_\phi$ with $\phi'(z)=\cos(\delta(z-\mathrm i a))\cos(\delta(z+\mathrm i a))f'(z)$, choosing the even primitive vanishing at infinity. Oddness of the derivative and strip decay give the same limit at both ends. For a radial packet $r_k^\pm=-2\pi s_k^\pm A(-\mathrm i s_k^\pm)$ by \Eq{beforechoice} with $A$ now the spherical transform of $\psi$. Since $s A(-\mathrm i s)=4\pi\int_0^\infty\dd r\,\sinh r\,\psi(r)\sinh(sr)$, adding gives precisely the coincident residue of $\cos(\delta r)\psi$, by the addition formula for $\sinh$. Thus $R_k=0$ yet $T_\delta=\mathrm i\cosh(\pi\delta)f'(\mathrm i a)/2>0$. No division at a zero of the cosine was used. In particular, if $I_1<\infty$ and $I_2=\infty$, the two individual sequences cannot both vanish on this packet. The cancellation in their sum is genuine.

\emph{Necessity for $m=2$.} For $I_2<\infty$ the packet constructed in \Sec{iv:fixed} annihilates both families for every real $\delta$ at once and has strictly positive overlap. The construction uses only the convergence of $I_2$ and is independent of the uniqueness argument.
\end{proof}

The integral in \Eq{iv:crit} has an antecedent in the completeness problem for complex exponentials. For the exponents $s_j$ above, with multiplicity one, the counting sum in Theorem~1 of Deng~\cite{Deng} is
\begin{equation}
 2\sum_{|s_j|\le R}\frac{\operatorname{Re}s_j}{|s_j|^2}
 =m\log R+O(1).
\end{equation}
The allowed deletions change it by a bounded amount. When $\Omega(\mathrm e^u)$ grows faster than linearly in $u$, take the comparison function $\sqrt{1+R}$ and a positive multiple of $\Omega(\mathrm e^u)$ extended convexly by a constant to the left of a sufficiently large $u$. By monotonicity the integral in Deng's criterion has the same convergence as $\int^\infty\dd R\,\Omega(R^m)/R^2$, hence as $I_m$. For our application one must also show that incompleteness can be realised by an outgoing packet with nonzero overlap, and account for the factor $\cos(\delta t)$ when the residues are added.

\begin{proposition}[Growth of the retained residues]\label{iv:rateextended}
In Theorem~\ref{exprecover} suppose $I_m=\infty$. Let $a_k$ be the largest modulus amongst the retained residues at level $k$ (the modulus of $R_k$ for sums), with $a_k=0$ at empty levels. For $b_\delta\ne0$ we have
\begin{equation}
 \limsup_{k\to\infty} a_k^{1/k}=\exp(2d_*),\qquad
 d_*=\tfrac12\operatorname{arcosh}(\sup\supp b_\delta),
 \label{iv:extended}
\end{equation}
allowing $+\infty$. For two separate sequences this statement concerns their maximum. For a conclusion about one sequence alone we require $I_1=\infty$.
\end{proposition}

\begin{proof}
For finite $d_*$, \Eq{iv:U} gives the upper bound since $\supp\mathcal G_\delta\subset[-d_*,d_*]$. Conversely suppose $|V(s_j)|\le C\mathrm e^{c_0\operatorname{Re}s_j}$ on retained points for some $c_0>0$. We show $d_*\le c_0$. With $V$, $\mathcal B$ and $h$ as in \Eq{iv:strip}, form the series over retained points
\begin{equation}
 P(w)=\sum_j\frac{\mathrm e^{-s_jw}\mathcal B(s_j)V(s_j)}{(1+s_j)^4D_m'(s_j)}.
\end{equation}
The derivatives at the simple zeros have a positive lower bound for fixed distinct shifts. For any $U_0>c_0$ the series is bounded on $\operatorname{Re}w\ge U_0$ in the closed strip. Shifting the upward contour to $2N$ gives $h+P$ as the shifted integral plus the tail with $\operatorname{Re}s_j>2N$. Thus, uniformly up to the edges for $u\ge U_0$,
\begin{equation}
 |h+P|\le C\big[\mathrm e^{\Phi^*(2N)-2Nu}+\mathrm e^{-2N(u-c_0)}\big].
\end{equation}
Optimise at $u-c_0$ as before, using $\Phi^*(2N)\ge-\Phi(0)$. Since translation by $c_0$ preserves divergence of the weighted logarithmic integral, the same argument gives $h=-P$ on this half-strip. Indeed $\zeta-\zeta^{-1}$ with $\zeta=\exp((w-U_0)/m)$ maps it conformally to the right half-plane with the same asymptotic harmonic weight.

Write $D_m(s)=\sum_\ell c_\ell\mathrm e^{\mathrm i\pi\ell s/2}$, $|\ell|\le m$. For $u>U_0$ the sum $\sum_\ell c_\ell h(u-\mathrm i\pi\ell/2)$ annihilates $-P$ term by term since $D_m(s_j)=0$. By \Eq{iv:strip} the transform
\begin{equation}
 \int_{\mathrm i\R}\frac{\dd s}{2\pi\mathrm i}\,\mathrm e^{-su}H_0(s),
 \qquad H_0(s)=\frac{\mathcal B(s)V(s)}{(1+s)^4},
\end{equation}
therefore vanishes for $u>U_0$.

We must still remove the Blaschke factor. Set $H_1(s)=\mathrm e^{-U_0s}H_0(s)$. By \Eq{iv:bound} a finite contour shift gives, for $\sigma>0$,
\begin{equation}
 \int_{\R}\frac{\dd\tau}{2\pi}\,\mathrm e^{-\mathrm i\tau t}H_1(\sigma+\mathrm i\tau)
 =\mathrm e^{\sigma t}\int_{\R}\frac{\dd\tau}{2\pi}\,\mathrm e^{-\mathrm i\tau t}H_1(\mathrm i\tau).
\end{equation}
The last integral vanishes for $t>0$. On its support $t\le0$, the multiplier $\mathrm e^{\sigma t}$ equals $\mathrm e^{-\sigma|t|}$. Thus convolution with the Poisson kernel bounds $H_1$ by its boundary supremum. Divide out finitely many Blaschke factors at a time. The Schwarz lemma preserves this bound, and local convergence removes them all. Hence $\mathrm e^{-U_0s}V(s)/(1+s)^4$ is bounded on the right.

Invert $V(s)/(1+s)^6$ and shift to $\sigma\to\infty$. The inverse vanishes for $t>U_0$. Applying $(1-\partial_t)^6$ preserves this support, so $\mathcal G_\delta'$ vanishes there, also for sums by continuity. Let $U_0\downarrow c_0$. Decay of $\mathcal G_\delta$ and \Eq{iv:inv} give $d_*\le c_0$. If the left side of \Eq{iv:extended} were less than $\exp(2d_*)$, we could choose $0<c_0<d_*$ with $\limsup a_k^{1/k}<\mathrm e^{2c_0}$. Since $\operatorname{Re}s_j=2k+1$ this would give the supposed bound on $V(s_j)$, a contradiction.
\end{proof}

Does uniqueness supply a way of calculating the amplitude from finitely many residues at a time? We may even dispense with an increasing number of the lowest poles.

\begin{proposition}[Reconstruction from the tail]\label{iv:tail}
Under the hypotheses of Theorem~\ref{exprecover} with $I_m=\infty$ there are finite linear combinations of the retained data converging to $T_\delta$ for every packet in~(\ref{iv:weight}). At step $j$ only levels $k\ge j$ are needed. The coefficients are independent of the packet and of $c$.
\end{proposition}
\begin{proof}
Write $\omega(X)=\Omega(\sqrt W)$. First $b_\delta\in L^2(\mathrm e^{a\omega}\dd X)$ for some $a>0$. In \Eq{endpointdensity} apply Cauchy--Schwarz in $\phi,\log y$ with the integrable factor $(\cosh r)^{-2}$. Its integral is uniformly bounded in $W$. Indeed $\cosh r=\sqrt W\cosh(\log y+\tfrac12\log W)$. It remains to integrate $(\cosh r)^2|\psi|^2\mathrm e^{a\omega}$ in $\dd V$, finite for $a=c$ by Cauchy--Schwarz using \Eq{iv:weight} and $(\cosh r)^2\psi\in L^2$ by \Eq{probe}.

\emph{Density of the residue kernels.}
For any $\epsilon>0$, put $\mathcal H_\epsilon=L^2(\mathrm e^{-\epsilon\omega}\dd X)$. Each kernel multiplying $b_\delta$ in the indicated residue belongs to $\mathcal H_\epsilon$, by superlinear growth in $\log X$. Suppose a continuous linear functional annihilates their retained span. It acts by integration against $b_*\in L^2(\mathrm e^{\epsilon\omega}\dd X)$. Then $\int\dd X\,|b_*|\mathrm e^{\epsilon\omega/4}<\infty$ by Cauchy--Schwarz. \Eq{iv:G} defines an even $L^1$ function with all exponential moments for this density. The argument from \Eq{iv:bound} through $V=0$ uses only this integrability, with $U(s)$ defined by the second integral in \Eq{iv:U}. Fourier uniqueness now applies to $\mathcal G_\delta'$ as a distribution. For a single sequence or both separately it vanishes, and decay gives $\mathcal G_\delta=0$.

For sums one must exclude a possible step of $\mathcal G_\delta$ at a zero of $\cos(\delta t)$. The distributional identity $\cos(\delta t)\mathcal G_\delta'=0$ makes $\mathcal G_\delta$ constant between consecutive zeros. Suppose $g$ jumps by $A$ at $x_*>0$ in the variable $x=\log\cosh^2t$. Here $B_0$ is integrable and locally square integrable. Since $|J|*|K|$ is bounded, \Eq{iv:inv} still holds almost everywhere by absolute integration. The derivative of the left side for $x<x_*$ near $x_*$ contains $A J(x_*-x)$ plus a bounded function. Indeed, split off the local step and constant, and differentiate the remaining kernel away from $u=0$, where it and its derivative decay at infinity. The right side has locally square integrable derivative. Since $J(u)\sim u^{-1/2}$, we must have $A=0$. There is no zero of the cosine at the origin. Again $\mathcal G_\delta=0$ and \Eq{iv:inv} gives $b_*=0$. This proves density by duality, even after every further finite deletion.

\emph{A choice of coefficients.}
Choose a nonnegative smooth bump of unit integral supported on $[1,1+1/j]$. Approximate it within $1/j$ in $\mathcal H_{1/j}$ by a finite linear combination of retained kernels of levels $k\ge j$, for instance by increasing finite least-squares projections. Integrating against $b_\delta$ gives an error at most $\|b_\delta\|_{L^2(\mathrm e^{a\omega}\dd X)}/j$ once $1/j\le a$. Multiply by $2/\pi$ and use continuity at $1$ in \Eq{endpointdensity}. This recovers $T_\delta$ without knowing $c$, and even tolerates arbitrary errors confined to finitely many unknown levels. It gives no uniform control of errors at infinitely many levels.
\end{proof}

\begin{proposition}[Periodic retention of individual residues]\label{iv:periodic}
In the class~(\ref{iv:weight}) retain the individual residues with $s$ in $\ell\ge1$ distinct progressions
\begin{equation}
 s=2hj+\gamma_a,\quad j=0,1,\ldots,\qquad
 \gamma_a=2b_a+1+\beta_a,\quad 0\le b_a<h,\qquad a=1,\ldots,\ell ,
 \label{iv:period}
\end{equation}
where $h$ is a positive integer, $b_a$ is integral and $\beta_a$ is either $\nu$ or $-\nu$ at unequal dimensions, and zero for the single sequence at coincidence. Put $\kappa=\ell/h$. These data determine $T_\delta$ if and only if $I_\kappa=\infty$, with \Eq{iv:crit} interpreted for any positive index. One may again discard a subset of finite reciprocal sum. The divergent integral also suffices for sums with $\beta_a=0$.
\end{proposition}

For example, keeping only even $k$ at coincidence raises the critical power from $1$ to $2$. Keeping both sequences only at even $k$ for $\delta\ne0$ raises it from $1/2$ to $1$.

\begin{proof}
\emph{Sufficiency.} Replace $D_m$ in \Eq{iv:strip} by $\prod_a\sin(\pi(s-\gamma_a)/(2h))$. Because $0<\operatorname{Re}\gamma_a<2h$, the zeros on the right are exactly \Eq{iv:period}. On the lines $\sigma=2hN$ its modulus is comparable to $\mathrm e^{\kappa\pi|\operatorname{Im}s|/2}$. The strip has half-width $\kappa\pi/2$ and the rounding error is at most $2hu$. The boundary weight is now comparable to $\mathrm e^{-u/\kappa}\dd u$. The proof of sufficiency in Theorem~\ref{exprecover} now applies. This also proves sufficiency for periodically retained sums, using zero shifts. The converse below concerns individual residues.

\emph{Necessity for individual data.} Suppose $I_\kappa<\infty$. Choose the function $f$ in \Eq{iv:fast} with $\Lambda(\pm z-n)$ replaced by $\Lambda((\pm z-n)/\kappa)$ and $\Omega(\mathrm e^{n+1})$ replaced by $\Omega(\mathrm e^{n+1+d_n})$. Choose $d_n,\ell_n\uparrow\infty$ slowly so $\sum c_n\mathrm e^{-n/\kappa}<\infty$. For each constant integer shift $d$ the sum without $\ell_n$ converges by $I_\kappa<\infty$. On successive tails with shift $d=j$ make it smaller than $2^{-j}/j$ and set $d_n=\ell_n=j$ on the corresponding blocks. Thus $f$ and every fixed real translate have the decay established after \Eq{iv:fast} on $|\operatorname{Im}z|\le\kappa\pi/2$, for all multiples of the original weight.

Let $\alpha_a=\gamma_a/(2h)$ and prescribe the spherical transform of the conjugate packet as
\begin{equation}
 A_v(\lambda)=\cos(v\lambda)\widehat f(\lambda)\prod_{a=1}^{\ell}
 \frac{1}{\Gamma(\alpha_a+\mathrm i\lambda/(2h))\Gamma(\alpha_a-\mathrm i\lambda/(2h))},\qquad v\in\R .
\end{equation}
It vanishes at $\lambda=-\mathrm i s$ for \Eq{iv:period}. To check the inverse, Euler's cosine integral~\cite{DLMF} writes each inverse gamma pair as
\begin{equation}
 \frac{2^{2\alpha_a+1}(\alpha_a^2+\lambda^2/(4h^2))}{\pi\Gamma(2\alpha_a+1)}
 \int_0^{\pi/2}\dd u\,(\cos u)^{2\alpha_a}\cosh(\lambda u/h).
\end{equation}
All real-frequency derivatives of $\widehat f$ decrease faster than any inverse power times $\mathrm e^{-\kappa\pi|\lambda|/2}$ by shifting to the strip edges. Hence $A_v$ is Schwartz. Its inverse Fourier transform is a finite integral of derivatives of translates of $f$ with imaginary parts of modulus at most $\kappa\pi/2$ and real shifts $\pm v$. Spherical inversion in \Eq{radialpacket} differentiates once more and divides by $-2\pi\sinh r$. Evenness removes the singularity. This gives an analytic radial packet in the class~(\ref{iv:weight}) for every $c>0$. By analytic continuation the transform is $A_v$ also at the specified zeros.

Finally, Eqs.~(\ref{geo}), (\ref{radialpacket}) and~(\ref{sineintegral}) give
\begin{equation}
 T_\delta=\frac{1}{2\pi}\int_0^\infty\dd\lambda\,
 \frac{\lambda\sinh(\pi\lambda)}{\cosh(\pi\lambda)+\cosh(\pi\delta)}\,A_v(\lambda).
\end{equation}
This cannot vanish for every $v$. It is the cosine transform of an integrable function nonzero for all sufficiently small $\lambda>0$, since $\widehat f(0)>0$ and $\operatorname{Re}\alpha_a>0$. Choose a translate with nonzero overlap and adjust the constant phase to make it positive.
\end{proof}

\begin{remark}[Coordinatewise convergence of residues]\label{resinstability}
For fixed $\delta$ cut off $b_{\delta,a}$ of \Eq{explicitradial} smoothly at increasing radii to obtain $\psi_j\in C_c^\infty(H^3)$. Each $\psi_j$ belongs to every class~(\ref{iv:weight}). By the cutoff argument following \Eq{probe}, $\psi_j\to b_{\delta,a}$ in $\mathscr E(H^3)$. Lemma~\ref{meroblock} and continuity of \Eq{geo} give
\begin{equation}
 \mathcal R_\delta\psi_j\longrightarrow0\quad\text{coordinatewise},
 \qquad T_\delta[\psi_j]\longrightarrow T_\delta[b_{\delta,a}]>0 .
\end{equation}
Thus even on the residue data of compact probes reconstruction is discontinuous at zero for coordinatewise convergence. Taking $j\to\infty$ in each finite sum of \Eq{legreconstruction} would lose the overlap. The cutoffs need not remain bounded in a fixed weighted norm. This argument leaves open the question of stability in a norm controlling the tail of the residues.
\end{remark}

\subsection{Descendants at one insertion}\label{iv:desc}

What do the global conformal descendants of the scalar primary measure? In the regular chart $\zeta=1/z$ at infinity the plane representative of the kernel is
\begin{equation}\label{infinitykernel}
 G_\Delta^\infty(y,Z;\zeta)=
 \left[\frac{y}{|1-\zeta Z|^2+y^2|\zeta|^2}\right]^\Delta .
\end{equation}
At $\zeta=0$ every angular derivative is $y^\Delta$ times a polynomial in $y,Z,\bar Z$. To justify differentiation under the integral we minimise the denominator over $\zeta$ and obtain
\begin{equation}\label{denominatorbound}
 |1-\zeta Z|^2+y^2|\zeta|^2\ge\frac{y^2}{y^2+|Z|^2}=\frac1W.
\end{equation}
On compact sets of $\zeta$ and $\Delta$ every fixed derivative, including derivatives in $\Delta$, is bounded by a polynomial in $y,y^{-1},|Z|$, increasing its degree if necessary to absorb logarithms. Thus \Eq{probe} gives an integrable majorant. At the insertion the dimension derivatives differentiate polynomial coefficients and introduce powers of $\log y$. The transverse information available to the derivatives consists of polynomial moments. In \Eq{geo} we need the \emph{value} at $Z=0$.

Take $\psi(y,Z)=\mathrm e^{-a\log^2y}\rho(Z)$, $a>0$, with $\widehat\rho$ smooth, radial, nonnegative and supported in a compact annulus away from zero. Normalise $\rho(0)=1$. Since all derivatives of $\widehat\rho$ at zero vanish,
\begin{equation}\label{jet}
 \int_\C\dd^2Z\, Z^m\bar Z^n\rho(Z)=0\quad(m,n\ge0),\qquad
 T_\delta[\psi]=\sqrt{\pi/a}\,\mathrm e^{-\delta^2/(4a)}>0 .
\end{equation}
The Gaussian in $\log y$ and the Schwartz bounds on $\rho$ give \Eq{probe}, since $2\cosh r=y+(1+|Z|^2)/y$ and the orthonormal frame $y\partial_y,y\partial_{Z_i}$, $Z_1=\operatorname{Re}Z$, $Z_2=\operatorname{Im}Z$, has bounded connection coefficients. Compact Fourier support makes the restriction of $\rho$ to a diameter an even entire function. Hence $\rho(Z)=P(|Z|^2)$ with $P$ entire and real on the real axis. By polar integration and the chain rule,
\begin{equation}\label{iv:halfline}
 P(0)=1,\qquad \int_0^\infty\dd x\, x^nP(x)=0,\qquad
 \sup_{x\ge0}(1+x)^N|P^{(j)}(x)|<\infty
 \quad(n,j,N\ge0).
\end{equation}

In Theorem~\ref{invisiblesupp} we retained every celestial point at the pole dimensions. Here we retain every dimension at one insertion. Finite sums of products of compact smooth $y$ factors with transverse functions having smooth Fourier transforms supported in compact annuli away from zero are dense in $L^2(H^3,\dd V)$. This follows from the product measure in \Eq{halfspace} and transverse Plancherel, since the origin in the transverse Fourier plane has zero area. All these products annihilate the derivatives at the insertion. They are not dense in $\mathscr E(H^3)$, where these functionals are continuous.

\emph{Compact probes.}---For compact momentum support the kernel admits a convergent angular expansion near the insertion, uniformly on the support, since the denominator in \Eq{infinitykernel} is unity at $\zeta=0$. The same argument in rotated charts gives real analyticity throughout the sphere. Even here uniqueness of the angular continuation does not ensure convergence of a fixed series of descendants.

Indeed, fix $\delta$ and dilate a compact smooth probe with $T_\delta[\psi]\ne0$ by $\psi_\kappa(y,Z)=\psi(y/\kappa,Z/\kappa)$, $\kappa>0$. The measure $\dd V$ is invariant and the overlap acquires only the phase $\kappa^{-\mathrm i\delta}$. The kernel at $(\kappa y,\kappa Z)$ equals $\kappa^\Delta G^\infty_\Delta(y,Z;\kappa\zeta)$. Thus the term of angular orders $(m,n)$ and dimension $\alpha+2k\pm\mathrm i\delta$ scales as $\kappa^{\alpha+2k+m+n\pm\mathrm i\delta}$. For an ordinary weakly convergent series with fixed coefficients the individual terms on $\psi$ are bounded. Counting the $O((N+1)^2)$ terms at $N=2k+m+n$ shows that the sum on $\psi_\kappa$ is $O(\kappa^\alpha)$ as $\kappa\downarrow0$, for both the printed intercept $\alpha=1$ and the shadow intercept $\alpha=2$.

If the terms are grouped by $N$, test also at a fixed $\kappa_0>1$ with $\kappa_0^{2\mathrm i\delta}\ne1$ when $\delta\ne0$. Dividing the second sequence of grouped terms by $\kappa_0^{\alpha+N}$ leaves two bounded linear combinations of the two grouped coefficients at level $N$, with an invertible coefficient matrix independent of $N$. For $\delta=0$ there is only one phase. Again the sum cannot have the required constant nonzero modulus. This argument concerns fixed coefficients and angular derivatives at one insertion. The vanishing moments in \Eq{jet} allow arbitrary dimension derivatives as well. Neither argument excludes an expansion on a smaller space of correlators. Discrete expansions of massless radiative data~\cite{FPR} or of a massless Wightman function~\cite{CMS} concern different completeness questions.

\subsection{One packet for both insertions and all incident dimensions}\label{iv:fixed}

To treat the two rays on the same footing resolve the total momentum along the incident axis. In units of $M$ its two light-cone components are $p=v^0+v^3=1/y$, $q=v^0-v^3=yW$. Thus $pq=W\ge1$, $H/M=(p+q)/2$ and $\dd V=\dd p\,\dd q\,\dd\phi/2$. The incident geodesic lies at $pq=1$. We shall prescribe the value of the packet on this boundary whilst annulling every polynomial moment along either family of coordinate lines.

\begin{theorem}\label{iv:fixedtheorem}
For the incident rays $0,\infty$ there exists a real analytic, axially symmetric $\psi\in\mathscr E(H^3)$ whose integrated residues all vanish for every real $\delta$, with $T_\delta[\psi]>0$ for every such $\delta$. At each insertion the transform and all its angular derivatives vanish identically in $\Delta$. For every weight with $I_2(\Omega)<\infty$ the packet may be chosen to satisfy \Eq{iv:weight} for every $c>0$.
\end{theorem}

\begin{proof}
First take $P$ from \Eq{iv:halfline} and $g(u)=\mathrm e^{-au^2}$, $a>0$. Put
\begin{equation}\label{iv:packet}
 D(p,q)=\int_{1/p}^{q}\dd t\,P(p-1/t)P(q-t)g(\log t),\qquad
 \psi(p,q)=\partial_q D(p,q).
\end{equation}
Taking $t=(1-s)/p+sq$, $0\le s\le1$, proves real analyticity even through $pq=1$. The integrand extends holomorphically into a common neighbourhood of each given $(p,q)$ for all $s$ in this compact interval.

What controls the tails? Each of $p^{-1},q^{-1},t,1/t$ is bounded by $p+q=2\cosh r$, and
\begin{equation}\label{iv:fourterms}
 (p-1/t)+(q-t)+t+1/t=p+q .
\end{equation}
At least one term is as large as $(p+q)/4$. In the first two cases a factor $P$ or one of its derivatives decreases faster than every inverse power of $p+q$. In the last two the same is true of $g(\log t)$ and its derivatives. Differentiating with respect to $p,q$ introduces at most polynomial factors, also at the moving limits. The interval has length at most $q$, and the orthonormal frame above differentiates $p,q$ with at most polynomial cost in $p+q$. This proves \Eq{probe} for $D$ and $\psi$ and gives absolute convergence of the following integrations.

At fixed $p$ or fixed $q$, respectively, reversing the order gives
\begin{align}
 \int_{1/p}^\infty\dd q\,q^n D(p,q)
 &=\int_{1/p}^\infty\dd t\,P(p-1/t)g(\log t)
       \int_0^\infty\dd x\,(x+t)^n P(x)=0,\nonumber\\
 \int_{1/q}^\infty\dd p\,p^n D(p,q)
 &=\int_0^q\dd t\,P(q-t)g(\log t)
       \int_0^\infty\dd x\,(x+1/t)^n P(x)=0 .
\end{align}
Integrating by parts in $q$ in the moments of $\partial_q D$ uses the first equality for $n-1$ when $n\ge1$ and only the boundary values when $n=0$. Differentiating the second equality in $q$ is justified locally uniformly by the preceding bounds. Both boundary terms vanish since $D(p,1/p)=0$. Thus
\begin{equation}\label{iv:slices}
 \int_{1/p}^\infty\dd q\,q^n\psi(p,q)=0,\qquad
 \int_{1/q}^\infty\dd p\,p^n\psi(p,q)=0\qquad(n\ge0).
\end{equation}
On inserting \Eq{endpointdensity} in \Eq{iv:jac}, the two kernels have factors $p^\nu$ and $q^{-\nu}$, respectively, multiplying polynomials in $pq$. Equation~(\ref{iv:slices}) annihilates both, also at coincidence. Yet the upper limit in \Eq{iv:packet} gives
\begin{equation}\label{iv:boundary}
 \psi(1/y,y)=g(\log y),\qquad
 T_\delta[\psi]=\widehat g(\delta)=\int_\R\dd u\,\mathrm e^{-\mathrm i\delta u}g(u)>0.
\end{equation}

At infinity the azimuthal average of each angular derivative of \Eq{infinitykernel} at $\zeta=0$ involves only powers of $|Z|^2=(pq-1)/p^2$ at fixed $p$. The first identity in \Eq{iv:slices} suffices. The isometry $(y,Z)\mapsto(y,\bar Z)/(y^2+|Z|^2)$ interchanges the insertions and interchanges $p,q$. The second identity therefore treats the other ray. Writing $G_\Delta^{\rm loc}$ for the regular plane kernel and $w$ for the coordinate centred at either insertion, we have
\begin{equation}\label{iv:jets}
 \left.\partial_\Delta^j\partial_w^m\partial_{\bar w}^n
 \int_{H^3}\dd V\,\overline{\psi(v)}G_\Delta^{\rm loc}(v;w)\right|_{w=0}=0,
 \qquad \Delta\in\C,\quad j,m,n\ge0 .
\end{equation}
Indeed the angular derivatives are entire in $\Delta$ by \Eq{denominatorbound}. It remains to obtain the asserted energy decay.

\emph{A packet with the prescribed energy decay.}---For $I_2(\Omega)<\infty$ we shall arrange in addition that
\begin{equation}\label{iv:Pbound}
 |P^{(j)}(x)|\le C_{j,N,K}(1+x)^{-N}\mathrm e^{-K\Omega(2+2x)}
 \qquad(x\ge0,\ j,N\ge0,\ K>0).
\end{equation}
By monotonicity, splitting $I_2$ into intervals of ratio four gives $\sum_{j\ge0}2^{-j}\Omega(2+256\cdot4^j)<\infty$. Choose $\ell_j\uparrow\infty$ so slowly that this series still converges on multiplying its terms by $\ell_j$, for instance by increasing the multiplier by one whenever the tail has fallen below the next inverse power of two. Put
\begin{equation}
 N_j=\left\lceil(j+1)^2+\ell_j\Omega(2+256\cdot4^j)\right\rceil,\qquad
 R_0=\sum_{j\ge0}2^{-j}N_j,\qquad
 F(z)=\prod_{j\ge0}\sinc(2^{-j}z)^{N_j}.
\end{equation}
Here $\sinc z=\sin z/z$ with value one at zero. The product converges locally uniformly since $\sum_j4^{-j}N_j<\infty$. On the real axis it is the characteristic function of a sum of independent uniform variables on $[-2^{-j},2^{-j}]$, with $N_j$ copies at level $j$. The sum lies in $[-R_0,R_0]$.

For $2^{j+2}\le|u|\le2^{j+3}$ and $|z-u|\le1/2$, the uniform integral representation gives $|\sinc(2^{-k}z)|\le\exp(2^{-k}|\operatorname{Im}z|)$ at each scale. At $k=j$ the sine formula improves this bound by a factor of at least two. Hence $|F(z)|\le\mathrm e^{R_0/2}2^{-N_j}$. Cauchy's estimates give the same decay, up to constants, for each derivative at $u$.

The Schwartz function $\rho(u,v)=F(u)F(v)\cos((R_0+1)u)$ has Fourier transform zero for $|\xi_u|<1$. All its polynomial moments vanish. To obtain moments on a half-line take the angular average
\begin{equation}
 P(x)=\frac1{2\pi}\int_0^{2\pi}\dd\theta\,
 \rho(\sqrt x\cos\theta,\sqrt x\sin\theta).
\end{equation}
This is even and entire in $\sqrt x$, hence entire in $x$. Polar integration gives \Eq{iv:halfline}. At least one coordinate has modulus $\ge\sqrt{x/2}$. If it lies in the interval of moduli above, then $2+2x\le2+256\cdot4^j$. The bound on $F$ and its derivatives, with $\ell_j\to\infty$, now gives \Eq{iv:Pbound} by the chain rule at large $x$. Analyticity suffices on compact intervals.

Replace the Gaussian in \Eq{iv:packet} by
\begin{equation}
 g(u)=\mathrm e^{-u^2}(f_0*f_0)(u),\qquad
 f_0(u)=\exp(-\cosh u).
\end{equation}
Its Fourier transform is strictly positive, being a convolution of a positive Gaussian with $|\widehat f_0|^2$ up to a positive constant. Indeed $f_0$ is real and even. For real $u$ the convolution in $g$ is $\int_\R\dd v\,\exp[-2\cosh(u/2)\cosh v]$, by translating the variable by $u/2$. This integral continues holomorphically to $|\operatorname{Im}u|<\pi$. On a narrower strip it decreases as $O(\exp[-c_0\mathrm e^{|\operatorname{Re}u|/2}])$ for some $c_0>0$, by $\cosh v\ge1+v^2/2$. The same estimate holds on the real axis for each derivative of $g$, with a possibly smaller constant in the exponent.

Finally $\Omega(x)=o(\sqrt x)$, by bounding the tail of $I_2$ from below on $[x,2x]$. If either of the first two terms in \Eq{iv:fourterms} is at least $(p+q)/4$, use \Eq{iv:Pbound}. Otherwise the bound on $g(\log t)$ applies with $\mathrm e^{|\log t|/2}\ge\sqrt{p+q}/2$. In either case the decay absorbs $\exp[c\Omega((p+q)/2)]$ times every polynomial for each $c>0$. The same estimates apply at the limits of integration. This proves \Eq{iv:weight} for the new packet, with Eqs.~(\ref{iv:slices})--(\ref{iv:jets}) unchanged.
\end{proof}

\emph{A normalisable two-particle state.}---In the energy convention $(E/\omega_*)^{\mathrm i\lambda}$ of \Eq{freemellin} choose
\begin{equation}\label{iv:mass}
 \Psi(M,v)=M^{-2}\exp\!\left[-a\log^2\!\left(\frac{M}{2\omega_*}\right)\right]\psi(v),
 \qquad a,\omega_*>0 .
\end{equation}
The relative $s$ wave has constant angular factor. By \Eq{phasespace} the squared norm involves a Gaussian integral in $\log M$ and the norm on $H^3$. All positive energy moments are finite since $H=M\cosh r$. The state is real analytic in the open timelike region. Using the Jacobian preceding \Eq{geo}, the reduced overlap is
\begin{align}
 &\int_0^\infty\dd E_0\int_0^\infty\dd E_\infty\,
 (E_0/\omega_*)^{\mathrm i\lambda_0}
 (E_\infty/\omega_*)^{\mathrm i\lambda_\infty}
 \overline{\Psi(M,v(y,0))}\nonumber\\
 &\hspace{25mm}=\tfrac12\sqrt{\pi/a}\,
 \mathrm e^{-(\lambda_0+\lambda_\infty)^2/(4a)}
 \widehat g(\lambda_0-\lambda_\infty)>0 .\label{iv:massoverlap}
\end{align}
Every residue vanishes at each $M$. A positive normalisation rescales the overlap. Its sign refers to the antipodal frame with the external factors removed. The weighted estimates concern $H/M$ and imply no corresponding stretched exponential bound in $H$ for \Eq{iv:mass}.

\emph{What angular derivatives determine.}---In \Eq{iv:jets} we kept both insertions and varied $\Delta$ throughout the complex plane. For sufficiently rapid decay in energy, how few of these data suffice to determine the packet?

\begin{proposition}\label{iv:jetconverse}
Let $\psi\in\mathscr E(H^3)$ satisfy \Eq{iv:weight} with a weight as in Theorem~\ref{exprecover}. At one insertion suppose all angular derivatives, including order zero, vanish at the dimensions $2+2k\pm\nu$, $k\ge0$, for both signs when $\delta\ne0$. Then $\psi=0$ if $I_2(\Omega)=\infty$. For just one sequence, including coincidence, $I_1(\Omega)=\infty$ suffices. If all mixed angular and dimension derivatives vanish at a single dimension, $I_2(\Omega)=\infty$ suffices. These conditions are sharp for uniqueness of the packet.
\end{proposition}

\begin{proof}
Rotate the insertion to infinity. Write the denominator in \Eq{infinitykernel} as $(1-\zeta Z)(1-\bar\zeta\bar Z)+y^2|\zeta|^2$. At zero, after removal of $y^\Delta$, the derivative of orders $a,b$ has the form
\begin{equation}
 (\Delta)_a(\Delta)_b Z^a\bar Z^b+
 \sum_{j=1}^{\min(a,b)}C_j(\Delta)y^{2j}Z^{a-j}\bar Z^{b-j},
\end{equation}
by expansion in the last term of the denominator. The first coefficient is nonzero for $\operatorname{Re}\Delta>0$. At level $k$ the remaining integrals involve lower transverse moments at levels $k+j$. Induction on $a+b$, simultaneously at all levels, therefore gives
\begin{equation}\label{iv:jetmom}
 \int_0^\infty\frac{\dd y}{y}\,y^{2k\pm\nu}M_{ab}(y)=0,\qquad
 M_{ab}(y)=\int_\C\dd^2 Z\,\overline{\psi(y,Z)}Z^a\bar Z^b
\end{equation}
for each available sign. Conversely these moments imply vanishing of the angular derivatives.

With $t=\log y$ the bilateral Laplace transform of $\mathrm e^{-t}M_{ab}(\mathrm e^t)$ thus vanishes at $s=1+2k\pm\nu$. It obeys \Eq{iv:bound}. Indeed $H/M\ge y/2$ and insertion of the weight $\exp[(c/2)\Omega(y/2)]$ leaves an absolutely integrable density in $t$, by the H\"older estimate preceding \Eq{iv:bound}. The factors $y$ from the change of measure and $|Z|^{a+b}$ cost at most polynomial growth in $\cosh r$, absorbed by \Eq{probe}. Use the constant extension of $\Omega$ below one. The strip argument of \Eq{iv:strip} gives a zero transform for the indicated divergent $I_m$, with $m$ the number of distinct sequences. Fourier uniqueness gives $M_{ab}=0$.

For almost every fixed $y$ the weighted squared norm in $Z$ is finite and \emph{all} these moments vanish. Put $Z=R\mathrm e^{\mathrm i\phi}$. For each integer $\ell$ the measure
\begin{equation}
 R^{|\ell|+1}\dd R\int_0^{2\pi}\dd\phi\,\mathrm e^{\mathrm i\ell\phi}
 \overline{\psi(y,R\mathrm e^{\mathrm i\phi})}
\end{equation}
annihilates every power of $R^2$, hence every power of $W=1+R^2/y^2$. Push it forward under $t=\tfrac12\log W$ and multiply by $\mathrm e^{-t}$. Its Laplace transform vanishes at $1+2k$. Now $H/M\ge yW/2$. The same estimate gives \Eq{iv:bound} with $\Omega(\mathrm e^t/2)$ replaced by $\Omega(y\mathrm e^{2t}/2)$. The one-sequence strip argument applies since
\begin{equation}
 \int^\infty\dd t\,\mathrm e^{-t}\Omega(y\mathrm e^{2t}/2)=\infty
 \quad\Longleftrightarrow\quad I_2(\Omega)=\infty ,
\end{equation}
and divergence of $I_1$ also implies that of $I_2$. All angular harmonics vanish. Smoothness gives $\psi=0$ everywhere.

For all mixed derivatives at one dimension, entireness in $\Delta$ first gives the angular derivatives at every dimension. Conversely, if $I_2<\infty$, Theorem~\ref{iv:fixedtheorem} supplies a nonzero packet even with both insertions and every dimension retained.

For just one sequence and $I_1<\infty$, take $\psi=y^{\pm\nu}b_f(r)$ for the dimensions $2+2k\pm\nu$. Here $b_f$ is the radial packet of \Eq{iv:radial} with vanishing transform at $2+2k$ on the whole sphere. The phase preserves \Eq{probe} and \Eq{iv:weight}. For $b_f$ the preceding induction at coincidence gives \Eq{iv:jetmom} without the shift. In the shifted moments the conjugate phase cancels $y^{\pm\nu}$, so the converse in \Eq{iv:jetmom} gives the required vanishing. This proves nonuniqueness for the angular derivatives alone. The sign of the phase differs from that for the integrated $+$ family, whose kernel contains $p^\nu=y^{-\nu}$.
\end{proof}

\subsection{A point and an open patch of sky}\label{iv:axis}

Which data have we varied in Theorem~\ref{iv:fixedtheorem}? We have kept the two incident rays fixed and varied both incident Mellin parameters. We have also differentiated the kernel in the \emph{exchanged} point. Let us now vary the incident directions themselves.

\emph{Varying the Mellin difference.}---First keep the axis fixed. Let $\psi\in\mathscr E(H^3)$ be independent of $\delta$ and let $\psi_{\rm av}(p,q)$ be its azimuthal average. Suppose all the integrated $+$ residues vanish for a set of nonzero real differences with a finite accumulation point. The Jacobi polynomial at level $k$ has degree $k$ in $pq$ with nonzero leading coefficient. By triangularity \Eq{iv:jac} gives
\begin{equation}\label{iv:axisaverage}
 \int_0^\infty\dd p\,p^{\mathrm i\delta+n}
 \int_{1/p}^\infty\dd q\,q^n\overline{\psi_{\rm av}(p,q)}=0
 \qquad(n=0,1,\ldots).
\end{equation}
Each integral is entire in $\delta$ by \Eq{probe}. Fourier uniqueness in $\log p$ now gives zero for every inner moment at almost every $p$. For the $-$ family interchange $p,q$ and reverse the sign of $\delta$.

If \Eq{iv:weight} holds with $I_2=\infty$, these moments determine the azimuthal average. Indeed at almost every $p$ the weighted squared norm of the average in $q$ is finite by Cauchy--Schwarz. Use the last step in the proof of Proposition~\ref{iv:jetconverse}, this time with $t=\tfrac12\log(pq)$ and $H/M\ge q/2=\mathrm e^{2t}/(2p)$. This gives $\psi_{\rm av}=0$ almost everywhere and hence everywhere by continuity, including at $pq=1$. Thus $T_\delta=0$ for all differences. Nonzero azimuthal harmonics remain undetected. For $I_2<\infty$, \Eq{iv:boundary} gives the opposite conclusion for one and the same packet at all differences.

A nonzero radial packet cannot have the latter property, even without the weighted bound. By \Eq{beforechoice}, vanishing of its first $+$ residue for differences accumulating at a finite point would force the entire spherical transform to vanish identically. Nor could the transform vanish at \emph{every} exchanged point for such a set of pole dimensions, by entireness in $\Delta$ and \Eq{plancherel}.

\emph{Varying the incident directions.}---For ordered antipodal directions $\vec n,-\vec n$ put $p_{\vec n}=v^0+\vec v\cdot\vec n$, $q_{\vec n}=v^0-\vec v\cdot\vec n$. Rotate the incident pair, keeping the outgoing packet fixed. At the original axis $\vec n=\vec e_3$ the packet of \Eq{iv:packet} annihilates every angular derivative of every integrated residue with respect to $\vec n$. Indeed, differentiation of the first kernel in \Eq{iv:jac} gives a sum of terms $p^{\nu-j}$ times polynomials in the Cartesian components of $v$, with $j\ge0$. These are integrable against the packet, uniformly in the axis before evaluation, since $p_{\vec n},q_{\vec n}\ge\mathrm e^{-r}$. Azimuthal averaging of the polynomials gives polynomials in $p,q$ since $|\vec v_\perp|^2=pq-1$. The first identity in \Eq{iv:slices} applies. The second treats the other family, and either suffices at coincidence.

\begin{proposition}\label{iv:cap}
Let $\psi\in\mathscr E(H^3)$ be fixed. Suppose that for every axis direction in a nonempty open cap the first integrated $+$ residue vanishes for a set of nonzero real Mellin differences with a finite accumulation point. Then $\psi=0$. The same holds for the $-$ residue.
\end{proposition}
\begin{proof}
At level zero the Jacobi polynomial is one. Thus for $\delta\ne0$,
\begin{equation}
 r_0^+(\delta;\vec n)=-2\pi(1+\mathrm i\delta)
 \int_{H^3}\dd V\,\overline{\psi(v)}
 (v^0+\vec v\cdot\vec n)^{\mathrm i\delta}.
\end{equation}
The integral is the spherical transform of $\overline\psi$ at $-\vec n$ and dimension $\Delta=-\mathrm i\delta$. By \Eq{probe} it is entire in $\Delta$. The identity theorem gives vanishing at every dimension on the opposite cap. In particular both shadow partners in \Eq{transform} vanish there. Lemma~\ref{shadowunique} applies for almost every $\lambda>0$, and \Eq{plancherel} gives $\psi=0$. For the other sign use the original cap and $\Delta=\mathrm i\delta$.
\end{proof}

Thus vanishing to all orders at the chosen axis does not imply vanishing in a neighbourhood. Real analyticity of the momentum packet need not imply angular analyticity after integration over unbounded momenta. For any prescribed pair of distinct rays we can transport the construction by a fixed Lorentz transformation, restoring the external factors in the overlap. A finite boost changes $H/M$ by bounded positive factors. For a general weight, use $\Omega(Cx)$ with $C\ge1$ sufficiently large in the construction, since this rescaling preserves convergence of $I_2$. Coincident incident rays admit no reduction to $M>0$.

\section{Crossed products on the physical space}\label{reassoc}

\subsection{The mixed commutator on the scattering vacuum}\label{cross}

Cotler, Dhivakar and Jensen~\cite[Eqs.~(6)--(10)]{CDJ} identified the contribution of a mixed commutator to an exchange amplitude. Let us separate the kinematical identity from the dynamical question of whether the amplitude is nonzero.

Take stable massless scalars with a common scattering vacuum. Write $A_i=a^\dagger_{\rm in}(f_i)$ and $B_j=a_{\rm out}(f_j)$ for packets $f_i\in C_c^\infty(\mathcal N_+\setminus\{0\})$. We use the usual covariant asymptotic fields and the same isometric identification of the incoming and outgoing one-particle spaces with the stable one-particle sector. Thus $A_i\vac=B_i^\dagger\vac$ for the same packet $f_i$, with the same four-momentum and phase convention. This does not require asymptotic completeness. The two isometries from the asymptotic pair spaces into the physical space give the elastic contraction $S_{22}=W_{\rm out,2}^\dagger W_{\rm in,2}$.

Let $K_i$ be the closed momentum support of $f_i$. The transfer of the creator belongs to $K_i$ and that of the annihilator to $-K_j$. Indeed, translating their sharp momentum distributions multiplies them by $\mathrm e^{\mathrm i p_i\cdot a}$ and $\mathrm e^{-\mathrm i p_j\cdot a}$ respectively. Smearing the translated product in $a$ with Fourier support missing $K_i-K_j$ gives zero on the vacuum. Thus the joint spectral support of $B_j A_i\vac$ is contained in $(K_i-K_j)\cap\overline V_+$. For separated angular supports, energies at least $\epsilon>0$ and angular separation at least $\theta_0>0$,
\begin{equation}\label{spaceliketransfer}
 (p_i-p_j)^2=-2E_iE_j(1-\vec n_i\cdot\vec n_j)
 \le -2\epsilon^2(1-\cos\theta_0)<0 .
\end{equation}
The intersection is empty, also for the opposite transfer. Equivalently, the one-particle scattering pairing of $f_j$ with $f_i$ vanishes by momentum conservation. Consequently $B_jA_i\vac=A_i^\dagger B_j^\dagger\vac=0$.

On a common invariant domain these are operator calculations. For the matrix element of $C=[B_3,A_1]$ we need much less. Put $u=A_2\vac$ and $v=B_4^\dagger\vac$. Define the commutator form by
\begin{equation}
 C[v,u]=\langle B_3^\dagger v\mid A_1u\rangle
       -\langle A_1^\dagger v\mid B_3u\rangle .
 \label{mixedform}
\end{equation}
Only the four vectors on the right must exist. In particular we do not assume that an incoming two-particle state belongs to the domain of every outgoing annihilator. For four mutually disjoint angular supports the second term vanishes. We obtain
\begin{align}
 [B_3,A_1]\vac=[A_1^\dagger,B_3^\dagger]\vac&=0,\label{vacuumcommutator}\\
 \bravac B_4 B_3 A_1 A_2\vac
 &=C[B_4^\dagger\Omega,A_2\Omega].\label{mixed}
\end{align}
Here the left-hand side of \Eq{mixed} is the pairing of the outgoing and incoming two-particle states. There are no disconnected one-particle contractions. On a common operator domain the same formula holds with $C[v,u]=\langle v\mid Cu\rangle$. The adjoint commutator denotes the formal adjoint on that domain. We do not identify the maximal domains of adjoints of unbounded products. When \Eq{mixed} is nonzero, at least one of the symmetric combinations $(C+C^\dagger)/2$ and $(C-C^\dagger)/(2\mathrm i)$ is nonzero as a form, although both annihilate the vacuum.

\subsection{Multiplication of vacuum equivalence classes}\label{vacclasses}

KP's Eq.~(3.8) associates a primary with its vacuum vector~\cite{KP,Crawley}. Their Eq.~(3.39) involves asymptotic creation and annihilation modes. What would be required to extend the vacuum assignment to products?

\begin{proposition}[Multiplication on the quotient]\label{idealprop}
Let a unital algebra $\mathfrak A$ act on a common invariant domain containing $\vac$. Put $\mathfrak N_\Omega=\{A\in\mathfrak A:A\vac=0\}$. The product $[A]_\Omega[B]_\Omega=[AB]_\Omega$ on vacuum equivalence classes is well defined if and only if $\mathfrak N_\Omega$ is a two-sided ideal.
\end{proposition}
\begin{proof}
For $N\in\mathfrak N_\Omega$, $AN\vac=0$ for every $A$, so $\mathfrak N_\Omega$ is a left ideal. Replacing $A$ by $A+N$ changes the proposed product by $[NB]_\Omega$. This class vanishes for every $B$ precisely when $\mathfrak N_\Omega$ is also a right ideal.
\end{proof}

For a normalised oscillator mode on the algebraic finite-particle domain, any two-sided ideal containing $a$ contains $aa^\dagger-a^\dagger a=I$. Enforcing the identification in the full oscillator algebra would give a trivial quotient. Equation~\eqref{mixed} supplies a different test at distinct celestial points. Whenever the deflection amplitude is nonzero and the operators act on such a domain, $C\in\mathfrak N_\Omega$ but $CA_2\notin\mathfrak N_\Omega$. Even without a common product domain, the two vacuum vectors in \Eq{vacuumcommutator} do not determine the form in \Eq{mixed}.

Translation covariance of an OPE, as tested in KP's Eqs.~(3.45)--(3.48), does not supply a multiplication on these classes. The Euclidean crossing equations envisaged on p.~44 of KP compare two expansions of the same four-point function~\cite[Eq.~(2.14)]{Gadde}. A prescription for the intermediate pairing must still recover \Eq{mixed}. The real-momentum and norm requirements examined below are additional hypotheses on particular implementations of this prescription.

\subsection{Real intermediate four-momenta}\label{realtransfer}

\begin{proposition}\label{causalprop}
Suppose the same labelled four-point kernel with real future null momenta and $p_1+p_2=p_3+p_4$ admits resolutions supported on causal transfers in the $(13)$ and $(14)$ channels respectively. It vanishes on the open timelike region. If it defines a bounded operator on the ordinary pair Hilbert space, that operator is zero.
\end{proposition}
\begin{proof}
By \Eq{spaceliketransfer} a causal $p_1-p_3$ requires $p_3=c p_1$ for positive energies. With $M^2=(p_1+p_2)^2>0$,
\begin{equation}\label{nullconstraint}
 0=p_4^2=[p_2+(1-c)p_1]^2=(1-c)M^2 .
\end{equation}
Hence the support lies on $p_3=p_1,\ p_4=p_2$. The second resolution requires $p_4=p_1,\ p_3=p_2$. These loci have empty intersection at $M^2>0$, also as supports of distributions. The collinear incident locus has zero product mass-shell measure. Smooth hard packets supported inside $M^2>0$ are dense, proving the bounded-operator assertion.
\end{proof}
A distribution on the collinear locus need not itself vanish. For identical bosons one causal support condition on the \emph{full} labelled distribution suffices. Interchanging $3$ and $4$ preserves that distribution and gives the other condition. Requiring causal transfer in one channel for the direct term and in the other for the exchanged term does not impose either condition on their sum. The proposition concerns real momenta with fixed external signs. It does not apply to analytic continuation or to a split representation admitting spacelike exchange~\cite{Chang}.

\paragraph{What do four disjoint caps determine?}
Let two bounded operators on the Bose space of a pair of identical massless scalars commute with common translations. Suppose that their matrix elements agree for all smooth hard packets in four mutually disjoint angular caps, for every choice of the caps. Their difference is multiplication by a bounded measurable function of the \emph{unordered} momentum pair, up to sets of measure zero. Conversely, every such multiplier is invisible to these tests.

Indeed, translation invariance supports the difference kernel on the four-momentum conservation surface. At positive invariant mass the two incident directions are distinct, as are the two outgoing ones. If any incident and outgoing direction coincide, \Eq{nullconstraint} and its permutations give equality of the unordered pairs. At every other point of the surface we can choose four disjoint caps. Finite sums of product tests are dense in the smooth test functions on each such product neighbourhood, so the kernel vanishes there as a distribution.

Discard the collinear locus of zero pair measure and realise the Bose space as $L^2$ of the unordered pairs with the image of the product measure. The remaining kernel is supported on the diagonal. Hence the operator takes every smooth compactly supported packet to a vector supported in the same closed set. By density it preserves $L^2(U)$ for every open $U$, as does its adjoint. It thus commutes with the projections onto open sets and hence with all measurable projections. On each set of finite measure its action on the indicator determines its action on all simple functions supported there. These local multipliers agree on overlaps and are bounded almost everywhere by the operator norm. Exhaustion gives the asserted multiplier. The converse follows from disjointness.

In particular, a reduced amplitude of the form~\eqref{suppregular} is determined almost everywhere on the hard timelike surface. At fixed incident momenta the two forward permutations occupy only two points of the outgoing sphere in \Eq{phasespace}. No locally integrable density on that surface can represent a nonzero multiplier.

\subsection{Rearranging the four indices}\label{rearrange}

What if we give up the requirement of causal intermediate momenta and supply every scattering matrix element independently? Write $\cH_1=L^2(\mathcal N_+,\dd\mu)$ with $\dd\mu(p)=\dd^3p/(2|\vec p|)$. Identify $\cH_1\widehat\otimes\overline{\cH_1}$ with the Hilbert--Schmidt class by $x'\otimes\overline x\mapsto\ket{x'}\bra{x}$. For $X=\ket{x'}\bra{x}$ and $Y=\ket{y'}\bra{y}$,
\begin{equation}\label{matrixunit}
 \mathfrak B_T(X,Y):=\tr[T(X\otimes Y)]=\bra{x\otimes y}T\ket{x'\otimes y'} .
\end{equation}
We extend by bilinearity to finite sums and put $T=I-S_{22}$. Subtracting the free contribution gives $S_{22}-I=-T$. This sign leaves all bounds on the magnitude of the pairing unchanged.

\paragraph{Bose normalisation.}
For identical bosons let $P_+$ denote the orthogonal projection onto the symmetric tensor product. With the usual Fock normalisation,
\begin{equation}\label{bosepair}
 A_1A_2\vac\longleftrightarrow\sqrt{2}\,P_+(f_1\otimes f_2).
\end{equation}
Extend $T$ by zero on the antisymmetric sector. Since $P_+T=TP_+=T$, the physical scattering amplitude for $X=\ket{f_1}\bra{f_3}$ and $Y=\ket{f_2}\bra{f_4}$ is
\begin{equation}\label{boseamplitude}
\begin{aligned}
 \bravac B_4B_3A_1A_2\vac
 &=2\bra{f_3\otimes f_4}(P_+-T)\ket{f_1\otimes f_2}\\
 &=\langle f_3\mid f_1\rangle\langle f_4\mid f_2\rangle
  +\langle f_3\mid f_2\rangle\langle f_4\mid f_1\rangle
  -2\mathfrak B_T(X,Y).
\end{aligned}
\end{equation}
For the four disjoint angular supports of Theorem~7 in Sec.~V of the main text both disconnected contractions vanish. Hence
\begin{equation}\label{bosemixed}
 \bravac B_4 C A_2\vac=-2\mathfrak B_T(X,Y).
\end{equation}
Here the left-hand side is understood as the form~\eqref{mixedform} whenever necessary. For distinguishable labelled particles the corresponding factor is $-1$. Neither convention affects the boundedness or regularity estimates below.

\paragraph{Reconstructing the elastic operator.}
For arbitrary packets put $D_{31}=C-\langle f_3\mid f_1\rangle I$. The second term in \Eq{mixedform} subtracts precisely the exchange contraction $\langle f_3\mid f_2\rangle\langle f_4\mid f_1\rangle$ in \Eq{boseamplitude}. Subtracting the vacuum expectation of $C$ removes the direct contraction. Thus
\begin{equation}\label{supp:centred}
 D_{31}[B_4^\dagger\Omega,A_2\Omega]=-2\mathfrak B_T(X,Y)
\end{equation}
without any separation of supports. Both $D_{31}$ and its formal adjoint annihilate the vacuum. By \Eq{matrixunit} these forms determine $T$ on a dense set of product tests.

In fact it suffices to know the forms for $1$ and $3$ of disjoint angular supports, with $2$ and $4$ unrestricted. Fix $f_3,f_4$ of disjoint closed angular supports. Choose a smooth angular cutoff $\chi$ which vanishes near the support of $f_3$ and equals one near that of $f_4$. For the incident packet $\chi f_1$ we have the required separation from $f_3$. For $(1-\chi)f_1$ interchange $f_3$ and $f_4$ in the matrix element of $T$, which is unchanged by Bose symmetry. In each case the centred commutator is the commutator itself. Summing gives the desired matrix element for arbitrary incident packets. Such outgoing products span a dense subspace since the collinear locus has zero pair measure and smooth packets away from it can be approximated by finite sums on separated product patches. Boundedness gives uniqueness.

Hence some matrix element with $1$ and $3$ separated is nonzero if and only if $T\ne0$. A forward multiplier can still contribute through exchange. Deflection in four mutually disjoint caps excludes this possibility, as explained in \suppref{realtransfer}.

\paragraph{Bounded rearrangement.}
The identity is already known to present an obstruction in infinite-dimensional operator crossing~\cite[Example~2.2(d)]{Cross}. We subtract the free identity and study the following particular norm on the regrouped legs, without assuming a general modular crossing operation,
\begin{equation}\label{HS}
 |\mathfrak B_T(X,Y)|\le C\|X\|_{\rm HS}\|Y\|_{\rm HS}.
\end{equation}

\begin{theorem}[Quantitative obstruction]\label{translationthm}
Let $T=I-S_{22}\ne0$ for a contraction commuting with common spacetime translations. There are two fixed separated hard patches and positive smooth finite-rank contractions $X_R,Y_R$ on the respective patches of ranks $O(R^3)$ with $|\mathfrak B_T(X_R,Y_R)|\ge c R^4$ for all sufficiently large $R$, where $c>0$. In particular the ratio of the two sides of \Eq{HS} with $C=1$ grows at least linearly in $R$.
\end{theorem}
\begin{proof}
Put $B=\operatorname{Re}T$. The extension corresponds to $S_{22}\oplus I$ and
\begin{equation}
 2B-T^\dagger T=I-S_{22}^\dagger S_{22}\ge0.
\end{equation}
Separated smooth hard products span a dense subspace of the labelled pair space. Collinear pairs have zero product mass-shell measure. Away from them one can cover compact supports by finitely many products of separated patches and approximate on each by finite tensor sums. If $\langle g,Bg\rangle=0$ for all such products, $B^{1/2}$ would vanish on their span, forcing $T=0$. Choose a normalised $g=f\otimes h$ with $b=\langle g,Bg\rangle>0$.

The translates $g_a=(U(a)\otimes U(a))g$ have the same expectation. We claim that
\begin{equation}\label{framebound}
 F_R=\int_{[-R,R]^4}\dd^4a\,\ket{g_a}\bra{g_a}\le C_0 I,
 \qquad \tr F_R=(2R)^4 .
\end{equation}
For the addition map $\Phi(\vec p,\vec k)=(|\vec p|+|\vec k|,\vec p+\vec k)$ one has
\begin{equation}
 D\Phi=\begin{pmatrix}\widehat p^{\,T}&\widehat k^{\,T}\\ I_3&I_3\end{pmatrix},
 \qquad \det(D\Phi D\Phi^T)=8(1-\widehat p\cdot\widehat k).
\end{equation}
It is a submersion on the separated patches. Integrating the smooth packet density at fixed total four-momentum in finitely many such charts gives a bounded density $w_g(P)=\|g(P)\|_{\cH_P}^2$ with respect to $\dd^4P$, as also follows from \Eq{phasespace}. For an arbitrary vector $u$, enlarge the translation integral to all $\R^4$. Plancherel gives
\begin{equation}\label{translationbound}
 \langle u,F_Ru\rangle\le (2\pi)^4\int\dd^4P\,|\langle g(P),u(P)\rangle_{\cH_P}|^2
 \le (2\pi)^4\|w_g\|_\infty\|u\|^2 .
\end{equation}
The trace follows by normalisation. No orthogonality of translates is assumed.

Absorb the one-particle measure by the unitary $f\mapsto f/\sqrt{2|\vec p|}$ on each hard box. Use a larger periodic box and choose $0\le\chi\le1$ smooth, supported inside the patch and equal to one on the packet support. For $N=\lceil LR\rceil$ let $P_N$ project onto the Fourier modes $|k|_\infty\le N$. The operator $X_R=\chi P_N\chi$ is a positive contraction of rank at most $(2N+1)^3$. The translated factor $f_a(\vec p)=\mathrm e^{\mathrm i(a^0|\vec p|-\vec a\cdot\vec p)}f(\vec p)$ satisfies
\begin{equation}
 \|(I-X_R)f_a\|_2\le\|(I-P_N)f_a\|_2
 \le C N^{-1}\|f_a\|_{H^1}\le C_f/L,\qquad |a|_\infty\le R,\quad R\ge1.
\end{equation}
Construct $Y_R$ likewise. Then $Q_R=X_R\otimes Y_R$ satisfies $\|(I-Q_R)g_a\|\le C_g/L$. Fix $L$ independently of $R$ so that $2\|B\|C_g/L<b/2$. It follows that $\langle Q_Rg_a,BQ_Rg_a\rangle\ge b/2$. Integrating,
\begin{align}
 \tfrac b2(2R)^4 &\le\tr(BQ_RF_RQ_R)\le C_0\tr(BQ_R),\label{tracelower}\\
 \tr(BQ_R)&=\operatorname{Re}\mathfrak B_T(X_R,Y_R)
 \le |\mathfrak B_T(X_R,Y_R)|.\label{traceupper}
\end{align}
Indeed $Q_RF_RQ_R\le C_0 Q_R^2\le C_0Q_R$, and we may conjugate this inequality by $B^{1/2}$ before taking the trace. Each Hilbert--Schmidt norm is at most the square root of the rank. Their product is $O_L(R^3)$.
\end{proof}

\begin{corollary}[Dependence on rank]
On these patches the best constant in \Eq{HS} for positive tests of ranks at most $n$ is at least $c'n^{1/3}$ for all sufficiently large $n$.
\end{corollary}
Indeed choose $R$ a sufficiently small fixed multiple of $n^{1/3}$ in Theorem~\ref{translationthm}. Each patch here occurs on both its incoming and its outgoing leg. The proof requires no deflection and allows forward distributions.

\paragraph{Smooth momentum cells.}\label{supp:smoothcells}
For the proof of Theorem~8 in the main text, measure momenta in fixed units and take a normalised $g=\psi\otimes\eta$ as above. Choose a nonnegative $\chi\in C_c^\infty(\R^3)$ whose integer translates sum to unity. Put $\chi_{i,h}(\vec p)=\chi(\vec p/h-i)$, $i\in\mathbb Z^3$, and $\psi_i=h^{-3/2}\chi_{i,h}\psi$ in the Lebesgue trivialisation. Only $O(h^{-3})$ packets are nonzero and their norms are uniformly bounded. For $X_h=\sum_i\ket{\psi_i}\bra{\psi_i}$,
\begin{equation}\label{cells:overlap}
 \langle z,X_hz\rangle
 \le \sup_i\|\psi_i\|_2^2\sum_i\|\mathbf1_{\supp\chi_{i,h}}z\|_2^2
 \le C\|z\|_2^2
\end{equation}
by bounded overlap. The total momentum images of the product cells need not be disjoint. Each lies in a box of volume $O(h^4)$, so its probability in $g$ is $O(h^4)$ by the bound on $w_g$ above.

Both arguments of each term of $K_{X_h}$ lie in the same cell. Thus $|\vec p-\vec p'|\le Ch$ on a support of six-dimensional volume $O(h^3)$. At each point only a bounded number of terms contribute, giving $|\partial^\alpha K_{X_h}|\le C_\alpha h^{-3-|\alpha|}$. Integration and interpolation between consecutive integer orders give $\|K_{X_h}\|_{H^s(\R^6)}\le C_s h^{-3/2-s}$ for every $s\ge0$. The same construction applies to $\eta$ and $Y_h$.

\subsection{Regular amplitudes and the density of energy transfers}\label{regulartransfer}

Assume now that the kernel of $T$, with respect to the product mass-shell measure, is
\begin{equation}\label{suppregular}
 T(p_3,p_4;p_1,p_2)=\delta^{(4)}(p_1+p_2-p_3-p_4)\mathcal M(p_1,p_2;p_3,p_4).
\end{equation}
We assume that $\mathcal M$ is locally essentially bounded on the hard timelike conservation surface. On each compact subset it is bounded apart from a set of induced measure zero. There are no further distributional terms there. We test on compact boxes inside $\epsilon\le|\vec p_i|\le\Lambda$ with incident invariant mass bounded away from zero. Constants may depend on the boxes. No smoothness of $\mathcal M$ is required.

Use Lebesgue kernels $K_X,K_Y$ in the one-particle trivialisation of \suppref{rearrange}. Spatial momentum conservation gives $\vec p_1=\vec p$, $\vec p_2=\vec k$, $\vec p_3=\vec p-\vec q$, $\vec p_4=\vec k+\vec q$. Write
\begin{align}
 F(\vec p,\vec q)&=K_X(\vec p,\vec p-\vec q),\qquad
 G(\vec k,\vec q)=K_Y(\vec k,\vec k+\vec q),\label{transferkernels}\\
 \varphi(\vec p,\vec k,\vec q)&=|\vec p|+|\vec k|-|\vec p-\vec q|-|\vec k+\vec q| .
\end{align}
The spatial delta function gives unit Jacobian. Directly from \Eq{matrixunit},
\begin{equation}\label{transferintegral}
 \mathfrak B_T(X,Y)=
 \int\dd^3q\int\dd^3p\int\dd^3k\,
 \delta(\varphi)\,m(\vec p,\vec k,\vec q)F(\vec p,\vec q)G(\vec k,\vec q),
 \qquad m=\frac{\mathcal M}{\sqrt{\prod_{i=1}^4 2E_i}} .
\end{equation}
The factors relating $m$ and $\mathcal M$ are bounded on these boxes.

\begin{lemma}[Density of transferred energies]\label{transferdensity}
For fixed $\vec q\ne0$ the measure induced by the restricted $\dd^3k$ on the transferred energy $\omega=|\vec k+\vec q|-|\vec k|$ has density at most
\begin{equation}\label{supp:densityconstant}
 \frac{D_{\epsilon,\Lambda}}{Q},\qquad
 D_{\epsilon,\Lambda}=\frac{2\pi}{3}(\Lambda^3-\epsilon^3),\qquad Q=|\vec q| .
\end{equation}
The same bound holds for $\vec p\mapsto|\vec p|-|\vec p-\vec q|$. It is sharp for the full radial cutoffs when $0<Q\le2\epsilon$.
\end{lemma}
\begin{proof}
This is the difference of two massless dispersion relations. We give the three-dimensional calculation for our cutoffs, cf.~Foschi and Klainerman~\cite[Lemma~4.4]{FKcone}. Put $Q=|\vec q|$, $r=|\vec k|$, $r'=|\vec k+\vec q|$ and $u=\widehat k\cdot\widehat q$. From $r'^2=r^2+Q^2+2rQu$ we obtain
\begin{equation}
 \dd^3k=\frac{rr'}{Q}\,\dd r\,\dd r'\,\dd\phi,
 \qquad |r-r'|\le Q\le r+r'.
\end{equation}
Put $r'=r+\omega$. For the full radial cutoffs integrate over the azimuth and the set $I_\omega$ of $r$ such that $r,r+\omega\in[\epsilon,\Lambda]$ and $|\omega|\le Q\le2r+\omega$. Cauchy--Schwarz gives
\begin{equation}
 \frac{2\pi}{Q}\int_{I_\omega}\dd r\,r(r+\omega)
 \le \frac{2\pi}{Q}
 \left(\int_{I_\omega}\dd r\,r^2\int_{I_\omega}\dd u\,(u+\omega)^2\right)^{1/2}
 \le\frac{D_{\epsilon,\Lambda}}{Q}.
\end{equation}
At $\omega=0$ and $0<Q\le2\epsilon$ the interval is $[\epsilon,\Lambda]$ and both inequalities are equalities. The density given by this integral is continuous at zero by dominated convergence, so its essential supremum attains the bound. Endpoints of the triangle domain carry no separate measure. Further restrictions can only decrease the density. Reverse the sign of $\vec q$ and of the energy difference for the other leg.
\end{proof}

For fixed $\vec q\ne0$ use Cauchy--Schwarz with the positive measure $\delta(\varphi)\dd^3p\,\dd^3k$ restricted to the boxes. Applying Lemma~\ref{transferdensity} first in $\vec k$ bounds the integral of $|F|^2$ by $D_{\epsilon,\Lambda}\|F(\cdot,\vec q)\|_2^2/Q$. Integration in $\vec p$ gives the bound for $|G|^2$. Hence
\begin{equation}\label{transferweight}
 |\mathfrak B_T(X,Y)|\le C_K\|\mathcal M\|_\infty
 \int_{\R^3}\frac{\dd^3q}{|\vec q|}\,
 \|F(\cdot,\vec q)\|_2\|G(\cdot,\vec q)\|_2 .
\end{equation}

One may first restrict to $Q>\varepsilon$. At $\vec q=0$ the full surface is regular since $\nabla_{\vec q}\varphi=\widehat p-\widehat k\ne0$. At fixed incident momenta the forward direction is a single point of the outgoing sphere in \Eq{phasespace} and has zero solid angle. Hence \Eq{suppregular} gives no separate contribution at $\vec q=0$. The right-hand side of \Eq{transferweight} is locally integrable for smooth compact tests and the restriction can be removed. It is the density at fixed spatial transfer which develops the singular factor.

\begin{corollary}[Separated directions]\label{offforward}
If $Q\ge q_0>0$ on the supports, \Eq{HS} holds with constant $C_K\|\mathcal M\|_\infty/q_0$.
\end{corollary}
Indeed the changes in \Eq{transferkernels} preserve Lebesgue volume and Cauchy--Schwarz in $\vec q$ suffices. For energies at least $\epsilon$ and angular separation at least $\theta_0$ of legs 1 and 3,
\begin{equation}
 Q^2=(E_1-E_3)^2+2E_1E_3(1-\vec n_1\cdot\vec n_3)
 \ge4\epsilon^2\sin^2(\theta_0/2).
\end{equation}
In particular this applies to the four separated caps of \Eq{mixed}, where the vacuum assignment can still lose the deflection amplitude.

\begin{proposition}[Dependence on rank for regular amplitudes]\label{rankupper}
Assume \Eq{suppregular} with $\mathcal M$ locally essentially bounded and no further distributional terms. Fix compact hard boxes $K$ with incident invariant mass bounded away from zero. For smooth kernels $X,Y$ of ranks $r,s\ge1$ supported in these boxes,
\begin{equation}\label{rankestimate}
 |\mathfrak B_T(X,Y)|\le C_K\|\mathcal M\|_\infty
 (rs)^{1/6}\|X\|_{\rm HS}\|Y\|_{\rm HS}.
\end{equation}
\end{proposition}
\begin{proof}
Split the integral in \Eq{transferintegral} at $Q=|\vec q|=\rho$. For $Q\ge\rho$, \Eq{transferweight} and Cauchy--Schwarz in $\vec q$ give the bound $C_K\|\mathcal M\|_\infty\rho^{-1}\|X\|_{\rm HS}\|Y\|_{\rm HS}$.

For $Q<\rho$ fix the incident pair. At $\vec q=0$ the gradient $\nabla_{\vec q}\varphi=\widehat p-\widehat k$ has length $M/\sqrt{E_1E_2}$, where $M^2=(p_1+p_2)^2$. Let $\vec e$ be the unit vector in the direction of this gradient. By compactness $\vec e\cdot\nabla_{\vec q}\varphi$ stays uniformly positive throughout $Q<\rho_0$ for some $\rho_0>0$ depending only on $K$. Each line parallel to $\vec e$ therefore meets $\varphi=0$ at most once in the ball. Integrating the delta function along these lines leaves a transverse disc of area $\pi\rho^2$. Thus for $0<\rho\le\rho_0$,
\begin{equation}
 \int_{Q<\rho}\dd^3q\,\delta(\varphi(\vec p,\vec k,\vec q))\le C_K\rho^2.
\end{equation}
The same bound holds at fixed outgoing pair. Indeed the change $(\vec p,\vec k,\vec q)\mapsto(\vec p-\vec q,\vec k+\vec q,-\vec q)$ preserves volume and $Q$, reverses the sign of $\varphi$ and interchanges two pairs of equal invariant mass on the conservation surface.

For $X=\ket{f_1}\bra{f_3}$ and $Y=\ket{f_2}\bra{f_4}$ apply Cauchy--Schwarz on this surface to the incoming product $f_1f_2$ and the outgoing product $f_3f_4$ in the Lebesgue trivialisation. The two bounds just proved give at most $C_K\|\mathcal M\|_\infty\rho^2\prod_{i=1}^4\|f_i\|_2$ for the contribution from $Q<\rho$. Summing the singular value decompositions of $X,Y$ replaces the product of norms by $\|X\|_{\rm tr}\|Y\|_{\rm tr}\le\sqrt{rs}\|X\|_{\rm HS}\|Y\|_{\rm HS}$. Taking $\rho=\rho_0(rs)^{-1/6}$ proves \Eq{rankestimate}.
\end{proof}

If the hypotheses of Theorem~\ref{translationthm} also hold, the best constant in \Eq{HS} for ranks at most $n$ on the patches of that theorem lies between $cn^{1/3}$ and $Cn^{1/3}$ for all sufficiently large $n$, even for positive tests.

\subsection{Sharp Sobolev regularity}\label{sharptransfer}

Take smooth kernels supported inside the chosen boxes and use the inhomogeneous Sobolev norm $\|X\|_s=\|K_X\|_{H^s(\R^6)}$ after extension by zero. Bounds extend to the completion of these tests. The constants refer to a fixed frame. Smooth changes of momentum coordinates with nonsingular Jacobian on compact neighbourhoods preserve the local orders.

\begin{theorem}[Sharp threshold]\label{sharpsupp}
Assume Theorem~\ref{translationthm} and \Eq{suppregular}. For $s,t\ge0$, the estimate
\begin{equation}\label{sobestimate}
 |\mathfrak B_T(X,Y)|\le C_K\|X\|_s\|Y\|_t
\end{equation}
holds on every compact hard box configuration of \suppref{regulartransfer} if and only if $s+t\ge1$. For $s+t<1$ there exist fixed boxes on which the bound fails.
\end{theorem}
\begin{proof}
On the periodic momentum box the projection in \suppref{rearrange} has kernel frequencies $(k,-k)$ with $|k|_\infty\le N=\lceil LR\rceil$. Multiplication by fixed smooth cutoffs and extension from their interior supports are bounded in every indicated order. Hence
\begin{equation}
 \|X_R\|_s^2\le C_s\sum_{|k|_\infty\le N}(1+2|k|^2)^s=O_L(R^{3+2s}),
 \qquad
 \frac{|\mathfrak B_T(X_R,Y_R)|}{\|X_R\|_s\|Y_R\|_t}\ge c_{s,t}R^{1-s-t}.
\end{equation}
Here we used the analogous bound on $Y_R$ and \Eq{tracelower}. The separated patches of that construction may be chosen with closures in the hard timelike region. This proves necessity.

For sufficiency put $s+t=1$. Split $Q^{-1}=Q^{-s}Q^{-t}$ in \Eq{transferweight} and use Cauchy--Schwarz. For $0<\alpha<3/2$ the fractional Hardy inequality~\cite[Eq.~(2.1)]{FLShardy} gives
\begin{equation}
 \int_{\R^3}\frac{\dd^3q}{|\vec q|^{2\alpha}}\,|u(\vec q)|^2
 \le C_\alpha\int_{\R^3}\dd^3\xi\,|\vec\xi|^{2\alpha}|\widehat u(\vec\xi)|^2
\end{equation}
with the unitary Fourier transform. At $\alpha=0$ use Plancherel. Applying this at fixed $\vec p$ gives
\begin{equation}
 \int\dd^3p\int\frac{\dd^3q}{|\vec q|^{2s}}\,|F(\vec p,\vec q)|^2
 \le C_s\|F\|_{L^2_{\vec p}H^s_{\vec q}}^2\le C_s\|X\|_s^2 .
\end{equation}
Indeed $\widehat F_{\vec q}(\vec p,\vec\xi)=\mathrm e^{-\mathrm i\vec p\cdot\vec\xi}\widehat K_{X,2}(\vec p,-\vec\xi)$, with the second argument Fourier transformed. The same estimate for $G$ proves \Eq{sobestimate}. Both exponents lie in $[0,1]$, strictly below the critical Hardy order $3/2$. The asymmetric endpoints $(1,0),(0,1)$ use ordinary Hardy on one leg. For higher orders use Sobolev inclusion.
\end{proof}

In fact the proof gives the sharp threshold also for the weaker norms $\|F\|_{L^2_{\vec p}H^s_{\vec q}}$, $\|G\|_{L^2_{\vec k}H^t_{\vec q}}$. Only regularity in the transfer coordinates is needed. The lower bound with the stronger norms already excludes every smaller sum of orders for these weaker norms.

\begin{proposition}[The forward value]\label{forwardcriterion}
For continuously differentiable reduced amplitudes on the hard timelike conservation surface, \Eq{HS} holds locally on every such region if and only if the forward value vanishes everywhere there. This assertion does not require contractivity.
\end{proposition}
\begin{proof}
If the amplitude vanishes at forward scattering, comparison with $(\vec p,\vec k,0)$ in regular surface charts gives $|m|\le C_K Q$ near that locus. Indeed the incident momenta and two components of $\vec q$ give smooth coordinates there by $\nabla_{\vec q}\varphi\ne0$. This extra power cancels the weight in \Eq{transferweight}. Away from zero use Corollary~\ref{offforward}.

Conversely, suppose $m$ is continuous and nonzero at $(\vec p_*,\vec k_*,0)$ with $\widehat p_*\ne\widehat k_*$. After an overall phase its real part is bounded below by a positive constant nearby. Choose nonnegative smooth $f,g$ supported near $\vec p_*,\vec k_*$ and positive there. Choose a nonzero $\vec u_*$ perpendicular to $\widehat p_*-\widehat k_*$ and a nonnegative smooth cutoff $\chi$ supported near $\vec u_*$ and positive there. Use
\begin{equation}
 F_\varepsilon(\vec p,\vec q)=f(\vec p)\chi(\vec q/\varepsilon),\qquad
 G_\varepsilon(\vec k,\vec q)=g(\vec k)\chi(\vec q/\varepsilon).
\end{equation}
After setting $\vec q=\varepsilon\vec u$ in \Eq{transferintegral}, $\varphi(\vec p,\vec k,\varepsilon\vec u)/\varepsilon$ converges smoothly on these supports to $(\widehat p-\widehat k)\cdot\vec u$. Its limiting gradient in $\vec u$ is bounded away from zero. Shrinking the supports, solve for one component of $\vec u$ uniformly by the implicit-function theorem. The remaining integral converges by dominated convergence and has strictly positive real part in the limit. The volume contributes $\varepsilon^3$ and the energy delta function $\varepsilon^{-1}$. Thus
\begin{equation}
 |\mathfrak B_T(X_\varepsilon,Y_\varepsilon)|\ge c\varepsilon^2,\qquad
 \|X_\varepsilon\|_s\le C_s\varepsilon^{3/2-s},\qquad
 \|Y_\varepsilon\|_t\le C_t\varepsilon^{3/2-t}.
\end{equation}
The norm estimates follow by Fourier scaling in $\vec q$ and the linear coordinate changes in \Eq{transferkernels}. Their quotient gives a lower bound $c'\varepsilon^{s+t-1}$, excluding in particular \Eq{HS}. For each fixed $\varepsilon$ one may approximate the kernels in the compact smooth topology by finite tensor sums on slightly larger boxes, using cutoffs and Fourier series. This preserves the estimates up to fixed factors because the scattering pairing is distributionally continuous.
\end{proof}

This gives a second proof of the lower bound near a continuous nonzero forward value. For a merely essentially bounded amplitude, evaluation on the forward locus is not intrinsic. Theorem~\ref{translationthm} makes no such evaluation.

We treat singular reduced amplitudes, including the limiting Sobolev orders on each leg, in \suppref{supp:singular}.

\subsection{A unitary elastic model with deflection}\label{swavemodel}

Does the threshold occur for a unitary scattering operator with no singularity in its reduced amplitude? Let $\Pi_0$ project onto the relative $s$ wave in \Eq{phasespace}. Choose a smooth real phase shift $\eta(M)$ supported in a compact positive mass interval with $\mathrm e^{2\mathrm i\eta}\ne1$ on some open subinterval. Put
\begin{equation}
 (\Pi_0 f)(P,\vec m)=\frac1{4\pi}\int_{S^2}\dd\Omega_{\vec m'}\,f(P,\vec m'),
 \qquad S_{22}=(I-\Pi_0)+\mathrm e^{2\mathrm i\eta(M)}\Pi_0 .
\end{equation}
This is the usual elastic partial-wave phase parametrisation with only one nontrivial wave. The summands act unitarily on orthogonal sectors. Translations multiply by $\mathrm e^{\mathrm iP\cdot a}$ and the Wigner rotations preserve the angular average. Hence $S_{22}$ is Poincar\'e invariant. The average also preserves Bose symmetry.

With our full-sphere norm on even functions, the factor $1/8$ in \Eq{phasespace} gives for $T=I-S_{22}$
\begin{equation}
 \mathcal M(M)=\frac2\pi(1-\mathrm e^{2\mathrm i\eta(M)}).
\end{equation}
Indeed the angular integral of the intermediate measure is $\pi/2$. The identity $T+T^\dagger=T^\dagger T$ then requires $2\operatorname{Re}\mathcal M=(\pi/2)|\mathcal M|^2$, which the displayed amplitude satisfies.

Take two nonnegative smooth relative packets $u,v$ of disjoint angular support and nonzero integral, even under $\vec m\mapsto-\vec m$ for identical bosons. At fixed $P$ with the angular inner product,
\begin{equation}
 \langle v,Tu\rangle_{S^2}
 =\frac{1-\mathrm e^{2\mathrm i\eta(M)}}{4\pi}
 \left(\int\dd\Omega\,\overline v\right)\left(\int\dd\Omega\,u\right).
\end{equation}
Its real part is positive on the chosen subinterval. Smearing both packets with the same nonzero total-momentum profile supported there preserves this conclusion. Equivalently, choose four nonnegative one-particle tests positive near a deflecting configuration and supported in sufficiently small disjoint caps. The physical conservation surface meets the interiors of their supports in positive induced measure and $\operatorname{Re}\mathcal M>0$ there. Thus \Eq{mixed} can be nonzero on four caps where \Eq{HS} holds. By Theorem~\ref{sharpsupp} the full rearrangement nevertheless requires $s+t\ge1$.

This is a model on the two-particle Hilbert space. We have imposed neither analytic crossing nor the existence of an underlying local field theory.

\subsection{General scattering contractions}\label{generaltrace}

What if there are additional distributions at forward scattering? On fixed compact hard boxes every bounded $T$ satisfies
\begin{equation}
 |\mathfrak B_T(X,Y)|\le \|T\|\,\|X\|_{\rm tr}\|Y\|_{\rm tr}
 \le C_{s,t}\|T\|\,\|X\|_s\|Y\|_t,\qquad s,t>3/2 .
\end{equation}
Here $\|\cdot\|_{\rm tr}$ is the trace norm. On a larger periodic box factor $X=(1-\nabla^2)^{-s/2}[(1-\nabla^2)^{s/2}X]$. The first factor is Hilbert--Schmidt since $\sum_{k\in\mathbb Z^3}(1+|k|^2)^{-s}<\infty$. The second has Hilbert--Schmidt norm bounded by $C_s\|X\|_s$, differentiating in the first kernel argument. Apply the same argument to $Y$.

Both strict inequalities are necessary for a guarantee over the entire class of translation-invariant contractions. Take $S_{22}=\mathrm e^{\mathrm i\alpha}I\ne I$. On labelled particles the form is $(1-\mathrm e^{\mathrm i\alpha})\tr X\,\tr Y$. For identical bosons it is half this expression on separated patches since $\tr(XY)=0$. Holding one test fixed with nonzero trace requires continuity of the trace on the other kernel space. In midpoint and difference coordinates a test $\chi((\vec p+\vec p')/2)u(\vec p-\vec p')$ has trace $u(0)\int\dd^3p\,\chi(\vec p)$. With fixed $\chi$ of nonzero integral and $u$ supported near zero, the kernel norm is bounded by $C_{\chi,s}\|u\|_{H^s}$. Local point evaluation would imply $\delta_0\in H^{-s}(\R^3)$ by multiplication with a cutoff equal to one near zero. This requires $\int_{\R^3}\dd^3\xi\,(1+|\vec\xi|^2)^{-s}<\infty$, failing even at $s=3/2$. Smooth finite tensor approximation applies as in Proposition~\ref{forwardcriterion}. Interchanging the legs gives the other strict inequality.

The constant phase contributes a forward diagonal distribution to $I-S_{22}$ and lies outside \Eq{suppregular}. Neither the sharp regular-amplitude estimate nor this trace comparison supplies a prescription for a gravitational Born pole at zero transfer.

\subsection{Excluding exact forward scattering}\label{supp:annular}

Could the growth in Theorem~\ref{sharpsupp} disappear if we exclude exact forward scattering and select a narrow range of nonzero transfers? Fix $L>1$ and require \emph{each} of the two kernels in \Eq{transferkernels} to vanish outside $\rho<|\vec q|<L\rho$. Write $C_{s,t}(\rho,L)$ for the best constant in \Eq{sobestimate} on these smooth finite-rank tests. Under the hypotheses of Theorem~\ref{sharpsupp}, there are fixed separated hard patches, each used on an incoming and an outgoing leg, on which
\begin{equation}\label{annular:order}
 C_{s,t}(\rho,L)\asymp\rho^{s+t-1},\qquad \rho\downarrow0,
 \qquad s,t\ge0 .
\end{equation}
The patches can be chosen independently of $L,s,t$. The comparison constants may depend on all three.

\paragraph{Upper bound.}
If $v$ is supported in $|\vec q|\le L\rho$, then $\|v\|_2\le C_{s,L}\rho^s\|v\|_{\dot H^s(\R^3)}$. Indeed $\|\widehat v\|_\infty\le C_L\rho^{3/2}\|v\|_2$, so the integral of $|\widehat v|^2$ over $|\vec\xi|<c_L/\rho$ is at most half the squared norm for $c_L$ sufficiently small. On the complement use $1\le(\rho|\vec\xi|/c_L)^{2s}$. Applying this estimate in $\vec q$ at fixed $\vec p$ and $\vec k$ in \Eq{transferweight} gives the upper bound on every admissible product of boxes.

\paragraph{The angular operator.}
Put $B=(T+T^\dagger)/2$ and choose $g=\psi\otimes\eta$ supported in the interiors of two separated patches with $b=\langle g,Bg\rangle>0$, as in \suppref{rearrange}. Use the original mass-shell measure. By \Eq{phasespace}, at total four-momentum $P$ the angular measure is $\dd\nu=\dd\Omega/8$ on the full sphere. For identical bosons we extend $B$ by zero on the odd functions. Since $B$ is positive and commutes with translations, it acts at almost every $P$ by a positive operator $B_P$. Write $g_P$ for the corresponding angular packet and $M_v$ for multiplication by $v$.

The operator $C_P=M_{g_P}^\dagger B_P M_{g_P}$ has a uniformly bounded angular kernel $c_P$ by \Eq{suppregular} on the chosen patches. It vanishes outside a compact timelike set of $P$. Although $c_P$ has no prescribed diagonal values, $C_P$ is trace class. Indeed, project onto step functions for a finite partition $\mathcal P$ of the sphere into sets $D$ of positive measure. For the resulting projection $R_{\mathcal P}$,
\begin{equation}\label{annular:trace}
 \tr(R_{\mathcal P}C_PR_{\mathcal P})
 =\sum_{D\in\mathcal P}\frac1{\nu(D)}
 \int_D\dd\nu(\vec m)\int_D\dd\nu(\vec m')\,c_P(\vec m,\vec m')
 \le\|c_P\|_\infty\nu(S^2).
\end{equation}
Take nested partitions with mesh tending to zero. Positivity gives the same bound for $\tr C_P$ by monotone convergence. Testing against the normalised constant function gives
\begin{equation}\label{annular:mass}
 0<\frac{b}{\nu(S^2)}\le\int\dd^4P\,\tr C_P<\infty .
\end{equation}

\paragraph{A ring of outgoing directions.}
Choose a nonzero real $\chi\in C_c^\infty((1,L))$. With respect to $\dd\mu$ take the self-adjoint kernels
\begin{align}
 X_\rho(p,p')&=\psi(p)\overline{\psi(p')}\,\chi(|\vec p-\vec p'|/\rho),\nonumber\\
 Y_\rho(k,k')&=\eta(k)\overline{\eta(k')}\,\chi(|\vec k-\vec k'|/\rho).
 \label{annular:tests}
\end{align}
Boost the first particle from the centre-of-momentum frame, where its four-momentum is $(M/2)(1,\vec m)$. At fixed $P$ we obtain
\begin{equation}\label{annular:boost}
 \vec p(P,\vec m)=\frac{\vec P}{2}+D_P\vec m,\qquad
 D_P=\frac12\left(M I_3+\frac{\vec P\vec P^{\,T}}{P^0+M}\right),
 \qquad M=\sqrt{P^\mu P_\mu}.
\end{equation}
Both $D_P$ and its inverse are uniformly bounded on the chosen compact set. Conservation equates the two spatial transfers up to sign. Thus inserting \Eq{annular:tests} into \Eq{suppregular} and integrating the four-momentum delta function gives
\begin{align}
 \rho^{-2}\operatorname{Re}\mathfrak B_T(X_\rho,Y_\rho)
 &=\int\dd^4P\,\tr(C_P A_{P,\rho}),\label{annular:average}\\
 A_{P,\rho}(\vec m,\vec m')&=
 \rho^{-2}\chi^2\bigl(|D_P(\vec m-\vec m')|/\rho\bigr).\nonumber
\end{align}
Here $A_{P,\rho}$ is an integral operator with respect to $\dd\nu$. Self-adjointness of the tests allows us to replace $T$ by $B$ in the real part. The smooth kernels in \Eq{annular:tests} are trace class by \suppref{generaltrace}.

The ring in \Eq{annular:average} has solid angle $O_L(\rho^2)$ uniformly in $P,\vec m$, so Schur's test bounds $\|A_{P,\rho}\|$ uniformly. To find the limit on continuous functions, write $\vec m'=\vec m+\rho\vec v+O(\rho^2)$ in tangent coordinates, with $\vec v\perp\vec m$ in a bounded disc. The angular measure becomes $\rho^2(1+o(1))\dd^2v/8$. Dominated convergence and density give strong convergence to multiplication by
\begin{equation}\label{annular:tangent}
 a_P(\vec m)=\frac18\int_{\vec m^\perp}\dd^2v\,\chi^2(|D_P\vec v|).
\end{equation}
The two singular values of $D_P$ restricted to the tangent plane are bounded above and away from zero. Consequently $a_P\ge c>0$ uniformly. By finite-rank approximation of $C_P$ in trace norm and dominated convergence in $P$ using \Eq{annular:mass},
\begin{equation}\label{annular:limit}
 \lim_{\rho\downarrow0}\rho^{-2}\operatorname{Re}\mathfrak B_T(X_\rho,Y_\rho)
 =\int\dd^4P\,\tr(C_PM_{a_P})\ge\frac{cb}{\nu(S^2)}>0 .
\end{equation}
Only operator positivity has been used. No pointwise sign or forward value of the reduced amplitude is required.

In the Lebesgue trivialisation the kernels have support of volume $O_L(\rho^3)$, and each derivative costs at most one power of $\rho^{-1}$. Interpolation gives $\|X_\rho\|_s\lesssim\rho^{3/2-s}$ and $\|Y_\rho\|_t\lesssim\rho^{3/2-t}$. Together with \Eq{annular:limit} this gives the lower bound in \Eq{annular:order}.

Finally, for each $\rho$ cover each kernel support by finitely many open product boxes with closures inside the allowed annulus and momentum patches. Use a smooth partition of unity and approximate each piece in the compact smooth topology by finite tensor sums, with separate cutoffs on the two legs. The norms and pairing converge, so the lower bound persists for finite-rank tests. These tests need not be positive. Every distribution supported at zero transfer annihilates them, hence no such addition restores \Eq{sobestimate} for $s+t<1$.

\subsection{Unequal ranks and summability of the product components}\label{supp:unequal}

Can an arbitrary superposition on the second pair compensate for retaining only a few product terms on the first? We prove the sharp estimate of Proposition~7 of the main text. Let $\mathcal C_{r,s}(K)$ be the best constant in \Eq{HS} for ranks at most $r,s$, with the four momenta restricted to the respective compact hard boxes $K_i$ of \Sec{regulartransfer}. For $1\le r\le s$ and a kernel of the form~\eqref{suppregular},
\begin{equation}\label{vrank:estimate}
 \mathcal C_{r,s}(K)\le C_K\|\mathcal M\|_\infty
 \min\{\sqrt r,r^{5/18}s^{1/18}\}.
\end{equation}
Conversely, for every nontrivial scattering contraction of Theorem~\ref{translationthm}, the reverse bound with a positive constant holds on suitable fixed separated patches, even for positive tests. The lower bound requires no reduced amplitude.

\paragraph{Keeping one rank fixed.}
Use the Lebesgue kernels~\eqref{transferkernels} and measure momenta in fixed units. For the upper bound take $\|X\|_{\rm HS}=\|Y\|_{\rm HS}=1$ and, by homogeneity, $\|\mathcal M\|_\infty\le1$. On the conservation surface $P=p_1+p_2$ and $q=p_1-p_3=(\omega,\vec q)$ satisfy $P\cdot q=0$, since $P\cdot p_1=P\cdot p_3=P^2/2$. Thus, writing $Q=|\vec q|$,
\begin{equation}\label{vrank:band}
 |\omega|\le c_0Q,\qquad c_0=\sup_{K_1\times K_2}\frac{|\vec P|}{P^0}<1 .
\end{equation}
We shall need this restriction even after integrating out the second particle.

Put $w_{\vec p}=|\vec p|-|\vec p-\vec q|$ and
\begin{align}
 H_X(\vec q,\omega)&=\int\dd^3p\,\delta(\omega-w_{\vec p})\,|F(\vec p,\vec q)|,\label{vrank:density}\\
 I_X&=\int\frac{\dd^3q}{Q}\int_{|\omega|\le c_0Q}\dd\omega\, H_X(\vec q,\omega)^2.\label{vrank:square}
\end{align}
Define $H_Y$ likewise with $G$ and $|\vec k+\vec q|-|\vec k|$. By Cauchy--Schwarz on the latter energy level and Lemma~\ref{transferdensity},
$\int\dd^3q\int\dd\omega\,Q H_Y^2\lesssim_K\|Y\|_{\rm HS}^2$.
Consequently the integral of the absolute value in \Eq{transferintegral} is bounded by $C_K I_X^{1/2}$, by Cauchy--Schwarz in $(\vec q,\omega)$. The same estimates apply on each shell $h\le Q<2h$, with $I_X$ restricted to that shell. In the following the implicit constants may depend on $K$.

Write $X=\sum_j\sigma_j\ket{u_j}\bra{v_j}$ in singular-value form and put
$D=\sum_j\sigma_j|u_j|^2$, $E=\sum_j\sigma_j|v_j|^2$. Then $\|D\|_1=\|E\|_1=\|X\|_{\rm tr}\le\sqrt r$. Cauchy--Schwarz in $j$ and the arithmetic--geometric mean inequality give
\begin{equation}\label{vrank:majorant}
 |F(\vec p,\vec q)F(\vec l,\vec q)|
 \le\tfrac12\bigl[D(\vec p)E(\vec l-\vec q)+D(\vec l)E(\vec p-\vec q)\bigr].
\end{equation}
In the square~\eqref{vrank:square} we integrate this bound against $\delta(w_{\vec p}-w_{\vec l})$. Both terms give the same integral. We retain \Eq{vrank:band} and the restrictions $\vec p,\vec l\in K_1$, $\vec p-\vec q,\vec l-\vec q\in K_3$ throughout. For $Q>0$ the energy levels in this band are regular, since a stationary value of $w_{\vec p}$ would have $|w_{\vec p}|=Q$.

In the first term put $\vec k=\vec l-\vec q$. The equality of transferred energies is again $\varphi(\vec p,\vec k,\vec q)=0$ as in \Eq{transferintegral}. The auxiliary incident momenta $\vec p,\vec k$ can now be nearly parallel. Put $d=|\widehat p-\widehat k|$ and let $M_a$ be their invariant mass. On this surface
\begin{equation}\label{vrank:auxiliary}
 (1-c_0^2)Q^2\le -q^2\le M_a^2=|\vec p||\vec k|d^2,\qquad
 |\nabla_{\vec q}\varphi|
 =\frac{M_a}{\sqrt{|\vec p-\vec q||\vec k+\vec q|}}\asymp d .
\end{equation}
The second inequality follows by evaluating the transfer in the pair rest frame for $M_a>0$. For $M_a=0$ all four momenta are parallel and \Eq{vrank:band} excludes $Q>0$.

Hold $\vec p,\vec k$ fixed. At least one Cartesian derivative in $\vec q$ has modulus $\gtrsim d$. Split the surface according to such a coordinate. Along each line in that direction the sum of the outgoing energies is convex and takes the required value at most twice with nonzero derivative. The transverse projection of the shell has area $O(h^2)$. With the indicated restrictions,
\begin{equation}\label{vrank:slice}
 \int_{h\le Q<2h}\frac{\dd^3q}{Q}\,\delta(\varphi)\lesssim\frac hd .
\end{equation}
Only $h\lesssim d$ contribute. Summing over dyadic $h$ therefore gives a uniform bound, however small $d$ becomes. Integrating against $D(\vec p)E(\vec k)$ yields $I_X\lesssim\|X\|_{\rm tr}^2$. In particular
\begin{equation}\label{vrank:oneleg}
 |\mathfrak B_T(X,Y)|\le C_K\|\mathcal M\|_\infty
 \|X\|_{\rm tr}\|Y\|_{\rm HS}
\end{equation}
on restoring the norms. Interchanging the two particles gives the corresponding estimate on the other leg.

\paragraph{When both ranks increase.}
Write $I_X(h)$ for the shell contribution to \Eq{vrank:square}. For sufficiently small $h$ separate the two directions in the square of $H_X$ according to whether $|\widehat p-\widehat l|\le A$ or $|\widehat p-\widehat l|>A$, where $C_0h\le A\le1$. On the first region, at fixed $|\vec l|$ and $\omega$,
\begin{equation}
 \widehat l\cdot\widehat q
 =\frac{\omega}{Q}+\frac{Q^2-\omega^2}{2Q|\vec l|}.
\end{equation}
By \Eq{vrank:band} the sine of the polar angle is bounded away from zero. The portion of this circle within distance $A$ of $\widehat p$ subtends an azimuthal angle $O(A)$. The calculation of Lemma~\ref{transferdensity} now bounds the restricted $\vec l$ density by $CA/Q$. Using $2|F(\vec p,\vec q)F(\vec l,\vec q)|\le |F(\vec p,\vec q)|^2+|F(\vec l,\vec q)|^2$ and symmetry, we obtain $CAh^{-2}\|X\|_{\rm HS}^2$.

On the second region $d\ge A/2$ in the first term of \Eq{vrank:majorant}, since $|\widehat l-\widehat k|\lesssim h$ and we may take $C_0$ large. Equations~\eqref{vrank:majorant} and~\eqref{vrank:slice} bound this contribution by $C rh/A$. Thus for normalised tests
\begin{equation}\label{vrank:balance}
 I_X(h)\lesssim A h^{-2}+rh/A .
\end{equation}
Taking $A=\sqrt{rh^3}$ bounds the absolute scattering integral on the shell by $C(r/h)^{1/4}$. If this choice lies below $C_0h$, then $rh<C_0^2$ and the bound follows from $I_X\lesssim r$. If it exceeds unity, $rh^3>1$ and the bound $C/h$ from \Eq{transferweight} suffices. Transfers bounded away from zero contribute $O_K(1)$.

Summing the shells above $\rho$ costs $O((r/\rho)^{1/4})$. Below $\rho$ the proof of Proposition~\ref{rankupper} gives $O(\sqrt{rs}\,\rho^2)$. Taking $\rho$ a sufficiently small fixed multiple of $r^{-1/9}s^{-2/9}$ gives $O(r^{5/18}s^{1/18})$. Together with \Eq{vrank:oneleg} this proves \Eq{vrank:estimate}.

\paragraph{Attaining the bound.}
We refine the momentum cells of Theorem~8 of the main text. Choose a normalised smooth product $g=\psi\otimes\eta$ on the separated patches of Theorem~\ref{translationthm} with $b=\langle g,Bg\rangle>0$, where $B=(T+T^\dagger)/2$. Write $E_P$ for the total four-momentum projections. The bounded density used in \Eq{translationbound} gives $\|E_P(\Delta)g\|^2\lesssim|\Delta|$.

Take $0<h\le A\le1$. Cover the directions of $\psi$ by $O(A^{-2})$ caps of radius $O(A)$ centred at directions $\vec e_i$ in its angular support. Choose a smooth partition of unity $\chi_i$ of bounded overlap there. Within each cap subdivide the first patch into cubes of side $O(h)$ by a second smooth partition $\xi_a$ of bounded overlap. At most $O(A^2h^{-3})$ cubes meet the packet in each cap, since even the $O(h)$ enlargement of the cap in the hard shell has volume $O(A^2)$. Put $\psi_{ia}=h^{-3/2}\chi_i\xi_a\psi$.

On the second patch use the two components perpendicular to $\vec e_i$ and $b_i(\vec k)=|\vec k|-\vec e_i\cdot\vec k$. Separation of the patches gives a uniform positive lower bound on $b_i$. The inverse coordinate $\vec e_i\cdot\vec k=(|\vec k_\perp|^2-b_i^2)/(2b_i)$ has uniformly bounded derivatives there. A partition $\zeta_{ij}$ with widths $h,h,Ah$ in these coordinates has bounded overlap for each $i$ and requires $O(A^{-1}h^{-3})$ cells. Put $\eta_{ij}=(Ah^3)^{-1/2}\zeta_{ij}\eta$. All localised packets have uniformly bounded norms.

Why can we use a finer subdivision in the last coordinate? For $\vec p,\vec p'$ in the same first cell,
\begin{equation}
 b_i(\vec p)-b_i(\vec p')=
 (\vec p-\vec p')\cdot\left(\frac{\vec p+\vec p'}{|\vec p|+|\vec p'|}-\vec e_i\right)
 =O(Ah).
\end{equation}
Thus the three components of $\vec P$ vary by $O(h)$ on a product cell and $P^0-\vec e_i\cdot\vec P=b_i(\vec p)+b_i(\vec k)$ by $O(Ah)$. These four coordinates have unit Jacobian. The total momentum of $w_{iaj}=\psi_{ia}\otimes\eta_{ij}$ lies in a region $\Delta_{iaj}$ of volume $O(Ah^4)$.

As $B$ commutes with $E_P$, Cauchy--Schwarz applied to $B^{1/2}w_{iaj}$ and $B^{1/2}E_P(\Delta_{iaj})g$ gives
\begin{equation}
 |\langle w_{iaj},Bg\rangle|^2\lesssim Ah^4\langle w_{iaj},Bw_{iaj}\rangle .
\end{equation}
The exact sum $g=\sqrt A\,h^3\sum_{i,a,j}w_{iaj}$ contains $O(A^{-1}h^{-6})$ terms. Put
\begin{equation}
 X_i=\sum_a\ket{\psi_{ia}}\bra{\psi_{ia}},\qquad
 Y_i=\sum_j\ket{\eta_{ij}}\bra{\eta_{ij}}.
\end{equation}
Another application of Cauchy--Schwarz gives
\begin{equation}
 b^2\lesssim \sum_{i,a,j}|\langle w_{iaj},Bg\rangle|^2
 \lesssim Ah^4\sum_i\operatorname{Re}\mathfrak B_T(X_i,Y_i).
\end{equation}
All terms in the last sum are nonnegative. For at least one cap the real part is $\gtrsim Ah^{-4}$. Both operators have uniformly bounded norms by bounded overlap within that cap. Indeed $\sum_a|\langle\psi_{ia},z\rangle|^2\lesssim\sum_a\|\mathbf1_{\supp\psi_{ia}}z\|^2\lesssim\|z\|^2$, and similarly on the second leg. The rank bounds give
\begin{equation}\label{vrank:lower}
 \|X_i\|_{\rm HS}\|Y_i\|_{\rm HS}\lesssim \sqrt A\,h^{-3},
 \qquad
 \frac{\operatorname{Re}\mathfrak B_T(X_i,Y_i)}
 {\|X_i\|_{\rm HS}\|Y_i\|_{\rm HS}}\gtrsim\frac{\sqrt A}{h}.
\end{equation}
For $r\le s\le r^4$ choose $A=(r/s)^{1/3}$ and $h=r^{-1/9}s^{-2/9}$. Then $h\le A$, $A^2h^{-3}=r$ and $A^{-1}h^{-3}=s$. To meet the rank bounds exactly, split the two families of packets in the selected cap into boundedly many groups of at most $r$ and $s$ members, respectively. Some pair of groups retains a fixed fraction of the real part and the same upper bounds on the norms. This proves the lower bound $cr^{5/18}s^{1/18}$. For $s\ge r^4$ the construction at $s=r^4$ already gives $c\sqrt r$.

\paragraph{The limiting summability condition.}
How far can we weaken the summability in Proposition~8 of the main text whilst keeping the same power of the singular values? For $1\le u\le\infty$ use the equivalent dyadic expression for the Schatten--Lorentz quasi-norm,
\begin{equation}
 \|X\|_{\mathcal S_{3/2,u}}\asymp
 \big\|\big(2^{2i/3}\sigma_{2^i}(X)\big)_{i\ge0}\big\|_{\ell^u},
\end{equation}
where singular values are in decreasing order, starting at index one. Under the hypotheses of Theorem~\ref{sharpsupp}, the estimate
\begin{equation}\label{vrank:lorentz}
 |\mathfrak B_T(X,Y)|\le C_K\|X\|_{\mathcal S_{3/2,u}}\|Y\|_{\mathcal S_{3/2,v}}
\end{equation}
holds on smooth finite-rank tests on every admissible product of boxes if and only if $1/u+1/v\ge1$.

Indeed, let $X_i,Y_j$ be the singular-value blocks with indices in $[2^i,2^{i+1})$, $[2^j,2^{j+1})$, respectively. The left and right singular vectors of nonzero singular values lie in the ranges of the operator and its adjoint, so each block respects the two individual box restrictions. With $a_i=2^{2i/3}\sigma_{2^i}(X)$ and $b_j=2^{2j/3}\sigma_{2^j}(Y)$, \Eq{vrank:estimate} in the two rank orderings gives
\begin{equation}
 |\mathfrak B_T(X_i,Y_j)|\lesssim 2^{-|i-j|/9}a_i b_j .
\end{equation}
Convolution with the summable sequence $2^{-|k|/9}$ is bounded on $\ell^v$. For $1/u+1/v\ge1$, $\ell^v\subseteq\ell^{u'}$ with $1/u+1/u'=1$. H\"older's inequality gives \Eq{vrank:lorentz}.

For necessity take $A=1$, $h=2^{-j/3}$ in the construction above. On the same fixed patches we obtain positive contractions $U_j,V_j$, after a fixed rescaling, of ranks $O(2^j)$ with $\operatorname{Re}\mathfrak B_T(U_j,V_j)\gtrsim 2^{4j/3}$. Put
\begin{equation}
 X^{(N)}=\sum_{j=1}^N 2^{-2j/3}U_j,\qquad
 Y^{(N)}=\sum_{j=1}^N 2^{-2j/3}V_j.
\end{equation}
Every cross term has nonnegative real part since $\tr[B(U_i\otimes V_j)]\ge0$. The diagonal terms alone therefore give $\operatorname{Re}\mathfrak B_T(X^{(N)},Y^{(N)})\gtrsim N$.

The summands at different scales need not have orthogonal ranges. Removing those with $j<k$ removes rank $O(2^k)$ and leaves an operator of norm $O(2^{-2k/3})$. By the variational characterisation of singular values, $\sigma_n(X^{(N)})\lesssim n^{-2/3}$ uniformly in $N$, and likewise for $Y^{(N)}$. Since the total ranks are $O(2^N)$, the two quasi-norms in \Eq{vrank:lorentz} are $O(N^{1/u})$ and $O(N^{1/v})$. This requires $1/u+1/v\ge1$. In particular the largest common class in this scale is $\mathcal S_{3/2,2}$.

\subsection{Singular reduced amplitudes}\label{supp:singular}

How much more regularity do we need if the reduced amplitude itself diverges at small momentum transfer? For identical bosons either outgoing particle may emerge along the first beam. Write $Q=|\vec p_1-\vec p_3|$, $Q'=|\vec p_1-\vec p_4|$. Retain the kernel \eqref{suppregular} with no further distributional terms, but replace local boundedness by
\begin{equation}\label{sing:majorant}
 |m|\le C_K\bigl(Q^{-\beta}+(Q')^{-\beta}\bigr),
 \qquad 0\le\beta<2,
\end{equation}
on the compact hard timelike boxes of \Sec{regulartransfer}. Here $m$ is as in \Eq{transferintegral}. A bound by $C_K Q^{-\beta}$ alone on \emph{every} such box would imply local boundedness by Bose symmetry. Indeed exchanging particles 3 and 4 gives the other bound, and $Q^2+(Q')^2\ge -(p_1-p_3)^2-(p_1-p_4)^2=M^2$.

\begin{proposition}\label{sing:criterion}
For $s,t\ge0$ the estimate \eqref{sobestimate} holds on every such box for every amplitude satisfying \Eq{sing:majorant} if and only if
\begin{equation}\label{sing:threshold}
 s+t\ge1+\beta,\qquad s>\beta-\tfrac12,\qquad t>\beta-\tfrac12 .
\end{equation}
For ranks at most $n$ the best constant in \Eq{HS} is $O_K(n^{(1+\beta)/3})$. Both thresholds are sharp even amongst unitary scalar Bose scattering operators commuting with the Poincar\'e group.
\end{proposition}

\begin{proof}
\emph{Which transfer matters?}---In the $(13),(24)$ pairing the contribution from a sufficiently small neighbourhood of $Q^\prime=0$ admits a Hilbert--Schmidt bound. There $Q$ is bounded away from zero. Outside this neighbourhood we can absorb the second term in \Eq{sing:majorant} into the first. Fix $\vec p_1=\vec p$, $\vec p_3=\vec l$ and write $\vec p_4=\vec p-\vec r$, $\vec p_2=\vec l-\vec r$. The energy constraint becomes
\begin{equation}
 |\vec p|+|\vec l-\vec r|-|\vec l|-|\vec p-\vec r|=0 .
\end{equation}
At $\vec r=0$ its gradient in $\vec r$ is $\widehat p-\widehat l$, uniformly separated from zero near the exchanged configuration by the mass bound. As in Proposition~\ref{rankupper}, the surface measure including the energy delta function inside $|\vec r|<\rho$ is $O_K(\rho^2)$. The same argument holds for fixed $p_2,p_4$. Summing dyadic shells with weight $|\vec r|^{-\beta}$ gives $O_K(\rho^{2-\beta})$ in either case. Cauchy--Schwarz on the surface now gives \Eq{HS} for this contribution.

For the direct singularity the weight in \Eq{transferweight} becomes $Q^{-1-\beta}$. The proof of Theorem~\ref{sharpsupp} applies if we can choose $0\le a,b<3/2$ with $a+b=1+\beta$, $a\le s$, $b\le t$. This is precisely \Eq{sing:threshold}. For unit Hilbert--Schmidt norms the same shell summation at fixed incoming or outgoing momenta gives, by the singular-value argument of Proposition~\ref{rankupper}, a bound $C_K n\rho^{2-\beta}$ below $\rho$. Above $\rho$ the bound is $C_K\rho^{-1-\beta}$. Take $\rho$ proportional to $n^{-1/3}$.

\emph{A unitary example.}---On the relative sphere with measure $\dd\Omega/8$ in \Eq{phasespace} take the real symmetric kernel
\begin{equation}
 K_\beta(\vec m,\vec m')=\tfrac12\bigl(
 |\vec m-\vec m'|^{-\beta}+|\vec m+\vec m'|^{-\beta}\bigr).
\end{equation}
Its angular integral is finite and independent of $\vec m$, so the corresponding operator $A$ is bounded by Schur's test. It acts on the even sector and vanishes on the odd one. The kernel of $A^2$ is bounded pointwise by $C_\beta K_\beta$. Indeed $K_\beta$ is comparable to the inverse $\beta$th power of the shorter chord between two unoriented axes. By the triangle inequality at least one of the two chords through an intermediate axis is at least half the original distance. Integrate the other factor. Induction gives the bound $C_\beta^{j-1}K_\beta$ for the kernel of $A^j$, $j\ge1$.

Choose a smooth $0\le\chi(M)\le1$ of compact positive mass support, equal to unity on an open interval. Put $S_{22}=\exp(\mathrm i\tau\chi(M)A)$ with $\tau>0$ small. This operator is unitary and Poincar\'e invariant since the angular kernel is rotation invariant. The series for $T=I-S_{22}$ has leading kernel $-\mathrm i\tau\chi K_\beta$ and remainder bounded by $C\tau^2\chi^2 K_\beta$.

For $q=p_1-p_3$ we have $P\cdot q=0$ with $P=p_1+p_2$, whence
\begin{equation}
 \frac{M^2}{(P^0)^2}Q^2\le -q^2
 =\frac{M^2}{4}|\vec m-\vec m'|^2\le Q^2 .
\end{equation}
The exchanged formula has $Q'$ and $|\vec m+\vec m'|$. Thus \Eq{sing:majorant} holds and, on small separated patches with $\chi=1$ used on both sides of the collision, $\operatorname{Re}(\mathrm i m)\ge c_K Q^{-\beta}$ almost everywhere.

\emph{The endpoints.}---Use the nonnegative tests of Proposition~\ref{forwardcriterion} at scale $h$, with transfer bump $\zeta(\vec q/h)$ supported away from the origin in the rescaled variable. The same change of variables gives a pairing of magnitude at least $ch^{2-\beta}$. The product of the Sobolev norms is $O(h^{3-s-t})$, forcing $s+t\ge1+\beta$. Replacing the second bump by a fixed cutoff equal to unity near zero preserves the lower bound and forces $s\ge\beta-1/2$. Interchange the legs for $t$.

If $s=\beta-1/2\ge0$, keep the second cutoff fixed and replace the first bump by the sum of $N$ successive terms
\begin{equation}
 u_j(\vec q)=h_j^{s-3/2}\zeta(\vec q/h_j),\qquad h_j=2^{-j},
\end{equation}
starting at a sufficiently large $j$. Each contributes at least a fixed positive constant to the rotated real part. For $k\ge j$, Fourier scaling gives
$|\langle u_j,u_k\rangle_{H^s}|\le C(h_k/h_j)^{3/2+s}$.
Indeed $\widehat u_j(\vec\xi)=h_j^{3/2+s}\widehat\zeta(h_j\vec\xi)$, and rescaling by $h_j$ leaves a bounded integral by rapid decay. The first kernel therefore costs $O(\sqrt N)$ in $H^s$, whereas the pairing grows at least as $N$. This excludes equality on either leg. For each fixed scale or finite sum the smooth finite tensor approximation of Proposition~\ref{forwardcriterion} applies.

\emph{Sharpness in rank.}---Cover a fixed smaller box on each leg by cubes of width $h$. On each cube take a nonnegative smooth bump equal to $h^{-3/2}$ on its double and supported on its triple. Sum the rank-one projections onto these bumps after normalisation, as in the proof of Theorem~8 of the main text. Bounded overlap gives rank $O(h^{-3})$ and Hilbert--Schmidt norm $O(h^{-3/2})$ on each leg. Each kernel is at least $ch^{-3}$ on the smaller box for $Q<ch$, reducing $c$ if necessary. At fixed incident momenta the regular surface through $\vec q=0$ has measure at least $c'h^2$ there, by the same uniform graph coordinates as in Proposition~\ref{rankupper}. The rotated real part is therefore at least $c''h^{-6}h^{2-\beta}$. Division by the two norms and the choice $h\asymp n^{-1/3}$ with ranks at most $n$ give the lower bound of order $n^{(1+\beta)/3}$.
\end{proof}

At $\beta=2$ the radial majorant on the outgoing sphere already gives a logarithmic divergence. The preceding estimates supply no prescription for the gravitational Born pole at zero transfer.

\section{Supertranslations, celestial support and spin}\label{charges}

In \Eq{mixed} it was the action on a one-particle state which we could not infer from the vacuum vector. Let us now examine that action in gravity. Suppose that we have determined the gravitational field accompanying one graviton. When we add a second graviton, can we leave the charge unchanged on a region of the celestial sphere containing neither momentum direction? Definition~1 in the main text concerns the vacuum expectation value of a commutator. Here we compare the full charge when we prepare the first graviton alone and when we prepare the pair, in both cases before scattering.

Consider a strongly continuous unitary representation of the standard Bondi--Metzner--Sachs (BMS) group on a separable Hilbert space, with the usual $C^\infty$ topology on the supertranslations. A supertranslation shifts the retarded time along the null generators of $\Scri^+$ by a smooth real weight $f$ on $\CS$, so that $u\mapsto u+f(z,\bar z)$. Let $U(f)$ implement this transformation. We assume a covariant joint spectral measure on charge profiles $\charge$, real distributions on the sphere, with phases $\mathrm{e}^{\mathrm{i}\charge[f]}$. The four translations are fixed by
\begin{equation}\label{translationcharges}
  U(\tau\,1)=\mathrm{e}^{\mathrm{i}\tau H},\qquad \charge[1]=P^0\ge0,\qquad \charge[n_i]=P^i .
\end{equation}
Here $n_i$ denotes a Cartesian component of $\vec{n}$. We use the full charges, including any contribution from gravitational memory. A measured value $q$ of $\charge[f]$ contributes a phase $\mathrm e^{\mathrm itq}$ to the overlap with the packet shifted by $tf$. Since the supertranslations commute, the shift leaves all charge probabilities unchanged. We assume neither positivity of $\charge[f]$ for general $f\geq 0$ nor finiteness of the moments of its probability law.

For timelike momentum $P^\mu$ let $B_P$ be the rotationless boost from $(M,\vec{0})$ to $P^\mu$, with $M=\sqrt{P^\mu P_\mu}$. Our convention is $(\Lambda f)(\vec{n}')=f(\vec{n})/\omega$ when $\Lambda^\mu{}_\rho q^\rho(\vec{n})=\omega q^\mu(\vec{n}')$. Put $f_P=B_P^{-1}f$ and denote the charge in the centre-of-momentum frame by $\charge_0$, so $\charge_0[f_P]=\charge[f]$. Its monopole is $M$ and its dipole vanishes. The only rotation-invariant possibility is $M\,\dd\Omega/(4\pi)$. In the original frame it gives
\begin{equation}
 L_P[f]=\frac{M}{4\pi}\int\dd\Omega\,f_P
 =\frac{M^4}{4\pi}\int_{\CS}\dd\Omega_{\vec{n}}\,\frac{f(\vec{n})}{[P^\mu q_\mu(\vec{n})]^3}.
 \label{collect}
\end{equation}
Indeed the inverse boost has scale $P^\mu q_\mu(\vec{n})/M$, with inverse first power in the test and inverse square in the solid angle. This is the familiar massive supertranslation kernel \cite{CampL,Camp,BH}. When the momentum is that of a pair we call this charge \emph{collective}, since it depends on the pair only through $P^\mu$. Write $E_{\col}$ for the spectral projection onto the value $\charge_0=M\,\dd\Omega/(4\pi)$ in rest coordinates.

\subsection{Finite spin and a transformation in a distant cap}\label{distantcap}

Let $\ket{w}$ be a nonzero normalisable timelike packet. If it contains only finitely many rest spins at almost every momentum, Theorem~11 of the main text gives
\begin{equation}\label{noeig}
 \bigl|\bra{w}U(tf)\ket{w}\bigr|<\langle w\vert w\rangle
 \qquad (f\ne0,\ t\ne0).
\end{equation}
Here $f$ may be supported in an arbitrarily small cap. In a normalised packet satisfying these hypotheses, the probability of a nonzero result is strictly positive for each such $f\ne0$. It need not be unity. Prabhu, Satishchandran and Wald~\cite[Sec.~6.3]{PSW} exclude nonvacuum eigenstates of the charge for tests of full support under Hadamard and decay assumptions. In \Eq{noeig} the restriction is on the Poincar\'e content of the packet.

We give the details of the projection argument since it will also allow us to dispense with the restriction to finitely many spins. Write $E_f$ for the spectral measure of the generator of $t\mapsto U(tf)$. By Theorem~10 of the main text $E_f(N)=0$ for every Borel set $N$ of Lebesgue measure zero with $0\notin N$. This statement concerns a packet in the full Lorentz representation. Thus a measurement may give a nonzero result even though each prescribed nonzero value has probability zero. A common phase for a single $t\ne0$, however, would confine the charge to a countable set, whence $E_f(\{0\})\ket{w}=\ket{w}$. We make this inference \emph{before} conditioning on four-momentum.

Transport the charge projections to rest coordinates as in \Sec{restproof}. At almost every $P$ write $E^0_h$ for the spectral measure of $\charge_0[h]$ and $V(R)$ for the rest rotations. Then $E^0_{f_P}(\{0\})\ket{w_P}=\ket{w_P}$ and covariance gives
\begin{equation}\label{rotate}
 \bigl[I-E^0_{Rf_P}(\{0\})\bigr]V(R)\ket{w_P}=0 .
\end{equation}
Fix a closed ball $B$ of rotations with nonempty interior and a number $\epsilon>0$. Let $\Pi_{B,\epsilon}$ project onto profiles for which $|\charge_0[Rf_P]|\ge\epsilon$ for every $R\in B$. This event is measurable since we can use a countable dense subset of $B$. For $R\in B$, \Eq{rotate} gives
\begin{equation}\label{projectedorbit}
 \Pi_{B,\epsilon}V(R)\ket{w_P}=0 .
\end{equation}
Unlike the projection in \Eq{rotate}, $\Pi_{B,\epsilon}$ is fixed as $R$ varies. For finite spin content the vector on the left is a finite sum of rotation matrix coefficients with vector coefficients, even in the presence of infinite multiplicities. Analyticity extends \Eq{projectedorbit} to every rotation, including the identity.

Take balls whose interiors form a countable basis and positive rational thresholds. Any profile with $\charge_0[Rf_P]\ne0$ for some $R$ belongs to one of the excluded events, by continuity. Thus $\charge_0[Rf_P]=0$ for every $R$ almost surely in each nonzero component under consideration. Averaging over $R$ gives $L_P[f]=0$.

At fixed $M>0$ the kernel in \Eq{collect} depends real analytically on $P$ on the mass shell, locally uniformly in $\vec n$. To check the large-rapidity limit in Sec.~VI~B of the main text, put $\beta=\tanh r$ and boost along $\vec k$. The kernel of $L_P/P^0$ is
\begin{equation}\label{unitkernel}
 k_\beta(\vec n)=\frac{(1-\beta^2)^2}{4\pi(1-\beta\,\vec k\cdot\vec n)^3},
 \qquad \int_{\CS}\dd\Omega_{\vec n}\,k_\beta(\vec n)=1 .
\end{equation}
As $\beta\uparrow1$ it tends uniformly to zero outside every neighbourhood of $\vec k$. Hence $L_P[f]/P^0\to f(\vec k)$. For $f\ne0$ the zero set of $L_P[f]$ has invariant measure zero on every shell. This contradicts the existence of a nonzero packet. The same argument works if the continuation of \Eq{projectedorbit} holds only on a measurable set of momenta carrying positive packet norm.

\emph{What can happen at fixed momentum?}---The uniform rest profile gives a definite charge for every test. Even a singular continuous component away from zero is possible at fixed momentum. Consider the directional charge \eqref{pair} in an $s$ wave. Let $C\subset(1/4,3/4)$ be closed, nowhere dense and of positive Lebesgue measure. Choose a smooth nonnegative function $a$ on $[0,1]$ vanishing precisely on $C$. One may sum positive bumps on the complement with coefficients decreasing sufficiently rapidly for convergence in $C^\infty$. Put
\begin{equation}\label{singularrest}
 G(y)=\int_0^y\dd s\,a(s),\qquad f(\vec n)=1+G(n_3^2).
\end{equation}
Every interval contains a subinterval on which $a>0$, so $G$ is strictly increasing. Yet $|G(C)|=\int_C\dd y\,a(y)=0$. Since $Y=m_3^2$ has probability density $1/(2\sqrt y)$ on $(0,1)$, the charge $M[1+G(Y)]$ lies in the set $M[1+G(C)]$ of Lebesgue measure zero with positive probability. Each individual value nevertheless has probability zero. The conditional law therefore has a singular continuous component. Boosts carry us out of this fibre.

For the cap example of Sec.~VI~C take $f$ positive in a round cap $D$ smaller than a hemisphere and zero outside. At rest, $D$ and $-D$ are disjoint, so the probability that neither beam enters $D$ is $1-2d$ with $d=|D|/(4\pi)$. There are open sets of axes for which a beam lies strictly inside $D$ and others for which both lie strictly outside its closure. Smaller open sets of each kind persist under all sufficiently small boosts. Multiplying the constant angular wavefunction by a nonzero square-integrable packet supported at such velocities and normalising gives $0<\|E_f(\{0\})\ket{w}\|^2<1$. Projecting onto zero charge preserves strictly positive energy, but need not preserve finite spin content.

At fixed rest momentum one can instead ask for the probability that \emph{some} test in a given cap detects the charge. A pure spin-$j$ vector obeys the sharp estimate
\begin{equation}
 \PP_w\{\charge_0|_D\ne0\}\ge d^{\,2j+1},\qquad d=|D|/(4\pi) , \label{cap}
\end{equation}
for a round cap $D$, with probabilities normalised by $\langle w\vert w\rangle$. The proof uses the concentration of a single rotation matrix element (\Sec{restproof}). To apply \Eq{noeig} to an insertion one must specify the vacuum as well. If the vacuum transforms by a phase for one nonzero test outside the insertion and that transformation commutes with the insertion on the vacuum, the prepared vector would have the same phase.

\subsection{Rest charges and the sharp cap estimate}\label{restproof}

A fixed rest momentum has zero shell measure. We give the construction needed in \Eq{rotate} and Appendix~B of the main text. In the timelike Poincar\'e decomposition use the invariant measure class on each future mass shell, and the double cover for half-integral spins. At $P=h(M,\vec0)$, put $k_h=B_P^{-1}h$. If $E_{M,P}$ denotes the conditional joint spectral measure, the transported system is
\begin{equation}\label{pullbackrest}
 A_M(h;C)=V(k_h)^{-1} E_{M,P}(hC)V(k_h),
\end{equation}
where $C$ is a Borel set of rest profiles and $(h\charge_0)[f]=\charge_0[h^{-1}f]$. The Wigner rotation of $g$ at $P$ is $k_{gh}k_h^{-1}$. Covariance therefore gives $A_M(gh;C)=A_M(h;C)$ for almost every $(M,h)$ at each fixed $g$.

Use a countable family of cylinder sets determining the charge law, each specified by conditions on finitely many charges $\charge_0[f]$, and a countable total family of measurable fibre vectors. Apply Fubini to their matrix elements in $(M,g,h)$, with the measure on invariant masses in the direct integral and Haar measure in both group variables. The change of variables $(g,h)\mapsto(gh,h)$ gives equality at almost every pair of group elements for almost every $M$. Thus for each such $M$ there is a common spectral measure $E_M^0$ with $A_M(h;\cdot)=E_M^0$ for almost every $h$. For each rest rotation $R$, $k_{hR}=k_h R$. Evaluating the transport at $h$ and $hR$ gives $E_M^0(RC)=V(R)E_M^0(C)V(R)^{-1}$. This construction also applies at one prescribed mass when the representation is given on that shell.

Let $F_D$ denote the projection on $\charge_0|_D\ne0$, defined with a countable dense family of tests in $D$. For a pure spin-$j$ vector $\ket{w}$, covariance gives
\begin{equation}\label{rotationaverage}
 \|F_D\ket{w}\|^2=\int\dd R\,\|F_{RD}V(R)\ket{w}\|^2 ,
\end{equation}
where $\dd R$ is normalised Haar measure. Pass to the joint spectral representation of the rest charges. For almost every profile $\charge_0$ the corresponding component of $V(R)\ket{w}$ is a finite vector-valued sum of spin-$j$ matrix coefficients, since the orbit of $\ket{w}$ spans a finite-dimensional space even with multiplicities. Choose any point of $\supp\charge_0$, nonempty because $\charge_0[1]=M$. Whenever $RD$ contains that point the charge is detected. The following lower bound for the integral over these rotations is independent of the chosen point, so no measurable selection is needed.

After left and right rotations this region is $0<\rho<d$ up to a set of Haar measure zero, where $\rho=\sin^2(\beta/2)$ and $\beta$ is the middle Euler angle. Integration over the full periods of the other two Euler angles diagonalises the magnetic indices. Each squared small rotation matrix element is proportional to
\begin{equation}\label{jacobiweight}
  \rho^a(1-\rho)^b|p_k(\rho)|^2,\qquad
 a=|m-m'|,\quad b=|m+m'|,
\end{equation}
with $2k+a+b=2j$ and $p_k$ the shifted Jacobi polynomial for this weight \cite{Wang}. We rescale the cap to the unit interval, dividing the rescaled polynomial by $d^k$ to preserve its leading coefficient. With $\rho=d\,x$ the restricted integral divided by $d^{2j+1}$ becomes the left side of
\begin{equation}\label{capestimate}
 \int_0^1\dd x\,x^a(d^{-1}-x)^b|d^{-k}p_k(dx)|^2
 \ \ge\ \int_0^1\dd x\,x^a(1-x)^b|p_k(x)|^2 .
\end{equation}
Indeed the weight on the left dominates the original weight. The two polynomials have the same leading coefficient and the Jacobi polynomial minimises the original norm at that coefficient by orthogonality. Integrating in $\charge_0$ proves \Eq{cap}.

Equality holds for the extremal entry $m=-m'=j$ in the left regular rotation representation with charge $M(1+\tfrac12\Delta_{S^2})\delta_{R \vec{e}_3}$ at $R$. This charge profile has zero dipole since $\Delta_{S^2}n_i=-2n_i$. Use the double cover for half-integral spin. For smooth examples replace the delta by a zonal approximate identity of shrinking support before applying the differential operator. The boundary of the cap has zero area, so the detection probabilities tend to the same infimum.

Can we use the same test for all the profiles which meet a cap? Assume $D$ open and choose an open subcap $D_0$ with $\overline{D_0}\subset D$. Choose nonnegative smooth bumps $\phi_n$ supported compactly in $D_0$ whose linear span detects every distribution nonzero there. This is possible by separability of the test space and decomposition of real tests into differences of nonnegative ones. Take independent variables $Y_n$ uniform on $[0,1]$ and choose $a_n>0$ decreasing sufficiently fast that $f=\sum_n a_nY_n\phi_n$ converges in $C^\infty$ for all choices of the coefficients, with $f\le\pi/M$.

If $\charge_0|_{D_0}\ne0$, condition on all but one variable for which $\charge_0[\phi_n]\ne0$. Then $\charge_0[f]\in2\pi\mathbb Z$ has probability zero. If $\charge_0|_{D_0}=0$, continuity gives $\charge_0[f]=0$. Apply Fubini using a positive weighted sum of the spectral laws of a countable dense family of unit vectors, with weights summing to one. A set of profiles has measure zero for this sum precisely when its spectral projection vanishes. Hence for one fixed test $f$ the spectral projection onto $\mathrm e^{\mathrm i\charge_0[f]}\ne1$ is exactly $F_{D_0}$. Exhausting $D$ by such subcaps gives
\begin{equation}\label{onedetector}
 \sup_{\substack{0\le f\le\pi/M\\ \supp f\subset D}}
 \PP_w\{\mathrm e^{\mathrm i\charge_0[f]}\ne1\}
 =\PP_w\{\charge_0|_D\ne0\}.
\end{equation}
This concerns detection of a phase, however small.

We can also bound the response from below while limiting the height of the test. Let $D'$ have half the angular radius of $D$, with area fraction $d'$. Choose a partition of unity $\chi_i$ subordinate to $K$ caps smaller than $D'$. For some $0\le f\le\pi/M$ supported in $D$,
\begin{equation}\label{phasedistance}
 \|(U(f)-1)\ket{w}\|\ge 2(d')^j\sqrt{\langle w\vert w\rangle}/K .
\end{equation}
Indeed, telescope the product of the $U(\pi\chi_i/M)$, equal to $-1$ at rest. By Cauchy--Schwarz the sum of the squared changes on $V(R)\ket{w}$ is at least $4\langle w\vert w\rangle/K$. For each term restrict the rotation integral to $R$ carrying $D'$ over the centre of its cap. The matrix estimate retains at least $(d')^{2j+1}$ of that integral. Each restricted set has measure $d'$, so taking the largest response and rotating its test back proves the bound.

\subsection{A cap avoided by a superposition of spins}

For a superposition of integer spins through $L$ the best common lower bound in \Eq{cap} is
\begin{equation}\label{concentration}
 \gamma_L(d)=\min_{0\ne p,\ \deg p\le L}
  \frac{\int_0^d\dd\rho\,|p(\rho)|^2}{\int_0^1\dd\rho\,|p(\rho)|^2}>0 .
\end{equation}
To see this, repeat the Euler angle integration in \Sec{restproof} before summing over $j$. In each magnetic sector the powers $a,b$ have equal parity and $2\deg p+a+b\le2L$. Absorb even powers in the polynomial. For odd powers replace $(a,b)$ by $(a+1,b-1)$, which tilts towards larger $\rho$ and decreases the fraction. The zero magnetic indices realise all polynomials in the sharpness example. In particular $\|(1-F_D)\Pi_{\le L}\|\le\sqrt{1-\gamma_L(d)}$. Taking adjoints of $(1-F_D)\Pi_{\le L}$ now gives
$\|\Pi_{>L}\ket{w}\|^2\ge\gamma_L(d)\langle w\vert w\rangle$ whenever $F_D\ket{w}=0$.

\emph{How fast can the high spins decrease?}---For a rest vector with $F_D\ket{w}=0$ and a test $f$ supported compactly inside $D$, the vector $(U(f)-I)V(R)\ket{w}$ vanishes near the identity, since a sufficiently small rotation still leaves the support of $R^{-1}f$ in $D$. We need the same uniqueness argument for a packet which is assumed to be insensitive to just \emph{one} test. In that case the vector known to vanish on an open set is \Eq{projectedorbit}.

Fix $P$ and suppose that the spin components of $w_P$ satisfy
\begin{equation}\label{quasispin}
 \|w_{P,j}\|\le C_P\exp[-b_P j/\log(\mathrm e+j)],
 \qquad C_P<\infty,\quad b_P>0 .
\end{equation}
For any bounded operator $T$ on the rest fibre and any vector $u$ there, consider $h(R)=\bra{u}T V(R)\ket{w_P}$ on $SU(2)\cong S^3$. Its spherical harmonic of degree $2j$ is $\bra{u}T V(R)\ket{w_{P,j}}$, of modulus at most $\|u\|\|T\|\|w_{P,j}\|$. The corresponding Laplacian frequency on the unit three-sphere is $\sqrt{2j(2j+2)}$. Thus \Eq{quasispin} implies the bound in the uniqueness theorem of Ganguly and Thangavelu~\cite[Theorem~3.4]{GT} with $\theta(s)=c_P/\log(\mathrm e+s)$ for sufficiently small $c_P>0$. Since $\int_1^\infty\dd s\,\theta(s)/s=\infty$, vanishing on a nonempty open set implies $h=0$ everywhere.

For $T=U(f)-I$ this excludes a nonzero rest vector avoiding the cap under the same spin bound. Indeed, invariance for all rotated tests and a partition of unity would imply invariance under all time translations at $M>0$. For $T=\Pi_{B,\epsilon}$ it extends \Eq{projectedorbit} from the interior of $B$ to every rotation. The argument of \Sec{distantcap} now gives \Eq{noeig} provided \Eq{quasispin} holds on a measurable set of momenta carrying positive packet norm. Neither constant need be uniform in $P$.

\emph{Sharpness of the logarithmic power.}---Choose a cap $D$ smaller than a hemisphere. In the axis representation \eqref{pair} start with an even, nonnegative smooth function of integral one supported outside $D\cup(-D)$ with a positive angular margin. Average successively over rotations about uniformly distributed axes through angles
\begin{equation}\label{spinangles}
 \alpha_l=\frac{b}{l\log^{1+\eta}(\mathrm e+l)},\qquad
 l=1,2,\ldots,\quad\eta>0 .
\end{equation}
Choose $b>0$ so that $\sum_l\alpha_l$ is less than half the margin. Each isotropic average multiplies spin $j$ by
\begin{equation}\label{spinmultiplier}
 \frac{\sin((j+1/2)\alpha_l)}{(2j+1)\sin(\alpha_l/2)} .
\end{equation}
For large $j$ and $l\le cbj/\log^{1+\eta}(\mathrm e+j)$ we have $j\alpha_l\ge1/c$. Taking $c$ sufficiently small makes the modulus in \Eq{spinmultiplier} at most $1/2$. All remaining factors have modulus at most one. The averages converge in $C^\infty$ since the total rotation angle is summable and the initial function is smooth. The limit retains its integral, is even and still avoids the cap with a positive margin. Its spin norms are bounded by $C\exp[-b'j/\log^{1+\eta}(\mathrm e+j)]$ for some $b'>0$.

Normalise this angular wavefunction in $L^2$ and multiply it in the rotationless boost coordinates by a normalised momentum packet of compact support at sufficiently small velocities. Both boosted directions then miss the \emph{same} cap $D$ in the original frame throughout the support of the packet. Thus $U(tf)\ket{w}=\ket{w}$ for every $t$ and every $f$ supported in $D$. This gives a normalisable counterexample to the proposed weakening of \Eq{quasispin} for each $\eta>0$.

\subsection{The distribution of spin after a supertranslation}\label{tower}

Let us return to the $s$ wave of two gravitons of equal helicity in Sec.~I~E of the main text. In the centre-of-momentum frame the beams point along $\pm\vec{m}$. Suppose, for the moment, that the measured charge is the particle contribution $M[f(\vec{m})+f(-\vec{m})]/2$~\cite{DH}. The axis is uniformly distributed in this state. The mean charge is therefore $M\int\dd\Omega\,f/(4\pi)$, precisely the value for a collective charge. With $f(\vec{n})=P_2(n_3)=(3n_3^2-1)/2$, however, the two variances are
\begin{equation}
 \frac{M^2}{2}\int_{-1}^{1}\dd x\,P_2(x)^2=\frac{M^2}{5}
 \qquad\text{and}\qquad 0 ,
 \label{variance}
\end{equation}
respectively. Rotational invariance of the state is perfectly compatible with a full charge which determines the axis. Under the supertranslation $tf$ with this quadrupole weight the directional charge multiplies the constant wave function by $\mathrm{e}^{\mathrm{i}tMP_2(m_3)}$. As $|t|$ increases this phase varies ever more rapidly over the sphere, whereas a collective charge supplies only a constant phase at rest.

More generally a supertranslation can mix infinitely many Poincar\'e spins \cite{CL,BH}. The list of allowed spins by itself tells us little about the accuracy of truncating a partial-wave expansion. Let us determine the fraction of a given packet that such a truncation retains.

Take an arbitrary normalised timelike packet $\ket{w}$, with no spin bound. Write $X_i f_P$ for the derivative of the rotated rest test about the $i$th Cartesian axis at zero angle. Here $t$ measures the strength of the chosen supertranslation. For the spin $j$ measured in $\ket{w_t}=U(tf)\ket{w}$ the following limit is in the sense of weak convergence of probability measures,
\begin{equation}
 \frac{j+1/2}{|t|}\ \xrightarrow[|t|\to\infty]{\text{in distribution}}\
 B_f=\left(\sum_{i=1}^3|\charge_0[X_i f_P]|^2\right)^{1/2}.
 \label{spin}
\end{equation}
We fix a Poincar\'e subgroup to define the rest rotations. In the \emph{original} packet we sample the momentum and the charge jointly and evaluate $B_f$ in the corresponding centre-of-momentum frame. Thus $B_f$ is the magnitude of the first variation of the charge when we rotate the test. The scale $1/|t|$ arises because a rotation of this order produces a finite change of the phase $t\charge_0[f_P]$.

Indeed, rotate the rest frame through $r/t$ about a uniformly distributed axis $\vec{n}$. On spin $j$ the average is scalar with normalised character $\sinc((j+1/2)r/t)/\sinc(r/(2t))$, where $\sinc x=\sin x/x$ and $\sinc 0=1$. Before averaging, the operator in the original expectation is, at each momentum,
\begin{equation}\label{conjugation}
 U(-tf_P)V(R)U(tf_P)=U\big(t(Rf_P-f_P)\big)V(R).
\end{equation}
As $|t|\to\infty$ the last rotation tends strongly to the identity and its test difference tends smoothly, after multiplication by $t$, to $r\sum_i n_iX_i f_P$. Strong continuity and bounded convergence give $\E_w\sinc(rB_f)$ on averaging over $\vec{n}$. Multiplying by the common character denominator gives convergence of ordinary characteristic functions in $\R^3$, since an isotropic vector of length $b$ has characteristic function $\sinc(rb)$ at radius $r$. L\'evy's theorem followed by passage to the radius proves \Eq{spin}. Conjugating the rotation subgroup by a fixed $U(h)$ replaces $\ket{w}$ in this argument by $U(-h)\ket{w}$. This preserves the probability distribution of the charges, so the limiting distribution is unchanged even though the spin probabilities at finite $t$ need not be.

Write $Z_f$ for the projection onto $B_f=0$. For every smooth real $f$ and every normalised timelike packet there exists a nonnegative integrable function $\rho^B_{w,f}$ on $(0,\infty)$ such that, for every Borel set $I\subset(0,\infty)$,
\begin{equation}\label{spb:law}
 \PP_w\{B_f\in I\}=\int_I\dd b\,\rho^B_{w,f}(b),
 \qquad \PP_w\{B_f=0\}=\|Z_f\ket w\|^2 .
\end{equation}
We establish this assertion below. Identifying the probability at zero with the probability of a collective charge requires a further argument.

In particular, take a real analytic $f$ outside the span of $1,n_1,n_2,n_3$ and let $J_t\to\infty$ with $J_t/|t|\to0$. Then
\begin{equation}
 \lim_{|t|\to\infty}\|\Pi_{j\le J_t}\ket{w_t}\|^2
 =\|E_{\col}\ket{w}\|^2 .\label{cut}
\end{equation}
The event $B_f=0$ concerns the first angular variation of the charge. It is distinct from the event $\charge[f]=0$ in Theorem~10 of the main text. A specially chosen test in a single rest frame might miss a nonuniform charge. Boosting the same analytic test through a mass shell removes this degeneracy almost everywhere. If $B_f=0$ with positive probability, weak convergence of the probability measures alone does not determine the probability in intervals shrinking to zero. On the collective subspace the transformation is scalar at each momentum, so that the spin distribution of this part is unchanged. This gives exactly the lower bound needed at $B_f=0$ (Sec.~VII~C and Appendix~B of the paper). In contrast to \Eq{noeig}, the analytic test in \Eq{cut} cannot be confined to a proper cap.

\subsubsection{The distribution at positive values of the rescaled spin}

Can a set of positive values of $B_f$ of Lebesgue measure zero carry any probability? We shall vary the momentum and orientation of a given charge together. This allows us to use the Lorentz Casimir even though the angular derivatives in \Eq{spin} involve only rotations.

Fix a profile $\charge$ with timelike momentum $P$, put $\eta=B_P^{-1}\charge$ and let $G$ be the connected Lorentz group. For $h\in G$ define
\begin{equation}\label{spb:orbit}
 \Phi(h)=\eta[h f],\qquad
 D_X\Phi(h)=\left.\frac{\dd}{\dd s}\Phi(\mathrm e^{sX}h)\right|_{s=0}.
\end{equation}
The orbit of the smooth real test $f$ is smooth in $C^\infty(\CS)$, so the distribution $\eta$ may be applied after any number of differentiations. Write $D_i=D_{X_i}$ for rotations and $F_i=D_{K_i}$ for boosts. Put $Y_i=D_i\Phi$ and $u=|Y|^2/2$. For the transformed profile $g\charge$, the rest charge is $W\eta$, where $W=B_{gP}^{-1}gB_P$ is a rotation. Bringing $W$ past the three rotation generators merely rotates their axes, whilst $W^{-1}B_{gP}^{-1}=B_P^{-1}g^{-1}$. Thus
\begin{equation}\label{spb:wigner}
 B_f(g\charge)^2=2u(B_P^{-1}g^{-1}).
\end{equation}

We show that at any point where $u>0$ some derivative of $u$ of order one through four is nonzero. Indeed, for $\Omega=\sum_i(F_i^2-D_i^2)$ the test identity in Eq.~(191) of the main text applied to $hf$ gives $\Omega\Phi=3\Phi$. The fields in \Eq{spb:orbit} are right invariant, so
\begin{equation}\label{spb:brackets}
 [D_i,D_j]=-\sum_k\epsilon_{ijk}D_k,\qquad
 [D_i,F_j]=-\sum_k\epsilon_{ijk}F_k.
\end{equation}
In particular $[D_i,\Omega]=0$ and $\Omega Y_i=3Y_i$. To compare the changes of $Y$ under rotations and boosts introduce the matrices
\begin{equation}\label{spb:matrices}
 A_{ij}=D_jY_i,\qquad T_{ij}=F_jY_i,\qquad
 S=AA^{\mathsf T}-TT^{\mathsf T},\qquad A_{\mathrm s}=\tfrac12(A+A^{\mathsf T}).
\end{equation}
Writing $Cv=Y\times v$ for $v\in\R^3$, we obtain from \Eq{spb:brackets} and the product rule
\begin{equation}\label{spb:trace}
 A-A^{\mathsf T}=-C,\qquad \tr S=6u-\Omega u .
\end{equation}

Suppose that all derivatives of $u$ of orders one through four vanish at a point with $b=|Y|>0$. There $A^{\mathsf T}Y=T^{\mathsf T}Y=0$, whence $A_{\mathrm s}Y=SY=0$. We shall differentiate \Eq{spb:trace} twice along the vector field $\mathcal V=\sum_iY_iD_i$ before restricting the matrices to $Y^\perp$.

Since $CY=0$, we have $\mathcal VY_i=D_i u$ everywhere. Commuting $\mathcal V$ past $D_j$ and $F_j$ gives
\begin{equation}\label{spb:rotate}
 \begin{aligned}
 \mathcal VA_{ij}&=D_jD_i u-(A^2+AC)_{ij}
                  =D_jD_i u-(AA^{\mathsf T})_{ij},\\
 \mathcal VT_{ij}&=F_jD_i u-(AT+TC)_{ij}.
 \end{aligned}
\end{equation}
In $\mathcal V(TT^{\mathsf T})$ the two terms containing $C$ cancel. Consequently $\mathcal VS=-AS-SA^{\mathsf T}$ up to terms which, together with their first derivatives, vanish at the chosen point. By \Eq{spb:trace}, $\tr S=3b^2$ there and its first two derivatives along $\mathcal V$ vanish. Hence
\begin{equation}\label{spb:twice}
 \begin{aligned}
 0&=-\tfrac12\mathcal V\tr S=\tr(A_{\mathrm s} S),\\
 0&=\tfrac12\mathcal V^2\tr S
   =\tr\big[(AA^{\mathsf T}+A_{\mathrm s} A+A^{\mathsf T}A_{\mathrm s})S\big]
   =\tr\big[(3A_{\mathrm s}^2-C^2/4)S\big].
 \end{aligned}
\end{equation}
On $Y^\perp$ we have $C^2=-b^2 I$. Let $s_1,s_2$ be the eigenvalues of $A_{\mathrm s}$ on this plane, ordered by increasing absolute value. Substituting $A_{\mathrm s}^2=(s_1+s_2)A_{\mathrm s}-s_1s_2 I$ into \Eq{spb:twice} gives $s_1s_2=b^2/12$. Thus the eigenvalues have the same sign. They cannot coincide since $\tr(A_{\mathrm s} S)=0$ and $\tr S=3b^2$. In an orthonormal eigenbasis on the plane these two trace identities now give
\begin{equation}\label{spb:incompatible}
 3b^2\le S_{11}=\frac{3b^2s_2}{s_2-s_1}
 \le (AA^{\mathsf T})_{11}=s_1^2+\frac{b^2}{4}\le\frac{b^2}{3}.
\end{equation}
This contradiction proves the assertion.

At a critical point with $u>0$, let $k$ be the least positive order of a nonvanishing derivative. Some derivative of order $k-1$ then vanishes with nonzero gradient. Its regular zero set is a smooth hypersurface. Taking a countable atlas and $2\le k\le4$ covers the positive critical set by countably many such hypersurfaces. Elsewhere on $u>0$ we can use $\sqrt{2u}$ as a local coordinate. Since $g\mapsto B_P^{-1}g^{-1}$ is a diffeomorphism, \Eq{spb:wigner} now gives Haar measure zero to the set of $g$ with $B_f(g\charge)\in N$ for every Lebesgue-null Borel set $N\subset(0,\infty)$.

Finally let $E$ be the joint spectral measure on the timelike sector, $A_N=\{\charge:B_f(\charge)\in N\}$ and $\mu_w$ the charge law in $\ket w$. The integrand below is jointly measurable since the profile evaluations at fixed tests are measurable and the varying tests can be approximated measurably from a countable dense family in $C^\infty(\CS)$. For a compact identity neighbourhood $K$ in $G$, covariance and Tonelli's theorem give
\begin{equation}\label{spb:average}
 \int_K\dd g\,\|E(A_N)V(g)\ket w\|^2
 =\int\dd\mu_w(\charge)\int_K\dd g\,{\boldsymbol 1}_{A_N}(g\charge)=0 ,
\end{equation}
where $V(g)$ implements $g$. For half-integral spins we integrate on the double cover. Strong continuity gives zero at the identity. This proves \Eq{spb:law}, with probability $\|Z_f\ket w\|^2$ at zero.

\subsubsection{How many partial waves does the quadrupole require?}

Consider the directional charge with variance $M^2/5$ in \Eq{variance}. At fixed rest momentum let us apply the character argument of \Eq{spin} to a constant equal-helicity wave function and $f(\vec{n})=P_2(n_3)$. On the unit sphere the gradient of $MP_2(x)$ has length $3M|x|\sqrt{1-x^2}$, where $x=m_3$ is uniform on $[-1,1]$. Hence for $0\le a\le3/2$,
\begin{equation}
 \lim_{|t|\to\infty}\PP\{j\le aM|t|\}=1-\sqrt{1-2a/3}.
 \label{example}
\end{equation}
Indeed the excluded interval of $|x|$ has endpoints whose squares sum to one and whose product is $a/3$. To retain a fraction $1-\epsilon$ with $0<\epsilon<1$ one therefore needs a cut-off of $\tfrac32(1-\epsilon^2)M|t|$ to leading order. A collective charge, by contrast, leaves the wave in $j=0$.

How much probability remains if the cut-off grows more slowly than $M|t|$? Put $T=M|t|$ and $z=3T/2$. Reversing the sign of $t$ complex conjugates the angular wavefunction and leaves the spin probabilities
\begin{equation}\label{spq:pj}
 p_j(T)=(2j+1)\left|\frac12\int_{-1}^1\dd x\,P_j(x)\,\mathrm e^{\mathrm iTP_2(x)}\right|^2
\end{equation}
unchanged. Only even spins occur. We wish to sum these probabilities up to a cut-off $J$ which tends to infinity more slowly than $T$. The interval retained in the variable $j/T$ then shrinks to a point, so \Eq{example} alone gives no relative error estimate.

Rotate the quadrupole axis from $\vec a$ to $\vec b$ through an angle $\alpha$. By the addition theorem for spherical harmonics the overlap of the two wavefunctions is
\begin{equation}\label{spq:overlap}
 \sum_{j\ge0}p_j(T)P_j(\cos\alpha)
 =\int_{S^2}\frac{\dd\Omega_{\vec m}}{4\pi}\,
 \mathrm e^{\mathrm iz[(\vec b\cdot\vec m)^2-(\vec a\cdot\vec m)^2]}
 =\int_0^1\dd x\,J_0\bigl(z(1-x^2)\sin\alpha\bigr).
\end{equation}
Indeed, the quadratic form has eigenvalues $0,\pm\sin\alpha$. Taking a unit eigenvector with eigenvalue zero as polar axis and writing $x$ for the polar cosine, the azimuthal average of $\exp[\mathrm iz(1-x^2)\sin\alpha\cos(2\phi)]$ gives the ordinary Bessel function $J_0$.

To extract the partial sum, write $j_l$ for the spherical Bessel function,
\begin{equation}\label{spq:plane}
 \mathrm i^l j_l(s)=\frac12\int_{-1}^1\dd y\,\mathrm e^{\mathrm isy}P_l(y).
\end{equation}
Expand $\mathrm e^{\mathrm is\vec n\cdot\vec k}$ in Legendre polynomials and average $\vec k$ over the equator, with $\vec n$ of polar angle $\alpha$. The addition theorem replaces $P_l(\vec n\cdot\vec k)$ by $P_l(\cos\alpha)P_l(0)$. Thus
\begin{equation}
 J_0(s\sin\alpha)=\sum_{n\ge0}(4n+1)c_n j_{2n}(s)P_{2n}(\cos\alpha),
 \qquad c_n=(-1)^nP_{2n}(0)=4^{-n}\binom{2n}{n}.
\end{equation}
The expansion converges uniformly for bounded $s$. Transferring the spherical Laplacian twice to the plane wave bounds the terms of positive degree $l$ by $O((2l+1)/[l(l+1)]^2)$ uniformly on such intervals. Put $m=\lfloor J/2\rfloor$, $L=2m+1$, $D=Lc_m$ and $A_m(s)=\sum_{n=0}^m(4n+1)c_n j_{2n}(s)$. The recurrence for $yP_l(y)$ in \Eq{spq:plane} gives
$(2l+1)j_l'=l j_{l-1}-(l+1)j_{l+1}$, with the first term absent for $l=0$. Since $2nc_n=(2n-1)c_{n-1}$, all but the last term cancel in $A_m'$, giving
\begin{equation}
 A_m'=-D j_L,\qquad A_m(0)=1,\qquad A_m(\infty)=0.
\end{equation}
The last limit follows by the Riemann--Lebesgue lemma applied to \Eq{spq:plane}. In particular $D\int_0^\infty\dd s\,j_L(s)=1$. For $0\le s\le z$ the fraction of $x\in[0,1]$ for which $z(1-x^2)\le s$ is $1-\sqrt{1-s/z}$. Hence, by \Eq{spq:overlap},
\begin{equation}\label{spq:sum}
 \PP\{j\le J\}=\int_0^1\dd x\,A_m\bigl(z(1-x^2)\bigr)
 =D\int_0^\infty\dd s\,j_L(s)F(s/z),
 \qquad F(u)=1-\sqrt{\max(1-u,0)}.
\end{equation}
Here we first integrate over $0\le s\le z$ and then add $A_m(z)$, so the improper integral requires no interchange of conditionally convergent integrals.

Put $\lambda=\sqrt{L(L+1)}$. We shall replace $F(s/z)$ in \Eq{spq:sum} by $F(\lambda/z)$, uniformly for $\lambda\le z/4$. The Legendre equation in \Eq{spq:plane} and Plancherel give, respectively,
\begin{equation}\label{spq:ode}
 (s^2-\lambda^2)j_L=-(s^2j_L')',
 \qquad
 \int_0^\infty\dd s\,j_L(s)^2=\frac{\pi}{2(2L+1)}.
\end{equation}
Choose a smooth cut-off $\chi$ equal to one on $[0,1/2]$ and zero on $[3/4,\infty)$. For the part of the difference near $\lambda$, put
\begin{equation}
 h(s)=\chi(s/z)\frac{F(s/z)-F(\lambda/z)}{s^2-\lambda^2}.
\end{equation}
The apparent singularity is removable. Factoring out $s-\lambda$ leaves a smooth divided difference of $F$ on $[0,3/4]$, so $|h^{(k)}(s)|\le C_k/[z(s+\lambda)^{k+1}]$ for $0\le k\le2$. Integrating twice by parts in \Eq{spq:ode}, with the boundary terms at zero vanishing on account of the factor $s^2$, bounds this contribution to the error by
\begin{equation}
 D\left|\int_0^\infty\dd s\,j_L(s)(s^2h')'\right|
 \le\frac{CD}{z}\int_0^\infty\dd s\,\frac{|j_L(s)|}{s+\lambda}
 \le\frac{C'}{z\sqrt L}.
\end{equation}
We used Cauchy--Schwarz and $D=O(\sqrt L)$ by Stirling's formula.

For $s\ge z/2$ let $u=sj_L$ and $q=1-\lambda^2/s^2\ge3/4$. Then $u''+qu=0$ and $(u'^2+qu^2)'=q'u^2\ge0$. This energy tends to one at infinity, as is seen by integrating \Eq{spq:plane} by parts at fixed $L$, which gives $u=\sin(s-L\pi/2)+O_L(s^{-1})$ and $u'=\cos(s-L\pi/2)+O_L(s^{-1})$. Thus $|u'|\le1$ uniformly in $L$ on this interval. Since $1/(sq)$ decreases to zero, one integration by parts gives
\begin{equation}
 \left|\int_a^\infty\dd s\,j_L(s)\right|
 =\left|\int_a^\infty\dd s\,\frac{u''(s)}{s q(s)}\right|
 \le\frac{2}{a q(a)},\qquad a\ge z/2.
\end{equation}
The remaining weight $(1-\chi(s/z))[F(s/z)-F(\lambda/z)]$ has uniformly bounded variation, including at $s=z$. Its contribution to the error is therefore $O(D/z)$. We conclude that
\begin{equation}\label{spq:uniform}
 \PP\{j\le J\}=1-\sqrt{1-\lambda/z}
 +O\left(\frac{\sqrt L}{z}\right),\qquad \lambda\le z/4.
\end{equation}
Since $\lambda=J+O(1)$, the probability retained is asymptotic to $J/(3T)$ whenever $J\to\infty$ and $J/T\to0$.

\subsubsection{How many perturbations can be exceptional?}

Let $g$ be a real analytic weight with a nonzero harmonic of degree $l\ge2$. We shall find a smooth $f_0$ for which \Eq{cut} fails at infinitely many values of $\lambda$ in the family $f_0+\lambda g$.

In this example and the one below we use a representation on a whole future mass shell of prescribed mass $M>0$. Write $P=Mv$ and use the measure $\dd V\,\dd\Omega_{\vec m}$ on $H^3\times S^2$. A Lorentz transformation $\Lambda$ carries $(P,\vec m)$ to $(\Lambda P,B_{\Lambda P}^{-1}\Lambda B_P\vec m)$, where the second entry denotes the action of the rest rotation. A supertranslation $f$ multiplies the wavefunction by $\exp(\mathrm i\charge_{0,\vec m}[f_P])$. For either rest profile used below, $\charge_{0,R\vec m}=R\charge_{0,\vec m}$, the monopole is $M$ and the dipole vanishes. Thus the actions are covariant and give the prescribed four-momentum. The Lorentz action is strongly continuous by density of continuous functions of compact support, and the phases by bounded convergence.

Take the directional profile $\charge_{0,\vec m}=M(\delta_{\vec m}+\delta_{-\vec m})/2$ and restrict to even angular wavefunctions. Choose mutually disjoint pairs of antipodal caps of radii $c\,2^{-k}$, $k\ge1$, with $c>0$ sufficiently small. In each pair take a smooth cut-off $\chi_k$ supported inside the caps and equal to one on the concentric caps of half the radius. Rescaling a fixed bump gives $\|\chi_k\|_{C^r}\le C_r2^{kr}$. Consequently
\begin{equation}\label{spz:perturb}
 f_0=-g\sum_{k=1}^\infty 2^{-k^2}\chi_k
\end{equation}
converges in $C^\infty$. For $\lambda=2^{-k^2}$ the weight vanishes throughout the smaller pair. Choose a nonzero even angular wavefunction supported strictly inside this pair and a momentum packet of compact support at sufficiently small velocities. Both boosted beams then remain inside the smaller caps. Normalise the product. Every shift with this weight leaves the packet unchanged, so a diverging cut-off retains probability tending to one. Yet $E_{\col}=0$ in this representation. The exceptional parameters can therefore accumulate at zero.

\subsubsection{How slowly may the spin cut-off grow?}

For an arbitrary smooth real $f$, suppose that $J_t/|t|\to0$ and $J_t\ge c|t|^\delta$ for some $c>0$ and $0<\delta<1$. We claim that
\begin{equation}\label{spz:power}
 \lim_{|t|\to\infty}\|\Pi_{j\le J_t}U(tf)\ket w\|^2=\|Z_f\ket w\|^2 .
\end{equation}

Why does the vanishing of the first angular derivatives suffice? At almost every $P$, for each smooth real $h$, the rest projections of \Sec{distantcap} satisfy
\begin{equation}\label{spz:derivative}
 E^0_h(\{0\})\le E^0_{X_i h}(\{0\}).
\end{equation}
Indeed, for each profile the zeros with nonzero derivative of $s\mapsto\charge_0[R_i(s)h]$ are isolated, where $R_i(s)$ rotates through $s$ about axis $i$. Integrate the probability of this event over a bounded interval about zero. Fubini gives zero, whilst rotation covariance and strong continuity make the probability continuous in $s$. It therefore vanishes at $s=0$.

Start with $h=X_j f_P$ and iterate \Eq{spz:derivative}. There are only countably many words in the three rotations. Thus on $Z_f$ almost every profile satisfies $\charge_0[X_{i_1}\cdots X_{i_k}f_P]=0$ for every $k\ge1$. Choose an integer $N$ with $N\delta>1$. For a rotation $R$ through $r/J_t$ about a fixed axis, Taylor's theorem gives
\begin{equation}\label{spz:taylor}
 t\charge_0[Rf_P-f_P]=O\bigl(|t|J_t^{-N}\bigr)\longrightarrow0 .
\end{equation}
The constant may depend on the profile and momentum. We apply bounded convergence to the phases. Repeating the character argument of \Eq{spin} at this angle gives convergence of $(j+1/2)/J_t$ to zero in probability in the transformed $Z_f$ component, normalised if nonzero. On the complementary component \Eq{spin} itself gives vanishing probability below $J_t$, since $B_f$ has no probability at zero there.

Writing $\Pi_t=\Pi_{j\le J_t}$ and $U_t=U(tf)$ we obtain
\begin{equation}\label{spz:norm}
 \|\Pi_t U_t\ket w-U_tZ_f\ket w\|^2
 =\|(I-\Pi_t)U_tZ_f\ket w\|^2+
 \|\Pi_tU_t(I-Z_f)\ket w\|^2\longrightarrow0 .
\end{equation}
This proves \Eq{spz:power} without assuming that $Z_f$ commutes with the spin projections.

\emph{Can we dispense with the lower bound on $J_t$?}---Use now the full angular space on the mass shell above and the profile of \Sec{restproof},
\begin{equation}\label{spz:profile}
 \charge_{0,\vec m}=M(1+\tfrac12\Delta_{S^2})\delta_{\vec m}.
\end{equation}
Take the closed nowhere dense set $C\subset(1/4,3/4)$ of positive measure, $G$ and $f(\vec n)=1+G(n_3^2)$ as in \Eq{singularrest}. In constructing $G'$ use smooth bumps supported compactly in the complement of $C$, summing in $C^\infty$. Then $G$ is strictly increasing, although all its positive-order derivatives vanish on $C$.

Write $B_P q(\vec m)=a_P(\vec m)q(\vec n)$ and $y_P(\vec m)=n_3^2$. Thus
\begin{equation}\label{spz:boost}
 f_P(\vec m)=a_P(\vec m)\bigl[1+G(y_P(\vec m))\bigr],
 \qquad a_P(\vec m)=\frac{P^0+\vec P\cdot\vec m}{M}.
\end{equation}
Multiply a nonzero momentum packet of compact support by the indicator of $y_P(\vec m)\in C$ and normalise. This gives a nonzero vector since the boost acts on the sphere by a diffeomorphism and $C$ has positive length. At each such $\vec m$ we can hold $G(y_P)$ constant when taking angular derivatives of any order. The operator $1+\Delta_{S^2}/2$ annihilates the dipole of $a_P$ and all its rotational derivatives of positive order. Hence
\begin{equation}\label{spz:phase}
 Z_f\ket w=\ket w,\qquad
 \charge_{0,\vec m}[f_P]=P^0\bigl[1+G(y_P(\vec m))\bigr]
 \quad\text{on the support of the packet}.
\end{equation}

Although stationary to every order, the phase varies from one orientation to another. For any fixed $J$,
\begin{equation}\label{spz:average}
 \lim_{T\to\infty}\frac1T\int_0^T\dd t\,
 \|\Pi_{j\le J}U(tf)\ket w\|^2=0 .
\end{equation}
Indeed, at each momentum the angular projection has a bounded kernel, a finite sum of products of spherical harmonics. In the double angular integral the time average of the relative phase factor tends to zero unless $y_P(\vec m)=y_P(\vec m')$, by strict monotonicity of $G$. Each level set has zero area. Bounded convergence in the angles and domination by $\|w_P\|^2$ in the momentum integral give \Eq{spz:average}.

Choose successively $t_k\to\infty$ with $Mt_k\ge k^k$ such that the probability of $j\le k$ at $t_k$ is less than $1/k$. Put $J_t=k$ for $t_k\le|t|<t_{k+1}$. Then $J_t\to\infty$ and $J_t/|t|\to0$, yet along $t_k$ the retained probability tends to zero whilst $\|Z_f\ket w\|^2=1$.

\subsubsection{What survives at fixed spin?}\label{fixed:sect}

In \Eq{spz:average} we averaged over the strength of the supertranslation. Can we dispense with this average? We shall prove Eq.~(B14) of the main text for an arbitrary normalisable timelike packet $\ket w$ and smooth real weight $f$. The integration over four-momentum is essential.

Let $K$ be the rest rotation group, or its double cover, with normalised Haar measure. Write $\xi=(P,\eta)$ for the total momentum and rest charge $\eta=\charge_0$. Resolve their joint spectral measure $E$ using a finite positive measure $\nu$ with the same null sets as $E$. For instance, sum the charge laws of a countable dense family of unit vectors with weights $2^{-n}$, $n\ge1$. By covariance, a set of measure zero and every Lorentz transform of it have measure zero. A particular packet need not have this property.

To compare two orientations of the same charge, represent $\ket w$ by the function $R\mapsto V(R)\ket w$ in $L^2(K;\cH)$. This is an isometry. In the charge representation put
\begin{equation}\label{fixed:lift}
 u_\xi(R)=(V(R)w)_\xi,\qquad
 \Phi_\xi(R)=\eta[Rf_P],\qquad
 (V(R)U(tf)w)_\xi=\mathrm e^{\mathrm it\Phi_\xi(R)}u_\xi(R).
\end{equation}
The last equality follows by rest rotation covariance. These formulas are identities of square-integrable functions, with no pointwise choice of wavefunction required. Since $V(S)$ acts on the lifted packet by $R\mapsto RS$, the spin cut-off acts on the rotation argument alone. Denote this projection by $\mathsf P_J$. Its kernel is
\begin{equation}\label{fixed:kernel}
 K_J(R,R')=\sum_{j\le J}(2j+1)\overline{\chi_j(R^{-1}R')},
\end{equation}
where $\chi_j$ is the character of spin $j$. Orthogonality of rotation matrices gives
\begin{equation}\label{fixed:prob}
 p_J(t)=\int\dd\nu(\xi)\,
 \bigl\|\mathsf P_J\bigl(\mathrm e^{\mathrm it\Phi_\xi}u_\xi\bigr)\bigr\|^2 .
\end{equation}
Here the norm includes integration over $K$. In the double integral for this quadratic form the scalar kernel is bounded at fixed $J$. Even for infinite multiplicity its product with the scalar product of the two fibre vectors is absolutely integrable, with integral of its modulus bounded by $\|K_J\|_\infty\|w\|^2$ by Cauchy--Schwarz.

\emph{The relative phase.}---The difference between the two charge values is $D[f]=\Phi_\xi(R)-\Phi_\xi(R')$, where
\begin{equation}\label{fixed:difference}
 D=B_P(R^{-1}\eta-(R')^{-1}\eta).
\end{equation}
Although each charge has timelike four-momentum, $D$ vanishes on every translation. We need absolute continuity of the distribution of $D[f]$ away from zero. We cannot deduce it from the two separate charge distributions.

Under a Lorentz transformation $g$ write $W=B_{gP}^{-1}gB_P$. The simultaneous change
\begin{equation}\label{fixed:action}
 (P,\eta,R,R')\longmapsto(gP,W\eta,WRW^{-1},WR'W^{-1})
\end{equation}
takes $D$ to $gD$ and preserves the null sets of $\dd\nu(\xi)\,\dd R\,\dd R'$. Indeed the last two changes preserve Haar measure at each momentum, whilst the first two preserve the measure class by covariance.

Let $N$ be a Lebesgue-null Borel set and $X$ any rotation or boost generator. For each $D$ the function $s\mapsto D[\exp(sX)f]$ can be used as a local coordinate wherever its derivative is nonzero. Hence it belongs to $N$ with nonzero derivative only on a set of $s$ of length zero. Integrate over a bounded interval of $s$ and over the configurations in \Eq{fixed:action}. By Fubini the exceptional event has measure zero for almost every $s$, hence also at $s=0$ by invariance of null sets. Thus, almost everywhere,
\begin{equation}\label{fixed:null}
 D[f]\in N\ \Longrightarrow\ D[Xf]=0\ \Longrightarrow\ D[X^2f]=0 ,
\end{equation}
where the second implication uses the same argument with $Xf$ and $\{0\}$. Apply this to all six generators. By Eq.~(191) of the main text, $3D[f]=0$ on the event on the left, up to a null set. This proves the required absolute continuity off zero.

Multiplication by the integrable kernel and wavefunction factors in \Eq{fixed:prob} preserves absolute continuity there. The Riemann--Lebesgue lemma therefore removes the entire contribution with $D[f]\ne0$ as $|t|\to\infty$.

\emph{Equal charge values.}---For fixed $\xi$ let $C_{\xi,q}=\{R:\Phi_\xi(R)=q\}$ and let $\mathcal A_\xi$ consist of the at most countably many $q$ for which $C_{\xi,q}$ has positive Haar measure. For almost every pair with equal values, both rotations belong to one of these sets, by Fubini. Hence
\begin{equation}\label{fixed:limit}
 \lim_{|t|\to\infty}p_J(t)
 =\int\dd\nu(\xi)\sum_{q\in\mathcal A_\xi}
 \left\|\mathsf P_J\bigl(\mathbf1_{C_{\xi,q}}u_\xi\bigr)\right\|^2 .
\end{equation}
The sum is measurable by its expression as the double integral restricted to $\Phi_\xi(R)=\Phi_\xi(R')$. The positive-measure condition itself is measurable by integration of the indicator of this equality in $R'$.

As $J\to\infty$, the projections increase strongly to the identity. By monotone convergence and disjointness of the levels,
\begin{equation}\label{fixed:iter}
 \lim_{J\to\infty}\lim_{|t|\to\infty}p_J(t)
 =\int\dd\nu(\xi)\int_K\dd R\,
 \mathbf1_{\{\Phi_\xi(R)\in\mathcal A_\xi\}}\|u_\xi(R)\|^2
 =\|A_f\ket w\|^2 .
\end{equation}
Indeed, by covariance the indicated restriction of $u_\xi(R)$ is exactly $(V(R)A_fw)_\xi$. Rotating the profile merely translates the argument of $\Phi_\xi$ in $K$, preserving the measures of all its levels. No commutation of $A_f$ with the spin projections is required.

In \Eq{spz:phase} each prescribed charge value within the packet at fixed $P$ requires a prescribed value of $y_P$, a set of angular area zero. The packet therefore misses almost surely the countably many levels of positive area. Thus $A_f\ket w=0$ although $Z_f\ket w=\ket w$. By \Eq{fixed:iter} even the ordinary limit at every fixed $J$ in that example is zero.

\subsubsection{What fails at a prescribed rest momentum?}

Consider the particle charge $M(\delta_{\vec m}+\delta_{-\vec m})/2$ at $P=(M,\vec0)$ on the space of even angular functions. With normalised area measure, $x=|m_3|$ is uniform on $[0,1]$. We shall construct a packet for which the probability of spin zero has time average zero but no limit.

Starting with $[1/4,3/4]$, remove from the middle of each remaining interval at step $k\ge1$ a gap of length $c4^{-k}$. For sufficiently small $c>0$ the closed remainder $C$ has positive length. Across every gap of generation $k$ let $H$ increase by $2^{-k^3}$, using a fixed smooth nondecreasing step, constant near its endpoints, rescaled to the gap. Sum the steps, starting at zero. The sum converges in $C^\infty$ since the norm of the $r$th derivative at generation $k$ is at most $C_r2^k4^{kr}2^{-k^3}$. All positive-order derivatives vanish on $C$, but $H$ is injective there since any two distinct points are separated by a gap.

Take $f(\vec n)=H(|n_3|)$, smooth since $H$ is constant near zero, and $w=\mathbf1_C(x)/\sqrt{|C|}$. Then
\begin{equation}\label{fixed:return}
 p_0(t)=\frac1{|C|}\left|\int_C\dd x\,\mathrm e^{\mathrm itMH(x)}\right|^2 .
\end{equation}
The time average vanishes by injectivity on $C$ and bounded convergence in the double integral. But at $Mt_k=2\pi\,2^{k^3}$ the first $k$ generations contribute integer multiples of $2\pi$ to the phase on $C$. The remaining phase is bounded there by $2\pi\sum_{l>k}2^{l-1+k^3-l^3}\to0$. Thus $p_0(t_k)\to|C|$. At one prescribed momentum the boosts in \Eq{fixed:action} are unavailable.

\subsubsection{How much regularity must the weight have?}

For a single fixed weight to distinguish the collective component as in \Eq{cut}, the real analyticity assumed in Theorem~13 of the main text can be weakened. Let $f$ be real with some nonzero harmonic of degree $l\ge2$. It suffices that the $L^2$ norms of its harmonic components satisfy, for some $b>0$,
\begin{equation}\label{fixed:quasi}
 \|f_l\|_2\le C\exp[-bl/\log(\mathrm e+l)].
\end{equation}
This bound implies smoothness. By Appendix~B.2 of the main text, at almost every $P$ the function $\Phi_\xi$ is nonconstant for every nonuniform $\eta$. We need to exclude a set of stationary orientations of positive Haar measure.

Suppose such a set exists and let $R_0$ be a density point. Every positive-order derivative of $\Phi_\xi$ vanishes there. Indeed, a first nonzero Taylor polynomial of any component of its differential would exclude a cone of positive relative volume from the stationary set. We shall show that the derivatives at $s=0$ determine $\phi(s)=\Phi_\xi(R_0\exp(sX))$ for every rotation generator $X$.

Put $Y=\operatorname{Ad}_{B_P}X$. Differentiating $r$ times gives $\phi^{(r)}(s)=\eta[R_0\exp(sX) B_P^{-1}Y^r f]$. For fixed $P,\eta,X$ its modulus is bounded uniformly in $s$ by a constant times $\|Y^rf\|_{H^m(S^2)}$ for some integer $m$, by the finite order of $\eta$ and Sobolev embedding. A Lorentz generator maps degrees through $l$ to degrees through $l+1$, with $L^2$ operator norm on this subspace at most $C_Y(l+1)$ by Eq.~(190) of the main text. Hence
\begin{equation}\label{fixed:DC}
 \sup_s|\phi^{(r)}(s)|
 \le C^{r+1}\sum_{l\ge0}(1+l+r)^{r+m}\mathrm e^{-bl/\log(\mathrm e+l)}
 \le C' A^r r!\,[\log(\mathrm e+r)]^r .
\end{equation}
For the last estimate split at $l=r$. Above $r$ absorb the fixed polynomial and a summable factor in half the exponential. The maximum of $x^r\exp[-bx/(2\log(\mathrm e+x))]$ occurs at $x=O(r\log(\mathrm e+r))$. Stirling's estimate now gives \Eq{fixed:DC}.

For the logarithmically convex sequence $M_r=r![\log(\mathrm e+r)]^r$, the ratios $M_{r-1}/M_r$ are of order $1/[r\log(\mathrm e+r)]$. Their sum diverges. The Denjoy--Carleman theorem~\cite[Theorem~3.6]{Rainer} applied to $\phi-\phi(0)$ therefore gives $\phi(s)=\phi(0)$ for all $s$. Every rotation is an exponential. This contradicts nonconstancy and proves $Z_f=E_{\col}$ under \Eq{fixed:quasi}.

The logarithmic power is sharp as a guarantee for a whole class of weights. With power $1+\epsilon$, $\epsilon>0$, apply the averages in Eqs.~\eqref{spinangles} and~\eqref{spinmultiplier} to a nonnegative smooth weight of integral one supported strictly inside a small cap. Keep the total rotation angle smaller than the margin. The resulting weight has the weaker decay and is still supported in the cap. A normalisable packet of two particles whose rays miss this cap is unchanged by all these shifts although its charge is noncollective.

\subsubsection{Can a finite set of particle directions distinguish the two limits?}

When two massless particles account for the entire charge, we have $A_f=Z_f$ for \emph{every} smooth real $f$. Consequently, however slowly the cut-off tends to infinity, provided $J_t/|t|\to0$ it recovers the entire stationary component. We shall determine when this component is present.

Write $\vec n_1,\vec n_2$ for the particle directions in the original frame. The gradient of $|\vec p|f(\vec p/|\vec p|)$ with respect to $\vec p$ is $\vec F(\vec n)=f(\vec n)\vec n+\nabla f(\vec n)$, where the spherical gradient is regarded as a tangent vector in $\R^3$. At fixed total four-momentum the allowed variations of the three-momenta are $\vec u,-\vec u$ with $\vec u\cdot(\vec n_1-\vec n_2)=0$. Rest rotations span these variations. Thus stationarity is equivalent to
\begin{equation}\label{finjet:pair}
 \vec F(\vec n_1)-\vec F(\vec n_2)=a(\vec n_1-\vec n_2).
\end{equation}
The directions are distinct, so $a$ is given on this set by projecting the left side onto $\vec n_1-\vec n_2$ and dividing the scalar product by $|\vec n_1-\vec n_2|^2$.

Even at prescribed $M>0$ the pair of directions has the product area measure class off the diagonal in the full two-particle space. Indeed, the two energies are positive and $2E_1E_2(1-\vec n_1\cdot\vec n_2)=M^2$ determines $E_2$ smoothly given $E_1$ and the directions. We may therefore differentiate \Eq{finjet:pair} in either direction at density points of its solution set. Here and below a smooth function vanishing on a measurable set has every derivative zero at its density points, since a first nonzero Taylor polynomial would exclude a cone of positive relative volume.

Since $\dd\vec F(\vec u)=(\nabla^2 f+fI)\vec u$ is tangent, taking the scalar product with $\vec n_i$ after differentiation in $\vec n_i$ gives $\dd_i a=0$. Taking the tangent trace gives $a=f+\Delta_{S^2}f/2$ at both points. Put
\begin{equation}\label{finjet:tau}
 \tau_f(\vec n)=\left(f+\tfrac12\Delta_{S^2}f,\,
 \nabla f-\tfrac12\vec n\,\Delta_{S^2}f\right).
\end{equation}
Thus almost everywhere stationarity is equivalent to $\tau_f(\vec n_1)=\tau_f(\vec n_2)$, the converse following directly from \Eq{finjet:pair}. By Fubini the common value $(a,\vec b)$ must almost surely be one of the countably many values attained on sets of positive area. The charge then equals $aP^0+\vec b\cdot\vec P$. At almost every fixed $P$ only countably many charge values occur on the stationary set up to null sets. Hence $Z_f\le A_f$.

In particular, $Z_f\ne0$ in this space precisely when $f$ agrees with a translation $a+\vec b\cdot\vec n$ on a set of positive area. Indeed $f(\vec n)=a+\vec b\cdot\vec n$ wherever $\tau_f=(a,\vec b)$, and agreement on a set implies agreement of the derivatives at its density points.

\emph{What changes if we admit derivatives of point charges?}---Consider a nonzero covariant spectral system supported on the Lorentz orbit of a real rest profile $\eta=\sum_{i=1}^N\eta_i$, where each $\eta_i$ is supported at a single point $\vec m_i$ and these points are distinct. Put $a_i=\eta_i[1]$, $\vec v_i=\eta_i[\vec n]$. Then
\begin{equation}\label{finjet:criterion}
 A_f=Z_f\ \text{for every smooth real }f
 \quad\Longleftrightarrow\quad
 (\vec v_i=0\ \Longrightarrow\ a_i=0)\ \text{for each }i .
\end{equation}

Write $h=B_PR$ and $F=h^{-1}f$, and denote the transformed direction by $\pi_i(h)=h\cdot\vec m_i$. We may work with Haar measure on the connected Lorentz group. Indeed, averaging a faithful scalar spectral measure over the group with a strictly positive integrable density preserves its null sets by covariance. From any point of the orbit the averaged measure is equivalent to the image of Haar measure. In the coordinates $(P,R)$ this gives shell measure times normalised rotation measure before passage to the orbit.

At density points of the stationary set, differentiating $\eta[XF]=0$ by right multiplication of $h$ gives
\begin{equation}\label{finjet:words}
 \eta[XDF]=0
\end{equation}
for every infinitesimal rest rotation $X$ and every word $D$ in the Lorentz generators, including the empty word.

We first isolate the derivatives at each point. In a stereographic chart with $z(\vec m_i)=z_i$ write $u=(1+|z|^2)F$ and regard $\eta_i$ as acting on $u$ by division by $1+|z|^2$ first. Translations correspond to the span of $1,z,\bar z,z\bar z$. The action on $u$ by inverse transformation is $u(z)\mapsto |cz+d|^2u((az+b)/(cz+d))$ with $ad-bc=1$. Thus the complexified generators include, with $w=z-z_i$,
\begin{equation}
 E=\partial_z,\qquad H_i=w\partial_z-\tfrac12,\qquad \mathcal K_i=w^2\partial_z-w
\end{equation}
and their conjugates. Each point functional on $u$ is a finite sum of evaluations $J^i_{rs}u=(\partial_z^r\partial_{\bar z}^s u)(z_i)$. Indeed, if derivatives through its order vanish there, localisation by a shrinking smooth cut-off gives zero by Taylor's theorem. Now
\begin{equation}
 J^i_{rs}\mathcal K_i=r(r-2)J^i_{r-1,s},\qquad
 J^i_{rs}H_i=(r-\tfrac12)J^i_{rs}.
\end{equation}
Here $J^i_{-1,s}=0$. At another point $z_j$ the leading term of $J^j_{rs}\mathcal K_i$ is $(z_j-z_i)^2J^j_{r+1,s}$.

Fix $i$ and choose $X$ moving $\vec m_i$. If the functional at $i$ has a term with $s\le1$, composing with $X$ raises the largest $r$ amongst such terms by one with nonzero coefficient. No term with $s\ge2$ can lower to $s=1$. Compose $\eta X$ successively on the right with sufficiently high powers of $\mathcal K_j$ for $j\ne i$. Each power kills the current functional at $j$ whilst raising that largest $r$ at $i$. Compose further with $E^2$ and isolate a surviving term with $r\ge2$, $s\le1$ by polynomial interpolation in $H_i,\bar H_i$. Applying $\mathcal K_i,\overline{\mathcal K}_i$ lowers its indices to $(2,0)$. By \Eq{finjet:words} this derivative of $u$ vanishes, as do all derivatives obtained by raising either index with $E,\bar E$. Reality gives the conjugate assertion. Thus the full Taylor series agrees with that of a translation. If no term has $s\le1$, reality implies $r,s\ge2$ throughout. The same argument starting at maximal $r$ isolates $(2,2)$ and all higher mixed derivatives. At such a site $a_i=0$ and $\vec v_i=0$. It contributes zero to $\eta[DF]$ for every $D$, since neither index can cross from two to one.

Returning to the original frame, at each site of the first kind $f$ agrees to all orders with the translation of coefficients $\tau_i=(\tau_i^0,\vec\tau_i)=\tau_f(\pi_i(h))$. All positive-order derivatives of $\tau_f$ vanish there. On translations the words $D$ span all four by four matrices, since the boosts send $1$ to $-n_j$ and $n_k$ to $-\delta_{jk}$ for a boost along $j$. Their products generate the matrix units. The change of frame acts by the same invertible matrix on all translation coefficients. Thus \Eq{finjet:words}, varying $X$ and $D$, gives
\begin{equation}\label{finjet:tensor}
 \sum_i\vec v_i\otimes\tau_i=0,\qquad
 \eta[F]=\sum_i\frac{a_i}{M}\bigl(P^0\tau_i^0+\vec P\cdot\vec\tau_i\bigr).
\end{equation}
Indeed, by taking rank-one matrices on translations in \Eq{finjet:words}, contraction of the first sum with any linear functional on its second factor gives a vector annihilated by all infinitesimal rotations. The dipole contributions therefore cancel in the second equality, and the monopole of the transformed translation is $(P^0\tau_i^0+\vec P\cdot\vec\tau_i)/M$.

It remains to exclude cancellations amongst linearly dependent $\vec v_i$. Retain the sites with $\vec v_i\ne0$. Suppose the stationary density points at which some retained $\tau_i$ has a level set of zero area form a set $D_0$ of positive measure. Centre group coordinates at a density point of $D_0$ and choose separate angular coordinates making $L_i=\dd\pi_i(0)$ satisfy $L_iL_i^{\mathsf T}=I$. The Lorentz group acts transitively on ordered pairs of distinct directions. Thus $(L_i,L_j)$ is onto for $i\ne j$, whence $\|L_jL_i^{\mathsf T}\|<1$.

Write $h=\Psi_i(x,y)$ in coordinates $x=\pi_i(h)$ and $y$ the orthogonal projection of the group coordinates onto $\ker L_i$. Then $\partial_x\Psi_i(0)=L_i^{\mathsf T}$. For $|x|<r$, $|y|<\delta r$, choosing $\delta$ and then $r$ small, every $\pi_j\Psi_i$, $j\ne i$, takes values in the radius-$r$ ball, contracts distances in $x$ by a common factor $c<1$ and is uniformly submersive in $y$.

Call $x$ good at $i$ if more than three quarters of its $y$-ball gives $h\in D_0$. The bad set has area $o(r^2)$ by density. For two good points at $i$ choose a common $y$ giving both configurations in $D_0$ and all their other projections good. This is possible since each bad projection excludes only $o(r^4)$ of the $y$-ball, uniformly in $x$, by changing two $y$ coordinates using an invertible minor.

Let $\omega(d)$ be the supremum of $|\tau_f(x)-\tau_f(x^\prime)|$ over all charts and pairs of good points in the same chart at distance at most $d$. Subtracting \Eq{finjet:tensor} at these two configurations gives $\omega(d)\le C\omega(cd)$. Yet $\omega(d)\le C_k d^k$ for every $k$ by flatness at good points. Choose $Cc^k<1$ and iterate. Thus $\omega=0$. Each good set has positive area, contradicting the defining property of $D_0$ at a configuration with all projections good.

Under the right side of \Eq{finjet:criterion} only retained sites enter the charge in \Eq{finjet:tensor}. Its stationary values at almost every $P$ are therefore countable up to null sets, proving $A_f=Z_f$.

Conversely, suppose $\vec v_i=0$ but $a_i\ne0$. Near $\vec m_i$ take $f=G(y)$ in a local angular coordinate $y$, with $G$ strictly increasing and flat to every positive order on a closed set of positive length as in \Eq{singularrest}. Choose $y(\vec m_i)$ to be a density point of this set. Cut off smoothly away from this patch, missing the other sites. For $h$ near the identity with $y(\pi_i(h))$ in that set, the weight agrees to all orders there with a constant. Its inverse transform agrees with a translation. Hence the response is stationary and $\eta[F]=a_i P^0 G(y(\pi_i(h)))/M$. These configurations have positive measure, yet each such value has zero measure within them at fixed $P$, since $R\mapsto y(\pi_i(B_PR))$ is a submersion. They therefore miss almost surely the countably many values of positive rotation measure. Thus $A_f\ne Z_f$.

For a functional of order at most one, $\vec v_i=a_i\vec m_i+\vec b_i$ with $\vec b_i$ tangent. Hence order two, realised in \Eq{spz:profile}, is minimal amongst finitely supported profiles.

\subsubsection{Sharp growth of the spin cut-off}

How slowly can we increase the cut-off if we know only the regularity of the weight? Put $T=E_\ast|t|$ with any fixed reference energy $E_\ast>0$. Take $J_t\to\infty$ with $J_t=o(T)$. Then \Eq{spz:power} holds for every weight in the indicated class, every representation under consideration and every normalisable timelike packet if and only if
\begin{equation}\label{rates:threshold}
 \begin{aligned}
 C^\infty:\qquad &\liminf_{|t|\to\infty}\frac{\log J_t}{\log T}>0,\\
 \text{Gevrey of order }s>1:\qquad
 &\liminf_{|t|\to\infty}\frac{J_t}{(\log T)^{s-1}}>0 .
 \end{aligned}
\end{equation}
For a particular packet neither lower bound need be necessary. Here the Gevrey condition bounds derivatives of order $r$ by $C A^r(r!)^s$ in analytic coordinates on compact subsets.

We have already proved sufficiency in the smooth case. To include the Gevrey endpoint consider, for a fixed rotation axis, $\phi(\theta)=\charge_0[R(\theta)f_P]$. This has the same Gevrey order, by analytic composition and the finite order of $\charge_0$. The constants may depend on the momentum and profile. Put $p=1/(s-1)$ and let $D$ be the closed set on which every positive-order derivative of $\phi$ vanishes. On $Z_f$ the origin belongs to $D$ almost surely by \Eq{spz:derivative}. Almost surely it is also a density point of $D$. Indeed, for each profile the exceptional points of $D$ have length zero. Averaging over this rotation subgroup and using covariance, as in the proof of \Eq{spz:derivative}, excludes the exceptional event at zero.

Consequently $\sup_{|\theta|\le a}\operatorname{dist}(\theta,D)=o(a)$, since otherwise gaps of length comparable to $a$ would persist near zero. Taylor expansion of $\phi'$ from the nearest point of $D$ gives
\begin{equation}\label{rates:flat}
 |\phi'(\theta)|\le C\exp[-c\,\operatorname{dist}(\theta,D)^{-p}] .
\end{equation}
Indeed, at distance $d$ minimise $C(Ad)^r(r!)^{s-1}$ by taking $r$ of order $d^{-p}$. Thus $t[\phi(r/J_t)-\phi(0)]\to0$ for each fixed $r$ even when $J_t$ is an arbitrarily small positive multiple of $(\log T)^{s-1}$. The character argument following \Eq{spz:taylor} applies unchanged.

\emph{Necessity.}---Use \Eq{spz:profile} at fixed mass $M=E_\ast$. Write $e=P^0/M$, and use the boosted direction $\vec n$ of \Eq{spz:boost} as angular variable. Put $x=n_3$. Take a nonzero smooth momentum packet of compact support in $1<e<\infty$. We shall restrict its angular support to $x\in C$, a positive-length subset of $[-1/2,1/2]$, and normalise. The weight will be $1+G(x)$ with every positive-order derivative of $G$ zero on $C$. As in \Eq{spz:phase} this gives $Z_f\ket w=\ket w$ and the phase $\exp(\mathrm itMe[1+G(x)])$.

If the relevant bound in \Eq{rates:threshold} fails, choose a subsequence $t_k$, write $T_k=M|t_k|$, $L_k=1+\lfloor J_{t_k}\rfloor$, and take
\begin{equation}\label{rates:grid}
 \epsilon_k=\epsilon\,2^{-k},\qquad h_k=\epsilon_k/L_k,\qquad d_k=\epsilon_k h_k ,
\end{equation}
with $\epsilon>0$ small. We may arrange $k=o(\log T_k)$ and, respectively,
\begin{equation}\label{rates:cost}
 \log(1/d_k)=o(\log T_k)
 \quad\text{or}\quad d_k^{-p}=o(\log T_k).
\end{equation}
At each scale divide the interval into cells of length between $h_k/2$ and $h_k$. Remove an open gap of width $d_k$ about each internal division point. The total length lost is $O(\sum_k\epsilon_k)$. Let $C$ be the remainder.

Construct $G'$ by adding nonnegative bumps in the gaps, each of integral at least $T_k^{-1/2}$ at scale $k$. In the smooth case rescale a fixed bump to integral $T_k^{-1/2}$. The derivatives of order $r$ at this scale are bounded by $C_rT_k^{-1/2}d_k^{-r-1}$, summable by \Eq{rates:cost}. In the Gevrey case use, on a gap $(a,b)$,
\begin{equation}\label{rates:bump}
 2^{-k}u(x-a)u(b-x),\qquad
 u(y)=
 \begin{cases}\exp(-y^{-p}),&y>0,\\0,&y\le0.\end{cases}
\end{equation}
Cauchy's estimate on a circle of radius $c_p y$ gives $|u^{(r)}(y)|\le r!(c_p y)^{-r}\exp(-c y^{-p})$. Maximising over $y$ gives the required Gevrey bound uniformly in the gap width. The gaps at each scale are disjoint. Integration over the middle third gives a lower bound $c2^{-k}d_k\exp(-C d_k^{-p})\ge T_k^{-1/2}$ after passing to a sufficiently sparse subsequence. In both constructions the series and all derivatives converge uniformly and $G'$ is flat on $C$.

Let $\Pi=\Pi_{j\le J_{t_k}}$. Decompose the transformed packet into pieces $w_i$ supported in the successive cells of scale $k$. On any such strip $I$, restricting the operator norm to the compact momentum support,
\begin{equation}\label{rates:strip}
 \|\Pi\mathbf1_I\|^2=\|\mathbf1_I\Pi\|^2\le C L_k h_k .
\end{equation}
Indeed, at fixed momentum a function $v$ in the angular range of $\Pi$ satisfies $\|\nabla_{\vec m}v\|_2\le L_k\|v\|_2$. On a slightly larger equatorial band the fundamental theorem of calculus applied to the azimuthal integral of $|v|^2$ bounds its supremum in $x$ by $C\|v\|_2(\|v\|_2+\|\nabla_{\vec m}v\|_2)$. The coordinate changes are uniformly regular on the momentum support. Thus equal and adjacent cells contribute at most $3\sum_i\|\Pi w_i\|^2=O(\epsilon_k)$.

For the remaining pairs $|G(x)-G(x')|\ge T_k^{-1/2}$. Hold $\vec n,\vec n'$ and the direction of $\vec P$ fixed and integrate once by parts in $e$. The indicators are independent of $e$. The angular projection kernel and its first $e$-derivative are $O(L_k^2)$ and $O(L_k^3)$ respectively, by the spherical harmonic addition theorem and Cauchy--Schwarz applied to the differentiated harmonics. The packet envelope and Jacobians have bounded derivatives. Integrating the bound over all remaining pairs gives
\begin{equation}\label{rates:failure}
 \|\Pi U(t_k f)\ket w\|^2
 \le C(\epsilon_k+L_k^3 T_k^{-1/2})\longrightarrow0 .
\end{equation}
This proves necessity with one fixed packet and weight for the prescribed cut-off.

\subsubsection{May the perturbation tend to zero?}

Let $g$ be real analytic with a nonzero harmonic of some degree $l\ge2$, $f_t=f_0+\lambda_t g$ with $\lambda_t\to0$, and $S_t=T|\lambda_t|$. For a prescribed $J_t\to\infty$, recovery of $\|E_{\col}\ket w\|^2$ in \Eq{cut} with $f_t$ in place of $f$ holds universally for $f_0$ in either class of \Eq{rates:threshold} precisely when
\begin{equation}\label{rates:perturb}
 J_t=o(S_t)
 \quad\text{and $S_t$ satisfies \Eq{rates:threshold} in place of $J_t$.}
\end{equation}

On $I-Z_{f_0}$ the character argument at angle $r/t$ gives \Eq{spin} with response $B_{f_0}>0$ almost surely. On $Z_{f_0}-E_{\col}$ use instead $r/(t\lambda_t)$. The phase difference due to $f_0$ tends to zero by \Eq{spz:taylor} or \Eq{rates:flat} at scale $S_t$. Thus $(j+1/2)/|t\lambda_t|$ converges in distribution to $B_g$, positive almost surely on this component. Both components lose their entire probability below $J_t$. The collective component retains its norm in the limit.

For a given $f_0$ with $A_{f_0}=Z_{f_0}$ the first condition alone suffices. Indeed, the iterated limit of Appendix~B makes the spin tail of $U(tf_0)Z_{f_0}\ket w$ arbitrarily small above a sufficiently large fixed spin for all sufficiently large $|t|$. Rotations tending to the identity therefore change this vector by $o(1)$ in norm, by uniform continuity on the finitely many retained spin representations. Apply the character argument to $U(t\lambda_tg)$ with this varying initial vector. Its joint charge law is independent of $t$.

For necessity, if $S_t\le C J_t$ along a subsequence, take $f_0=0$ and the mass-shell representation above with rest density $M[1+\delta P_2(\vec m\cdot\vec n)]/(4\pi)$ in direction $\vec n$. A constant angular wavefunction with compact momentum support acquires a phase whose angular gradient in $\vec m$ is bounded by $C'\delta S_t$ for $\delta>0$. The norm above the cut-off is then at most $C'\delta S_t/J_t$ by the angular Laplacian. Choose $\delta$ sufficiently small. The charge is noncollective but the retained probability stays bounded away from zero.

Suppose next that $J_t=o(S_t)$ but the lower bound on $S_t$ fails. Return to \Eq{spz:profile}. We shall cancel the perturbation successively on finer angular patches. At each direction $\vec y$ choose an ordinary translation $q_{\vec y}=a+\vec b\cdot\vec n$ matching the value, gradient and Laplacian of $g$ there. Explicitly,
\[
 a=g(\vec y)+\tfrac12\Delta g(\vec y),\qquad
 \vec b=\nabla g(\vec y)-\tfrac12\vec y\,\Delta g(\vec y).
\]
At $\vec n=\vec y$ the charges of $g$ and $q_{\vec y}$ coincide, since the boost acts conformally and the value, gradient and Laplacian of their difference vanish there. Hence on a cell of diameter $O(h)$ about $\vec y$ the charge error is $O(Mh)$ uniformly on compact velocity sets.

Use \Eq{rates:grid} with $L_k=1+S_{t_k}$ and \Eq{rates:cost}. In a fixed angular coordinate square divide both coordinates as above. Let $F_k$ equal the translation at each cell centre throughout the cell except in boundary strips of width $d_k$, cutting it smoothly to zero there. The common remainder after deleting all strips has positive area. On the square the smooth cut-offs cost $O_r(d_k^{-r})$ in $C^r$. For Gevrey cut-offs integrate the bump in \Eq{rates:bump} and divide by its integral, using products in the two coordinates. Their derivatives are bounded by $C\exp(Cd_k^{-p})A^r(r!)^s$. Extend by zero. Thus
\begin{equation}\label{rates:cancel}
 f_0=-\sum_k\lambda_{t_k}F_k
\end{equation}
belongs to the required class by \Eq{rates:cost} and $|\lambda_{t_k}|=S_{t_k}/T_k=T_k^{-1+o(1)}$.

Restrict the momentum packet to the common angular remainder and normalise. Choose the subsequence also with $T_{k-1}|\lambda_{t_k}|\le2^{-k}$. At $t_k$ the phase error from the $k$th term and the perturbation is $O(S_{t_k}h_k)$, and that from later terms is $O(2^{-k})$, since on this remainder every $F_i$ agrees locally with a translation of bounded coefficients. The earlier terms supply phases depending only on momentum on each of finitely many intersections of earlier cells.

In choosing $t_k$ one may first restrict only to the earlier cells, excluding their boundary strips. Each of the finitely many resulting pieces has arbitrarily small spin tail for sufficiently large $J_{t_k}$, independently of these momentum phases. Choose the sum of their tail norms below $1/k$. Passing to the final remainder changes the unnormalised packet in norm by $O((\sum_{i\ge k}\epsilon_i)^{1/2})$. Hence the retained probability tends to unity along this subsequence, although $E_{\col}=0$.

\section{Deflection of two gravitons}\label{deflect}

For an exclusive transition with no other contribution to the energy flux and no change of memory, conservation of the distribution of hard energy over the celestial sphere already restricts scattering to the same momenta up to permutation, for generic configurations \cite{ACL,CL,PSamp}. Memory can supply the difference between the incident and outgoing hard charges. The question for a celestial insertion is how much of the required field we may assign to one graviton before specifying the other.

Suppose that preparing a graviton together with its field preserves scalar products between massless wave packets of finite helicity. Translating, rotating or boosting a packet before preparation must give the same state as doing so afterwards. Assume that at almost every momentum the conditional full supermomenta belong almost surely to $H^{-5/2}(S^2)$. This includes a point particle and the double divergence of a square-integrable memory tensor \cite{PSamp,KM}. The little group of $p^\mu=E q^\mu(\vec{n})$ then forces the full charge to be $E\delta_{\vec{n}}$ with probability one \cite{Mol}. In \Sec{endpoint} we recall the endpoint estimate and prove the logarithmic refinement of Sec.~VIII~A of the main text. It does not require an expectation value for the Sobolev norm.

We call the preparation \emph{independent} if applying a supertranslation separately to each graviton before preparing the pair gives the same state as applying it to the prepared pair. We require this transformation law on the whole two-graviton packet space. Separate Mellin integrations do not imply this hypothesis. In the centre-of-momentum frame, for beams along $\pm\vec{m}$, it gives the charge
\begin{equation}
  \charge_{\mathrm{part}}[f](\vec{m})=\tfrac M2[f(\vec{m})+f(-\vec{m})] .\label{pair}
\end{equation}
For $f_{ik}(\vec{n})=n_i n_k$ the charges form the matrix $\charge[f_{ik}]=M\,m_i m_k$. Thus a measurement of the quadrupole and the invariant mass determines the unoriented axis. For every measurable set $D$ of full charge profiles, conservation by a bounded scattering map $S$ gives
\begin{equation}\label{spectralcharge}
 E^{\mathrm{out}}(D)S=S E^{\mathrm{in}}(D),
\end{equation}
where $E^{\mathrm{in}}$ and $E^{\mathrm{out}}$ are the joint spectral measures. Thus $S$ cannot connect disjoint sets of axes for the charge in \Eq{pair}. In general, the components contributing to a transition must agree in charge, although the two packets may have different charge distributions. Leakage into other channels cannot restore a deflected exclusive matrix element between such preparations. The further restrictions imposed by rotation covariance on the usual helicity space are derived in \Sec{sv:independent}.

How much would the charge have to change to give the collective value in \Eq{collect}? In the rest frame one would have to add to the two individual particle contributions the distribution
\begin{equation}
  \sigma_{\vec{m}}=\frac{M}{4\pi}\,\dd\Omega-\frac M2(\delta_{\vec{m}}+\delta_{-\vec{m}}) .
 \label{difference}
\end{equation}
It annihilates the four translation tests. Bekaert and Herfray \cite[Sec.~5.2]{BH} and Donnay and Herfray \cite[Sec.~6.5.2]{DH} have explained the nonadditivity of the assignment of hard supermomenta to four-momenta. Relative to the hard representative of the \emph{total} momentum, the two directional charges have remainder $-\sigma_{\vec{m}}$. In \Eq{difference} we are asking for the opposite correction to the particle charges.

Can the two delta functions in \Eq{difference} arise from a square-integrable memory tensor? Prabhu and Satishchandran \cite[Eqs.~(4.14)--(4.15)]{PSamp} consider the corresponding angular equation for point sources. For our two beams we can solve it directly. We absorb the coefficient of the memory term in the charge into the tensor $T_{AB}$. Let $q_{AB}$ and $D_A$ denote the metric and covariant derivative on the unit sphere. Put $y=\vec{m}\cdot\vec{n}$ and, away from the beams, take
\begin{equation}\label{memorypair}
 T_{AB}=\frac{M}{8\pi}\left(q_{AB}-2\,\frac{D_Ay\,D_By}{1-y^2}\right).
\end{equation}
Since $D_Ay\,D^Ay=1-y^2$, this tensor is trace free and $T_{AB}T^{AB}=M^2/(32\pi^2)$. Its values at the two poles are immaterial.

To compute the double divergence, average a smooth test $f$ over rotations about $\vec{m}$. The average $F(y)$ is smooth on $[-1,1]$, with $F(\pm1)=f(\pm\vec{m})$. By axial symmetry and $D_AD_By=-yq_{AB}$,
\begin{equation}\label{memorydivergence}
 \begin{aligned}
 \int_{\CS}\dd\Omega\,T^{AB}D_AD_Bf
 &=-\frac M4\int_{-1}^1\dd y\,(1-y^2)F''(y)\\
 &=\frac M2\int_{-1}^1\dd y\,F(y)-\frac M2[F(1)+F(-1)]
 =\sigma_{\vec{m}}[f].
 \end{aligned}
\end{equation}
The two point charges are the boundary terms in the second integration by parts. Thus a bounded tensor suffices for the angular equation. In \Sec{svii:a} we ask whether the collective charge can occur in a normalisable state in which we observe the two radiative gravitons.

How much memory is required? Write $T_{\vec{m}}$ for the tensor in \Eq{memorypair}. Among all real, symmetric, trace-free $L^2$ tensors $\widetilde T$ with distributional double divergence $\sigma_{\vec{m}}$, we claim that $T_{\vec{m}}$ has the least norm.

To see this, write $\mathsf H_{AB}=D_AD_B-\tfrac12 q_{AB}D^CD_C$ for the trace-free Hessian on the unit sphere and put
\[
 G(y)=(1+y)\log(1+y)+(1-y)\log(1-y),\qquad
 \Phi_{\vec{m}}(\vec{n})=-\frac{M}{8\pi}G(y),
 \qquad 0\log0=0 .
\]
Since $G''(y)=2/(1-y^2)$ and $D_AD_By=-yq_{AB}$, we have $\mathsf H\Phi_{\vec{m}}=T_{\vec{m}}$ away from the poles. To justify integration by parts at the poles, replace $G(y)$ by $G(ay)$ with $0<a<1$. The resulting smooth potentials converge uniformly to $\Phi_{\vec{m}}$ as $a\uparrow1$. For their trace-free Hessians dominated convergence gives
\[
 \frac{a^2(1-y^2)}{1-a^2y^2}\,T_{\vec{m}}
 \longrightarrow T_{\vec{m}}
 \quad\text{in }L^2 .
\]
Thus for any symmetric trace-free $L^2$ tensor $R$ whose double divergence is a finite signed measure $\nu$, we have $\langle R,T_{\vec{m}}\rangle_{L^2}=\nu[\Phi_{\vec{m}}]$, including the contributions of any point charges. Taking $R=\widetilde T-T_{\vec{m}}$ gives zero by \Eq{memorydivergence}. Hence
\begin{equation}\label{memoryminimum}
 \|\widetilde T\|_2^2
 =\int_{\CS}\dd\Omega\,T_{AB}T^{AB}+\|\widetilde T-T_{\vec{m}}\|_2^2
 =\frac{M^2}{8\pi}+\|\widetilde T-T_{\vec{m}}\|_2^2 .
\end{equation}

Suppose now that the beams deflect from $\pm\vec{m}$ to $\pm\vec{m}'$ at the same centre-of-momentum energy $M$. How much must the memory change? If memory alone compensates for the change in the particle charges, conservation gives
\[
 D^AD^B\Delta T_{AB}=\sigma_{\vec{m}'}-\sigma_{\vec{m}},
 \qquad \Delta T=T_{\rm out}-T_{\rm in}.
\]
The common full charge cancels, whether or not it is collective. By the same orthogonality argument the unique change of least norm is $T_{\vec{m}'}-T_{\vec{m}}$. Put $\vec{m}\cdot\vec{m}'=\cos\theta$ and $\xi=\sin^2(\theta/2)$. Evaluating the two potentials at the four rays gives
\begin{equation}\label{memorychange}
 \begin{aligned}
 \|\Delta T\|_2^2
 &\ge \|T_{\vec{m}'}-T_{\vec{m}}\|_2^2
 =(\sigma_{\vec{m}'}-\sigma_{\vec{m}})[\Phi_{\vec{m}'}-\Phi_{\vec{m}}]\\
 &=\frac{M^2}{4\pi}\bigl[G(1)-G(\cos\theta)\bigr]
 =-\frac{M^2}{2\pi}\bigl[\xi\log\xi+(1-\xi)\log(1-\xi)\bigr].
 \end{aligned}
\end{equation}
The same angular dependence occurs in the infrared coefficient calculated by Addazi, Bianchi and Veneziano~\cite[Eq.~(4.7)]{ABV}. The minimum vanishes only for $\theta=0,\pi$ and reaches $M^2\log2/(2\pi)$ for perpendicular axes. Both minima refer to the angular equation for sharp rays, with the coefficient of the memory term absorbed into the tensor as in \Eq{memorypair}. They give no lower bound on the energy radiated and do not establish that a physical preparation attains them.

\subsection{The supertranslation charge of one graviton}\label{endpoint}

The hypothesis in \Sec{deflect} concerns a preparation which commutes with physical translations. This is what permits conditioning on the momentum of the undressed packet. We recall the argument of Ref.~\cite{Mol}. Compress the joint supermomentum projections to the prepared massless space. The compressed operators commute with translations and hence cannot mix different momenta. At almost every momentum they define a positive operator-valued measure on the finite-dimensional helicity space. Taking the normalised trace and transporting to a reference momentum as in \Sec{restproof} gives a probability law invariant under the little group. Choose a stereographic chart in which the particle direction is $z=\infty$. Null rotations fixing its momentum translate the plane representative $(1+|z|^2)f(\vec{n}(z,\bar z))$. For $\phi\in C_c^\infty(\C)$ all $a\in\C$ therefore give the same charge law for the tests
\begin{equation}\label{translatedtest}
  \varphi_a(\vec{n}(z,\bar z))=\phi(z-a)/(1+|z|^2).
\end{equation}

Identical distributions do not imply a finite variance. We shall instead obtain a deterministic estimate, apply it to each sample and truncate only at the end. For each test, independently of the charge realisation, place $N\asymp R^2$ disjoint copies in $R<|a|<2R$. In the inverted chart each has area $O(R^{-4})$ and derivatives of order $k\le3$ of size $O(R^{2k-2})$. Disjointness bounds the $H^2$ and $H^3$ norms of $\sum c_a\varphi_a$ by $C\|c\|_2$ and $CR^2\|c\|_2$. Interpolation bounds the $H^{5/2}$ norm by $CR\|c\|_2$. Duality and $R/\sqrt{N}=O(1)$ give
\begin{equation}\label{endpointbound}
 \left(N^{-1}\sum_a|\charge[\varphi_a]|^2\right)^{1/2}
 \le C'\|\charge\|_{H^{-5/2}} .
\end{equation}
For smooth densities each response is $O(R^{-6})$. Approximating each sample in $H^{-5/2}$ by a smooth density, the uniform estimate therefore gives convergence of the left side to zero. Truncate the squares at one before taking expectations. Bounded convergence and equality in distribution force the response at $a=0$ to vanish almost surely. A countable dense test family leaves support only at the celestial point of the graviton.

A point-supported distribution is a finite sum of derivatives of a delta. In two dimensions its highest derivative order $k$ must obey $\int_1^\infty\dd r\,r^{2k-5}r<\infty$ at this Sobolev order. Hence only the delta and its first derivatives are possible. The value on $1$ and the two independent tangential gradients among the $n_i$ fix the coefficient to $E$ and kill the derivatives. Faithfulness of the finite trace gives the same charge $E\delta_{\vec{n}}$ with probability one for either helicity and for every superposition of the two. To see that the prepared subspace is invariant, let $j$ be the isometric preparation and $V(f)$ multiplication by $\exp(\mathrm iE f(\vec n))$. The compressed spectral law gives $j^\dagger U(f)j=V(f)$. Since $V(f)$ is unitary, projecting $U(f)j\psi$ onto the range of $j$ preserves its norm. Hence $U(f)j=jV(f)$, although we assumed only Poincar\'e covariance of $j$.

\emph{How much regularity is needed at the endpoint?}---Let $\charge_{\leq L}$ retain spherical harmonics of degree at most $L$. It suffices that almost every conditional profile satisfy
\[
 \|\charge_{\leq L}\|_{H^{-5/2}}^2=o(\log L).
\]
Indeed, let $P_j$ project onto degrees $2^j\leq 1+l<2^{j+1}$ and put $a_j=2^{-5j/2}\|P_j\charge\|_2$. The condition is equivalent to $\sum_{j=0}^N a_j^2=o(N)$.

Take $R=2^{m/2}$ and denote the left side of \Eq{endpointbound} by $X_m$. Set $X_m=0$ at any omitted initial scales. The copies of $\phi$ now subtend angles of order $2^{-m}$. For $F=\sum_a c_a\varphi_a$ the two integer Sobolev estimates above give
\[
 \|P_jF\|_2\leq C\min(2^{-2j},2^{m-3j})\|c\|_2,\qquad
 X_m\leq C'\sum_{j\geq0}2^{-|j-m|/2}a_j .
\]
For the second inequality pair each band separately, take the supremum over $\|c\|_2=1$ and divide by the square root of the number of copies, of order $2^{m/2}$. By Cauchy--Schwarz with the summable weights $2^{-|j-m|/2}$,
\[
 \frac1N\sum_{m=1}^N X_m^2
 \leq\frac C N\left(\sum_{j\leq2N}a_j^2+
          \sum_{j>2N}2^{-(j-N)/2}a_j^2\right)\longrightarrow0,
\]
since the first sum is $o(N)$ and $a_j^2=o(j)$ controls the tail. Truncate each squared response at one in fixed energy units before averaging over the copies and over $m$. This bounded average still tends to zero sample by sample. Its expectation tends to that of the single truncated response at $a=0$. As above, the charge is therefore supported on the ray. The bound on $a_j$ gives membership in $H^{-5/2-\epsilon}$ for every $\epsilon>0$. Taking $\epsilon<1/2$ excludes all derivatives of order two or higher, so the translation tests again give $\charge=E\delta_{\vec n}$.

The condition is independent of the Lorentz frame. A fixed Lorentz transformation $g$ acts boundedly on $H^{3}$ and $H^{-3}$ by smooth change of variables and multiplication by a smooth weight. Hence $\|P_jgP_k\|_{2\to2}\leq C_g2^{-3|j-k|}$. The bands of $g\charge$ obey the same convolution estimate as $X_m$. The averaging argument preserves both $o(N)$ and $O(N)$ bounds on the partial sums of squares.

\emph{Can we replace $o(\log L)$ by $O(\log L)$?}---At the reference momentum $E_\ast(1,\vec n_\infty)$, with $\vec n_\infty$ at stereographic infinity, consider the oscillatory construction of Ref.~\cite{Mol}. Write $x\in\R^2$ for the stereographic coordinate and $T(x)=(1+|x|^2)f(\vec n(x))$. Choose independently a uniform unit vector $u$ in the plane and a uniform phase $\theta$ modulo $2\pi$. With $\Delta_x$ the flat Laplacian take
\[
 \charge[f]=E_\ast f(\vec n_\infty)+E_\ast\int_{\R^2}\dd^2x\,
       \cos(u\cdot x+\theta)\,\Delta_x^2 T(x).
\]
The law is invariant under the little group since planar translations shift the phase and rotations rotate $u$. The four translation tests give polynomials $T$ of degree at most two, so the integral vanishes for each of them. For compactly supported $T$, integration by parts transfers $\Delta_x^2$ to the cosine and leaves it unchanged. Thus no sample is supported on the ray alone.

Near infinity put $y=x/|x|^2$ and $G(y)=|y|^2T(x)$, smooth at zero. Direct differentiation gives $\Delta_x^2T=|x|^{-6}\Delta_y^2G$, proving absolute convergence. With $\dd^2x=|y|^{-4}\dd^2y$, the integral there pairs $\Delta_y^2G$ with $b(y)=|y|^2\cos(u\cdot y/|y|^2+\theta)$. A smooth dyadic partition on $|y|\asymp\delta$ gives pieces $b_\delta$ with $\|b_\delta\|_2=O(\delta^3)$ and $\|b_\delta\|_{H^2}=O(\delta^{-1})$, since a derivative of the phase costs $O(\delta^{-2})$. The pieces sum in $L^2$ before differentiation. Their contributions to the charge are obtained by a fixed smooth differential operator $A$ of order four in this chart. Its bounds from $L^2$ to $H^{-4}$ and from $H^2$ to $H^{-2}$ give
\[
 \sum_{\delta}\|P_j A b_\delta\|_2
 \leq C\sum_\delta\min(2^{4j}\delta^3,2^{2j}\delta^{-1})
 \leq C'2^{5j/2},
\]
splitting at $\delta=2^{-j/2}$. The smooth remainder and the point charge also satisfy this bound. Hence $a_j=O(1)$.

In fact the growth is precisely of logarithmic order. Take a nonzero nonnegative radial $\phi$ supported in $|x|<1/4$ and integer centres in $[R,4R/3)^2$. The responses are $c\cos(u\cdot a+\theta)$ with $c>0$. Since some $|u_i|\in[1/\sqrt2,1]$, summing a geometric progression gives $X_m^2\to c^2/2$. Summing the convolution estimate for $X_m$ over $m\leq N$ and using $a_j=O(1)$ for the tail gives $\sum_{j\leq N}a_j\geq c_0 N$ for some $c_0>0$ and large $N$. Cauchy--Schwarz gives the matching lower bound on the sum of squares.

To realise this law, transport it to each future null momentum $p\ne0$ by a measurable choice of Lorentz transformation. Little-group invariance makes the resulting law $\nu_p$ independent of the choice. Use the two helicities with measure $\dd^3p\,\dd\nu_p(\charge)/(2|\vec p|)$. Lorentz transformations act by simultaneous pullback on momentum and profile with the usual helicity phases, and supertranslations by multiplication by $\exp(\mathrm i\charge[f])$. The Lorentz action on this separable Hilbert space is unitary and Borel, hence strongly continuous, and bounded convergence gives strong continuity for the shifts. Packets constant in the profile give an isometric Poincar\'e preparation since the translation charges are fixed by $p$. This counterexample concerns concentration of the one-graviton charge. It does not establish that two such gravitons can deflect.

\subsection{Adding a graviton in the presence of another}

One may abandon the product law and still ask that a transformation supported away from the newly added graviton commute with its creator on the state already present. Even this condition has an observable consequence.

Let $\ket{w_{\rm in}}=A_1A_2\vac$ and $\ket{w_{\rm out}}=C_3C_4\vac$ have disjoint closed sets of incident and outgoing momentum directions on $\CS$. Choose a smooth $f$ equal to one near both incoming supports and zero near both outgoing supports. The one-particle result gives
\begin{equation}\label{firstgraviton}
 U_{\rm in}(t(f-1))A_2\vac=A_2\vac,\qquad U_{\rm out}(tf)C_4\vac=C_4\vac .
\end{equation}
Assume that for every real $t$ the operator $A_1$ commutes with $U_{\rm in}(t(f-1))$ on $A_2\vac$ and $C_3$ commutes with $U_{\rm out}(tf)$ on $C_4\vac$, with all these products defined. Each shift then fixes the corresponding two-graviton state vector, including its phase. Since $U_{\rm in}(tf)=\mathrm{e}^{\mathrm{i}t H}U_{\rm in}(t(f-1))$, we obtain $U_{\rm in}(tf)\ket{w_{\rm in}}=\mathrm{e}^{\mathrm{i}t H}\ket{w_{\rm in}}$ and $U_{\rm out}(tf)\ket{w_{\rm out}}=\ket{w_{\rm out}}$. If the bounded scattering map $S$ conserves the charge for $f$, then
\begin{equation}\label{conservation}
 \bra{w_{\rm out}}S\ket{w_{\rm in}}
 =\bra{w_{\rm out}}U_{\rm out}(tf)^\dagger S U_{\rm in}(tf)\ket{w_{\rm in}}
 =\bra{w_{\rm out}}S \mathrm{e}^{\mathrm{i}t H}\ket{w_{\rm in}} .
\end{equation}
Averaging over $t$ gives
\begin{equation}
 \bra{w_{\rm out}}S\ket{w_{\rm in}}
 =\bra{w_{\rm out}}S E_H(\{0\})\ket{w_{\rm in}} . \label{spectator}
\end{equation}
The spectral multiplier of the average over $[-T,T]$ is $\sinc(TH)$, which tends boundedly to the indicator of zero energy. If $\ket{w_{\rm in}}$ has no zero-energy component, the amplitude vanishes. We need neither a supertranslation-invariant vacuum nor a tensor product action on the pair.

\emph{One shift or all shifts?}---Under the hypotheses of Theorem~10 of the main text, suppose that each commutator vanishes at one nonzero strength $t$, possibly different on the two sides. By \Eq{firstgraviton} the corresponding pair is fixed by that finite shift. Its charge for the chosen weight must belong to $(2\pi/t)\mathbb Z$ with probability one. Only zero in this countable set can have positive probability. Thus the vector is fixed at every strength, and the preceding argument applies.

Suppose now that on each side every shift supported away from the newly added graviton commutes with its creator on the state already prepared. By the one-graviton transformation law each pair is fixed by every shift supported away from both its beams. A countable dense family of tests on the complement of the two closed angular supports gives the corresponding support restriction on almost every full charge profile. Only the zero distribution can satisfy both the incident and outgoing restrictions. If $S$ conserves all supertranslation charges, \Eq{spectralcharge} gives
\begin{equation}\label{sv:neutral}
 \bra{w_{\rm out}}S\ket{w_{\rm in}}
 =\bra{w_{\rm out}}E^{\rm out}_{\boldsymbol 0} S E^{\rm in}_{\boldsymbol 0}\ket{w_{\rm in}},
\end{equation}
where $E_{\boldsymbol 0}$ retains the identically zero profile. Equivalently, for every smooth real $g$, write $g=fg+(1-f)g$. The first term misses the outgoing beams and the second misses the incident beams. Commuting the first transformation through $S$ and applying the second to the incident state gives
\[
 \bra{w_{\rm out}}S U_{\rm in}(tg)\ket{w_{\rm in}}
 =\bra{w_{\rm out}}S\ket{w_{\rm in}} .
\]
The complex measure $D\mapsto\bra{w_{\rm out}}S E^{\rm in}(D)\ket{w_{\rm in}}$ therefore has constant Fourier transform. Uniqueness on every finite set of tests and separability of the test space give \Eq{sv:neutral}.

\emph{When does commutation imply the product law?}---On one side write $j(x)=A(x)\vac$ and $J(x,y)=A(x)j(y)$ for two packets with disjoint closed angular supports. Let $V(g)$ multiply a one-graviton packet by $\exp(\mathrm iE g(\vec n))$, so $U(g)j(x)=j(V(g)x)$. Suppose that $J(x,y)=J(y,x)$ and that $[U(h),A(x)]j(y)=0$ whenever $h$ vanishes near the angular support of $x$. Require these identities in both orders also for the rephased packets, with all products defined.

Choose a smooth $\chi$ equal to zero near the support of $x$ and unity near that of $y$. Put $h=\chi g$, $k=(1-\chi)g$, $x'=V(k)x=V(g)x$ and $y'=V(h)y=V(g)y$. Then
\begin{equation}\label{sv:exchange}
 \begin{aligned}
 U(g)J(x,y)
 &=U(k)A(x)U(h)j(y)=U(k)J(x,y')\\
 &=U(k)J(y',x)=A(y')U(k)j(x)=J(x',y').
 \end{aligned}
\end{equation}
The second commutation concerns $A(y')$. The two commutations used in \Eq{conservation} alone give no such identity. For the usual product mass-shell measure the set of coincident directions is null. Products localised in disjoint caps span a dense subspace after Bose symmetrisation, as one sees by partitioning the sphere into cells of decreasing diameter and approximating from within each cell. If the linear preparation on this span is continuous in the two-graviton norm, the identity extends to the whole space. Boundedness of a bilinear map in the two separate norms alone would not justify this extension.

\subsection{Independent charges}\label{sv:independent}

In an arbitrary frame write $P=p_1+p_2$, $\vec v=\vec P/P^0$ and $K_{ik}=\charge[n_i n_k]$. For independent charges the matrix $K-P^0\vec v\,\vec v^{\,T}$ has range spanned by $\vec n_1-\vec n_2$ if the two directions are distinct. To make the measurability in Theorem~14 explicit, take either unit vector $\vec e$ on this line. The intersections of the chord with the sphere are $\vec n_\pm=\vec v+s_\pm\vec e$, where
\[
 s_\pm=-\vec v\cdot\vec e\ \pm\sqrt{(\vec v\cdot\vec e)^2+1-|\vec v|^2},
 \qquad E_\pm=P^0\,\frac{\mp s_\mp}{s_+-s_-} .
\]
Since $|\vec v|<1$, both energies are positive. Changing the sign of $\vec e$ simply interchanges the two momenta. The inverse is continuous into unordered pairs, so spectral projections for four-momentum and quadrupole suffice to separate disjoint Borel sets of pairs.

What does this imply for partial waves? Consider the usual two-graviton Bose space with no additional multiplicities, and assume also Poincar\'e covariance of the bounded elastic map. The following rest-frame statement holds at almost every invariant mass $M>0$, or on a prescribed mass shell if the covariant map is specified there. The passage to the rest operator is explained in \Sec{scope}. By \Eq{pair} and charge conservation the map acts separately at almost every unoriented axis. Rotation covariance now determines it from a matrix commuting with the stabiliser of a reference axis. Indeed, pulling the matrix back to the rotation group in rotating helicity frames gives a left-invariant measurable matrix, constant almost everywhere. Right multiplication by a stabilising rotation gives the commutation condition.

Rotations about the axis have helicity weights $0,0,4,-4$. A half-turn reversing the axis acts trivially on the two equal-helicity states and exchanges the two mixed states, up to helicity phases. Consequently there is one common $2\times2$ matrix on the two even-spin towers and one common scalar on the mixed-helicity tower $j\ge4$. Without rotation covariance, multiplication by a nonconstant function of the axis would preserve every charge in \Eq{pair} and could mix different spins.

For any finite number of independent particles carrying the charges $E_i\delta_{\vec n_i}$, the positive measure $\sum_i E_i\delta_{\vec n_i}$ recovers every momentum up to permutation almost surely. Coincident directions have zero product mass-shell measure. On distinct directions the map to measures is a Borel injection on unordered configurations and its inverse on the image is Borel. Thus \Eq{spectralcharge} forbids momentum redistribution even in the presence of internal multiplicities.

\section{The scope of the two converses}\label{scope}

Once we relax independent preparation, the supertranslation charge may have the prescribed monopole and dipole and still carry information about the internal state. How much of this freedom survives if the scattering amplitude has the Einstein value to first order in Newton's constant $G$?

\subsection{The scattering operator at fixed invariant mass}\label{scope:mass}

Take a closed BMS-invariant two-graviton sector with the usual Bose two-particle Poincar\'e representation and no multiplicities besides the two physical helicities of each graviton. Work at fixed invariant mass $M>0$ in the centre-of-momentum frame. Identify the incoming and outgoing helicity bundles in fixed local frames as $G$ varies, and take on each side the covariant joint spectral measure of \Sec{charges}. Let $S_G$ be bounded maps respecting the two BMS actions. The fixed-mass assertion presupposes that representatives on this fibre have been specified for the entire family. A separate almost-everywhere statement for each $G$ would not ensure this.

Even at fixed $M$, the rest momentum has zero mass-shell measure. As in \Sec{restproof}, pull the field $S_G(P)$ back to the Lorentz group by $P^\mu=M h^\mu{}_0$. With $R=B_P^{-1}h$ the rest rotation, transport the two fibres back by their respective Wigner rotations. The matrix elements of
\begin{equation}\label{restoperator}
 V^{\mathrm{out}}_G(R)^{-1}S_G(P)V^{\mathrm{in}}_G(R)
\end{equation}
are invariant almost everywhere under each left translation of $h$ by Lorentz covariance. Fubini's theorem on a countable dense family of vectors gives a single rest operator for each $G$. Right multiplication of $h$ by a rest rotation gives its rotation covariance. Apply the same transport to both joint spectral measures, with a countable determining family as in \Sec{restproof}. The relations between the two spectral measures and the scattering map then hold for the rest systems, without choosing a common set of momenta of full measure for uncountably many $G$.

Denote the incoming and outgoing beam directions by $\vec{m}$ and $\vec{m}'$, respectively. We ask for distributional convergence of the kernels of
\begin{equation}
 A_G=\frac{S_G-I}{\mathrm{i}G}\qquad (G\longrightarrow0^+) \label{limit}
\end{equation}
to the coefficient of $G$ in the Einstein tree amplitude between distinct axes, i.e.\ on smooth tests supported where $\vec m'\ne\pm\vec m$. We assume this limit for the physical matrix elements. Its validity after removal of an infrared regulator does not follow from a tree calculation at fixed regulator.

In Theorem~16 of the main text we can measure the charge and axis simultaneously. The incoming and outgoing actions may differ and depend on $G$. In Theorems~17 and 18 we dispense with simultaneous measurability, but fix both actions as $G$ varies. If the kernels of $A_G$ converge distributionally on the whole angular domain, their pairings with every smooth test remain bounded as $G\to0^+$. Theorem~18 requires this boundedness only along one sequence and only for tests vanishing to all orders at coincident axes (\Sec{scope:contacts}).

A separable direct integral can admit continuous memory labels~\cite{Prabhu}. The limiting spin distribution in \eqref{spin} still applies under its stated hypotheses, but the multiplicities used in Sec.~IX of the main text need no longer hold.

\subsection{How many helicity amplitudes suffice?}\label{scope:five}

We count fixed complex-linear measurements of $A_G$, each obtained by smearing with a smooth matrix of tests supported on distinct axes. As in Theorem~16, the charge and axis projections commute on each side. In helicity frames transported by rotations the projections onto collective charge are independent of the beam direction at each $G$. We may therefore take them outside the common angular integral. The smeared equal-helicity block $B_G$ satisfies
\begin{equation}\label{scope:compression}
 B_G=\Pi_G^{\rm out}B_G\Pi_G^{\rm in},
\end{equation}
where $\Pi_G$ retains the equal-helicity combinations carrying collective charge. Choose the weight of Theorem~16 so that the Born value of this block is $cI_2$, $c\ne0$, and one mixed entry has value $b\ne0$. Denote the latter measurement by $b_G$. The five measurements need only satisfy
\begin{equation}\label{scope:tolerances}
 \|B_G-cI_2\|<|c|,\qquad |b_G-b|<|b|.
\end{equation}
The first inequality gives an invertible block, the second a nonzero mixed entry, so both collective projections are the identity. The tolerances are the distances in operator norm to the singular matrices and in $\C$ to zero, respectively.

\emph{When do four suffice?}---Measure the two diagonal entries of $B_G$, its upper off-diagonal entry and $b_G$. Exact agreement gives $\det B_G=c^2$. For convergence alone, the unmeasured entry could diverge. Suppose, however, that the spin-zero block $S_{G,0}$ tends to $I_2$. Since the spin-zero states are the constant functions in the two equal-helicity channels,
\begin{equation}
 S_{G,0}\Pi_G^{\rm in}=\Pi_G^{\rm out}S_{G,0},
 \qquad
 \|\Pi_G^{\rm out}-\Pi_G^{\rm in}\|\le2\|S_{G,0}-I_2\|.
\end{equation}
For small $G$ the projections have equal rank since $S_{G,0}$ is invertible. If either were deficient along a sequence $G\downarrow0$, both would eventually have rank one there by \Eq{scope:compression} and $\tr B_G\to2c$. Write $B_G=\lambda_G\ket{u_G}\bra{v_G}$ with unit vectors spanning the outgoing and incoming lines. Then $|\langle v_G|u_G\rangle|\to1$, so $\|B_G\|=|\tr B_G|/|\langle v_G|u_G\rangle|$ stays bounded. Hence $\det B_G\to c^2$, a contradiction. The mixed sector is collective since $b_G\to b\ne0$. The argument also applies whenever the two projections coincide, in particular for a common BMS action. Even for distinct fixed projections the three prescribed equal-helicity limits suffice. Indeed the first row tends to $(c,0)$ and the second column to $(0,c)^T$. A fixed deficient incoming projection would therefore force the second column to vanish, and a fixed deficient outgoing projection would force the first row to vanish.

\emph{Why can four fail?}---Take any four measurements. Multiply the Born kernel by a real smooth function of $(\vec m'\cdot\vec m)^2$ equal to unity on their supports and zero near coincident axes. In the usual helicity convention the resulting kernel has self-adjoint blocks $F I_2$ and $K$ on the equal and mixed channels, respectively. Here $F$ acts on even scalar functions and $K$ on spin-weight-four sections. Both are bounded and commute with rotations. Write
\begin{equation}\label{scope:trial}
 T(D,z)=FD\oplus zK,\qquad D\in M_2(\C),\quad z\in\C .
\end{equation}
The measurements on this family define a linear map $L$ from $\C^5$ to $\C^4$ with target value $L(I_2,1)$. Choose $(N,\delta)\ne0$ in its kernel. On the line $(I_2+tN,1+t\delta)$ one can set $z=0$ if $\delta\ne0$, or make $D$ singular if $N$ has a nonzero eigenvalue. Otherwise $N$ is nonzero and nilpotent. In an orthonormal basis with first vector spanning its range, rescale $N$ to the matrix unit $E_{12}$. Then
\begin{equation}
 D_t=I_2+tE_{12}+t^{-1}E_{21},\qquad
 \det D_t=0,\qquad L(D_t,1)\longrightarrow L(I_2,1)
 \quad(t\to\infty).
\end{equation}

These alternatives can all be realised by unitary scattering maps. Write $D=W_0|D|$, $z=w|z|$, extending the polar factors to unitaries. Give the incoming pair collective charge on the range of $|D|$ and also on the mixed channel if $z\ne0$. Give its orthogonal complement the directional charge \eqref{pair}. Transport this action to the outgoing space by $W=W_0\oplus wI$, which preserves the axis and commutes with rotations. Put $H=T(|D|,|z|)$ and take
\begin{equation}
 S_G=W\mathrm e^{\mathrm iG H}.
\end{equation}
Indeed $H$ acts only within the collective space, so the exponential preserves the incoming charges. The rest systems extend covariantly over the mass shell as in \Sec{scope:sharp}. Between distinct axes the term $(W-I)/(\mathrm iG)$ drops out, leaving $WH=T(D,z)$ up to an operator-norm error bounded by $G\|H\|^2/2$. In the nilpotent case choose $t=(GM^2)^{-1/3}$. Since $\|H\|=O(1+t)$ at fixed $M$, the error vanishes, whilst a nonuniform sector survives. These examples need not tend to the identity at spin zero.

\emph{Can three suffice?}---For three measurements repeat \Eq{scope:trial} with $L$ taking values in $\C^3$. If $L(0,1)=0$, take $(D,z)=(I_2,0)$. Otherwise let $J$ be the map $D\mapsto L(D,0)$ modulo the line spanned by $L(0,1)$. If $J(I_2)=0$, take $D=0$ and choose $z$ with $L(0,z)=L(I_2,1)$. In the remaining case, reduce further modulo $J(I_2)$. The target has real dimension at most two, so some nonzero traceless Hermitian matrix $X$ maps to zero. Normalise it to $X^2=I_2$. For at least one sign the rank-one projection $\Pi=(I_2\pm X)/2$ has $J(\Pi)$ a nonzero multiple of $J(I_2)$. Choose $D$ proportional to $\Pi$ with $J(D)=J(I_2)$ and adjust $z$ to recover all three Born values.

In each case $T(D,z)$ acts within a proper collective subspace, with \Eq{pair} on its complement. The bounded maps $S_G=I+\mathrm iG T(D,z)$ therefore give exact agreement for a fixed common action and tend to the identity in norm. This last construction need not be unitary.

\emph{Does unitarity reduce the number of measurements?}---Put $g=GM^2$. Even for a fixed common BMS action and unitary maps with $\|S_G-I\|=O(\sqrt g)$, any three prescribed measurements can give \emph{exactly} the Einstein values for all sufficiently small $G$ whilst a nonuniform sector survives. The implied constant may depend on the measurements. Four are therefore optimal for unitary maps tending to the identity in norm.

Denote the three measurements by $\mathcal L$. On the proper collective subspace just constructed $T(D,z)$ is diagonal in partial waves, since $D$ is proportional to an orthogonal projection. Write $P_{aj}$ for the spin-$j$ projection in each retained channel $a$ in an adapted basis. Let $E$ be the \emph{real} span of $w_{aj}=\mathcal L(P_{aj})$. Then
\begin{equation}\label{scope:target}
 M^{-2}L(I_2,1)=M^{-2}\mathcal L(T(D,z))=u+\mathrm i v,\qquad u,v\in E .
\end{equation}
Indeed, the multipliers are bounded and the $w_{aj}$ decrease rapidly by smoothness of the tests. Separate the real and imaginary parts of the multipliers. Moreover, for every polynomial $p$,
\begin{equation}\label{scope:invisible}
 \sum_j p(j(j+1))w_{aj}=0 .
\end{equation}
Indeed, the sum tests a polynomial in the rotation Casimir on channel $a$. The channel projection is local in the beam axis and differentiation preserves its support on coincident axes.

Abbreviate $(a,j)$ by $r$. We claim that finitely many real phases $t h_r$, with $t=\sqrt g$ and $h_r$ bounded as $t\to0$, suffice to solve
\begin{equation}\label{scope:phases}
 \left(\sum_r\frac{\sin(t h_r)}t w_r,\,
       \sum_r\frac{1-\cos(t h_r)}{t^2}w_r\right)=(tu,v).
\end{equation}
For then $S_G=I+\sum_r(\mathrm e^{\mathrm i t h_r}-1)P_r$ is unitary and $\mathcal L(A_G)=L(I_2,1)$. The phases act only on collective states and respect rotations, so this rest map extends over the mass shell as in \Sec{scope:sharp}.

At $t=0$ the left-hand side is the moment map
\[
 h\longmapsto\left(\sum_r h_r w_r,\,\tfrac12\sum_r h_r^2 w_r\right).
\]
Every tail of the $w_r$ spans $E$. Indeed, any real linear functional annihilating a tail annihilates the remaining terms by polynomial interpolation in \Eq{scope:invisible}, separately in each channel. Choose two disjoint sets of indices giving bases of $E$, taking $S_G=I$ if $E=0$. Interpolate a real polynomial in $j(j+1)$ in each channel, taking the values zero on the first basis and one on the second. With these polynomial values for $h_r$, both moments vanish by \Eq{scope:invisible}. Their derivative in the selected variables has columns $(w_r,0)$ and $(w_r,w_r)$, respectively, and is invertible onto $E\times E$.

Truncate at large spin, retaining both bases. The two moments tend to zero and the dependence on the selected variables changes only by an additive constant. The inverse function theorem therefore gives a finitely supported regular zero and, near it, a regular solution with moments $(0,\delta v)$ for small $\delta>0$. Rescaling $h$ by $\delta^{-1/2}$ gives a regular solution with moments $(0,v)$. The implicit function theorem now gives \Eq{scope:phases}. Thus the terms of order $\sqrt g$ can cancel in the measurements whilst the squares of the phases contribute at order $g$.

\emph{When do three suffice?}---Let $\Phi$ be a smooth Hermitian test kernel on the even scalar channel supported on distinct axes. Smear each equal-helicity entry by $T\mapsto\tr(T\Phi)$, again calling the resulting matrix $B_G$ and its Born value $cI_2$, with $c$ real and nonzero. The projection identity \eqref{scope:compression} still holds. Keep the mixed measurement $b_G$ above. Measure
\begin{equation}\label{scope:three}
 (B_G)_{11}+\mathrm i(B_G)_{22},\qquad (B_G)_{12},\qquad b_G .
\end{equation}
Write $B_G=X_G+\mathrm iY_G$ with $X_G,Y_G$ Hermitian. If the three measurements tend to $(1+\mathrm i)c$, zero and $b$, respectively, each entry of $X_G-cI_2$ has modulus at most $\|Y_G\|+o(1)$. Hence $\|B_G-cI_2\|\le3\|Y_G\|+o(1)$. It suffices that $3\limsup_{G\downarrow0}\|Y_G\|<|c|$.

For a unitary two-graviton scattering map,
\begin{equation}\label{scope:optical}
 2G\,\frac{A_G-A_G^\dagger}{2\mathrm i}=(S_G-I)^\dagger(S_G-I).
\end{equation}
Thus $\|Y_G\|\le\|\Phi\|_1\|S_G-I\|^2/(2G)$, where $\|\cdot\|_1$ denotes trace norm. In particular $Y_G\to0$ if $\|S_G-I\|=o(\sqrt g)$.

Even $\|S_G-I\|\le C\sqrt g$ suffices if $C>0$ is known \emph{before} choosing the tests. We can choose $\Phi$ so that $|c|>3C^2M^2\|\Phi\|_1/2$. Otherwise the equal-helicity Born functional on the real space of such Hermitian tests would be bounded in trace norm. Hahn--Banach and trace duality would give a bounded self-adjoint operator agreeing with the Born kernel between distinct axes. Averaging over rotations preserves this agreement. Yet by Appendix~C every rotation-invariant extension has even multipliers given by a nonzero multiple of $H_j$ plus a polynomial in $j(j+1)$. They cannot be bounded.

\emph{Can we dispense with a rate?}---Suppose instead that the unitary maps $S_G$ tend to $I$ in norm and that $\langle v|A_G|u\rangle$ stays bounded for every pair of smooth packets supported on separated sets of axes. Choose $\Phi$ to be the Hermitian part of a rank-one kernel between two such packets with nonzero real Born amplitude. We show that $Y_G\to0$.

For a smooth cut-off $\chi$ supported away from $\supp u$ we claim that $\|\chi A_Gu\|=O(1)$. On disjoint closed neighbourhoods of $\supp u$ and $\supp\chi$ the Baire argument of \Sec{scope:contacts}, applied to packets $u',v'$ supported there, gives
\[
 |\langle v'|A_G|u'\rangle|\le C'\|v'\|_{C^d}\|u'\|_{C^d}
 \qquad (0<G\le G_0).
\]
Here $\|A_G\|\le 2/G$ supplies boundedness on intervals away from zero. For fixed $u$ this bounds $\chi A_Gu$ in $H^{-s}$ for $s>d+1$. The same bound, with constants depending on the derivatives, holds for all its rotation derivatives. Indeed $A_G$ commutes with rotations, so these derivatives fall on $\chi$ and $u$. Ellipticity of the rotation Casimir gives the asserted $L^2$ bound.

Now take $\chi=1$ near $\supp v$. In $\langle (S_G-I)u|(S_G-I)v\rangle$ insert $\chi+(1-\chi)$. In each term one factor is $O(G)$ and the other $o(1)$. Equation~\eqref{scope:optical} therefore gives the required vanishing for all equal-helicity entries.

Convergence of two measurements never suffices in these three classes. Restrict \Eq{scope:trial} to Hermitian $D$ and real $z$. The five real parameters satisfy at most four real constraints. Along a nonzero real kernel direction through $(I_2,1)$ we can make $D$ singular or $z=0$. Exponentiating the resulting self-adjoint $T(D,z)$ on the proper collective subspace gives the two Born limits with $\|S_G-I\|=O(g)$ and bounded $A_G$.

\emph{Loss into other channels.}---For an elastic compression of a larger unitary scattering map, the right-hand side of \Eq{scope:optical} acquires the additional term $I-S_G^\dagger S_G$. The argument with separated packets still works if its matrix elements between these packets are $o(g)$. Without such control even $\|S_G-I\|=O(g)$ need not suffice. For any three measurements take the original, possibly non-Hermitian $T=T(D,z)$ matching all three, and put $S_G=(1-G\alpha)I+\mathrm iG T$ with $\alpha>\|T\|$. For small $G$ this is a contraction with the same measured values, since the extra scalar term is invisible between distinct axes. It is the elastic block of the unitary
\[
 \begin{pmatrix}
 S_G&-(I-S_G S_G^\dagger)^{1/2}\\
 (I-S_G^\dagger S_G)^{1/2}&S_G^\dagger
 \end{pmatrix}
\]
on two copies of the same representation. This map respects the common BMS action and tends to the identity in norm.

\subsection{Approximation between distinct axes}\label{scope:density}

How many partial waves can we omit if we wish to reproduce the amplitude only between distinct axes? Put $u=\vec m'\cdot\vec m$. For equal and opposite helicities, respectively, we shall use the two families
\begin{equation}\label{scope:families}
 \begin{aligned}
 b_j(u)&=P_j(u), &&j\ge0,\\
 b_j(u)&=d^j_{44}(\arccos u)
 =\left(\frac{1+u}{2}\right)^4P_{j-4}^{(0,8)}(u), &&j\ge4 .
 \end{aligned}
\end{equation}
In either family $\int_{-1}^1\dd u\,b_i b_j=2\delta_{ij}/(2j+1)$ by Legendre or Jacobi orthogonality~\cite{Wang}.

Fix $0<r<1$. Suppose that the available spins include blocks $[n,N]$ with $n\to\infty$ and $N/n\to\infty$. For equal helicities we require only the even spins in each block. We claim that finite sums of the available waves approximate uniformly on $[-r,r]$ every continuous even function for equal helicities and every continuous function for opposite helicities.

By Hahn--Banach and the representation of continuous linear functionals on $C([-r,r])$ by measures, it suffices to exclude a nonzero finite real signed measure $\mu$ on $[-r,r]$ annihilating the available waves. For equal helicities we may take $\mu$ even, so that in either case $\int\dd\mu\,b_j=0$ throughout each block. Write
\begin{equation}
 L_n(u)=\sum_{j<n}\frac{2j+1}{2}\,b_j(u)\int\dd\mu(v)\,b_j(v),
\end{equation}
summing over the full family in \Eq{scope:families}. By orthogonality, for every $p$ in its span through degree $N$,
\begin{equation}\label{scope:moment}
 \int\dd\mu\,p=\int_{-1}^1\dd u\,L_n p .
\end{equation}

Choose $p=qL_n$ with $q(u)=[(1+u)/(1+r)]^{N-n}$. Its degree is less than $N$ and in the mixed channel it retains the factor $(1+u)^4$, as required. The weight $q$ is at most one on the support of $\mu$ but grows exponentially on $[s,1]$ for $r<s<1$. Hence \Eq{scope:moment} gives
\begin{equation}
 \left(\frac{1+s}{1+r}\right)^{N-n}
 \int_s^1\dd u\,|L_n|^2
 \le \|\mu\|_{\mathrm{TV}}\|L_n\|_\infty ,
\end{equation}
where $\|\mu\|_{\mathrm{TV}}$ denotes total variation and unqualified norms refer to $[-1,1]$.

Every polynomial $L$ of degree less than $n$ satisfies
\begin{equation}
 \|L\|_\infty\le n\|L\|_2,\qquad
 \|L\|_2\le C_s n A_s^n\|L\|_{L^2([s,1])}
\end{equation}
for some $A_s>1$. For the first bound expand in orthonormal Legendre polynomials and use $|P_j|\le1$. For the second, expand on $[s,1]$ instead. The affine argument of $P_j$ ranges over a fixed compact interval as $u$ traverses $[-1,1]$, so the three-term recurrence bounds $|P_j|$ there by $A_s^j$. Cauchy--Schwarz gives both estimates. Consequently
\begin{equation}
 \|L_n\|_2\le C_s^2 n^3 A_s^{2n}
 \left(\frac{1+r}{1+s}\right)^{N-n}\|\mu\|_{\mathrm{TV}}
 \longrightarrow0 .
\end{equation}
By \Eq{scope:moment}, $\mu$ annihilates every fixed wave. Polynomials are dense on $[-r,r]$, and the mixed prefactor is bounded away from zero there. Thus $\mu=0$.

\subsection{Sharpness of the partial-wave bounds}\label{scope:sharp}

Can the two nonuniform even-spin towers of Theorem~17 survive if we also know the amplitude for arbitrarily small deflections, suppressed by the weight in Eq.~(272) of the main text?

Prescribe any countable family of smooth angular weights $w_a$ vanishing with all their derivatives on $\Gamma=\{\vec m'=\pm\vec m\}$. We shall construct a common BMS action independent of $G$ and unitary maps $S_G$ tending to the identity in operator norm, with both towers present, for which
\[
 w_a A_G\longrightarrow w_a B\quad\text{in }C^\infty
 \qquad\text{for every }a .
\]
Here $B$ is the Born kernel between distinct axes and $w_aB$ extends smoothly by zero on $\Gamma$. We include the weight of Eq.~(272) in the list and close the list under independent reversals of the incoming and outgoing directions. It remains countable. Since the weight of Eq.~(272) is positive off $\Gamma$, this also gives convergence with all derivatives on compact subsets of the region of distinct axes. We use smooth local helicity frames throughout.

\emph{Omitting the low spins.}---In \Sec{scope:density} the test region stays away from $\Gamma$. To approach $\Gamma$ we shall exploit the freedom to change the Born partial waves by angular contact terms. Work in one of the two equal-helicity channels or in the mixed channel oriented along the positive-helicity graviton. Reversing this orientation gives the exchanged amplitude. Let $F$ be the Hermitian finite part of Appendix~C, with real multipliers $F_j$ in the chosen channel. Given any lower cut-off $n$, interpolate a real polynomial $p$ such that
\[
 p(j(j+1))=-F_j\qquad\text{at every allowed }j<n .
\]
The operator $F+p(J^2)$ has no such partial waves. Since the rotation Casimir $J^2$ is differential, the added kernel is supported on $\Gamma$, including the even projection for equal helicities.

Smooth the outgoing direction by applying
\[
 R_\epsilon=\int_{SO(3)}\dd R\,h_\epsilon(R)U(R),
 \qquad F_\epsilon=R_\epsilon\big[F+p(J^2)\big],
\]
where $U(R)$ implements rotations and $h_\epsilon$ is a nonnegative smooth central approximate identity, symmetric under inversion. Use a rescaled radial bump of integral one supported on rotations through angles at most $\epsilon$. The multipliers remain real and the omitted waves remain absent.

We verify that $w_a F_\epsilon\to w_a B$ in this channel with all derivatives. Write $r=\min(\theta,\pi-\theta)$. For fixed $n$ and derivative order $b$, the $C^b$ norm of $F_\epsilon$ grows at most as a power of $\epsilon^{-1}$. Indeed, the rotation-invariant kernel lifts to a distribution of finite order in the relative rotation of the two frames. Convolution differentiates the rescaled bump, whose derivatives of order $s$ are $O(\epsilon^{-3-s})$. Thus on $r\le2\epsilon$ the product and all its derivatives tend uniformly to zero, since every derivative of $w_a$ is $O(r^N)$ for every $N$.

For $r>2\epsilon$ only the ordinary Born kernel enters the average, at distances at least $r/2$ from $\Gamma$. Its derivatives grow at most as inverse powers of $r$, by the angular factors $1/[x(1-x)]$ and $(1-x)^3/x$, $x=(1-\cos\theta)/2$, and the rotations to local frames. Indeed the unit normal to the scattering plane is obtained by dividing $\vec m\times\vec m'$ by $\sin\theta$. Differentiating the rotated kernel therefore gives the same type of bounds uniformly in $\epsilon$. Multiplication by $w_a$ makes the contribution from $2\epsilon<r<\delta$ arbitrarily small in $C^b$ as $\delta\downarrow0$. On $r\ge\delta$ ordinary smooth convergence suffices.

For fixed $\epsilon$ the smooth kernel $F_\epsilon$ has a partial-wave expansion converging in every $C^b$ norm, by repeated application of the angular Laplacian. We can therefore approximate the weighted amplitude to any prescribed accuracy for finitely many weights and derivatives using a finite interval of spins beginning at $n$.

\emph{Which copies carry collective charge?}---At step $l$ apply this construction successively to $++$, $--$ and the mixed channel, starting at $n=4$ and beginning each new interval above the preceding one, also from one step to the next. In each channel require error at most $M^2/l$ in $C^l$ for the first $l$ weights. Denote the resulting direct sum of three finite partial-wave sums by $K_l$. It is self-adjoint and commutes with rotations.

At each even spin $j\ge4$ give collective charge to the copy in the channel assigned that interval, choosing any one copy at unused even spins. Keep every odd spin collective. At spins zero and two give collective charge to neither copy. The remaining states form two complete even-spin towers.

Identify each tower, spin by spin, with $L^2_{\mathrm{even}}(S^2,\dd\Omega_{\vec a})$ by a unitary map respecting rotations. On it let the rest charge act by multiplication by $M[f(\vec a)+f(-\vec a)]/2$, as in \Eq{pair}. The axis $\vec a$ labels a charge profile and need not be the measured beam axis. On the collective subspace use $(M/4\pi)\int\dd\Omega\,f$. Both assignments are covariant under rotations, with monopole $M$ and vanishing dipole. At momentum $P$ use the rest charge on $f_P=B_P^{-1}f$ with the convention of \Eq{collect}. With the usual Wigner rotations this gives the prescribed Poincar\'e action and a common BMS action independent of $G$. Strong continuity of the supertranslation phases follows by bounded convergence.

Each $K_l$ acts only on collective copies, so its extension in Wigner coordinates over the mass shell commutes with this action. For fixed $l$ the kernel of $(\exp(\mathrm iG K_l)-I)/(\mathrm iG)-K_l$ is $O_l(G)$ in $C^l$ since only finitely many waves occur. Choose $G_l\downarrow0$ so that for $0<G\le G_l$ the error after multiplication by each of the first $l$ weights is at most $M^2/l$ in $C^l$ and $G\|K_l\|\le1/l$. Put
\begin{equation}
 S_G=\exp(\mathrm iG K_l),\qquad G_{l+1}<G\le G_l .
\end{equation}
These maps are unitary and $\|S_G-I\|\le1/l$. For each fixed weight and derivative order the weighted error tends to zero. Yet the lowest active spin tends to infinity, so every fixed partial wave of $S_G$ is eventually the identity.

\subsection{Convergence modulo angular contact terms}\label{scope:contacts}

Why does boundedness on the tests of Theorem~18 suffice when individual partial waves need not converge? Let $\Gamma$ be the union of the two graphs $\vec m'=\pm\vec m$. Write $\mathscr F$ for the closed subspace of smooth angular tests of the helicity amplitudes which vanish with all their derivatives on $\Gamma$. On $\mathscr F$ we may replace $A_{G_n}$ by $X_n=S_{G_n}/(\mathrm iG_n)$. The advantage is that $X_n$ respects the two BMS actions even when these differ.

By hypothesis the restrictions of $X_n$ to $\mathscr F$ are pointwise bounded. Since $\mathscr F$ is a Fr\'echet space, the uniform boundedness principle gives a finite $d$ and a common constant $C$ such that
\begin{equation}\label{scope:flatbound}
 |\langle X_n,\varphi\rangle|\le C\|\varphi\|_{C^d},
 \qquad \varphi\in\mathscr F .
\end{equation}
Use a rotation-invariant norm. By Hahn--Banach we can extend these restrictions to all smooth tests with the same bound. Averaging over rotations and imposing Bose symmetry gives invariant extensions $T_n$. Passing to a subsequence, $T_n$ converges distributionally to some $T$, by weak-$*$ compactness on the dual of the separable $C^d$ test space. Away from $\Gamma$, $T$ agrees with the Einstein Born kernel.

The differences $C_n=X_n-T_n$ are supported on $\Gamma$. Can their orders grow indefinitely? Let $\Phi$ be the smoothing operator from the outgoing to the incoming space associated with a test kernel $\varphi$, and let $\Delta$ be the nonnegative angular Laplacian on the incoming helicity bundles. In trace and Hilbert--Schmidt norms,
\begin{equation}\label{scope:tracebound}
 \begin{aligned}
 |\tr(X_n\Phi)|&\le\|X_n\|\,\|\Phi\|_1,\\
 \|\Phi\|_1&\le\|(1+\Delta)^{-1}\|_2
                  \,\|(1+\Delta)\Phi\|_2 .
 \end{aligned}
\end{equation}
The inverse is Hilbert--Schmidt since the spin-$j$ eigenvalues of $\Delta$ grow as $j^2$ and their multiplicities are $O(j)$. The last factor is bounded by a constant times $\|\varphi\|_{C^2}$. Thus each $X_n$ has order at most two, however large its operator norm. All the $C_n$ have order at most $r=\max(d,2)$.

The invariant angular contact terms of order at most $r$ form a finite-dimensional space $\mathscr C_r$. Indeed they depend only on the normal derivatives of the tests through order $r$ on the two graphs. By invariance we may first average the tests over rotations. Each graph is a single rotation orbit, so these derivatives of the averaged test are determined by finitely many components at one point of each graph.

It remains to recover the relations between partial waves lost in subtracting $C_n$. In the product of the spin multiplicity matrix spaces, let $\mathscr L$ be the closure of the sequences of partial waves of bounded intertwiners between the two fixed actions. Convergence here means convergence at each fixed spin. Since $\mathscr C_r$ is finite-dimensional, its image in the quotient by $\mathscr L$ is closed. Hence $\mathscr L+\mathscr C_r$ is closed. Each $T_n$ belongs to this sum, as does $T$, since smooth harmonics test every matrix entry. For some $C_*\in\mathscr C_r$ the extension $B=T-C_*$ therefore belongs to $\mathscr L$.

To see what this entails, fix a nonuniform irreducible component and group its equivalent copies together. At every sufficiently large even $j$ let $U_j,V_j$ embed the incoming and outgoing copy spaces isometrically in the respective spin multiplicity spaces. Choose these embeddings once using the same model of the irreducible representation on both sides. Schur's lemma gives, for the partial waves $Y_j$ of each bounded intertwiner,
\begin{equation}\label{scope:both}
 Y_j U_j=V_j R,\qquad
 Y_j^\dagger V_j=U_j R^\dagger .
\end{equation}
The same rectangular matrix $R$ occurs at every such spin. We can recover it as $V_j^\dagger Y_j U_j$ at any one of them. Thus both relations pass to $B_j$ by closure, without assuming that $B$ acts boundedly on the Hilbert space. If incoming copies occur, $B_j^\dagger B_j U_j=U_jR^\dagger R$ gives a common singular value. If only outgoing copies occur, $B_j^\dagger V_j=0$ gives the common value zero. Appendix~C of the main text excludes either possibility.

\emph{How strongly may we suppress small deflections?}---Retain the Einstein limit between distinct axes and fix one sequence $G_n\downarrow0$ throughout. Write $h=\sin^2\theta=1-(\vec m'\cdot\vec m)^2$ and denote the Born kernel off $\Gamma$ by $B$. We claim that boundedness on every test in $\mathscr F$, as in Eq.~(273) of the main text, is equivalent to
\begin{equation}\label{scope:finitepower}
 h^k A_{G_n}\longrightarrow h^k B
 \quad\text{on all smooth angular tests, for some integer }k\ge1 .
\end{equation}
Here $h^k B$ is defined by local integrability. Indeed $B$ grows at most as $h^{-1}$. Even boundedness of the left-hand side on each test suffices in one direction, since $\varphi/h^k$ extends smoothly by zero for every $\varphi\in\mathscr F$.

Conversely, choose $2k>\max(d,2)$ with $d$ as in \Eq{scope:flatbound}. For a smooth test $\psi$ cut off $h^k\psi$ by a smooth factor $\chi(h/\epsilon^2)$, with $\chi=0$ below one and $\chi=1$ above four. The difference of two such tests with radii at most $\epsilon$ belongs to $\mathscr F$ and is $O_\psi(\epsilon^{2k-d})$ in $C^d$, since $h$ vanishes quadratically in normal coordinates. Thus their pairings with $A_{G_n}$ are uniformly Cauchy by \Eq{scope:flatbound}. For each fixed $n$ the cut-off tests converge in $C^2$, so \Eq{scope:tracebound} identifies the limit with the pairing against $h^k\psi$. We may therefore first take the Einstein limit away from $\Gamma$ and then remove the cut-off. This proves \Eq{scope:finitepower} for every sufficiently large $k$.

The weight need not be rotation invariant. Suppose a smooth scalar weight $w(\vec m',\vec m)$ has a nonzero transverse Taylor coefficient, possibly of order zero, somewhere on either graph. Assume boundedness of $wA_{G_n}$ on every smooth test in every ordered helicity channel on the two spheres. Multiply by $\overline w$ and average $|w|^2$ over simultaneous rotations and independent reversals of the two directions. Rotation covariance and Bose symmetry allow us to transfer these operations to the tests, including the exchange of helicity labels. The resulting bound is uniform over the averaging group by equicontinuity of the weighted kernels on smooth tests and compactness of the group.

If $a$ is the least transverse order occurring anywhere on $\Gamma$, the averaged weight is $h^a b(h)$ near $\Gamma$, with $b$ smooth and $b(0)>0$. Indeed, at fixed small angular separation we average over the base point and the unit normal direction on both graphs. The leading coefficient is a positive multiple of the mean square of the first nonvanishing homogeneous Taylor term. The average is smooth and even in the signed separation, hence smooth in $h$ near zero. Dividing locally by $b$ and using the Einstein limit elsewhere gives boundedness after multiplication by $h^a$. This suffices also for $a=0$.

\emph{Can we use two fixed angular regions?}---In the space of axes $\mathbb{RP}^2$ take two externally tangent closed geodesic discs $D$ and $D'$ meeting at just one point. For every smooth incident packet $v$ supported in $D$ and outgoing packet $u$ supported in $D'$, with arbitrary helicities, require
\begin{equation}\label{scope:tangent}
 \sup_n|\bra u A_{G_n}\ket v|<\infty .
\end{equation}
The packets are smooth on the whole space of axes. Their supports may reach the point of contact, although all derivatives vanish there. Thus every product test belongs to $\mathscr F$. We show that \Eq{scope:tangent} conversely implies boundedness on the whole of $\mathscr F$.

The two spaces of packets with these support restrictions are closed Fr\'echet subspaces of the smooth sections. For fixed $v$, uniform boundedness gives a common bound in $u$ by a multiple of a $C^a$ norm. The closed sets of $v$ for which the bound is $m\|u\|_{C^a}$ for all $n,u$, with $a,m$ nonnegative integers, therefore cover the incident space. One of these sets has interior by Baire's theorem. Taking differences and rescaling gives, for suitable constants $p,C$,
\begin{equation}\label{scope:packetbound}
 |\bra u A_{G_n}\ket v|\le C\|u\|_{C^p}\|v\|_{C^p}.
\end{equation}
With rotation-invariant norms this holds on every simultaneous rotation of the two discs.

Consider any two axes at distance $s$ with $r\le s\le2r$ and $r$ small. Rotate them onto the common normal through the point of contact, each at distance $s/2$ inside its disc. Hence \Eq{scope:packetbound} holds on the product of balls of radius $r/4$ about the original axes. The freedom to rotate the preparation is essential here.

Split a test $\varphi\in\mathscr F$ near coincidence into overlapping shells of this form with $r=2^{-l/2}$ for all sufficiently large integers $l$. On each shell a smooth partition of unity requires at most $O(r^{-4})$ product patches of radii $r/8$, with derivatives of order $q$ bounded by $C_q r^{-q}$. Such a partition follows from grids of mesh proportional to $r$ in finitely many coordinate charts. In local helicity frames, rescale each patch by $r$ and expand the localised test in a Fourier series on a fixed box. Flatness gives, for all $N,L$, a bound on its coefficients
\begin{equation}\label{scope:patch}
 |c_{\alpha\beta}|\le C_{\varphi,N,L}\,r^N(1+|\alpha|+|\beta|)^{-L},
 \qquad \alpha,\beta\in\mathbb Z^2 ,
\end{equation}
by integration by parts. Indeed every fixed derivative of $\varphi$ vanishes faster than any power of $r$ on the shell.

Multiply the Fourier factors by smooth cut-offs equal to one on the patch and supported in the balls of radius $r/4$. Their $C^p$ norms are bounded by $C r^{-p}(1+|\alpha|)^p$ and $C r^{-p}(1+|\beta|)^p$, respectively. Taking $L>2p+4$ in \Eq{scope:patch} and applying \Eq{scope:packetbound} gives a bound $O_\varphi(r^{N-2p-4})$ for the entire shell, uniformly in $n$. Choose $N>2p+4$ and sum. The shell decomposition converges in $C^\infty$ by flatness, and away from coincidence the Einstein limit already supplies boundedness. This proves the converse.

If we require each support to lie strictly inside its disc, every such pair has positive separation. The bound then follows from the Einstein limit between distinct axes alone.

\subsection{Dependence of the representation on Newton's constant}\label{scope:escape}

Suppose that the two actions coincide at each $G$ but may vary with $G$. Assume now that $A_G$ converges even on tests meeting $\Gamma$, to a distributional extension of the Einstein kernel. Could a nonuniform charge survive at some fixed spin?

Suppose that along a sequence $G_n\downarrow0$ a nonuniform tower begins at spin at most $J$. By Appendix~C it contains every even $j\ge\max(J,4)$. Since the action is common to both sides, $A_{G_n}$ commutes with it. Its partial-wave matrices share an eigenvalue $z_n$ at all these spins. At any one such spin the matrices converge, so a subsequence of $z_n$ converges to $z$. Taking the limit at each fixed even spin gives the same eigenvalue $z$ throughout this range, contrary to Appendix~C. Thus every fixed finite collection of spins is eventually collective.

To retain a nonuniform charge, let $k=k(G)\ge4$ be an integer tending to infinity. Use the rotation orbit of the directional profile in \Eq{pair}. Its stabiliser is the normaliser of the axial $SO(2)$ in $SO(3)$, isomorphic to $O(2)$. Take the irreducible representation of this stabiliser with axial weights $\pm k$ exchanged by an axis reversal. On square-integrable sections of the associated bundle over $\mathbb{RP}^2$, the charge acts by multiplication by \Eq{pair}. Rotations supply one copy of each $j\ge k$, since precisely these spins contain the pair of weights $\pm k$. Transport this representation by a rotation intertwiner to the mixed-helicity partial waves with $j\ge k$. Give the orthogonal complement collective charge and induce over the mass shell.

For the Hermitian finite part $B$ of Appendix~C and the projection $\Pi_{<k}$ onto spins below $k$, set
\begin{equation}\label{scope:tail}
 S_G=\exp\!\left(\mathrm iG\,\Pi_{<k} B\Pi_{<k}\right).
\end{equation}
The exponent acts only within the collective sector and commutes with rotations, so the unitary rest map lifts to a BMS intertwiner. For each fixed spin $A_{G,j}\to B_j$. Moreover $\|A_{G,j}\|\le\|B_j\|=O(\log(2+j))$ uniformly in $G$, by the spectral theorem and the finite parts in Appendix~C. The rapid decay of smooth test coefficients gives global distributional convergence. The nonuniform tower survives at every $G>0$.

\section{Supertranslation charge away from the beams}\label{svii}

\subsection{The charge measured together with the graviton momenta}\label{svii:a}

How much freedom does the gravitational field have to compensate for the charge of a graviton observed in a frequency interval $B=(a,b)$, with $0<a<b<\infty$? We retain the hypotheses of \Sec{charges}. Let $\mathfrak h_B$ be the one-graviton space with helicities $\lambda=\pm2$ and measure
\begin{equation}\label{sx:kappa}
 \dd\kappa(k)=\frac{\omega\,\dd\omega\,\dd\Omega_{\vec n}}{2(2\pi)^3},
 \qquad k=\omega q(\vec n),\qquad \omega\in B .
\end{equation}
Take smooth complex mode tests of compact support in $B$ and in polarisation charts, and finite sums of such tests. For the unitary Weyl operators we assume
\begin{equation}\label{sx:weyl}
 W(g)W(h)=\mathrm e^{-\mathrm i\,\operatorname{Im}\langle g,h\rangle}W(g+h),
 \qquad U(f)W(h)U(f)^\dagger=W(u_fh),
 \qquad (u_fh)(k,\lambda)=\mathrm e^{\mathrm i\omega f(\vec n)}h(k,\lambda).
\end{equation}
For constant $f$ the last two relations give time translation covariance. The Hamiltonian is bounded below and our tests are closed under smooth frequency multipliers. We give the argument of Appendix~B of Ref.~\cite{MolEnergy} in \Sec{svii:band}. It yields
\begin{equation}\label{sx:band}
 \cH\simeq\mathscr F(\mathfrak h_B)\otimes\mathscr K_B,\qquad
 W(h)=W_{\mathrm F}(h)\otimes I ,
\end{equation}
where $\mathscr F$ is symmetric Fock space and $W_{\mathrm F}$ its Weyl representation. We may alternatively assume \Eq{sx:band} and supertranslation covariance directly. For nested intervals the smaller one must describe the same modes in either representation. Indeed the Fock space of the larger interval factors over the smaller one and its complement, and the Weyl operators in the smaller interval generate all bounded operators on its Fock factor. Thus the measurements of particle number and momenta agree on overlaps. No Fock representation down to zero frequency is required.

On the first factor, $\Gamma(u_f)$ applies $u_f$ to each graviton. By \Eq{sx:weyl}, $(\Gamma(u_f)^\dagger\otimes I)U(f)$ commutes with every $W(h)$ in the interval. Irreducibility on the first factor therefore gives
\begin{equation}\label{sx:factor}
 U(f)=\Gamma(u_f)\otimes V_B(f).
\end{equation}
On the subspace $\ket{\Omega_B}\otimes\mathscr K_B$ with no gravitons in $B$, the full charge spectral measure restricts to a spectral measure $E_{r_B}$ for $V_B$. Its outcomes $r_B$ are real distributions on $\CS$. Consequently the full charge and the observed momenta can be measured simultaneously. For $n$ gravitons in the interval their joint measurement gives
\begin{equation}\label{sx:joint}
 \charge=r_B+\sum_{i=1}^n L_{k_i},\qquad
 L_{k_i}=\omega_i\delta_{\vec n_i},\qquad
 P=p_{r_B}+\sum_{i=1}^n k_i,\qquad
 p_r^\mu=r[q^\mu].
\end{equation}
Indeed, pushing the product of the momentum and residual spectral measures forward by the sum in \Eq{sx:joint} gives the phases in \Eq{sx:factor} for every $f$. This determines the spectral measure since a countable dense family of tests distinguishes distributions.

To see the restriction on correlations, let $\nu_B$ be a probability measure with the same null sets as $E_{r_B}$. Take, for instance, a positively weighted mean of the spectral laws of a countable dense subset of the unit sphere in $\mathscr K_B$. Label the particles in random order, summing over their helicities. For every normalisable state the joint law on the event of observing $n$ particles is absolutely continuous with respect to
\begin{equation}\label{sx:domination}
 \dd\nu_B(r_B)\prod_{i=1}^n\dd\kappa(k_i).
\end{equation}
For a permutation-invariant null set of this measure the corresponding joint projection annihilates every product vector by Fubini, and hence every vector by density. For ordered labels one applies this argument to the union over permutations. Thus even entanglement cannot concentrate the momenta, at given $r_B$, on a set of zero product mass-shell measure.

For example, $H^{-1}(S^2)$ is a Borel set of profiles, since membership amounts to boundedness of the partial sums of the squared Sobolev norm. For $n\ge1$, fixing $r_B,k_2,\ldots,k_n$ fixes the charge $r=r_B+\sum_{i=2}^n L_{k_i}$ of everything except the first graviton, as in Sec.~I~E of the main text. At most one direction of $k_1$ can then give $\charge\in H^{-1}$. Otherwise, subtracting two profiles and cutting off smoothly near one of the two distinct directions would put a nonzero point charge in $H^{-1}$, contrary to the logarithmic divergence in Theorem~19 of the main text. By \Eq{sx:domination} this event has probability zero for $n\ge1$. For $n=0$ the charge is $r_B$. Thus in the full Hilbert space
\begin{equation}\label{sx:vacuum}
 E(H^{-1})=\ket{\Omega_B}\bra{\Omega_B}\otimes E_{r_B}(H^{-1}).
\end{equation}
A countable increasing sequence of intervals exhausting $(0,\infty)$ suffices to exclude every positive-frequency graviton on this subspace. The residual degrees of freedom can still carry energy.

\emph{Why require the transformation law of the field?}---On ordinary graviton Fock space let a supertranslation multiply each configuration of total momentum $P$ by $\mathrm e^{\mathrm iL_P[f]}$, extending \Eq{collect} to null $P$ by the directional charge and setting $L_0=0$. This gives a strongly continuous BMS action by Lorentz covariance and dominated convergence. It preserves the ordinary translations and particle counters. Yet adding a graviton of momentum $k$ to a configuration of timelike momentum $P$ changes the charge by the smooth distribution $L_{P+k}-L_P$. The change required by \Eq{sx:weyl} is $L_k$, as follows by differentiating the covariance relation for $W(th)$ and $W(\mathrm i th)$ at $t=0$ on finite-particle vectors. Thus the counters and the Poincar\'e action alone do not imply \Eq{sx:joint}.

\subsection{Conditioning on invariant mass}\label{svii:b}

The Weyl operators may change the invariant mass. What we can restrict to the mass shell is the joint law in \Eq{sx:joint}. Consider $n\ge1$ and $P$ future timelike. For given $r_B$ we use the phase-space measure
\begin{equation}\label{sx:mass}
 \dd\Phi_{M,r_B}^{(n)}
 =\mathbf 1_{\{P^0>0\}}\delta(P^2-M^2)\prod_{i=1}^n\dd\kappa(k_i),
 \qquad M>0 .
\end{equation}
The delta function denotes the measure obtained by eliminating $\omega_1$. Indeed, for $R=p_{r_B}+\sum_{i=2}^n k_i$ we have
\begin{equation}\label{sx:jacobian}
 \frac{\partial P^2}{\partial\omega_1}
 =2R\cdot q(\vec n_1)=2P\cdot q(\vec n_1)>0,
 \qquad \omega_1=\frac{M^2-R^2}{2R\cdot q(\vec n_1)} .
\end{equation}
Keep only solutions in $B$ with $P^0>0$. The factor $\omega_1\,\dd\omega_1$ in \Eq{sx:mass} is then replaced by $\omega_1/(2P\cdot q(\vec n_1))$. The direction still has a density with respect to solid angle. In particular the exceptional direction in the proof of \Eq{sx:vacuum} still has probability zero.

On the future timelike region \Eq{sx:domination} disintegrates as $2M\,\dd M\,\dd\nu_B(r_B)\,\dd\Phi_{M,r_B}^{(n)}$. Multiplying by the joint probability density and normalising the conditional laws therefore gives absolute continuity with respect to $\dd\Phi_{M,r_B}^{(n)}$ for almost every $(M,r_B)$ in their marginal law. One may take a common exceptional set of masses for all vectors by first disintegrating a scalar spectral measure with the same null sets as the joint projections, formed as for $\nu_B$ from a countable total family of unit vectors. Indeed, their components are total in almost every mass fibre, so the conditional scalar measure there detects every nonzero joint projection. The same construction applies simultaneously to a countable exhaustion by intervals.

At a separately prescribed mass the measurement laws must be supplied on that shell. We require \Eq{sx:joint}, compatibility on nested intervals and the following condition for each $n\ge1$ of positive probability. Given $n$ and $r_B$, the momenta must have a density with respect to \Eq{sx:mass} for almost every $r_B$ in the conditional law. This hypothesis concerns the measurements on the state. The particle counters need not map a chosen BMS-invariant sector into itself. Every state in that sector normalisable in the ambient mass fibre inherits the preceding null sets.

For two gravitons with $p_{r_B}=0$, fixing the four-momentum as well would remove three more variables. Indeed, fixing $P=(M,\vec0)$ forces $k_2=(M/2)q(-\vec n_1)$ and $\omega_1=M/2$. At fixed $M$ alone the two momenta range over a five-dimensional manifold. It is this freedom to vary the total velocity which we use below. The distinction also matters for the spin measurement of Theorem~13 of the main text. The weight is fixed in the original frame, so the rest-frame weight $B_P^{-1}f$ varies with $P$.

\subsection{Which Lorentz transformations preserve the charge?}\label{svii:c}

Take two of the observed gravitons and fix the residual charge $r_B$ and the remaining momenta in the interval. Put
\begin{equation}\label{sx:pair}
 s=r_B+\sum_{i=3}^n L_{k_i},\qquad
 \mu=L_{k_1}+L_{k_2},\qquad
 \charge=s+\mu,\qquad L_{k_i}=\omega_i\delta_{\vec n_i}.
\end{equation}
Write $p_s^\mu=s[q^\mu]$, where $q^\mu=(1,\vec n)$. The pair varies on
\begin{equation}\label{sx:five}
 \Sigma_s=\{(k_1,k_2): k_i^2=0,\ k_i^0>0,\ P=p_s+k_1+k_2,\ P^2=M^2,\ P^0>0\}.
\end{equation}
We may restrict both frequencies to $B$. Since $\partial P^2/\partial\omega_i=2P\cdot q(\vec n_i)>0$, this is a smooth five-dimensional manifold wherever nonempty. In particular, both directions remain free. The measure in \Sec{svii:b} induces the smooth measure class on this surface before multiplication by the packet density. No condition on the sign of $s[f]$ will be needed.

Let $\mathcal L=SO^+(3,1)$ and $\mathfrak l$ be its Lie algebra. The action on a distribution $s$ is $(gs)[f]=s[g^{-1}f]$. Every orbit map is smooth upon evaluation on any smooth test, since the transformed test depends smoothly on $g$ in $C^\infty(\CS)$. Write $\mathfrak h_s=\{X\in\mathfrak l:Xs=0\}$.

Amongst the distributions $Xs$ those supported at finitely many points form a vector subspace of dimension at most six. Let $F_s$ be the union of the supports of a basis. It is finite and contains the support of every such variation. We may henceforth omit coincident directions and directions in $F_s$. Each of these exceptions has codimension two in \Eq{sx:five}.

Put $A=\{\vec n_1,\vec n_2\}$. For a tangent vector $v=(v_1,v_2)$ to $\Sigma_s$, the variation $D\mu(v)$ is supported on $A$. We can recover $v_i^\alpha$ by applying this distribution to $q^\alpha$ multiplied by a cut-off equal to unity near $\vec n_i$ and zero near the other direction. Hence $D\mu$ has rank five. The same local tests applied to $X\mu$ recover $Xk_i$, since $gL_k=L_{gk}$. In particular, if $X\charge=0$, then $Xs=-X\mu$ is supported in $F_s\cap A=\varnothing$. This proves the Lie algebra assertion of Sec.~X of the main text. The argument works for any finite number of observed momenta. The equality of Lie algebras is a measurable condition. Both sides are kernels of systems of linear equations in six real variables, obtained by evaluating the variations on a countable dense family of tests. Since one kernel contains the other, it suffices to compare the ranks.

We shall need two dimension bounds when $s\ne0$. First, $\dim\mathfrak h_s\le4$. Otherwise $\mathfrak h_s$ contains two independent rotation generators and hence all three, by taking their bracket. It also contains a nonzero pure boost. Rotation invariance makes $s$ a constant multiple of the area measure, and the boost cannot preserve its four-momentum unless that multiple vanishes.

Next, for a nonidentity $g\in\mathcal L$ of finite order put $\mathfrak m_g=(1-\operatorname{Ad}_g)\mathfrak l$. Then
\begin{equation}\label{sx:transverse}
 \dim_{\R}\mathfrak m_g=4,\qquad
 \dim_{\R}(\mathfrak h_s\cap\mathfrak m_g)\le2 .
\end{equation}
Indeed, $g$ is conjugate to a rotation. Using $\mathfrak l\simeq\mathfrak{sl}_2(\C)$ as a real Lie algebra, diagonalise a lift of $g$ to $SL(2,\C)$. Its eigenvalues are distinct, so $\mathfrak m_g$ is the complex plane of off-diagonal matrices. Any real three-plane in it meets its multiple by $\mathrm i$ in at least a complex line. If $\mathfrak h_s$ contained such a three-plane, it would contain $u,\mathrm i u,w$ with $u,w$ complex linearly independent in that plane of matrices. Their brackets $[u,w]$ and $\mathrm i[u,w]$ span the complex diagonal line, giving at least five real dimensions in $\mathfrak h_s$.

\begin{proposition}[Discrete symmetries of the full charge]\label{sx:trivial}
For any fixed nonzero real distribution $s$, the pairs in $\Sigma_s$ for which $s+\mu$ has a nontrivial Lorentz stabiliser lie in a countable union of smooth images of dimension at most four.
\end{proposition}
\begin{proof}
The stabiliser preserves $P$ and is therefore a closed subgroup of the rest rotations. If nontrivial, it contains a nonidentity element of finite order. Indeed, an infinite closed subgroup has positive dimension and contains a circle of rotations. There are only countably many conjugacy classes of such elements in $\mathcal L$, since their rotation angles are rational multiples of $2\pi$.

Fix one class $C$. It has dimension four by \Eq{sx:transverse}. On $\Sigma_s\times C$ consider the equation
\begin{equation}\label{sx:stabeq}
 g\charge-\charge=0 .
\end{equation}
At a solution the derivative in the momenta is $(g-1)D\mu(v)$. If $gA\ne A$, a variation in its kernel gives an invariant distribution supported on $A\cap gA$, which contains at most one point. A nonzero variation would therefore be supported on a fixed ray. Its momentum variation $v_i$ must be fixed by $g$ and tangent to the null cone at $k_i$. In a frame where $g$ is a rotation, its fixed vectors lie in the plane of time and the rotation axis. Tangency then requires $v_i$ proportional to $k_i$. The other variation vanishes, so $P\cdot v_i=0$ forces $v_i=0$. Thus the derivative already has rank five.

Suppose $gA=A$. If both rays are fixed, the same argument leaves at most the two energy variations. If $g$ exchanges the rays, invariance of $D\mu(v)$ gives $v_2=gv_1$ by the local translation tests. The tangent space of the first null cone has dimension three. The mass constraint $P\cdot(v_1+gv_1)=0$ removes one dimension, since $P\cdot(k_1+gk_1)>0$. In both cases the momentum derivative has rank at least three.

Varying $g$ by conjugation gives the derivatives $X\charge$ with $X\in\mathfrak m_g$, since $g\charge=\charge$. Modulo distributions supported on $A$, these derivatives are $Xs$. If $Xs$ is supported on $A$ it vanishes by the choice of $F_s$. Hence \Eq{sx:transverse} adds at least two independent directions to the momentum derivative, which in this case is supported on $A$.

In all cases five smooth real tests can be chosen on which the derivative has rank five, since tests separate distributions. The implicit function theorem for these five scalar equations places the solutions locally in a manifold of dimension $5+4-5=4$. A countable subcover suffices by second countability. Projection to $\Sigma_s$ and inclusion of the omitted angular configurations give the assertion.
\end{proof}

\subsection{How many rotation orbits contribute?}\label{svii:d}

\begin{proposition}[A prescribed Lorentz orbit]\label{sx:orbit}
Fix $s\ne0$ as above and any profile $\eta$. The pairs in $\Sigma_s$ for which $s+\mu=g\eta$ for some $g\in\mathcal L$ lie in a countable union of smooth images of dimension at most four.
\end{proposition}
\begin{proof}
On $\Sigma_s\times\mathcal L$ the momentum derivative of $s+\mu-g\eta$ has rank five. At a zero, varying $g$ gives $-X\charge$ for all $X\in\mathfrak l$. Modulo distributions supported on $A$, these variations have rank $6-\dim\mathfrak h_s\ge2$, again excluding the directions in $F_s$. Seven scalar tests therefore suffice to put the zero set locally in a manifold of dimension $5+6-7=4$. Project as in Proposition~\ref{sx:trivial}.
\end{proof}

Smooth images of lower dimension have zero smooth volume. Thus, even after integration over the fixed data in \Eq{sx:pair}, the part of the charge law on which the two gravitons are observed and $s\ne0$ is concentrated on profiles with trivial stabiliser and assigns zero probability to each prescribed Lorentz orbit. Here we use the conditional density of \Sec{svii:b}. In the Bose space one may order the momenta at random and apply the argument to each pair. The assertions concern the measured charges. The operators counting the gravitons need not preserve the BMS-invariant sector.

To see the implication for spin, transport each charge to $\charge_0=B_P^{-1}\charge$ as in \Sec{restproof}. Two charges belong to the same Lorentz orbit precisely when their rest profiles differ by a rotation. We give the measurability details since a single orbit may have zero probability. In real spherical harmonic coordinates the distributions are the sequences of at most polynomial growth, a Borel subset of the countable product of real lines. Rotations act continuously in the product topology. The profiles fixed by some rotation outside a given open neighbourhood of the identity form a closed set by compactness. A countable neighbourhood basis thus detects all nontrivial stabilisers.

We can select one rest profile from each rotation orbit measurably. In a metric for the product topology choose successively the first closed ball of radius $2^{-k}$ from a fixed countable dense set of centres whose intersection with the orbit and all previous balls is nonempty. For any fixed finite list of balls the condition is closed by compactness of the rotation group. The nested intersections select a single profile, depending only on the orbit. On the orbits with trivial stabiliser the rotation taking this representative to $\charge_0$ is unique and measurable, as is seen by approximating it from a countable dense set of rotations. Rotating $\charge_0$ by $R$ multiplies this rotation on the left by $R$.

If the event under consideration has positive probability, its law on the selected representatives is a nonzero finite measure without point masses by Proposition~\ref{sx:orbit}. It can therefore be divided into arbitrarily many disjoint Borel sets of positive measure. Restrict to orbits with trivial stabiliser. The probability contributed by the event is bounded above on every set of orbits by the full charge probability of the packet. Consequently each of these sets gives a nonzero spectral projection in the sector. These projections commute with the Poincar\'e action, and at rest they are mutually orthogonal rotation-invariant projections by \Sec{restproof}.

On each such subspace the rotation coordinate just constructed gives a covariant projection-valued measure on $SO(3)$ acting on itself by left translation. By the imprimitivity theorem~\cite{Mackey} the rotation representation is a nonzero multiple of the regular representation. Each copy contains $2j+1$ copies of spin $j$ for every integer $j\ge0$, in agreement with the little-group multiplicity formula~\cite{McCarthyCrampin,BH}. Since the number of orthogonal subspaces is arbitrary, every $m_j(M)$ is infinite.

If even one $m_j(M)$ is finite, $s=0$ almost surely for each observed pair. Three gravitons would give $L_{k_1}+L_{k_2}=L_{k_1}+L_{k_3}$ with distinct directions almost surely, which is impossible. Taking a countable increasing family of intervals exhausting the positive frequencies proves Theorem~20 of the main text.

\subsection{Exceptional pairs and additional states}\label{svii:e}

\emph{How large is the exceptional set?}---The four-dimensional bound in \Sec{svii:c} for pairs with a nontrivial stabiliser is attained. Choose $s=L_R$ with $R=(m,\vec 0)$ and $0<m<M$. Give the two gravitons the same energy $\omega$ in this frame. For any two noncollinear directions the equation
\begin{equation}\label{sx:equalenergy}
 M^2=m^2+4m\omega+2\omega^2(1-\vec n_1\cdot\vec n_2)
\end{equation}
has a unique positive solution, smooth in the two directions. A half-turn about $\vec n_1+\vec n_2$ interchanges the gravitons and preserves $s$. The two directions supply four independent parameters.

Why did we fix the mass and allow the four-velocity to vary? Fix instead $P=(M,\vec 0)$ and take $s=cL_P$, $0<c<1$. The gravitons then have energies $(1-c)M/2$ and opposite directions. Every axis gives a charge with a continuous stabiliser, and all these charges lie on a single rotation orbit.

Even if the gravitons account for the entire four-momentum, the stabiliser need not be trivial at prescribed $P$. In the same frame take
\begin{equation}\label{sx:quadres}
 s_0=\alpha P_2(n_3)\,\dd\Omega,\qquad
 P_2(x)=\tfrac12(3x^2-1),\qquad \alpha\in\R\setminus\{0\} .
\end{equation}
This contribution vanishes on the four translation weights. For beams along $\pm\vec m$ a half-turn about $\vec e_3\times\vec m$ reverses both axes and leaves the full charge unchanged. If the axes coincide, any perpendicular axis suffices. These examples concern the angular problem at a single four-momentum. They do not satisfy the five-dimensional density hypothesis at fixed~$s$.

\emph{Can a smooth residual charge occur?}---Tensor the ordinary graviton Fock space with $L^2(\mathcal L,\dd g)$, where $\mathcal L=SO^+(3,1)$ and $\dd g$ is Haar measure. On the second factor let Lorentz transformations act by left translation and a supertranslation $f$ by multiplication by $\exp(\mathrm i(g s_0)[f])$. This gives a covariant, strongly continuous action. The translation weights form a Lorentz-invariant space, so this factor carries zero four-momentum. The radiative Weyl operators act on the first factor alone.

In the two-graviton sector the observed momenta thus exhaust the four-momentum, although $g s_0$ contributes to the charge. Disintegrating the product measure in the invariant mass of the pair gives the usual two-particle phase-space measure times $\dd g$. In the rest frame the equal-helicity $s$ wave tensored with $L^2(\mathcal L,\dd g)$ already contains infinitely many copies of each integer spin. Indeed, writing $g=RB$ with $R$ a rotation and $B$ a rotationless boost gives the left regular representation of $SO(3)$ in $R$, with the boost variables supplying infinite multiplicity. Thus the finiteness assumption in Theorem~20 cannot simply be dropped, even for smooth residual charges.

\emph{Which momenta are measured?}---Return to the ordinary two-graviton space with directional charge and take the physical scattering operator to be the identity. Let $\Pi^{++}_0$ project onto the $s$ wave of the $++$ channel at each total momentum, using the angular average of \Sec{swavemodel}. For real $c\ne0$ with $Gc$ dimensionless, identify the incoming and outgoing momentum labels with physical states by
\begin{equation}\label{sx:labels}
 J_{\rm in}=\exp(\mathrm iGc\Pi^{++}_0),\qquad J_{\rm out}=I .
\end{equation}
Both maps are unitary and commute with the Poincar\'e action. Transport the corresponding BMS actions to the two label spaces by these maps. The scattering map in the labels respects both actions, yet
\begin{equation}\label{sx:apparent}
 J_{\rm out}^\dagger I J_{\rm in}-I
 =(\mathrm e^{\mathrm iGc}-1)\Pi^{++}_0 .
\end{equation}
Choose two $++$ packets with the same total momentum wavefunction and nonnegative angular wavefunctions on disjoint sets of labelled axes. For $Gc\notin2\pi\mathbb Z$ the angular average on the right gives a nonzero transition amplitude. The incident packet already contains measured axes outside its labelled support. Every measured momentum is conserved.

\subsection{Recovering the momenta from the charge}\label{svii:f}

Can a measurement of the full charge distinguish a point contribution due to a graviton from one due to its field? Suppose that, with probability one, finitely many observed gravitons account for the entire energy and $\charge\in H^{-2}(S^2)$. The regularity hypothesis holds when the remaining charge is the double divergence of a square-integrable memory tensor. Indeed, two angular derivatives take $L^2$ into $H^{-2}$, and each particle point charge belongs to $H^{-2}(S^2)$. We make no restriction on the spin multiplicities. We work with normalisable packets in the full representation of \Sec{svii:a}, without conditioning on either the total energy or the invariant mass.

Let $\chi_{y,\epsilon}$ be a smooth test equal to unity near $y$ and supported in the cap of angular radius $\epsilon$ about $y$. Take $\chi_{y,\epsilon}(z)=\chi(d(y,z)^2/\epsilon^2)$, where $d$ is spherical distance, $\chi$ is smooth, $\chi=1$ near zero and $\chi(t)=0$ for $t\ge1$. For a distribution $r$ put
\begin{equation}\label{sx:captest}
 A_\epsilon(r,x)=r[\chi_{x,\epsilon}],\qquad
 B_\epsilon(r,x)=\sup_{d(x,y)=2\epsilon}|r[\chi_{y,\epsilon}]|,\qquad 0<\epsilon<1 .
\end{equation}
A point contribution at $x$ is seen by the first test and missed by all the tests in the second. We retain $x$ as a candidate direction if $A_\epsilon(r,x)$ tends to a finite $c(r,x)>0$ and $B_\epsilon(r,x)$ tends to zero as $\epsilon\downarrow0$.

There are at most countably many candidates. Indeed, choose units of energy and take rational $a>0$ and $\eta\in(0,1)$. The points for which $A_\epsilon>a$ and $B_\epsilon<a$ for every $0<\epsilon<\eta$ are separated by at least $2\eta$. Otherwise take $\epsilon$ equal to half the distance between two of them. This set is therefore finite, and a countable union suffices. Both tests in \Eq{sx:captest} depend continuously on $(r,x,\epsilon)$ for $r\in H^{-2}$ and $\epsilon>0$ in the indicated range. Thus rational radii suffice to test the limits. The candidate relation is Borel and the Lusin--Novikov theorem~\cite[Theorem~1.16]{LusinNovikov} gives a countable enumeration by partial Borel functions of $r$.

Why should an observed graviton give a candidate? Write $r=(1-\Delta)u$, with $u\in L^2(S^2)$ and $\Delta=D^AD_A$. At every Lebesgue point $x$ of $u$,
\begin{equation}\label{sx:lebesgue}
 \sup_{d(x,y)\le2\epsilon}|r[\chi_{y,\epsilon}]|
 \le C\epsilon^2|u(x)|+
 C\epsilon^{-2}\int_{d(x,z)<3\epsilon}\dd\Omega_z\,|u(z)-u(x)|=o(1).
\end{equation}
Indeed the Laplacian of the test integrates to zero and its absolute value is bounded by $C\epsilon^{-2}$. This is where the exponent $-2$ enters.

Fix an interval $B$ and the residual charge $r_B$. If $\charge\in H^{-2}$ then $r_B\in H^{-2}$, since each point contribution belongs to this space. Almost every direction is a Lebesgue point of $(1-\Delta)^{-1}r_B$. By \Eq{sx:domination}, almost surely the $n$ observed directions in $B$ are distinct and are all such points. By \Eq{sx:lebesgue} each is a candidate for $\charge$, with $c(\charge,\vec n_i)=\omega_i$. At every other point the tests eventually miss all $n$ particles. Hence all the other candidates, with their assigned energies, are determined by $r_B$ alone.

On the event that the particles in $B$ exhaust the energy, their energies add up to $\charge[1]$. Any different finite subset of candidates with this sum must omit a nonempty set $I$ of the observed gravitons, since all assigned energies are positive. It would require
\begin{equation}\label{sx:energytest}
 \sum_{i\in I}\omega_i=\sum_{x\in D}c(r_B,x)
\end{equation}
for some finite subset $D$ of the candidates for $r_B$. At fixed $r_B$ these are countably many hyperplanes of zero measure in the observed energies. The joint absolute continuity in \Eq{sx:domination} excludes them, even if the state is entangled. We used this null-set argument before restricting to the event of energy exhaustion.

Take an increasing sequence of intervals exhausting all positive frequencies. Almost surely some interval contains all the particles. The unique finite subset with sum $\charge[1]$ therefore recovers their unordered momenta. This prescription is measurable, since we can test all finite subsets of the enumeration. The empty subset gives the answer at zero energy. By \Eq{spectralcharge}, a bounded map conserving the charge cannot connect two such packets confined to disjoint sets of unordered momenta.

\subsection{Sharpness of the Sobolev exponent}\label{svii:g}

We shall construct a single representation in which the observed gravitons still account for all the energy, but can deflect whilst conserving the full charge. The residual distribution will belong almost surely to $H^{-2-\epsilon}(S^2)$ for every $\epsilon>0$. The idea is to let its fluctuations be sufficiently singular that adding the difference of two particle charges with the same four-momentum leaves the null sets of its probability law unchanged.

In an orthonormal basis of real spherical harmonics set the monopole and dipole of $r$ equal to zero. Choose the remaining coefficients $r_{lm}$ to be independent centred real Gaussians of variance
\begin{equation}\label{sx:gauss}
 C_l=E_*^2\lambda_l\log^2(l+2),\qquad
 \lambda_l=1+l(l+1),\qquad l\ge2 ,
\end{equation}
where $E_*>0$ fixes the energy scale. Denote the resulting law by $\gamma$. The expected squared $H^{-2-\epsilon}$ norm is $\sum_{l\ge2}(2l+1)C_l\lambda_l^{-2-\epsilon}<\infty$. Taking $\epsilon$ through a sequence decreasing to zero suffices. At $\epsilon=0$ the sum diverges. The centred contributions of the different degrees to the squared norm are independent with summable variances $2(2l+1)C_l^2\lambda_l^{-4}$. Their sum converges almost surely by the $L^2$ martingale convergence theorem. Hence $r\notin H^{-2}$ almost surely.

By the addition theorem, every finite signed measure $b$ annihilating the four translation tests satisfies
\begin{equation}\label{sx:cmnorm}
 \|b\|_\gamma^2=\sum_{l\ge2}\sum_{m=-l}^l\frac{|b_{lm}|^2}{C_l}
 \le\frac{\|b\|_{\rm TV}^2}{4\pi}\sum_{l\ge2}\frac{2l+1}{C_l}<\infty ,
\end{equation}
where $\|b\|_{\rm TV}$ is its total variation. The logarithm in \Eq{sx:gauss} ensures convergence. The left side is the squared Cameron--Martin norm of this diagonal Gaussian law, regarded, for example, as a measure on $H^{-3}$. Hence translation $T_b r=r+b$ preserves its null sets~\cite[Theorem~4.44]{Hairer}. On $L^2(\gamma)$ it gives the unitary
\begin{equation}\label{sx:cmshift}
 (\mathcal W_b F)(r)=
 \left(\frac{\dd (T_b)_*\gamma}{\dd\gamma}(r)\right)^{1/2} F(r-b).
\end{equation}
The density is $\exp(\sum_{l,m} b_{lm}r_{lm}/C_l-\|b\|_\gamma^2/2)$. The series converges almost surely for each such $b$ by \Eq{sx:cmnorm}. Taking the limit where it exists gives a jointly measurable version.

The law $\gamma$ need not be invariant under boosts. Introduce a Lorentz frame $g\in\mathcal L=\mathrm{SO}^+(3,1)$ with left Haar measure $\dd g$. On
\begin{equation}\label{sx:gaussspace}
 \mathscr F(\mathfrak h)\otimes L^2(\mathcal L\times H^{-3},\dd g\,\dd\gamma)
\end{equation}
take the usual graviton Fock action of the Lorentz group on the first factor and left translation of $g$ on the second. Here $\mathfrak h$ is the full one-graviton space. Let a supertranslation act by multiplication by $\mathrm e^{\mathrm i\charge[f]}$, with
\begin{equation}\label{sx:gausscharge}
 \charge=\mu+gr,\qquad \mu=\sum_i\omega_i\delta_{\vec n_i}.
\end{equation}
Under a Lorentz transformation $h$, both terms transform by $h$ since $g$ goes to $hg$. The actions are strongly continuous, by dominated convergence for the phases. The four translations see only the gravitons. The Weyl operators act on the Fock factor and obey \Eq{sx:weyl}. Smooth changes of angular coordinates and multiplication by the Lorentz weight preserve each Sobolev space in question. Thus $\charge$ has the same regularity as $r$.

In the two-graviton sector the total momentum $P$ is timelike almost everywhere. Take $\mathcal W$ to act at fixed momenta and $g$ by \Eq{sx:cmshift} with
\begin{equation}\label{sx:shiftchoice}
 b=g^{-1}(\mu-L_P).
\end{equation}
This finite signed measure annihilates the translations. The coefficients are measurable in the momenta and $g$, and \Eq{sx:cmshift} therefore defines a unitary on the sector. It commutes with the Lorentz action since $b$ is unchanged by simultaneous transformation of the momenta and $g$. It also commutes with all momentum counters. Conjugating the supertranslation phases by $\mathcal W$ replaces the charge by
\begin{equation}\label{sx:shifted}
 \mu+g(r-b)=L_P+gr .
\end{equation}
The dependence on the relative direction has disappeared.

Let $\Pi^{++}_0$ project onto spin zero of the two-graviton Fock factor in the channel with both graviton helicities $+2$. In helicity frames transported by rotations as in \Sec{scope:five}, the $++$ channel has rotation weight zero about the beam axis. At fixed $P$ the projection therefore acts by the angular average of \Sec{swavemodel}. Consequently $I-2\Pi^{++}_0$ commutes with the Poincar\'e action and with the phases of \Eq{sx:shifted}. The unitary
\begin{equation}\label{sx:gausss}
 S=\mathcal W^\dagger\bigl[(I-2\Pi^{++}_0)\otimes I\bigr]\mathcal W ,
\end{equation}
extended by the identity to all other particle numbers, conserves the original BMS charges.

To verify deflection, take two nonnegative even angular packets of positive integral in the $++$ channel, supported on disjoint sets of axes. Give both the same normalised total-momentum profile and the same unit vector in the second factor of \Eq{sx:gaussspace}. Apply $\mathcal W^\dagger$ to both. Their measured axes still have disjoint supports. Their matrix element of $S$ is $-2$ times the product of their spin-zero coefficients, which is nonzero. Thus the exponent in \Sec{svii:f} is sharp within the Sobolev scale. The residual charge in this example cannot be the double divergence of a square-integrable memory tensor. We have not constructed a gravitational field realising it.

\subsection{Optimality of the bound on the deflection amplitude}\label{svii:h}

Fix the normalised packets $\ket{w_a}$ and their charge spectral measures $E_a$, with $a=\mathrm{in},\mathrm{out}$. Put $\mu_a(D)=\bra{w_a}E_a(D)\ket{w_a}$, $\nu=\mu_{\rm in}+\mu_{\rm out}$ and $\rho_a=\dd\mu_a/\dd\nu$. On the closed span of the vectors $E_a(D)\ket{w_a}$ define the isometry
\begin{equation}\label{sx:cyclic}
 T_a E_a(D)\ket{w_a}=\mathbf 1_D\sqrt{\rho_a}\quad\text{in }L^2(\dd\nu).
\end{equation}
Indeed, the scalar product for two sets $D,D'$ equals $\mu_a(D\cap D')$ on both sides. The range consists of the functions supported where $\rho_a>0$. This follows by dividing such a function by $\sqrt{\rho_a}$ there and approximating the quotient by simple functions in $L^2(\dd\mu_a)$.

Extend $T_a$ by zero on the orthogonal complement. Since the closed span reduces every charge projection, $T_a E_a(D)=\mathbf 1_D T_a$ on the whole space. Given $C\ge0$, the map $S=C T_{\rm out}^\dagger T_{\rm in}$ therefore conserves all the supertranslation charges, has norm at most $C$ and gives
\begin{equation}\label{sx:optimal}
 \bra{w_{\rm out}}S\ket{w_{\rm in}}
 =C\int\dd\nu(\charge)\,\sqrt{\rho_{\rm in}(\charge)\rho_{\rm out}(\charge)} .
\end{equation}
The integral is zero precisely when the two charge laws are mutually singular, that is, when some measurable set of profiles has probability one in one preparation and zero in the other. The bound is optimal under charge conservation alone. The map depends on the two packets and need neither be unitary nor respect Lorentz transformations.

The spin measurement of Theorem~13 of the main text gives the probabilities of just two sets, the collective profiles and their complement. Cauchy--Schwarz on each set gives the corresponding two-term bound. Two packets may both have zero probability of a collective charge and still have mutually singular charge laws, as happens for directional charges on disjoint sets of beam axes.

\subsection{The vacuum of a finite frequency interval}\label{svii:band}

Why does a lower bound on the energy suffice for \Eq{sx:band}? Removing a graviton of frequency $\omega\in B=(a,b)$ from a state less than $a$ above the bottom of the spectrum would take us below it. We must first show that the annihilation operators exist on these states. We give the argument of Appendix~B of Ref.~\cite{MolEnergy} without assuming a ground state or continuity of $W(h)$ in the mode $h$.

Put $U_t=\mathrm e^{\mathrm itH}$, $h_t=\mathrm e^{\mathrm it\omega}h$ and $m=\inf\operatorname{spec}H$. The argument applies in any nonzero closed subspace reducing the $U_t$ and the Weyl operators of $B$, with $m$ the lower endpoint of the spectrum there.

\emph{Existence of the fields.}---Take a unit vector $\eta$ with energies in $[m,m+d]$, where for the moment $d>0$ is arbitrary. With $z(t)=\langle h,h_t\rangle$, put
\[
 F(t)=\langle\eta,W(-h)W(h_t)\eta\rangle,\qquad
 G(t)=\langle\eta,W(h_t)W(-h)\eta\rangle .
\]
These functions are continuous since $W(h_t)=U_tW(h)U_t^\dagger$. Counting $\mathrm e^{\mathrm itE}$ as frequency $E$, the frequencies of $F$ are bounded below by $-d$ and those of $G$ above by $d$. Indeed, approximate $U_t^\dagger\eta$ by spectral sums $\sum_l\mathrm e^{-\mathrm itE_l}\eta_l$ with $m\le E_l\le m+d$. In $F$ the other energy is at least $m$, giving frequencies at least $m-E_l$. In $G=\langle U_t^\dagger\eta,W(h)U_t^\dagger W(-h)\eta\rangle$ the sum occurs in the antilinear slot, giving frequencies at most $E_l-m$. Orthogonality bounds the approximants uniformly, so the limits hold against Schwartz tests.

Interchanging the Weyl operators in \Eq{sx:weyl} gives
\[
 D(t)=F(t)\mathrm e^{-z(t)}=G(t)\mathrm e^{-\overline{z(t)}} .
\]
The Fourier transform of $z$ is a finite measure supported in $[a,b]$. Expanding the exponentials in uniformly convergent series, the first expression preserves the lower frequency bound and the second the upper one. Thus $D$ has frequencies in $[-d,d]$.

For $\|h\|\le R$ we have $\|D\|_\infty\le\mathrm e^{R^2}$. Choose a Schwartz function $q$ whose Fourier transform is unity near $[-d,d]$. Then $D=q*D$, so $\|D^{(j)}\|_\infty\le\mathrm e^{R^2}\|q^{(j)}\|_1$. Since $|z^{(j)}(t)|\le b^jR^2$, the first two derivatives of $F=\mathrm e^zD$ are uniformly bounded. At $t=0$ the real part of $F$ attains its maximum of unity. Hence
\[
 \|(W(h_t)-W(h))\eta\|^2=2(1-\operatorname{Re}F(t))\le C_{R,b,d}\,t^2 .
\]
Multiplying by $W(-h)$ introduces a phase with argument bounded in modulus by $bR^2|t|$. To obtain a change of amplitude $h_t-h=tg$ for any unit test $g$, choose
\[
 h=\frac{t}{\mathrm e^{\mathrm it\omega}-1}\,g,\qquad 0<|t|b<1 .
\]
This smooth multiplier gives $\|h\|\le2/a$. The uniform estimate therefore yields $\|(W(tg)-I)\eta\|\le C_{a,b,d}|t|$.

Bounded-energy vectors are dense, so $s\mapsto W(sg)$ is strongly continuous. Write $W(sg)=\mathrm e^{\mathrm is\Phi(g)}$. Applying Fatou's lemma to the squared difference quotient in the spectral measure of $\Phi(g)$ gives $\eta\in\Dom\Phi(g)$ and, by rescaling, $\|\Phi(g)\eta\|\le C_{a,b,d}\|g\|$. Differentiating the Weyl product at zero on these vectors gives real linearity in $g$. Thus
\[
 a_B(g)\eta=\tfrac12\bigl(\Phi(g)+\mathrm i\Phi(\mathrm ig)\bigr)\eta
\]
is continuous and antilinear in $g$, and $a_B(g)$ is bounded on each bounded energy interval.

\emph{Removing a graviton.}---Now take $0<d<a$. Such a spectral subspace is nonzero by the definition of $m$. For any vector $\zeta$, covariance gives
\[
 \langle\zeta,a_B(g)U_t\eta\rangle
 =\langle U_t^\dagger\zeta,a_B(\mathrm e^{-\mathrm it\omega}g)\eta\rangle .
\]
By boundedness on the spectral subspace the left side has frequencies in $[m,m+d]$. On the right approximate $U_t^\dagger\zeta$ by spectral sums as above, first truncating its energy. For each summand the continuous antilinear functional $g\mapsto\langle\zeta_l,a_B(g)\eta\rangle$ extends to $\mathfrak h_B$. Its Hilbert-space representative gives frequencies $E_l+\omega\ge m+a$. The sums are bounded in modulus by $C_{a,b,d}\|\zeta\|\|g\|$, so this bound on the Fourier support passes to the limit. The two intervals are disjoint. Taking $t=0$ gives $a_B(g)\eta=0$ for every test $g$.

\emph{Multiplicity.}---Let $\mathscr K_B$ be the closed span of all vectors on the common field domain annihilated by every $a_B(g)$. For two such vectors $\eta,\xi$, put $C(s)=\langle\eta,W(sg)\xi\rangle$. The Weyl relations give
\[
 \Phi(\mathrm ig)W(sg)=W(sg)\bigl(\Phi(\mathrm ig)+2s\|g\|^2\bigr)
\]
on $\Dom\Phi(\mathrm ig)$ by differentiation. Using $\Phi(\mathrm ig)\xi=\mathrm i\Phi(g)\xi$ and the same identity for $\eta$ in the antilinear slot gives $C'(s)=-s\|g\|^2C(s)$. Consequently
\[
 \langle\eta,W(g)\xi\rangle=\mathrm e^{-\|g\|^2/2}\langle\eta,\xi\rangle ,
\]
also for all $\eta,\xi\in\mathscr K_B$ by continuity. The Weyl relations now show that
\[
 W_{\mathrm F}(g)\Omega_B\otimes\eta\longmapsto W(g)\eta
\]
preserves scalar products. The coherent vectors for our dense set of tests are total in $\mathscr F(\mathfrak h_B)$. The resulting isometry carries the Fock Weyl operators into the given ones. Its range reduces the Weyl operators and, since time translations preserve the vacua of the interval, also $U_t$. A nonzero orthogonal complement would have its own lower spectral endpoint. The same argument there would give a further vacuum orthogonal to $\mathscr K_B$. Thus the isometry is onto, proving \Eq{sx:band}.

\section{Celestial support and the direction of the total momentum}\label{dir:section}

\subsection{The energy reaching an excluded cap}\label{dir:local}

In Sec.~III of the main text we asked where an arbitrarily energetic pair can emerge if we omit part of the celestial sphere from its expansion. Throughout this section we work in the scalar mass fibre of \Sec{support}, with $M>0$ fixed. Write $H=M\cosh r$ and denote the direction of the total three-momentum by $\vec k$. The point $r=0$, where this direction is undefined, has zero volume.

Let $\|\psi\|=1$ and let $U$ be a nonempty open cap. For almost every $\vec n\in U$ suppose that the set of $\lambda>0$ for which $F_\lambda(\vec n)=0$ has positive Lebesgue measure. This condition on a measurable representative is independent of the representative by Fubini's theorem. The sets may depend on $\vec n$. For a nonempty open $V\subset U$ put
\begin{equation}\label{dir:prob}
 T_V(R)=\PP_\psi(r>R,\,\vec k\in V)
       =\int_{\substack{r>R\\\vec k\in V}}\dd V\,|\psi(v)|^2 .
\end{equation}

\emph{Localising the transform.}---With both signs of $\lambda$ fixed by $\psi$, write
\begin{equation}\label{dir:W}
 W(x,\vec n)=\frac{1}{\sqrt{2\pi}}\int_\R\dd\lambda\,
 \mathrm e^{\mathrm i\lambda x}\lambda F_\lambda(\vec n),
 \qquad
 \tau_{\vec n}(R)=\int_{-\infty}^{-R}\dd x\,|W(x,\vec n)|^2.
\end{equation}
The Fourier transform here is unitary. In particular $\|W\|^2=16\pi^3\|\psi\|^2$ by \Eq{plancherel} and unitarity of the shadow transform in \Eq{shadow}. For a cap $D$ with $\overline D\subset V$ and sufficiently large $R$ we have
\begin{equation}\label{dir:bound}
 \int_D\dd\Omega_{\vec n}\,\tau_{\vec n}(R)\le16\pi^3 T_V(R).
\end{equation}
This estimate requires no hypothesis on the zeros of $F_\lambda$.

Indeed, for compactly supported $L^2$ packets, testing in $x,\vec n$ against smooth compactly supported functions gives
\begin{equation}\label{dir:delta}
 W(x,\vec n)=-\mathrm i\sqrt{2\pi}\int_{H^3}\dd V\,
 \frac{\psi(v)}{a}\,\delta'(x-\log a),\qquad
 a=v^\mu q_\mu(\vec n)=\mathrm e^{-r}+\sinh r\,(1-\vec k\cdot\vec n).
\end{equation}
The derivative is in $x$. On the support of the packet $a$ is bounded away from zero and the Fourier transforms of the tests decrease rapidly. If $\log a<-R$ then $r>R$ and $1-\vec k\cdot\vec n<\mathrm e^{-R}/\sinh R$. For $\vec n\in D$ and $R$ sufficiently large, this requires $\vec k\in V$. Thus on $x<-R$, $\vec n\in D$, replacing $\psi$ by $\mathbf1_{\{r>R,\,\vec k\in V\}}\psi$ leaves $W$ unchanged. Truncating in rapidity and passing to the limit in $L^2$ proves the same assertion for general packets. Taking the full norm of the transform of the restricted packet gives \Eq{dir:bound}.

If the moment of order $\alpha>0$ is finite in $V$, multiply \Eq{dir:bound} by $\alpha\mathrm e^{\alpha R}$ and integrate from a sufficiently large $R_0$ to infinity. By Tonelli's theorem the weight on the left is $(\mathrm e^{-\alpha x}-\mathrm e^{\alpha R_0})_+$ and that on the right is $(\mathrm e^{\alpha r}-\mathrm e^{\alpha R_0})_+\le(2H/M)^\alpha$. Here $p_+=\max(p,0)$. The unweighted norm controls the remaining finite interval in $x$.

For almost every $\vec n\in D$ put $w=W(\cdot,\vec n)$. Then $w$ and $\mathrm e^{-\alpha x/2}w$ belong to $L^2(\R)$. With $\widehat w(\lambda)=(2\pi)^{-1/2}\int_\R\dd x\,\mathrm e^{-\mathrm i\lambda x}w(x)$, Cauchy--Schwarz on the two half-lines gives absolute convergence locally uniformly in $-\alpha/2<\operatorname{Im}\lambda<0$. Plancherel gives
\begin{equation}\label{dir:hardy}
 \int_\R\dd t\,|\widehat w(t+\mathrm i b)|^2
 =\int_\R\dd x\,\mathrm e^{2bx}|w(x)|^2
 \le\|w\|_2^2+\|\mathrm e^{-\alpha x/2}w\|_2^2 ,
 \qquad -\alpha/2<b<0 .
\end{equation}
The upper trace is $\lambda F_\lambda(\vec n)$ in $L^2$ by dominated convergence. It is also the nontangential limit almost everywhere. Indeed the negative half-line contributes a function holomorphic across the upper edge, and the positive half-line contributes the Poisson extension of its $L^2$ trace. Boundary uniqueness~\cite{LuPr} now applies separately at almost every point of $D$. Fubini's theorem then gives both signs zero in $D$ for almost every $\lambda>0$, contradicting Lemma~\ref{shadowunique} and normalisation.

\emph{What reaches the detector?}---The direction of the total momentum need not coincide with either particle's direction. On the two-particle phase space let $E_U=\sum_{i=1}^2 E_i\mathbf1_U(\vec n_i)$. We compute its moments in the relative $s$ wave. The measurement itself need not preserve this partial wave. Choose a nonempty open $V$ with $\overline V\subset U$ and let $\delta>0$ be its angular distance from $\CS\setminus U$. Whenever $\vec k\in V$,
\begin{equation}\label{dir:detector}
 (1-\cos\delta)(H-E_U)
 \le\sum_{i=1}^2 E_i(1-\vec k\cdot\vec n_i)
 =H-|\vec P|=\frac{M^2}{H+|\vec P|}.
\end{equation}
Thus $E_U\ge H/2$ for all sufficiently large $H$ in this cone, irrespective of the relative direction. The contribution from bounded $H$ is finite. Proposition~4 of the main text gives $\langle E_U^\alpha\rangle_\psi=\infty$ for each $\alpha>0$. Neither particle is required to have a prescribed share of the energy.

\subsection{How slowly must the probability decrease?}\label{dir:log}

Under the hypotheses of Proposition~4 of the main text, the probability of finding the pair at rapidity greater than $R$ with $\vec k\in V$ satisfies
\begin{equation}\label{dir:logtail}
 \int_1^\infty\dd R\,\frac{1}{R^2}\log\frac{1}{T_V(R)}<\infty .
\end{equation}
In particular $\log[1/T_V(R)]=o(R)$. Indeed the integral from $R$ to $2R$ is at least $\log[1/T_V(R)]/(2R)$. Putting $\Lambda=M\cosh R$, we obtain
\begin{equation}\label{dir:slow}
 \lim_{\Lambda\to\infty}(\Lambda/M)^\alpha
 \PP_\psi(H>\Lambda,\,\vec k\in V)=\infty
 \qquad(\alpha>0).
\end{equation}
Divergence of every positive energy moment alone would not imply this limit.

\emph{A one-sided estimate.}---Let $0\ne w\in L^2(\R)$ and suppose its Fourier transform $\widehat w$ vanishes on a set of positive measure. Then
\begin{equation}\label{dir:scalar}
 \int_1^\infty\dd R\,\frac{1}{R^2}\,
 \log\frac{\|w\|_2^2}{\displaystyle\int_{-\infty}^{-R}\dd x\,|w(x)|^2}<\infty .
\end{equation}
To see this, normalise $w$ and choose a compact interval $J$ in which both the zero set of $\widehat w$ and its complement have positive measure. How well can we approximate $\widehat w$ on $J$ by functions holomorphic in the rectangle immediately below $J$, of height one? Among those with $L^2$ norm at most $\mathrm e^R$ on each horizontal cross-section, let $\mathrm e^{-A_2(R)}$ be the infimum of the $L^2(J)$ errors of their boundary values. Beurling's Theorem~III~\cite{Beurling} gives $\int_1^\infty\dd R\,A_2(R)/R^2<\infty$, since otherwise $\widehat w$ would vanish almost everywhere on $J$.

Simply omit $x<-R$ from the Fourier integral,
\begin{equation}
 g_R(z)=\frac{1}{\sqrt{2\pi}}\int_{-R}^\infty\dd x\,\mathrm e^{-\mathrm i z x}w(x),
 \qquad -1<\operatorname{Im}z<0 .
\end{equation}
This integral converges locally uniformly. Plancherel gives the horizontal bound $\mathrm e^R$ and identifies the $L^2$ trace with the Fourier transform of the truncation. This is also the almost everywhere vertical limit, as one sees by splitting off $[-R,0]$ and using the Poisson integral on the remaining half-line of Fourier modes. Thus $\mathrm e^{-A_2(R)}\le\|\mathbf 1_{(-\infty,-R)}w\|_2$, proving \Eq{dir:scalar}.

\emph{From one direction to an open cone.}---Take a cap $D$ with $\overline D\subset V$. The function $w_{\vec n}=W(\cdot,\vec n)$ must be nonzero for a set of $\vec n\in D$ of positive area. Otherwise both signs of the spectral parameter would give zero in $D$ for almost every $\lambda>0$, contrary to Lemma~\ref{shadowunique} and \Eq{plancherel}. For almost every such $\vec n$, $\widehat w_{\vec n}(\lambda)=\lambda F_\lambda(\vec n)$ vanishes on a set of positive measure. We apply \Eq{dir:scalar} separately in each direction, so that these sets need have no point in common.

By taking a countable exhaustion we can choose a measurable $B\subset D$ of positive area on which $\|w_{\vec n}\|_2^2\ge b>0$ and the integral in \Eq{dir:scalar} is uniformly bounded. For sufficiently large $R$, \Eq{dir:bound} and Jensen's inequality give
\begin{equation}
 \log\frac{b|B|}{16\pi^3 T_V(R)}
 \le\frac{1}{|B|}\int_B\dd\Omega_{\vec n}\,
 \log\frac{\|w_{\vec n}\|_2^2}{\tau_{\vec n}(R)} .
\end{equation}
Integration against $\dd R/R^2$ proves \Eq{dir:logtail}, since $T_V$ is nonincreasing.

\emph{Which functions of the energy have infinite mean?}---Let $\omega\colon[0,\infty)\to[0,\infty)$ be finite and nondecreasing. Then
\begin{equation}\label{dir:weight}
 \int_1^\infty\dd r\,\frac{1}{r^2}\,\omega(r)=\infty
 \quad\Longrightarrow\quad
 \int_{\vec k\in V}\dd V\,\mathrm e^{\omega(r)}|\psi(v)|^2=\infty .
\end{equation}
Indeed, a finite integral on the right would give $T_V(R)\le C\mathrm e^{-\omega(R)}$, in contradiction with \Eq{dir:logtail}.

Conversely, suppose the integral on the left is finite. We can then confine the independent data to any prescribed open cap and any open interval of positive spectral parameters, and still make the integral on the right finite over \emph{all} physical directions. To do so choose a nonzero smooth angular test $f$ supported in the cap and put $F_\lambda=\lambda^{-2}h(\lambda)f$ for $\lambda>0$. We need a nonzero smooth $h$ of compact support inside the interval, with
\begin{equation}\label{dir:decay}
 K(x)=\int_0^\infty\dd\lambda\,\mathrm e^{\mathrm i\lambda x}h(\lambda),
 \qquad |K(x)|\le C_N(1+|x|)^{-N}\mathrm e^{-2\omega(2|x|)}
 \quad(N=1,2,\ldots).
\end{equation}
For each $j\ge j_0$ take
\begin{equation}
 N_j=\left\lceil\frac{2\omega(2^{j+2})+j^2}{\log 2}\right\rceil
\end{equation}
independent random variables uniform on $[-2^{1-j},2^{1-j}]$, with independence also between different $j$. Since $\sum_j2^{-j}N_j<\infty$ by the integral test on dyadic intervals, their sum converges absolutely and its support can be made arbitrarily small by increasing $j_0$. Translate this sum into the prescribed interval. Its characteristic function satisfies \Eq{dir:decay}. Indeed, for $2^j\le |x|<2^{j+1}$ each of the $N_j$ factors $\sinc(2^{1-j}x)$ has modulus at most $1/2$. Fourier inversion therefore gives the required smooth density $h$.

In \Eq{radialintegral} use this $K$ and let $h_{\vec k}$ denote the circle average of $f$. Since $\int_{\R}\dd x\,K(x)=2\pi h(0)=0$, we may subtract the constant $h_{\vec k}(1)$ inside the integral at the cost of a tail over $|x|>r$. For $|x|\le r/2$ the difference of the circle averages is $O(\mathrm e^{-r/2})$ uniformly in $\vec k$ as $r\to\infty$. On $|x|>r/2$ use \Eq{dir:decay}. Thus
\begin{equation}
 \sinh r\,|\psi(r,\vec k)|\le C\mathrm e^{-r/2}
       + C_N(1+r)^{-N}\mathrm e^{-2\omega(r)} .
\end{equation}
Since $\omega(r)=o(r)$ by monotonicity and the integral test, the weighted norm is finite. The packet is nonzero by \Eq{plancherel} and can be normalised.

\emph{Can we omit only a set of dimensions of measure zero?}---In the Plancherel space we could impose such zeros by changing a representative. Even if we require continuity in $\lambda$ in angular $L^2$, any prescribed compact set $E\subset(0,\infty)$ of measure zero can occur as the exact set of parameters at which the coefficient vanishes throughout an open cap $U$, whilst the pair never travels into $U$.

Choose proper open circular caps $C$ and $U$ with disjoint closures and $0\ne f\in C_c^\infty(C)$. We first construct a bounded holomorphic function $B$ in the upper half-plane, continuous up to the real axis, with boundary zeros precisely on $-E$. Take $0\le u_j\le1$ smooth, equal to one near $-E$, supported within distance $1/j$ of $-E$, with $\|u_j\|_1\le 2^{-j}$. Set
\begin{equation}
 G(z)=\frac{1}{\pi\mathrm i}\sum_{j=1}^\infty
       \int_{\R}\dd t\,\frac{u_j(t)}{t-z},
 \qquad B(z)=\frac{1}{1+G(z)} .
\end{equation}
The series converges locally uniformly in the upper half-plane. Off $-E$ the tail converges uniformly near each boundary point and the finitely many remaining Cauchy integrals have continuous boundary values by smoothness. The real parts of the summands are nonnegative Poisson integrals. At any point of $-E$ each of the first $N$ tends to unity, so $\operatorname{Re}G$ tends to infinity there. This proves the assertion on setting $B=0$ on $-E$.

We now smear the primary wavefunctions over both signs of $\lambda$, using the density in \Eq{plancherel} on each half-line. The two smearing functions need not be shadow partners. Write $a=v^\mu q_\mu(\vec n)$ and put
\begin{equation}
 b(z)=\frac{\mathrm e^{\mathrm i Lz}B(z)}{(z+\mathrm i)^6},
 \qquad
 \psi(v)=\frac{1}{8\pi^3}\int_{\R}\dd\lambda\,\lambda^2 b(\lambda)
       \int_{\CS}\dd\Omega_{\vec n}\,a^{-1+\mathrm i\lambda}f(\vec n).
\end{equation}
For $\vec k\notin C$ and $\vec n\in\supp f$, angular separation gives $a\ge c\,\mathrm e^r$ for some $c>0$. Choose $L>-\log c$. Then $L+\log a>0$ and closing the $\lambda$ contour in the upper half-plane gives zero. The bound $|B|\le1$ and the sixth power in the denominator justify the contour limit. The independent coefficients of this packet are
\begin{equation}
 F_\lambda=b(\lambda)f+b(-\lambda)S_{-\lambda}f,\qquad \lambda>0 .
\end{equation}
Indeed, on rewriting the integral over negative $\lambda$ in terms of positive $\lambda$, the adjoint shadow transform $S_\lambda^\dagger=S_{-\lambda}$ acts on the smearing function. These coefficients are square integrable with measure $\dd\mu$ and continuous in angular norm by \Eq{shadowphase}. In $U$ only the second term contributes. By Lemma~\ref{shadowunique}, $S_{-\lambda}f$ cannot vanish throughout $U$ for any $\lambda>0$. Thus the packet is nonzero, with exactly the prescribed zeros in $U$.

\subsection{The energy distribution along almost every ray}\label{dir:rays}

Suppose now that the independent coefficients of a nonzero scalar packet vanish on the open cap $U$ for almost every $\lambda>0$. Could the high energies in each cone inside $U$ be confined to a small set of directions? For almost every $\vec k\in U$ we shall prove that
\begin{equation}\label{dir:raylog}
 T_{\vec k}(R)=\int_R^\infty\dd r\,\sinh^2r\,|\psi(r,\vec k)|^2,\qquad
 \int_1^\infty\dd R\,\frac{1}{R^2}\log^+\!\frac{1}{T_{\vec k}(R)}<\infty .
\end{equation}
Here $\log^\pm x=\max(0,\pm\log x)$ for $x>0$. The first integral is the density per unit solid angle of the norm squared above rapidity $R$. Fubini's theorem defines these radial integrals for almost every direction.

We shall need the spherical kernel of the shadow $S_\lambda F_\lambda=F_{-\lambda}$. Write $c=(1-\vec k\cdot\vec n)/2$. In the conventions of \Eq{shadow},
\begin{equation}\label{dir:spherical}
 (S_\lambda f)(\vec k)=
 \left.\frac{\zeta}{4\pi}\int_{\CS}\dd\Omega_{\vec n}\,
 c^{-1+\zeta}f(\vec n)\right|_{\zeta=\mathrm i\lambda}.
\end{equation}
For smooth tests continue from $\operatorname{Re}\zeta>0$ by subtracting $f(\vec k)$ under the integral and adding it back outside. In the plane representatives of \Sec{support} the convolution kernel is $\zeta|z|^{-2+2\zeta}/\pi$. Indeed $c=|z-w|^2/[(1+|z|^2)(1+|w|^2)]$. A Gaussian integral as in \Sec{geodesic} gives its Fourier transform $2^{2\zeta}\Gamma(1+\zeta)|\xi|^{-2\zeta}/\Gamma(1-\zeta)$ for $0<\operatorname{Re}\zeta<1$, which continues to the multiplier in \Eq{shadow}. This identifies the $L^2$ extension. Away from the support of $f$ the integral in \Eq{dir:spherical} is ordinary.

Fix a cap $D$ with $\overline D\subset U$. For $\vec k\in D$ and $\vec n\notin U$, $c$ is bounded below by a positive constant. Thus
\begin{equation}\label{dir:rayB}
 B_\lambda(\vec k)=\int_{\CS\setminus U}\dd\Omega_{\vec n}\,c^{-1+\mathrm i\lambda}F_\lambda(\vec n)
 =\frac{4\pi}{\mathrm i\lambda}(S_\lambda F_\lambda)(\vec k)
\end{equation}
is real analytic in $\vec k$ throughout $U$, by local separation from the integration region. Whenever $F_\lambda\ne0$ and $F_\lambda$ vanishes in $U$, Lemma~\ref{shadowunique} precludes $B_\lambda$ from vanishing identically there. Its zero set in $U$ then has zero area.

We average the packet over an interval of rapidities to justify inversion even for unbounded spectral support. Choose $0\ne\eta\in C_c^\infty((-1,1))$ and write $\widetilde\eta(\lambda)=\int_{\R}\dd t\,\mathrm e^{\mathrm i\lambda t}\eta(t)$. For large $r$,
\begin{align}
 \int_0^\infty\dd t\,\eta(t-r)\,\mathrm e^t\psi(t,\vec k)
 &=Q_{\vec k}(r)+O_D(\mathrm e^{-2r}) ,\label{dir:rayaverage}\\
 Q_{\vec k}(r)&=\frac{1}{8\pi^3}\int_0^\infty\dd\lambda\,
 \lambda^2\widetilde\eta(\lambda)\,\mathrm e^{\mathrm i\lambda r}B_\lambda(\vec k).
 \label{dir:rayQ}
\end{align}
To see this, first truncate $\lambda$ in the inverse of \Eq{transform}. Put $d=(1-c)/c$. The kernel contains $v^\mu q_\mu=\mathrm e^t c(1+d\,\mathrm e^{-2t})$. Changing variables to $y=t-r+\log(1+d\,\mathrm e^{-2t})$ replaces $\eta(y)$ in the Fourier integral by $\eta(t-r)/(1-d\,\mathrm e^{-2t})$. Since $d$ is bounded, the two tests have support in a common compact interval and differ by $O_{D,N}(\mathrm e^{-2r})$ in every $C^N$ norm. Their Fourier transforms therefore differ by at most $C_{D,N}\mathrm e^{-2r}(1+\lambda)^{-N}$. Cauchy--Schwarz with \Eq{plancherel} removes the truncation on the right. On the left the averaged packets converge locally in $L^2$ by the same identity. This proves \Eq{dir:rayaverage} almost everywhere with a uniform error bound.

The integrand in \Eq{dir:rayQ} at $r=0$ is integrable by Cauchy--Schwarz. For almost every $\vec k\in D$ it is nonzero on a set of positive measure in $\lambda$, by \Eq{dir:rayB}, Fubini's theorem and the isolated zeros of $\widetilde\eta$. Hence $Q_{\vec k}$ is a nonzero bounded holomorphic function in the upper half-plane. Jensen's formula, after mapping a point where $Q_{\vec k}$ is nonzero to the centre of the disc, gives
\begin{equation}\label{dir:rayjensen}
 \int_{\R}\dd r\,\frac{1}{1+r^2}\,\log^-|Q_{\vec k}(r)|<\infty .
\end{equation}
Indeed the positive logarithms are bounded and the harmonic measure at that point is comparable to $\dd r/(1+r^2)$.

By \Eq{dir:rayaverage} and Cauchy--Schwarz,
$|Q_{\vec k}(r)|\le C_D(\sqrt{T_{\vec k}(r-1)}+\mathrm e^{-2r})$ for almost every sufficiently large $r$. Thus \Eq{dir:rayjensen} implies integrability of $\min\{\log^+(1/T_{\vec k}(R)),4R\}$ against $\dd R/R^2$ at infinity. If the first entry reached $4R$ for arbitrarily large $R$, monotonicity would give a contribution of at least $2$ from $[R,2R]$, contradicting integrability. This proves \Eq{dir:raylog} upon exhausting $U$ by countably many such caps $D$. Applying the same interval argument gives $\log^+(1/T_{\vec k}(R))=o(R)$. Every positive energy moment therefore diverges along almost every such ray.

The qualification is necessary even for real analytic packets. Choose $F_\lambda(\vec n)=h(\lambda)n_2\chi(n_3)$ with nonzero smooth $h$ and $\chi$ compactly supported in $(0,\infty)$ and $(0,1)$, respectively. Inversion gives a real analytic function of the worldvelocity, since the spectral interval is bounded and the kernel is locally analytic uniformly over the sphere. Reflection in the plane $k_2=0$ changes its sign. The packet vanishes along the entire meridian even in the excluded southern hemisphere.

\subsection{Can the pair emerge exclusively in the opposite hemisphere?}\label{dir:north}

Suppose that the independent coefficients vanish in the south, $n_3<0$. We know that arbitrarily energetic pairs must travel southwards. Can we exclude large momenta directed northwards? The relevant variable is the component $P^3=Mv^3$ of the total momentum. Near the equator the energy can be arbitrarily large at bounded $P^3$.

\begin{proposition}\label{dir:northcriterion}
Let $\psi$ be a normalised scalar packet at fixed $M>0$, with $F_\lambda$ supported in $n_3\ge0$ for almost every $\lambda>0$. Then
\begin{equation}\label{dir:northlog}
 \int_1^\infty\dd p\,\frac{1}{p^2}\log\frac{1}{\PP_\psi(v^3>p)}<\infty .
\end{equation}
Let $\Omega$ be a finite, nonnegative, nondecreasing function on $[0,\infty)$. There exists such a packet with $\langle\exp[\Omega((v^3)_+)]\rangle_\psi<\infty$ if and only if
\begin{equation}\label{dir:northweight}
 \int_1^\infty\dd p\,\frac{1}{p^2}\,\Omega(p)<\infty .
\end{equation}
\end{proposition}
Indeed, the necessity of \Eq{dir:northweight} follows from \Eq{dir:northlog} by Markov's inequality. Taking $\Omega(p)=ap$ with $a>0$ excludes every exponential moment. Taking $\Omega(p)=\log^2(1+p)$ gives a single packet for which all positive powers of $(P^3)_+$ have finite expectation.

\emph{The shadow restricted to the north.}---A Lorentz transformation preserving the northern hemisphere acts on it as an isometry of the hyperbolic plane. It is convenient to use this plane both for the celestial point and for the velocity parallel to the equator. Write
\begin{align}
 \eta&=(1,n_1,n_2)/n_3\in H^2,\qquad
 v=(\cosh s\,y,\sinh s),\quad y\in H^2,\quad s\in\R ,
 \label{dir:northcoordinates}\\
 \dd\Omega_{\vec n}&=n_3^2\,\dd V_2(\eta),\qquad
 \dd V=\cosh^2s\,\dd s\,\dd V_2(y),\qquad
 \frac{v\cdot q}{n_3}=\cosh s\,y\cdot\eta-\sinh s\ge\mathrm e^{-s} .
 \label{dir:northgeometry}
\end{align}
Here $n_3>0$, $\dd V_2$ is hyperbolic area and the scalar product on $H^2$ has signature $(+,-,-)$. For either sign of $\lambda$ put $G_\lambda(\eta)=n_3^{1+\mathrm i\lambda}F_\lambda(\vec n)$. This change preserves the angular norm on the north.

Use the unitary Helgason--Fourier transform on $H^2$~\cite{Helgason}, denoted by a hat, with spectral parameter $\rho\ge0$ and the angular multiplicity understood. The normalised mean $\mathcal M_t$ on a circle of radius $\operatorname{arcosh}t$ has multiplier
\begin{equation}\label{dir:northmean}
 \varphi_\rho(t)=P_{-1/2+\mathrm i\rho}(t)
 ={}_2F_1(a,b;1;(1-t)/2),\qquad
 a=\tfrac12+\mathrm i\rho,\quad b=\tfrac12-\mathrm i\rho .
\end{equation}
Indeed, averaging a plane wave about the centre gives the regular radial eigenfunction of $-\Delta_{H^2}$ of eigenvalue $1/4+\rho^2$, normalised to unity at $t=1$, times its value at the centre.

Put $A_\rho(\lambda)=\lambda\widehat G_\lambda(\rho)$. Since the independent coefficients vanish in the south, the shadow on the north is determined by the data there alone. We claim that, for almost every $\lambda>0$ in the spectral representation on $H^2$,
\begin{equation}\label{dir:northratio}
 A_\rho(-\lambda)=R_\rho(\lambda)A_\rho(\lambda),\qquad
 R_\rho(\lambda)=
 \frac{\Gamma(\mathrm i\lambda)\Gamma(a-\mathrm i\lambda)\Gamma(b-\mathrm i\lambda)}
 {\Gamma(-\mathrm i\lambda)\Gamma(a)\Gamma(b)} .
\end{equation}

To see this, put $\zeta=\mathrm i\lambda$. Since $1-\vec n\cdot\vec n'=n_3n'_3(\eta\cdot\eta'-1)$, \Eq{dir:spherical} gives the kernel taking $G_\lambda$ to $G_{-\lambda}$ with respect to hyperbolic area as
$\zeta\,2^{-\zeta}(t-1)^{-1+\zeta}/(2\pi)$, where $t=\eta\cdot\eta'$. In polar coordinates the angular integral gives $2\pi\mathcal M_t$. For $0<\operatorname{Re}\zeta<1/2$, Euler's integral for \Eq{dir:northmean} followed by two beta integrals gives~\cite{DLMF}
\begin{equation}\label{dir:northmellin}
 \int_0^\infty\dd w\,w^{\zeta-1}\varphi_\rho(1+w)
 =\frac{2^\zeta\Gamma(\zeta)\Gamma(a-\zeta)\Gamma(b-\zeta)}
 {\Gamma(a)\Gamma(b)\Gamma(1-\zeta)} .
\end{equation}
In fact the $w$ integral in Euler's formula has the factor $(1+uw/2)^{-a}$, $0<u<1$, and gives $(2/u)^\zeta B(\zeta,a-\zeta)$. The same calculation with real parts in the exponents justifies the interchange.

First truncate the radial kernel at large $t$. The circle means have norm at most $\varphi_0(t)$, by averaging the plane waves in absolute value. Thus \Eq{dir:northmellin} at $\rho=0$ gives convergence in operator norm for $0<\operatorname{Re}\zeta<1/2$. At $\operatorname{Re}\zeta=0$ one can pass to the limit in matrix elements between compact smooth tests, subtracting the value of the test at $w=0$ on $0<w<1$ and integrating that value separately. On the spectral side Stirling's formula bounds the multiplier, including $\zeta\,2^{-\zeta}$, by $C(1+\rho)^{-2\operatorname{Re}\zeta}$ locally up to this boundary. Density therefore gives the identity on $L^2$. The factor $-\lambda$ in $A_\rho(-\lambda)$ supplies the remaining minus sign in \Eq{dir:northratio}. In particular,
\begin{equation}\label{dir:northmod}
 |R_\rho(\lambda)|^2
 =\frac{\cosh^2(\pi\rho)}{\cosh^2(\pi\rho)+\sinh^2(\pi\lambda)} .
\end{equation}
Thus at bounded $\rho$ the negative spectral parameters acquire an exponential suppression of rate $\pi$.

\emph{The probability of a large longitudinal momentum.}---Define the $L^2$ Fourier transform
\begin{equation}\label{dir:northJ}
 J_\rho(u)=\frac{1}{\sqrt{2\pi}}\int_\R\dd\lambda\,
 \mathrm e^{-\mathrm i\lambda u} A_\rho(\lambda).
\end{equation}
Choose a unit vector $g$ in the spectral space of $H^2$ with bounded $\rho$ support such that the scalar product $J_g(u)=\langle g,J(u)\rangle$ is nonzero as a function. Such a choice exists by Plancherel. For $S\ge0$,
\begin{equation}\label{dir:northbound}
 \int_S^\infty\dd u\,|J_g(u)|^2
 \le16\pi^3\,\PP_\psi(v^3>\sinh S).
\end{equation}
Indeed, Fourier transformation localises the kernel at $u=-\log[(v\cdot q)/n_3]\le s$ by \Eq{dir:northgeometry}. Multiplication by $\lambda$ differentiates the delta distribution without enlarging its support. Thus only $s>S$ contributes to $u>S$. Apply \Eq{plancherel} for both signs to this part of the packet before restricting to the north and projecting onto $g$. Approximation by compact smooth packets on either side of $s=S$ justifies the argument in $L^2$. The truncated packet need not satisfy the celestial restriction.

On the support of $g$, $\mathrm e^{\pi\lambda}|R_\rho(\lambda)|$ is uniformly bounded for $\lambda>0$ by \Eq{dir:northmod}. Consequently $J_g$ extends holomorphically to $-\pi<\operatorname{Im}u<0$ with uniformly bounded horizontal $L^2$ norms. We need the full width $\pi$. Choose $m$ real with $J_g(m-\mathrm i\pi/2)\ne0$. On the concentric strip of width $h<\pi$, the harmonic measure at this point has density
$[2h\cosh(\pi(u-m)/h)]^{-1}$ on each edge, as follows by mapping the strip to a half-plane. Jensen's inequality for $\log|J_g|$ bounds its negative part in harmonic measure uniformly as $h\uparrow\pi$, since $\log^+|J_g|\le |J_g|^2$ and the function is bounded on each smaller strip. Taking an almost everywhere convergent subsequence of the upper traces and using Fatou's lemma yields
\begin{equation}\label{dir:northjensen}
 \int_1^\infty\dd u\,\mathrm e^{-u}\log^-|J_g(u)|<\infty ,
 \qquad \log^\pm t=\max\{\pm\log t,0\}.
\end{equation}
By concavity of the logarithm and \Eq{dir:northbound},
$\log[1/\PP_\psi(v^3>\sinh S)]\le\log(16\pi^3)+2\int_S^{S+1}\dd u\,\log^-|J_g(u)|$.
Integrating with weight $\mathrm e^{-S}$ and putting $p=\sinh S$ proves \Eq{dir:northlog}.

\emph{Recovering the packet in the north.}---For the converse we need to pass from decay of $J$ to decay of the packet. Put $f_s(y)=\cosh s\,\psi(s,y)$ and $\Psi_\rho(s)=\widehat f_s(\rho)$. For compact smooth packets, Fourier transformation of $G_\lambda$ in the convention of \Eq{dir:northJ} gives
\begin{equation}\label{dir:northcircle}
 \frac{1}{\sqrt{2\pi}}\int_\R\dd\lambda\,\mathrm e^{-\mathrm i\lambda u}G_\lambda
 =(2\pi)^{3/2}\int_u^\infty\dd s\,\mathcal M_{t(s,u)}f_s,\qquad
 t(s,u)=\tanh s+\mathrm e^{-u}\operatorname{sech}s .
\end{equation}
Indeed, the Jacobian of the delta distribution in $t=y\cdot\eta$ cancels the factor $[(v\cdot q)/n_3]^{-1}$ and one power of $\cosh s$. The condition $t\ge1$ is precisely $s\ge u$. Apply $\mathrm i\partial_u$ and the transform on $H^2$. Since $\mathcal M_1$ is the identity,
\begin{equation}\label{dir:northvolterra}
 \frac{J_\rho(u)}{-\mathrm i(2\pi)^{3/2}}
 =\Psi_\rho(u)+\int_u^\infty\dd s\,K_\rho(u,s)\Psi_\rho(s),
 \qquad K_\rho(u,s)=\mathrm e^{-u}\operatorname{sech}s\,\varphi'_\rho(t(s,u)).
\end{equation}

On $s\ge u\ge0$ we have $1\le t(s,u)\le2$. For $\rho$ in a bounded interval $I$, $|K_\rho(u,s)|\le2C_I\mathrm e^{-u-s}$. The kernel of the $j$th iterate is bounded by
\begin{equation}\label{dir:northiterate}
 2C_I\mathrm e^{-u-s}\frac{(C_I\mathrm e^{-2u})^{j-1}}{(j-1)!},\qquad j\ge1 ,
\end{equation}
by integration over the ordered intermediate variables. In particular \Eq{dir:northvolterra}, after restriction to $I$, extends by density to all packets in $L^2$. No undifferentiated trace in \Eq{dir:northcircle} is required for such packets. The Neumann series inverts \Eq{dir:northvolterra} on the positive half-line, even with measure $w(u)\dd u$ for any finite nondecreasing $w\ge1$, since conjugation inserts the factor $\sqrt{w(u)/w(s)}\le1$. If $J$ vanishes outside a bounded spectral interval, $\Psi$ vanishes there for $s\ge0$ by exhausting the complement of that interval by bounded intervals. No bound uniform in all $\rho$ has been used.

\emph{Choosing the two signs consistently.}---Fix a bounded interval $I$ of positive length in $\rho>0$. It remains to construct nonzero $A$ supported in $I$ satisfying \Eq{dir:northratio}, with $J$ square integrable for $u\ge0$ with weight $w(u)=\exp[\Omega(\sinh u)]$. We first incorporate the shadow phase, then choose the decay in $u$.

For $t\ge0$ take the continuous logarithm $L_\rho(t)=\log[-R_\rho(t)]$ with $L_\rho(0)=0$, and set $D_\rho(t)=L_\rho(t)+\pi t$. Uniformly for $\rho\in I$, $D'_\rho(t)=O_I((1+t^2)^{-1})$. Indeed, replace $-\Gamma(\mathrm it)/\Gamma(-\mathrm it)$ by $\Gamma(1+\mathrm it)/\Gamma(1-\mathrm it)$ in $-R_\rho$. In the logarithmic derivative the terms of order $1/t$ cancel by $a+b=1$, leaving $-\pi+O_I(t^{-2})$ by Stirling's formula~\cite{DLMF}. For $\operatorname{Im}z<0$ put
\begin{equation}\label{dir:northfactor}
 C_\rho(z)=\frac{\pi z}{2}
 -\frac{1}{2\pi\mathrm i}\int_0^\infty\dd t\,D'_\rho(t)
 \operatorname{Log}\!\left(\frac{t^2-z^2}{t^2+1}\right),
\end{equation}
where $\operatorname{Log}$ is principal. The integral is holomorphic and has continuous boundary values. Its modulus is $O_I(\log(2+|z|))$ up to the boundary, since the negative logarithms of $|t\pm z|$ on $|t\pm z|<1$ are uniformly integrable and the positive parts are bounded by $\log(2+t)+\log(2+|z|)$. For $x>0$ the logarithm at $-x$ minus that at $x$ equals $-2\pi\mathrm i$ on $0<t<x$ and zero for $t>x$. Hence $C_\rho(-x)-C_\rho(x)=L_\rho(x)$. For any even entire $E$ we may therefore take
\begin{equation}\label{dir:northA}
 A_\rho(z)=\chi(\rho)\,z\,\mathrm e^{C_\rho(z)}E(z),
\end{equation}
where $\chi$ is a unit vector supported in $I$, including the angular multiplicity. The factor $z$ gives the sign in \Eq{dir:northratio}.

\emph{Choosing the decay.}---Suppose \Eq{dir:northweight} holds. The even convex function
\begin{equation}\label{dir:northphi}
 \Phi(u)=u^2+\sum_{m=0}^\infty\Omega(\mathrm e^{m+3})(|u|+1-m)_+
\end{equation}
dominates $u^2+\Omega(\mathrm e^{|u|+2})$, by taking $m=\lfloor|u|\rfloor$. Its integral against $\mathrm e^{-|u|}$ is finite, since \Eq{dir:northweight} implies $\sum_m\mathrm e^{-m}\Omega(\mathrm e^{m+3})<\infty$. Define
\begin{equation}\label{dir:northouter}
 h(z)=\exp\!\left[-\frac{1}{\pi}\int_\R\dd t\,
 (\Phi(t)+t^2)\operatorname{sech}(z-t)\right],
 \qquad |\operatorname{Im}z|<\pi/2 .
\end{equation}
For $|v|<\pi/2$, $\operatorname{Re}\operatorname{sech}(u+\mathrm iv)/\pi$ is a positive even probability density in $u$, by contour translation. Convexity gives $|h(u+\mathrm iv)|\le\exp[-\Phi(u)-u^2]$. Choose the even entire function
\begin{equation}\label{dir:northE}
 E(z)=\left(\frac{\sin(z/N)}{z/N}\right)^N
 \int_\R\dd t\,\mathrm e^{-\mathrm izt}h(t)
\end{equation}
with $N$ a sufficiently large integer. For $z=x-\mathrm iy$, $y\ge0$, translate the $t$ contour by $-\mathrm ib\,\operatorname{sgn}x$ and let $b\uparrow\pi/2$. The integral in \Eq{dir:northE} is bounded by
$\sqrt\pi\exp[-\pi|x|/2+\Phi^*(y)]$, where $\Phi^*(y)=\sup_t(yt-\Phi(t))$. The sine factor is bounded by $C_N\mathrm e^y(1+|z|)^{-N}$. Thus \Eq{dir:northfactor} permits $N$ large enough that
\begin{equation}\label{dir:northdecay}
 |A_\rho(x-\mathrm iy)|\le C_I|\chi(\rho)|(1+|x-\mathrm iy|)^{-2}
 \exp[y+\Phi^*(y)] .
\end{equation}
Since $E(0)>0$, at $y=0$ this gives square-integrable, nonzero independent data in the Plancherel measure by setting $\widehat G_\lambda=A_\rho(\lambda)/\lambda$ on the north for $\lambda>0$ and setting the southern coefficients to zero. Their shadow on the north agrees with \Eq{dir:northA} by construction. Translate the contour in \Eq{dir:northJ} to $\operatorname{Im}z=-y$. Minimising over $y\ge0$ gives
$|J_\rho(u)|\le C'_I|\chi(\rho)|\exp[-\Phi(u-1)]$ for $u\ge1$, by convex duality. Indeed $\Phi(u-1)\ge (u-1)^2+\Omega(\sinh u)$ for $u\ge1$, which suffices for the stated weight. The inverse of \Eq{dir:northvolterra} and Plancherel on $H^2$ give the same weighted integrability for $f_s$ on $s\ge0$. On $s<0$ the weight $\exp[\Omega((\sinh s)_+)]$ is constant. Normalising the packet proves sufficiency in Proposition~\ref{dir:northcriterion}.

\subsection{The spectral interval and the median energy}\label{dir:cost}

\emph{Unrestricted dimensions.}---Fix $M>0$, $\Lambda>M$ and an open cap $D$ containing $\vec n_0$. Choose $\chi\in C_c^\infty(H^3)$ of unit norm supported where $H<\Lambda$. Put $b_{\vec n}(v)=\log(v^\mu q_\mu(\vec n))$ and $\psi_T=\chi\,\mathrm e^{\mathrm iT b_{\vec n_0}}$. In the transform of $\psi_T$ the phase is $T b_{\vec n_0}-\lambda b_{\vec n}$. Why can there be no stationary point for $\vec n\notin D$, $T,\lambda>0$?

With the positive hyperbolic metric the gradient is
\begin{equation}\label{dir:gradient}
 \nabla b_{\vec n}=v-\frac{q(\vec n)}{v^\mu q_\mu(\vec n)} .
\end{equation}
It is a unit tangent vector and distinct celestial points give distinct vectors. Hence $u\nabla b_{\vec n_0}-(1-u)\nabla b_{\vec n}$ never vanishes for $0\le u\le1$, $\vec n\notin D$. By compactness its norm on the support of $\chi$ is bounded below uniformly. Taking $u=T/(T+\lambda)$ gives the required bound for the phase gradient. All derivatives of $\Phi=u b_{\vec n_0}-(1-u)b_{\vec n}$ are uniformly bounded there, as are those of the amplitude $\chi\,\mathrm e^{-b_{\vec n}}$. Repeated integration by parts along $\nabla\Phi/|\nabla\Phi|^2$ gives
\begin{equation}\label{dir:nonstationary}
 |F_\lambda^{\psi_T}(\vec n)|\le C_N(T+\lambda)^{-N}
 \qquad(\vec n\notin D,\ T\ge1,\ \lambda>0).
\end{equation}
The squared Plancherel norm outside $D$ is $O(T^{3-2N})$ for $N\ge2$. Projecting onto $D$ and normalising thus changes $\psi_T$ by a vector tending to zero in norm. The probability of measuring $H<\Lambda$ tends to unity for the projected packets.

\emph{Imperfect confinement.}---How much of the estimate survives if we allow a fraction $\delta$ of the norm squared outside the cap and the prescribed band? Let $D$ have radius $\epsilon$ and fix a bounded spectral interval $I\subset(0,\infty)$ with $A_I=\int_I\dd\lambda\,\lambda^2>0$. At fixed $M$ let $P$ project onto independent coefficients in $I\times D$, and $Q$ onto energies $H\le\Lambda$. Suppose $\|\psi\|=1$, $\|P\psi\|^2\ge1-\delta$ and $\|Q\psi\|^2\ge p>\delta\ge0$. Then
\begin{equation}\label{dir:angles}
 \sqrt{p(1-\delta)}-\sqrt{\delta(1-p)}
 \le\|QP\|\le \sqrt{\frac{A_I}{4\pi}}\,\epsilon\,\frac{\Lambda}{M} .
\end{equation}
For the first inequality, resolve the unit vectors $P\psi/\|P\psi\|$ and $Q\psi/\|Q\psi\|$ along $\psi$ and orthogonally to it. Their components along $\psi$ are $\|P\psi\|$ and $\|Q\psi\|$. Cauchy--Schwarz bounds the scalar product of the orthogonal components in modulus by $\sqrt{\delta(1-p)}$. The second inequality follows from the operator estimate in \Eq{energybound}.

Thus for a fixed $\delta<1/2$ the median still grows at least as $M/\epsilon$. The power is optimal by \Eq{quantileupper}. Arbitrarily small leakage permits all the energy moments to be finite. Approximate any normalised packet in the range of $P$ in norm by normalised compact smooth packets.

The strict inequality $\delta<1/2$ matters. Choose a unit vector $u$ with energy below a fixed $\Lambda>M$ and $a=\|Pu\|>0$, possible by \Eq{full}. The unit vector $\phi=(u+Pu/a)/\sqrt{2+2a}$ satisfies $\|P\phi\|^2=(1+a)/2$ and $\|Q\phi\|^2\ge|\langle u,\phi\rangle|^2=(1+a)/2$. Since $a\le\|PQ\|=\|QP\|=O(\epsilon)$, the median can stay below $\Lambda$ even if the fraction in the shrinking cap and band exceeds one half by an amount tending to zero.